\documentclass[aps,prx,reprint,superscriptaddress,nofootinbib,floatfix,longbibliography]{revtex4-2}
\usepackage[T1]{fontenc}
\usepackage[utf8]{inputenc}
\usepackage{lmodern}
\usepackage{amsmath,amssymb,amsthm}
\usepackage{booktabs}
\usepackage{graphicx}
\graphicspath{{figures/}}
\usepackage{microtype}
\usepackage{bm}
\usepackage{xr-hyper}
\usepackage[colorlinks=true,linkcolor=black,citecolor=black,urlcolor=black,hypertexnames=false]{hyperref}
\newtheorem{theorem}{Theorem}[section]

\newtheorem{proposition}[theorem]{Proposition}

\theoremstyle{definition}

\hypersetup{pdftitle={Universal Fault-Tolerant Computation on Three-Dimensional Layer Codes at Optimal Distance},pdfauthor={Aryaman Katoch}}
\IfFileExists{supplement_labels.tex}{\input{supplement_labels.tex}}{\externaldocument[SM-]{supplement}[supplement.pdf]}
\newcommand*{\packagedoi}{}
\newcommand{\hwIQMwOne}{2.4}
\newcommand{\hwIQMwTwo}{0.070}

\newcommand{\hwIQMwThreeKept}{11{,}529}
\newcommand{\hwIQMctrl}{2.2 to 3.3}
\newcommand{\hwIQMpOneTwo}{\ensuremath{9.5\times10^{-19}}}
\newcommand{\hwIQMpTwoThree}{\ensuremath{0.071}}
\newcommand{\hwIBMwOne}{5.8}
\newcommand{\hwIBMwTwo}{0.59}
\newcommand{\hwIBMwThree}{0.14}

\newcommand{\hwIBMctrl}{7.2 to 7.9}
\newcommand{\hwMult}{0.53}
\newcommand{\hwMultCtrl}{2.3}
\newcommand{\hwMultP}{\ensuremath{5.1\times10^{-10}}}

\newcommand{\hwRndIQMOne}{6.2}
\newcommand{\hwRndIQMTwo}{0.31}
\newcommand{\hwRndIQMModelOne}{6.9}
\newcommand{\hwRndIQMModelTwo}{0.34}
\newcommand{\hwRndIQMp}{\ensuremath{2.4\times10^{-188}}}

\newcommand{\hwRndIBMOne}{4.6}
\newcommand{\hwRndIBMTwo}{1.1}
\newcommand{\hwRndIBMThree}{0.59}
\newcommand{\hwRndIBMModelTwo}{0.18}
\newcommand{\hwRndIBMModelThree}{0.0086}
\newcommand{\hwPersSingle}{1.15}

\newcommand{\hwPersRatio}{23}
\newcommand{\hwPersRel}{3}
\newcommand{\hwPersP}{\ensuremath{8.8\times10^{-6}}}

\newcommand{\hwRndIBMpOneTwo}{\ensuremath{<10^{-300}}}

\newcommand{\hwIQMfold}{35}
\newcommand{\hwIBMfoldOneTwo}{9.7}
\newcommand{\hwIBMfoldTwoThree}{4.3}
\newcommand{\hwMultFold}{4.6}
\newcommand{\hwRndIQMfold}{20}
\newcommand{\hwRndIBMModelRatio}{68}

\newcommand{\hwGOTonep}{0.43}
\newcommand{\hwGOratio}{5.3}
\newcommand{\hwGOratioLo}{4.0}
\newcommand{\hwGOratioHi}{7.0}
\newcommand{\hwGOOBad}{0.33}

\newcommand{\hwGOOGood}{0.06}

\newcommand{\hwLkEone}{1.6}

\newcommand{\hwLkFailedShare}{1.6}

\newcommand{\hwLocRho}{\ensuremath{-}0.05}

\newcommand{\hwLocNlayouts}{6}

\newcommand{\hwMechDelayRatio}{0.82}

\newcommand{\hwHerRemovedA}{1}
\newcommand{\hwHerRemovedB}{36}
\newcommand{\hwHerQthirtyfiveRate}{2.2}

\newcommand{\hwHerRtwo}{1.93}
\newcommand{\hwHerRthree}{1.23}
\newcommand{\hwHerRfour}{0.83}
\newcommand{\hwHerPerRound}{0.66}
\newcommand{\hwHerNqubits}{38}

\newcommand{\hwFollowShots}{7.2}
\newcommand{\hwTotalShotsAll}{14.1}

\newcommand{\cgPaperGridQ}{369}
\newcommand{\cgPaperGridQThree}{741}

\newcommand{\cgCompQ}{95}
\newcommand{\cgCompQThree}{165}
\newcommand{\cgUncappedQ}{71}
\newcommand{\cgUncappedZw}{17}

\newcommand{\cgTwoBlockTotal}{1261}

\newcommand{\cgFDPaperLB}{4}

\newcommand{\cgFDComp}{3}

\newcommand{\cgFDSafe}{5}
\newcommand{\cgSafeQ}{107}
\newcommand{\cgSafeFold}{3.4}

\newcommand{\cgMCSafeZZ}{1.10}
\newcommand{\cgMCSafeZZLo}{0.89}
\newcommand{\cgMCSafeZZHi}{1.35}
\newcommand{\cgMCSafeM}{0.31}

\newcommand{\cgMCSafeAnyX}{0.45}

\newcommand{\cgMCSafeZZFails}{192}
\newcommand{\cgMCPaperZZFails}{175}
\newcommand{\cgMCShots}{60{,}000}
\newcommand{\cgIcePerLogical}{157}
\newcommand{\cgFourTwoTwoPerLogical}{315}
\newcommand{\cgIceVsSurface}{4.0}

\newcommand{\cgResSafePeak}{5.8\times10^{8}}
\newcommand{\cgResSafeCross}{663}
\newcommand{\cgResFloorPeak}{5.2\times10^{8}}

\newcommand{\hwRErrOne}{0.71}
\newcommand{\hwRKeepOne}{0.52}

\newcommand{\hwBErrOne}{0.99}
\newcommand{\hwBKeepOne}{0.55}

\newcommand{\hwCErrOne}{2.48}
\newcommand{\hwCKeepOne}{0.52}

\newcommand{\hwCBOne}{2.52}
\newcommand{\hwCBOneLo}{2.38}
\newcommand{\hwCBOneHi}{2.67}
\newcommand{\hwBROne}{1.40}
\newcommand{\hwBROneLo}{1.29}
\newcommand{\hwBROneHi}{1.51}
\newcommand{\hwCBTwo}{5.00}

\newcommand{\hwBRTwo}{1.19}
\newcommand{\hwBRTwoLo}{1.05}
\newcommand{\hwBRTwoHi}{1.36}

\newcommand{\hwTwB}{1.21}

\newcommand{\hwTwBp}{8\times10^{-4}}
\newcommand{\hwPlaceB}{0.85}

\newcommand{\hwPlaceBp}{3\times10^{-4}}
\newcommand{\hwCBX}{4.10}

\newcommand{\hwCBY}{2.84}
\newcommand{\hwCBYLo}{2.57}
\newcommand{\hwCBYHi}{3.15}

\newcommand{\hwCBYPred}{2.75}

\newcommand{\hwBRPredOne}{1.48}

\newcommand{\hwCGShots}{2.04}

\newcommand{\hwCZScale}{3.5}
\newcommand{\hwROScale}{1.5}

\newcommand{\DgShots}{1000}

\newcommand{\DgHcdRatioMin}{1.2}
\newcommand{\DgHcdRatioMax}{23}
\newcommand{\DgHbpRatioMin}{0.77}
\newcommand{\DgHbpRatioMax}{2}

\newcommand{\DgQtwoMaxDiff}{4}

\begin{document}
\title{Universal Fault-Tolerant Computation on Three-Dimensional\\ Layer Codes at Optimal Distance}
\author{Aryaman Katoch}
\affiliation{Sanskriti School, New Delhi, India}
\begin{abstract}
Layer codes built from good Calderbank--Shor--Steane (CSS) low-density
parity-check codes of length $N$ saturate the three-dimensional
Bravyi--Poulin--Terhal bound $kd=O(n)$, with $n=\Theta(N^3)$ qubits,
$k=\Theta(N)$ logical qubits and distance $d=\Theta(N^2)$.  We prove a
threshold theorem for universal fault-tolerant computation on layer codes
using only nearest-neighbor operations, for local-stochastic circuit noise
below a constant threshold.  Logical measurements preserve the static distance
$d$ of the encoded data, which retain circuit-level fault distance
$\Omega(d)$; errors that resource states acquire in transit are suppressed by
distillation.  Gauging-based measurements derive their distance from
ancilla-graph expansion, which large nearest-neighbor graphs in three
dimensions lack; we instead exploit the geometry of logical-operator supports.
In an explicit layer-code realization for any CSS input, pure-$X$ and
pure-$Z$ logical classes have representatives in single horizontal layers and
single vertical planes, respectively, at every position along the normal
axis.  A nearest-neighbor grid of $O(n)$ ancillas filling the
block then has relative expansion at least one with respect to these supports,
the criterion of Swaroop \emph{et al.}, and measures the logical operators at
full distance.  For blocks side by side in the plane of their supports, this
volume is necessary: a bounded-thickness interface lowers the
joint-measurement distance to $O(N)$, and every nearest-neighbor gauging grid
preserving distance $\Omega(d)$ needs $\Omega(N^3)$ ancillas.  A depth-$T$
circuit on $W$ logical sites in a bounded-aspect box uses $O(Wf+f^{3/2})$
qubits and depth $O(Tf^{3/2+\log_2 15})$ for target error $\varepsilon$, with
fault distance $f=O(\log(WT/\varepsilon))$ under minimum-weight decoding or
$O(\log^{6.65}(WT/\varepsilon))$ with a polynomial-time cluster decoder.  For
$W=\Omega(\sqrt f)$ this is $\Theta(f)$ qubits per logical qubit, saturating
the storage bound, compared with $\Theta(f^2)$ for surface-code patches.  In a
concrete estimate at physical error rate $10^{-3}$, however, distillation
dominates a space--time cost that exceeds benchmarked surface-code layouts by
$4.8$ to $6.3$ orders of magnitude.  Circuit-level simulations of layer-code
blocks and experiments with small repetition-code blocks on superconducting
processors confirm that thin connections weaken logical measurements and
wider ones restore them.
These results extend the optimal asymptotic space efficiency of three-dimensional local
storage to universal fault-tolerant computation.

\end{abstract}
\maketitle
\raggedbottom

\section{Introduction}
Quantum error-correcting codes protect information by spreading it over many
physical qubits.  In a stabilizer code, a set of check measurements gives
fixed values when no error has occurred, so a changed value reveals an error.
The protected qubits are the logical qubits.  A logical operator changes them
without changing any check.  The distance $d$ is the smallest number of
qubits on which a logical operator can act.  A code is local in three
dimensions if every check acts on nearby qubits of a three-dimensional
lattice.  Such codes obey $Kd=O(n)$, where $n$ is the number of physical
qubits and $K$ the number of logical qubits; this is the three-dimensional
case of the bound $Kd^{2/(D-1)}=O(n)$ in $D$ dimensions \cite{BPT,FlammiaStorage}.  A local memory therefore needs at least $\Theta(d)$ physical qubits per logical qubit.  Related bounds limit two-dimensional codes \cite{BravyiTerhal2009} and the logical operators of local codes \cite{HaahPreskillTradeoff}.

The layer codes of Williamson and Baspin reach this limit
\cite{WilliamsonBaspinLayerCodes}.  They start from an input CSS code, a code
whose checks each use only Pauli $X$ or only Pauli $Z$ operators.  They place
one sheet of two-dimensional surface code for every qubit and every check of
the input code.  They join the sheets along defect lines, the lines where
sheets meet, into a three-dimensional network.  Take as input a balanced good
low-density parity-check (LDPC) code of length $N$.  In such a code, each
check involves a bounded number of qubits and each qubit a bounded number of
checks.  The number of logical qubits, the $X$ distance and the $Z$ distance
all grow in proportion to $N$ (the precise conditions are in Supplemental
Sec.~\ref{SM-sec:ft}).  The resulting blocks
have
\begin{equation}
 n=\Theta(N^3),\qquad K=\Theta(N),\qquad d=\Theta(N^2),
 \label{eq:parameters}
\end{equation}
and every check acts on a bounded number of nearby qubits.  Subdividing good quantum LDPC codes gives a second route to optimal local codes in three and more dimensions \cite{PortnoySubdivided,LinWillsHsiehSubdivision,LiLinHsiehAnyDimension}, with an almost-linear-time decoder \cite{EggerickxAlmostLinear}.  For layer-code memories, Sun and Cai give explicit syndrome-extraction circuits and circuit-level thresholds \cite{SunCaiLayerMemory2026}, and other work studies partial self-correction and weight reduction \cite{WilliamsonPartialSelfCorrection2025,YuanBaspinWeightReduction2026}.  A memory is useful for computation only if its logical operators
can be measured.  Nearest-neighbor operations act only on qubits that are next
to each other on a three-dimensional lattice.  We ask whether such operations
can measure layer-code logical operators without lowering this distance.  We
also ask whether these measurements are enough for universal fault-tolerant
computation.

\paragraph{Main result.}  They can.  Theorem~\ref{thm:architecture} is a
threshold theorem for universal computation.  If the physical error rate is
below a fixed value, any logical circuit can be run with an error as small as
desired.  The theorem assumes local-stochastic noise.  In this model, the
probability that all locations of a given set fail is at most the physical
error rate raised to the size of the set.  Large groups of faults are
therefore rare, but faults may be correlated.  The theorem also treats
classical processing as instantaneous, as the standard threshold theorems do.
Throughout, stored data stay in layer-code blocks, and every physical
operation acts on neighboring qubits in three dimensions.  Every logical
qubit that is read later stays protected by fault distance $\Omega(d)$.  The
fault distance is the smallest number of faulty circuit elements, such as
gates, measurements or idle steps, that can change a result without being
noticed.  The proof has three steps.

(i)~Logical operators on flat slabs (Theorem~\ref{thm:slabs}).  A pure-$X$
logical class is a logical operator made only of $X$ operators, up to
products of checks.  In an explicit realization of the layer code, every such
class has a representative on a single lattice layer at every height.  Every
pure-$Z$ class has one in a single transverse plane at every position.  We
call these layers and planes slabs, and the representatives on them slab
representatives.  They are built from a running parity along each check
sheet, the sheet that belongs to one check of the input code.  A measurement
attaches to the qubits of a slab; we call these qubits a port.

(ii)~Measurements that keep the distance (Sec.~\ref{sec:measurements}).  A slab
is flat.  A nearest-neighbor grid of ancillas (helper qubits) that fills the
block therefore has many edges leaving every region, compared with the number
of port qubits inside it.  In other words, it expands relative to the port by
a constant.  This is enough.  With a constant number of ancillas per grid
edge, the grid measures the logical operator with the full code distance.  It
also measures products of logical operators on neighboring blocks with the
full code distance.  A measurement layer of bounded thickness that joins two
blocks side by side provably cannot.  Here side by side means that the blocks
adjoin in a direction parallel to their slabs.

(iii)~Universal fault-tolerant computation (Sec.~\ref{sec:ft-main}).
Universal computation also needs resource states, such as magic states, which supply the gates that the measurements alone cannot perform.  Distillation
turns many noisy resource states into fewer good ones.  These measurements,
together with encoded transfer of resource states, distillation, and a
combined local schedule of check measurements, simulate any nearest-neighbor
logical circuit.  The space cost keeps the storage cost of $\Theta(d)$ qubits
per logical qubit, apart from one encoded cell
[Eqs.~\eqref{eq:space} and~\eqref{eq:box-space}].

\paragraph{What existing logical-measurement methods do not provide.}  Lattice
surgery joins and splits surface-code patches to measure products of their
logical operators.  It uses local operations and keeps the full distance, but
it needs $\Theta(d^2)$ qubits per logical qubit
\cite{HorsmanLatticeSurgery,LitinskiSurgery}.  In general quantum LDPC codes,
each check involves a few qubits and each qubit a few checks.  For these
codes, the surgery of Cohen \emph{et al.}\ attaches $\Theta(d)$ layers of an
ancilla patch to the measured logical operator \cite{CohenLongRange2022}.  For
a logical operator of weight $W$, that is, one acting on $W$ qubits, this
costs $\Theta(Wd)$ qubits.  Gauging measurement attaches ancillas along a
graph and measures many small checks whose product is the logical operator
\cite{WilliamsonYoderGauging}.  This method, gauge-fixed surgery
\cite{CrossImprovedSurgery}, homological measurement \cite{IdeHomological},
and their parallel, fast, and parsimonious refinements
\cite{CowtanParallelSurgery,CowtanHypergraphSurgery,BerentLiftedSurgery,YuanParsimonious2026,ZhengHighRateSurgery,ZhouGeneCS} reduce
the number of ancillas and the time.  The most economical uses $O(W\log W)$
ancillas for any logical operator of any LDPC code \cite{YuanParsimonious2026}.
Adapters, bridges, and extractors connect such measurements into architectures
\cite{SwaroopAdapters,HeExtractors,ZhangGoodQLDPC,MalcolmEfficientQLDPC}.

These results target general LDPC codes, and their distance guarantee comes
from expansion.  A graph expands when every set of vertices has many edges
leaving it compared with its size.  The Cheeger constant measures this.  The
added ancillas deform the measured code.  The deformed code keeps distance $d$
when the ancilla graph has Cheeger constant at least one
\cite{WilliamsonYoderGauging}.  It also keeps it when the ancilla is thickened
in an extra direction, or when the Tanner graph of the code supplies the
expansion.  The Tanner graph joins each qubit to its checks.  None of these
options is available locally in three dimensions.  A graph with bounded degree
and bounded edge length in a three-dimensional box of $V$ vertices has Cheeger
constant $O(V^{-1/3})$.  Every large local ancilla therefore fails the
expansion condition.  Thickening a layer-code logical of weight
$W\geq d=\Theta(N^2)$ by $\Theta(d)$ layers would need $\Omega(N^4)$
ancillas, more than the $\Theta(N^3)$ qubits of the block itself.  Swaroop \emph{et al.}\ also treat geometrically local codes, where
triangulating the support of a logical operator gives a sparse local ancilla
graph \cite{SwaroopAdapters}.  Its distance guarantee still requires
expansion relative to that support, which a graph confined to a planar
support of $\Theta(N^2)$ qubits does not provide (Sec.~\ref{sec:measurements}).

Methods designed for geometric layouts include planar logical measurements
\cite{YangPlanar}, hierarchical and local simulations of LDPC codes
\cite{PattisonHierarchical,ChoeKoenigLocal}, and wire codes \cite{BaspinWire}.
These methods do not measure layer-code logical operators at full distance.
For layer codes themselves, Williamson and Baspin describe a lattice-surgery
patch that infers the product of two global logical operators from local
surface-code measurements \cite{WilliamsonBaspinLayerCodes}.  The fault
distance of such a measurement layer was not analyzed, and adding measurement
layers to a layer code can lower it (Sec.~\ref{sec:distance-floor}).  Three
results were therefore missing.  The first is a set of logical operators
shaped so that a local ancilla expands relative to them, in the sense of the relative expansion of Swaroop, Jochym-O'Connor and Yoder \cite{SwaroopAdapters}.  The second is a
proof that thin measurement layers between side-by-side blocks fail while
thick local grids keep the full distance.  The third combines these measurements with resource preparation
and distillation, in the same geometry, into a threshold theorem.
Theorems~\ref{thm:slabs} and~\ref{thm:architecture}, with the thin-layer bound
of Eq.~\eqref{eq:cut-obstruction} and the grid bound of
Eq.~\eqref{eq:grid-bound}, supply them.

\begin{figure*}[t]
\centering
\includegraphics[width=\textwidth]{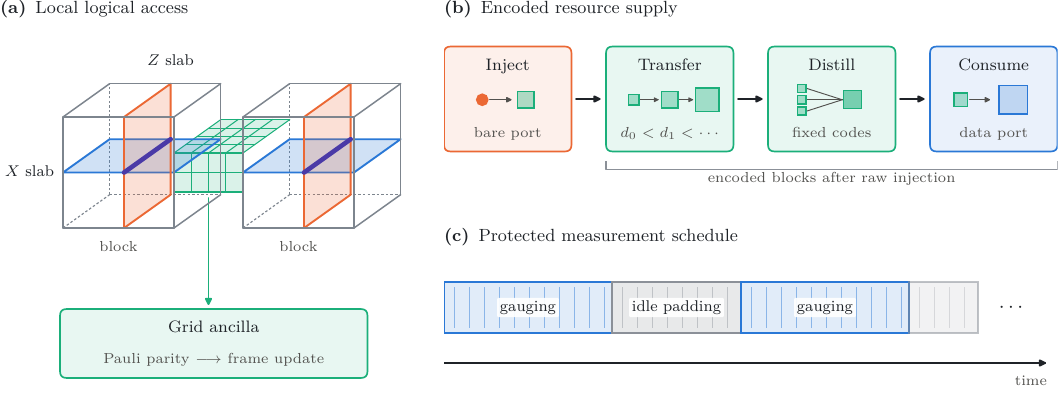}
\caption{Overview of the construction. (a) A layer-code block has flat slab
ports, the sets of qubits where pure-$X$ and pure-$Z$ logical operators can be
measured. A local grid of ancillas measures the chosen Pauli operator;
neighboring blocks use the same kind of connection for joint measurements.
(b) A raw resource state is injected into an encoded block, passed through
blocks of increasing distance, distilled, and then used by the data.
(c) Repeated rounds of check measurements, with idle rounds in between, link
successive measurements. The drawings are schematic; the encoded blocks and
grid ancillas fill three-dimensional regions.}
\label{fig:overview}
\end{figure*}

\paragraph{Further results.}  The argument behind the grid bound can be made
exact (Sec.~\ref{sec:compressed}).  A logical operator of the measured code
splits into a cut of the grid and an operator on the data.  The distance is
therefore a minimum, over subsets of the port qubits, of a graph cut plus a
cost fixed by the code.  Relative expansion is one way to meet this condition.
At finite size, much sparser grids, which we call compressed grids, also keep
the full distance.  For two blocks built from the $[[4,2,2]]$ code, a grid of
\cgSafeQ{} qubits replaces one of \cgPaperGridQ{} at the same circuit fault
distance.  The saving has a limit.  For a joint measurement of two
side-by-side blocks, every nearest-neighbor grid that keeps a fixed fraction
of the distance has order $N^3$ qubits (Supplemental
Corollary~\ref{SM-cor:coplanar-volume}).  Slabs exist at every height and
position.  For balanced good
inputs, a block therefore also meets, up to constants, an upper limit on how
many disjoint logical ports a code of its size can have.  Every shallow
unitary circuit that preserves the code of a large enough block must then act
as a logical Clifford operation (Sec.~\ref{sec:structure}).  Clifford
operations map Pauli errors to Pauli errors and are not enough on their own
for universal computation.  These structural results do not depend on the
fault-tolerance proof.

A decoder is the classical program that reads the check outcomes and decides
which faults occurred.  The threshold theorem uses a minimum-cardinality
decoder, which finds the fewest faults consistent with the measured data.  No
efficient algorithm for this is known.  A hierarchical cluster decoder groups
nearby error signals at growing scales and corrects each group separately.  It
runs in polynomial time: its running time grows at most like a power of the
problem size.  It keeps the overhead polylogarithmic, that is, growing only like a power of a logarithm.  The distance it requires grows like a power below $6.65$ of the logarithm instead of the first power.  Without the geometry of the logical operators that power would be twice as large (discussion after Theorem~\ref{thm:architecture}).
Other three-dimensional approaches trade volume for transversal gates, logical
gates that act on each physical qubit separately \cite{VasmerBrowne}.
Constant-overhead schemes
\cite{GottesmanFTThreshold,KovalevPryadko,FawziGrospellierLeverrier} rely on
long-range connections.  So does magic-state injection into LDPC codes, which
prepares noisy encoded magic states
\cite{ZhangInjectionIndependence,LiuInSituInjection}.

\paragraph{Evidence at finite size.}  We simulated a complete two-block logical
measurement on explicit layer-code blocks at the circuit level.  The check
measurements were either placed next to the data or routed by nearest-neighbor
moves.  The simulations show that a thin connection lowers the distance and
that a spanning grid restores it.  Through a one-row connection the fault
distance stays one and failures grow with the blocks.  Through a grid that
spans the blocks, failures fall with size.  With the checks placed next to the
data, they reach the level of idle memory at $p=10^{-3}$.  In the routed
circuits they reach it from the second size on
(Sec.~\ref{sec:numerics-main}).  The distance mechanisms are small enough to
test on present processors (Sec.~\ref{sec:hardware-main}).  We used
three-qubit blocks on IQM and IBM superconducting processors.  Widening the
connection from one edge to two lowers the error of a joint measurement
\hwIQMfold-fold on IQM and \hwIBMfoldOneTwo-fold on IBM.  Two parallel
ancillas on one edge lower it \hwMultFold-fold.  With distance-two blocks on
\texttt{ibm\_fez}, a compressed grid of the kind found by the exact condition
keeps the protection of a larger grid within a factor \hwBRTwo{} to
\hwBROne{}.  It lowers the error \hwCBY-fold compared with a distance-one connection on nearly the same qubits.  Repeated rounds protect the measured bit when
every round uses fresh ancillas.  When ancillas are measured, reset and
reused, an excess error remains.  It comes from faults that persist across
rounds.  These faults are mostly not leakage out of the qubit states.  They
lie outside the local-stochastic noise model of the theorem unless their
unobserved duration is bounded.  Even then, the reduction to that model
costs a square root in the effective noise strength unless these faults are
independent of the other faults (Sec.~\ref{sec:ft-main}).
These runs test the mechanisms, not the architecture, which needs far larger
devices.

The main text gives the construction and the resource count, with proof
sketches at each step.  The Supplemental Material \cite{Supplemental} gives
complete proofs, cell coordinates, and the numerical and hardware data.  It
also defines every detector, that is, every combination of measurement
outcomes that is fixed when there are no faults.

\section{Logical operators in constant-thickness slabs}
\label{sec:slabs}
This section shows that every pure-$X$ and every pure-$Z$ logical class of
the layer code has a representative one lattice layer thick, at every height
or position. It then uses these representatives to bound the distance.

\subsection{The layer code as glued sheets}
A layer code is assembled from surface-code sheets
\cite{WilliamsonBaspinLayerCodes}.  Each qubit $q$ of the input CSS code
becomes a \emph{data sheet}, the plane $y=Y_q$.  Each input $Z$ check becomes
a $Z$-check sheet, a plane $x=\mathrm{const}$.  Each input $X$ check becomes
an $X$-check sheet, a plane $z=\mathrm{const}$.  Every sheet is an ordinary
surface code on a rectangle of the cubic lattice, so it carries string
operators.  A string of $X$ operators that runs from one side of a sheet to
the other commutes with all checks of that sheet.  A string that stops inside
the sheet leaves a violated check at its end, which we call a \emph{defect}.
A $Z$-check sheet meets the data sheets of the qubits in its check along
vertical lines, the \emph{junctions}.  Ordered along the check, these are its
first, middle, and last junctions.  The $X$-check sheets are attached in the
same way, with $X$ and $Z$ exchanged.

Each junction is a rule that says which strings may end on the line without
leaving a defect.  For the $X$ strings used below, only their presence
matters.  At a first or last junction, the $Z$-check sheet ends on the data
sheet, and a string may pass from one sheet to the other.  The check-sheet
string is then present exactly when the data string is.  At a middle
junction, three strings meet the line: the data string, which crosses it, and
the check-sheet strings on its two sides.  They leave no defect exactly when
an even number of the three is present.  We write $1$ for a present string.
We list the check-sheet strings first (left, then right) and the data string
last.  The two rules are
\begin{align}
 H_{\rm end}&=\begin{bmatrix}1&1\end{bmatrix}, &
 \ker H_{\rm end}&=\{00,11\},\nonumber\\
 H_{\rm mid}&=\begin{bmatrix}1&1&1\end{bmatrix}, &
 \ker H_{\rm mid}&=\{000,110,101,011\}.
 \label{eq:boundary}
\end{align}
Williamson and Baspin state these rules as sets of what they call condensed
anyons: the combinations of string endpoints that disappear at the line.
Equation~\eqref{eq:boundary} contains the same information, written for $X$
strings (Supplemental Sec.~\ref{SM-app:source-trace}).  The word $110$ is
the important one.  It lets a string on the check sheet pass a data sheet
without any string on that data sheet.  Suppose instead that a middle
junction allowed only $000$ and $111$.  Then every check-sheet string would
drag a string onto each data sheet it passes, and a general logical operator
could not be built.  The single-chart lattice of this kind, transcribed from the published cells, in fact encodes the wrong number of qubits on every input tested
(Supplemental Sec.~\ref{SM-sec:certificate}).

\subsection{An explicit lattice for the junctions}
We build every junction on the lattice (Supplemental
Sec.~\ref{SM-sec:explicit-realization}).  In each surface-code sheet the
qubits sit on edges, and the checks sit on faces and on stars (vertices).
Sheets own distinct qubits.  Each junction rule adds one qubit of one sheet
to one check of the other.  At a middle junction, the $Z$-check-sheet face
beside the line gains the data sheet's edge on the line.  That face then
contains three qubits that matter here.  The first is the check-sheet edge on
the line, where the string from one side ends.  The second is the next
check-sheet edge, where the string on the other side begins.  The third is
the added data edge.  The check of this face is therefore exactly the middle
rule of Eq.~\eqref{eq:boundary}.  The data stars on the line gain the check
sheet's edges on the same side.  This keeps them commuting with the modified
faces.  At a first or last junction, the check sheet ends on the data line
and shares its edges, which gives the two-bit rule.

One more repair is needed.  An $X$-check sheet and a $Z$-check sheet cross
along a line.  There, the junction additions of the two sheets make a few
stars and faces anticommute, once for each data qubit shared by the two input
checks.  A row of one-qubit additions along the crossing line removes these
conflicts; we call this row a \emph{wall}.  A wall exists exactly when the
shared number is even, which is the condition that the two input checks
commute.  The walls add to faces only qubits of the $X$-check sheet and to stars only qubits of the $Z$-check sheet, which the $X$ and the $Z$ slab operators below, respectively, do not contain, so the walls play
no further role.  Every check lies within unit distance of one lattice vertex
and has weight at most six, that is, acts on at most six qubits.
Supplemental Fig.~\ref{SM-fig:junction-geometry} draws one junction of each
kind and a wall.  The junctions have the condensed anyons of
Ref.~\cite{WilliamsonBaspinLayerCodes}, but the lattice need not coincide
with the drawings there.  All results below are proved for this explicit
lattice.

\subsection{Slab representatives}
The following theorem says that, on this lattice, the logical operators can
be chosen one layer thick at any height or in any transverse plane.  As in
the introduction, a slab is such a layer or plane, and a slab representative
is a logical operator supported on one.

\begin{theorem}[Uniform slab representatives]
\label{thm:slabs}
For every input CSS code with checks of weight at least two, the explicit
realization encodes exactly $K$ logical qubits.  Every pure-$X$ logical class has a representative supported
on the single layer of $z$-edges spanning $[z_0,z_0+1]$, for every height
$z_0$ of the block, and every pure-$Z$ class has a representative in the plane
$x=x_0$, for every $x_0$.  The heights and planes are chosen independently of
the logical classes.
\end{theorem}

\begin{figure*}[t]
\centering
\includegraphics[width=\textwidth]{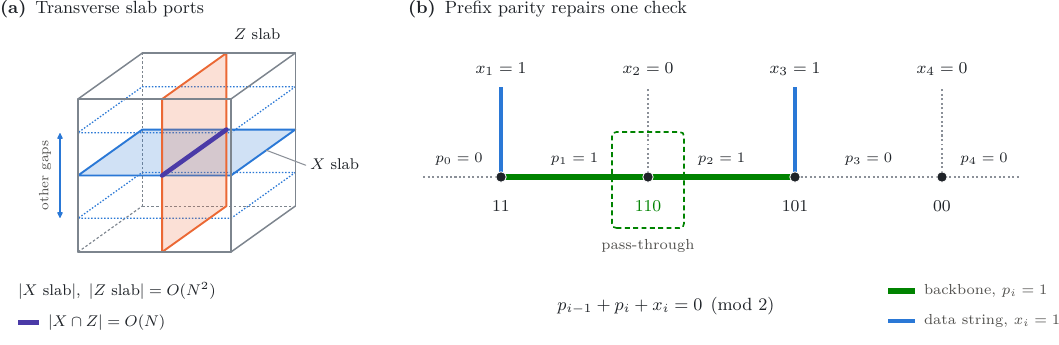}
\caption{Moving slabs, and the local rule that allows it. (a) Complete $X$
and $Z$ ports lie in transverse slabs one layer thick. Each slab contains
$O(N^2)$ qubits, and the intersection of the two contains $O(N)$ qubits.
Moving a slab to another height (or plane) gives another representative of
the same logical class. (b) The incidence word lists the values of the
logical on the qubits of one check, in order. For the even incidence word
$(1,0,1,0)$, the running parity is $(0,1,1,0,0)$. The highlighted middle
cell uses $110$: the backbone stays present although the data string is
absent. The end cells use the two-bit rule of Eq.~\eqref{eq:boundary}.}
\label{fig:slab-prefix}
\end{figure*}

We build the operator at one fixed height $z_0$, one input check at a time.
Choose a pure-$X$ logical $x\in\ker H_Z$ of the input code.  Put an $X$
string at height $z_0$ on the data sheet of every qubit with $x_q=1$.  Each
such string crosses the junction of every $Z$-check sheet attached to its
data sheet, and on its own would leave a defect there.  Along one $Z$-check
sheet, strings on the check sheet at the same height must therefore join the
selected junctions in pairs.  We call these check-sheet strings the
\emph{backbone}.  Pairing is possible because $x$ commutes with the input
check, so the check contains an even number of selected qubits.  Walk along
the check from its first qubit, and switch the backbone on or off at every
selected junction.  Let $x_1,\ldots,x_k$ be the ordered incidences, the
values of $x$ on the qubits of the check in order.  After the $i$th
junction, the backbone is present exactly when an odd number of selected
qubits lies behind it.  We call this running count the \emph{prefix parity}:
\begin{equation}
 p_0=0,\qquad p_i=\sum_{h=1}^{i}x_h,\qquad p_k=0,
 \label{eq:prefix}
\end{equation}
where $p_k=0$ is the commutation $\sum_ix_i=0$ over $\mathbb F_2$.  At every
middle junction $p_{i-1}+p_i+x_i=0$.  None or two of the three strings are
therefore present, as Eq.~\eqref{eq:boundary} requires.  At the ends,
$p_1=x_1$ and $p_{k-1}=x_k$.  No defect remains anywhere
(Fig.~\ref{fig:slab-prefix}).  Every piece lies in the same layer of
vertical edges.  The operator is therefore one lattice layer thick, whatever
the block size and whichever logical is chosen.  Building it at another
height gives another representative of the same class.  In the explicit
realization this verification is exact and local.  Every stabilizer meets
the operator in one of the forms $x_1+p_1$, $p_{i-1}+p_i+x_i$, $p_{k-1}+x_k$
of a single incidence, or not at all.

The pure-$Z$ operators are built in the same way in a vertical plane
$x=x_0$, with backbones on the $X$-check sheets.  An $X$ slab operator and a
$Z$ slab operator share only one data edge for each input qubit selected by
both.  They therefore anticommute exactly when the two input logicals do.
This gives $K$ independent logical qubits.  A count shows that there are no
others.  On its own, each data sheet would encode one qubit, and each check
sheet would remove one.  The junctions and walls add neither qubits nor
checks.  Every redundancy among the lattice checks comes from a redundancy
among the input checks.  In formulas, each data sheet contributes $+1$ and
each check sheet $-1$ to $n-\#X-\#Z$, the number of qubits minus the number
of $X$ and $Z$ checks.  Distinct relations among the lattice checks correspond to distinct relations among the input checks, so the lattice checks have no more independent relations than the input checks.  Hence the realization encodes at most $K$
qubits, and therefore exactly $K$.  The slab operators thus represent every pure-$X$ and every pure-$Z$ class.  Exact linear algebra on complete codes with up to
$10{,}936$ qubits reproduces each step, including the linear forms above.
Every incidence word and backbone assignment other than the prefix ones
violates a stabilizer.  The single-chart transcription of the same inputs encodes the wrong number of qubits (Supplemental
Sec.~\ref{SM-sec:certificate}).  The proofs are Supplemental
Proposition~\ref{SM-prop:explicit-k} and Theorem~\ref{SM-thm:slab-resolved}.

Williamson and Baspin already obtain the layer-code logical operators by
building them from logical operators of the input code, a step they call quasi-concatenation, and they prove $d=\Theta(N^2)$ for balanced good inputs \cite{WilliamsonBaspinLayerCodes}.  Three ingredients are new here.  The first is an explicit realization, with a complete check matrix (Supplemental Table~\ref{SM-tab:explicit-junctions}), in which this construction can be verified check by check and whose number of logical qubits is exactly $K$ (Supplemental Proposition~\ref{SM-prop:explicit-k}).  The second is a thickness of a
single layer, independent of the block size and of the chosen logical.  The
third is that this holds uniformly at every height, which supplies the
disjoint ports used below.

The same ports also give the distance.  The idea is simple: a logical
operator must be visible in every plane that contains a complete port of the
other type.  Let $O$ be a nontrivial $X$ logical.  It anticommutes with some
$Z$ logical.  That $Z$ logical has a slab representative in each of the
$L_x+1$ disjoint planes $x=x_0$, so $O$ must place qubits in every one of
these planes.  To count them, cut the $Z$ slab of one plane into pieces: a
vertical data column for each input qubit, and the backbone segments.  For
each piece, record whether $O$ meets it an odd number of times.  Read a data
piece as its input qubit.  Read a backbone piece as the qubits of its input
$X$ check that lie behind it; for the $t$th segment these are the first $t$
of them.  The records then spell out a nontrivial $X$ logical of the input
code.  It has at least $d_X^{\rm in}$ entries, the $X$ distance of the input
code.  The first $t$ qubits of a check may be exchanged for the remaining
ones, because the whole check is a stabilizer of the input code.  A backbone
piece therefore stands for at most $\eta_X=\max\{1,\lfloor w_X/2\rfloor\}$
qubits, where $w_X$ is the largest input $X$-check weight.  Each piece met an
odd number of times holds at least one qubit of $O$.  Each plane therefore
contains at least $\lceil d_X^{\rm in}/\eta_X\rceil$ qubits of $O$, and
\begin{equation}
 d_X\ge(L_x+1)\left\lceil\frac{d_X^{\rm in}}{\eta_X}\right\rceil,
 \label{eq:distance}
\end{equation}
dually for $Z$.  For balanced good inputs the realization therefore has
$n=\Theta(N^3)$, $K=\Theta(N)$, and $d=\Theta(N^2)$, the parameters of
Eq.~\eqref{eq:parameters} (Supplemental
Theorem~\ref{SM-thm:explicit-distance}).  For the $[[4,2,2]]$ and
$[[6,4,2]]$ inputs, the bound equals the exact distance in every computed
instance; for the Steane input at $s=2$ it is not tight ($d_X=20$ and $d_Z=19$, against the bounds $18$ and $16$).  The realization, and with it the distance, depends on the order in which the data sheets are laid out.  For inputs whose checks are heavy compared with their distance, a different order can more than double the distance: for the band code $[[6,2,2]]$ at $s=2$ it raises $(d_X,d_Z)$ from $(7,6)$ to $(16,14)$ for $13\%$ more qubits (Supplemental Sec.~\ref{SM-sec:explicit-realization}).

A slab can be placed at any height or in any transverse plane.  For balanced
inputs the block has $\Theta(N)$ heights and $\Theta(N)$ transverse
positions.  Within each orientation there are therefore
\begin{equation}
 r_X=\Theta(N),\qquad r_Z=\Theta(N)
 \label{eq:mobility}
\end{equation}
pairwise-disjoint slab regions.  Each region is a complete port for logical
operators of its type.  This repeated access will also give the structural
bounds in Sec.~\ref{sec:structure}.

\section{Local gauging and universal logical operations}
\label{sec:measurements}
This section shows how to measure slab logical operators with local operations
at full distance, and how these measurements give a universal set of logical
gates.

\subsection{Why a three-dimensional grid preserves distance}
Gauging measures a logical operator through many small checks whose product
is that operator \cite{WilliamsonYoderGauging}.  Let $\overline P=X(D)$ be the
chosen logical representative.  We attach each data qubit of $D$ to its own
vertex of a connected grid $G=(V,E)$ and call these vertices the
\emph{ports} $U$.  An ancilla qubit sits on every edge.  Each vertex receives a
new check, its \emph{vertex star}.  The vertex star is $X$ on the edges at that
vertex and on the attached data qubit, if there is one.  Every edge belongs to
two vertex stars.  The product of all vertex stars is therefore $\overline P$,
and the product of their measured outcomes is the logical outcome.  Each
measurement, however, involves only a few neighboring qubits.  The grid also
carries $Z$ checks around its unit squares.  Every original $Z$ check that
meets $D$ is extended along short grid paths that join its ports, so that it
commutes with the stars.  The procedure has three steps: prepare the edge
qubits in $|0\rangle$, measure the new checks, and finally read the edges in
$Z$.  This returns the data to the original code.  The required corrections
enter an updated Pauli frame, a classical record of corrections that is
applied later instead of immediately.  The same construction with $X/Z$
exchanged measures pure-$Z$ logicals.

The danger is that the added qubits create new, shorter logical operators.
Following Swaroop, Jochym-O'Connor and Yoder \cite{SwaroopAdapters}, we control this risk by the expansion of the grid relative to its ports:
\begin{equation}
 \beta(G,U)=\min_{S\subseteq V}
 \frac{|\delta S|}{\min\{|S\cap U|,|U\setminus S|\}},
 \label{eq:beta}
\end{equation}
where $\delta S$ is the set of edges leaving $S$; only positive denominators
are included.  We call $\delta S$ a \emph{cut}.  A cut separates the ports in $S$ from the
others, and $\beta$ is the smallest number of cut edges paid per separated port.  This is the relative expansion $\beta_t(G,U)$ of Ref.~\cite{SwaroopAdapters} with $t=|U|$; the bound below needs only $t=d_X$ (Supplemental Sec.~\ref{SM-sec:gauging}).  Cowtan \emph{et al.}\ generalize it to modular expansion for hypergraph ancillas \cite{CowtanHypergraphSurgery}.  We call the code with the grid attached the deformed code.  For a code
with CSS distances $d_X,d_Z$, the deformed distances satisfy
\begin{equation}
 \widetilde d_X\ge\min\{1,\beta(G,U)\}d_X,
 \qquad \widetilde d_Z\ge d_Z.
 \label{eq:gauge-distance}
\end{equation}
The argument is short.  An $X$ logical of the deformed code may put part of
its weight on the ancilla edges.  Those edges must form a cut $\delta S$,
because any other edge set anticommutes with some square $Z$ check.
Multiplying by the vertex stars in $S$ removes the cut.  It puts $X$ instead
on the data qubits attached in $S$, or, if we use the complement of $S$, on
those attached outside it.  Either way the result is a logical of the original
code, so it has weight at least $d_X$.  The exchange removes $|\delta S|$
edges.  On the better side it adds at most
$m=\min\{|S\cap U|,|U\setminus S|\}$ data qubits, and
$|\delta S|\ge\beta m$.  Hence the deformed logical weighs at least
$\min\{1,\beta\}$ times a logical of the original code.  If $\beta\ge1$, no
logical saves weight by moving into the ancilla.  The $Z$ logicals gain nothing from
the ancilla: the data part of a deformed $Z$ logical is already a $Z$ logical of
the original code, completed by grid paths between the ports it meets, so its
weight is at least $d_Z$.

The slab geometry makes $\beta$ a constant, and this is where three
dimensions matter.  A slab representative lies in one plane and has
$\Theta(N^2)$ qubits, hence $\Theta(N^2)$ ports.  Suppose the grid were only
that plane.  A straight line across it would then separate half of the ports
with $\Theta(N)$ edges, so $\beta=O(1/N)$.  Now let the grid be a box as thick
as it is wide.  A cut must then be a surface.  There are two cases.  Either
the cut separates roughly the same region in every layer of the box, and then
it cuts through all the layers.  Or the separated region changes from layer to
layer, and every change costs edges between layers.  In both cases the area
of the cut grows in proportion to the number of ports it separates
(Supplemental Lemma~\ref{SM-lem:thickening}; Ref.~\cite{SwaroopAdapters} raises relative expansion by thickening in the same way).  Suppose $U$ occupies at most $t$ parallel planes of the refined grid box, whose aspect ratio is at most $A$.  Then
\begin{equation}
 \beta(G,U)\ge\frac{1}{2At}.
 \label{eq:grid-bound}
\end{equation}
The refinement places distinct local port labels on distinct grid vertices; it multiplies the coarse number of port planes by at most a constant (Supplemental Theorem~\ref{SM-thm:local-gauging}, where the refined count is written $t_p$).  The
unit-square cycles, the bounded pairing paths and the bounded local density
keep three quantities constant: the check weight, the check diameter and the
number of checks on each qubit.  Thus one block, or two blocks at a fixed
bounded separation in cells, can be measured locally with $O(n)$ ancillas
while keeping distance at least $\beta_0d$ for a fixed $\beta_0>0$.
Section~\ref{sec:distance-floor} shows that $\beta_0=1$ is attainable.  The
proofs are in Supplemental Sec.~\ref{SM-sec:gauging}.

\subsection{Keeping the distance throughout the computation}
\label{sec:distance-floor}
\begin{figure*}[t]
\centering
\includegraphics[width=\textwidth]{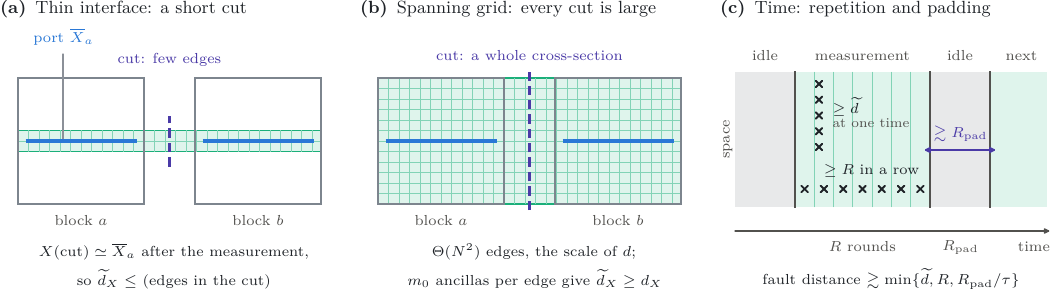}
\caption{Why the measurement keeps the fault distance.  The side view shows two
blocks (squares), their $X$ slab ports (blue) and the ancilla grid (green).
(a) The grid joins the blocks only through a thin bridge.  Once
$\overline X_a\overline X_b$ is measured, $X$ on a cut across the bridge
(dashed) is equivalent to $\overline X_a$.  A few faults then cause a logical
error.  (b) The grid fills both blocks.  Every cut between their ports is then
a whole cross-section with $\Theta(N^2)$ edges, the same scale as the code
distance.  With $m_0$ ancillas per edge, every cut is at least as heavy as the ports it separates, and the full static distance is kept.  (c) In time, an
undetected error inside a measurement takes one of two forms.  Either it is a
logical at one time step, with at least $\widetilde d$ faults, or it is one
wrong outcome in each of the $R$ repeated rounds.  Idle rounds between
operations force any fault pattern that links two operations to stretch
across these idle rounds.}
\label{fig:fault-distance}
\end{figure*}

A logical measurement can lower the fault distance, the smallest number of
faults that cause an undetected logical error, in three ways.  The added
qubits can carry a short logical operator.  A few wrong measurement outcomes
can flip the measured value of the logical measurement.  Finally, a few faults
can exploit the join between two consecutive operations.
Figure~\ref{fig:fault-distance} shows how the construction blocks each of
them.

The first danger is real when the blocks are joined by a thin connection between side-by-side ports; for ports that face each other the question is open (below).
Consider a joint measurement $\overline X_a\overline X_b$ of two blocks.
After this measurement, $\overline X_a\overline X_b$ is a stabilizer, so
$\overline X_a$ and $\overline X_b$ act in the same way on the code.  Take any
cut $\delta T$ with the ports of block $a$ on one side and those of
block $b$ on the other.  The product of the vertex stars in $T$ is
$\overline X_a$ times $X$ on the cut.  So $X(\delta T)$ alone is a logical
operator equivalent to $\overline X_a$ [Fig.~\ref{fig:fault-distance}(a)].  We call the resulting bound the cut obstruction:
\begin{equation}
 \widetilde d_X\le\min\{|\delta T|:\ T\cap U=U_a\}.
 \label{eq:cut-obstruction}
\end{equation}
For layer-code blocks of side $\Theta(N)$, the distance $d=\Theta(N^2)$ is
comparable to the area of a block face.  Consider two blocks side by side,
that is, adjoining in a direction parallel to their slab ports.  Consider a
measurement layer of bounded thickness $h$ that contains these ports.  It
meets the plane between the blocks in a strip of $O(hN)$ edges.  This strip
is a cut, so the layer would reduce the distance of the joint measurement to
$O(hN)$.  For such ports more is true.  Every nearest-neighbor grid that keeps
a fixed fraction of the distance contains order $N^3$ qubits (Supplemental
Corollary~\ref{SM-cor:coplanar-volume}).  The strip argument does not apply
when the ports of the two blocks face each other across the plane between
them.  A thin layer between facing ports crosses the whole face.  It keeps
the distance whenever the corresponding one-block measurement keeps half of
it (Supplemental Proposition~\ref{SM-prop:facing-ports}).  Whether that holds
for layer codes is open.  The architecture does not rely on a thin layer
between facing ports: all its joint measurements use a three-dimensional grid.  Joint
measurements cannot be avoided,
because they implement CNOT, phase teleportation and resource transfer.
Supplemental Table~\ref{SM-tab:interface-check} confirms the loss on explicit
codes: a single added sheet leaves distance at most $L$, where the undeformed
code has $L^2$.  On two explicit layer-code
blocks with $d_X=12$, one sheet keeps $10$ and two layers keep $12$
(Supplemental Sec.~\ref{SM-sec:gauging}).  A complete circuit-level simulation on explicit layer-code
blocks (Sec.~\ref{sec:numerics-main} and Fig.~\ref{fig:two-block}) finds the
same effect.  It appears in the fault distance of the measurement circuit,
found exactly at two block sizes and, with check measurements routed by
nearest-neighbor moves, for three input codes.  It also appears in the failure
rate at four sizes.  Small hardware runs show it as well
(Sec.~\ref{sec:hardware-main}).

Four ingredients keep the distance.  First, the grid fills the participating
blocks.  Every cut between their ports is then a surface with $\Omega(N^2)$
edges [Fig.~\ref{fig:fault-distance}(b)].  This is the constant relative
expansion of Eq.~\eqref{eq:grid-bound}, which the constant slab thickness
makes possible.  Second, each grid edge carries $m_0=\lceil2At\rceil$
parallel ancillas.  This multiplies every cut by $m_0$, so $\beta\ge1$, and
Eq.~\eqref{eq:gauge-distance} gives $\widetilde d_X\ge d_X$.  Each measurement thus keeps the full static distance at constant ancilla cost (Supplemental Corollary~\ref{SM-cor:edge-multiplicity}).  Each vertex star applies its CNOTs copy by copy: first one copy of every incident edge, then a second copy of every edge, and so on.  With this order the gain survives hook faults, the faults on a check ancilla that spread to several qubits.  Any undetected $X$-type logical error of the measurement then needs at least $d_X/6$ circuit faults, independently of $\beta$ (Supplemental Lemma~\ref{SM-lem:copy-order}).  Third, the measurement is repeated
in time [Fig.~\ref{fig:fault-distance}(c)].  A single wrong outcome of one
vertex star flips the measured value.  The new checks are therefore measured
for $R=\Theta(d)$ rounds.  A wrong outcome that is not repeated is caught by
comparing consecutive rounds.  To flip the result undetected, faults must
corrupt the same outcome in every one of the $R$ rounds.  Williamson and Yoder
proved the resulting fault-distance bound for gauging
\cite{WilliamsonYoderGauging}.  Our operations start and end in open idle
rounds rather than at perfect boundaries, so we give a short direct proof
(Supplemental Proposition~\ref{SM-prop:slice-bound}).  We split the faults by
type.  Consider first faults of the measured type ($X$).  At the end they
leave an error on the data and a set of flipped edge readouts.  Together these
form one operator of the deformed code.  This operator is a nontrivial logical
whenever the faults cause an error.  Every qubit of it carries at least one
fault, so there are at least $\widetilde d_X$ faults.  Faults of the other
type either leave a logical error on the data, again with at least $d_Z$
faults, or flip the measured value.  In the second case there are two
options.  Either every one of the $R$ rounds contains a wrong outcome, or some
round contains none.  Such a round shows that the errors accumulated so far
form a logical operator that anticommutes with the measured one, with at least
$d_Z$ faults.  Hence the measurement has fault distance at least
$\min\{\widetilde d_X,d_Z,R\}$.  Exact minimization on small instances shows
that this bound is attained.  Fourth, successive measurements on a block are
separated by $\Theta(d)$ idle rounds.  Faults that straddle two operations
therefore also cost $\Omega(d)$ (Sec.~\ref{sec:ft-main}).

Resource transfer is the one place where blocks of different distance meet.
Joining a small block to a large one cannot expose the large block.  The same
cut argument applies to everything except the small block's own logical
qubits.  It shows that every other logical operator keeps the distance of the
larger block (Supplemental Lemma~\ref{SM-lem:encoded-port-quotient}).  For
this reason each of the small courier blocks described below carries only one
traveling resource, and its errors are charged to distillation.  Supplemental
Table~\ref{SM-tab:distance-ledger} lists the resulting bound for every
operation.  Each logical qubit that is read later, other than a resource in
transit, is protected at every step by fault distance $\Omega(d)$.

\subsection{An exact distance condition and compressed grids}
\label{sec:compressed}
Equation~\eqref{eq:gauge-distance} is a sufficient condition.  Its proof
becomes exact once we record which data qubits a deformed logical uses.  Let
edge $e$ of $G$ carry $m_e\ge1$ parallel ancillas, joined by two-edge cycle
checks as in Sec.~\ref{sec:distance-floor}, and let $\overline P=X(U)$ on the
ports.  The following proposition states that the deformed distance is the
cheapest sum of a grid cut and a cost fixed by the code and the port set.

\begin{proposition}[Exact deformed distance]
\label{prop:exact-distance}
Every $X$-type operator that commutes with the cycle checks and the deformed
$Z$ checks has the form $X(D)\,X(\delta S)$, with $S\subseteq V$, $\delta S$
containing every parallel copy of each cut edge, and $D$ a set of data qubits
such that $D\oplus(S\cap U)$ is an $X$ logical of the original code.  It is a
nontrivial logical of the deformed code exactly when $D\oplus(S\cap U)$ is
nontrivial modulo $\overline P$.  Hence
\begin{equation}
 \widetilde d_X=\min_{T\subseteq U}\bigl[\mathrm{cut}_G(T)+c(T)\bigr],
 \label{eq:exact-distance}
\end{equation}
where $\mathrm{cut}_G(T)=\min\{\sum_{e\in\delta S}m_e:\ S\cap U=T\}$ depends
only on the grid, and $c(T)$, the smallest $|D|$ such that $D\oplus T$ is an
$X$ logical of the original code that is nontrivial modulo $\overline P$,
depends only on the code and the port set.
\end{proposition}

The proof has three steps.  The edge part of such an operator commutes with
every cycle check, so it lies in the cut space of the grid: it is the set of edges leaving some vertex set $S$.  A deformed $Z$
check crosses $\delta S$ once for every pairing path with exactly one end in
$S$; this turns commutation into the stated condition on $D\oplus(S\cap U)$.
Multiplying by the vertex stars in $S$ removes the cut (Supplemental
Proposition~\ref{SM-prop:cg-exact}).  The sets $D\oplus T$ and
$D\oplus(U\setminus T)$ differ by $\overline P$, and both are nontrivial.
Hence $c(T)\ge d_X-\min\{|T|,|U\setminus T|\}$, so $\beta\ge1$ implies
$\widetilde d_X\ge d_X$.  Equation~\eqref{eq:gauge-distance} is thus the
special case that charges every separated port.  The exact condition,
$\mathrm{cut}_G(T)\ge d_X-c(T)$ for every $T$, is weaker in two ways.  No cut
ever needs more than $d_X$ edges.  Port sets far from a logical
representative, for which $c(T)\ge d_X$, impose nothing.  A third refinement
charges a set of separated ports only what it weighs after multiplication by
checks (Supplemental Corollary~\ref{SM-cor:cg-reduced}).  Flat ports are
therefore a sufficient condition for the distance bound, not a necessary one.
The planar grid of
the two-block simulation of Sec.~\ref{sec:numerics-main} shows the gap.  Its
cut between the blocks has $5$ edges against $12$ ports per block.  This cut is the cheapest per separated port, so $\beta=5/12$, and
Eq.~\eqref{eq:gauge-distance} guarantees only $\widetilde d_X\ge3$, whereas the
exact distance is $5$.

Equation~\eqref{eq:exact-distance} also turns grid design into a finite
optimization.  Suppose a candidate grid has a light deformed logical
$X(D)X(\delta S)$.  It gives the linear constraint
$\sum_{e\in\delta S'}m_e\ge d_X-|D|$ for every vertex set $S'$ of a fixed
candidate superset with $S'\cap U=S\cap U$, where $m_e=0$ for omitted edges.
Every connected subgraph that keeps the distance must satisfy it, because
$X(D)X(\delta S')$ is a nontrivial deformed logical on each such subgraph
(Supplemental Lemma~\ref{SM-lem:cg-design}).  A connected grid
with $|E_m|$ ancilla edges, counting copies, uses $2|E_m|+1$ qubits (edge,
star, and cycle ancillas).  We alternate an integer program over the edge
multiplicities with an exact search for light logicals.  This yields grids
that are optimal within the superset; we call them compressed grids.
Section~\ref{sec:numerics-main} reports the result for explicit blocks: a grid
of \cgSafeQ{} qubits in place of \cgPaperGridQ{}, with the same circuit fault
distance.  Compressed grids are a finite-size improvement.  The architecture
theorem uses the thick grid of Eq.~\eqref{eq:grid-bound}, which satisfies the
exact condition at every size.  For a joint measurement of side-by-side
balanced blocks, compressed grids cannot use $o(N^3)$ qubits (Supplemental
Corollary~\ref{SM-cor:coplanar-volume}).  For a single logical operator inside
one block the question is open (Supplemental Sec.~\ref{SM-sec:compressed}).

\subsection{Gates and encoded resources}
Pure-$X/Z$ measurements suffice for the logical gate set.  A CNOT uses an
ancilla $a$ in $|+\rangle$ and the measurements
\begin{equation}
 Z_cZ_a\;(u),\qquad X_aX_t\;(v),\qquad Z_a\;(w),
 \label{eq:cnot}
\end{equation}
followed by the Pauli-frame update $Z_c^vX_t^{u\oplus w}$.  Outcome bit zero
denotes eigenvalue $+1$.

For phase teleportation, we prepare $a$ in $R_\theta|+\rangle$, where
$R_\theta=\operatorname{diag}(1,e^{i\theta})$, measure $Z_dZ_a$ with bit $m$
and $X_d$ with bit $n$, and keep $a$.  The correction
\begin{equation}
 C_{mn}=R_{2\theta}^{m}Z_a^nX_a^m
 \label{eq:phase}
\end{equation}
produces $R_\theta|\psi\rangle$.  For $\theta=\pi/2$ this consumes
$|Y\rangle=S|+\rangle$.  For $\theta=\pi/4$ it consumes $|A\rangle=T|+\rangle$,
with a possible $S$ correction that uses one additional $|Y\rangle$.
Exchanging $X$ and $Z$ gives $S_X=HSH$, and $SS_XS=e^{i\pi/4}H$.  On the data
path we apply the same rotations in the form that keeps the data wire:
measure $Z_dZ_a$, then $X_a$, and apply $R_{2\theta}^mZ_d^n$.  A data logical
therefore never leaves its block.  With the one- and two-block measurements
above, these identities generate Clifford+$T$, a universal gate set.  Complete branch maps (the correction for every combination of outcomes) and resource counts are in
Supplemental Sec.~\ref{SM-sec:gates}.

Before each terminal courier delivery the factory measures logical $X$ on
the free destination slot and tracks the resulting $Z$ sign. This prepares
$|+\rangle$ even when the preceding consumption read the slot in $Z$. It
costs one padded factory primitive per delivery.

A physical resource enters at a designated bare port, a place where an unencoded qubit is coupled to an encoded block.  A joint $ZZ$
measurement and an $X$ readout teleport the raw qubit into an encoded block.
Its error class of weight one is intended: it is the degree of freedom that carries the resource.  Up to multiplication by that class, every other logical class of the block keeps distance $\Omega(d)$.  Later transfers use only encoded blocks, whose
distances grow by fixed factors.  We call this sequence an encoded courier,
and its blocks courier blocks.  Each courier block is reserved for one
traveling resource; its other logical qubits are prepared in fixed states and
never read.

The resource supply uses fixed Steane $7\!\to\!1$ and punctured Reed--Muller
$15\!\to\!1$ factories, built from the same logical operations
\cite{BravyiKitaev,Reichardt,LitinskiMSD}.  We model resource errors as
local-stochastic defective slots.  In this model, the probability that a given
set of slots is defective falls exponentially with the size of the set, so
large groups of defects are rare; correlations are allowed.  A defective
candidate may be in any state, entangled with other candidates or with the
environment.  Phase teleportation with any such resource applies, relative to
the ideal rotation, an operator in $\operatorname{span}\{I,Z\}$ on the
coordinate it feeds.  A recovery fixed in advance therefore returns exactly
the ideal output whenever at most one coordinate of a run is defective.  Each
run thus always produces an output, and the outputs again form a defective
family with
\begin{equation}
 q_{r+1}\le C_{\rm dist}q_r^2.
 \label{eq:distill}
\end{equation}
The constant counts pairs among the fifteen principal and fifteen correction
slots of a run, $C_{\rm dist}=\binom{30}{2}=435$.  Disjoint runs use disjoint
candidate sets.  Their errors need not be independent, and we do not assume that the errors have been randomized into Pauli errors (twirled) or that they are diagonal in the Pauli basis.  The circuit analysis includes the raw boundary, the
encoded transfers and the factories; none of them is supplied as an ideal
external resource.

\section{Fault tolerance and resource scaling}
\label{sec:ft-main}
This section shows how the logical measurements combine into a complete
fault-tolerant computation and counts its cost in qubits and time.

\subsection{From local distance to a complete circuit}
We use local-stochastic Pauli circuit noise.  In this model, any specified set
$F_0$ of fault mechanisms at distinct locations occurs with probability at
most $p^{|F_0|}$, so large groups of faults are rare.  Supplemental
Theorem~\ref{SM-thm:A24q} allows arbitrary correlated quantum faults on such
sets.  Supplemental Sec.~\ref{SM-sec:general-noise} reduces three other kinds of noise to this model: Markovian noise in Pauli-dressed form (random Pauli gates inserted around each operation), leakage out of the qubit states, and faults of bounded duration.  For the last two the reduction costs a square root in the effective strength, unless the extra faults are independent of the background faults (Supplemental Lemma~\ref{SM-lem:bounded-spread}).  A round of check
measurements has constant depth.  It uses only nearest-neighbor gates on a
finite ancilla schedule.  Each circuit fault acts like at most $c_1=O(1)$
elementary faults of the simpler phenomenological model.  In that model, a
fault is either a data error or a wrong measurement outcome.  We count faults
in that model and divide by $c_1$ at the end.

The argument that the whole computation keeps fault distance $\Omega(d)$ has
a simple structure.  An undetected logical error needs a fault pattern that
no detector notices.  A detector is a combination of measurement outcomes
that is fixed when there are no faults.  Here the detectors are the
comparisons of consecutive outcomes and the entry, exit, preparation and
readout checks.  We split such a pattern into connected pieces.  Two faults
are connected when they can trigger a common detector.  At least one piece
causes the error.  By Sec.~\ref{sec:distance-floor}, a piece that lies inside
one operation and the idle rounds around it needs at least $\min\{d,R\}$
faults.  Successive operations on a block are separated by $R_{\rm pad}$ idle
rounds, which we call padding.  Two connected faults are at most $\tau=O(1)$
rounds apart.  A piece that reaches from one operation to the next must
stretch across the padding, so it needs about $R_{\rm pad}/\tau$ faults.  The
exact statement uses two quantities defined below: the fault distance
$\delta_g^{\rm rel}$ of measurement window $g$, and the fault distance
$\delta_{\rm mem}^{\rm rel}$ of idle memory.  The composed phenomenological
distance satisfies
\begin{equation}
 f_{\rm ph}\ge\min\left\{
 \min_g\delta_g^{\rm rel},\delta_{\rm mem}^{\rm rel},
 1+\left\lfloor\frac{R_{\rm pad}-\tau}{\tau}\right\rfloor
 \right\},
 \label{eq:composition}
\end{equation}
with $\delta_g^{\rm rel}\ge\min\{\beta_0d,R_g\}$ for a window of $R_g$ rounds
and $\delta_{\rm mem}^{\rm rel}\ge d$.  Choosing $R_g$ and $R_{\rm pad}$ of
order $d$ makes every term $\Omega(d)$.  The bounded spread $c_1$ converts
this into a bound on the circuit fault distance.

The technical work is to make ``inside one operation'' precise.  We cannot
assume that each operation starts from a perfect state, because earlier
faults leave traces.  We cut the schedule in time at idle rounds and carry
three pieces of data across each cut.  The first two are the syndrome $s$,
the check values left by earlier errors, and the logical Pauli correction
$\lambda$ accumulated so far.  Together they describe the quantum state.  The
third is the record $\rho$ of the outcomes of the last measurement round,
which the next detectors compare against.  The record must be carried
separately, because a wrong outcome in the last round before a cut changes
$\rho$ but not the state.  With these three variables, adjacent operations
compose exactly.  A direct simulation of an
idle$\,\to\,$gauging$\,\to\,$idle$\,\to\,$gauging$\,\to\,$idle schedule on
explicit layer-code blocks agrees with the composed map on every single
phenomenological fault mechanism.  Gluing without $\rho$ fails.  Each piece
of a fault pattern is then judged by its effect \emph{relative} to the same
schedule without it.  Subtracting the fault-free evolution of the same
incoming data removes every dependence on earlier errors.  This includes a
less obvious dependence.  When the logical representatives at two cuts differ
by stabilizers, the propagated Pauli frame acquires a term
$Cs_{\rm in}$ linear in the incoming syndrome.  Consider a piece that lies
between two cuts placed in idle padding, with one round free of it before the
right cut.  It leaves no syndrome and no records at either cut.  Its relative
effect is then its true effect, and the window bounds above apply to it
(Supplemental Lemma~\ref{SM-lem:contained-cut}).

Resource errors need one more step.  Resource states reach the factory
through the courier blocks of Sec.~\ref{sec:measurements}, which have smaller
distance.  Every fault location in a resource's lifetime is assigned to
exactly one stage.  Such a location may lie in a transfer, in the memory of a
courier block, or at the final transfer into the resource's factory slot.
Courier blocks are scheduled just in time, so that each lives only $O(d_j)$
rounds.  An error that a resource already carries is passed along with the
other incoming data.  Consider a new error first created at encoded courier
stage $j$, including its courier memory.  When that stage's measurement and
padding times are $\Theta(d_j)$, the error needs a connected fault pattern of
size $\Omega(d_j)$.  An error created at the final transfer needs
$\Omega(d_J)$ faults, where $d_J$ is the last courier distance.  The raw
injection stage is charged separately, with a constant.  Distinct resources
are kept far apart in spacetime, so one short connected pattern cannot
corrupt two of them.  The reason is again the padding.  A chain of connected
faults can leave the courier blocks of one resource only through its transfer
into the factory block.  From there it must stay on that block for the $R_{\rm pad}$ idle rounds that separate the transfer from every other operation on it,
whatever cells it visits afterwards (Supplemental
Lemma~\ref{SM-lem:resource-separation}).  The idle rounds of the factory block
around a transfer belong to no resource.  A connected pattern confined to them
that changes the delivered resource is a logical error of the full-distance
factory block.  It has at least $d$ faults and is counted with the protected
faults, so each fault is charged exactly once (Supplemental
Lemma~\ref{SM-lem:witness-classification}).  Consider a gate-level circuit in
which two resources travel from raw injection through two courier stages into
one two-slot factory block, followed by a factory operation and readout.  This
circuit reproduces each stage distance exactly.  Its committed decoder,
defined below, agrees with a global decoder (Supplemental
Sec.~\ref{SM-sec:integrated-chain}).  A complete factory schedule built by
these rules, with cell reuse and adaptive branches, satisfies the rules and
the resulting separation explicitly.  Summing over the stages gives a
raw-to-encoded resource error parameter $q_0=O(\sqrt p)$, uniformly in $f$,
once the last courier distance $d_J$ grows like $\log f/\log(1/p)$
(Supplemental Eq.~(A22)); with a fixed $d_J$ the final-transfer term would grow
with $f$.  Equation~\eqref{eq:distill} then suppresses the resource
error quadratically.

Every detector has bounded support.  The graph that connects faults through
common detectors has bounded degree, uniformly over the finitely many
branches at adaptive steps.  The decoder is committed: at fixed times, called commitments, it fixes the
values that later steps depend on and never revises them.  At every commitment, the decoder chooses a minimum-cardinality fault set,
one with the fewest faults, consistent with the whole detector history
through a buffer of order $f$ rounds beyond the commitment time.  It freezes
only the values it commits, not the fault set.  The idle padding of every
block is at least this buffer, so an adaptive operation never starts before
the value that selects it is committed.  A wrong decision about a protected
outcome requires a large connected set of fault locations, a fixed fraction
of which are actual faults.  Counting such connected sets in a bounded-degree
graph yields a positive threshold.  No efficient algorithm is known for this
decoder; a polynomial-time replacement is given after
Theorem~\ref{thm:architecture}.  Classical processing is treated as
instantaneous, as in the standard threshold theorems.  Supplemental
Sec.~\ref{SM-sec:ft} gives the local detector, relative-distance, resource
and cluster arguments in full.

\subsection{Architecture theorem}
The input family is a balanced good CSS LDPC family with boundedly dense
available sizes.  This means that every sufficiently large target length has
an available member within a fixed multiplicative factor.  Fixed-degree quantum Tanner codes \cite{LeverrierZemorTanner}, built on the left-right Cayley complexes of Ref.~\cite{DinurLTC}, provide such families, as do the codes of Panteleev and Kalachev \cite{PanteleevKalachevGood}.  Their existence proofs choose the small component codes at random.  The input used here is therefore existential; we do not know an explicit family with the required robustness (Supplemental Sec.~\ref{SM-sec:decoder-noise}).  Let $A\subset\mathbb Z^3$ be the finite
allocated logical region, $W=|A|$, and $T$ the logical circuit depth.  The
count $W$ includes allocated working sites.  The bound below includes
physical gate ancillas and live factory resources.

To state the geometric overhead, we partition the logical lattice into coarse
boxes of side $b(f)=\Theta(f^{1/6})$.  We define $B_f(A)$, the number of
partly filled boxes, as the number of boxes that meet $A$ but are not
completely filled.  It counts partial occupancy at the scale at which blocks
are packed, including boundaries, holes and fragmentation.

The theorem below states that, below a constant physical error rate, a finite
local logical circuit can be simulated with target failure $\varepsilon$.  The
overhead is set by a fault distance $f$ that grows logarithmically in
$WT/\varepsilon$.  A bounded-aspect box is a box whose side lengths are within
a constant factor of each other.

\begin{theorem}[Universal fault-tolerant architecture]
\label{thm:architecture}
Use the explicit layer-code realization of Theorem~\ref{thm:slabs}, a balanced good input family with boundedly dense sizes (whose existence, not an explicit construction, is used), and the local
measurement, resource, and extraction schedules described above.  Assume
local-stochastic Pauli circuit noise of strength $p$ (arbitrary quantum faults
on such sets are covered by Supplemental Theorem~\ref{SM-thm:A24q}), with
classical processing treated as instantaneous.  Faults of bounded duration and leakage are covered with a larger effective strength, in general the square root of the physical one (Supplemental Corollaries~\ref{SM-cor:persistent} and~\ref{SM-cor:leakage}); faults of unbounded duration are not covered.  There are constants
$p_{\rm th},c,f_{\min}>0$ such that for $0<p<p_{\rm th}$ and target failure
$0<\varepsilon<1/2$, any finite nearest-neighbor three-dimensional logical
circuit can be simulated, with its classical outputs reproduced within total
variation distance $\varepsilon$, with
\begin{equation}
 f=\max\left\{f_{\min},
 \left\lceil\frac{c\log(WT/\varepsilon)}{\log(p_{\rm th}/p)}\right\rceil
 \right\},
 \label{eq:f}
\end{equation}
using
\begin{align}
 Q_{\rm phys}&=O\!\left(Wf+(B_f(A)+1)f^{3/2}\right),
 \label{eq:space}\\
 D_{\rm phys}&=O(Tf^{3/2}\Psi),\qquad \Psi=O(f^{\log_215}).
 \label{eq:depth}
\end{align}
Persistent data remain in layer-code blocks, and physical operations use
nearest-neighbor connectivity. For a connected bounded-aspect logical box,
\begin{equation}
 Q_{\rm phys}=O(Wf+f^{3/2}).
 \label{eq:box-space}
\end{equation}
\end{theorem}

\paragraph*{Constants.}  The theorem is an existence statement.  With the 15-to-1 constant $C_{\rm dist}=435$ of Eq.~\eqref{eq:distill}, Supplemental Eq.~(A23) gives $p_{\rm th}\le(1740\,C_{\rm inj})^{-1}\approx5.7\times10^{-4}/C_{\rm inj}$.  We do not evaluate the injection constant $C_{\rm inj}$ or the constants $c$ and $c_1$.  The single-fault audit of the extraction words bounds the spread $c_1$ by $10$ outside gauging rounds, and Supplemental Lemma~\ref{SM-lem:copy-order} bounds the $X$-type faults of gauging rounds directly (Supplemental Sec.~\ref{SM-sec:catalog}).  The concrete estimate below treats $p=10^{-3}$ separately.

\paragraph*{Efficient decoding.}
The committed decoder of Theorem~\ref{thm:architecture} solves a
minimum-cardinality problem, for which no efficient algorithm is known.  A
hierarchical cluster decoder in the style of Bravyi and
Haah~\cite{BravyiHaahRG} links the detection events at geometrically growing
scales $Q^m$, $Q=10$.  For every isolated group of events, it solves a linear
system over $\mathbb F_2$ inside a ball of radius $O(Q^m)$ around the group.
It runs in time polynomial in $W$, $T$ and $f$.  It gives the statement of
Theorem~\ref{thm:architecture} with Eq.~\eqref{eq:f} replaced by
\begin{equation}
 f=\max\left\{f_{\min},
 \left\lceil\left(\frac{c\log(WT/\varepsilon)}{\log(p_{\rm th}/p)}\right)^{\vartheta}\right\rceil
 \right\},
 \label{eq:f-poly}
\end{equation}
with $\vartheta=2\log_2Q<6.65$, and with Eqs.~\eqref{eq:space}
and~\eqref{eq:depth} unchanged in terms of $f$ (Supplemental
Theorem~\ref{SM-thm:poly-decoding}).  The overhead stays polylogarithmic in
$WT/\varepsilon$, that is, it grows like a power of its logarithm, but the
power is larger.  The exponent comes from the failure tail
$\exp(-\Omega(f^{1/\vartheta}))$ of the cluster analysis.  Minimum-cardinality
decoding has the tail $(p/p_\star)^{\Omega(f)}$ instead.  The factor $2$ in the exponent reflects the geometry of the blocks.  Excluding failures by the volume of a cluster alone would give $\vartheta=4\log_2Q$, because a ball of radius $r$ in spacetime holds $O(r^4)$ possible faults (Supplemental Sec.~\ref{SM-sec:poly-decoding}).  By Theorem~\ref{thm:slabs} and a commutation argument (Supplemental Lemma~\ref{SM-lem:geo-block}), every nontrivial logical operator of a block acts on a qubit in every plane $x=x_0$ or on a $z$-edge in every layer $[z_0,z_0+1]$.  It therefore spans the block, whose linear size is
$\Theta(\sqrt d)$ (Supplemental Sec.~\ref{SM-sec:geometric-distance}).  The
gap also appears numerically.  On four test circuits, the cluster decoder with
unweighted linear-algebra solutions fails
\DgHcdRatioMin--\DgHcdRatioMax{} times as often as exact minimum-cardinality
decoding.  Ordering each local solve by belief-propagation reliabilities (estimates of how likely each fault is),
which the theorem permits, changes this to \DgHbpRatioMin--\DgHbpRatioMax{}
times (Supplemental Sec.~\ref{SM-sec:decoder-comparison}).  Whether an
efficient decoder attains the minimum-cardinality tail on these circuits is
open.

The scaling follows directly from the code parameters.  We choose
$d=\Theta(f)$ and measurement, padding and commitment buffers of order $f$.
Equation~\eqref{eq:parameters} then gives
\begin{equation}
 N=\Theta(\sqrt f),\qquad K=\Theta(\sqrt f),\qquad n=\Theta(f^{3/2}).
 \label{eq:chosen-size}
\end{equation}
One cell holds a full coarse logical box.  Counting full and partial boxes shows that
the computation requires $O(W/K+B_f(A)+1)$ data and factory cells.
Multiplying by $n$ proves Eq.~\eqref{eq:space}.  Neighboring logical sites map
to the same cell or to adjacent cells, and a bounded coloring schedules the
gates between cells.

\begin{figure*}[t]
\centering
\includegraphics[width=\textwidth]{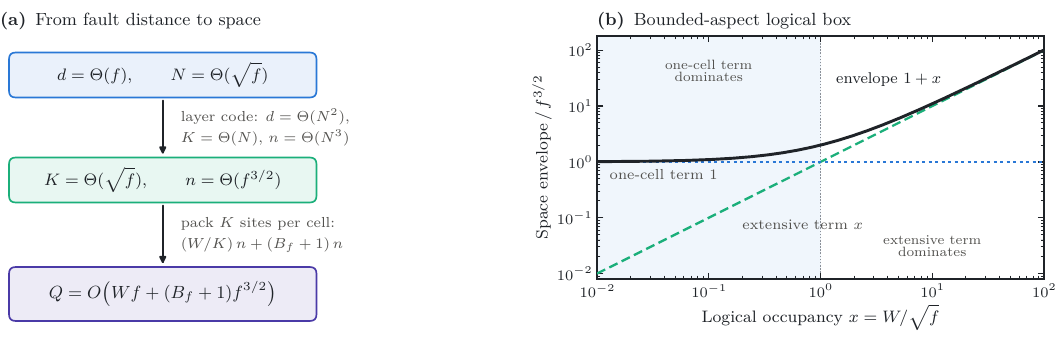}
\caption{Origin and crossover of the resource bound. (a) The target fault
distance $f$ fixes the cell parameters. Each cell holds $K=\Theta(\sqrt f)$
logical sites. This gives a term $Wf$ proportional to the number of sites,
plus the cost of partially occupied cells. (b) For bounded-aspect boxes, the
normalized scaling envelope is proportional to $1+x$, where $x=W/\sqrt f$.
The one-cell term dominates for $x\ll1$, and the term $Wf$ dominates for
$x\gg1$. Constants are suppressed, so the curve illustrates the asymptotic
bound, not a qubit count.}
\label{fig:resources}
\end{figure*}

For a bounded-aspect logical box, $B_f(A)=O((W/\sqrt f)^{2/3}+1)$, so
Eq.~\eqref{eq:box-space} absorbs the partial-cell term.
Figure~\ref{fig:resources} shows the crossover at $W\sim\sqrt f$.  Thin or
fragmented regions keep the general correction.

For time, a distilled resource takes $O(f\Psi)$ rounds.  Here $\ell$
distillation levels give $\Psi=O(15^\ell)$, with $2^\ell=O(f)$.  One logical
layer requires $O(K)$ resources per data block.  Producing them one after
another gives $O(Kf\Psi)=O(f^{3/2}\Psi)$ rounds per layer, that is
$O(f^{3/2+\log_215})\subseteq O(f^{5.41})$.  We choose this serial schedule to
keep the space bound; parallel factories would trade space for depth.  A
depth-first factory schedule stores $O(\ell)$ candidates at once, which fits
within the reserved logical capacity.  The complete count of locations is
polynomial in $f$ times $WT\Psi$.  For the choice in Eq.~\eqref{eq:f}, the
exponential cluster bound and the union bound over final resources are each at
most $\varepsilon/2$.  Supplemental Theorem~\ref{SM-thm:A24} gives the detailed
theorem and the ledger of constants.

The depth deserves as much attention as the space.  Per logical layer, the
minimal-space schedule takes $O(Kf\Psi)=O(f^{3/2+\log_215})$ rounds, compared
with $O(f)$ for lattice surgery.  With $P$ factories per cell, $1\le P\le K$, the space becomes $O(P(Wf+f^{3/2}))$ and the depth $O(TKf\Psi/P)$.  The product of qubits
and time is unchanged: the serial schedule minimizes space, not space--time
volume.  A concrete estimate makes the scales explicit (Supplemental
Sec.~\ref{SM-sec:resource-estimate}).  It uses stated constants, explicit
integer allocations, and distances chosen from the complete runtime of each
schedule.  We take $W=100$ sites, $T=10^6$ layers, $\varepsilon=10^{-2}$,
$p=10^{-3}$, and injected resource error $10^{-2}$.  For these values, the
always-output distillation covered by the theorem, which never discards a
candidate, does not converge.
Equation~\eqref{eq:distill} requires an injected error below
$1/C_{\rm dist}\approx2.3\times10^{-3}$.  Even the ideal factory requires
about $5\times10^{-3}$; its error map starts at $105q_c^2$, where the
per-coordinate error $q_c$ includes the $S$ corrections.  With optimistic
postselected distillation, which discards candidates that fail their checks
and which the theorem does not cover, the serial
layer-code schedule needs about $10^9$ qubits for $80$ days.  A serial
surface-code layout needs $4\times10^5$ qubits for three days, and a throughput-limited one needs $2\times10^8$ qubits for $23$\,s.  In qubit-time the layer-code schedules exceed the surface-code ones by $4.8$ to $6.3$ orders of magnitude (Supplemental Table~\ref{SM-tab:resource-assumptions}).  At these
distances a layer-code block holds one to three logical qubits.  With the same
accounting on both sides, it stores a logical qubit more cheaply than a
surface-code patch only for $d\gtrsim1100$ (between about $600$ and $2300$
across the distance scenarios).  The estimate counts the gauging grid as half
of every block.  Suppose instead that we use the compressed grid of
Sec.~\ref{sec:compressed}, a sparser grid with the same fault distance, at the
ratio of grid to block qubits measured for $s=2$ blocks.  The serial peak then
falls to about $\cgResSafePeak$ qubits, and the storage crossover to
$d\approx\cgResSafeCross$.  Removing the grid entirely would give
$\cgResFloorPeak$ (Supplemental Sec.~\ref{SM-sec:compressed}).  The
measurement layer is therefore not where the cost lies.  The asymptotic advantage stays
far from the practical regime until the constants of the factories, and the distillation protocol, improve.  Constant-overhead distillation \cite{WillsConstantOverheadMSD} would remove the factor $\Psi$ in principle, and magic-state cultivation \cite{GidneyCultivation} lowers the practical cost of $|T\rangle$ states; neither has been adapted to layer-code blocks.

The same architecture argument applies to any three-dimensional CSS family
with four properties: the parameter scaling in Eq.~\eqref{eq:parameters},
bounded local density and aspect ratio, boundedly dense sizes, and pure-$X$
and pure-$Z$ logical operators supported on slabs, uniformly.  The explicit
realization supplies all of these.  These are substantive geometric
assumptions.  Supplemental Corollary~\ref{SM-cor:slab-transfer} states the
transfer precisely.

\section{Port packing and shallow logical gates}
\label{sec:structure}
This section gives two structural consequences of the slabs. They do not
depend on the fault-tolerance proof. The first is a limit on how many
separate ports fit in one block. The second restricts the logical gates that
shallow unitary circuits can perform.

Every pure-$X$ logical operator can be moved to a slab at any height, and
every pure-$Z$ one to any transverse plane. This slab mobility also limits how logical information can be reached in space. For a region $A$, let
$g_X(A)$ be the dimension of the pure-$X$ logical space supported in $A$.
Define $g_Z(B)$ in the same way for pure-$Z$ logical operators. Pair each
pure-$X$ logical operator in the first region with each pure-$Z$ logical
operator in the second, according to whether they commute or anticommute.
The rank $r(A,B)$ of this commutation pairing obeys
\begin{equation}
 \max\{0,g_X(A)+g_Z(B)-K\}\le r(A,B)\le |A\cap B|.
 \label{eq:overlap}
\end{equation}
The upper bound holds because all commutation between the two regions passes
through their intersection. The lower bound holds because the full logical
$X/Z$ pairing is nondegenerate.

A complete $X$ port is a region that supports a representative of every
pure-$X$ logical class; complete $Z$ ports are defined in the same way. Let $A_1,\ldots,A_{r_X}$ be disjoint complete $X$ ports and
$B_1,\ldots,B_{r_Z}$ disjoint complete $Z$ ports. Summing
Eq.~\eqref{eq:overlap} over all pairs gives the crossbar bound, a limit on
how many separate ports fit in one block:
\begin{equation}
 r_Xr_ZK\le n.
 \label{eq:crossbar}
\end{equation}
The bound holds because every intersection of an $X$ port with a $Z$ port
carries rank $K$, and these intersections are pairwise disjoint. Layer-code slabs built from balanced good inputs have $r_X,r_Z=\Theta(N)$, $K=\Theta(N)$, and $n=\Theta(N^3)$. They therefore
saturate the bound up to constants. Each transverse intersection has size
$\Theta(K)$, and each complete slab has size $\Theta(d)$. The cubic physical
size is thus optimal among CSS families that must provide $\Theta(K)$
disjoint complete ports for both $X$ and $Z$. This bound concerns
simultaneous access in space. It is distinct from a lower bound on storage.

A second constraint applies to unitary processing. For any logical Pauli,
pair the $i$th $X$-slab representative with the $i$th $Z$-slab
representative. Each qubit belongs to at most two of the resulting
representatives. The disjointness measures how many representatives of each logical can be
found relative to the largest number that share a single qubit; here it is
therefore $\Delta=\Omega(N)$. The bounds on logical weight
sharpen this to
\begin{equation}
 \Delta=\Theta(N),\qquad
 d_\downarrow=\Theta(N^2),\qquad d_\uparrow=\Theta(N^2),
 \label{eq:disjoint}
\end{equation}
where $d_\downarrow$ and $d_\uparrow$ are the smallest and largest minimum
weights among nontrivial logical Pauli classes.

Consider a unitary
circuit of fixed depth whose gates each act on a bounded number of qubits and
which maps the code space to itself. The Jochym-O'Connor--Kubica--Yoder
criterion then forces every such circuit on a sufficiently large static block (one whose code does not change during
the circuit)
to act as a logical Clifford operation \cite{JochymDisjointness}.  This holds even when the gates are not geometrically local. For geometrically local circuits in three dimensions, Bravyi and K\"onig allow the third level of the Clifford hierarchy \cite{BravyiKoenig}, which the transversal $T$ gate of the three-dimensional color code attains.  The stronger restriction here comes from Eq.~\eqref{eq:disjoint}: the disjointness $\Delta=\Theta(N)$ grows with the block while $d_\uparrow/d_\downarrow$ stays bounded.  This needs balanced good inputs and a block that is large compared with the depth and gate size of the circuit. The architecture uses
adaptive measurements, resource states, and changing codes. These lie outside
that unitary setting. Supplemental Secs.~\ref{SM-sec:symplectic-overlap}
and~\ref{SM-sec:disjointness-obstruction} give the complete packing and
disjointness proofs.

\section{Finite numerical evidence}
\label{sec:numerics-main}
\begin{figure*}[t]
\centering
\includegraphics[width=\textwidth]{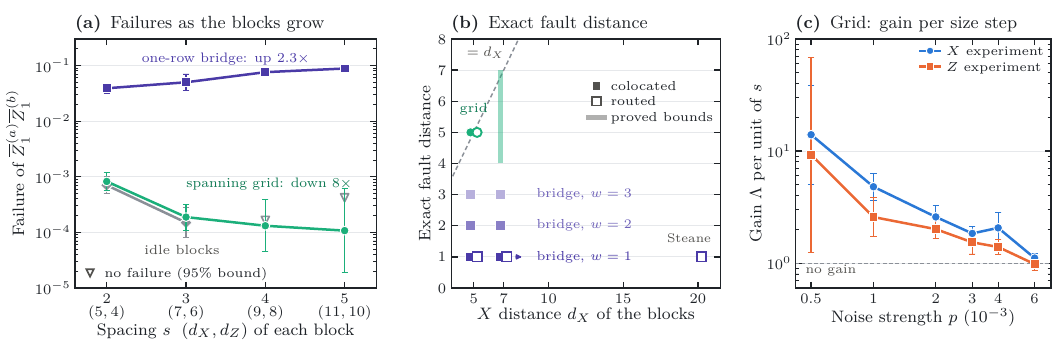}
\caption{Simulated two-block logical measurement on explicit layer-code
blocks.  It shows at scale the cut obstruction: a thin connection between
blocks admits a short undetected error.  The hardware counterpart is
Fig.~\ref{fig:hardware}.  (a)~Failure rate of the measured pair
$\overline Z_1^{(a)}\overline Z_1^{(b)}$ at $p=10^{-3}$ against the block
spacing $s$, through a one-row bridge (violet) and through a spanning grid
(aqua), and for the same blocks left idle (grey).  Error bars are Wilson 95\%
intervals; open triangles mark the Wilson upper ends for zero failures.
(b)~Exact circuit fault distance of the measured pair against the $X$ distance
of the blocks, computed with the CP-SAT constraint solver.  Filled symbols:
ancillas placed next to the data (colocated) at $s=2,3$.  Open symbols: routed
nearest-neighbor check measurement at $s=2$ with the $[[4,2,2]]$, band and
Steane input codes, whose blocks have $X$ distance $5$, at least $7$ (arrow) and $20$.  Bars: the proved lower bound and the weight of an
undetectable fault pattern, where the solver stopped.  Through a bridge of $w$
rows the distance stays at $w$ while $d_X$ grows.  Through the grid it equals
$d_X$ (dashed) wherever it is resolved.  (c)~Factor $\Lambda$ by which each
unit of spacing suppresses failures of any observable through the spanning
grid, from a weighted fit over $s=2$ to $5$, with 95\% intervals.}
\label{fig:two-block}
\end{figure*}

This section tests the finite interfaces of the construction in simulation.  We first describe the largest campaign, which uses surface codes and shows a
clean crossing of the failure curves.  We then describe simulations of complete
circuits on explicit layer-code blocks (Fig.~\ref{fig:two-block}).

The surface-code campaign follows one encoded planar surface code of distance
$L$, with $n=L^2+(L-1)^2$ data qubits.  It runs an algebraic base-code
$\rightarrow$ gauged-strip $\rightarrow$ base-code circuit, and it does not reset the data between stages.  The gauged strip is a path of $L$ ancilla
qubits attached to a weight-$L$ logical representative, that is, one acting on
$L$ qubits.  The campaign therefore tests the gauging interface and the
detector bookkeeping of a code switch, not the layer-code geometry.  The entry into the strip and the exit from it satisfy the exact algebraic conditions for switching between the two codes (the binary stabilizer transition identities).  Repeated noisy measurement of the checks
produces one detector history.  A decoder, the classical program that infers
the faults from the detectors, reads this history.  We use minimum-weight
perfect matching, which pairs up detection events at least total cost, on
exact graphlike detector error models.  A detector error model lists every
fault with the detectors it flips; it is graphlike when each fault flips at
most two detectors.

The noise model resembles the standard SI1000 model for superconducting
hardware.  Two-qubit gates have depolarizing strength
$p$.  Single-qubit gates and ordinary idle steps have strength $p/10$.
Measurements flip with strength $5p$, resets have noise $2p$, and data qubits
waiting idle have noise $2p$.  The campaign has 255 parameter points and
$4.534\times10^6$ shots.  It covers sizes $L=3,5,7,9,11$ and gauged durations
$G=d,2d,3d$, where $d=L$ is the code distance.  All 15 noiseless runs are free
of failures.

For every duration and at every tested $p\le0.004$, the failure rate decreases
monotonically with $L$ across all five sizes (Supplemental
Fig.~\ref{SM-fig:supp-continuous}).  Wilson intervals, a standard confidence
interval for a failure fraction, are separated for consecutive sizes at every
tested $p$ from $0.0025$ to $0.00375$, for all three durations.  At
$p=0.0035$, increasing $L$ from 3 to 11 lowers the failure rate from $0.1111$
to $0.0324$ for $G=d$, and from $0.1326$ to $0.0428$ for $G=3d$.  At
$p=0.0015$ and $G=d$, the failure rate falls by a factor of approximately
$6.5\times10^2$.

The failure curves of the smallest and largest sizes cross at medians of
$4.471$, $4.431$, and $4.328\times10^{-3}$ for $G=d,2d,3d$.  The conditional
95\% posterior bands are $[4.426,4.522]$, $[4.392,4.466]$, and
$[4.265,4.393]\times10^{-3}$.  Tripling the gauged duration shifts the median
by about 3.2\%.  These crossings describe a surface-code gauging model at
finite size.  The threshold of the architecture theorem concerns layer codes and the committed minimum-cardinality decoder of Sec.~\ref{sec:ft-main}.

A complete joint measurement on explicit layer-code blocks tests what the
surface-code campaigns cannot.  It tests the reported bit, which is the
measured value of the logical measurement.  It also tests both logical
sectors, the spectators, and an entangled input.  The spectators are the other
logical qubits in the blocks, which are not measured.  Two $[[4,2,2]]$-input
blocks ($n=224$ per block, two logical qubits each, distances $5$ and $4$) measure
$\overline X_1^{(a)}\overline X_1^{(b)}$ by gauging.  The gauging grid is
planar and attaches to the single-layer slabs of the blocks.  An ancilla
measures every check, and the circuit noise is uniform.  Each logical qubit
starts maximally entangled with a noiseless reference.  Eight observables then
determine the output Choi state, the state that fully describes the
implemented operation.  Without noise, every detector and observable is
deterministic.  The circuit therefore implements the projective measurement
with the correct outcome and leaves the spectators untouched.  We then compute
exactly the minimum number of faults that flips each observable without being
detected.  With a bridge of $w=1,2,3$ grid rows between the blocks, the fault
distance of $\overline Z_1^{(a)}\overline Z_1^{(b)}$ is exactly $w$.  For
$w=1$ a single fault suffices [Fig.~\ref{fig:two-block}(b)].  This is the cut
obstruction of Sec.~\ref{sec:distance-floor} at circuit level.  A grid
spanning both blocks restores the fault distance to exactly $5$, the $X$
distance of the blocks.  The fault distance of the reported bit is set by the
number of rounds.  Neither it nor the fault distances of the spectators depend
on the interface (Supplemental Sec.~\ref{SM-sec:two-block}).

A second campaign repeats the measurement on blocks of spacing $s=2$ to $5$.
The block distances reach $d_X=11$, with up to $1400$ qubits per block.  The
campaign uses $2s+1$ rounds per phase and $3.0\times10^6$ shots, and it
decodes each CSS sector separately
(Supplemental Sec.~\ref{SM-sec:two-block-scaling}).  The first experiment used
BP+LSD, belief propagation followed by localized statistical decoding, on the
full model (Supplemental Table~\ref{SM-tab:two-block}).  On identical shots
this decoder fails less often through the grid (half as often in the $X$
experiment) and about as often through the bridge.  The contrast below is
therefore, if anything, understated.  At $p=10^{-3}$, the failure rate of
$\overline Z_1^{(a)}\overline Z_1^{(b)}$ through the one-row bridge rises from
$3.9\%$ at $s=2$ to $8.8\%$ at $s=5$.  It rises because the undetectable
bridge fault has more rounds in which to occur.  Through the spanning grid the
rate falls from $8.2\times10^{-4}$ to about $10^{-4}$ and agrees with the rate
of the same blocks left idle [Fig.~\ref{fig:two-block}(a)].  For the spanning
grid at $p=10^{-3}$, each unit of spacing suppresses failures by a factor
$4.8$ in the $X$ experiment and $2.6$ in the $Z$ experiment.  This factor
falls to one near $p\approx6\times10^{-3}$ [Fig.~\ref{fig:two-block}(c) and
Supplemental Fig.~\ref{SM-fig:two-block-scaling}].  At $s=3$, the fault
distance of $\overline Z_1^{(a)}\overline Z_1^{(b)}$ through a bridge of
$w=1,2,3$ rows is still exactly $w$, although the $X$ distance of the blocks
is now $7$.

A third campaign replaces the colocated ancillas by the routed
nearest-neighbor schedule of Supplemental
Proposition~\ref{SM-prop:nn-extraction}.  In this schedule, SWAP gates, which
exchange two qubits, shuttle the ancillas.  Conflicting operations are sorted
into colored classes, and idle noise acts in every time step.  The campaign
grows the input at $s=2$: the $[[4,2,2]]$ code, a six-qubit band code, and the
Steane code.  These give blocks of $224$, $720$ and $1792$ qubits and circuits
of up to $16{,}293$ qubits (Supplemental Sec.~\ref{SM-sec:two-block-routed}).
Without noise, all $28$ measurement circuits implement the measurement
exactly.  The $12$ idle-memory circuits also have silent detectors and correct
observables.  Through the one-row bridge, the fault distance of
$\overline Z_1^{(a)}\overline Z_1^{(b)}$ is exactly $1$ for all three inputs,
although the $X$ distance of the blocks grows from $5$ to $20$ [Fig.~\ref{fig:two-block}(b)].  On the $[[4,2,2]]$ blocks with $R=5$ rounds
per phase, the spanning grid gives exactly $5$, the same as the blocks left
idle.  Through both interfaces, the reported bit has fault distance exactly
$5=R$.  The $X$-type logical observables of the spectators have fault distance exactly
$4=d_Z$, as in idle
memory.  Where the distances of both circuits are resolved, routing leaves the
distances of the colocated circuit unchanged.  On the band blocks, the
reported bit has an undetectable pattern of weight $6$ at $R=7$.  The block
itself explains this weight.  The lightest $Z$-type operator that
anticommutes with the measured logical operator has weight $6$, so no
schedule gives the bit more than $\min\{R,6\}$.  Whether routing adds lighter
patterns is open.

\begin{figure*}[t]
\centering
\includegraphics[width=\textwidth]{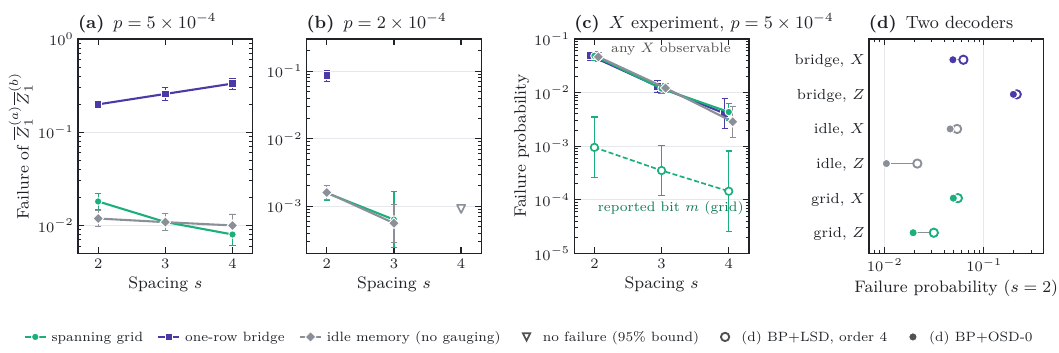}
\caption{Two-block measurement with routed nearest-neighbor check measurement
on $[[4,2,2]]$-input blocks of spacing $s=2,3,4$, using the short schedule
(Supplemental Sec.~\ref{SM-sec:two-block-routed-short}).  (a,b)~Failure rate
of $\overline Z_1^{(a)}\overline Z_1^{(b)}$ through the one-row bridge,
through the spanning grid, and for the same blocks idling for the same time,
at $p=5\times10^{-4}$ and $2\times10^{-4}$.  (c)~$X$ experiment: failure rate
of any $X$ observable for the three interfaces, and of the reported bit alone
through the grid.  (d)~The BP+LSD (open circles) and BP+OSD-0 (filled) decoders on identical shots ($s=2$, $p=5\times10^{-4}$): failure of any observable of each sector.  Error bars are Wilson 95\% intervals; the open
triangle marks the upper end at zero failures.}
\label{fig:routed}
\end{figure*}

The ancilla tours of that schedule are long, up to $143$ shuttle steps.  Idle
noise therefore dominates its sampled failure rates, and these rates do not
distinguish the interfaces.  A shorter schedule makes them informative
(Supplemental Sec.~\ref{SM-sec:two-block-routed-short}).  Each ancilla follows
the shortest tour through the contact sites of its support and is read out
where the tour ends.  The operation sequence that measures each check starts
at the earliest time step free of conflicts.  A round then lasts $34$ to $35$
time steps at every block size $s=2,3,4$, within one step of its lower bound.
Without noise, all $18$ circuits are exact, and the bridge keeps fault
distance exactly $1$.  We apply identical routed noise at $p=5\times10^{-4}$
and decode each sector by BP+OSD, belief propagation followed by
ordered-statistics decoding.  The failure rate of
$\overline Z_1^{(a)}\overline Z_1^{(b)}$ through the one-row bridge then rises
from $20\%$ at $s=2$ to $33\%$ at $s=4$.  Through the spanning grid it falls
from $1.8\%$ to $0.80\%$ and from $s=3$ on agrees with the same blocks left idle
[Fig.~\ref{fig:routed}].  The two interfaces differ by factors of $11$ to
$42$.  The $X$ observables, including the reported bit, fall by a factor of
$3$ to $4$ per unit of spacing through either interface.  Every routed round
carries some $35$ time steps of idle noise.  At $s=2$ the failure rate of the measured pair through the grid and in idle memory is therefore $120$
to $150$ times the colocated one (the $X$ experiment about $65$ times), and the finite-size crossing lies near
$p=10^{-3}$.

\begin{figure*}[t]
\centering
\includegraphics[width=\textwidth]{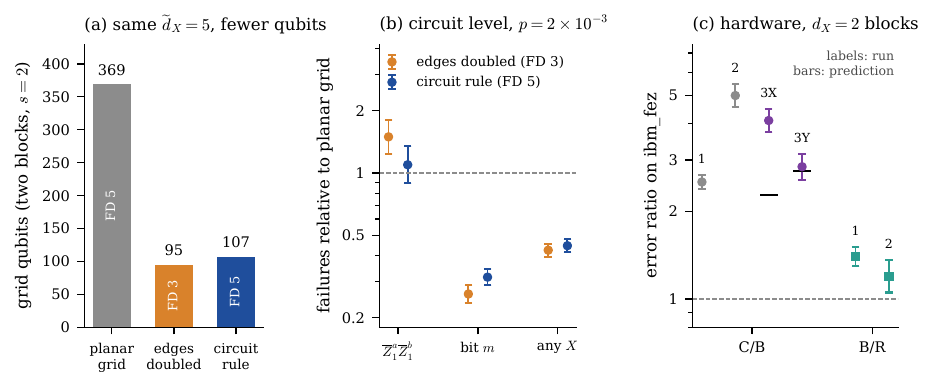}
\caption{Compressed gauging grids, that is, smaller measurement grids found by
exact search.  (a)~Number of grid qubits for the two-block measurement on
$[[4,2,2]]$-input blocks at $s=2$, and the exact circuit fault distance (FD)
of $\overline Z_1^{(a)}\overline Z_1^{(b)}$.  All grids have deformed distance
$\widetilde d_X=5$.  Shown are the planar grid of Fig.~\ref{fig:two-block},
the grid from constraint generation with two doubled edges, and the grid with
single multiplicity and the port data qubit last in every star.  (b)~Failure
rates relative to the planar grid under uniform circuit noise at
$p=2\times10^{-3}$, with 95\% intervals.  (c)~\texttt{ibm\_fez}, two $d_X=2$
blocks: error ratio of interface C, whose cut has one edge, to the compressed grid B (a two-edge cut), and of B to grid R (a three-edge cut) on the same qubits, with 95\% intervals.
Labels give the run (3X, 3Y: B and C on nearly the same qubits); bars give the
predictions of a calibrated model.}
\label{fig:compressed}
\end{figure*}

A fourth campaign applies the exact condition of Sec.~\ref{sec:compressed}
to the colocated two-block measurement on $[[4,2,2]]$-input blocks
(Fig.~\ref{fig:compressed} and Supplemental Sec.~\ref{SM-sec:compressed}).  At $s=2$ the planar grid used above takes \cgPaperGridQ{} of the
\cgTwoBlockTotal{} qubits of the measurement.  We search by constraint
generation with unit-square faces and shortest pairing paths, which keeps
every check at the weight of the planar grid.  The search finds a grid of
\cgCompQ{} qubits with $\widetilde d_X=5$, optimal within its candidate
superset.  At $s=3$ it finds one of \cgCompQThree{} qubits in place of
\cgPaperGridQThree{}, with $\widetilde d_X=7$.  Without the weight limits,
\cgUncappedQ{} qubits suffice at $s=2$, but deformed $Z$ checks then reach
weight \cgUncappedZw.  The distance of the deformed code does not carry over
to the circuit by itself.  On the \cgCompQ-qubit grid, which doubles two
edges, the exact circuit fault distance of
$\overline Z_1^{(a)}\overline Z_1^{(b)}$ is \cgFDComp: two mechanisms lower
it.  First, one fault on a vertex ancilla, between its two CNOT gates onto a
doubled edge, puts $X$ on both copies.  Second, when the port data qubit (the
data qubit where the grid attaches) comes first in the CNOT order of a star (the CNOT gates that measure one vertex
check),
three faults reproduce a data operator plus a cut of the form of
Proposition~\ref{prop:exact-distance}.  Single edge multiplicity and the port
data qubit last in every star remove both mechanisms.  The resulting grid has
\cgSafeQ{} qubits, \cgSafeFold{} times fewer than the planar grid.  Its exact
circuit fault distance is \cgFDSafe, equal to the $X$ distance of the blocks.
For the planar grid, which is the circuit of Supplemental Table~\ref{SM-tab:two-block}, the fault distance is exactly $5$ (the time-limited solver run of this campaign proved only $\ge$\cgFDPaperLB{}).  We apply uniform circuit noise at $p=2\times10^{-3}$, with $2s$
rounds per phase and \cgMCShots{} shots per sector.  Through the \cgSafeQ-qubit
grid, the measured pair fails \cgMCSafeZZ{} times as often as through the
planar grid (95\% interval [\cgMCSafeZZLo, \cgMCSafeZZHi]; \cgMCSafeZZFails{}
against \cgMCPaperZZFails{} failures).  The reported bit, which multiplies
fewer star outcomes, fails \cgMCSafeM{} times as often, and the $X$
observables together \cgMCSafeAnyX{} times.  The data do not yet resolve a
difference of $20\%$ in the measured pair.  With higher-rate iceberg inputs
$[[K+2,K,2]]$, codes with one $X$ check and one $Z$ check on all qubits, the
blocks keep distances $(5,4)$.  At $K=8$, block plus
compressed grid cost \cgIcePerLogical{} qubits per logical qubit.  This
compares with \cgFourTwoTwoPerLogical{} for the $[[4,2,2]]$ input with the
planar grid, and with \cgIceVsSurface{} times the cost of a bare rotated
surface code of the same distance.

Supplemental Sec.~\ref{SM-sec:supp-numerics} reports memory, local-gauging,
factory, and stage-composed simulations.  Exact computations cover the slab
theorem on complete codes, the refinement identities, and gate maps.  They
also cover 10,008 single-location faults in the finite catalog of
check-measurement circuits, and the thin-versus-thick interface comparison of
Sec.~\ref{sec:distance-floor}.  A second construction of the explicit
realization, written from its definition, confirms Theorem~\ref{thm:slabs}
exactly on $38$ instances.  These are $19$ CSS inputs (among them surface,
toric, hypergraph-product, quantum Reed--Muller and random codes) at $s=2,3$,
with up to $70{,}200$ qubits.  In every instance, every slab representative
commutes with every check, lies in its layer or plane, and represents every
logical class at every height and position.  We also remove one junction
rule of Sec.~\ref{sec:slabs} at a time; in each of the nine resulting
lattices the construction fails (Supplemental
Sec.~\ref{SM-sec:thm-slabs-check}).  These computations test finite instances
of statements that are proved in general.

\section{Hardware demonstrations}
\label{sec:hardware-main}
\begin{figure*}[t]
\centering
\includegraphics[width=\textwidth]{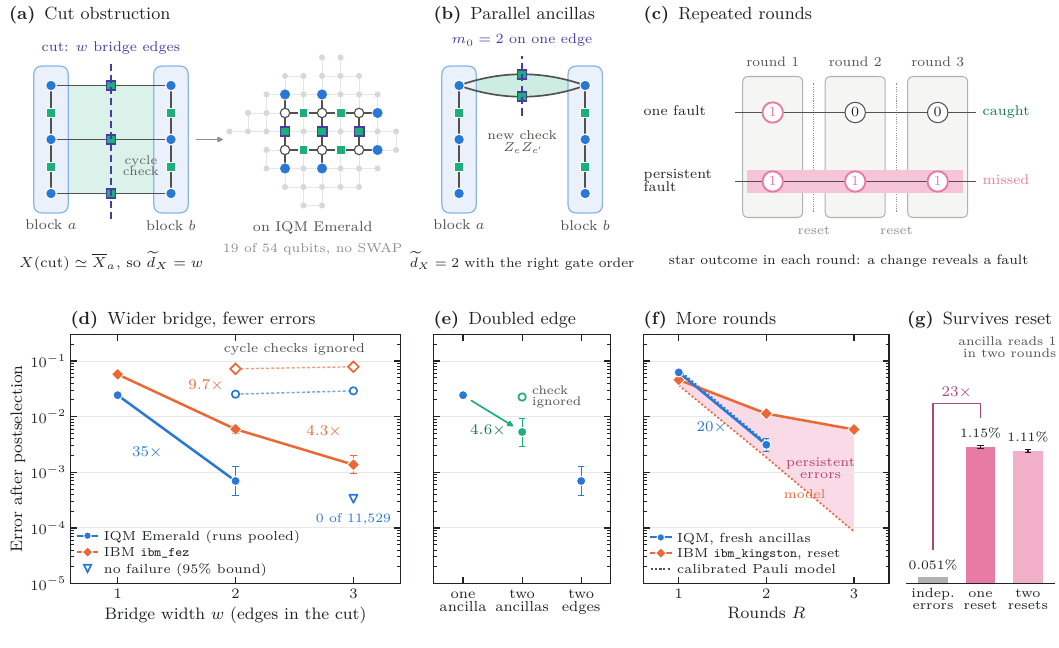}
\caption{Hardware demonstrations of the three distance mechanisms.  Top row:
schematics of what was run.  (a)~Two three-qubit blocks (blue) are joined by a
bridge of $w$ edges.  Each edge carries an edge ancilla (aqua squares).  $X$
on the cut of bridge edges (violet) is equivalent to $\overline X_a$, so the
deformed $X$ distance and the exact circuit fault distance are both $w$.
Shaded: the cycle checks that the extra bridge edges create.  Right: the
circuit for $w=3$ as placed on IQM Emerald, with the couplers it uses.
(b)~Two parallel ancillas on one bridge edge ($m_0=2$) add the two-edge check
$Z_eZ_{e'}$.  (c)~A wrong star outcome in one round shows up as a change in
the next round.  A fault that persists across rounds repeats the same wrong
outcome and is missed.  Bottom row: what was measured.  We show the error after
keeping only samples in which every detector gives its expected value
(postselection), with Wilson 95\% intervals.  An open triangle
marks the Wilson upper end of a zero count.  (d)~IQM runs, pooled, and \texttt{ibm\_fez}.  Open
symbols: the same samples with the cycle checks ignored.  (e)~IQM, with one
bridge edge carrying one or two ancillas, and with two bridge edges.  Open
symbol: the two-edge check ignored.  (f)~Reported-bit error against the number
of rounds $R$, with the calibrated Pauli models (dotted).  IQM uses fresh
ancillas in every round; \texttt{ibm\_kingston} measures and resets them.
Shaded: the excess over the model (run A).  (g)~Rate at which a check ancilla next to a port
on \texttt{ibm\_kingston} (run B) reads 1 in two consecutive rounds while its neighbouring ancillas show no change (per check-ancilla trial).  It is plotted against the rate that independent
errors give, with one or two resets between rounds.  Supplemental
Fig.~\ref{SM-fig:hardware-sm} shows every run separately.}
\label{fig:hardware}
\end{figure*}

This section tests three mechanisms of Sec.~\ref{sec:distance-floor} on present superconducting processors, using three-qubit repetition codes rather than layer codes. The first is the cut obstruction of Eq.~\eqref{eq:cut-obstruction}: a thin connection between blocks creates a short undetected error. The second is the removal of
this obstruction by parallel ancillas. The third is the protection of the reported bit by repeated rounds.  The runs therefore test the mechanisms and not layer-code performance.  Lattice surgery of surface codes has recently been run on larger processors \cite{WangSurgeryProcessor2026,LinSurfaceLogical2026}. We ran these tests on the 54-qubit IQM Emerald processor
through the Open Quantum platform~\cite{OpenQuantum2026}. We also ran them on
the 156-qubit IBM Heron processors \texttt{ibm\_fez} and
\texttt{ibm\_kingston}. We analyzed \hwTotalShotsAll~million samples from the runs of the three distance mechanisms; \hwFollowShots~million of them come from four follow-up runs on \texttt{ibm\_kingston}. Three runs of compressed grids on \texttt{ibm\_fez}, not included in that count, gave a further \hwCGShots~million samples. The top row of
Fig.~\ref{fig:hardware} shows what was run, and the bottom row shows what was
measured.  Apart from the routed
\texttt{ibm\_fez} circuits, we placed every circuit without SWAP gates
[Fig.~\ref{fig:hardware}(a) and Supplemental
Fig.~\ref{SM-fig:hardware-chips}]. We computed the exact circuit fault
distance of every compiled circuit before running it. For the later runs we specified the
hypotheses and their tests before the run (marked P in Supplemental Table~\ref{SM-tab:hardware-tests}); for the first cut-obstruction and parallel-ancilla runs the analysis code was fixed before the data but the tests were chosen afterwards.  We identify analyses made
afterwards as such. We compute all numbers below from the raw outputs
(Supplemental Sec.~\ref{SM-sec:hardware}).

\paragraph{Cut obstruction.}
Each of the two blocks has $Z$ checks $Z_0Z_1$, $Z_1Z_2$ and the logical
operator $\overline X=X_0X_1X_2$, and each starts in $|000\rangle$. We measure $\overline X_a\overline X_b$ by gauging. The bridge of the gauging graph between the blocks has $w$
edges. $X$ on these bridge edges, the cut, is then a logical operator of
weight $w$ [Eq.~\eqref{eq:cut-obstruction}]. The deformed $\overline
Z_a\overline Z_b$ must stay $+1$. On IQM, the postselected error falls
\hwIQMfold-fold, from \hwIQMwOne\% at $w=1$ to \hwIQMwTwo\% at $w=2$. These IQM
results are pooled over three runs on two sets of qubits, and
$p\le\hwIQMpOneTwo$ in each of the two runs with both widths. On IBM, the error
falls from \hwIBMwOne\% to \hwIBMwTwo\% and \hwIBMwThree\% at $w=1,2,3$, by
factors of \hwIBMfoldOneTwo{} and \hwIBMfoldTwoThree{}
[Fig.~\ref{fig:hardware}(a,d)]. The extra bridge edges create cycle checks.
When we ignore these checks, the error returns to the width-one level
(\hwIQMctrl\% on IQM, \hwIBMctrl\% on IBM). The gain therefore comes from the
larger cut and not from discarding more samples. On IQM, width three had no
failure in \hwIQMwThreeKept{} kept samples. Its difference from width two is not significant ($p=\hwIQMpTwoThree$ for runs~1 and~3, the one-sided test fixed before run~3).

\paragraph{Parallel ancillas.}
Two parallel ancillas on a single bridge edge ($m_0=2$) give an error of
\hwMult\% instead of \hwIQMwOne\%. This is a \hwMultFold-fold gain
($p=\hwMultP$). When the new two-edge check is ignored, the error is
\hwMultCtrl\% [Fig.~\ref{fig:hardware}(b,e)]. The first CNOT order we tried had
circuit fault distance one. A fault on the vertex ancilla between its two
bridge CNOTs put $X$ on both parallel edges, and the two-edge check cannot see
this. Separating the two CNOTs restores distance two. This is a hook fault of the star circuit.  Ordering each star's CNOTs copy by copy, so that the copies of one edge are not adjacent, removes it (Supplemental Lemma~\ref{SM-lem:copy-order}). A repetition on the same IQM qubits
reproduces the gain (\hwGOratio-fold, 95\% interval [\hwGOratioLo,
\hwGOratioHi]). The planned comparison of the two orders is not significant
($p=\hwGOTonep$); the analysis below, made afterwards, attributes this to different background noise in the two jobs but does not confirm the mechanism. We
made a first-order analysis of the check-outcome (syndrome) statistics
afterwards. It finds the distance-one error class at \hwGOOBad\% in the bad
order and \hwGOOGood\% in the good one (Supplemental Sec.~\ref{SM-sec:hardware}).

\paragraph{Repeated rounds and errors that survive a reset.}
To test the reported bit, we join two phase-flip repetition blocks ($d_Z=3$), which protect against $Z$
errors, by one edge.
We measure the two vertex stars and the four block checks in $R$ rounds
[Fig.~\ref{fig:hardware}(c)]. IQM does not allow a measured qubit to be
reused, so there we use fresh ancillas in each round. The error falls
\hwRndIQMfold-fold, from \hwRndIQMOne\% at $R=1$ to \hwRndIQMTwo\% at $R=2$
($p=\hwRndIQMp$). These values are close to the model's \hwRndIQMModelOne\%
and \hwRndIQMModelTwo\%. On IBM, the ancillas are measured and reset between
rounds. There the error falls from \hwRndIBMOne\% to \hwRndIBMTwo\% and
\hwRndIBMThree\% for $R=1,2,3$ (both steps $p\hwRndIBMpOneTwo$). This fall is
far smaller than the calibrated model predicts (\hwRndIBMModelTwo\% and
\hwRndIBMModelThree\% at $R=2,3$). At $R=3$ the error is
\hwRndIBMModelRatio~times the prediction [Fig.~\ref{fig:hardware}(f)]. In run B, with one reset, in \hwPersSingle\% of check-ancilla trials (two per sample), a check ancilla next to a port reads 1 in two consecutive rounds
while its neighbouring ancillas show no change. This is
\hwPersRatio~times the rate that independent errors give. A second reset
removes only \hwPersRel\% of these events ($p=\hwPersP$)
[Fig.~\ref{fig:hardware}(g)].

Four further runs on \texttt{ibm\_kingston} examine this excess (Supplemental
Sec.~\ref{SM-sec:hardware-followup}). One run reads the ancilla state that
the reset leaves behind. Leakage carries only \hwLkEone\% of the persistent
events, and failed resets carry another \hwLkFailedShare\%. Most of the rest
are phase errors on the port data qubits, which the block checks detect.
Another ran the circuit on \hwLocNlayouts~placements of each chain, so that
every qubit changes its role. The excess remains on every placement and is
uncorrelated with the calibrated error rates (Spearman $\rho=\hwLocRho$). Removing the reset, measuring the stars alone, and removing the other copy do not lower it (without the other copy it is $15\%$ higher); adding $8\,\mu$s between
rounds lowers it by a factor \hwMechDelayRatio{}, the opposite of the rise the planned test looked for. A further run
measured all \hwHerNqubits~qubits in and next to the chains at the start of
each shot. This measurement accounts for \hwHerRemovedB\% of the excess in one
copy, where one star qubit starts outside its ground state in
\hwHerQthirtyfiveRate\% of shots. It accounts for \hwHerRemovedA\% in the
other copy. In that copy the error is \hwHerRtwo\%, \hwHerRthree\% and
\hwHerRfour\% at $R=2,3,4$. Each added round thus multiplies the error by about \hwHerPerRound{}, where the model predicts a factor below $1/25$. On this device, the
faults that limit the reported bit therefore repeat the same wrong outcome in
successive rounds, and they are mostly not leakage. Their physical origin is
open; it is plausibly an error inside the round that a per-round Pauli model
cannot represent. These faults lie outside the local-stochastic model of Sec.~\ref{sec:ft-main} unless their duration is bounded (Supplemental
Corollary~\ref{SM-cor:persistent}). This duration was not measured. The
local-stochastic model charges every round separately.

\paragraph{Compressed gauging.}
We test the exact condition of Sec.~\ref{sec:compressed} at the
smallest size at which it differs from Eq.~\eqref{eq:gauge-distance}. Each
block is a six-qubit Bacon--Shor-type code on a $3\times2$ array. It has $Z$
checks on the two qubits of each row, $X$ checks on pairs of rows, and
$d_X=2$. All six qubits serve as ports. We measure $\overline X_a\overline X_b$ by gauging on graphs drawn
for the heavy-hex lattice of \texttt{ibm\_fez} (a hexagonal qubit layout with
an extra qubit on each edge). The deformed $\overline Z_a\overline Z_b$ must stay $+1$. Relative expansion $\beta\ge1$ would require a cut of six edges between
the blocks. The exact condition requires two.

The compressed graph B has a cut of two edges and $39$ qubits. Graph R adds
one cut edge on the same qubits ($42$ qubits). Graph C has a cut of one edge
($47$ qubits) and deformed distance one. Their exact circuit fault distances
are $2$, $2$, and $1$.  With fault distance two, no single fault changes the
outcome without being detected, but a detected fault cannot be corrected.  For
these circuits we therefore report the error after postselection, together
with the fraction of samples kept. A first run used $3\times10^5$ samples per graph, and
postselection keeps \hwRKeepOne, \hwBKeepOne{} and \hwCKeepOne{} of them for R,
B and C (Supplemental Tables~\ref{SM-tab:cg-hw}, \ref{SM-tab:hardware-cut}
and~\ref{SM-tab:hardware-rounds} list the kept samples of every run). Its
postselected errors are \hwRErrOne\%, \hwBErrOne\%, and \hwCErrOne\% for R, B,
and C. C therefore fails \hwCBOne{} times as often as B (95\% interval
[\hwCBOneLo, \hwCBOneHi]). B fails \hwBROne{} times as often as R
([\hwBROneLo, \hwBROneHi]). A calibrated Pauli model predicts \hwBRPredOne{}
for this ratio, from the larger number of weight-two fault paths at equal
distance. A second run, with the qubits chosen from the device calibration,
lowers the error of B by a factor \hwPlaceB{} ($p=\hwPlaceBp$). It gives B/R
$=\hwBRTwo$ ([\hwBRTwoLo, \hwBRTwoHi]). On heavy-hex, C cannot occupy the
qubits of B. The first two ratios C/B (\hwCBOne{} and \hwCBTwo) therefore mix
the distance with the quality of the sites. A third run places B and C in each
of two regions on nearly the same qubits. In one region, C covers $38$ of the
$39$ qubits of B, and there C/B $=\hwCBY$ ([\hwCBYLo, \hwCBYHi]) against a
prediction of \hwCBYPred.  In the other region, where they share $30$
qubits, C/B is \hwCBX{} [Fig.~\ref{fig:compressed}(c)].

Absolute errors are three to four times the calibrated prediction. The model
matches the aggregate when the reported CZ errors are scaled by \hwCZScale{}
and readout errors by \hwROScale. Pauli twirling of gates and measurements
(random insertion of Pauli operators that leaves the ideal circuit unchanged)
raises the error of B by a factor \hwTwB{} ($p=\hwTwBp$, two-sided Fisher test). This excess is
therefore not a coherent error that twirling removes (Supplemental
Sec.~\ref{SM-sec:hardware-compressed}). A compressed grid thus keeps
distance-two protection with fewer qubits than the larger cut, at a cost of
\hwBRTwo{} to \hwBROne{} in the error.

\paragraph{What the runs show.}
Together, the runs reproduce at small scale the three facts that the distance
argument of Sec.~\ref{sec:distance-floor} combines. First, the smallest cut
bounds the distance of a joint measurement; Fig.~\ref{fig:two-block} shows
this in simulation on layer-code blocks. Second, parallel ancillas widen every
cut that crosses their edge. Third, repeated rounds protect the reported bit.
The compressed-grid runs add that a cut need only be as heavy as the exact
condition requires. The runs also show which assumption of the theorem present
hardware does not meet: faults that persist across rounds, which on
\texttt{ibm\_kingston} are mostly not leakage. The runs do not test layer
codes, the grid expansion, the threshold, or the resource scaling, which need
far larger devices.

\section{Discussion}
The main result is a local route from layer-code storage to universal
computation at the full code distance.  Its three steps answer the question of
the Introduction in order.

First, every pure-$X$ and pure-$Z$ logical operator of an explicit realization has a
representative on a single layer or plane, a slab.  Second, because the slabs are flat, a
three-dimensional nearest-neighbor grid expands relative to them, although no local graph expands in absolute terms.  Relative expansion is enough, so gauging measurement keeps the full distance with a constant number of ancillas per edge.  Third, a combined schedule of detectors turns these
measurements, together with resource transfer and distillation in the same
geometry, into a threshold theorem.

For side-by-side blocks the need for a thick grid is intrinsic.  A layer-code
distance is comparable to the area of a block face.  Every joint measurement
must therefore cross a constant fraction of that face.  A measurement layer
of bounded thickness that contains the slab ports of two side-by-side blocks
cannot do so, and every nearest-neighbor grid that keeps the distance of such
a measurement has order $N^3$ qubits.  A thin layer between ports that face
each other does cross the whole face.  Whether it keeps the distance of a
layer code is the same question as for a thin layer on a single block, and it
is open.  The exact distance condition makes more precise how much of the grid is
needed at finite size.  Simulations on layer-code blocks and small hardware
runs show both the failure of thin layers and the savings of smaller grids
(Figs.~\ref{fig:two-block}, \ref{fig:hardware}, and~\ref{fig:compressed}).
Consider logical regions whose side lengths are within a constant factor of
each other.  For these regions, the space bound separates an extensive $Wf$
cost from the minimum $f^{3/2}$ cost of one encoded cell.

The result on packing ports gives a second reading of the layer-code
parameters.  For balanced good inputs, the cubic physical volume of a block holds
linearly many disjoint complete ports for each of the $X$ and $Z$ types.  This meets, up to constants,
the crossbar bound on how many disjoint complete ports one block can hold.  Slab mobility, which grows with the block, also explains why adaptive
measurement and resource injection are natural tools: shallow unitary
circuits that preserve a static large block are restricted to the Clifford
group.

Several steps remain.
\begin{itemize}
\item Compressed grids are needed for larger and growing blocks.  For joint
measurements of side-by-side blocks their size cannot fall below
$\Theta(N^3)$.  Whether it can for a single logical operator, or for ports
that face each other, is open.
\item A practical decoder is needed for sequences of code deformations, that is,
step-by-step changes of the checks.  It
must handle changing checks, inherited Pauli frames and records, and joint measurements.  The layer-code decoders of
Ref.~\cite{GuRandomLayerCodes2026} are a natural starting point, although
their memory guarantees do not yet cover code switching.
\item Routed circuit-level benchmarks are needed on inputs that grow into the
balanced regime, with a decoder closer to minimum weight.  These would extend the short routed schedule of Sec.~\ref{sec:numerics-main}.  For memory alone, Sun and Cai give explicit circuits for eighteen layer codes and find a threshold near $5\times10^{-3}$ for the $[[4,2,2]]$-input family, against about $7.7\times10^{-3}$ for the rotated surface code under the same noise \cite{SunCaiLayerMemory2026}; our circuits add logical measurements to that setting.
\item Bounds are needed on how many logical measurements can share the slab
interfaces, compared with parallel code surgery
\cite{CowtanParallelSurgery} under three-dimensional locality.
\item Factories are needed whose constants make the space--time estimate
competitive, possibly in a different code with a protected local transfer.
Random layer codes built from random CSS inputs
\cite{GuRandomLayerCodes2026} are a natural candidate for reducing those
constants.  The explicit realization applies to any CSS input, but the
resource count would need their parameter scaling.
\end{itemize}

The sharp form of the theorem uses minimum-cardinality committed decoding.  In the polynomial-time form of the theorem, the distance grows like the power $\vartheta$ of the logarithm [Eq.~\eqref{eq:f-poly}] instead of the first power.  Both forms assume
local-stochastic noise with arbitrary quantum faults on a sparse random set of locations.  Four questions remain open: an efficient decoder
with the tail bound of the minimum-cardinality decoder, coherent noise that is not twirled, correlations of unbounded duration, and the distance constants of a
schedule with leakage-reduction units (circuits that return leaked qubits to
the qubit states).

The IBM runs of Sec.~\ref{sec:hardware-main} show two things.  Faults that
persist across rounds already limit the benefit of repeated rounds on present
hardware, and leakage is a minor part of these faults.  Those runs used no
twirling; on \texttt{ibm\_fez}, twirling raised the compressed-grid error by a
factor \hwTwB{}.  The runs also did not measure the duration of these faults.
Any implementation of the schedule of check measurements should bound this
duration.

Deterministic selection of the input component codes is a separate
constructive problem.  The storage benchmark in Supplemental
Sec.~\ref{SM-app:storage-details} states explicitly the restricted regime used
for comparison with a lower bound.  The extensive part of that bound is of
order $Wf$.  For blocks that fill boxes of bounded aspect ratio it has a
second part of order $f^{3/2}$, the size of one block.  The comparison
therefore also covers $W<\sqrt f$, where the one-cell term dominates.

\section*{Data availability}
The simulation datasets, finite algebraic certificates, verification scripts,
and figure-generation code are included in the accompanying source and
reproducibility package. The Supplemental Material describes the noise models,
decoders, stopping rules, and scope of each dataset.  The hardware circuits,
job identifiers, raw outcomes, calibration snapshots, and analysis scripts are
in the folder \texttt{hardware} of the package, the follow-up runs of
15 October 2026 in \texttt{hardware/followup\_2026-10-15}.  The short routed
campaign is in \texttt{numerical/routed\_campaign\_short}, the computation
for Theorem~\ref{thm:slabs} in \texttt{revision\_checks/theorem\_slabs}, the
compressed-grid designs and simulations in \texttt{numerical/\allowbreak compressed\_\allowbreak grids},
and the compressed-grid hardware runs of 18 October 2026 in
\texttt{hardware/\allowbreak compressed\_\allowbreak gauging\_\allowbreak 2026-10-18}.
\ifx\packagedoi\empty
The data that support the findings of this article are included in that package.
\else
The data that support the findings of this article are openly available at
\url{https://doi.org/\packagedoi}.
\fi

\begin{acknowledgments}
The author thanks Dominic J. Williamson for helpful correspondence, including
the question of whether added measurement layers lower the fault distance of a
layer code, and Andrew C. Yuan for comments on the presentation of the main
result and of the logical-measurement literature.  Any errors are the
author's own.  The IQM experiments used the Open Quantum
platform~\cite{OpenQuantum2026}.  The author acknowledges the use of IBM
Quantum services for this work.  The views expressed are those of the author,
and do not reflect the official policy or position of IBM or the IBM Quantum
team.
\end{acknowledgments}

\section*{Acknowledgment of AI assistance}
Claude Code assisted with manuscript organization, language editing, figure
preparation, and scripts from the supplied research materials and numerical
data.

\end{document}


\title{Supplemental Material for ``Universal Fault-Tolerant Computation on Three-Dimensional Layer Codes at Optimal Distance''}
\author{Aryaman Katoch}
\affiliation{Sanskriti School, New Delhi, India}
\begin{abstract}
This supplement gives the complete geometric, algebraic, and fault-tolerance
arguments behind the main text.  It then gives the detector and
resource catalogs and the extended numerical evidence.  It builds an explicit
layer-code realization with complete check matrices and proves its slab and
distance theorems (Secs.~\ref{sec:slab}--\ref{sec:certificate}).  It treats
local grid gauging (Sec.~\ref{sec:gauging}) and gives the fault-tolerance
argument (Sec.~\ref{sec:ft}).  In that argument the boundary interface carries
the inherited syndrome, the last reported check records, and the logical frame
across every cut.  The resource layer allows defective candidates in
arbitrary, possibly entangled states.  The supplement proves an exact form of
the gauging distance bound.  It also reports the compressed grids that this
exact form permits, with their circuit fault distances, sampled failure rates,
and hardware runs (Secs.~\ref{sec:compressed}
and~\ref{sec:hardware-compressed}).  It then reports a complete circuit-level
two-block measurement on explicit layer-code blocks (Sec.~\ref{sec:two-block}).
Finally, it gives a concrete space--time resource estimate with an explicit
integer allocation (Sec.~\ref{sec:resource-estimate}).  The supplied source
package contains the finite certificates, simulation datasets, and figure code.
Equations tagged A, R, S, J, or T carry technical labels; other
proof equations use P labels.  All section, theorem, figure, and table
references in this document are internal unless stated otherwise.
\end{abstract}
\maketitle
\raggedbottom
\tableofcontents
\clearpage
\section{Slab construction, explicit realization, and structural consequences}
\label{sec:slab}

\begin{figure*}[t]
\centering
\includegraphics[width=\textwidth]{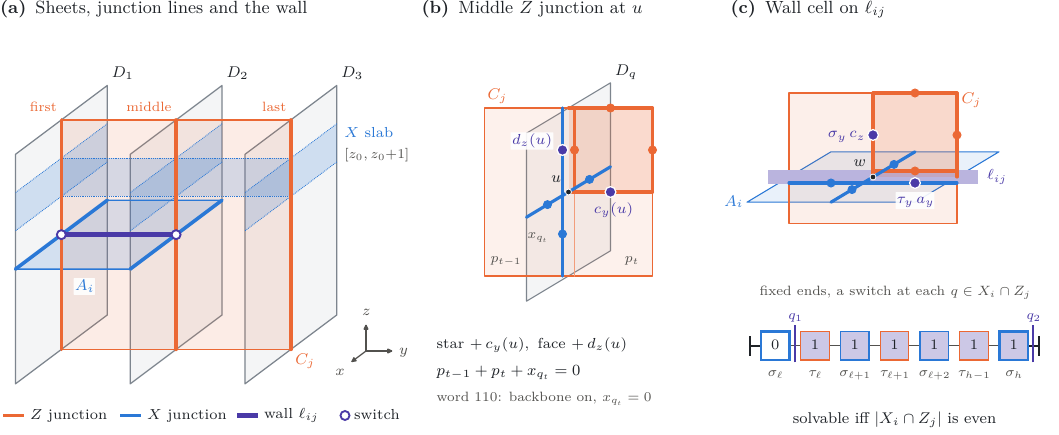}
\caption{Junction and wall geometry of the explicit realization.  (a) A
miniature instance with three data sheets $D_1,D_2,D_3$ (planes $y=Y_q$), one
$Z$-check sheet $C_j$ (plane $x=X_j$) with support $\{q_1,q_2,q_3\}$, and one
$X$-check sheet $A_i$ (plane $z=Z_i$) with support $\{q_1,q_2\}$.  The
$Z$ junctions are the $z$-lines where $C_j$ meets the data sheets (first,
middle, last).  The $X$ junctions are the $x$-lines where $A_i$ meets them.
The wall is the crossing line $\ell_{ij}$ of $C_j$ and $A_i$; its coefficients
switch at the two data qubits of $X_i\cap Z_j$.  A single-layer $X$ slab is
shaded.  (b) A middle $Z$ junction.  The $D_q$ star at $u$ gains the $C_j$
edge $c_y(u)$, and the $C_j$ face beside the line gains the data edge
$d_z(u)$.  This enforces $p_{t-1}+p_t+x_{q_t}=0$ and lets the backbone pass an
unselected data sheet (word $110$).  (c) A wall cell on $\ell_{ij}$.  The
$A_i$ star gains $\sigma_yc_z$ and the $C_j$ face gains $\tau_ya_y$.  The
coefficients form a path with fixed ends, which is solvable exactly when
$|X_i\cap Z_j|$ is even.  Table~\ref{tab:explicit-junctions} lists the
rules.}
\label{fig:junction-geometry}
\end{figure*}

\paragraph{Overview.}
We state and prove the slab theorem for an explicit local realization of the
Williamson--Baspin (WB) layer code~\cite{WilliamsonBaspinLayerCodes} with
complete check matrices, defined below.  This realization carries the WB
line-junction condensation data (Sec.~\ref{app:source-trace}).  It encodes
exactly the input logical qubits for every input
(Proposition~\ref{prop:explicit-k}).  It has single-layer slab representatives
at every height (Theorem~\ref{thm:slab-resolved}), and it has distance
$\Theta(N^2)$ for balanced good inputs (Theorem~\ref{thm:explicit-distance}).
Figure~\ref{fig:junction-geometry} shows the junction and wall geometry, and
Table~\ref{tab:explicit-junctions} lists the rules.  A single-chart
transcription of the WB cells serves as a negative control; it does not encode
the input logical qubits (paragraph ``The single-chart transcription'' below
and Table~\ref{tab:slab-certificate}).

\paragraph{The idea in plain terms.}
Every sheet is a surface code.  An $X$ string that crosses a sheet from side
to side therefore commutes with its checks, and a string that stops inside a
sheet leaves a violated check.  A junction line decides which strings may end
on it without leaving one.  At a first or last junction of a $Z$ check, a
string passes between the data sheet and the check sheet.  At a middle
junction, an even number of the following three strings must be present: the data string and
the two check-sheet strings on either side of the line.  The case ``both
check-sheet strings, no data string'' ($110$) lets a check-sheet string pass a
data sheet that is not selected.  A slab operator puts strings at one height on
the selected data sheets.  It joins the selected junctions of every $Z$ check
in consecutive pairs by check-sheet strings, which form the backbone.  This
pairing is possible because a $Z$ check contains an even number of selected
qubits.  The explicit realization below enforces exactly these rules.  At a
middle junction, one face of the check sheet gains the data edge on the line.
This face then checks the parity of the incoming backbone, the outgoing
backbone, and the data string.  The remaining rules keep the stars and faces
commuting.  The walls do so where an $X$-check sheet crosses a $Z$-check sheet.
They add to faces only $X$-check-sheet edges and to stars only $Z$-check-sheet
edges, which the $X$ and the $Z$ slab operators, respectively, do not contain.
The main text, Sec.~II, gives the same picture with less notation.

\subsection{The explicit two-sheet realization}
\label{sec:explicit-realization}

Let $H_X\in\mathbb F_2^{m_X\times n_{\rm in}}$ and
$H_Z\in\mathbb F_2^{m_Z\times n_{\rm in}}$ be the check matrices of an input
CSS code with $H_XH_Z^T=0$, every check of weight at least two, and
$K=n_{\rm in}-\rank H_X-\rank H_Z$.  Fix an integer spacing $s\ge2$ and set
\begin{align}
 Y_q&=sq,\quad X_j=s(j+1),\quad Z_i=s(i+1),\nonumber\\
 L_x&=s(m_Z+1),\quad L_z=s(m_X+1),
 \label{eq:explicit-coords}
\end{align}
with $q=1,\dots,n_{\rm in}$, $j=0,\dots,{m_Z-1}$ and $i=0,\dots,{m_X-1}$.
For a check $c$ write $q_1^{(c)}<\cdots<q_{k_c}^{(c)}$ for its support in
increasing order.  We call $q_1^{(c)}$ its \emph{first} incidence,
$q_{k_c}^{(c)}$ its \emph{last} incidence, and the others its \emph{middle}
incidences.

\paragraph{Sheets.}
Every sheet is an edge surface code on a rectangle of the cubic lattice.  It
has one qubit per unit edge of the sheet.  An $X$ check (\emph{star}) sits on
each vertex and acts on the sheet edges at that vertex.  A $Z$ check
(\emph{face}) sits on each unit square and acts on its boundary edges.
\begin{itemize}
\item Data sheet $D_q$ ($q=1,\dots,n_{\rm in}$): the plane $y=Y_q$ with
$0\le x\le L_x$, $0\le z\le L_z$.  The rows $z=0$ and $z=L_z$ carry no
$x$-edges and no stars.
\item $Z$-check sheet $C_j$: the plane $x=X_j$ with
$Y_{q_1}\le y\le Y_{q_k}$ ($q_t=q_t^{(Z_j)}$) and $0\le z\le L_z$.  The rows
$z=0,L_z$ carry no $y$-edges and no stars.
\item $X$-check sheet $A_i$: the plane $z=Z_i$ with
$Y_{q_1}\le y\le Y_{q_k}$ ($q_t=q_t^{(X_i)}$) and $0\le x\le L_x$; every
vertex carries a star.
\end{itemize}
Distinct sheets own distinct qubits, even on coincident lattice edges.  There
is one exception.  The first and last $z$-edge columns of $C_j$ \emph{are} the
$z$-lines $(X_j,Y_{q_1},\cdot)$ and $(X_j,Y_{q_k},\cdot)$ of $D_{q_1}$ and
$D_{q_k}$, and the stars of $C_j$ on those columns are merged into the
corresponding data stars.  A sheet pair without an input incidence therefore
crosses transparently.  At most two qubits share a lattice edge.

\paragraph{Line junctions.}
Write $d_\mu(v)$, $c_\mu(v)$, $a_\mu(v)$ for the $\mu$-directed edge
$v\to v+\hat\mu$ of $D$, $C$, $A$ respectively.  Each input incidence acts by
adding one qubit to existing checks (Table~\ref{tab:explicit-junctions}):
\begin{itemize}
\item[(Z)] for $q=q_t^{(Z_j)}$ and every vertex $u=(X_j,Y_q,z)$ of the
$z$-line: the $D_q$ star at $u$ gains $c_y(u)$ if $t<k$ and $c_y(u-\hat y)$ if
$t=k$; if $q$ is a middle incidence, the $C_j$ face on
$[Y_q,Y_q+1]\times[z,z+1]$ gains $d_z(u)$.  (For the first and last incidence
the adjacent $C_j$ face already contains $d_z$ through the shared column.)
\item[(X)] for $q\in\operatorname{supp}X_i$ and every vertex
$u=(x,Y_q,Z_i)$ of the $x$-line: the $A_i$ star at $u$ gains $d_z(u)$, and the
$D_q$ face on $[x,x+1]\times[Z_i,Z_i+1]$ gains $a_x(u)$.
\end{itemize}

\paragraph{Walls on crossing lines.}
A $Z$-check sheet $C_j$ and an $X$-check sheet $A_i$ cross along the $y$-line
$\ell_{ij}=\{(X_j,y,Z_i)\}$ for $y$ in the overlap $[\ell,h]$ of their
$y$-ranges.  On this line we allow two further one-qubit additions, with
binary coefficients $\sigma_y$ ($\ell\le y\le h$) and $\tau_y$
($\ell\le y<h$).  The $A_i$ star at $(X_j,y,Z_i)$ gains
$\sigma_y\,c_z(X_j,y,Z_i)$, and the $C_j$ face on
$[y,y+1]\times[Z_i,Z_i+1]$ gains $\tau_y\,a_y(X_j,y,Z_i)$.  The coefficients
are the unique solution of the commutation conditions of
Lemma~\ref{lem:explicit-commute}.

\begin{table*}[t]
\caption{Junction and wall rules of the explicit realization.  Each rule adds
one qubit of another sheet to one existing check.  The last column lists the
condensed anyons of the junction (Sec.~\ref{app:source-trace}); this is
Williamson and Baspin's term for the string endpoints that disappear at the
line.  Here $e$ denotes a star violation and $m$ a face violation.  Subscripts
$1,2$ denote the two sides of a sheet cut by the line.}
\label{tab:explicit-junctions}
\scriptsize
\setlength{\tabcolsep}{4pt}
\renewcommand{\arraystretch}{1.18}
\begin{tabular}{@{}p{2.3cm}p{5.2cm}p{4.3cm}p{4.3cm}@{}}
\toprule
Junction & Modified checks & Boundary relation of the slab operator & Condensed anyons \\
\midrule
$Z$ first ($q_1$) & $C_j$ column $=D_{q_1}$ $z$-line; $D$ star $+\,c_y(u)$ & $x_{q_1}+p_1=0$ & $e_{C}e_{D_1}$, $e_{D_1}e_{D_2}$, $m_Cm_{D_1}m_{D_2}$ \\
$Z$ middle ($q_t$) & $D$ star $+\,c_y(u)$; $C$ face on $[Y_q,Y_q{+}1]$ $+\,d_z(u)$ & $p_{t-1}+p_t+x_{q_t}=0$ & $e_{D_1}e_{D_2}$, $e_{C_1}e_{C_2}e_D$, $m_{C_1}m_{C_2}$, $m_{C_2}m_{D_1}m_{D_2}$ \\
$Z$ last ($q_k$) & $C_j$ column $=D_{q_k}$ $z$-line; $D$ star $+\,c_y(u-\hat y)$ & $p_{k-1}+x_{q_k}=0$ & as first \\
$X$ any ($q\in X_i$) & $A$ star $+\,d_z(u)$; $D$ face above the line $+\,a_x(u)$ & $r_{t-1}+r_t+z_{q_t}=0$ ($r_0=r_k=0$) & $X\leftrightarrow Z$ dual of the $Z$ rows \\
Wall on $\ell_{ij}$ & $A$ star $+\,\sigma_y c_z$; $C$ face above the line $+\,\tau_y a_y$ & none ($\widetilde X$ contains no $a_y$, $\widetilde Z$ no $c_z$) & switches at each $q\in X_i\cap Z_j$ \\
\bottomrule
\end{tabular}
\end{table*}

\begin{lemma}[Commuting checks and point defects]
\label{lem:explicit-commute}
With the junction rules, every star commutes with every face except possibly
an $A_i$ star on a crossing line $\ell_{ij}$ and a $C_j$ face adjacent to it.
For each crossing line the commutation conditions for these pairs are linear
in $(\sigma,\tau)$ and form a path
$\sigma_\ell,\tau_\ell,\sigma_{\ell+1},\dots,\tau_{h-1},\sigma_h$ whose two ends
are fixed.  The system has a solution, which is then unique, if and only if
$|\operatorname{supp}X_i\cap\operatorname{supp}Z_j|$ is even.  Hence, for every
CSS input, all checks commute.
\end{lemma}
\begin{proof}
Unmodified checks of one sheet commute as in the surface code, and checks of
different sheets share no qubit unless a rule added one.  It remains to
inspect the finitely many pairs touched by a rule.  (i) A $D$ star on a
$z$-line and a $C$ face containing $d_z$: their common qubits are $d_z$ and
the $C$ edge $c_y$ added to the star (or, at a first/last column, the shared
$z$-edge and the merged $C$ edge), two in each case.  (ii) An $A$ star on an
$x$-line and a $D$ face above that line: common qubits $d_z(u)$ and one
$a_x$ edge.  (iii) The added qubits $c_y$, $a_x$ lie in no other check of the
opposite type, so no further pair is affected.  (iv) An $A_i$ star on
$\ell_{ij}$ contains $d_z(u)$ when $u$ lies on a data line of $X_i$.  A
$C_j$ face contains $d_z$ of the same line when that data qubit is a middle
incidence of $Z_j$ (face on the $+y$ side) or its first/last incidence
(adjacent face through the shared column).  Hence the base overlap of such a
pair is $1$ exactly once for each common qubit $q\in X_i\cap Z_j$, and $0$
otherwise.  The wall additions change the overlap of the $A$ star at $y'$ and
the $C$ face on $[y,y+1]$, $y'\in\{y,y+1\}$, by $\sigma_{y'}+\tau_y$.  If the
$C$ face on $[\ell-1,\ell]$ exists, it fixes $\sigma_\ell$.  Otherwise
$\ell$ is the first column of $C_j$, which is shared with a data line, and
commutation with the two $D$ faces adjacent to that line forces
$\sigma_\ell=0$.  The right end is fixed in the same way.  Summing the path
equations telescopes to $\sigma_\ell+\sigma_h$ plus the sum of all base
overlaps, which is $|X_i\cap Z_j|$ modulo two.  A path with both ends fixed is
solvable exactly when this sum vanishes, and then uniquely.
\end{proof}

\begin{proposition}[The realization encodes exactly $K$ qubits]
\label{prop:explicit-k}
For every input CSS code with check weights at least two and every
$s\ge2$, the explicit realization is a CSS code with $k=K$.
\end{proposition}
\begin{proof}
\emph{Euler count.}  A data sheet has $L_x(L_z-1)+(L_x+1)L_z$ qubits,
$(L_x+1)(L_z-1)$ stars and $L_xL_z$ faces, so it contributes $+1$ to
$n-\#X-\#Z$.  A $C$ sheet of width $w$ has $w(L_z-1)$ $y$-edges,
$(w-1)L_z$ own $z$-edges, $(w-1)(L_z-1)$ stars and $wL_z$ faces, and an $A$
sheet of width $w$ has $L_x(w+1)+(L_x+1)w$ edges, $(L_x+1)(w+1)$ stars and
$L_xw$ faces; each contributes $-1$.  Junction and wall rules add no qubits
or checks.  Hence $n-\#X-\#Z=n_{\rm in}-m_X-m_Z$.

\emph{$X$ relations.}  Let $a$ be a set of stars whose product is the
identity.  Edges of $A_i$ lie only in the two $A_i$ stars at their ends, so
$a$ is constant, $\alpha_i$, on the stars of $A_i$.  On the data column
$x=0$ of $D_q$, the edge $d_z(0,Y_q,z)$ lies in the $D_q$ stars at its ends
(when present) and, for $z=Z_i$ with $q\in X_i$, in one $A_i$ star.  The rows
$z=0,L_z$ carry no stars.  Summing along the column gives
$\sum_{i\ni q}\alpha_i=0$, i.e.\ $\alpha^TH_X=0$.  Conversely, $\alpha$
determines $a$.  The $D$ stars are determined column by column from $z=0$ and
are constant along rows (a $D$ $x$-edge lies only in the two stars at its
ends).  The $C$ stars are determined column by column from $z=0$, where
$c_z(y,0)$ lies in a single star.  Thus the space of $X$ relations injects
into the left kernel of $H_X$.

\emph{$Z$ relations.}  Let $b$ be a set of faces with trivial product.  The
edges of $C_j$ lie only in $C_j$ faces, two each, so $b$ is constant,
$\gamma_j$, on $C_j$.  A $D$ $x$-edge lies only in the faces above and below
it, so $b$ is constant, $\beta_q(x)$, on each column of faces of $D_q$.  A
data $z$-edge at column $x$ lies in the $D$ faces at $x-1$ and $x$ and, for
$x=X_j$ with $q\in Z_j$, in one $C_j$ face.  The edges at $x=0$ and $x=L_x$ lie
in one face.  Hence $\beta_q(0)=\beta_q(L_x-1)=0$ and
$\beta_q(x-1)+\beta_q(x)=\sum_{j:X_j=x,\,q\in Z_j}\gamma_j$, which sum to
$\gamma^TH_Z=0$.  The $A$ faces are determined by $\gamma$ from the column
$x=0$, where each $a_y$ lies in one face.  So the $Z$ relations inject into the
left kernel of $H_Z$.

Write $H_X^{\rm lc},H_Z^{\rm lc}$ for the check matrices of the explicit
realization.  Then $k=n-\rank H_X^{\rm lc}-\rank H_Z^{\rm lc}
=(n-\#X-\#Z)+\dim(\text{relations})\le
n_{\rm in}-\rank H_X-\rank H_Z=K$.  Items (2) and (3) of Theorem~\ref{thm:slab-resolved} below, whose proofs do not use this proposition, exhibit $K$ independent logical pairs, so $k\ge K$ and therefore $k=K$.
\end{proof}

\paragraph{Prefix-parity slab operators.}
For $x\in\ker H_Z$ and a height $0\le z_0<L_z$ let
\begin{align}
 \widetilde X(x;z_0)&=\sum_q x_q\,E^D_q(z_0)
 +\sum_j\sum_{t=1}^{k_j-1}p^{(j)}_t\,E^C_{j,t}(z_0),\nonumber\\
 p^{(j)}_t&=\sum_{h=1}^{t}x_{q^{(Z_j)}_h},
 \label{eq:prefix-backbone}
\end{align}
where $E^D_q(z_0)$ is the set of $D_q$ $z$-edges spanning $[z_0,z_0+1]$
(all $x$), and $E^C_{j,t}(z_0)$ is the set of $C_j$-owned $z$-edges
spanning $[z_0,z_0+1]$ with $Y_{q_t}<y\le Y_{q_{t+1}}$, excluding a shared
last column.  Commutation of $x$ with $Z_j$ is
\begin{equation}
 \sum_{t=1}^{k_j}x_{q_t}=0\pmod 2,
 \label{eq:check-even-parity}
\end{equation}
so $p^{(j)}_{k_j}=0$ and $p_{t-1}+p_t+x_{q_t}=0$ at every incidence
($p_0=0$), i.e., with $H_{\rm end}=[1\;1]$ and $H_{\rm mid}=[1\;1\;1]$
(Eq.~\eqref{eq:H-end}),
\begin{align}
 (p_{t-1},p_t,x_{q_t})&\in\ker H_{\rm mid},\nonumber\\
 (p_1,x_{q_1}),\,(p_{k-1},x_{q_k})&\in\ker H_{\rm end}.
 \label{eq:local-prefix-parity}
\end{align}
Dually, for $z\in\ker H_X$ and a column $0\le x_0\le L_x$ let
$\widetilde Z(z;x_0)$ be $Z$ on the $D_q$ $z$-edges of column $x_0$ (all $z$)
for $z_q=1$, and on the $A_i$ $y$-edges of column $x_0$ with
$Y_{q_t}\le y<Y_{q_{t+1}}$ for $r^{(i)}_t=\sum_{h\le t}z_{q_h^{(X_i)}}=1$.

\begin{theorem}[Single-layer slab representatives]
\label{thm:slab-resolved}
In the explicit realization, for every height $z_0$ and every column $x_0$:
\begin{enumerate}
\item \emph{(gluing forms)} for every face $h$, the overlap parity
$\langle h,\widetilde X(x;z_0)\rangle$ is either $0$ or exactly one of the
linear forms $x_{q_1}+p_1$, $p_{t-1}+p_t+x_{q_t}$, $p_{k-1}+x_{q_k}$ of a
single incidence of a single check; each such form occurs.  The dual
statement holds for stars and $\widetilde Z(z;x_0)$;
\item $\widetilde X(x;z_0)$ commutes with every stabilizer for all
$x\in\ker H_Z$, and $\widetilde Z(z;x_0)$ for all $z\in\ker H_X$;
\item $\langle\widetilde X(x;z_0),\widetilde Z(z;x_0)\rangle=x\cdot z$;
\item every pure-$X$ logical class has a representative supported on the
single layer of $z$-edges spanning $[z_0,z_0+1]$, and every pure-$Z$ logical
class has one in the plane $x=x_0$; moreover, $\widetilde X(x;z_0)$ and $\widetilde X(x;z_0')$ represent the same logical class for every $x\in\ker H_Z$ and all heights $z_0,z_0'$, and $\widetilde Z(z;x_0)$ and $\widetilde Z(z;x_0')$ the same class for every $z\in\ker H_X$ and all columns $x_0,x_0'$.
\end{enumerate}
\end{theorem}
\begin{proof}
(1) A face meets the edges of $\widetilde X$ only if it is a $D$ face or a
$C$ face in the row $[z_0,z_0+1]$; $A$ faces contain only $A$ edges.  A
$D$ face there contains two $z$-edges of the same data string, and the qubit
$a_x$ added above an $x$-line is not in $\widetilde X$; its form is $0$.  A
$C$ face on $[y,y+1]$ contains the $C_j$ columns $y$ and $y+1$.  Inside a
segment both carry $p_t$; the wall qubit $a_y$ is not in $\widetilde X$.  At a
middle incidence $q_t$ the $+y$ face contains the line edge $c_z(Y_{q_t})$,
which belongs to the segment ending there and carries $p_{t-1}$, the next
column ($p_t$) and the added $d_z$ ($x_{q_t}$).  At the first (last)
incidence the face adjacent to the shared column contains that data edge
($x_{q_1}$, resp.\ $x_{q_k}$) and one segment column.  Each incidence
therefore contributes exactly one face per height.  The dual argument uses
the $D$ stars of column $x_0$ (two consecutive data edges, and $c_y$ not in
$\widetilde Z$) and the $A$ stars of column $x_0$, whose added edge
$d_z(u)$ carries $z_q$ at an incidence row.  The wall qubit $c_z$ is not in
$\widetilde Z$.  (2) follows from (1) and
Eq.~\eqref{eq:local-prefix-parity}.  (3) The $C$ edges of $\widetilde X$ and
the $A$ edges of $\widetilde Z$ are disjoint, and the data strings meet in the
single edge $d_z(x_0,Y_q,z_0)$ for each $q$ with $x_q=z_q=1$.  (4) Applied to a
symplectic basis of the input code, (2)--(3) give $K$ independent logical
pairs.  By Proposition~\ref{prop:explicit-k} they exhaust the logical space,
so $x\mapsto[\widetilde X(x;z_0)]$ maps $\ker H_Z$ onto the pure-$X$
logical classes.  An $x$ in the row space of $H_X$ pairs trivially with every
$\widetilde Z$ and is therefore mapped to a stabilizer.  The same holds for
$\widetilde Z$.  Finally, for two heights the product $\widetilde X(x;z_0)\widetilde X(x;z_0')$ commutes with every stabilizer by (2).  By (3) it also commutes with every $\widetilde Z(z;x_0)$, since both pairings equal $x\cdot z$.  Because the $\widetilde Z(z;x_0)$ represent every pure-$Z$ class, the product is an $X$ stabilizer.  The same argument applies to two columns.
\end{proof}

The support of $\widetilde X(x;z_0)$ is a single layer of $z$-edges, so the
slab thickness is $t_0=1$, and $\widetilde Z(z;x_0)$ lies in one plane.  No
admissibility condition on $z_0$ or $x_0$ is needed: the construction works
on check layers as well as between them.  The reason is that every rule adds to a check of the type opposite to a slab operator only a qubit that this operator does not contain.  The walls add $a_y$ to $C$ faces and $c_z$ to $A$ stars, the $X$-junction rules add $a_x$ to data faces, and the $Z$-junction rules add $c_y$ to data stars, while $\widetilde X$ contains no $A$ edge and $\widetilde Z$ no $C$ edge.  Qubits added to checks of the same type as the operator do not affect commutation.  For instance, $\widetilde X(x;Z_i)$ contains the edges $d_z(u)$ and $\sigma_yc_z$ that the $X$-junction and wall rules add to $A_i$ stars.  In addition, the $Z$-junction rules are the same at every height and the $X$-junction rules the same at every column.

\begin{corollary}[Uniform-gap slab mobility]
\label{cor:uniform-gap-slabs}
For a balanced input family with $m_X,m_Z=\Theta(N)$, there are
\begin{equation}
 r_X=L_z=\Theta(N),\qquad r_Z=L_x+1=\Theta(N)
 \label{eq:many-slabs-count}
\end{equation}
pairwise disjoint complete $X$ ports (one per height) and complete $Z$ ports
(one per column).
\end{corollary}

\begin{lemma}[Locality of the explicit realization]
\label{lem:wb-cell-locality}
Every check of the explicit realization is supported within the unit
$L^\infty$ ball of one lattice vertex, has weight at most six, and every qubit lies in at most three checks
of each type; at most two qubits share a lattice edge.  These bounds are
independent of the input code, of $s$, and of the block size.
\end{lemma}
\begin{proof}
Stars have at most four in-sheet edges, plus at most one junction qubit and,
for $A$ stars, one wall qubit.  Faces have at most four edges plus at most one
junction qubit and one wall qubit.  All added qubits are edges at the same vertex, or edges of the same face
position, as the check they join.  A
data line edge lies in two data faces and at most one $C$ face.  An $a_x$ edge
lies in two $A$ faces and at most one $D$ face.  The remaining edge types are
counted in the same way.  Two sheets meet along a line, so at most two qubits
share an edge.
\end{proof}

\begin{theorem}[Distance of the explicit realization]
\label{thm:explicit-distance}
Let $d_X^{\rm in},d_Z^{\rm in}$ be the distances of the input code,
$w_X,w_Z$ its largest $X$- and $Z$-check weights, and
\begin{equation}
 \eta_X=\max\{1,\lfloor w_X/2\rfloor\},\qquad
 \eta_Z=\max\{1,\lfloor w_Z/2\rfloor\}.
 \label{eq:eta}
\end{equation}
The explicit realization has
\begin{equation}
 d_X\ge(L_x+1)\left\lceil\frac{d_X^{\rm in}}{\eta_X}\right\rceil,\qquad
 d_Z\ge L_z\left\lceil\frac{d_Z^{\rm in}}{\eta_Z}\right\rceil,
 \label{eq:explicit-distance}
\end{equation}
and, from the slab representatives of a minimum-weight input logical,
$d_X\le(L_x+1)d_X^{\rm in}+s\,m_Zn_{\rm in}$ and
$d_Z\le L_zd_Z^{\rm in}+s\,m_Xn_{\rm in}$.
For a balanced good input family with bounded check weight,
$d_X,d_Z=\Theta(N^2)$.
\end{theorem}
\begin{proof}
Let $O$ be a nontrivial $X$-type logical.  By Theorem~\ref{thm:slab-resolved}
the $\widetilde X(x;z_0)$ represent every $X$ class.  Hence $O$ is equivalent to
some $\widetilde X(x;z_0)$ with $x\in\ker H_Z$ outside the row space of $H_X$,
and $\langle O,\widetilde Z(z;x_0)\rangle=x\cdot z$ for every $z\in\ker H_X$ and
every column $x_0$.  Fix $x_0$.  The support of $\widetilde Z(z;x_0)$ is a union
of disjoint pieces lying in the plane $x=x_0$: the data column of $D_q$ when
$z_q=1$ and the column-$x_0$ segment $t$ of $A_i$ when
$r^{(i)}_t=\sum_{h\le t}z_{q_h}=1$.  Let $a_q$ and $b_{i,t}$ be the parities of
$O$ on these pieces.  Then
\begin{align*}
 \langle O,\widetilde Z(z;x_0)\rangle&=\sum_q z_qa_q+\sum_{i,t}r^{(i)}_tb_{i,t}
 =z\cdot v(x_0),\\
 v(x_0)&=\sum_q a_q e_q+\sum_{i,t}b_{i,t}\,\pi_{i,t},
\end{align*}
where $\pi_{i,t}$ is the indicator of the \emph{prefix}
$\{q^{(X_i)}_1,\ldots,q^{(X_i)}_t\}$ of check $X_i$.  Since
$z\cdot v(x_0)=z\cdot x$ for all $z\in\ker H_X$, the vector $v(x_0)$ lies in
$x+\operatorname{row}H_X$.  For a check of weight $k$, the prefix $\pi_{i,t}$
and the complementary suffix $\pi_{i,t}+X_i$ differ by the row $X_i$ of $H_X$,
and the shorter of the two has at most $\min\{t,k-t\}\le\lfloor k/2\rfloor$
entries.  Replace every occupied prefix by its shorter side:
\begin{equation*}
 v'(x_0)=\sum_q a_q e_q+\sum_{i,t}b_{i,t}\,\pi'_{i,t},\qquad
 \pi'_{i,t}\in\{\pi_{i,t},\pi_{i,t}+X_i\}.
\end{equation*}
This adds a sum of rows of $H_X$, so $v'(x_0)\in x+\operatorname{row}H_X$ is
still a nontrivial $X$ logical of the input code and $|v'(x_0)|\ge d_X^{\rm in}$.
Each nonzero $a_q$ contributes one entry of $v'(x_0)$ and each nonzero
$b_{i,t}$ at most $\eta_X$ entries.  Therefore the number of pieces of odd
parity is an integer of at least $d_X^{\rm in}/\eta_X$, hence at least
$\lceil d_X^{\rm in}/\eta_X\rceil$, and each such piece contains a qubit of
$O$.  The planes $x=x_0$, $0\le x_0\le L_x$, are disjoint.  Summing the integer
bound over them gives $|O|\ge(L_x+1)\lceil d_X^{\rm in}/\eta_X\rceil$.  The $Z$
bound is the same argument with the layers of $z$-edges at the heights
$0\le z_0<L_z$, the $X$ slabs, and the prefixes of the $Z$ checks.  The upper
bounds count the data strings of a minimum-weight input logical and at most
$s\,n_{\rm in}$ backbone edges per check.  For balanced good inputs,
$L_x,L_z=\Theta(N)$ and $d^{\rm in}=\Theta(N)$.
\end{proof}

The argument lifts the input distance through the complete ports of
Theorem~\ref{thm:slab-resolved}.  Each of the $\Theta(N)$ disjoint planes of one
orientation must meet the operator in pieces whose parities spell a nontrivial
input logical, and hence in at least $\lceil d^{\rm in}/\eta\rceil$ qubits.  Two
features give the constant.  First, a backbone piece represents a prefix of a
check, which may be exchanged for the complementary suffix modulo that check.
A piece therefore costs at most half a check weight.  Second, the count of occupied
pieces is rounded up in each plane before summing over planes.  The script
\texttt{distance\_lower\_bound\_check.py} checks each step on every input of
Table~\ref{tab:slab-certificate} up to $n_{\rm in}=15$.  Every basis slab is
exactly the union of the pieces used above, lies in its own plane or layer, and
obeys the upper bound ($1010$ slabs).  The script also tests random
representatives (slab operators times random stabilizers) at every column and
height ($3858$ cases).  In all of them, both $v(x_0)$ and its shortest-side
replacement $v'(x_0)$ land in the right coset, $|v'(x_0)|$ is at most $\eta$
times the number of occupied pieces, and that number is at least
$\lceil d^{\rm in}/\eta\rceil$.  The script also compares
Eq.~\eqref{eq:explicit-distance} with the exact distances of
Table~\ref{tab:explicit-distance}.  For the inputs $[[4,2,2]]$ and $[[6,4,2]]$
($d^{\rm in}=2$, $\eta=2$ and $3$) the bound is $d_X\ge L_x+1$,
$d_Z\ge L_z$, and it equals the exact distance in every instance.  At $s=5$
the search with CP-SAT (a constraint-programming solver) stopped at the
brackets $10$--$11$ and $9$--$10$; the theorem closes them: $d_X=11$ and
$d_Z=10$.  For the Steane $[[7,1,3]]$ input at $s=2$ ($n=1792$, $\eta=2$) the bound is $d_X\ge18$ and $d_Z\ge16$.  Two hours of CP-SAT per sector without further constraints bracket $d_X$ between $14$ and $20$ and $d_Z$ between $14$ and $19$ (\texttt{run\_distances.py} in \nolinkurl{scaling_campaign/campaign/}, \nolinkurl{numerical/scaling_campaign/code_distance.csv}).  We then add the inequality proved above as a valid constraint: every nontrivial $X$ logical has at least $\lceil d_X^{\rm in}/\eta_X\rceil=2$ qubits in every plane $x=x_0$, and every nontrivial $Z$ logical at least $2$ in every layer of $z$-edges.  With this constraint CP-SAT closes both brackets within minutes: $d_X=20$ and $d_Z=19$, each attained by an explicit logical operator.  The search is \texttt{slabaudit\_steane\_search.py} in \nolinkurl{numerical/explicit_distance_audit/}, which rebuilds the realization independently of \texttt{layer\_code\_explicit.py}.  The script \texttt{slabaudit\_extra.py} in the same directory checks that the two constructions have identical qubit and check sets on the $[[4,2,2]]$, $[[6,4,2]]$, Steane and repetition-code instances (\texttt{slabaudit\_extra\_results.json}).  These values are exact given Theorem~\ref{thm:explicit-distance}, whose inequality the search uses.  For this distance-three input the bound is therefore not tight ($18<20$, $16<19$).  It is not tight for the repetition-code input $[3,1,3]$ either (only $Z$ checks, $s=2$, $n=68$: bound $21$, exact $d_X=23$).

\paragraph{Piece number and the order of the data sheets.}
The proof of Theorem~\ref{thm:explicit-distance} gives more than Eq.~\eqref{eq:explicit-distance}.  In each plane $x=x_0$ the odd pieces sum to $v(x_0)$, a nontrivial $X$ logical of the input code, where each piece is a unit vector $e_q$ or a prefix $\pi_{i,t}$ of an $X$ check.  Let the \emph{piece number} $\mu_X$ be the smallest number of such vectors whose sum is a nontrivial $X$ logical of the input code, and define $\mu_Z$ in the same way with the prefixes of the $Z$ checks.  Then
\begin{equation}
 d_X\ge(L_x+1)\,\mu_X,\qquad d_Z\ge L_z\,\mu_Z, \tag{P7a} \label{eq:piece-number}
\end{equation}
and $\mu_X\ge\lceil d_X^{\rm in}/\eta_X\rceil$, $\mu_Z\ge\lceil d_Z^{\rm in}/\eta_Z\rceil$, by replacing each prefix by its shorter side as in the proof.  The prefixes, and hence $\mu_X$, $\mu_Z$, $n$ and the distance, depend on the order in which the data sheets are laid out; Theorem~\ref{thm:slab-resolved} holds for every order.  The order matters for inputs whose checks are heavy compared with their distance.  For the band code $[[6,2,2]]$ of Sec.~\ref{sec:two-block-routed} at $s=2$, the default order gives $n=720$ and exact $(d_X,d_Z)=(7,6)$; the order $0,2,1,4,3,5$ gives $n=816$, the same largest check weight $6$, and exact $(d_X,d_Z)=(16,14)$.  For Shor's $[[9,1,3]]$ code, the default order gives $n=2144$ and $d_X=15$ exactly, with $\mu_X=1$.  The interleaved order $0,3,6,1,4,7,2,5,8$ gives $n=2640$, largest check weight $6$ instead of $5$, and $\mu_X=3$, so $d_X\ge45$ by Eq.~\eqref{eq:piece-number}; CP-SAT with the per-plane form of this inequality brackets $46\le d_X\le55$.  These instances are built with \texttt{layer\_code\_explicit.py}; the distances are computed by \texttt{sheet\_order\_distance.py} in \nolinkurl{revision_checks/v21/} (\texttt{sheet\_order\_check.csv}).  The resource estimate and the threshold construction use the default order; an order chosen to maximize $\mu_X$ and $\mu_Z$ changes only their constants.

\begin{table}[t]
\caption{Code-capacity distances of the explicit realization
(\texttt{explicit\_layer\_code\_distance.py}).  The upper bound is an explicit
undetectable logical found by Stim's search.  The lower bound is proved with
CP-SAT.  The last two columns give the bound of
Theorem~\ref{thm:explicit-distance}.  At $s=5$ the CP-SAT bounds are $10$ and
$9$, and the theorem supplies the matching lower bounds ($^\dagger$).  $^\ddagger$The $[[4,1,2]]$ input has only weight-two $X$ checks, $H_X=\{1100,0011\}$ and $H_Z=\{1111\}$, so its realization has no middle incidences in the $X$ checks; there $L_x=4$ and $L_z=6$, and both distances are proved by CP-SAT without the theorem's inequality (\texttt{sheet\_order\_distance.py} in \nolinkurl{revision_checks/v21/}).}
\label{tab:explicit-distance}
\centering
\small
\begin{tabular}{@{}lrrrrrrr@{}}
\toprule
Input & $s$ & $n$ & $L_x=L_z$ & $d_X$ & $d_Z$ & \multicolumn{2}{c}{Eq.~\eqref{eq:explicit-distance}} \\
\midrule
$[[4,2,2]]$ & 2 & 224 & 4 & 5 & 4 & 5 & 4 \\
$[[4,2,2]]$ & 3 & 504 & 6 & 7 & 6 & 7 & 6 \\
$[[4,2,2]]$ & 4 & 896 & 8 & 9 & 8 & 9 & 8 \\
$[[4,2,2]]$ & 5 & 1400 & 10 & $11^\dagger$ & $10^\dagger$ & 11 & 10 \\
$[[6,4,2]]$ & 2 & 352 & 4 & 5 & 4 & 5 & 4 \\
$[[6,4,2]]$ & 3 & 792 & 6 & 7 & 6 & 7 & 6 \\
$[[6,4,2]]$ & 4 & 1408 & 8 & 9 & 8 & 9 & 8 \\
$[[4,1,2]]^\ddagger$ & 2 & 304 & 4/6 & 12 & 6 & 10 & 6 \\
\bottomrule
\end{tabular}
\end{table}

\begin{lemma}[Symplectic correspondence]
\label{lem:slab-symplectic-resolved}
For the representatives of Theorem~\ref{thm:slab-resolved},
$\langle\widetilde X(a;z_0),\widetilde Z(b;x_0)\rangle=a\cdot b\pmod 2$ for
all heights and columns.
\end{lemma}
\begin{proof}
This is item (3) of Theorem~\ref{thm:slab-resolved}.
\end{proof}

\paragraph{Why the slab theorem is the bottleneck.}
The middle-junction relation $p_{t-1}+p_t+x_{q_t}=0$ is the nontrivial local
move.  It lets backbone parity cross an unselected data sheet ($110$) without
creating a companion string.  If a realization enforces only the all-equal relation $p_{t-1}=p_t=x_{q_t}$ at middle junctions, a string-and-backbone slab operator must take one value of $x$ on the whole support of every $Z$ check.  A general logical then has no such slab representative.  The single-chart transcription, which has this relation, also encodes the wrong number of qubits on every input tested (Sec.~\ref{sec:certificate}).  This second statement is a finite computation, not a theorem.

\subsection{Relation to the published junction cells}
\label{app:source-trace}

\paragraph{Condensation data.}
WB specify each line junction by condensed anyon generators.  For the first
$\hat z$ junction, with $m$-occupations $(p,x_L,x_R)$ of the check sheet and
the two sides of the data sheet, the condensed $e$ generators
$e_{C}e_{D_1}$ and $e_{D_1}e_{D_2}$ give, by trivial braiding,
\begin{equation}
 G_{\rm end}=\begin{bmatrix}1&1&0\\0&1&1\end{bmatrix},
 \label{eq:source-end}
\end{equation}
and for a through-going data string ($x_L=x_R$) the relation
$H_{\rm end}=[1\;1]$.  For a middle junction with occupations
$(p_L,p_R,x_L,x_R)$ the generators $e_{C_1}e_{C_2}e_{D_1}$ and
$e_{D_1}e_{D_2}$ give
\begin{equation}
 G_{\rm mid}=\begin{bmatrix}1&1&1&0\\0&0&1&1\end{bmatrix},
 \label{eq:source-mid}
\end{equation}
and $H_{\rm mid}=[1\;1\;1]$.  Thus
\begin{align}
 H_{\rm end}&=\begin{bmatrix}1&1\end{bmatrix}, &
 \ker H_{\rm end}&=\{00,11\},\nonumber\\
 H_{\rm mid}&=\begin{bmatrix}1&1&1\end{bmatrix}, &
 \ker H_{\rm mid}&=\{000,110,101,011\}.
 \label{eq:H-end}
\end{align}
The $X$-check junctions are the $X\leftrightarrow Z$ duals.  The condensed
anyons of the explicit junctions (Table~\ref{tab:explicit-junctions}) are
exactly these data.  At a middle $\hat z$ junction they arise as follows.  $Z$
on the two data edges across the line passes through the star
($e_{D_1}e_{D_2}$).  $Z$ on the two $C$ edges across the line leaves one
violation of the data star, which carries $c_y$ ($e_{C_1}e_{C_2}e_D$).  $X$ on
the $C$ line edge flips the two $C$ faces beside it ($m_{C_1}m_{C_2}$, the
$110$ pass-through).  $X$ on the data line edge flips the two data faces and
the $+y$ $C$ face ($m_{C_2}m_{D_1}m_{D_2}$).  The first and last junctions,
where $C_j$ shares the data line, condense all $e$ pairs and
$m_Cm_{D_1}m_{D_2}$.  Each set generates a Lagrangian subgroup of the four
(three) incident half-sheets.

\paragraph{The single-chart transcription (negative control).}
We transcribe WB Sec.~VI~B items 3--8 into one unit-cubic chart
(Table~\ref{tab:wb-support}).  In this transcription the check sheet and the
data sheet share the line edges, and every junction star is the union of the
two sheet stars.  Glued, these cells form the plain union of the sheets.  At a
middle junction the plain union condenses every $e$ pair and only the fourfold
$m$ product.  A slab operator must then satisfy $p_{t-1}=p_t=x_{q_t}$: the
all-equal relation $\{000,111\}$, not $\ker H_{\rm mid}$.  The complete
single-chart codes do not encode $K$ qubits (Table~\ref{tab:slab-certificate}),
which makes the transcription a useful negative control.  The transcription's
``novel'' $S^Z$ entries ($P^+_{yz}$ at middle $\hat z$ cells, $P^+_{xz}$ at
$\hat x$ cells) are exactly the faces that carry the other sheet's line edge in
the explicit realization.  This suggests that the published cells use two
sheets with distinct line qubits, as the explicit realization does.  We do not
claim literal identity with the published drawings.  The theorem above is
stated for the explicit realization, whose complete check matrices are
generated by \texttt{layer\_code\_explicit.py}.

\begin{table*}[t]
\caption{Single-chart unit-cubic transcription of the ``novel'' WB Sec.~VI~B
line-junction checks.  It is kept as the negative control of
Sec.~\ref{sec:certificate}; the explicit realization of
Sec.~\ref{sec:explicit-realization} replaces it.  A dash means that no
additional check of that type is listed.}
\label{tab:wb-support}
\renewcommand{\arraystretch}{1.12}
\scriptsize
\begin{tabular}{@{}c p{2.3cm} p{6.0cm} p{5.6cm}@{}}
\toprule
Source item & Cell & Novel $S^X$ support & Novel $S^Z$ support \\
\midrule
3 & first $\hat z$ & $\{q_{x-},q_{x+},q_{y+},q_{z-},q_{z+}\}$ & --- \\
4 & middle $\hat z$ & $\{q_{x-},q_{x+},q_{y-},q_{y+},q_{z-},q_{z+}\}$ & $P_{yz}^{+}$ \\
5 & last $\hat z$ & $\{q_{x-},q_{x+},q_{y-},q_{z-},q_{z+}\}$ & --- \\
6 & first $\hat x$ & $\{q_{x-},q_{x+},q_{y+},q_{z-},q_{z+}\}$ & $P_{xz}^{+}$ \\
7 & middle $\hat x$ & $\{q_{x-},q_{x+},q_{y-},q_{y+},q_{z-},q_{z+}\}$ & $P_{xz}^{+}$ \\
8 & last $\hat x$ & $\{q_{x-},q_{x+},q_{y-},q_{z-},q_{z+}\}$ & $P_{xz}^{+}$ \\
\bottomrule
\end{tabular}
\end{table*}

\paragraph{Microscopic inputs.}
Table~\ref{tab:slab-inputs} lists every local input of
Theorem~\ref{thm:slab-resolved} and its status.

\begin{table*}[t]
\caption{Local inputs to Theorem~\ref{thm:slab-resolved} and their status.}
\label{tab:slab-inputs}
\scriptsize
\setlength{\tabcolsep}{3.0pt}
\renewcommand{\arraystretch}{1.18}
\begin{tabular}{@{}p{3.6cm}p{5.2cm}p{7.2cm}@{}}
\toprule
Input & Status & Where it is used \\
\midrule
Sheet surface codes and boundaries & Defined here (Sec.~\ref{sec:explicit-realization}) & Euler count, relation injectivity, slab strings \\
$Z$/$X$ line-junction rules & Defined here (Table~\ref{tab:explicit-junctions}); condensation data equal to WB's (Sec.~\ref{app:source-trace}) & Gluing forms, $k=K$ \\
Wall rules at crossing lines & Derived here (Lemma~\ref{lem:explicit-commute}); solvable iff input commutes & Commutation of all checks \\
$H_{\rm end}$, $H_{\rm mid}$ & Derived from WB condensation generators (Eqs.~\eqref{eq:source-end}--\eqref{eq:H-end}); realized by one face per incidence and height (Theorem~\ref{thm:slab-resolved}(1)) & Prefix recurrence \\
Prefix-parity assembly & Proved here (Eqs.~\eqref{eq:prefix-backbone}--\eqref{eq:local-prefix-parity}) & Every pure logical class \\
$k=K$ & Proved here (Proposition~\ref{prop:explicit-k}) & Completeness of the slab representatives \\
$d=\Theta(N^2)$ & Proved here (Theorem~\ref{thm:explicit-distance}); exact small-instance values in Table~\ref{tab:explicit-distance} & Architecture theorem only \\
Complete finite certificate & \texttt{slab\_gluing\_certificate.py} (Sec.~\ref{sec:certificate}) & Independent check of all of the above on finite inputs \\
\bottomrule
\end{tabular}
\end{table*}

\begin{lemma}[Interface inputs for the slab theorem]
\label{lem:interface-completeness}
Theorem~\ref{thm:slab-resolved} uses only the sheet definitions, the
junction and wall rules of Table~\ref{tab:explicit-junctions}, and
Proposition~\ref{prop:explicit-k}; it uses no property of the published
lattice drawings and no finite certificate.
\end{lemma}
\begin{proof}
Every step of the proof of Theorem~\ref{thm:slab-resolved} is a statement
about the checks meeting one layer of $z$-edges (or one column), and these
checks are listed in Table~\ref{tab:explicit-junctions}.
\end{proof}

\paragraph{Port separation and constant refinement.}
The gauging construction of Sec.~\ref{sec:gauging} maps distinct port qubits
to distinct grid vertices.  At most two qubits share a lattice edge
(Lemma~\ref{lem:wb-cell-locality}), so a grid of twice the lattice resolution
separates them.  This changes the grid constants and the port thickness $t$ by
$O(1)$.  The two-block simulation of Sec.~\ref{sec:two-block} uses exactly this
map.  The slab theorem itself needs no refinement.  The stabilizer-equivalent
subdivisions below remain available for enlarging ordinary sheet regions.

\begin{lemma}[Constant subdivision refinement is stabilizer equivalent]\label{lem:constant-refinement}
Fix a refinement factor $c$.  Let $\mathcal S$ be the stabilizer group before refinement and let $\mathcal A_c$ be the product-state stabilizers of the new $|+\rangle$ and $|0\rangle$ edge qubits (a bounded number per cell).  A subdivision refinement by factor $c$, i.e.\ a composition of edge splits (an edge replaced by two edges in series) and face splits (a face cut into two faces by one new edge) in which every cell of the finite local catalog is refined in the same bounded way, admits a geometrically local Clifford circuit $U_c$ of depth and light-cone size depending only on $c$ and the finite local catalog such that
\begin{equation*}
 \mathcal S_{\rm ref}=U_c(\mathcal S\otimes\mathcal A_c)U_c^\dagger .\tag{R1}
\end{equation*}
Consequently the encoded logical dimension is exactly unchanged.  If $s_c$ bounds the Pauli light-cone size of both $U_c$ and $U_c^\dagger$, then
\begin{equation*}
 \frac{d}{s_c}\le d_{\rm ref}\le s_c d .\tag{R2}
\end{equation*}
\end{lemma}
\begin{proof}
For an edge split, add $a$ in $|+\rangle$ and apply $U_E=\mathrm{CNOT}_{a\to q}$, so that $X_a\mapsto X_aX_q$ and $Z_q\mapsto Z_aZ_q$.  The first image is the new degree-two star, and every face containing $q$ acquires $Z_aZ_q$.  For a face split along paths $P_1,P_2$, add $a$ in $|0\rangle$ and apply $\prod_{q\in P_1}\mathrm{CNOT}_{q\to a}$, so that $Z_a\mapsto Z_aZ(P_1)$ and the two refined faces are generated.  In the $X$ sector each endpoint star of $P_1$ acquires $X_a$.  Bounded-degree moves are colored into $O_c(1)$ layers.  Local Clifford equivalence with initialized ancillas preserves $K$, and light cones give (R2).
\end{proof}

\subsection{Symplectic overlap of transverse logical ports}
\label{sec:symplectic-overlap}
The fixed slabs give more than local representatives.  They also give a
quantitative constraint on how two logical polarizations, the pure-$X$ and the
pure-$Z$ logical classes, can overlap.  For an $[[n,K]]$
CSS code, let
\begin{align}
 \mathcal L_X&=\ker H_Z/\operatorname{row}H_X,\\
 \mathcal L_Z&=\ker H_X/\operatorname{row}H_Z,
\end{align}
so $\dim\mathcal L_X=\dim\mathcal L_Z=K$ and the physical dot product induces
a perfect bilinear commutation pairing
$\langle\cdot,\cdot\rangle:\mathcal L_X\times\mathcal L_Z\to\mathbb F_2$.
For a physical region $R$, let $\mathcal X(R)\subseteq\mathcal L_X$ and
$\mathcal Z(R)\subseteq\mathcal L_Z$ be the logical classes that have,
respectively, pure-$X$ and pure-$Z$ representatives supported in $R$.  Set
\begin{equation}
 g_X(R)=\dim\mathcal X(R),\qquad g_Z(R)=\dim\mathcal Z(R).
 \label{eq:gxgz-def}
\end{equation}
For two regions $A,B$, write
\begin{equation}
 r(A,B)=\rank\!\left(\langle\cdot,\cdot\rangle
 \big|_{\mathcal X(A)\times\mathcal Z(B)}\right).
 \label{eq:overlap-rank-def}
\end{equation}

\begin{theorem}[Overlap-corrected CSS cleaning inequality]
\label{thm:overlap-cleaning}
For every pair of physical regions $A,B$ in an $[[n,K]]$ CSS stabilizer code,
\begin{equation}
 \max\{0,g_X(A)+g_Z(B)-K\}\le r(A,B)\le |A\cap B|,
 \label{eq:overlap-rank-sandwich}
\end{equation}
and therefore
\begin{equation}
 g_X(A)+g_Z(B)\le K+|A\cap B|.
 \label{eq:overlap-cleaning}
\end{equation}
\end{theorem}

\begin{proof}
Put $C=A\cap B$, $a=g_X(A)$, and $b=g_Z(B)$.  Choose bases of the two
supported logical spaces and pure representatives $x_i\subseteq A$ and
$z_j\subseteq B$.  Their logical commutation matrix has entries
$M_{ij}=x_i\cdot z_j$.  Outside $C$ at least one factor vanishes.  So if
$X_C\in\mathbb F_2^{a\times|C|}$ and
$Z_C\in\mathbb F_2^{b\times|C|}$ collect the restrictions, then
$M=X_CZ_C^T$ and hence $r(A,B)=\rank M\le|C|$.

For the lower bound, put $U=\mathcal X(A)$ and $V=\mathcal Z(B)$.  The kernel
of the restricted pairing map $U\to V^*$ is $U\cap V^\perp$.  Because the full
$X/Z$ logical pairing is nondegenerate, $\dim V^\perp=K-b$, and therefore
\begin{equation*}
 r(A,B)=a-\dim(U\cap V^\perp)\ge a-(K-b)=a+b-K.
\end{equation*}
Combining this with nonnegativity gives Eq.~\eqref{eq:overlap-rank-sandwich},
and the upper and lower bounds together give Eq.~\eqref{eq:overlap-cleaning}.
\end{proof}

For $B=A^c$ the overlap penalty vanishes.  The usual stabilizer cleaning lemma sharpens the resulting inequality to the familiar complementary-region identity in the appropriate logical sectors \cite{HaahPreskillTradeoff}.  The cleaning lemma says that, for a region that supports no nontrivial logical operator, every logical operator can be multiplied by a stabilizer so that it avoids that region.  Equation~\eqref{eq:overlap-cleaning} is useful here because it applies to arbitrary overlapping regions.

\begin{theorem}[Port-packing inequality]
\label{thm:port-packing}
Let $A_1,\ldots,A_r$ and $B$ be physical regions of an $[[n,K]]$ CSS code.  Suppose each physical qubit belongs to at most $c$ of the regions $A_i$.  Then
\begin{equation}
 \sum_{i=1}^r g_X(A_i)
 \le r\bigl(K-g_Z(B)\bigr)+c|B| .
 \label{eq:port-packing-general}
\end{equation}
If $B$ is a complete pure-$Z$ port, $g_Z(B)=K$, this reduces to
\begin{equation}
 \sum_{i=1}^r g_X(A_i)\le c|B| .
 \label{eq:port-packing-complete}
\end{equation}
For pairwise-disjoint $A_i$, $c=1$.  If in addition every $A_i$ is a complete pure-$X$ port, then
\begin{equation}
 rK\le |B| .
 \label{eq:port-packing-complete-ports}
\end{equation}
The $X\leftrightarrow Z$ statement holds by duality.
\end{theorem}

\begin{proof}
Apply Theorem~\ref{thm:overlap-cleaning} to each pair $(A_i,B)$:
\begin{equation*}
 g_X(A_i)\le K-g_Z(B)+|A_i\cap B|.
\end{equation*}
Summing and counting the intersections qubit by qubit gives
\begin{equation*}
 \sum_i |A_i\cap B|
 =\sum_{q\in B}\#\{i:q\in A_i\}\le c|B|,
\end{equation*}
which proves Eq.~\eqref{eq:port-packing-general} and its special cases.
\end{proof}

The complete-$B$ case also has a direct proof that does not rely on choosing mutually compatible representatives.  Put $U_i=\mathcal X(A_i)$ and $C_i=A_i\cap B$.  Choose a basis of $U_i$, choose one pure-$X$ representative supported in $A_i$ for each basis vector, and extend linearly.  Restricting this representative map to $C_i$ gives
\begin{equation*}
 \rho_i:U_i\longrightarrow \mathbb F_2^{C_i}.
\end{equation*}
If $\rho_i(u)=0$, the chosen representative of $u$ is disjoint from $B$.  Because $g_Z(B)=K$, every pure-$Z$ logical class has a representative in $B$, so $u$ commutes with the entire $Z$-logical space.  Nondegeneracy of the CSS logical pairing forces $u=0$.  Thus $\rho_i$ is injective and $g_X(A_i)\le |C_i|$.  Summing gives Eq.~\eqref{eq:port-packing-complete} directly.

\begin{theorem}[Symplectic crossbar bound]
\label{thm:symplectic-crossbar}
Let $A_1,\ldots,A_{r_X}$ and $B_1,\ldots,B_{r_Z}$ be physical regions of an
$[[n,K]]$ CSS code.  Suppose each physical qubit belongs to at most $c_X$ of
the regions $A_i$ and at most $c_Z$ of the regions $B_j$.  Put
$a_i=g_X(A_i)$ and $b_j=g_Z(B_j)$.  Then
\begin{equation}
 \sum_{i=1}^{r_X}\sum_{j=1}^{r_Z}
 \max\{0,a_i+b_j-K\}
 \le \sum_{i=1}^{r_X}\sum_{j=1}^{r_Z} r(A_i,B_j)
 \le c_Xc_Z n .
 \label{eq:crossbar-general}
\end{equation}
In particular, if every $A_i$ is a complete pure-$X$ port and every $B_j$
is a complete pure-$Z$ port, then
\begin{equation}
 r_Xr_ZK\le c_Xc_Z n.
 \label{eq:crossbar-complete}
\end{equation}
For pairwise-disjoint families, $c_X=c_Z=1$ and hence
\begin{equation}
 r_Xr_ZK\le n.
 \label{eq:crossbar-disjoint}
\end{equation}
\end{theorem}

\begin{proof}
Theorem~\ref{thm:overlap-cleaning} gives, for every pair $(i,j)$,
\begin{equation*}
 \max\{0,a_i+b_j-K\}\le r(A_i,B_j)\le |A_i\cap B_j|.
\end{equation*}
For a physical qubit $q$, set
$\mu_X(q)=\#\{i:q\in A_i\}$ and $\mu_Z(q)=\#\{j:q\in B_j\}$.  Summing the
intersection sizes and then counting qubitwise gives
\begin{equation*}
 \sum_{i,j}|A_i\cap B_j|
 =\sum_q \mu_X(q)\mu_Z(q)
 \le c_Xc_Zn,
\end{equation*}
which proves Eq.~\eqref{eq:crossbar-general}.  The complete-port and
disjoint-family statements follow immediately.
\end{proof}

\begin{definition}[CSS symplectic-overlap number]
\label{def:chi-xz}
Define
\begin{equation}
 \chi_{XZ}(Q)=\min_{\substack{A,B:\\ g_X(A)=K,\;g_Z(B)=K}}|A\cap B|.
 \label{eq:chi-xz}
\end{equation}
Thus $\chi_{XZ}$ is the smallest physical intersection through which a complete pure-$X/Z$ logical polarization can realize its full commutation pairing.  Theorem~\ref{thm:overlap-cleaning} gives
\begin{equation}
 \chi_{XZ}(Q)\ge K.
 \label{eq:chi-lower}
\end{equation}
\end{definition}

\begin{corollary}[Layer-code crossbar saturation and transverse rank]
\label{cor:layer-port-packing}
For the explicit realization of a balanced good input family ($K,d_X^{\rm in},d_Z^{\rm in},m_X,m_Z=\Theta(N)$, bounded check weight), choose
$r_X=\Theta(N)$ pairwise-disjoint complete $X$ slabs
$A_1,\ldots,A_{r_X}$ and $r_Z=\Theta(N)$ pairwise-disjoint complete $Z$ slabs
$B_1,\ldots,B_{r_Z}$.  Then, for every $i,j$,
\begin{align}
 r_XK&\le |B_j|=\Theta(N^2)=\Theta(K^2),
 \label{eq:layer-port-pack}\\
 r(A_i,B_j)&=K,\qquad |A_i\cap B_j|=\Theta(K),
 \label{eq:layer-crossing-rank}
\end{align}
and the full two-polarization family obeys
\begin{equation}
 r_Xr_ZK\le n=\Theta(N^3)=\Theta(K^3),
 \qquad r_Xr_ZK=\Theta(n).
 \label{eq:layer-crossbar-saturation}
\end{equation}
Thus the symplectic crossbar bound is saturated up to constants.  The
$r_Xr_Z=\Theta(K^2)$ crossings are pairwise disjoint, each carries the full
logical commutation rank $K$, and together they occupy $\Theta(n)$ physical
qubits.  Moreover,
\begin{equation}
 \chi_{XZ}(Q_N)=\Theta(K)=\Theta(N)=\Theta(n/d).
 \label{eq:layer-chi}
\end{equation}
\end{corollary}

\begin{proof}
Corollary~\ref{cor:uniform-gap-slabs} supplies both pairwise-disjoint slab
families.  Fix $j$.  Equation~\eqref{eq:port-packing-complete-ports} gives
$r_XK\le |B_j|$.  A constant-thickness slab across a bounded-aspect
three-dimensional block has $|B_j|=O(N^2)$ by bounded local density.  Since
$r_X=\Theta(N)$ and $K=\Theta(N)$, the bounds match.

For one crossing $C_{ij}=A_i\cap B_j$,
Theorem~\ref{thm:overlap-cleaning} gives $r(A_i,B_j)\ge K$, while the pairing
rank cannot exceed $K$.  Hence $r(A_i,B_j)=K$ and $|C_{ij}|\ge K$.
Geometrically $C_{ij}$ is a constant-cross-section tube of length $O(N)$, so
$|C_{ij}|=O(N)=O(K)$ and therefore $|C_{ij}|=\Theta(K)$.
Theorem~\ref{thm:symplectic-crossbar} gives $r_Xr_ZK\le n$.  Both sides scale
as $\Theta(N^3)$, which proves Eq.~\eqref{eq:layer-crossbar-saturation}.  If
$(i,j)\ne(i',j')$, then either $A_i\cap A_{i'}=\varnothing$ or
$B_j\cap B_{j'}=\varnothing$, so the corresponding crossings are disjoint.
Summing their $\Theta(K)$ sizes gives $\Theta(N^3)=\Theta(n)$.  Finally the
same single-pair argument gives $\chi_{XZ}=\Theta(K)$, and
$n/d=\Theta(N)$.
\end{proof}

\paragraph{Rate--addressability consequence.}
For pairwise-disjoint complete port families, write $R=K/n$ for the code
rate.  Equation~\eqref{eq:crossbar-disjoint} can then be written as
\begin{equation}
 Rr_Xr_Z\le1.
 \label{eq:rate-addressability}
\end{equation}
Thus if $r_X,r_Z=\Omega(K)$ then $n=\Omega(K^3)$.  The layer-code family built from balanced good inputs has $r_X,r_Z=\Theta(K)$ and $n=\Theta(K^3)$.  Its physical-qubit
scaling is therefore asymptotically optimal among CSS families that must provide
$\Theta(K)$ pairwise-disjoint complete ports in each logical polarization.
Conversely, a constant-rate CSS family must have $r_Xr_Z=O(1)$ for such
disjoint complete ports.

\paragraph{Mobility--interface tradeoff.}
The same counting argument works in any dimension.  If a $D$-dimensional CSS family of linear size $L$ has $r(L)$ pairwise-disjoint complete $X$ ports and a complete $Z$ region of size $O(L^{D-1})$, then
\begin{equation}
 K(L)=O\!\left(\frac{L^{D-1}}{r(L)}\right).
 \label{eq:mobility-interface}
\end{equation}
So $r(L)=\Omega(L)$ implies $K=O(L^{D-2})$.  For $D=3$ the layer-code family has $r=\Theta(N)$ and $K=\Theta(N)$, so it saturates this scaling.  This is a mobility/interface constraint, not a stronger replacement for the usual distance-based Bravyi--Poulin--Terhal (BPT) tradeoff.

\begin{figure*}[t]
\centering
\includegraphics[width=0.95\textwidth]{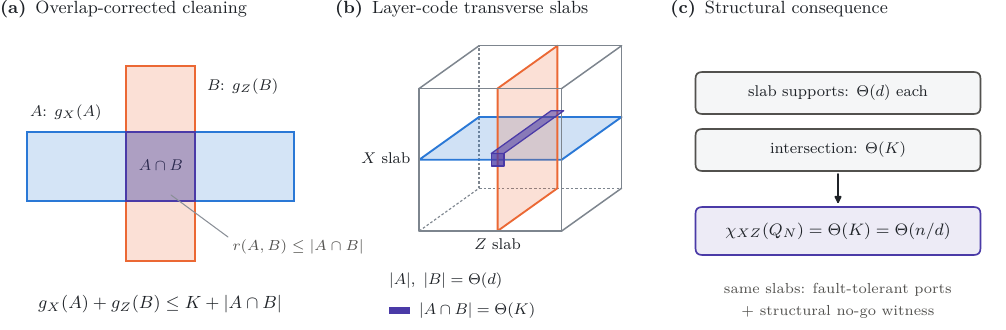}
\caption{Symplectic overlap of transverse logical ports.  \textbf{(a)} General CSS overlap-cleaning picture.  Suppose region $A$ supports $g_X(A)$ pure-$X$ logical classes and region $B$ supports $g_Z(B)$ pure-$Z$ logical classes.  The physical overlap then constrains the commutation they realize, giving $g_X(A)+g_Z(B)\le K+|A\cap B|$.  Any complete pure-$X$/pure-$Z$ polarization pair therefore obeys $\chi_{XZ}(Q)\ge K$.  \textbf{(b)} In a layer code, the fixed $X$ and $Z$ slabs are both of size $\Theta(d)$ and intersect in a constant-cross-section tube of size $\Theta(K)$.  \textbf{(c)} The native slab pair is therefore efficient in both support size and overlap size.  It attains $\chi_{XZ}(Q_N)=\Theta(K)=\Theta(n/d)$, and it also serves as the local logical port structure used by the fault-tolerance architecture.}
\label{fig:symplectic-overlap}
\end{figure*}

Figure~\ref{fig:symplectic-overlap} summarizes the pairwise overlap-cleaning mechanism and the layer-code scaling it enforces.  Theorem~\ref{thm:symplectic-crossbar} extends the same rank counting to the full two-polarization family.

Section~\ref{sec:supp-overlap} records extensions that the architecture theorem does not need: a sharp factor-of-two analog for arbitrary stabilizer codes, a symplectic rederivation of the Bravyi--Poulin--Terhal local-code tradeoff, the relation between $\chi_{XZ}$ and the price of a code, bipolar mobility--distance bounds and their exponent consequences, and the tile-code comparison.

\subsection{Repeated slabs, disjointness, and a shallow-unitary obstruction}
\label{sec:disjointness-obstruction}
\begin{figure*}[t]
\centering
\includegraphics[width=0.94\textwidth]{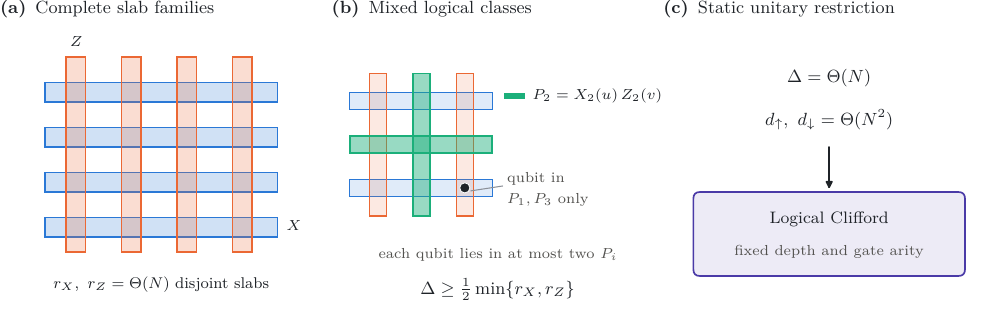}
\caption{From uniform slab mobility to a Clifford-only shallow-unitary obstruction.  \textbf{(a)} Every height (for $X$) and every transverse position (for $Z$) supports every pure logical class.  Balanced families therefore provide $\Theta(N)$ mutually disjoint $X$-slab regions and $\Theta(N)$ mutually disjoint $Z$-slab regions.  \textbf{(b)} For a logical Pauli coset $G=[X(u)Z(v)]$, taking the $i$th pure-$X$ and pure-$Z$ representatives gives $P_i=X_i(u)Z_i(v)$.  Any qubit can lie in at most one same-orientation slab of each type, so the family $\{P_i\}$ is $2$-disjoint.  \textbf{(c)} For balanced good inputs, $\Delta(Q_N)=\Theta(N)$ and $d_\uparrow,d_\downarrow=\Theta(N^2)$.  The Jochym-O'Connor--Kubica--Yoder criterion then implies that any fixed-depth bounded-arity code-preserving unitary on a sufficiently large static layer-code block is logical Clifford.}
\label{fig:slab-disjointness}
\end{figure*}

We next use the stronger uniform-gap statement in a different way.  The same
bipolar mobility (many pairwise-disjoint complete ports of both polarizations)
that saturates the crossbar bound also forces many low-overlap representatives
of every logical Pauli.  The result concerns a \emph{static} layer-code block and ordinary unitary circuits on its physical qubits.  It does not constrain adaptive measurements, injected resources, ancillas, or code deformation used later in the architecture.  Figure~\ref{fig:slab-disjointness} summarizes the geometric mechanism.  Many disjoint same-orientation slab ports give a growing disjointness invariant, which feeds directly into the Jochym-O'Connor--Kubica--Yoder shallow-circuit theorem.

For the single-qubit partition, let $\mathcal L$ be the set of nontrivial logical Pauli cosets.  Following Jochym-O'Connor, Kubica, and Yoder \cite{JochymDisjointness}, define
\begin{align}
 d_\downarrow&=\min_{G\in\mathcal L}d(G),&
 d_\uparrow&=\max_{G\in\mathcal L}d(G),
 \label{eq:minmax-distance}
\end{align}
where $d(G)$ is the minimum weight in the logical coset $G$.  A set of representatives of one $G$ is $c$-disjoint if each physical qubit lies in the support of at most $c$ representatives, and
\begin{align}
 \Delta_c(G)&=\frac{1}{c}\max\{|\mathcal A|:\mathcal A\subset G\text{ is $c$-disjoint}\},\nonumber\\
 \Delta&=\max_{c\ge1}\min_{G\in\mathcal L}\Delta_c(G).
 \label{eq:disjointness-def}
\end{align}

\begin{proposition}[Bipolar mobility lower-bounds disjointness]
\label{prop:mobility-disjointness}
Let an $[[n,K]]$ CSS code have $r_X$ pairwise-disjoint complete pure-$X$
ports and $r_Z$ pairwise-disjoint complete pure-$Z$ ports.  For the
single-qubit partition,
\begin{equation}
 \Delta(Q)\ge \frac12\min\{r_X,r_Z\}.
 \label{eq:mobility-disjointness}
\end{equation}
\end{proposition}

\begin{proof}
Put $r=\min\{r_X,r_Z\}$ and fix a nontrivial logical Pauli coset
$G=[X(u)Z(v)]$.  For $1\le i\le r$, choose a pure-$X$ representative
$X_i(u)$ in the $i$th $X$ port and a pure-$Z$ representative $Z_i(v)$ in
the $i$th $Z$ port; omit a factor when its polarization is trivial.
Set $P_i=X_i(u)Z_i(v)\in G$.  Each physical qubit occurs in at most one of
the $X_i$ and at most one of the $Z_i$, hence in at most two of the $P_i$.
The $P_i$ are distinct: in the mixed case $P_i=P_j$ would force the pure-$X$
operator $X_iX_j$ to equal the pure-$Z$ operator $Z_iZ_j$ up to phase, and
therefore both to be identity, contradicting disjoint nonempty supports for
$i\ne j$.  The pure cases are immediate.  Thus every nontrivial logical coset
has a $2$-disjoint set of size $r$, proving Eq.~\eqref{eq:mobility-disjointness}.
\end{proof}

\begin{theorem}[Layer-code disjointness and logical-weight symmetry]
\label{thm:layer-disjointness}
For the balanced good layer-code family considered in the architecture theorem (explicit realization, Theorem~\ref{thm:explicit-distance}), with the single-qubit partition,
\begin{equation}
 \Delta(Q_N)=\Theta(N),\qquad
 d_\downarrow=\Theta(N^2),\qquad
 d_\uparrow=\Theta(N^2).
 \label{eq:layer-disjointness-scaling}
\end{equation}
In particular $d_\uparrow/d_\downarrow=\Theta(1)$.
\end{theorem}
\begin{proof}
Corollary~\ref{cor:uniform-gap-slabs} gives $r_X,r_Z=\Theta(N)$ mutually
disjoint complete $X$- and $Z$-slab regions.  Proposition~\ref{prop:mobility-disjointness}
therefore gives $\Delta\ge\Omega(N)$.

For the reverse bound, Lemma~2 of Ref.~\cite{JochymDisjointness} proves $\Delta\le n_{\rm phys}/d_\uparrow$ for the single-qubit partition.  Every logical Pauli class has a representative obtained by multiplying one fixed $X$-slab representative and one fixed transverse $Z$-slab representative.  Bounded density and balanced block dimensions give this representative weight $O(N^2)$.  Hence $d_\uparrow=O(N^2)$.  Since $d_\downarrow$ is the ordinary code distance and the family has $d_\downarrow=\Theta(N^2)$, necessarily $d_\uparrow\ge d_\downarrow=\Omega(N^2)$, so $d_\uparrow=\Theta(N^2)$.  With $n_{\rm phys}=\Theta(N^3)$, the published upper bound gives $\Delta=O(N)$, completing the proof.
\end{proof}

\begin{corollary}[Fixed-depth bounded-arity native unitaries are Clifford]
\label{cor:shallow-clifford-only}
Fix constants $q,h<\infty$.  There is $N_0(q,h)$ such that, for every $N\ge N_0(q,h)$, any code-preserving logical unitary implemented on one static layer-code block by a $q$-local physical circuit of depth $h$ lies in the logical Clifford group.  The physical gates need not be geometrically local.  In particular, sufficiently large blocks admit no within-block transversal logical $T$ gate, and more generally no bounded-arity constant-depth within-block non-Clifford logical unitary.
\end{corollary}
\begin{proof}
Theorem~9 of Jochym-O'Connor, Kubica, and Yoder states that a $q$-local depth-$h$ circuit can implement only a level-$M$ Clifford-hierarchy logical unitary whenever
\begin{equation}
 d_\uparrow q^{(2^M-1)h}<d_\downarrow\Delta^{M-1}
 \label{eq:jky-shallow-condition}
\end{equation}
\cite{JochymDisjointness}.  Set $M=2$.  Theorem~\ref{thm:layer-disjointness} gives
\begin{equation}
 \frac{d_\uparrow q^{3h}}{d_\downarrow\Delta}=O(N^{-1})\longrightarrow0.
\end{equation}
Thus Eq.~\eqref{eq:jky-shallow-condition} holds for all sufficiently large $N$, and the induced logical unitary lies in the second level, the Clifford group.  Transversal unitaries are the special case $q=1,h=1$.  By contrast, the Bravyi--K\"onig geometric-locality theorem permits third-level logical gates in three dimensions in general \cite{BravyiKoenig}.  The stronger restriction here comes from the growing disjointness and does not assume geometric locality of the circuit.
\end{proof}

More generally, Proposition~\ref{prop:mobility-disjointness} and the same
Jochym-O'Connor--Kubica--Yoder criterion show that if
$m=\min\{r_X,r_Z\}$ and $d_\uparrow/d_\downarrow\le\rho$, then the sufficient
condition
\begin{equation}
 m>2\rho q^{3h}
 \label{eq:mobility-clifford-sufficient}
\end{equation}
forces every $q$-local depth-$h$ code-preserving logical unitary into the
Clifford group.  Thus growing two-polarization mobility does two things at
once: it supplies many measurement ports, and it strengthens the obstruction to
static shallow non-Clifford unitary gates.

Corollary~\ref{cor:uniform-gap-slabs} supplies the disjoint slab families used by this corollary.

\section{Slab certificate on complete check matrices}
\label{sec:certificate}

Theorem~\ref{thm:slab-resolved} and Proposition~\ref{prop:explicit-k} are
proved for arbitrary inputs.  The script \texttt{slab\_gluing\_certificate.py}
checks the same statements independently on complete finite codes, with
negative controls, that is, cases in which the tests must fail.  Every
computation is exact GF(2) linear algebra on the complete check matrices
produced by \texttt{layer\_code\_explicit.py}.  No check is omitted and no
boundary is treated as open.

\paragraph{Part B: complete codes.}
The script uses seven input codes (Table~\ref{tab:slab-certificate}), including
a code with $K=7$, the surface code, and two random hypergraph-product codes.
For each of them, and for spacings $s=2,3$ where feasible, it builds the
complete explicit realization and verifies the following: all checks commute;
the wall system of every crossing line is solved; $n-\#X-\#Z$ equals
$n_{\rm in}-m_X-m_Z$ and the relation spaces have the input dimensions (the two
steps of Proposition~\ref{prop:explicit-k}); and $k=K$.  The same inputs built
in the single-chart transcription give valid CSS codes, because a plain union
of sheets is a cell complex.  These codes have $k\neq K$ in every case.

\paragraph{Part C: gluing forms.}
The script writes the prefix operator as a sum of binary variables, one per
data string ($x_q$) and one per backbone segment ($p^{(j)}_t$), each standing
for a fixed edge set.  For every stabilizer, the script computes the linear
form in these variables given by its overlap parity.  It then compares the set
of nonzero forms with the first/middle/last relations of
Eq.~\eqref{eq:local-prefix-parity}.  In the explicit realization the forms are
exactly these relations, one face per incidence, at every height $z_0$ and,
dually, at every column $x_0$ (Theorem~\ref{thm:slab-resolved}(1)).  In the
single-chart transcription every middle incidence produces the two forms
$x_{q_t}+p_{t-1}$ and $x_{q_t}+p_t$, which together give the all-equal
relation.

\paragraph{Part D: exhaustive words, negative controls, and logical checks.}
For a single check of weight $2\le k\le6$ the script tries every incidence word
and every backbone assignment ($2^{2k-1}$ assignments).  In the explicit
realization the zero-syndrome assignments (those that violate no stabilizer)
are exactly the $2^{k-1}$ even words with their prefix backbones.  Every other
assignment, including odd words and every single-segment flip, violates at
least one stabilizer at the offending incidence.  In the single-chart
transcription only the constant words survive.  The logical checks cover every
input code, every basis vector of $\ker H_Z$ ($\ker H_X$), and every height
(column).  In all of them the slab operator commutes with every stabilizer,
stabilizer inputs map to stabilizers, the pairing with the dual slabs equals
the input pairing, and its rank is $K$.

\paragraph{Part E: point defects.}
Walls close exactly when the input checks commute.  The script tests five
pairs of one $X$ and one $Z$ check with overlaps $2,1,3,4,3$, built without the
CSS requirement.  The wall system is inconsistent for every odd overlap and
solvable for every even one, as Lemma~\ref{lem:explicit-commute} states.

\begin{table*}[t]
\caption{Complete-code certificate (\texttt{slab\_cert\_B\_complete\_codes.csv},
\texttt{slab\_cert\_C\_forms.csv}).  ``Forms'' counts heights (columns) at
which the nonzero gluing forms are exactly the prefix relations.  ``Ops''
counts slab operators, over all basis inputs and positions, that commute with
every stabilizer.  ``Rank'' is the rank of the $X$/$Z$ slab pairing.  The last
two columns are the single-chart transcription of the same input.}
\label{tab:slab-certificate}
\centering
\scriptsize
\setlength{\tabcolsep}{3.5pt}
\begin{tabular}{@{}lrrrrrrrrrr|rr@{}}
\toprule
Input & $s$ & $n$ & $K$ & $k$ & anticomm. & $X$ forms & $Z$ forms & $X$ ops & $Z$ ops & rank & $k$ (1-chart) & $X$ ops (1-chart) \\
\midrule
$[[4,2,2]]$ & 2 & 224 & 2 & 2 & 0 & 4/4 & 5/5 & 12/12 & 15/15 & 2 & 4 & 0/12 \\
$[[4,2,2]]$ & 3 & 504 & 2 & 2 & 0 & 6/6 & 7/7 & 18/18 & 21/21 & 2 & 4 & 0/18 \\
$[[6,4,2]]$ & 2 & 352 & 4 & 4 & 0 & 4/4 & 5/5 & 20/20 & 25/25 & 4 & 6 & 0/20 \\
$[[6,4,2]]$ & 3 & 792 & 4 & 4 & 0 & 6/6 & 7/7 & 30/30 & 35/35 & 4 & 6 & 0/30 \\
Steane $[[7,1,3]]$ & 2 & 1792 & 1 & 1 & 0 & 8/8 & 9/9 & 32/32 & 36/36 & 1 & 10 & 0/32 \\
Steane $[[7,1,3]]$ & 3 & 4032 & 1 & 1 & 0 & 12/12 & 13/13 & 48/48 & 52/52 & 1 & 10 & 0/48 \\
Hamming $[[15,7,3]]$ & 2 & 6600 & 7 & 7 & 0 & 10/10 & 11/11 & 110/110 & 121/121 & 7 & 29 & 0/110 \\
surface $[[13,1,3]]$ & 2 & 10314 & 1 & 1 & 0 & 14/14 & 15/15 & 98/98 & 105/105 & 1 & 15 & 0/98 \\
random HGP 1 & 2 & 10936 & 2 & 2 & 0 & 14/14 & 15/15 & 98/98 & 120/120 & 2 & 20 & 0/98 \\
random HGP 2 & 2 & 10512 & 2 & 2 & 0 & 14/14 & 15/15 & 98/98 & 120/120 & 2 & 18 & 0/98 \\
\bottomrule
\end{tabular}
\end{table*}

\paragraph{Rank criterion.}
For any finite CSS code, the following criterion decides whether a region
$S$ supports every pure logical class.  The certificate does not need it,
because it constructs the representatives, but the criterion remains a
convenient independent test.  Write $\rho_X=\rank H_X$, $\rho_Z=\rank H_Z$ and
$\overline S$ for the complement.  Then every pure-$X$ class has a
representative in $S$ if and only if
\begin{equation}
 |S|-\rank(H_Z|_S)-\rho_X+\rank(H_X|_{\overline S})=k,
 \label{eq:slab-rank-x}
\end{equation}
and dually
\begin{equation}
 |S|-\rank(H_X|_S)-\rho_Z+\rank(H_Z|_{\overline S})=k.
 \label{eq:slab-rank-z}
\end{equation}
The left side of Eq.~\eqref{eq:slab-rank-x} is the dimension of the image of
$\ker H_Z\cap\mathbb F_2^S$ in $\ker H_Z/\operatorname{row}H_X$.

\subsection{Direct computation of the slab theorem}
\label{sec:thm-slabs-check}
The certificate above uses the matrices produced by \texttt{layer\_code\_explicit.py}.  For a direct test of main-text Theorem~II.1, we constructed the explicit realization of Sec.~\ref{sec:explicit-realization} a second time from its definition.  The script is \nolinkurl{revision_checks/theorem_slabs/theorem_II1_check.py}.  This definition consists of the sheets, the junction rules of Table~\ref{tab:explicit-junctions}, and walls solved from the commutation conditions of Lemma~\ref{lem:explicit-commute}.  Exact GF(2) linear algebra on the complete check matrices then establishes, for every instance:
(a) every star commutes with every face, so the walls are solvable;
(b) the realization encodes $k=n-\rank H_X^{\rm lc}-\rank H_Z^{\rm lc}=K$
qubits (Proposition~\ref{prop:explicit-k}), with the count
$n-\#X-\#Z=n^{\rm in}-m_X-m_Z$;
(c) for every height $z_0$ and every basis element $x$ of $\ker H_Z$, the
prefix-parity operator of Eq.~\eqref{eq:prefix-backbone} commutes with
every face and is supported on the $z$-edges spanning $[z_0,z_0+1]$;
(d) for every plane $x_0$ and every basis element $z$ of $\ker H_X$, the
corresponding $Z$ operator commutes with every star and lies in the plane
$x=x_0$;
(e) at every height and in every plane these operators are independent modulo
the stabilizers, $K$ classes in each sector, and their pairing matrix equals
that of the input code, so with (b) they represent every logical class;
(f) every input check maps to a stabilizer at every height and in every plane.
The inputs are $19$ CSS codes with checks of weight at least two: the
$[[4,2,2]]$, Steane, Shor, $[[8,3,2]]$, $[[6,4,2]]$ and quantum Reed--Muller
$[[15,1,3]]$ codes, surface, toric and other hypergraph-product codes, a code
with $m_X=0$, and eight seeded random CSS codes.  Each input code is built at spacings
$s=2$ and $3$ (Table~\ref{tab:thm-slabs-check}).  The realizations have $68$ to
$70{,}200$ qubits.  All six properties hold for all $38$ instances, at every height and in every plane.  Each junction rule is necessary.  Removing the middle-face gain, the walls, or the $X$-junction face gain from the $[[4,2,2]]$, Steane or $[[6,4,2]]$ realization leaves between $4$ and $216$ anticommuting star--face pairs.  Input checks then no longer map to stabilizers.  For the $29$ instances that \texttt{layer\_code\_explicit.py} also builds, the two constructions agree in the number of qubits, of $X$ and $Z$ checks and of encoded qubits, and in the multiset of check weights.

\begin{table*}[t]
\caption{Direct computation of main-text Theorem~II.1 on $38$ instances (Sec.~\ref{sec:thm-slabs-check}).  For each input:
length $n^{\rm in}$, logical qubits $K$, and for spacings $s=2,3$ the number of qubits $n$ of the realization, the number $k$
of encoded qubits it computes, and the number of heights $z_0$ and planes $x_0$ at which every logical basis element
was built.  Properties (a)--(f) of the text hold for every instance; ``random'' inputs are
seeded random CSS codes with checks of weight at least two.}
\label{tab:thm-slabs-check}
\centering\scriptsize
\begin{tabular}{@{}lrrrrrrrrr@{}}
\toprule
 & & & \multicolumn{3}{c}{$s=2$} & \multicolumn{3}{c}{$s=3$} & \\
\cmidrule(lr){4-6}\cmidrule(lr){7-9}
Input & $n^{\rm in}$ & $K$ & $n$ & $k$ & $z_0$/$x_0$ & $n$ & $k$ & $z_0$/$x_0$ & max.\ weight \\
\midrule
$[[4,2,2]]$ & 4 & 2 & 224 & 2 & 4/5 & 504 & 2 & 6/7 & 6 \\
Steane $[[7,1,3]]$ & 7 & 1 & 1792 & 1 & 8/9 & 4032 & 1 & 12/13 & 6 \\
Shor $[[9,1,3]]$ & 9 & 1 & 2144 & 1 & 6/15 & 4878 & 1 & 9/22 & 5 \\
$[[8,3,2]]$ cube & 8 & 3 & 1174 & 3 & 4/11 & 2703 & 3 & 6/16 & 6 \\
$[[6,4,2]]$ & 6 & 4 & 352 & 4 & 4/5 & 792 & 4 & 6/7 & 6 \\
QRM $[[15,1,3]]$ & 15 & 1 & 13878 & 1 & 10/23 & 31437 & 1 & 15/34 & 6 \\
surface HGP(rep3,rep3) $[[13,1,3]]$ & 13 & 1 & 10314 & 1 & 14/15 & 23199 & 1 & 21/22 & 6 \\
toric HGP(cyc2,cyc2) $[[8,2,2]]$ & 8 & 2 & 3360 & 2 & 10/11 & 7560 & 2 & 15/16 & 6 \\
toric HGP(cyc3,cyc3) $[[18,2,3]]$ & 18 & 2 & 31200 & 2 & 20/21 & 70200 & 2 & 30/31 & 6 \\
HGP(rep3,cyc3) & 15 & 1 & 17272 & 1 & 14/21 & 38964 & 1 & 21/31 & 6 \\
Z-only rep $[[3,1,1]]$ ($m_X=0$) & 3 & 1 & 68 & 1 & 2/7 & 168 & 1 & 3/10 & 5 \\
random\#0 & 9 & 5 & 1118 & 5 & 6/7 & 2505 & 5 & 9/10 & 6 \\
random\#1 & 8 & 3 & 1524 & 3 & 8/7 & 3402 & 3 & 12/10 & 6 \\
random\#2 & 9 & 5 & 972 & 5 & 4/9 & 2238 & 5 & 6/13 & 6 \\
random\#3 & 7 & 3 & 796 & 3 & 4/9 & 1830 & 3 & 6/13 & 6 \\
random\#4 & 6 & 3 & 436 & 3 & 4/7 & 996 & 3 & 6/10 & 6 \\
random\#5 & 5 & 2 & 324 & 2 & 4/7 & 744 & 2 & 6/10 & 5 \\
random\#6 & 8 & 3 & 1670 & 3 & 8/7 & 3735 & 3 & 12/10 & 6 \\
random\#7 & 6 & 2 & 824 & 2 & 6/7 & 1848 & 2 & 9/10 & 6 \\
\bottomrule
\end{tabular}
\end{table*}

\section{Grid expansion and local gauging}\label{sec:gauging}

\paragraph{The idea in plain terms.}
Gauging measures a logical $\overline P=X(D)$ through many local vertex
checks on an ancilla grid; the product of these checks is $\overline P$.  The
added qubits may create short logical operators.  The whole section controls
one quantity that rules them out.  An $X$ logical of the deformed code can only place its ancilla part on a \emph{cut}, the set $\delta T$ of edges leaving
some vertex set $T$.  Multiplying by the vertex checks in $T$ trades that cut for $X$ on the data qubits attached in $T$.  This turns the operator into a
logical of the original code.  The trade never helps a short operator if every cut has at least as many edges as the ports it separates.  This condition is
the relative expansion $\beta\ge1$ (Proposition~\ref{prop:gauging-distance}).
Conversely, a small cut between the ports of two blocks is itself a short
logical (Proposition~\ref{prop:cut-obstruction}): a thin interface fails.
The slab theorem puts the ports in one plane.  In a three-dimensional box as
thick as it is wide, every cut is then a surface whose area grows with the
number of ports it separates.  Hence $\beta$ is a constant
(Lemmas~\ref{lem:rectangle-cheeger} and~\ref{lem:thickening}).  A constant
number of ancillas per edge then gives $\beta\ge1$
(Corollary~\ref{cor:edge-multiplicity}).

\paragraph{Notation for ports and relative expansion.}
Let $C$ be a CSS stabilizer code, let $\overline P=X(D)$ be a nontrivial
$X$-type logical representative with data support $D$, and let
$G=(W,E)$ be a connected graph.  A port map is an injection
$f:D\hookrightarrow W$, and we write $U=f(D)$.  We call the vertices in
$W\setminus U$ dummy vertices; they carry no port.  For $T\subseteq W$, let $\delta T$ be the set of
edges with exactly one endpoint in $T$.  For $U\subseteq W$ define
\begin{equation}
 \beta(G,U)=
 \min_{\substack{T\subseteq W\\
       \min\{|T\cap U|,|U\setminus T|\}>0}}
 \frac{|\delta T|}{\min\{|T\cap U|,|U\setminus T|\}}.
 \label{eq:relative-expansion}
\end{equation}
We use the convention $\beta(G,U)=+\infty$ when $|U|\leq 1$.  This is the relative expansion introduced by Swaroop, Jochym-O'Connor and Yoder \cite{SwaroopAdapters}; in their notation $\beta(G,U)=\beta_{|U|}(G,U)$, where $\beta_t$ caps the denominator at $t$.  Cowtan \emph{et al.}\ generalize it to modular expansion \cite{CowtanHypergraphSurgery}.  The distance bound of Proposition~\ref{prop:gauging-distance} holds with the capped value $\beta_{d_X}(G,U)$ in place of $\beta(G,U)$, by the same proof: a cut $\delta T$ with $\min\{|T\cap U|,|U\setminus T|\}>d_X$ already has at least $\beta_{d_X}d_X$ edges.

\paragraph{Gauged generators.}
For every vertex $u$, let
\begin{align}
 A_u&=X_{f^{-1}(u)}\prod_{e\ni u}X_e, && u\in U,\\
 A_u&=\prod_{e\ni u}X_e, && u\notin U.
\end{align}
Use $B_c=\prod_{e\in c}Z_e$ for a cycle-space generating set, and retain the $X$ checks of $C$.  Replace a $Z$ check $s$ by $\widetilde s=s\prod_{e\in\mu_s}Z_e$, where $\partial\mu_s=f(\operatorname{supp}(s)\cap D)$. This boundary is even because $s$ commutes with the measured logical. Connectedness of $G$ supplies such $\mu_s$. These are the usual gauging generators of Ref.~\cite{WilliamsonYoderGauging}.

\paragraph{Deformed-code distance.}
The following formulation separates data qubits from graph vertices and
also records the two degenerate cases used below.

\begin{proposition}[Distance under gauging]
\label{prop:gauging-distance}
Let $C$ have CSS distances $d_X,d_Z$.  Gauge the representative
$\overline P=X(D)$ using a connected graph $G=(W,E)$ and an injective port
map $f:D\hookrightarrow W$.  Put $U=f(D)$ and
$\beta=\beta(G,U)$.  The deformed code is CSS and satisfies
\begin{equation}
 d_X(\widetilde C)\geq \min\{1,\beta\}d_X,
 \qquad
 d_Z(\widetilde C)\geq d_Z.
 \label{eq:gauging-distance}
\end{equation}
Dummy vertices require no separate hypothesis: $\beta$ in
\eqref{eq:gauging-distance} is computed on the final graph,
including all dummy vertices.

If $D=\varnothing$, no logical is gauged.  The graph ancilla generated by
all vertex stars and by a basis of the cycle space is a stabilizer state, so
the resulting code is $C$ tensored with that state and has the same logical
distances as $C$.

If $C=C_1\otimes C_2$ and the measured Pauli is a product of one logical
from each factor, the same conclusion holds with $d_X$ and $d_Z$ replaced
by the minima of the corresponding distances of the two blocks.
The statement with $X$ and $Z$ exchanged also holds.
\end{proposition}

With the Cheeger constant $h(G)$ in place of $\beta$, this is Lemma~2 (space
fault-distance) in the Methods of the published version of
Ref.~\cite{WilliamsonYoderGauging}.  The relative form below follows the same
cut argument.

\begin{proof}
All displayed generators of the gauged code are of pure $X$ or pure $Z$
type, so the code is CSS.  Let
$L'=X(A)X(F)$ be an $X$-type logical of the deformed code, where $A$ is a
set of data qubits and $F\subseteq E$.  Commutation with every cycle
generator says that $F$ is orthogonal to the cycle space.  Because $G$ is
connected, the orthogonal complement of its cycle space is its cut space.
Hence $F=\delta T$ for some $T\subseteq W$.  Multiplication by
$\prod_{u\in T}A_u$ removes the edge support and gives
\begin{equation}
 L''=X\bigl(A\mathbin\triangle f^{-1}(T\cap U)\bigr).
\end{equation}
This operator commutes with every check of $C$.  If $L'$ is nontrivial,
neither $L''$ nor $L''\overline P$ is an $X$ stabilizer of $C$.  Otherwise
$L'$ would be generated by the deformed stabilizers.  Consequently both
have weight at least $d_X$.  Choose between $T$ and $W\setminus T$ so that
the chosen port side has cardinality
$m=\min\{|T\cap U|,|U\setminus T|\}$.  The corresponding one of $L''$ and
$L''\overline P$ has support contained in the symmetric difference of
$A$ with a set of $m$ data qubits.  Put $b_0=\min\{1,\beta\}$. For every cut, including a cut with $m=0$, $|\delta T|\geq b_0m$. Therefore
\begin{align}
 |L'|&=|A|+|\delta T| \\
 &\geq |A|+b_0m \\
 &\geq \min\{1,\beta\}(|A|+m) \\
 &\geq \min\{1,\beta\}d_X.
\end{align}

Now let $L'=Z(B)Z(F)$ be a $Z$-type logical.  The unchanged $X$ checks imply
that $Z(B)$ lies in the normalizer of $C$.  Commutation with every vertex
operator gives
\begin{equation}
 \partial F=f(B\cap D),
\end{equation}
and hence $|B\cap D|=|\partial F|=0\pmod 2$.  Thus $Z(B)$ commutes with
$\overline P$.  If $Z(B)$ is a stabilizer of $C$, multiplying $L'$ by the
corresponding deformed $Z$ checks leaves a pure edge cycle, which is a
product of the chosen cycle generators.  In that case $L'$ is trivial.
Otherwise $|L'|\geq |B|\geq d_Z$.

For $D=\varnothing$, the graph ancilla has $|W|-1$ independent vertex
stars and $|E|-|W|+1$ independent cycle generators, for a total of $|E|$
independent stabilizers on $|E|$ edge qubits.  It therefore encodes no
qubit.  The product-code claim follows from the same proof because a
nontrivial logical on $C_1\otimes C_2$ has weight at least the minimum of
the two component distances.
\end{proof}

\paragraph{Why added measurement layers can lose distance.}
Proposition~\ref{prop:gauging-distance} is a lower bound.  The converse below
shows that the relative expansion is the quantity that must be controlled.  It
also makes precise the concern that attaching an additional measurement layer
to a code can lower its fault distance.  Suppose a small cut of the ancilla
graph separates the ports of two independent logical factors.  The deformed
code then acquires a correspondingly short logical operator.

\begin{proposition}[Cut obstruction]
\label{prop:cut-obstruction}
In the setting of Proposition~\ref{prop:gauging-distance}, suppose that
$D=D_1\sqcup D_2$, that $X(D_1)$ commutes with every check of $C$, and that
$X(D_1)\notin\langle S_X(C),\overline P\rangle$.  If $T\subseteq W$ satisfies
$T\cap U=f(D_1)$, then $X(\delta T)$ is a nontrivial $X$-type logical operator
of the deformed code and represents the same class as $X(D_1)$.  Consequently
\begin{equation}
 d_X(\widetilde C)\leq
 \min\bigl\{|\delta T|:\ T\subseteq W,\ T\cap U=f(D_1)\bigr\},
 \label{eq:cut-obstruction}
\end{equation}
the size of a minimum edge cut of $G$ separating $f(D_1)$ from $f(D_2)$.
\end{proposition}

\begin{proof}
Because $T\cap U=f(D_1)$, the product of the vertex operators in $T$ is
$\prod_{u\in T}A_u=X(D_1)X(\delta T)$.  The operator $X(D_1)$ has no edge
support and commutes with every check of $C$.  It therefore commutes with
every cycle generator $B_c$ and with every deformed check $\widetilde s$,
whose data part is $s$.  Thus $X(D_1)$ lies in the deformed normalizer, and
so does $X(\delta T)=X(D_1)\prod_{u\in T}A_u$, which represents the same
class.  Suppose this class were trivial.  Then $X(D_1)=\sigma\prod_{u\in
T'}A_u$ for some $\sigma\in S_X(C)$ and $T'\subseteq W$.  The edge support of
the right side is $\delta T'$, which must vanish, so connectedness gives
$T'\in\{\varnothing,W\}$.  Since $\prod_{u\in W}A_u=\overline P$, this
places $X(D_1)$ in $\langle S_X(C),\overline P\rangle$, contrary to
assumption.
\end{proof}

\begin{corollary}[Thin interfaces for joint measurements]
\label{cor:thin-interface}
Let $C=C_a\otimes C_b$ and gauge $\overline P=\overline X_a\overline X_b$,
where $\overline X_a=X(D_a)$ and $\overline X_b=X(D_b)$ are nontrivial
logical operators of the two blocks.  Then $d_X(\widetilde C)$ is at most the
minimum number of ancilla edges whose removal separates $f(D_a)$ from
$f(D_b)$ in $G$, however large the distances of $C_a$ and $C_b$ are.
\end{corollary}

\begin{proof}
Apply Proposition~\ref{prop:cut-obstruction} with $D_1=D_a$.  The operator
$X(D_a)$ commutes with every check of $C_a\otimes C_b$.  It is not in
$S_X(C)$, because its restriction to block $a$ is the nontrivial
$\overline X_a$.  It is not in the coset $S_X(C)\overline P$, because every
element of that coset restricts to $\overline X_b$ times a stabilizer on block
$b$, whereas $X(D_a)$ acts trivially there.
\end{proof}

\paragraph{Geometric consequence for layer codes.}
For a geometrically local ancilla of bounded density, every path joining the
two port sets crosses any surface separating the two blocks.  If the ancilla
joins two adjacent blocks only through a layer of thickness $h$ and width $w$,
Corollary~\ref{cor:thin-interface} therefore gives $d_X(\widetilde C)=O(hw)$.
For the layer codes built from balanced good inputs, a block has linear size $\Theta(N)$, and
$d=\Theta(N^2)$ is of the same order as the area of one block face.  This is
generic for distance-optimal three-dimensional codes:
$d=O(L^2)$ for any local stabilizer code of linear size $L$ in three
dimensions \cite{BravyiTerhal2009}.  Take two blocks side by side, that is,
adjoining in a direction parallel to their slab ports; an example is a pair
of $X$-type slabs of blocks adjacent along $x$ or $y$.  A measurement layer of
bounded thickness that contains these ports crosses the interface in a strip
of width $\Theta(N)$.  It thus loses a factor $\Theta(N)$ of distance in the
joint measurement.  A
joint measurement that keeps distance $\Theta(d)$ must cross a constant
fraction of the full $\Theta(N^2)$ interface between the blocks.  Joint
measurements are unavoidable in the gate set of Sec.~\ref{sec:gates} (CNOT and
phase teleportation) and in resource transfer (Sec.~\ref{sec:ft}).  The grid
box of Theorem~\ref{thm:local-gauging} spans both blocks, so its separating
cuts have size $\Omega(N^2)$.  This is the content of
Corollary~\ref{cor:cubic-box-relative-expansion}.  Corollary~\ref{cor:thin-interface} does not
exclude thin layers for measuring a single logical inside one block, but the
construction does not rely on that case.  It also does not exclude a thin
layer between ports that face each other across the interface.  An example is
the pair of $X$ slabs at the top layer of one block and at the bottom layer of
a block stacked on it along $z$.  Such a layer crosses the whole interface.
Proposition~\ref{prop:facing-ports} treats this case.
Proposition~\ref{prop:transport-bound} gives a lower bound on the size of any
local grid for side-by-side blocks.

\paragraph{Explicit check.}
Table~\ref{tab:interface-check} applies
Propositions~\ref{prop:gauging-distance} and~\ref{prop:cut-obstruction} to two
periodic three-dimensional toric codes of linear size $L$.  The $X$ logical of
each is a membrane of weight $L^2$ supported in one plane, a small stand-in for
a slab representative.  We gauge the joint logical $\overline X_a\overline X_b$
with a $2L\times L\times H$ cubic-grid ancilla.  Plane number
$\lfloor H/2\rfloor$ of this ancilla (counting the $H$ planes from zero)
contains both membranes.  For each instance the script
\texttt{measurement\_interface\_check.py} constructs the deformed code and
checks $H_XH_Z^{\mathsf T}=0$.  It then verifies over GF(2) that $X(\delta T)$
is a nontrivial deformed logical equivalent to $\overline X_a$, while
$\overline X_a\overline X_b$ is a deformed stabilizer.  The lower end of each
bracket is Proposition~\ref{prop:gauging-distance} with
$\beta\geq m\min\{1,H/(2L)\}$ (Lemmas~\ref{lem:rectangle-cheeger}
and~\ref{lem:thickening} with one port plane).  A single added sheet ($H=1$)
leaves a deformed distance between $L/2$ and $L$, whereas the thick box keeps
at least $L^2/2$.  With two ancillas per grid edge
(Corollary~\ref{cor:edge-multiplicity}) the thick box keeps exactly $L^2$.
For $L=3$ an exact CP-SAT computation closes every bracket at its upper end:
the deformed distances are $3$, $6$ and $9$ for $H=1,2,3$
(Table~\ref{tab:slice-check}).

\begin{table}[t]
\caption{Deformed $X$ distance for the joint measurement
$\overline X_a\overline X_b$ of two periodic three-dimensional toric codes.
The distance is bracketed between the relative-expansion lower bound and the
explicit cut logical (or $\overline X_a$).  Here $H$ is the ancilla thickness
and $m$ the number of ancilla qubits per grid edge.  Source:
\texttt{measurement\_interface\_check.csv}.}
\label{tab:interface-check}
\begin{ruledtabular}
\begin{tabular}{cccccc}
$L$ & $d_X$ & $H=1$ & $H=2$ & $H=L$ & $H=L$, $m=2$\\
\colrule
3 & 9  & $[2,3]$ & $[3,6]$  & $[5,9]$   & 9\\
4 & 16 & $[2,4]$ & $[4,8]$  & $[8,16]$  & 16\\
5 & 25 & $[3,5]$ & $[5,10]$ & $[13,25]$ & 25\\
6 & 36 & $[3,6]$ & $[6,12]$ & $[18,36]$ & 36\\
\end{tabular}
\end{ruledtabular}
\end{table}

The same comparison on an explicit layer code uses the realization of
Sec.~\ref{sec:explicit-realization} for the $[[4,1,2]]$ input with $X$ checks
$XXXX$, $XXII$ and $Z$ check $ZZZZ$, at $s=2$.  Each block has $n=340$, $k=1$,
$d_X=12$ and $d_Z=6$ (exact).  Two blocks stand side by side, and
$\overline X_a\overline X_b$ is the product of the slab representatives of the
input logical $1010$ at the top height.  We gauge it on a cubic grid of the
half-integer lattice, $H$ layers thick, over both port sets.  Each port
attaches to the grid vertex above its midpoint; of two ports above the same
point, one is moved by one step.  The exact deformed $X$ distances (CP-SAT,
optimal) are $10$, $12$ and $12$ for $H=1,2,3$.  The single sheet loses
distance through its cut logical of weight $10$, and two layers already keep
the full distance at this size (\texttt{explicit\_interface\_check.py}).

\paragraph{Full distance at constant ancilla multiplicity.}
Proposition~\ref{prop:gauging-distance} loses the factor $\min\{1,\beta\}$
only when $\beta<1$.  Because the grid relative expansion is a positive
constant, a constant number of parallel ancillas per edge removes this loss.

\begin{corollary}[Edge multiplicity restores the full distance]
\label{cor:edge-multiplicity}
Let $G^{(m)}$ be obtained from the connected graph $G$ by replacing every
edge with $m$ parallel edges, each carrying its own ancilla qubit.  Then
$\beta(G^{(m)},U)=m\,\beta(G,U)$.  Gauge $\overline P$ on $G^{(m)}$ with
vertex operators acting on all parallel copies, pairing paths on one
designated copy of each edge, and cycle generators consisting of the chosen
cycle generators of $G$ on the designated copies together with the
weight-two bundle cycles $Z_eZ_{e'}$ of parallel edges.  If
$m\geq1/\beta(G,U)$, then
\begin{equation}
 d_X(\widetilde C)\geq d_X,\qquad d_Z(\widetilde C)\geq d_Z.
 \label{eq:full-distance}
\end{equation}
The same holds in the $X\leftrightarrow Z$ dual convention, and the factor
$\min\{1,\beta\}$ in Lemmas~\ref{lem:bare-port-quotient}
and~\ref{lem:encoded-port-quotient} is likewise replaced by
$\min\{1,m\beta\}$.
\end{corollary}

\begin{proof}
Every cut of $G^{(m)}$ consists of all $m$ copies of the edges of the
corresponding cut of $G$, so $|\delta^{(m)}T|=m|\delta T|$ for all
$T\subseteq W$, and the relative expansion scales by $m$.  The displayed
generators span the cycle space of $G^{(m)}$: replacing every copy of an edge
by its designated copy using bundle cycles leaves an even-degree edge set of
$G$.  The proof of Proposition~\ref{prop:gauging-distance} uses only
connectedness and the fact that the cut space is the orthogonal complement of
the cycle space.  Both hold for multigraphs, since an edge set orthogonal to
every bundle cycle contains all or none of the copies of each edge.  Hence
$d_X(\widetilde C)\geq\min\{1,m\beta\}d_X=d_X$.  The $Z$ bound is unchanged,
and the two quotient lemmas use the same cut estimate.
\end{proof}

\begin{figure}[t]
\centering
\includegraphics[width=\columnwidth]{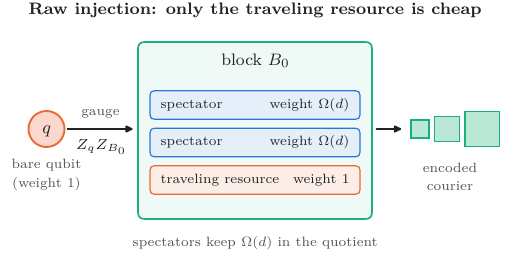}
\caption{Bare-port intuition.  Raw injection creates a weight-one traveling-resource class, while all spectator logicals remain $\Omega(d)$ in the quotient (Lemma~\ref{lem:bare-port-quotient}).  Only encoded courier stages appear downstream.}
\label{fig:raw-injection}
\end{figure}

\paragraph{Raw-injection intuition.}
\label{par:raw-injection-intuition}
Before we state the bare-port quotient lemma, we record the intended picture
(Fig.~\ref{fig:raw-injection}).  Appending an unchecked physical resource
qubit creates a weight-one logical class.  That class is exactly the
\emph{intentional traveling resource}.  By the quotient statement below, every
spectator logical of the data block remains at distance $\Omega(d)$ after
gauging.  Later encoded-courier stages never reintroduce a bare port.

\paragraph{A bare injection port.}
Appending an unchecked qubit gives a product code of distance one.  This code
cannot be inserted directly into Proposition~\ref{prop:gauging-distance} to
obtain a block-distance bound.  The required statement is a relative distance
assertion: a weight bound for every logical class outside one exceptional
subgroup.

\begin{lemma}[Bare-port quotient distance]
\label{lem:bare-port-quotient}
Let $C_b$ be a CSS block with $X$ and $Z$ distances at least $d$, append an
unchecked qubit $q$, and gauge
$M=\overline Z Z_q$, with $\overline Z=Z(D)$, using the $X\leftrightarrow Z$
dual convention on a connected graph $G$ with relative expansion
$\beta=\beta(G,U)$, $U=f(D\sqcup\{q\})$.  In the deformed logical
Pauli group, every class outside the subgroup generated by $[Z_q]$ has
minimum weight at least $\min\{1,\beta\}d$.  The exceptional class has the
weight-one representative $Z_q$, and the new stabilizer relation
$M=1$ identifies its action with that of $\overline Z$ on the block.
The analogous statement holds with $X$ and $Z$ exchanged.
\end{lemma}

\begin{proof}
In this dual convention the $Z$-type logicals admit the cut-space reduction. Multiplying by the Gauss operators removes the edge support and produces a $Z$ normalizer on $C_b\otimes q$, with the two complementary reductions differing by $M$. For a class outside $\langle[Z_q]\rangle$, the block part of each reduction is outside $\langle S_Z(C_b),\overline Z\rangle$: otherwise the reduced operator, and hence the original class, is generated by $M$, $Z_q$, and stabilizers. Each block part consequently has weight at least $d$. Choosing the smaller port side and using the preceding finite $b_0=\min\{1,\beta\}$ estimate proves the $b_0d$ bound for these $Z$ classes.

For an $X$-type logical, the cycle-space reduction restricts its data part to $X(B)X_q^b$, where $X(B)$ is a block normalizer. Commutation with the product of the dual Gauss operators gives $b=\langle X(B),\overline Z\rangle$. If $X(B)$ is a block stabilizer, then $b=0$ and the remaining edge cycle is trivial modulo the deformed checks. Thus every nontrivial $X$ logical has a nontrivial block restriction and weight at least $d$.

The code is CSS, so any Pauli normalizer factors as $L=L_XL_Z$, with both pure components separately in its normalizer. If $[L]\notin\langle[Z_q]\rangle$, either $[L_X]$ is nontrivial or $[L_Z]\notin\langle[Z_q]\rangle$. The corresponding component has weight at least $b_0d$, and $\mathrm{wt}(L)=|\operatorname{supp}(L_X)\cup\operatorname{supp}(L_Z)|$ is at least that component's weight. This proves the mixed-Pauli assertion too.

Finally $Z_q$ commutes with every deformed generator. It is nontrivial: choose a block $X$ logical anticommuting with $\overline Z$, append $X_q$, and extend it over edges using connectedness to solve the even boundary constraint. The resulting deformed normalizer anticommutes with $Z_q$. The stabilizer $M$ gives $[Z_q]=[\overline Z]$.
\end{proof}

\paragraph{Encoded ports of unequal distance.}
Resource transfer joins a small courier block to a larger block
(Sec.~\ref{sec:ft}).  Proposition~\ref{prop:gauging-distance} then gives only
the smaller distance.  The quotient statement below shows that the smaller
block exposes only its own logical classes.  Every other logical class keeps
the distance of the larger block.  Lemma~\ref{lem:bare-port-quotient} is the
special case in which $C_1$ is a single unchecked qubit.

\begin{lemma}[Encoded-port quotient distance]
\label{lem:encoded-port-quotient}
Let $C_1$ and $C_2$ be CSS codes, where $C_2$ has $X$ and $Z$ distances at
least $d_2$ and $C_1$ is arbitrary.  Let $\overline Z_1=Z(D_1)$ and
$\overline Z_2=Z(D_2)$ be nontrivial logical representatives, and gauge
$M=\overline Z_1\overline Z_2$ on $C_1\otimes C_2$ in the $X\leftrightarrow Z$
dual convention, using a connected graph with relative expansion $\beta$ with
respect to $U=f(D_1\sqcup D_2)$.  Let $\mathcal Q_1$ be the group of deformed
logical classes obtained from logical operators of $C_1$ that commute with
$\overline Z_1$; an $X$-type operator $X(B_1)$ is completed by edge operators
$X(F)$ with $\partial F=f(B_1\cap D_1)$.  Then
$[\overline Z_2]=[\overline Z_1]\in\mathcal Q_1$, and every deformed logical
class outside $\mathcal Q_1$ has minimum weight at least $\min\{1,\beta\}d_2$.
\end{lemma}

\begin{proof}
In the dual convention the vertex operators are
$A_u=Z_{f^{-1}(u)}\prod_{e\ni u}Z_e$ (without the data factor at dummy
vertices), the cycle generators are $X$-type, the $Z$ checks of
$C_1\otimes C_2$ are retained, and each $X$ check $s$ is replaced by
$\widetilde s=s\prod_{e\in\mu_s}X_e$.  The relation $\prod_uA_u=M$ gives
$[\overline Z_2]=[\overline Z_1]$.

\emph{$X$-type classes.}  Let $L'=X(B)X(F)$ be a deformed logical operator
and write $X(B)=X(B_1)X(B_2)$ by block.  Commutation with the vertex
operators gives $\partial F=f(B\cap D)$, so $X(B)$ commutes with $M$.
Commutation with the retained $Z$ checks shows that $X(B)$ commutes with
every check of $C_1\otimes C_2$.  Two deformed operators with the same data
part differ by an edge cycle.  Data parts that differ by an $X$ stabilizer
$\sigma$ of $C_1\otimes C_2$ are related by the deformed check
$\widetilde\sigma$ up to a cycle.  Hence $[L']$ depends only on the logical
class of $X(B)$.  If $X(B_2)$ is a stabilizer of $C_2$, then $X(B_1)$
commutes with $\overline Z_1$ and $[L']\in\mathcal Q_1$.  Otherwise $X(B_2)$
is a nontrivial logical operator of $C_2$, and $|L'|\geq|B_2|\geq d_2$.

\emph{$Z$-type classes.}  Let $L'=Z(A)Z(F)$.  Commutation with the $X$-type
cycle generators makes $F$ orthogonal to the cycle space, so $F=\delta T$ for
some $T\subseteq W$.  Multiplying by $\prod_{u\in T}A_u$ or by
$\prod_{u\in W\setminus T}A_u$ gives two data reductions, $L''$ and $L''M$.
Both are $Z$-type operators commuting with every check of $C_1\otimes C_2$,
and both represent $[L']$.  If the $C_2$ part of $L''$ lies in
$\langle S_Z(C_2),\overline Z_2\rangle$, then $L''$ is a $Z$-type operator on
$C_1$ times a stabilizer times a power of $\overline Z_2$.  A $Z$-type
operator on $C_1$ commutes with $\overline Z_1$ and needs no edge completion,
so $[L']\in\mathcal Q_1$.  Otherwise the $C_2$ parts of $L''$ and of $L''M$
are both nontrivial logical operators of $C_2$, so both reductions have weight
at least $d_2$.  The reduction associated with the smaller port side is
supported in the symmetric difference of $A$ with a set of
$m=\min\{|T\cap U|,|U\setminus T|\}$ data qubits.  As in
Proposition~\ref{prop:gauging-distance}, with $b_0=\min\{1,\beta\}$,
\begin{equation*}
 |L'|=|A|+|\delta T|\geq|A|+b_0m\geq b_0(|A|+m)\geq b_0d_2.
\end{equation*}

\emph{Mixed classes.}  The deformed code is CSS, so every normalizer element
factors as $L=L_XL_Z$ with both factors in the normalizer.  The group
$\mathcal Q_1$ is generated by pure-type classes, because the $X$ part of a
logical operator of $C_1$ commuting with $\overline Z_1$ also commutes with
$\overline Z_1$.  A class outside $\mathcal Q_1$ therefore has a pure
component outside $\mathcal Q_1$, and the bound for that component applies to
the whole operator.
\end{proof}

\paragraph{Cheeger bound for a rectangular grid.}
\begin{lemma}
\label{lem:rectangle-cheeger}
Let $G_0=[a]\mathbin\square[b]$ be the rectangular grid with $a\leq b$.
For every $S\subseteq V(G_0)$ with $|S|\leq ab/2$,
\begin{equation}
 |\delta S|\geq \frac{|S|}{b}.
\end{equation}
In particular, $h(G_0)\geq 1/b$.
\end{lemma}

\begin{proof}
Call a row or column full, empty, or mixed according to its intersection
with $S$.  If a full and an empty row both exist, every column contains a
boundary edge, so $|\delta S|\geq b\geq |S|/b$.  If no row is full, every
row meeting $S$ contains a boundary edge, and at least $|S|/b$ rows meet
$S$.  In the remaining case some row is full and no row is empty.  Every
column meets $S$, while at most $|S|/a\leq b/2$ columns are full.  Hence at
least $b/2$ columns are mixed.  Since
$b/2\geq |S|/a\geq |S|/b$, the result follows.
\end{proof}

\paragraph{Thickening relative to several layers.}  Appendix~C of Ref.~\cite{SwaroopAdapters} raises relative expansion by thickening (their Lemma~24).  The following lemma is the form of that step for ports in a bounded number of layers.
\begin{lemma}[Thickening]
\label{lem:thickening}
Let $G=G_0\mathbin\square P_\ell$, where $G_0$ is connected and $P_\ell$
is a path on $\ell$ vertices.  If $U\subseteq V(G)$ is contained in the
union of at most $t$ layers, then
\begin{equation}
 \beta(G,U)\geq \frac{\min\{1,\ell h(G_0)\}}{2t}.
 \label{eq:thickening}
\end{equation}
If $U$ is contained in a single layer, the factor $2$ can be omitted.
\end{lemma}

\begin{proof}
Fix a set $T\subseteq V(G)$ occurring in
\eqref{eq:relative-expansion}.  Let $T_j\subseteq V(G_0)$ be its
intersection with layer $j$.  Put
$J=\{j:U\text{ meets layer }j\}$, so $|J|\leq t$, choose $j_0\in J$, and
define
\begin{equation}
 m=\max_j|T_j\mathbin\triangle T_{j_0}|,
 \qquad
 \mu=\min\{|T_{j_0}|,|V(G_0)\setminus T_{j_0}|\}.
\end{equation}
For each vertex of $T_j\mathbin\triangle T_{j_0}$, the vertical column
joining layers $j$ and $j_0$ contains an edge of $\delta T$.  These columns
are distinct, so the vertical part of the boundary has size at least $m$.
For every $j$,
\begin{equation}
 \min\{|T_j|,|V(G_0)\setminus T_j|\}
 \geq \max\{0,\mu-m\}.
\end{equation}
Summing the Cheeger bound over all layers shows that the horizontal part
has size at least
$\ell h(G_0)\max\{0,\mu-m\}$.  The horizontal and vertical boundary edges
are disjoint.  With $c=\min\{1,\ell h(G_0)\}$,
\begin{equation}
 |\delta T|
 \geq m+c\max\{0,\mu-m\}
 \geq c\max\{\mu,m\}.
 \label{eq:thickening-boundary}
\end{equation}
On the other hand,
\begin{align}
 |T\cap U|&\leq |J|\bigl(|T_{j_0}|+m\bigr),\\
 |U\setminus T|&\leq |J|\bigl(|V(G_0)\setminus T_{j_0}|+m\bigr).
\end{align}
Therefore
\begin{equation}
 \min\{|T\cap U|,|U\setminus T|\}
 \leq |J|(\mu+m)
 \leq 2t\max\{\mu,m\}.
\end{equation}
Combining this with \eqref{eq:thickening-boundary} proves
\eqref{eq:thickening}.  If $t=1$, choose $j_0$ to be the unique
occupied layer.  Then the denominator is at most $\mu$, so the factor $2$
is unnecessary.
\end{proof}

\paragraph{Cubic boxes.}
\begin{corollary}
\label{cor:cubic-box-relative-expansion}
Let $B=[a_1]\times[a_2]\times[a_3]$ be a cubic-lattice box, let
$a_{\max}=\max_i a_i$ and $a_{\min}=\min_i a_i$, and let $\Gamma_B$ be its
grid graph.  If $U$ is contained in at most $t$ coordinate planes
perpendicular to one axis, then
\begin{equation}
 \beta(\Gamma_B,U)\geq \frac{a_{\min}}{2t a_{\max}}.
\end{equation}
\end{corollary}

\begin{proof}
Take $G_0$ to be the rectangular cross-section parallel to the occupied
planes and let $\ell$ be the side perpendicular to them.  By
Lemma~\ref{lem:rectangle-cheeger},
$h(G_0)\geq 1/a_{\max}$, while $\ell\geq a_{\min}$.  Since
$a_{\min}/a_{\max}\leq1$, Lemma~\ref{lem:thickening} gives the
claim.
\end{proof}

\paragraph{Injective placement of ports.}
\begin{lemma}[Reserved local port labels]
\label{lem:reserved-ports}
Assume bounded qubit and check density per coarse lattice cell.  Give each
possible port in a coarse cell its complete local label: the layer species,
the subsite in that cell, and the local check-incidence label.  Let
$\Delta_p=O(1)$ be the maximum number of such labels in a cell.  There is a
constant refinement factor $\lambda_{\mathrm{ref}}$ and an injective map
from all data ports to refined-grid vertices such that every port is moved
by at most a constant number $r_1$ of coarse lattice units.
\end{lemma}

\begin{proof}
Choose $\lambda_{\mathrm{ref}}$ so that each refined coarse cell contains
at least $\Delta_p$ reserved microvertices.  Fix an injection from the
finite set of local labels to those microvertices, and use the same lookup
rule in every coarse cell.  Ports with different local labels in one cell
have different images, while ports in different coarse cells lie in
disjoint refined blocks.  The map is therefore injective.  Its displacement
is bounded by the diameter of one refined coarse cell, which is a constant
independent of the code size.  The image need not remain in the same
coordinate plane.  Bounded normal displacement only enlarges the number of
occupied planes by a constant.
\end{proof}

\paragraph{Local pairing paths and congestion.}
For each bounded-weight check $s$, pair the even number of ports in
$f(\operatorname{supp}_Z(s)\cap D)$ by a fixed lookup rule for its local
check geometry.  Join each pair by a shortest refined-grid path inside a
fixed-radius neighborhood of $\operatorname{supp}(s)$.  There are only
finitely many local check geometries, so the path length is bounded by a
uniform constant $\ell_\mu$.  If an edge $e$ lies on such a path, the
corresponding check lies in a fixed-radius ball about $e$.  Bounded check
density therefore implies that at most a constant $c_\mu$ of these paths use
any one edge.  This gives the congestion bound without assuming that all ports
of a check lie in one plane.

\paragraph{Local gauging theorem.}
\begin{theorem}
\label{thm:local-gauging}
Assume that the measured pure-type logical representatives are supported
in at most $t_0=O(1)$ coarse coordinate planes per block, with a common normal axis for a given Pauli type across the participating blocks.  Consider one
block, two equal-size blocks at a fixed bounded cell separation, or a courier
pair consisting of a block and a smaller block placed against one of its
faces.  Use the refined cubic-grid box spanning the participating blocks, with
$m\geq1$ parallel ancilla qubits on every grid edge, the port map of
Lemma~\ref{lem:reserved-ports}, unit-square and bundle cycle generators, and
the local pairing paths described above.  Suppose all such boxes have aspect
ratio at most $A=O(1)$.  Then there are constants $\beta_1>0$ and
$w_0<\infty$, independent of block size, such that with
$\beta_0=\min\{1,m\beta_1\}$:
\begin{enumerate}
 \item every deformed stabilizer has weight at most $w_0$ and bounded
 diameter, every qubit belongs to at most $w_0$ stabilizers, and the
 ancilla contains $O(mN^3)=O(n)$ qubits;
 \item without a bare injection qubit, the deformed distance is at least
 $\beta_0d$, where $d$ is the least distance of the blocks involved.  In
 particular, the multiplicity $m_0:=\lceil1/\beta_1\rceil$ gives
 $\beta_0=1$, so the deformed code keeps the full distance $d$;
 \item with one bare injection qubit, the deformed code has distance one,
 but every logical class outside the injected-qubit subgroup has weight at
 least $\beta_0d$;
 \item for a courier pair with larger-block distance $d_{\rm large}$, every
 logical class outside the group $\mathcal Q_1$ of
 Lemma~\ref{lem:encoded-port-quotient} generated by the smaller block has
 weight at least $\beta_0d_{\rm large}$;
 \item the protocol implements the projective measurement of the selected
 logical Pauli.
\end{enumerate}
\end{theorem}

\begin{proof}
A refined-grid vertex has degree at most six, so a vertex Gauss operator
has weight at most $1+6m$.  A unit-square cycle operator has weight four and
a bundle cycle weight two.  Let $w_C=O(1)$ be the maximum check weight of the participating blocks.  A modified data check has weight at most
$w_C+\lfloor w_C/2\rfloor\ell_\mu=O(1)$, because its at most $w_C$ ports are
joined in pairs by paths of length at most $\ell_\mu$.  Each edge belongs to
two vertex stars, at most four unit squares, at most $m-1$ bundle cycles, and
at most $c_\mu=O(1)$ modified data checks.  The analogous incidence bounds for
vertices and data qubits follow from bounded check density.  All generators
have bounded geometric diameter.  Unit squares generate the cycle space of
a rectangular grid box: plaquettes may be successively peeled from any
cycle because the box is contractible.  The box has $\Theta(mN^3)$ edge qubits,
and the layer code has $n=\Theta(N^3)$ qubits.  For a courier pair, the box
of the larger block extended across the adjacent face has aspect ratio at most
twice that of the larger block's box.

Let $r_1$ be the maximum port displacement in coarse units.  After constant
refinement, the image of a representative from at most two blocks is
contained in at most
\begin{equation}
 t_p\leq 2t_0\lambda_{\mathrm{ref}}(2r_1+3)=O(1)
 \label{eq:number-port-planes}
\end{equation}
refined coordinate planes.  The harmless additive constant covers cell
boundary conventions.  Since the box aspect ratio is at most $A$,
Corollary~\ref{cor:cubic-box-relative-expansion} yields, for the grid with
single edges,
\begin{equation}
 \beta(G,U)\geq \frac{1}{2At_p}=: \beta_1>0,
\end{equation}
and Corollary~\ref{cor:edge-multiplicity} gives
$\beta(G^{(m)},U)\geq m\beta_1$.  Proposition~\ref{prop:gauging-distance}
therefore gives ordinary deformed distance at least
\begin{equation}
 \beta_0d,\qquad
 \beta_0=\min\{1,m\beta_1\}.
\end{equation}
For two blocks, use the product-code clause of that proposition.  For a
courier pair, Lemma~\ref{lem:encoded-port-quotient} gives item~4.  For a
bare injection qubit, Lemma~\ref{lem:bare-port-quotient} gives the claimed
relative distance and identifies the exceptional injected logical subgroup (every other class has weight at least $\beta_0d$).
In the ideal protocol, initialize edge qubits in $|0\rangle$, measure the deformed checks, read the product of the Gauss outcomes, measure the edge qubits in $Z$, and update the data Pauli frame from those edge outcomes. Finally, the standard gauging-measurement argument of Ref.~\cite{WilliamsonYoderGauging} applies because the
graph is connected and the port map is injective.  The product of all Gauss
operators is the measured Pauli, initialization and final edge readout
remove the ancilla, and the recorded Gauss parity is its projective
measurement outcome.
\end{proof}

\paragraph{Star order at circuit level.}
Theorem~\ref{thm:local-gauging} bounds the static distance.  At circuit level, a fault on a star ancilla partway through its CNOTs leaves $X$ on the remaining targets of the star, a hook.  With the copies of each edge applied back to back, one hook can cover every copy of an edge, so the $m$ copies no longer cost $m$ faults.  The following order avoids this.

\begin{lemma}[Copy-by-copy star order]
\label{lem:copy-order}
Use the grid of Theorem~\ref{thm:local-gauging} with the same number $m$ of parallel ancillas on every edge, and suppose $m\beta_1\ge1$.  Measure every vertex star with one ancilla whose CNOTs act copy by copy: on copy $1$ of every incident edge, then on copy $2$ of every incident edge, and so on up to copy $m$.  The order of the edges within a round and the labelling of the copies at each vertex are free.  Let $w_X$ be the largest weight of an $X$ check of the blocks, and let $F$ be a set of circuit faults in a gauging window whose net $X$-type effect on data and edge qubits is a nontrivial logical operator of the deformed code.  If every star applies its port CNOT first, then
\begin{equation}
 |F|\ \ge\ \frac{d_X}{\max\{5,\lfloor w_X/2\rfloor+1\}}, \tag{P63a} \label{eq:copy-order}
\end{equation}
and for any position of the port CNOT, $|F|\ge d_X/\max\{6,\lfloor w_X/2\rfloor+1\}$.  For layer-code blocks, $w_X\le6$, so $|F|\ge d_X/6$ in both cases.
\end{lemma}

\begin{proof}
The $X$-type effect of a single fault consists of the following mechanisms: an $X$ error on a data qubit; an $X$ error on one copy of one edge, including a wrong edge preparation or readout; a star hook; or a hook of a block $X$ check, which after multiplication by that check is $X$ on at most $\lfloor w_X/2\rfloor$ data qubits.  A fault before the first CNOT of a star applies the whole star, a stabilizer, and can be dropped.  A fault on a CNOT of a star produces at most one star hook and one edge or port error.  A fault on a CNOT of a block check produces at most one block hook and one data error.  Other faults produce one mechanism.  Let $D_s$ be the number of data errors, counting each block hook as its at most $\lfloor w_X/2\rfloor$ data errors, and let $S$ and $K$ be the numbers of edge-copy errors and of star hooks.

Let $E$ be the net effect.  Below, $\delta$ refers to the single-copy grid $G$.  By the bundle checks and Proposition~\ref{prop:cg-exact}, $E=X(D)\,X(\delta S_0)$, with $X$ on every copy of every edge of $\delta S_0$, where $D\oplus1_{S_0\cap U}$ is an $X$ logical of the original code that is nontrivial modulo $\langle1_U\rangle$.  Fix a copy $c$.  A star hook $h$ at vertex $v_h$ that starts in round $r_h$ puts $X$ on copy $c$ of no edge if $c<r_h$, of every edge at $v_h$ if $c>r_h$, and of a subset $J_h$ of the edges at $v_h$ if $c=r_h$.  Since $v_h$ has degree at most six, $J_h=\pi_h\oplus\epsilon_h\,\delta\{v_h\}$ with $|\pi_h|\le3$ and $\epsilon_h\in\{0,1\}$.  Hence
\begin{equation*} \delta S_0=\sigma_c\oplus\pi_c\oplus\delta W_c, \end{equation*}
where $\sigma_c$ is the set of edges whose copy $c$ carries an edge error, $\pi_c=\bigoplus_{h:\,r_h=c}\pi_h$, and $W_c$ is the symmetric difference of the vertices $v_h$ with $r_h<c$ and of the vertices $v_h$ with $r_h=c$ and $\epsilon_h=1$.  Let $s_c=|\sigma_c|$, let $K_c$ count the hooks with $r_h=c$, and let $K_{\le c}$ count those with $r_h\le c$.  The set $U_c=S_0\oplus W_c$ obeys $|\delta U_c|\le s_c+3K_c$.

Multiplying $E$ by the stars of $W_c$ gives the equivalent deformed logical $X(D\oplus1_{W_c\cap U})\,X(\delta U_c)$.  By Proposition~\ref{prop:cg-exact}, $D\oplus1_{W_c\cap U}\oplus1_{U_c\cap U}$ and its sum with $1_U$ are nontrivial $X$ logicals of the original code, so each has weight at least $d_X$.  Each vertex carries at most one port, and the single-copy grid has $\beta(G,U)\ge\beta_1$ (proof of Theorem~\ref{thm:local-gauging}).  Taking the lighter of the two logicals gives
\begin{align*} d_X&\le|D|+|W_c|+\min\{|U_c\cap U|,|U\setminus U_c|\}\\ &\le|D|+K_{\le c}+\frac{s_c+3K_c}{\beta_1}. \end{align*}
Summing over $c=1,\ldots,m$ and using $1/\beta_1\le m$ gives $m\,d_X\le m|D|+mK+m(S+3K)$, that is, $d_X\le|D|+S+4K$.  If every port CNOT comes first, no hook contains a port, so $|D|\le D_s$.  Otherwise each hook adds at most one port, so $|D|\le D_s+K$.  A single fault therefore adds at most $5$ (port first) or $6$ (otherwise) to the right side through a star, and at most $\lfloor w_X/2\rfloor+1$ through a block check.  This proves the bound.
\end{proof}

In Proposition~\ref{prop:slice-bound}, the lemma replaces, for circuit-level $X$-type faults of a gauging window, the count in which every qubit of the net operator carries a fault; the bounds for the other fault types are unchanged.  Three remarks delimit it.  First, it needs no hook-safe schedule for the block checks: such a schedule matters only for reaching the static value $\widetilde d_X$ rather than the fraction in Eq.~\eqref{eq:copy-order}.  Second, with back-to-back copies a hook can cover all copies of an edge, and the term $3K_c$ becomes $3mK$; Sec.~\ref{sec:cg-circuit} and the $m_0=2$ hardware run of Sec.~\ref{sec:hardware} show the resulting loss.  Third, the lemma assumes the same multiplicity on every edge.  For grids with mixed multiplicities, a per-vertex enumeration of all hooks (\texttt{hook\_suffix\_check.py}; every multiplicity profile in $\{1,2,3\}^{\deg}$ for degrees two to six) finds no undetected hook that covers a multiplied edge completely when the star applies the first copy of every multiplied edge before its single edges.  Copy-by-copy orders that place a single edge first fail at some mixed vertices, and back-to-back orders fail at almost all of them.

\section{Exact distance condition and compressed gauging grids}
\label{sec:compressed}
This section proves the exact form of the gauging distance bound, stated as
main-text Proposition~III.1.  It derives the constraints used to design
compressed grids, i.e.\ smaller gauging grids, found by exact search, for which
the deformed code keeps the $X$ distance $d_X$.  It then reports these grids,
their circuit fault distances, their sampled failure rates, and the
consequences for the resource estimate of Sec.~\ref{sec:resource-estimate}.
It also treats ports that face each other and gives a lower bound on the size
of any local grid.  The architecture theorem does not use these results.  It
uses the thick grid of Sec.~\ref{sec:gauging}.

\subsection{Setting}
Let the undeformed code have check matrices $H_X$, $H_Z$ and $X$ distance
$d_X$.  Let $\overline P=X(U)$ be the measured representative, supported on
the port set $U$.  The gauging graph $G=(V,E)$ is connected, every port $u\in U$
is attached to its own vertex, and edge $e$ carries $m_e\ge1$ parallel ancilla
qubits.  The deformed code has the following checks: the original $X$ checks;
the vertex stars $A_v$ (on the edge copies at $v$ and the attached port); the
cycle checks of a cycle basis of the multigraph, which includes the two-edge
cycles between parallel copies (Corollary~\ref{cor:edge-multiplicity}); and,
for every original $Z$ check $c$, the deformed check $c'=Z(c)\,Z(\gamma_c)$.
Here $\gamma_c$ is a set of grid paths pairing the ports of $c\cap U$.  For $S\subseteq V$ write $\delta S$ for
the set of edges of $G$ with exactly one end in $S$, $X(\delta S)$ for $X$ on
every copy of these edges, and $w_m(\delta S)=\sum_{e\in\delta S}m_e$ for the
number of copies.

\begin{proposition}[Exact deformed $X$ distance]
\label{prop:cg-exact}
An $X$-type operator $L$ on data and edge qubits commutes with all cycle checks
and all deformed $Z$ checks if and only if
\begin{equation}
 L=X(D)\,X(\delta S),\qquad S\subseteq V,\qquad
 D\oplus 1_{S\cap U}\in\ker H_Z .
 \label{eq:cg-form}
\end{equation}
Such an $L$ is a nontrivial logical of the deformed code if and only if
$D\oplus 1_{S\cap U}$ is not in $\mathrm{rowspace}(H_X)+\langle 1_U\rangle$.
Consequently, with
$\mathcal L=\ker H_Z\setminus(\mathrm{rowspace}\,H_X+\langle1_U\rangle)$,
\begin{align}
 \widetilde d_X&=\min_{T\subseteq U}\bigl[\mathrm{cut}_G(T)+c(T)\bigr],
 \label{eq:cg-formula}\\
 \mathrm{cut}_G(T)&=\min_{S:\,S\cap U=T}w_m(\delta S),\nonumber\\
 c(T)&=\min\{|D|:\ D\oplus1_T\in\mathcal L\}.\nonumber
\end{align}
\end{proposition}

\begin{proof}
Let $E_L$ be the edge part of $L$.  It commutes with every cycle check, and the
cycle checks span the cycle space of the multigraph.  So $E_L$ lies in the
orthogonal complement of the cycle space, the cut space: $E_L=\delta S$ for some
$S\subseteq V$, unique up to complement because $G$ is connected.  Moreover,
$\delta S$ contains either all or none of the copies of an edge because the
two-edge cycles are checks.  For a deformed check $c'$, the overlap with $L$ has
parity $|D\cap c|+|\delta S\cap\gamma_c|$.  A path of $\gamma_c$ crosses
$\delta S$ an odd number of times exactly when one of its two ends lies in $S$.
Hence $|\delta S\cap\gamma_c|\equiv|c\cap U\cap S|$, and commutation with every
$c'$ is $H_Z(D\oplus1_{S\cap U})=0$.  Conversely every operator of this form
commutes with all cycle and deformed $Z$ checks.  Multiplying $L$ by
$\prod_{v\in S}A_v$ removes $X(\delta S)$ and adds $X$ on the ports in $S$,
leaving the data operator $X(D\oplus1_{S\cap U})$.  The deformed $X$ stabilizer
group is generated by the original $X$ checks and the stars.  The product of
all stars is $X(U)$ on the data, so $L$ is a stabilizer exactly when
$D\oplus1_{S\cap U}\in\mathrm{rowspace}(H_X)+\langle1_U\rangle$.  The weight of
$L$ is $|D|+w_m(\delta S)$.  Minimizing first over $S$ with $S\cap U=T$ and
then over $D$ gives Eq.~\eqref{eq:cg-formula}.
\end{proof}

\begin{corollary}[Relation to relative expansion]
\label{cor:cg-beta}
For every $T\subseteq U$, $c(T)\ge d_X-\min\{|T|,|U\setminus T|\}$.  Hence
$\beta(G,U)\ge1$ implies $\widetilde d_X\ge d_X$, and $\widetilde d_X\ge d_X$
holds if and only if $\mathrm{cut}_G(T)\ge d_X-c(T)$ for every $T\subseteq U$.
\end{corollary}

\begin{proof}
If $D\oplus1_T$ is nontrivial modulo $1_U$, then both $D\oplus1_T$ and
$D\oplus1_{U\setminus T}=D\oplus1_T\oplus1_U$ are nontrivial $X$ logicals of the
undeformed code, of weight at least $d_X$, so $|D|\ge d_X-|T|$ and
$|D|\ge d_X-|U\setminus T|$.  If $\beta\ge1$ then
$\mathrm{cut}_G(T)\ge\min\{|T|,|U\setminus T|\}$ for every $T$ with a positive
minimum, and the remaining sets $T\in\{\emptyset,U\}$ contribute $c(T)\ge d_X$.
The last statement is Eq.~\eqref{eq:cg-formula}.
\end{proof}

The bound $c(T)\ge d_X-\min\{|T|,|U\setminus T|\}$ counts every separated
port.  The next corollary counts the ports only up to multiplication by $X$
checks.

\begin{corollary}[Reduced port weight]
\label{cor:cg-reduced}
For $T\subseteq U$ let
\begin{equation}
 \kappa(T)=\min\bigl\{|R|:\ R\oplus1_T\in
 \mathrm{rowspace}(H_X)+\langle1_U\rangle\bigr\}
 \label{eq:cg-kappa}
\end{equation}
be the least weight of a set of data qubits that agrees with $T$, or with
$U\setminus T$, up to $X$ stabilizers.  Then
$\kappa(T)\le\min\{|T|,|U\setminus T|\}$ and
\begin{equation}
 c(T)\ge d_X-\kappa(T).
 \label{eq:cg-reduced}
\end{equation}
Hence $\widetilde d_X\ge d_X$ whenever
$\mathrm{cut}_G(T)\ge\min\{\kappa(T),d_X\}$ for every $T\subseteq U$.
\end{corollary}

\begin{proof}
The sets $R=1_T$ and $R=1_{U\setminus T}$ are admissible in
Eq.~\eqref{eq:cg-kappa}, which gives the first inequality.  Let
$D\oplus1_T\in\mathcal L$ and let $R$ attain $\kappa(T)$.  The set
$\mathcal L$ is a union of cosets of
$\mathrm{rowspace}(H_X)+\langle1_U\rangle$, so
$D\oplus R=(D\oplus1_T)\oplus(R\oplus1_T)\in\mathcal L$.  Every element of
$\mathcal L$ is a nontrivial $X$ logical of the undeformed code, so
$|D|+|R|\ge|D\oplus R|\ge d_X$.  This is Eq.~\eqref{eq:cg-reduced}.  For the
last statement, a set $T$ with $\kappa(T)\le d_X$ contributes
$\mathrm{cut}_G(T)+c(T)\ge\kappa(T)+d_X-\kappa(T)$ to
Eq.~\eqref{eq:cg-formula}, and a set with $\kappa(T)>d_X$ contributes at least
$\mathrm{cut}_G(T)\ge d_X$.
\end{proof}

\paragraph{Remark: flat ports are sufficient, not necessary.}
Lemma~\ref{lem:thickening} bounds every cut of the grid from below by the
number of ports that it separates.  It needs the ports to lie in a bounded
number of planes.  Corollary~\ref{cor:cg-reduced} asks for less: a cut need only match the reduced weight $\kappa$ of those ports.  In a local code the
reduced weight can be far below the number of ports.  Let $A$ be a set of
qubits inside a region that supports no nontrivial $Z$ logical.  By the
cleaning lemma \cite{BravyiTerhal2009}, the restriction of $1_U$ to that
region equals the restriction of a product $\sigma$ of $X$ checks.  Multiply
$1_{U\cap A}$ by the checks in $\sigma$ that lie inside $A$.  The result is
supported on the qubits of $A$ that share a check with a qubit outside $A$, so
$\kappa(U\cap A)$ is at most the number of these boundary qubits.  The script
\texttt{port\_claims\_check.py} confirms Eq.~\eqref{eq:cg-reduced} and this
boundary bound by exact computation on \PcInstances{} instances.  On an
explicit block, a representative of weight \PcDenseWeight{} has
\PcDensePorts{} ports in one box, of reduced weight \PcDenseKappa{}.  This
suggests that a grid filling the block keeps the distance for every
representative of a logical class, not only for flat ones.  We do not prove
or use such a statement.  The architecture uses the slab representatives, for
which Lemma~\ref{lem:thickening} gives an explicit constant.

Two features of the exact condition explain why much smaller grids keep the
distance.  First, the requirement $d_X-c(T)$ never exceeds $d_X$, whereas
relative expansion asks for $\min\{|T|,|U\setminus T|\}$, which can be as large
as $|U|/2$.  For the explicit slabs $|U_a|$ exceeds $d_X$ ($12$ against $5$ at
$s=2$, $17$ against $7$ at $s=3$).  Second, the requirement vanishes for every
$T$ with $c(T)\ge d_X$, that is, for port sets that are not close to a logical
representative or to its complement.  The planar grid of Sec.~\ref{sec:two-block} has a cut of five edges between the blocks, and this cut has the minimum ratio, so $\beta=5/12$ and
Proposition~\ref{prop:gauging-distance} alone guarantees only
$\widetilde d_X\ge\lceil25/12\rceil=3$.  In Eq.~\eqref{eq:cg-formula} the set
$T=U_a$ contributes $\mathrm{cut}_G(U_a)+c(U_a)=5+0$, because
$1_{U_a}=\overline X_a$ itself lies in $\mathcal L$.  The sets
$T\in\{\varnothing,U\}$ contribute $c(\varnothing)=c(U)=d_X=5$.  An exact
CP-SAT computation shows that no other $T$ does better, so $\widetilde d_X=5$.
We computed the minimum-weight deformed logicals of four grids exactly and
decomposed them as in Eq.~\eqref{eq:cg-form}.  The four grids are the planar
grid and the compressed grid ($5=5+0$) and two grids from a pruning sequence
($4=2+2$ and $3=2+1$).  In each case every copy of each cut edge is present and
$D\oplus1_{S\cap U}$ is a nontrivial class (\texttt{prop1\_check.csv}).

\begin{lemma}[Design constraints and grid size]
\label{lem:cg-design}
Fix a candidate multigraph $\Gamma$ and consider subgraphs $G\subseteq\Gamma$ with
multiplicities $m_e\in\{0,1,\ldots,m_{\max}\}$.  (i)~If $X(D)X(\delta S)$ is a
nontrivial deformed logical on some $G$, then for every $S'\subseteq V(\Gamma)$
with $S'\cap U=S\cap U$ every $G$ that keeps the distance satisfies
$\sum_{e\in\delta_\Gamma S'}m_e\ge d_X-|D|$.  (ii)~A connected $G$ with a cycle
basis uses $|E_m|$ edge ancillas, $|V|$ star ancillas, and $|E_m|-|V|+1$ cycle
ancillas, $2|E_m|+1$ in total, where $|E_m|=\sum_em_e$.
\end{lemma}

\begin{proof}
(i)~On any $G\subseteq\Gamma$ the operator $X(D)X(\delta_GS')$ exists, satisfies
Eq.~\eqref{eq:cg-form} because the condition involves only $S'\cap U$, and is
nontrivial by Proposition~\ref{prop:cg-exact}.  Its weight must be at least
$d_X$.  (ii)~The cycle space of a connected multigraph has dimension
$|E_m|-|V|+1$.
\end{proof}

By Lemma~\ref{lem:cg-design}(ii), minimizing $\sum_em_e$ minimizes the qubits
of the grid.  The design procedure alternates between an integer program and an
exact CP-SAT search.  The integer program minimizes $\sum_em_e$ subject to all
constraints of type (i) found so far.  The search looks for a deformed logical
lighter than $d_X$.  The program is a relaxation, so its optimum bounds the
true optimum within $\Gamma$ from below.  When the search finds no light
logical, the design is optimal within $\Gamma$.  The candidate superset is the
planar grid of Sec.~\ref{sec:two-block} with optional extra rows.  Further
constraints keep the deformed code local and of bounded weight.  A flow
formulation enforces connectivity.  Every bounded face of the planar design
must be one lattice cell (cycle weight at most five).  For every port pair of
every block $Z$ check, one shortest superset path must be present, so that
deformed $Z$ checks keep the weight of the planar grid.  Without these limits
the optimum is smaller, but its deformed $Z$ checks reach weight
\cgUncappedZw{} (Table~\ref{tab:cg-designs}).  The scripts are
\texttt{graph\_gauging.py} (deformed code), \texttt{grid\_designer.py} and
\texttt{run\_design.py} (constraint generation) in
\texttt{numerical/compressed\_grids}.

\begin{table*}[t]
\caption{Gauging grids for the two-block measurement of $\overline X_1^{(a)}\overline X_1^{(b)}$ on $[[4,2,2]]$-input blocks.  Grid qubits are edge, vertex-star and cycle ancillas, $2|E|+1$ for a connected grid.  Weights: largest vertex-star, cycle and deformed $Z$ check.  $\widetilde d_X$: exact deformed distance (CP-SAT).  FD: exact circuit fault distance of $\overline Z_1^{(a)}\overline Z_1^{(b)}$ under uniform circuit noise, with the star CNOT order given.}
\label{tab:cg-designs}
\begin{ruledtabular}
\begin{tabular}{rlrrrcrl}
$s$ & Grid & Vertices & Edges & Qubits & Weights & $\widetilde d_X$ & FD\\
\hline
2 & planar grid (Sec.~\ref{sec:two-block}) & 105 & 184 & 369 & 5/4/7 & 5 & 5 (Table~\ref{tab:two-block}), data first\\
2 & no weight limits & 31 & 35 & 71 & 6/2/17 & 5 & --\\
2 & unit faces, shortest paths (two doubled edges) & 33 & 47 & 95 & 6/5/7 & 5 & 3, data first\\
2 & single multiplicity, data last & 39 & 53 & 107 & 5/5/7 & 5 & 5\\
3 & planar grid & 203 & 370 & 741 & 5/4/7 & 7 & $=d_X$ (Sec.~\ref{sec:two-block})\\
3 & unit faces, shortest paths & 53 & 82 & 165 & 6/5/7 & 7 & not computed\\
\end{tabular}
\end{ruledtabular}
\end{table*}

\subsection{Circuit fault distance and the star CNOT order}
\label{sec:cg-circuit}
Proposition~\ref{prop:cg-exact} concerns the deformed code.  In a
syndrome-extraction circuit, an $X$ fault on a vertex-star ancilla after its
$k$th CNOT leaves $X$ on the remaining targets of that star.  The circuit fault
distance therefore obeys the same decomposition, with $c(T)$ and
$\mathrm{cut}_G(T)$ evaluated over an enlarged fault set: single qubits, every suffix of every star's CNOT sequence, and every suffix of every block $X$ check.  Two mechanisms lower the distance
of the first compressed grid to \cgFDComp.  First, when a vertex carries a
doubled edge, a fault between the CNOTs onto its two copies puts $X$ on both,
and the two-edge cycle check does not see this.  A copy-by-copy order avoids this: the star applies the first copy of every doubled edge before its single edges and the second copies afterwards, so a fault that leaves $X$ on one copy of an edge but not the other is detected by the two-edge check (Lemma~\ref{lem:copy-order} for equal multiplicities; \texttt{hook\_suffix\_check.py} for mixed ones).  We recomputed the hook-aware surrogate described below for the grids of Table~\ref{tab:cg-designs} with this order and the port data qubit last.  The grid with two doubled edges ($95$ qubits) then reaches $5=d_X$ instead of $3$, and the $s=3$ grid with multiplied edges reaches $7=d_X$ instead of $4$ (its value for the original order, not computed before).  The grid without weight limits reaches only $4$ instead of $3$, through the second mechanism with the port last: one fault leaves $X$ on the port and on the last edge.  With the port first, the grids without weight limits, with two doubled edges, with single multiplicity, and at $s=3$ give $5$, $4$, $3$ and $6$.  The full circuit detector error models were not recomputed for these orders (\texttt{star\_order\_fd.py} and \texttt{table\_s8\_star\_orders.csv} in \nolinkurl{numerical/compressed_grids/}).  Second, when the port data qubit comes
first in a star's sequence, a fault after the star's second CNOT leaves $X$ on
all but one of its edges.  This is equivalent to $X$ on the port and on that
one edge.  Three such faults reproduce a deformed logical of the form of
Eq.~\eqref{eq:cg-form} with $|D|=2$ and a cut of three edges.  A design
with single multiplicity and the port data qubit last in every star avoids both
mechanisms.  It uses \cgSafeQ{} grid qubits and has exact circuit fault distance
\cgFDSafe$=d_X$ for $\overline Z_1^{(a)}\overline Z_1^{(b)}$
(Table~\ref{tab:cg-designs}).  CP-SAT computed the exact circuit distances on
the full circuit detector error model (\texttt{circuit\_fault\_distances.json},
15 to 48 minutes each).  A code-capacity surrogate adds every hook suffix (the
$X$ pattern left by one ancilla fault partway through a star) as a single
fault.  It reproduces the circuit values (\cgFDMone{} with the data qubit
first, \cgFDSafe{} with it last) in about two minutes and serves as the design
oracle.  The single-multiplicity design at $s=3$ did not converge: after $399$
iterations the best design found so far has $169$ grid qubits, and the lower
bound of the relaxation is below it.

\subsection{Sampled failure rates}
Table~\ref{tab:cg-mc} compares the grids under the uniform circuit noise of
Sec.~\ref{sec:two-block} at $p=2\times10^{-3}$.  Each CSS sector is decoded by
BP+OSD-0 (belief propagation followed by ordered-statistics decoding of order
zero).  The measured pair fails \cgMCSafeZZ{} times as often through the grid
with the circuit rule as through the planar grid (95\% interval
[\cgMCSafeZZLo, \cgMCSafeZZHi]).  At $p=10^{-3}$ the counts are $19$ and $17$
of $30{,}000$.  These samples do not resolve a difference of $20\%$.  The
reported bit fails about a third as often, because it is the product of fewer
star outcomes.  At $s=3$ only the first compressed grid was sampled.  Its
measured pair fails $1.30$ times as often as through the planar grid (95\%
interval [0.83, 2.05], $20{,}000$ shots), and its circuit distance was not
computed.  Results are in \texttt{compressed\_validation.csv}.  The script
\texttt{sim\_compressed.py} builds the circuits from the two-block
construction of Sec.~\ref{sec:two-block}.

\begin{table*}[t]
\caption{Two-block measurement at $s=2$ under uniform circuit noise, $p=2\times10^{-3}$, $2s$ rounds per phase, BP+OSD-0 per sector, $60{,}000$ shots per sector.  Failures and, in brackets, the ratio to the planar grid with its 95\% interval.  $m$: reported bit; any $X$: any $X$-sector observable.}
\label{tab:cg-mc}
\begin{ruledtabular}
\begin{tabular}{lrrlll}
Grid & Qubits & FD & $\overline Z_1^{(a)}\overline Z_1^{(b)}$ & $m$ & any $X$\\
\hline
planar grid & 369 & 5 & 175 & 1863 & 2354\\
doubled edges, data first & 95 & 3 & 262 [1.50; 1.24--1.81] & 485 [0.26; 0.24--0.29] & 998 [0.42; 0.39--0.46]\\
single multiplicity, data first & 107 & 3 & 249 [1.42; 1.17--1.73] & 587 [0.32; 0.29--0.35] & 1097 [0.47; 0.43--0.50]\\
single multiplicity, data last & 107 & 5 & 192 [1.10; 0.89--1.35] & 585 [0.31; 0.29--0.34] & 1049 [0.45; 0.41--0.48]\\
\end{tabular}
\end{ruledtabular}
\end{table*}

\subsection{Higher-rate inputs}
For iceberg inputs $[[K+2,K,2]]$ at $s=2$ the explicit blocks have exact
distances $(d_X,d_Z)=(5,4)$ for $K=2,4,6,8$ and $n=64K+96$ data qubits.
Including the extraction ancillas and the compressed grid, the cost per logical
qubit falls from $247$ at $K=2$ to \cgIcePerLogical{} at $K=8$, against
\cgFourTwoTwoPerLogical{} for the $[[4,2,2]]$ input with the planar grid.  It
remains \cgIceVsSurface{} times the cost of a bare rotated surface code of the
same distance (\texttt{input\_family.csv}).  At $s=3$ the $[[6,4,2]]$ input has
$d_Z=6$ exactly; $d_X=7$ was found but not proved.

\subsection{Resource estimate}
The estimate of Sec.~\ref{sec:resource-estimate} charges each computing block
$n(1+a+m_0r)$ qubits with $m_0r=2$, so the grid is half of every block.  In the
two-block simulation the planar grid is \cgGridShare\% of the qubits.  We reran
\texttt{resource\_estimate.py} with the measured ratio of grid to block data
qubits and all other settings as in Sec.~\ref{sec:resource-estimate}
(Table~\ref{tab:resource-assumptions}).  The serial layer-code peak is then
$\cgResVfivePeak$ (estimator default), $\cgResPaperGridPeak$ (planar grid),
$\cgResSafePeak$ (compressed grid with the circuit rule), and
$\cgResFloorPeak$ with no grid at all.  The storage crossovers are at
$d\approx\cgResVfiveCross$, $\cgResPaperGridCross$, $\cgResSafeCross$, and
$\cgResFloorCross$.  The serial surface-code layout needs $4.1\times10^5$
qubits, so the remaining gap lies in the factories and the distillation
recursion.  The ratio is measured on planar grids of $s=2$ blocks.  Applying it
to the large blocks of the estimate is an extrapolation
(\texttt{resource\_estimate\_compressed.md}).

\subsection{Ports that face each other}
\label{sec:facing-ports}
The cut obstruction of Proposition~\ref{prop:cut-obstruction} limits a thin
measurement layer that joins two blocks side by side.  It does not limit a thin
layer between ports that face each other.  The next proposition states what
such a layer achieves.  The architecture theorem does not use a thin layer
between facing ports: all its joint measurements use the box-shaped grid of
Sec.~\ref{sec:gauging}.

Let $C$ be a CSS code and $\overline P=X(U)$ a nontrivial $X$ logical, as in
Sec.~\ref{sec:compressed}.  Let $H$ be a connected graph whose vertices
include the ports $U$.  Take two copies $C_a,C_b$ of the code and two copies
$H_a,H_b$ of the graph.  Join every port of $H_a$ to the same port of $H_b$ by
one edge, which we call a rung.  We call the resulting graph the prism over
$H$.  Let $\widetilde d_X^{(H)}$ be the deformed $X$ distance when
$\overline P$ is gauged on $H$ in a single copy, with
$\widetilde d_X^{(H)}=\infty$ if that deformed code has no logical qubit.

\begin{proposition}[Facing ports]
\label{prop:facing-ports}
Gauge $\overline X_a\overline X_b=X(U_a\sqcup U_b)$ on the prism over $H$.
The deformed code satisfies
\begin{equation}
 \min\bigl\{d_X,\,2\widetilde d_X^{(H)}\bigr\}\ \le\ \widetilde d_X\ \le\
 2\widetilde d_X^{(H)},\qquad \widetilde d_Z\ge d_Z .
 \label{eq:facing-ports}
\end{equation}
\end{proposition}

\begin{proof}
The $Z$ bound is Proposition~\ref{prop:gauging-distance}.  By
Proposition~\ref{prop:cg-exact}, applied to $C_a\otimes C_b$, a nontrivial
deformed $X$ logical has the form $X(D_a)X(D_b)X(\delta S)$ with
$S=S_a\sqcup S_b$.  The vectors $\ell_a=D_a\oplus1_{S_a\cap U}$ and
$\ell_b=D_b\oplus1_{S_b\cap U}$ lie in $\ker H_Z$, and $(\ell_a,\ell_b)$ is
not the sum of a pair of $X$ stabilizers and a multiple of $(1_U,1_U)$.  The
cut $\delta S$ contains the cuts $\delta_HS_a$ and $\delta_HS_b$ inside the two
copies and one rung for every port in
$(S_a\cap U)\mathbin\triangle(S_b\cap U)$.

Suppose first that $\ell_a\oplus\ell_b$, read on one copy, is not an $X$
stabilizer.  It is then a nontrivial $X$ logical of $C$.  The triangle
inequality for the Hamming distance gives
\begin{equation*}
 |D_a|+|D_b|+|(S_a\cap U)\mathbin\triangle(S_b\cap U)|
 \ \ge\ |\ell_a\oplus\ell_b|\ \ge\ d_X .
\end{equation*}
Suppose instead that $\ell_a\oplus\ell_b$ is an $X$ stabilizer.  If $\ell_a$
were in $\mathrm{rowspace}(H_X)+\langle1_U\rangle$, then $\ell_b$ would be in
the same coset, because $1_U$ is not a stabilizer, and $(\ell_a,\ell_b)$ would
be trivial.  So $\ell_a$ and $\ell_b$ lie in the set $\mathcal L$ of
Proposition~\ref{prop:cg-exact}.  Then $X(D_a)X(\delta_HS_a)$ and
$X(D_b)X(\delta_HS_b)$ are nontrivial logicals of the single-copy deformed
code, and each has weight at least $\widetilde d_X^{(H)}$.  This proves the
lower bound.

For the upper bound let $X(D)X(\delta_HS)$ be a nontrivial logical of weight
$\widetilde d_X^{(H)}$ of the single-copy deformed code.  Use the same $D$ and
the same $S$ in both copies.  No rung is cut.  The pair $(\ell,\ell)$ with
$\ell=D\oplus1_{S\cap U}\in\mathcal L$ is nontrivial by the argument above, so
the resulting operator is a nontrivial deformed logical of weight
$2\widetilde d_X^{(H)}$.
\end{proof}

In words, a layer of thickness two between facing ports keeps the full
distance exactly when, up to a factor of two, the graph $H$ keeps it on a
single block.  Table~\ref{tab:facing-ports} gives exact values from
\texttt{facing\_ports\_check.py}.  The first rows use two periodic
three-dimensional toric codes, as in Table~\ref{tab:interface-check}.  Their
membranes face each other, and $H$ is the periodic $L\times L$ grid on one
membrane.  The prism keeps the full distance $L^2$ with $5L^2$ edge qubits.
The single sheet through coplanar membranes of
Table~\ref{tab:interface-check} leaves $L$.  The rows with a spanning tree use a graph $H$ that loses distance on a single
copy.  There the two ends of Eq.~\eqref{eq:facing-ports} coincide, and the
prism has distance $2\widetilde d_X^{(H)}$.

If $C$ encodes one logical qubit, gauging $\overline P$ in a single copy leaves
no logical qubit.  Then $\widetilde d_X^{(H)}=\infty$ for every connected $H$
that contains the ports, and Eq.~\eqref{eq:facing-ports} gives
$\widetilde d_X\ge d_X$.  Equality holds, because $\overline X_a$ remains a
nontrivial deformed logical.  A spanning tree of the ports therefore suffices:
two facing blocks with one logical qubit each are measured jointly at full
deformed distance with $O(|U|)$ grid qubits, of order $N^2$ for a layer-code
slab.  \texttt{facing\_ports\_k1\_check.py} confirms this exactly for two planar
surface codes ($L=3,4,5$) and for two Steane codes, with $H$ a path through the
ports: the prism keeps $d_X$ in every case.  The blocks of the architecture
encode $K=\Theta(\sqrt f)$ logical qubits, so this case does not apply to them,
and for $K\ge2$ the question of Sec.~\ref{sec:asymptotic-size} remains open.

\begin{table*}[t]
\caption{Exact deformed $X$ distances for ports that face each other (Proposition~\ref{prop:facing-ports}).  $\widetilde d_X^{(H)}$: the logical gauged on $H$ in a single copy.  Prism: the joint logical of two copies gauged on two copies of $H$ joined by one rung per port.  Bounds: the two ends of Eq.~\eqref{eq:facing-ports}.  Sheet: the joint logical gauged on one open sheet that contains both membranes side by side ($H=1$ in Table~\ref{tab:interface-check}).  All values are CP-SAT optima.  Source: \texttt{facing\_ports\_check.csv}.}
\label{tab:facing-ports}
\begin{ruledtabular}
\begin{tabular}{llrrrrr}
Codes and measured logical & Graph $H$ & $d_X$ & $\widetilde d_X^{(H)}$ & Bounds & Prism & Sheet \\
\hline
two 3D toric codes, $L=3$, membranes & periodic $3\times3$ grid & 9 & 9 & $[9,18]$ & 9 & 3 \\
two 3D toric codes, $L=4$, membranes & periodic $4\times4$ grid & 16 & 16 & $[16,32]$ & 16 & 4 \\
two 2D toric codes, $L=4$, $\overline X_1\overline X_2$ & spanning tree of the torus grid & 4 & 2 & $[4,4]$ & 4 & -- \\
two 2D toric codes, $L=4$, $\overline X_1\overline X_2$ & torus grid & 4 & 4 & $[4,8]$ & 4 & -- \\
two 2D toric codes, $L=6$, $\overline X_1\overline X_2$ & spanning tree of the torus grid & 6 & 2 & $[4,4]$ & 4 & -- \\
two 2D toric codes, $L=6$, $\overline X_1\overline X_2$ & torus grid & 6 & 6 & $[6,12]$ & 6 & -- \\
\end{tabular}
\end{ruledtabular}
\end{table*}

\subsection{Asymptotic size: a lower bound and an open question}
\label{sec:asymptotic-size}
The thick grid of Sec.~\ref{sec:gauging} satisfies $\beta\ge1$ with $O(n)$
edges.  By Corollary~\ref{cor:cg-beta} it therefore satisfies the exact
condition, so compression never needs more qubits than that grid.  This
subsection shows that it cannot need fewer than order $N^3$ for a joint
measurement of side-by-side blocks.  For a single logical operator the question
remains open.

We call a gauging graph \emph{local with constants $(\ell_0,\Delta)$} if its
vertices are points of $\mathbb R^3$, every edge joins two points at distance
at most $\ell_0$, and every vertex is an end of at most $\Delta$ edge copies.
A nearest-neighbor grid with bounded check weight is of this kind.

\begin{proposition}[Size of a local gauging graph]
\label{prop:transport-bound}
In the setting of Proposition~\ref{prop:cg-exact}, let $G$ be local with
constants $(\ell_0,\Delta)$, let $0<\alpha\le1$, and suppose
$\widetilde d_X\ge\alpha d_X$.  Let $T\subseteq U$ with
$\varnothing\ne T\ne U$.  Put $k_T=\lceil\alpha d_X-c(T)\rceil$ and
$M_T=\lfloor k_T/\Delta\rfloor$.  Let $r_1\le r_2\le\cdots$ be the distances
from the port vertices of $T$ to the nearest port vertex of $U\setminus T$, in
increasing order.  If $M_T\ge1$, the number $|E_m|=\sum_em_e$ of edge qubits
satisfies
\begin{equation}
 |E_m|\ \ge\ \frac{\Delta}{\ell_0}\sum_{i=1}^{M_T}r_i .
 \label{eq:transport-bound}
\end{equation}
\end{proposition}

\begin{proof}
By Eq.~\eqref{eq:cg-formula}, $\mathrm{cut}_G(T)\ge\alpha d_X-c(T)$, and
$\mathrm{cut}_G(T)$ is an integer, so $\mathrm{cut}_G(T)\ge k_T$.  This cut is
the least number of edge copies whose removal separates the port vertices of
$T$ from those of $U\setminus T$.  By the max-flow min-cut theorem, $G$
contains $k_T$ paths from port vertices of $T$ to port vertices of
$U\setminus T$, no two of which share an edge copy.  Shorten each path to the
part between its last port vertex of $T$ and the next port vertex of
$U\setminus T$.  At most $\Delta$ of the paths start at one vertex, because
they leave it along distinct edge copies.  In particular $M_T$ is at most the
number of ports in $T$.  A path that starts at distance $r$ from the port
vertices of $U\setminus T$ has at least $r/\ell_0$ edges.  Order the paths
by this distance.  The $j$th path
starts at distance at least $r_{\lceil j/\Delta\rceil}$.  The paths share no
edge copy, so
$|E_m|\ge\ell_0^{-1}\sum_{j=1}^{k_T}r_{\lceil j/\Delta\rceil}
\ge\Delta\ell_0^{-1}\sum_{i=1}^{M_T}r_i$.
\end{proof}

\begin{corollary}[Side-by-side blocks and separated products]
\label{cor:coplanar-volume}
Let $G$ be local with constants $(\ell_0,\Delta)$, and suppose
$\widetilde d_X\ge\alpha d_X\ge\Delta$ with $0<\alpha\le1$.
\begin{enumerate}
\item Let $C=C_a\otimes C_b$ and $\overline P=\overline X_a\overline X_b$ with
port sets $U_a,U_b$, as in Corollary~\ref{cor:thin-interface}.  Suppose there
are constants $\sigma,L>0$ such that, for every $r>0$, at most $\sigma Lr$
port vertices of $U_a$ lie within distance $r$ of the port vertices of $U_b$.
Then
\begin{equation}
 |E_m|\ \ge\ \frac{(\alpha d_X-\Delta)^2}{2\Delta\sigma L\ell_0}.
 \label{eq:coplanar-volume}
\end{equation}
\item Let $T\subseteq U$ be such that $X(T)$ commutes with every check of $C$
and $X(T)\notin\langle S_X(C),\overline P\rangle$.  Suppose the port vertices
of $T$ are at distance at least $g$ from those of $U\setminus T$.  Then $|E_m|\ge(\alpha d_X-\Delta)\,g/\ell_0$.
\end{enumerate}
\end{corollary}
The corollary concerns nearest-neighbor gauging grids.  It does not cover other local ancilla systems, such as a code block used as the ancilla or homological measurement \cite{IdeHomological}; whether those can be smaller is open.

\begin{proof}
In both parts $1_T\in\mathcal L$, so $c(T)=0$ with $D=\varnothing$.  In
part~1, $T=U_a$ and $1_{U_a}\in\mathcal L$ by
Corollary~\ref{cor:thin-interface}.  Hence $k_T=\lceil\alpha d_X\rceil$, and
$M_T\ge1$ with $\Delta M_T\ge\alpha d_X-\Delta$.  Apply
Proposition~\ref{prop:transport-bound}.  In part~1 the $i$ nearest port
vertices lie within distance $r_i$, so $i\le\sigma Lr_i$ and
$\sum_{i\le M_T}r_i\ge M_T^2/(2\sigma L)$.  In part~2 every $r_i$ is at
least $g$.
\end{proof}

\paragraph{Application to layer codes.}
For blocks built from balanced good inputs, $d_X=\Theta(N^2)$ and the blocks
have linear size $\Theta(N)$.  Take two blocks side by side, that is,
adjoining in a direction parallel to their slab ports.  The slab ports of
block $a$ have bounded density in a bounded number of planes.  Those within
distance $r$ of block $b$ lie in a strip of width $r+O(1)$ and length
$\Theta(N)$ along the common face.  Distinct port vertices are at least one
grid spacing apart.  The hypothesis of part~1 therefore holds with
$L=\Theta(N)$ and a constant $\sigma$, and Eq.~\eqref{eq:coplanar-volume}
gives $|E_m|=\Omega(N^3)$.  Part~2 applies inside one block.  Let $x'$ and
$x''$ be nontrivial input $X$ logicals whose supports lie on data sheets that
a gap $g$ in the $y$ direction separates.  The prefix parities of
Theorem~\ref{thm:slab-resolved} are linear in the input logical.  The backbone
of $x'$ lies between its first and last selected junctions.  The slab of
$x'+x''$ is therefore the disjoint union of the slabs of $x'$ and $x''$, and
$T$, the slab of $x'$, satisfies the hypothesis of part~2.  The script
\texttt{port\_claims\_check.py} confirms these three properties on an explicit
block.  For $g=\Theta(N)$ the bound is again $\Omega(N^3)$.  The
$\Theta(N^3)$ size of the spanning grid is thus optimal, up to constants, for
joint measurements of side-by-side blocks and for products of separated
logical operators.  Compressed grids give at most a constant factor there.

\paragraph{What remains open.}
For a single logical operator inside one block, no set $T$ with $c(T)=0$ and
distant complement need exist.  A lower bound would follow from the following
property: for a disk $H$ of $r^2$ ports in the slab plane, with $r\le N$, some
minimum-weight logical representative $\ell$ meets $H$ in at least
$\gamma|H|$ qubits for a constant $\gamma>1/2$.  Then $D=\ell\oplus1_H$
satisfies $D\oplus1_H=\ell\in\mathcal L$, so
$c(H)\le|\ell|+|H|-2|\ell\cap H|\le d_X-(2\gamma-1)|H|$.  (For
$\gamma\le1/2$ this argument gives no constraint.)  Suppose the slab ports
have bounded areal density.  Then only $O(\epsilon r^2)$ ports of $H$ lie
within in-plane distance $\epsilon r$ of the rim of the disk.
Proposition~\ref{prop:transport-bound} with $T=H$ and $\alpha=1$ then gives
$\Omega(r^3)$ edge qubits for a small constant $\epsilon$, and
$\Omega(N^3)$ at $r=\Theta(N)$.  The property is not proved for the explicit
realization.  If it holds, compression is a constant-factor gain for every
measurement, a planar grid on a single block loses distance, and by
Proposition~\ref{prop:facing-ports} so does a thin layer between facing
ports.  If it fails, grids of size $o(N^3)$ may exist for single logical
operators.
\section{Pure-\texorpdfstring{$X/Z$}{X/Z} compilation of Clifford+T}
\label{sec:gates}

\begin{figure}[t]
\centering
\includegraphics[width=\columnwidth]{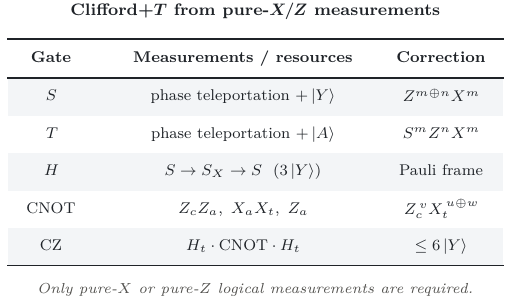}
\caption{Measurement-based compilation of $S$, $T$, $H$, CNOT, and CZ from pure-$X/Z$ logical measurements, $|Y\rangle$/$|A\rangle$ resources, and Pauli-frame updates. The displayed circuits are ideal identities. Their fault-tolerant realization uses the geometric and spacetime conditions developed in Secs.~\ref{sec:gauging}--\ref{sec:ft}.}
\label{fig:gate-compilation}
\end{figure}

The following formulas make the ideal logical gate algebra explicit. Fault-tolerant realization also depends on the geometric and spacetime conditions developed in Secs.~\ref{sec:gauging} and~\ref{sec:ft}. An outcome bit $m=0$ denotes eigenvalue $+1$. An outcome bit $m=1$ denotes eigenvalue $-1$. Products of correction operators act from right to left. All formulas use pure-$X$ or pure-$Z$ measurements and Pauli frame updates. We specify output wires and candidate resource costs below.

\paragraph{Phase teleportation.}
Define $R_\theta=\operatorname{diag}(1,e^{i\theta})$. Prepare an auxiliary logical qubit $a$ in $R_\theta|+\rangle$. Measure $Z_dZ_a$ with bit $m$. Then measure $X_d$ with bit $n$. Discard $d$ and retain $a$. Apply
\begin{equation}
 C_{mn}=R_{2\theta}^{\,m}Z_a^nX_a^m.
 \label{eq:phase-correction}
\end{equation}
The output is $R_\theta|\psi\rangle$ up to a global phase. For $\theta=\pi/2$ this implements $S$ using one $|Y\rangle$, with correction $Z^{m\oplus n}X^m$. For $\theta=\pi/4$ it implements $T$ using one $|A\rangle$, with correction $S^mZ^nX^m$. The possible $S$ correction uses at most one further $|Y\rangle$ and another phase teleportation. Preallocate that candidate resource when a branch-independent resource count is needed.

\begin{proof}
Write $|\psi\rangle=\alpha|0\rangle+\beta|1\rangle$. The unnormalized retained state after the two measurements is
\begin{align}
 m=0:&\quad \tfrac12\bigl(\alpha|0\rangle+(-1)^n e^{i\theta}\beta|1\rangle\bigr),\\
 m=1:&\quad \tfrac12\bigl((-1)^n\beta|0\rangle+e^{i\theta}\alpha|1\rangle\bigr).
\end{align}
Applying Eq.~\eqref{eq:phase-correction} gives respectively $R_\theta|\psi\rangle/2$ and $e^{i\theta}R_\theta|\psi\rangle/2$. Each branch has probability $1/4$, independent of the input, so the same identities hold with an arbitrary reference entangled with the input.
\end{proof}

\paragraph{An $X$-axis phase and a Hadamard.}
Define $S_X=HSH$. Prepare $a$ in $Z|Y\rangle$. Measure $X_dX_a$ with bit $m$. Then measure $Z_d$ with bit $n$. Retain $a$ and apply $X^{m\oplus n}Z^m$. This implements $S_X$ up to a global phase. It is the $X/Z$-exchanged phase-teleportation identity, since $H|Y\rangle=e^{i\pi/4}Z|Y\rangle$. So the sequence
\begin{equation}
 S\ \longrightarrow\ S_X\ \longrightarrow\ S
\end{equation}
implements $H$ up to a global phase, because
\begin{equation}
 SS_XS=e^{i\pi/4}H.
\end{equation}
This uses three $|Y\rangle$ states and requires no physical Hadamard as an input primitive.

\paragraph{Data-retaining form.}
The identities above retain the auxiliary qubit. The rotated state ends on
the resource wire. On the data path the architecture instead uses the
equivalent form that retains the data wire. For $R_\theta$, prepare $a$ in
$R_\theta|+\rangle$. Measure $Z_dZ_a$ with bit $m$, then measure $X_a$ with
bit $n$. Discard $a$ and retain $d$. Apply $R_{2\theta}^{\,m}Z_d^n$. In the
two branches the retained state is
$\alpha|0\rangle+(-1)^ne^{i\theta}\beta|1\rangle$ and, up to a phase,
$\alpha|0\rangle+(-1)^ne^{-i\theta}\beta|1\rangle$. The correction is
$S^mZ^n$ for $T$ and $Z^{m\oplus n}$ for $S$. For $S_X$, prepare $a$ in
$Z|Y\rangle$. Measure $X_dX_a$ with bit $m$, then measure $Z_a$ with bit
$n$. Retain $d$ and apply $X^{m\oplus n}$. Every branch has probability
$1/4$, independent of the input. Take an arbitrary resource state
$|\Phi\rangle_{aE}=\sum_c|c\rangle_a|\phi_c\rangle$. The retained state in
branch $(m,n)$ is
$\tfrac{1}{\sqrt2}\sum_b(-1)^{n(b\oplus m)}\psi_b|b\rangle_d\otimes|\phi_{b\oplus m}\rangle_E$
(the $X$-basis analogue holds for $S_X$). This state is again diagonal on
the retained wire. So Lemma~\ref{lem:defective-teleport} and
Lemma~\ref{lem:A5} hold verbatim for this form. With this form, and with
CNOT retaining both of its wires, a data logical never leaves its data
block. Only the resource slot is measured. It is left in an eigenstate of
$X_a$ or $Z_a$ with known sign. Before a subsequent $ZZ$ courier
delivery into a free factory slot, measure its logical $X$ with a protected
one-block gauging window. For result $r$, put $Z^r$ in the frame. This
prepares $|+\rangle$ in every branch of nonzero probability. Indeed,
$Z^r\Pi_r(X)=|+\rangle\langle x_r|$, where $X|x_r\rangle=(-1)^r|x_r\rangle$.
This preparation is necessary after a data-retaining $S_X$ has measured
the resource in $Z$. Direct reuse of a $Z$ eigenstate as the destination
of the $ZZ$ courier measures the sender in the computational basis.
More precisely, take the courier identity (S6) with the destination $b$ in
a state $\sigma$ that is independent of the sender $q$ and its reference.
Averaged over the outcomes $m,n$ and corrected by $X_b^mZ_b^n$, the map
from $q$ to $b$ is
\[
 \rho\longmapsto\tfrac{1+\lambda}{2}\,\rho+\tfrac{1-\lambda}{2}\,Z\rho Z,
 \qquad \lambda=\mathrm{Tr}(X\sigma).
\]
It is the identity exactly when $\sigma=|+\rangle\langle+|$. For
$\sigma=|-\rangle\langle-|$ it is a known $Z$, which the frame absorbs. A $Z$
eigenstate has $\lambda=0$ and dephases the resource completely, whatever
its sign. The free slot was either prepared at the birth of its factory block
or read out at its previous consumption, so it is in a product state with all other
systems. The outcome $r$ of its $X$ measurement therefore neither depends
on them nor changes them.
Either form may be used inside a factory.

\paragraph{CNOT.}
For control $c$, target $t$, and ancilla $a$ initialized to $|+\rangle$, measure in this order:
\begin{equation}
 Z_cZ_a\;(u),\qquad X_aX_t\;(v),\qquad Z_a\;(w).
\end{equation}
Discard $a$. Retain $(c,t)$. The correction is
\begin{equation}
 Z_c^vX_t^{u\oplus w}.
\end{equation}
To verify this directly, write $\Pi_m(P)=(I+(-1)^mP)/2$. The unnormalized branch map before correction is
\begin{equation}
 K_{uvw}=\langle w|_a\,\Pi_v(X_aX_t)\Pi_u(Z_cZ_a)\,|+\rangle_a.
\end{equation}
Expanding the two projectors gives
\begin{equation}
 Z_c^vX_t^{u\oplus w}K_{uvw}
   =\frac{e^{i\phi_{uvw}}}{2\sqrt2}\operatorname{CNOT}_{c\to t}
\end{equation}
with a branch-dependent global phase $e^{i\phi_{uvw}}$. This establishes the channel identity. Each of the eight branches has probability $1/8$. No resource state is required.

\paragraph{CZ and universality.}
Apply $H_t$, then $\operatorname{CNOT}_{c\to t}$, then $H_t$. This implements CZ, using the preceding constructions, with at most six $|Y\rangle$ states. Together with preparation of $|0\rangle$ and $|+\rangle$, the verified CNOT, H, S and T formulas generate Clifford+T. All parity measurements involve at most two retained or ancillary logical qubits. We can schedule them as the one-block or two-block measurements covered by the architecture. We must assign each teleported output to its new logical wire and carry its Pauli frame forward.

\paragraph{Phase teleportation with a defective resource.}
The same computation with an arbitrary resource shows what a bad candidate
can do.  Let the auxiliary qubit $a$ and a system $E$ be in any joint state
$|\Phi\rangle_{aE}=|0\rangle_a|\phi_0\rangle+|1\rangle_a|\phi_1\rangle$.  A mixed
resource, or one entangled with other resources, is covered by taking $E$ to
contain a purifying system.  In
branch $(m,n)$ the retained state is, before correction,
\begin{equation}
 \tfrac{1}{\sqrt2}\sum_{b\in\{0,1\}}(-1)^{nb}\,\psi_b\,
 |b\oplus m\rangle_a\otimes|\phi_{b\oplus m}\rangle_E ,
 \label{eq:defective-teleport}
\end{equation}
where $|\psi\rangle=\psi_0|0\rangle+\psi_1|1\rangle$.  After $X_a^m$ this is
$\sum_b\psi_b|b\rangle_a\otimes|\epsilon_b\rangle_E$ for vectors
$|\epsilon_b\rangle$ independent of $\psi$.  That is, it equals
$(I\otimes|\epsilon_+\rangle+Z\otimes|\epsilon_-\rangle)|\psi\rangle$ with
$|\epsilon_\pm\rangle=(|\epsilon_0\rangle\pm|\epsilon_1\rangle)/2$.  The
remaining corrections $R_{2\theta}^mZ^n$ are diagonal.  Hence, relative to the
ideal output $R_\theta|\psi\rangle$, every branch acts on the retained wire as
$\psi\mapsto I\psi\otimes|\epsilon'_+\rangle+Z\psi\otimes|\epsilon'_-\rangle$
with $|\epsilon'_\pm\rangle\in\mathcal H_E$ independent of $\psi$.
Equivalently, counting the slot and $E$ as inputs, every branch acts as an
operator $I\otimes K_I+Z\otimes K_Z$ with $K_I,K_Z$ linear maps from the slot
and $E$ to $E$.  This holds whatever the resource state and whatever it is
entangled with.  The
same holds when the $S$ correction of a $T$ teleportation is itself
teleported with a defective $|Y\rangle$ slot.  This follows because a product
of diagonal operators is diagonal.  Section~\ref{sec:ft} uses this in place of a
resource-basis twirl (see Lemma~\ref{lem:defective-teleport}).

\paragraph{Algebraic verification.}
The script \texttt{reproducibility\_checks.py} evaluates all four $S$ branches, four $T$ branches, four $S_X$ branches, and eight CNOT branches.  The script \texttt{data\_retaining\_check.py} does the same for the data-retaining forms.  It also checks, for $500$ random resource states entangled with an environment, that every branch map is diagonal on the retained wire (\nolinkurl{data_retaining_check.csv}).  It checks proportionality to the target unitary, branch probabilities, and the Hadamard composition to tolerance $10^{-12}$.  The script \texttt{resource\_defect\_check.py} checks Eq.~\eqref{eq:defective-teleport} for random resource states entangled with an environment.  The symbolic identities above establish the channel formulas.  The finite matrix checks provide reproducible cross-checks of every branch.

\section{Fault tolerance and universal architecture theorem}\label{sec:ft}

\begin{figure*}[t]
\centering
\includegraphics[width=\textwidth]{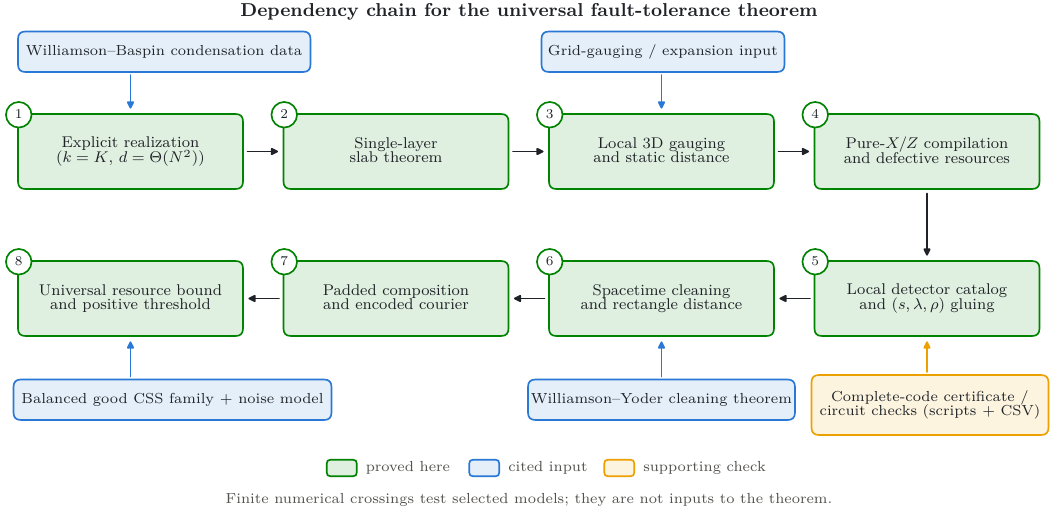}
\caption{Dependency map for the universal fault-tolerance theorem. Green boxes form the proof chain. Blue boxes are cited inputs. Amber boxes are finite supporting checks. The supporting checks and numerical crossings are not hypotheses of Theorem~\ref{thm:A24}.}
\label{fig:ft-dependency}
\end{figure*}

\paragraph{The argument in plain terms.}
This section is long because it handles every operation of the schedule.
Its shape is short. The main text (Secs.~III~B and IV~A there) states it
in words. An undetected logical error needs a fault pattern that no
detector notices. Split such a pattern into pieces connected through
common detectors. At least one piece causes the error. (i) A piece that
lies inside one operation and its surrounding idle rounds needs at least
$\min\{\beta_0d,R\}$ faults. Either the errors it leaves form a logical of the code at one time, with
a fault on every qubit of that logical, or a wrong outcome repeats through
all $R$ rounds.  Lemma~\ref{lem:relative-rectangle-distance} and the direct
slice argument of Proposition~\ref{prop:slice-bound} give this bound. (ii) A piece that reaches from one
operation to the next must stay on one block for the whole padding between
them. Two connected faults are at most $\tau=O(1)$ rounds apart. So it
needs about $R_{\rm pad}/\tau$ faults (Lemma~\ref{lem:primitive-paths} and
Theorem~\ref{thm:padded-protected-composition}). The same lemma keeps the
neighborhoods of distinct resources $R/\tau$ apart
(Lemma~\ref{lem:resource-separation}).
(iii) To apply (i) without assuming perfect states at the start of an
operation, every time cut carries the syndrome, the logical frame, and the
last measurement records. Each piece is judged by its effect relative to
the fault-free evolution of that incoming data
(Lemmas~\ref{lem:rectangle-restriction} and~\ref{lem:contained-cut}).
(iv) Small courier blocks can expose only the resource they carry. Errors
created there are charged to the stage that creates them, and then to
distillation (Lemmas~\ref{lem:encoded-courier-distance}
and~\ref{lem:earliest-stage-charging}). (v) A minimum-cardinality decoder fails
only on a large connected set of fault locations. A fixed fraction of
these locations are faults. Counting such sets gives the threshold.
Figure~\ref{fig:ft-dependency} shows how the lemmas depend on each other.

\begin{center}
\fbox{\begin{minipage}{0.94\columnwidth}
\textbf{Detector convention.}  Physical detector vertices are only the bounded-support rows of $D^{\rm loc}$.  We use the full left-kernel space $\mathcal R^{\rm full}$ to check boundary algebra.  This space has additional relations, possibly macroscopic.  We never insert these additional relations into the decoder graph, and we never use them as physical detectors.
\end{minipage}}
\end{center}

\paragraph{Conventions for faults and adaptive branches.}
A circuit location carries a finite set of nonidentity Pauli labels.
In the local-stochastic Pauli model considered here, each faulty location is the ideal operation followed by one selected Pauli on its support.
So a realized fault set contains at most one mechanism above each circuit location.
If $A$ is a set of mechanisms supported on distinct locations, local stochastic noise means
\begin{equation}
  \Pr[F\supseteq A]\leq p^{|A|};                                      \tag{A1}
\end{equation}
if $A$ contains two labels above one location, the event on the left is empty.
We write $M$ for the total number of mechanism vertices.
We reserve $F$ for the realized random set.

We formulate the decoder using a fixed causal location skeleton and a \emph{local branch-uniform detector catalog}. For a realized branch $h$, write $D_h^{\rm loc}$ for the physical detector rows selected from that catalog. Write $O_h$ for protected effects. Write $\Gamma_h$ for the resulting fault graph. Let $\Gamma_{\rm un}$ be the graph generated by the union of the same local catalog over the finite branch alternatives. Only $D^{\mathrm{loc}}$ defines $\Gamma_h$, $\Gamma_{\rm un}$, connected components, cluster counting, the temporal edge range $\tau$, or any separation length below.

This physical detector catalog is distinct from the algebraic closure of stabilizer relations at a code-deformation boundary.  For a
primitive $g$ with boundary check matrices $H_g^-$ and $H_g^+$ we write
\begin{equation}
 \mathcal R_g^{\mathrm{full}}:=\{(u,v):uH_g^-=vH_g^+\}.                 \tag{A2}
\end{equation}
The space $\mathcal R_g^{\mathrm{full}}$ is used only to audit the boundary-state
and gluing algebra.  Its elements are not detector vertices of the fault graph
merely because they belong to this left kernel.  A macroscopic stabilizer
dependency is never inserted into $D^{\mathrm{loc}}$.
At a controlled location the classical history selects one operation from a
fixed finite list of bounded-support Clifford templates.  Every branch
selects a subcollection of the fixed local detector catalog.  The union
graph is fixed and has bounded degree, without conditioning the local-stochastic
noise law on a prior global branch history.  Concretely, $F$ is a random set
of mechanisms of the whole union skeleton, and (A1) holds for every set $A$ of
mechanisms on distinct locations of that skeleton.  A mechanism on a location
that the realized branch does not execute has no effect.  The counting steps,
(A12)--(A14) of Theorem~\ref{thm:A11} included, use only this law.  The last
step of the proof of Theorem~\ref{thm:A24} also uses that $F$ is drawn
independently of the ideal measurement randomness, and
Theorem~\ref{thm:A24q} relaxes this.

\paragraph{Heterogeneous and biased Pauli rates.}
The single parameter $p$ in (A1) is only a domination parameter.
Suppose each mechanism $a$ has a possibly location- and Pauli-dependent parameter $p_a$.
For every set $A$ of mechanisms on distinct circuit locations, suppose the physical distribution obeys
\begin{equation*}
 \Pr[F\supseteq A]\leq\prod_{a\in A}p_a,
 \qquad \sup_a p_a\leq p.
\end{equation*}
Then (A1) follows immediately.
Every threshold and resource statement below then continues to hold with this $p$.
Arbitrary fixed Pauli bias, unequal rates for gates, preparations, measurements and resets, and local correlations already covered by this joint domination inequality require no change to the proof.
Preparation and readout faults are explicit mechanisms in templates T3--T5 of Sec.~\ref{sec:catalog}.
This observation does not by itself extend the theorem to coherent CPTP faults or leakage.
Sec.~\ref{sec:general-noise} treats these.

\begin{lemma}[Bounded fault-graph degree]\label{lem:A2}
There are constants $a_{\rm det},b_{\rm det},a_{\rm loc}<\infty$,
depending only on the fixed syndrome-extraction circuits, such that every
detector contains at most $a_{\rm det}$ circuit mechanisms, every mechanism
flips at most $b_{\rm det}$ detectors, and every circuit location has at most
$a_{\rm loc}$ Pauli labels.  Consequently
\begin{equation}
 \deg(\Gamma_{\rm un})
 \leq b_{\rm det}(a_{\rm det}-1)+a_{\rm loc}-1=:z=O(1).             \tag{A3}
\end{equation}
\end{lemma}
\begin{proof}
Each row of $D^{\mathrm{loc}}$ has bounded spacetime support by
Proposition~\ref{prop:uniform-local-detectors} below, so only locations in a
bounded neighborhood can flip it.  (That proposition counts phenomenological
mechanisms.  Each circuit mechanism has at most $c_1$ phenomenological images
by Proposition~\ref{prop:nn-extraction}.  Each phenomenological mechanism
is the image of boundedly many circuit mechanisms in its light cone of depth
$L_*$.  So the circuit-level constants $a_{\rm det},b_{\rm det}$ of this lemma
are bounded multiples of the phenomenological constants of the same name
there.)  Conversely a Pauli at one
location propagates through only a bounded number of gates before the next
round boundary and hence flips only boundedly many detectors.  A neighbor of
a mechanism either has another label at the same location or shares one of
its at most $b_{\rm det}$ detectors, proving (A3).  The same bounds hold after
taking the union over the finite list of branch operations.
\end{proof}

\paragraph{Resource conventions.}
We use outcome bit $0$ for eigenvalue $+1$ and bit $1$ for eigenvalue $-1$.
Every compilation identity of Sec.~\ref{sec:gates} is understood as an equality of Kraus
maps, up to global phase. Each such identity specifies the retained output wire and its Pauli
frame.  Resource errors are described by defective subsystems rather than by
a fixed error basis (Definition~\ref{def:defective-family} below).

\paragraph{Uniform resource-state assumption.}
The resource layer uses only fixed-size logical factory codes and the same local layer-code primitives as the data path. The Steane $7\!\to\!1$ and punctured Reed--Muller $15\!\to\!1$ circuits below do not grow with the target distance. Protected logical operations on layer-code blocks implement their coordinates. Distillation iterates by moving candidate states through encoded courier stages of increasing block distance. No perfect external magic-state source or nonlocal factory connectivity is assumed. The sole distance-one exception is the raw injection boundary. The quotient-distance and earliest-stage charging lemmas isolate it before later encoded transfers are counted.

\paragraph{Explicit one-output factory primitives.}
We use the standard code-based $7\!\to\!1$ $|Y\rangle$ factory on the Steane
$[[7,1,3]]$ code. We also use the $15\!\to\!1$ $|A\rangle$ factory on the
punctured Reed--Muller $[[15,1,3]]$ code \cite{Reichardt,BravyiKitaev,LitinskiMSD}.
At the logical level both are fixed in the same encode--transversal-phase--recover--decode form
\begin{equation}
 \mathcal F_Q=\mathrm{Dec}_Q\circ\mathcal R_Q\circ\mathrm{Syn}_Q
 \circ U_Q^{\rm tr}\circ\mathrm{Enc}_Q .                         \tag{A4a}
\end{equation}
For the Steane factory, $\mathrm{Enc}_Q$ prepares encoded $|+\rangle$.
Here $U_Q^{\rm tr}$ is the fixed transversal $S/S^\dagger$ orientation that maps it to
encoded $|Y\rangle$. Its seven physical phase gates are implemented by the
phase-teleportation identity of Sec.~\ref{sec:gates}. Each coordinate uses one
preassigned $|Y\rangle$ candidate.  For the Reed--Muller factory, $U_Q^{\rm tr}$
is the conventional transversal $T/T^\dagger$ layer of the punctured
Reed--Muller code. It is again implemented coordinatewise, by the fifteen
preassigned $|A\rangle$ candidates. The fixed $T$ versus $T^\dagger$ convention
is absorbed into the known Clifford/frame convention of the factory.
$\mathrm{Syn}_Q$ extracts the CSS syndrome, $\mathcal R_Q$ applies a
predetermined minimum-weight Pauli recovery, and $\mathrm{Dec}_Q$ returns the
single retained logical output.  The factory always produces an output rather
than postselecting. In the zero-error branch, Eq.~(A4a) is exactly the
standard ideal $|Y\rangle$ or $|A\rangle$ factory map.
Tables~\ref{tab:steane-map}--\ref{tab:factory-map} give the coordinate
matrices and the candidate-to-syndrome map used by $\mathcal R_Q$.
The script \texttt{factory\_map\_audit.py} checks the ideal transversal phase orientation
and writes \texttt{factory\_map\_audit.csv}.

\begin{definition}[Local-stochastic defective resource family]
\label{def:defective-family}
Let $\mathcal S$ be a finite set of resource slots, each an encoded logical
qubit that should hold an ideal resource $|R_i\rangle\in\{|A\rangle,|Y\rangle\}$
in the Pauli frame of the realized branch.  The family is
\emph{local-stochastic defective with parameter $q$} if its joint state, with
everything else in the computation collected into a system $E$, has the form
\begin{equation}
 \rho=\sum_{B\subseteq\mathcal S}\pi(B)\,
 \Bigl(\bigotimes_{i\notin B}|R_i\rangle\langle R_i|\Bigr)\otimes\sigma_{B,E},
 \tag{A4}
\end{equation}
where $\pi$ is a probability distribution with
$\sum_{B\supseteq A}\pi(B)\le q^{|A|}$ for every $A\subseteq\mathcal S$, and
each $\sigma_{B,E}$ is an arbitrary state of the defective slots $B$ together
with $E$.
\end{definition}

A defective slot may hold any state. This includes a state entangled with other defective slots, with data, or with the environment. No error basis is assumed. A good slot is exactly ideal. It is in tensor product with everything else.

\begin{lemma}[Defective-resource phase teleportation]
\label{lem:defective-teleport}
In the phase-teleportation gadget of Sec.~\ref{sec:gates}, in either its
resource-retaining or its data-retaining form, with target
rotation $R_\theta$, replace the resource by an arbitrary state of the
auxiliary qubit and a system $E$.  Then in every measurement branch the
retained output equals $(R_\theta\otimes I_E)K$ applied to the input, with
$K\psi=I\psi\otimes|\epsilon_+\rangle+Z\psi\otimes|\epsilon_-\rangle$ for vectors
$|\epsilon_\pm\rangle\in\mathcal H_E$ independent of the input state $\psi$
(an operator $I\otimes K_I+Z\otimes K_Z$ when the auxiliary qubit and $E$ are
counted as inputs, as in the proof of Lemma~\ref{lem:A5}).  The same holds for $\theta=\pi/4$ when the conditional $S$
correction is teleported with an arbitrary $|Y\rangle$-slot state.
\end{lemma}
\begin{proof}
For the resource-retaining form this is Eq.~\eqref{eq:defective-teleport}
and the remark following it, and for the data-retaining form it is the
branch formula of the paragraph ``Data-retaining form''.  In the first case, after
the $X^m$ correction the retained state is
$\sum_b\psi_b|b\rangle\otimes|\epsilon_b\rangle_E
=I\psi\otimes|\epsilon_+\rangle+Z\psi\otimes|\epsilon_-\rangle$, with
$|\epsilon_\pm\rangle=(|\epsilon_0\rangle\pm|\epsilon_1\rangle)/2$ independent of
$\psi$. The remaining corrections, and the $S$ correction
whether ideal or teleported with a defective slot, are diagonal in the
computational basis of the retained wire.  We write their product as
$R_\theta(a I+bZ)$, with $a,b$ scalars, or maps on the $|Y\rangle$-slot system absorbed into $E$ when the $S$ correction is
teleported with a defective slot. This gives the stated form with vectors
$a|\epsilon_+\rangle+b|\epsilon_-\rangle$ and $b|\epsilon_+\rangle+a|\epsilon_-\rangle$ in place of
$|\epsilon_+\rangle$ and $|\epsilon_-\rangle$.
\end{proof}

\begin{lemma}[Single-defect recovery]\label{lem:A5}
Let $Q$ be the $[[7,1,3]]$ Steane code or the punctured $[[15,1,3]]$
Reed--Muller code used by the factory map (A4a), with the coordinatewise
convention of Tables~\ref{tab:steane-map} and~\ref{tab:rm-map}: the seven
Steane candidates and fifteen Reed--Muller candidates are assigned to
coordinates $i$, and a conditional sign-correction slot is assigned to the
same coordinate as the injection it corrects.  Call coordinate $i$ defective
if its principal candidate or its correction slot is defective.  Assume the
compiled nonresource operations of the run act as their ideal logical
channels.  If at most one coordinate is defective, the decoded output is
exactly the ideal resource and is in tensor product with all other systems,
whatever the states of the defective slots and whatever they are entangled
with.  Hence a defective output requires defective slots at two distinct
coordinates, and in particular at least two defective slots.
\end{lemma}
\begin{proof}
Condition on the branch of all teleportation outcomes.  By
Lemma~\ref{lem:defective-teleport}, good coordinates receive their ideal
rotation. The defective coordinate $i$ (if any) receives it followed by an
operator $I\otimes K_I+Z_i\otimes K_Z$ with $K_I,K_Z$ acting on the defective
slots and $E$ only.  The state after the transversal layer is therefore
$|\overline\psi\rangle\otimes|\kappa_I\rangle+Z_i|\overline\psi\rangle\otimes
|\kappa_Z\rangle$, where $|\overline\psi\rangle$ is the ideal encoded output.
The $X$-check syndrome of $Z_i$ is the nonzero column $v_i$ of
Tables~\ref{tab:steane-map} and~\ref{tab:rm-map}, and of $I$ it is zero. So
the syndrome measurement selects one of the two terms and the predetermined
recovery $\mathcal R_Q$ maps it to $|\overline\psi\rangle$.  The result is
$|\overline\psi\rangle\otimes|\kappa'\rangle$ in every branch, so the decoded
output is the ideal resource and carries no correlation with $E$.  Distinct
columns are needed only for two different coordinates.  Equivalently, if
$Z_i$ and $Z_j$ had the same syndrome then $Z_iZ_j$ would be a $Z$-type
normalizer element of weight two, hence a stabilizer since $d_Z(Q)\ge3$.
\end{proof}

All possible conditional correction resources are assigned in the fixed schedule before a run, whether or not the run will use them. Each one is produced just before its coordinate is processed. An unused one is discarded. The lemmas need this fixed assignment, not live storage. Each principal or correction slot consumes a distinct candidate. Different distillation runs use disjoint candidate sets. So no candidate is reused across coordinates or runs. Let $c_Y$ be the maximum number of conditional correction slots of a fifteen-to-one run ($c_Y=15$ for one $S$ correction per coordinate). Then set
\begin{equation}
 C_A=\tbinom{15+c_Y}{2},\quad C_Y=\tbinom{7}{2},\quad
 C_{\rm dist}=\max(C_A,C_Y).                                     \tag{A6}
\end{equation}

\begin{lemma}[Always-output distillation]\label{lem:A7}
Suppose the candidate slots at level $r$ form a local-stochastic defective
family with parameter $q_r$ (Definition~\ref{def:defective-family}), distinct
runs use disjoint slot sets, and the compiled nonresource operations act as
their ideal logical channels.  Then the outputs of the runs form a
local-stochastic defective family with parameter
\begin{equation}
 q_{r+1}\leq C_{\rm dist}\,q_r^2.                                 \tag{A8}
\end{equation}
\end{lemma}
\begin{proof}
Condition on the defective set $B$ of the input family.  By
Lemma~\ref{lem:A5}, every run whose slots meet $B$ in at most one coordinate
outputs its ideal resource in tensor product with everything else, whatever
$\sigma_{B,E}$ is.  Let $B'$ be the set of runs whose slots meet $B$ in at
least two slots.  Averaging over $B$ with fixed $B'$ gives a state of the
form (A4) for the outputs, with defective set $B'$.  If $B'\supseteq A'$,
then $B$ contains a pair of slots of each run in $A'$; these pairs are
disjoint.  So a union bound over the at most $C_A$ or $C_Y$ pairs per run gives
$\sum_{B'\supseteq A'}\pi'(B')\le\prod_{u\in A'}C_u\,q_r^{2}\le
(C_{\rm dist}q_r^2)^{|A'|}$.  This proves (A8) without postselection, without
independence of resource errors, and without assuming any error basis for a
defective slot.
\end{proof}

No resource-basis twirl is used. Lemmas~\ref{lem:A5} and~\ref{lem:A7} do
not need one. The script \texttt{resource\_defect\_check.py} simulates
both factories with one defective slot in an arbitrary state entangled with
an environment. The decoded output equals the ideal output in every branch
of the Steane factory. It equals the ideal output in sampled branches of the
Reed--Muller factory, with every branch at the defective coordinate
enumerated. Good coordinates contribute branch-independent ideal operations. Defects at two
coordinates fail.

\paragraph{Injected resources form a defective family.}
Under the local-stochastic Pauli model, we condition on the realized fault set. Every raw resource is then $P_\iota|R\rangle$ for a Pauli $P_\iota$. A fault after the physical preparation or rotation is a Pauli. A Pauli before the rotation either acts trivially on $|+\rangle$ or becomes $Z$. Every later operation is a Clifford measurement circuit. All frame updates are Pauli. In the realized frame, each delivered resource is therefore $P_\iota|R\rangle$, with $P_\iota$ the residual logical Pauli on the traveling slot. The joint state is a mixture over fault sets of product states. Let $B$ be the set of sites with $P_\iota\neq I$. A site lies in $B$ exactly when $E_\iota$ occurs. Theorem~\ref{thm:A11}, Eq.~(A13), gives $\Pr[B\supseteq A,\,G]\le q_{\rm inj}^{|A|}$. Conditioning on $G$ multiplies this by at most two, when $\Pr[G^c]\le1/2$. So $\Pr[B\supseteq A\mid G]\le(2q_{\rm inj})^{|A|}$. Grouping the mixture by $B$ puts it in the form (A4), with parameter $q_0\le2q_{\rm inj}$. We then apply Lemma~\ref{lem:A7} level by level on $G$. This event is contained in the event $G_{\rm res}$, on which every noninjection compiled operation acts as its ideal logical channel (paragraph ``Residual components and the event $G_{\rm res}$'' below Theorem~\ref{thm:A11}).

\paragraph{A location-level committed-decoding bound.}
At commitment time $t_j$, the decoder uses all detectors of the realized branch that are available through $t_j+b$. It selects a minimum-cardinality mechanism set $M_j$, over the whole history up to $t_j+b$, whose syndrome on those detectors equals the observed one. It then commits the values of the observables due at $t_j$: logical measurement outcomes, adaptive branch choices, and Pauli-frame bits. Each value is evaluated from the raw outcomes, the effect of $M_j$, and frame terms given by earlier committed values. Nothing else is frozen: no mechanism set is carried from one commitment to the next, and $M_j$ may differ from $M_{j-1}$ on earlier mechanisms. Every observable committed at $t_j$ is a parity of outcomes available by $t_j$ together with such frame terms. Its committed value is \emph{wrong} when it differs from the value that the realized fault set $F$ produces, given the same earlier committed values. For Pauli faults this happens exactly when $F\oplus M_j$ has an odd effect on the observable. For an observable of a data or factory operation, the delivered resources are taken in their realized states $P_\iota|R\rangle$ (paragraph ``Injected resources form a defective family''). A change of a delivered resource is a resource defect, counted by the events $E_\iota$ below. It is not an error of the operation that consumes it. The effect of a mechanism set on such an observable is therefore evaluated relative to the delivered resources. That is, the boundary data at the later cut on $F$ of every terminal stage is taken as incoming data (Lemma~\ref{lem:canonical-gluing}). We call $\mathrm{Res}_j=F\oplus M_j$, restricted to mechanisms through $t_j+b$, the \emph{residual of commitment $t_j$}.

\begin{lemma}[Committed witness]\label{lem:A9}
If a value committed at $t_j$ is wrong, $\Gamma_{\rm un}$ contains a connected
set $S\subseteq\mathrm{Res}_j$ with $|S\cap F|\geq |S|/2$ such that either $S$
has empty full syndrome and the corresponding observable effect, or
\begin{equation}
 |S|\geq 1+\left\lfloor\frac{b-\tau}{\tau}\right\rfloor,            \tag{A10}
\end{equation}
where adjacent mechanisms differ in time by at most $\tau$.
\end{lemma}
\begin{proof}
Decompose $\mathrm{Res}_j$ into components, two mechanisms being adjacent when
they share an available detector or a location.  $\mathrm{Res}_j$ has zero
available syndrome, and distinct components share no available detector, so
every component $K$ has zero available syndrome.  Hence $M_j\oplus K$ is
consistent with the observed available syndrome, and minimality of $M_j$
gives $|M_j\oplus K|\geq|M_j|$.  Since $K\subseteq F\oplus M_j$, it is the
disjoint union of $K\cap F$ and $K\cap M_j$, and
$|M_j\oplus K|=|M_j|-|K\cap M_j|+|K\cap F|$; therefore
$|K\cap F|\geq|K\cap M_j|$, that is, $K$ is half-dense.  The error of the
committed value is the sum of the effects of the components, so some component
$S$ has an odd effect on the observable.  Either $S$ is adjacent to no
unavailable detector, and then its full syndrome is zero, or it contains a mechanism within $\tau$ of $t_j+b$ (every catalog row
contains the flip mechanism of its latest record, which for an unavailable row
lies after $t_j+b$ and is adjacent to every mechanism of that row) and also
meets the causal support of the observable, at times at most $t_j$.  In that case a path in $\Gamma_{\rm un}$ between them
gives (A10).  The argument uses the single
solution $M_j$, so it holds at every commitment whatever the earlier
commitments were.  Earlier committed values enter the committed value and its
reference value as the same fixed frame terms.  The adaptive branch enters
only through the realized detector set, whose rows are rows of
$\Gamma_{\rm un}$.
\end{proof}

\begin{corollary}[Causal-decoder invariant]\label{cor:causal-invariant}
For every $j$, by induction over the commitments: every value committed at
$t_j$ is either correct, given the earlier committed values, or the residual
of commitment $t_j$ contains a witness as in Lemma~\ref{lem:A9}.  In
particular, at the first commitment at which a value of a data or factory
operation is wrong, every earlier such value is correct, the branch realized
through $t_j$ is the one the ideal circuit takes given the committed resource
outcomes, and the witness exists.
\end{corollary}
\begin{proof}

The base case and the induction step are Lemma~\ref{lem:A9} applied at
$t_j$.  The only input from earlier steps is the set of committed values,
which fixes the frame terms and the realized branch.  If all data and factory
values committed before $t_j$ are correct, the branch choices made from them
are the ideal ones given the committed resource outcomes.
\end{proof}

For an injection site $\iota$, let $E_\iota$ be the event that the resource
delivered at $\iota$ carries a nontrivial logical Pauli $P_\iota$ in the
realized frame. The frame is given by the committed raw, courier and terminal
teleportation bits of $\iota$. We call this event a wrong injection commitment.
If $E_\iota$ occurs, the residual of some commitment has a half-dense
connected component. That component either satisfies (A10) or has empty full
syndrome and a nonzero effect on the traveling resource of $\iota$. To see this, let $t_c$
be the commitment of the outcome that consumes the resource. Let $t_k$ be the
commitment of the $k$th frame bit of $\iota$. If no component of
$\mathrm{Res}_c$ affects the traveling resource, the decoder's estimate at
$t_c$ of the resource Pauli agrees with $F$. In that case $P_\iota\neq I$
means some frame bit was committed at $t_k$ with a value different from the
estimate of $M_c$. Then $M_k$ or $M_c$ disagrees with $F$ on that bit. The
corresponding residual has a component with an odd effect on that bit, hence
on the traveling resource. Lemma~\ref{lem:A9} applies to that component.

\begin{theorem}[Adaptive cluster bound with weighted injection certificates]
\label{thm:A11}
Suppose every noninjection observable has protected mechanism fault distance at least $f$, the
buffer obeys $b\geq\tau(f+1)$, and distinct injection neighborhoods have
union-graph distance at least $\rho$.  Partition each injection neighborhood
as $N_\iota=\bigcup_aN_{\iota,a}$.  Let $G$ be the event that
$\Gamma_{\rm un}$ contains no connected quarter-dense set (a set $S$ with $|S\cap F|\ge|S|/4$; \emph{half-dense} means $|S\cap F|\ge|S|/2$) of size at least
$f_\star:=\min(f,\rho)$.  Assume that, on $G$, every wrong injection
commitment $\iota$ has a connected half-dense witness anchored in some
$N_{\iota,a}$, of size at least $s_a$, and witnesses for distinct wrong sites
do not touch.  If $p\leq p_\star:=(4ez)^{-4}$, then
\begin{align}
 \Pr[G^c]&\leq4M(p/p_\star)^{f_\star/4},                            \tag{A12}\\
 \Pr\!\left[\bigcap_{\iota\in I}E_\iota\cap G\right]
 &\leq q_{\rm inj}^{|I|},                                                    \tag{A13}\\
 q_{\rm inj}&\leq \sum_a |N_{\iota,a}|
       \sum_{s\geq s_a}(ez)^{s-1}2^sp^{\lceil s/2\rceil}. \tag{A14}
\end{align}
The supremum of the right side of (A14) over $\iota$ is understood.
\end{theorem}
\begin{proof}
A graph of maximum degree $z$ has at most $(ez)^{s-1}$ connected size-$s$
vertex sets containing a given vertex, hence at most $M(ez)^{s-1}$ such sets
in total. The per-vertex count gives the factor $|N_{\iota,a}|(ez)^{s-1}$ in
(A14).
For a fixed set, (A1) and a union bound over subsets show that quarter density
costs at most $2^sp^{s/4}$.  All connected-set enumeration is performed in the
single fixed union graph $\Gamma_{\rm un}$ before reference to any realized
adaptive history. At no point is (A1) replaced by, or inferred for, a distribution
conditioned on a branch.  Summing the geometric tail gives (A12).  On $G$,
Lemma~\ref{lem:A9} and the distance hypotheses exclude all wrong noninjection
commitments.  A wrong injection witness of size at least $f$ would also have
been excluded; a smaller zero-syndrome witness is therefore assigned to its
unique injection neighborhood.  If two assigned witnesses touched, their
union would be connected, meet two neighborhoods, have size at least $\rho$,
and be quarter-dense, again contradicting $G$.  Quarter density holds even
when the two witnesses come from the residuals of different commitments and
overlap: $|(S_1\cup S_2)\cap F|\geq\max_i|S_i\cap F|\geq\max_i|S_i|/2\geq
|S_1\cup S_2|/4$.

For fixed pairwise nontouching witnesses, choose at least half their vertices, that is, at least $\lceil s/2\rceil$ of the $s$ vertices of each, as realized mechanisms.  These vertices lie at distinct physical locations,
including across witnesses, so (A1) applies and the sum factorizes.  Anchoring
in stage $a$ and counting connected sets, then summing over sizes, gives one factor
(A14) per site, proving (A13).  No independence of injection events is used.
\end{proof}

Conditioning on $G$ multiplies $q_{\rm inj}$ by at most two whenever
$\Pr[G^c]\leq1/2$.

\paragraph{Residual components and the event $G_{\rm res}$.}
Let $G_{\rm res}$ be the event that every noninjection compiled operation acts as its ideal logical channel on its realized inputs. Here the operations include memory between production and consumption of resources, and the delivered resources enter in their realized states. That is, every committed outcome of a data or factory operation is correct in the sense just defined, and no residual of a commitment has a component with zero full syndrome and a nonzero effect on a data or factory logical other than the traveling slot of a resource site (paragraph ``Stage frames and stage regions''). Here slot $t$ of a factory block is a traveling slot only between the two cuts around its terminal transfer.
(Raw and courier teleportation outcomes act only on the frame of the traveling resource. A wrong outcome is part of the event $E_\iota$.)  A residual component that touches an unavailable detector is not constrained beyond the values committed at $t_j$. The reason is that no mechanism set is carried from one commitment to the next. The mechanisms of such a component lie in the windows of later commitments, whose residuals obey the same condition. At the last commitment every detector is available.
We evaluate the effect of a component at idle cuts placed around it. The right cut comes after a round free of it. By Lemma~\ref{lem:contained-cut}, the component leaves zero syndrome and zero records there. So its effect does not depend on the choice of logical representatives.  With the parameter choice
$\alpha\min\{\beta_0d,R\}\ge f$ of (A19), used in Theorem~\ref{thm:A24},
$G\subseteq G_{\rm res}$.  First, split the effect of a residual component
at the delivery cuts (the later cut on $F$ of each terminal stage).  A
component with a nonzero effect that crosses a delivery cut has at least
$\gamma'\min\{d,R\}\geq\alpha_\star\min\{\beta_0d,R\}\geq f$ mechanisms. This follows from the argument of the first statement of
Lemma~\ref{lem:earliest-stage-charging}: an idle component of $F$ with a
logical effect has at least $d$ mechanisms; otherwise it contains a path from
a primitive window to the round before the cut, at least $\lfloor
R/2\rfloor-1$ rounds long. Such a component
is excluded by $G$.  The cut may be moved by one round inside the pad. So we may assume that
a component lying before the cut leaves a round free of it
before the cut. It then has zero syndrome and zero records there
(Lemma~\ref{lem:contained-cut}). So it influences later values
only through the logical frame at the cut. On the
traveling slot this is a change of the delivered resource, part of $P_\iota$. On any other logical qubit of $F$ it is a factory error, treated below.
So the effect of a component on a noninjection value, relative to the delivered resources, is
its relative effect in the sense of the preceding definition.  Now
decompose the residual of each commitment as in the proof of
Lemma~\ref{lem:A9}. By minimality every component is half-dense. A component either reaches the boundary of the available detectors, or has zero full syndrome. In the first
case $|S|\ge1+\lfloor(b-\tau)/\tau\rfloor\ge f+1$, by (A10) and $b\ge\tau(f+1)$.
Consider a component of the second kind with a nonzero effect
on a committed data or factory outcome, or on a data or factory logical away
from a resource boundary. Such a component has size at least $f$, by item~1 of
Theorem~\ref{thm:A16}.  At a resource boundary only the terminal transfer
touches a data or factory block. (The raw stage and the courier stages $j<J$
involve dedicated courier blocks only.) There, an effect on a logical of the factory block other than the designated slot has size at least
$\alpha\min\{\beta_0d,R\}\ge f$, by item~2 of Theorem~\ref{thm:A16} and (A19).  In all
cases the component is a connected quarter-dense set of size at least
$f_\star$, which $G$ excludes.  Under Pauli noise, correct outcomes and
residual components without logical effect mean that the logical action is
the ideal one.  A component in the idle pads of a factory block around a terminal transfer
whose effect is on the delivered resource also has size at least $f$, by
Lemma~\ref{lem:witness-classification}(a). It is excluded in the same way.
For the events $E_\iota$ we use the same decomposition and the exclusion of
the (A10) alternative.  Together with items~3--5 of Theorem~\ref{thm:A16}
(stage sizes, anchoring in a stage set $N_{\iota,j}\subseteq A_\iota$ that the
witness meets, and nontouching), they give the
half-dense witness hypothesis of Theorem~\ref{thm:A11}.

\paragraph{Canonical nearest-neighbor extraction schedule.}
We now fix the physical schedule rather than leave it as a certificate.  Consider
any CSS check set appearing in an idle, gauged, factory, birth, death, or
readout window.  Use local ancillas to measure all $Z$ checks first, then all
$X$ checks.  Theorem~\ref{thm:local-gauging} gives a uniform bound on
check weight, qubit/check incidence, and geometric diameter.

\begin{proposition}[Nearest-neighbor extraction from local templates]
\label{prop:nn-extraction}
There is a constant-depth nearest-neighbor syndrome-extraction schedule for
every check set in the canonical catalog.  A circuit Pauli fault in one such
round propagates to at most $c_1=O(1)$ phenomenological data-Pauli or
check-outcome mechanisms, uniformly in block size.
\end{proposition}
\begin{proof}
Let $R_*$ be a uniform radius containing the support of every check in the
fixed refined catalog.  Because the refinement is fixed and every support has
bounded size, reserve within the same ball one routing ancilla site.  Also
reserve, for each possible support label, a contact microvertex adjacent to
that data qubit.
The number of such reserved sites is $O(1)$ per local geometry.  Choose the
lexicographically first spanning tree of the reserved routing graph, rooted at
the ancilla site, and move the ancilla label by nearest-neighbor SWAPs along a
depth-first traversal.  On the first visit to the contact microvertex assigned
to a support qubit, apply the required nearest-neighbor data--ancilla CNOT.
After the last interaction, retrace the traversal before readout, restoring all
moved labels to their canonical sites.
As an operator identity, the word equals the product of the intended
data--ancilla CNOTs on the ancilla and the data, times the identity on all
routing sites and contact microvertices, whatever their state.  These sites
therefore need no reset, and a Pauli left on one of them at a round boundary
commutes with every later word, so it never reaches a data qubit or a
reported outcome; a Pauli left on the ancilla is removed by its next
preparation.

If $V_*$ is the maximum number of routing sites in such a ball and $w_0$ the
maximum check weight, then one extraction word contains at most $2(V_*-1)$
shuttle SWAPs, $w_0$ data--ancilla CNOTs, and $O(1)$ preparation/readout
locations. Hence its depth and fault light cone are bounded by a constant
$L_*=O(V_*+w_0)$ independent of block size.  Two extraction words conflict
only when their radius-$R_*$ balls overlap.  Bounded local density therefore
gives a bounded-degree conflict graph, so a constant coloring executes all
checks in $O(1)$ sequential color classes.  Words of one color class
therefore share no routing site.  A circuit Pauli fault crosses at
most $O(L_*)$ subsequent local gates before the round boundary and consequently
produces at most $c_1=O(1)$ phenomenological mechanisms.  This canonical
construction fixes a nearest-neighbor route for every bounded local support.
\end{proof}

\paragraph{Finite single-fault audit.}
The ancillary script regression-tests the circuit-to-phenomenological reduction on both displayed T8 CSS master families. It inserts every nonidentity Pauli at every preparation, CNOT, SWAP, and measurement location and propagates it through the remaining Clifford word. The bundled audit covers check weights $1$--$8$ and reversible shuttle stress words of lengths $0$--$2$. It totals 10,008 single-location faults. Its largest phenomenological image has weight $10$.  Gauging rounds also extract heavier checks: Gauss stars of weight up to $1+6m$ and deformed $Z$ checks of weight up to $w_C+\lfloor w_C/2\rfloor\ell_\mu$.  A single fault in the serial single-ancilla extraction of a weight-$w$ check leaves, after multiplication by the check, at most $\lfloor w/2\rfloor$ data errors from the hook, plus one data error and one outcome flip, so its image has weight at most $\lfloor w/2\rfloor+2$.  Hence $c_1^{\rm gauge}\le\max\{10,\,3m+2,\,\lfloor(w_C+\lfloor w_C/2\rfloor\ell_\mu)/2\rfloor+2\}$, plus the shuttle overhead of Proposition~\ref{prop:nn-extraction} for routed checks.  For the $X$-type faults of the gauging rounds, Lemma~\ref{lem:copy-order} gives a bound that does not divide by $c_1^{\rm gauge}$. The companion \texttt{t8\_master\_routing\_catalog.csv} records all 48 audited words. For each word it lists the operation word, the return-to-canonical flag, the location count, and the per-word maximum fault image. Proposition~\ref{prop:nn-extraction} supplies the complete routing construction analytically. These finite words provide executable regression tests of its local fault bookkeeping.

Adaptive corrections are compiled into preallocated slots.  The physical
slot at a spacetime cell belongs to a finite local catalog.  The catalog
contains idle extraction, one- or two-block gauging, logical $X/Z$ readout,
encoded $|0\rangle/|+\rangle$ birth, encoded discard, raw injection, and
encoded courier transfer.  A fixed target logical circuit fixes the global
locations of these slots.  Classical outcomes only select among finite
local alternatives.

\begin{proposition}[Uniform local detector generation]
\label{prop:uniform-local-detectors}
For every canonical primitive $g$ and every branch, there is a physical
matrix $D_g^{\mathrm{loc}}$ and constants
$r_{\rm det},a_{\rm det},b_{\rm det}=O(1)$, independent of block size, such
that: (i) each detector row is contained in a radius-$r_{\rm det}$ spacetime
ball; (ii) each row touches at most $a_{\rm det}$ phenomenological mechanisms;
and (iii) each mechanism touches at most $b_{\rm det}$ detector rows.
The catalog is generated by finitely many local cell/template types.  It does
not contain an arbitrary basis of $\mathcal R_g^{\mathrm{full}}$.
\end{proposition}
\begin{proof}
Section~\ref{sec:catalog} displays the catalog as master templates T0--T8 rather
than only naming template classes.  T0 is the consecutive-round row
$[1\;1\mid\chi_C]$ for a persistent check.  T1 is a bounded same-slice
meta-check.  T2 is the explicit bounded merge/split row.  T3 and T4 are the
gauging entry and exit rows involving $s_j$, $\widetilde s_j$, $B_p$ for unit-square and bundle cycles $p$, and edge preparation/readout bits.  T5 gives one-sided birth/readout endpoints.
T6 states that injection/courier/factory slots introduce no new row
species.  The banded matrix T7 displays an entire modified-check timeline, and
T8 gives the nearest-neighbor ancilla/SWAP/CNOT circuit words generated by the canonical spanning-tree shuttle construction.  These are the
same local detector generators used in the spacetime-code construction of
Ref.~\cite{WilliamsonYoderGauging}, supplemented by bounded same-slice local
relations when present.

There are only finitely many labeled local geometries after the fixed
refinement.  Hence the displayed templates have uniform maxima for row
diameter and row mechanism count, defining $r_{\rm det}$ and $a_{\rm det}$.
Conversely a mechanism can affect only displayed circuit words whose supports
meet a fixed-radius neighborhood of that mechanism.  Bounded qubit/check
density and bounded template depth therefore give a uniform column-incidence
bound $b_{\rm det}$.  Raw injection, encoded courier, and factory slots
are finite compositions of these same rows.  The constants depend on this
finite physical catalog, not on the dimension of the block-dependent full
relation space.
\end{proof}

Propositions~\ref{prop:nn-extraction} and~\ref{prop:uniform-local-detectors}
justify Lemma~\ref{lem:A2}. The fault graph is the graph of
$D^{\mathrm{loc}}$, not of $\mathcal R^{\mathrm{full}}$.

\paragraph{Boundary-state linearization and algebraic closure.}
Fix one realized causal branch. At every cut between adjacent catalog
primitives, choose an independent stabilizer generating set. Also choose a
complete symplectic logical Pauli basis for every retained encoded block.
Consider a Pauli deviation $P$ at that cut. Let $s(P)$ be its
stabilizer-syndrome vector. Let $\lambda(P)$ be the vector of its commutators
with the chosen logical representatives. Take both in the Pauli frame of the
realized branch. (We apply outcome-dependent byproducts, such as the gauging
byproduct fixed by the edge readouts, to the frame.) The pair $(s,\lambda)$
determines the Pauli class modulo the boundary stabilizer group. The kernel of
$P\mapsto(s(P),\lambda(P))$ is exactly that stabilizer group. We use
deviations from the ideal branch, so all relations are homogeneous over
$\mathbb F_2$.

\paragraph{Quantum class and classical record.}
The pair $(s,\lambda)$ describes the quantum state at a cut; it does not
describe the measurement record.  For one persistent check $C$, let $f_t$ be
the data deviation before round $t$ and $\mu_t$ the flip of its record in
round $t$.  The physical syndrome, the reported record (as a deviation from
the ideal record), and the detector are
\begin{equation}
 s_t=s_{t-1}+\chi_C(f_t),\qquad r_t=s_t+\mu_t,\qquad d_t=r_{t-1}+r_t,
 \tag{A15-rec}
\end{equation}
so $d_t=\mu_{t-1}+\mu_t+\chi_C(f_t)$ is the T0 row of the catalog.  Consider a row
that compares the last record before a cut with the first record after it, such as a T0
row of a persistent check or a T2--T4 transition row.  Such a
row reads the record flip $\mu$ of the last round before the cut.  That flip
is classical data.  It is not a function of the Pauli class, and it cannot be
absorbed into $s$.  At every cut we therefore also carry the vector $\rho$ of
reported-record deviations of the last round before the cut.  It has one
entry for each check measured in that round.  In a fault-free round,
$\rho=\Pi s$, where $\Pi$ maps $s$ to the syndromes of the checks measured in
that round.  In general, $\rho=\Pi s+\mu_\partial$, where $\mu_\partial$
denotes the record flips of that round.  Every catalog row compares at most
two consecutive rounds.  So records of earlier rounds never enter a row that
straddles a cut.  The complete boundary variable at a cut is $(s,\lambda,\rho)$.

The frame coordinate depends on the chosen representatives whenever
$s(P)\neq0$.  With stabilizer $X_1X_2$, the operators $X_1$ and $X_2$
represent the same logical class.  But $Z_1$ anticommutes with the first and
commutes with the second.  Changing representatives thus changes $\lambda(Z_1)$ by
the syndrome bit.  In general, the frame acquires $\sum_ic_is_i$ if an output
representative pulled back through the ideal primitive equals the input
representative times the stabilizer product $\prod_iS_i^{c_i}$.

For a primitive $g$, let $e_g$ denote its phenomenological fault vector.  Let
$\delta_g$ denote the values of its detector rows.  These are the rows whose
later record lies in $g$, including the rows that straddle its input cut.
Let $o_g$ denote its protected committed outcomes.  Propagation through the
fixed Clifford measurement schedule gives
\begin{align}
 \delta_g&=D_g^{\mathrm{loc}}e_g+A_g^{\mathrm{loc}}s_g^{\rm in}
   +P_g^{\mathrm{loc}}\rho_g^{\rm in},                                  \tag{A15a}\\
 \lambda_g^{\rm out}&=L_g\lambda_g^{\rm in}+C_gs_g^{\rm in}+E_ge_g,             \tag{A15b}\\
 o_g&=Q_g\lambda_g^{\rm in}+G_gs_g^{\rm in}+F_ge_g,                             \tag{A15c}
\end{align}
together with the output boundary variables
\begin{equation}
 s_g^{\rm out}=\Sigma_g(s_g^{\rm in},\lambda_g^{\rm in})+J_ge_g,\qquad
 \rho_g^{\rm out}=\Pi_gs_g^{\rm out}+M_ge_g,                           \tag{A15a$'$}
\end{equation}
where $\Pi_g$ expresses the syndrome of each check of the last round through
the generating set and $M_g$ picks out the record flips of that round.  A
fault pattern is detector-trivial when every $\delta_g$ vanishes.  In a
fault-free inherited state, $\rho^{\rm in}=\Pi s^{\rm in}$ and the input rows
of (A15a) vanish.  So an inherited syndrome is not a detection event.  An
inherited record error, $\rho^{\rm in}\neq\Pi s^{\rm in}$, is a detection
event.  The committed outcomes of the catalog are parities of records
measured inside the primitive.  So $o_g$ does not depend on
$\rho_g^{\rm in}$.

The matrices $C_g$ and $G_g$ are fixed by the ideal branch and the
representatives chosen at the two cuts. Linearity does not force them to
vanish. For a unitary primitive, one may choose the output representatives as
the images of the input ones. This choice gives $C_g=0$. A code deformation
generally must multiply the pushed-forward representatives by input
stabilizers to make them commute with the new checks. So we retain $C_g$ and
$G_g$ throughout. Separately, we embed the two boundary check groups in their
common qubit set, adjoining known product-state stabilizers at births and
final readout observables at deaths. The full transition-relation space is
the algebraic closure $\mathcal R_g^{\mathrm{full}}$ of Eq.~(A2). Section~\ref{sec:catalog}
lists both objects explicitly. The local template catalog is used for
decoding. The full left kernel is used only as an algebraic audit of
boundary relations.

\begin{proposition}[Local generators suffice for boundary restriction]
\label{prop:local-suffices}
For every canonical transition, the rows of $D_g^{\mathrm{loc}}$ together with the
complete boundary variables $(s,\lambda,\rho)$ contain every constraint required
to restrict and glue the physical detector/effect system.  Every local
merge/split or endpoint parity used by the scheduled-circuit proof is a row of
this local catalog.  An additional element of
$\mathcal R_g^{\mathrm{full}}$ is a derived algebraic relation among ideal boundary
checks; it is not added as a fault-graph detector vertex.
\end{proposition}
\begin{proof}
Unchanged checks are connected across a transition by same-check local
comparisons.  Where the check set changes, the transition is a tiling by the
finite local merge/split, grid-plaquette, birth, readout, or courier endpoint
templates listed in Sec.~\ref{sec:catalog}.  These are precisely the local
parities used by the cleaning and rectangle arguments.  The variables
$(s,\lambda)$ record the residual Pauli class at the cut, and $\rho$ records
the classical data that the rows straddling the cut read.  So no
perfect-boundary condition or macroscopic parity row is needed to continue
propagation into the next primitive.  Summing local identities may of course
produce further elements of $\mathcal R_g^{\mathrm{full}}$, and the full left
kernel enumerates all such algebraic relations, including possible
macroscopic dependencies.  Such derived relations supply no additional
physical measurement record and therefore remain in the algebraic audit space
rather than in $D_g^{\mathrm{loc}}$ or the fault graph.
\end{proof}

\begin{lemma}[Canonical local detector/effect gluing]
\label{lem:canonical-gluing}
For the canonical schedule, the global \emph{physical} detector/effect system
on a realized causal branch is the fiber product of the primitive systems
(A15a)--(A15c) and (A15a$'$), obtained by identifying the complete
$(s,\lambda,\rho)$ variables on every retained wire.  This exact gluing uses
$D^{\mathrm{loc}}$ for detector rows and does not require promoting the full
relation space to physical detectors.
\end{lemma}
\begin{proof}
A Clifford circuit with Pauli faults is linear on Pauli classes. At a cut,
$(s,\lambda)$ is a complete coordinate for that class modulo stabilizers, so
the future quantum evolution, and hence every future record and logical
effect, depends on the past faults only through these variables. A future
detector row can in addition read records measured before the cut; every
catalog row compares at most two consecutive rounds, so the only such records
are those of the last round before the cut, which are $\rho$. Conversely each
physical detector row belongs to one bounded slot template of
Proposition~\ref{prop:uniform-local-detectors}, so all cross-slot dependence is
mediated by the retained boundary variables. Identifying them and
eliminating internal ones reproduces exactly the physical circuit equations.
Proposition~\ref{prop:local-suffices} ensures that every local merge/split
parity needed by the schedule is present. The full space
$\mathcal R_g^{\mathrm{full}}$ may be used to check the algebraic consistency of
this boundary description, but its extra derived rows are not required for,
and are not inserted into, the fiber product of physical detector rows.
\end{proof}

\paragraph{Worked gluing example (two adjacent idle primitives).}
\label{ex:gluing-two-idle}
The following miniature illustrates the boundary variables. It does
\emph{not} replace the general proof of Proposition~\ref{prop:local-suffices}
or Lemma~\ref{lem:canonical-gluing}.  Take a single persistent check $C$ and
two consecutive idle primitives $g_1,g_2$, one round each, glued on the
mid-cut.  The fault bits are $e_t=(f_t,\mu_t)^\top$ (data Pauli anticommuting
with $C$ and with the logical partner, and record flip).  The boundary
variables are the syndromes $s_{\rm in},s_{\rm mid},s_{\rm out}$, the
last-round records $\rho_{\rm in},\rho_{\rm mid},\rho_{\rm out}$, and the
frames $\lambda_{\rm in},\lambda_{\rm mid},\lambda_{\rm out}$.  By (A15-rec)
the two primitives are
\begin{equation}
\begin{aligned}
 g_1:&\quad \delta_1=\rho_{\rm in}+s_{\rm in}+f_1+\mu_1,\quad
       s_{\rm mid}=s_{\rm in}+f_1,\\
     &\quad \rho_{\rm mid}=s_{\rm mid}+\mu_1,\quad
       \lambda_{\rm mid}=\lambda_{\rm in}+f_1,\\
 g_2:&\quad \delta_2=\rho_{\rm mid}+s_{\rm mid}+f_2+\mu_2,\quad
       s_{\rm out}=s_{\rm mid}+f_2,\\
     &\quad \rho_{\rm out}=s_{\rm out}+\mu_2,\quad
       \lambda_{\rm out}=\lambda_{\rm mid}+f_2.
\end{aligned}
\tag{A15-ex1}
\end{equation}
Eliminating $(s_{\rm mid},\rho_{\rm mid},\lambda_{\rm mid})$ gives
\begin{align}
 \delta_1&=\rho_{\rm in}+s_{\rm in}+f_1+\mu_1,\qquad
 \delta_2=\mu_1+f_2+\mu_2,
 \tag{A15-ex2}\\
 s_{\rm out}&=s_{\rm in}+f_1+f_2,\qquad \rho_{\rm out}=s_{\rm out}+\mu_2,
 \nonumber\\
 \lambda_{\rm out}&=\lambda_{\rm in}+f_1+f_2,
 \tag{A15-ex3}
\end{align}
which are the detector/effect equations of the two-round idle circuit on $C$
written directly.  The syndrome is a quantum variable; it changes only with
$f$.  The records carry $\mu$.  Set $f_1=f_2=0$, $\mu_1=\mu_2=1$, and
$s_{\rm in}=\rho_{\rm in}=0$.  Then the syndrome is zero at every cut, and
$\rho_{\rm mid}=\rho_{\rm out}=1$.  A clean following round gives the
detector history $(1,0,1)$.  Gluing with $(s,\lambda)$ alone, that is,
setting $\rho_{\rm mid}=s_{\rm mid}$, would miss the $\mu_1$ term of
$\delta_2$.  The ancillary script \texttt{glue\_example\_check.py} verifies
the fiber-product identity on all $2^7$ assignments of
$(f_1,\mu_1,f_2,\mu_2,s_{\rm in},\rho_{\rm in},\lambda_{\rm in})$.  It also
verifies the history $(1,0,1)$, and that $(s,\lambda)$-only
gluing disagrees exactly when $\mu_1=1$.

\paragraph{Direct versus composed map on explicit blocks.}
The script \texttt{boundary\_composition\_check.py} tests
Lemma~\ref{lem:canonical-gluing} on the paper's own objects.  Two explicit
$[[4,2,2]]$-input blocks ($s=2$, $448$ data qubits) use the spanning grid of
Sec.~\ref{sec:two-block} ($184$ edge qubits).  They run the schedule
idle$\,\to\,$gauging$\,\to\,$idle$\,\to\,$gauging$\,\to\,$idle.  Each gauging
primitive consists of an undeformed entry round, edge preparation, two
deformed rounds measuring $\overline X_1^{(a)}\overline X_1^{(b)}$, edge
readout, and an undeformed exit round.  The detectors are the catalog rows
T0, T3 and T4 ($6462$ rows, all deterministic in the noiseless circuit).  The
\emph{direct} map is a Stim frame simulation of the complete schedule in the
phenomenological model.  Each check is measured as a multi-qubit Pauli
product, with data and edge Paulis, record flips and edge-readout flips as
the fault mechanisms.  The \emph{composed} map simulates each primitive in
isolation from $(s,\lambda,\rho)$ alone.  The logical representatives change
at every cut, so that the terms $C_gs$ are exercised.  Consider every one of
the $20{,}000$ single phenomenological fault mechanisms, and also every
unit inherited input $(s_0,\lambda_0,\rho_0)$ at the first cut ($896$
inputs).  For all these cases, the two maps agree on all detectors, both
reported measurement bits, and the final boundary variables.  By linearity
the maps are equal, including inherited syndromes and record errors at the
cuts.  Gluing with $(s,\lambda)$ only disagrees on exactly the $1776$ record
flips in the last round before the four internal cuts.  The pattern of
record flips on both sides of a cut gives the history $(1,0,1)$ in both
maps.

\begin{lemma}[Componentwise local-detector triviality]
\label{lem:componentwise}
Let the phenomenological fault graph join mechanisms when they share a row of
$D^{\mathrm{loc}}$ or the same physical location.  If a global fault vector has
zero local-detector syndrome, every connected component of its support
separately has zero local-detector syndrome.
\end{lemma}
\begin{proof}
All mechanisms appearing in one row of $D^{\mathrm{loc}}$ are pairwise adjacent.
Hence the nonzero mechanisms contributing to one detector row lie in a single
connected component.  The global parity of that row is zero, so its parity in
that component is zero.  This holds for every local detector row.
\end{proof}

\begin{lemma}[Rectangle restriction for the canonical schedule]
\label{lem:rectangle-restriction}
Let $C$ be a connected component of a globally $D^{\mathrm{loc}}$-trivial fault
pattern that meets the region (blocks and window) of at most one active primitive; mechanisms of $C$ in idle rounds outside every window are allowed, and so are primitives running at the same time on other blocks.
Choose cuts in the surrounding idle pads containing every mechanism of $C$.
After all other components are set to zero, there exist inherited boundary
variables $(s_L,\lambda_L,\rho_L)$ and $(s_R,\lambda_R,\rho_R)$ for which the
restricted subchain is a valid relative rectangle solution with exactly the
protected relative effect contributed by $C$.  No condition $s_L=s_R=0$ or $\rho_L=\rho_R=0$ is imposed.  (With the other
components set to zero and the left cut before every mechanism of $C$, the
left variables of this solution vanish; nonzero inherited variables of the
actual run enter only through their fault-free propagation, which (A15-rel)
subtracts.  The right variables vanish, in the realized frame, under the
hypotheses of Lemma~\ref{lem:contained-cut}.)
\end{lemma}
\begin{proof}
Lemma~\ref{lem:componentwise} makes the mechanism vector of $C$ locally
detector-trivial by itself.  Apply Lemma~\ref{lem:canonical-gluing} with every
other mechanism set to zero.  The resulting global solution supplies
definite boundary variables at each cut; retaining only the variables in the
chosen subchain preserves all local primitive and gluing equations.
Equations (A15a)--(A15c) are linear, so subtracting the fault-free propagation
of the same left boundary variables, including the terms $A_gs_L$,
$P_g\rho_L$, $C_gs_L$ and $G_gs_L$, leaves exactly the contribution of $C$.
Thus a nonzero inherited syndrome, or an inherited record error, can cross
either artificial cut without being reinterpreted as a new fault.  Suppose the cuts
lie in idle pads, contain every mechanism of $C$, and the right cut follows
a round that contains no mechanism of $C$.  Then
Lemma~\ref{lem:contained-cut} shows in addition that $s_L=\rho_L=0$ and
$s_R=\rho_R=0$.
\end{proof}

\begin{lemma}[Contained components leave no cut syndrome or record]
\label{lem:contained-cut}
Let $C$ be a detector-trivial connected component and let two cuts lie in
idle rounds of every block that $C$ touches, with every mechanism of $C$
strictly between them and at least one complete round containing no mechanism
of $C$ immediately before the right cut.  With all other components set to
zero, the boundary variables propagated by $C$ have $s=0$ and $\rho=0$ at both
cuts, in the realized frame (after outcome-dependent frame updates such as the gauging byproduct).  Consequently the global protected effect of $C$ equals its relative
effect (A15-rel) in the enclosed subchain, and the terms $A_gs$, $P_g\rho$,
$C_gs$ and $G_gs$ never contribute to a contained component.
\end{lemma}
\begin{proof}
At the left cut no mechanism has occurred, so $(s_L,\lambda_L,\rho_L)=0$; a
block born inside the subchain has no left variables and receives the fixed
product-state input.  At the right cut take any check of the boundary
generating set of a retained block.  Let $t^\ast$ be the last round before
the cut, which contains no mechanism of $C$.  The check's record in round
$t^\ast$ is linked to the left cut, or to the birth of its block, by a chain of
local detector rows.  Within idle and deformed windows the chain consists of
consecutive T0 rows; at a deformation it uses the T3a entry row and the T4a
exit row.  At a merge or split, an output check whose value is fixed by the
input checks is chained back through its T2 row to the chains of those
inputs.  For the remaining, genuinely new output checks, the first records of
a basis fix the realized frame, so their chains start there with value zero.
At a birth the chain ends on the T5a row of a check with deterministic
initial value, which plays the role of $\rho_L=0$.  For a check whose first
record after birth is random, that record fixes the realized frame in the
same way.  Every
row of the chain is satisfied because $C$ is detector-trivial.  Summing the
chain telescopes by (A15-rec): each interior record occurs in two
consecutive rows and cancels.  The terms that occur only once are
$\rho_L=0$, the record $r_{t^\ast}$, the preparation bits of a T5a birth row,
and, for a check $s_j$ deformed in a gauging window, the edge terms of its
rows.  These edge terms are the preparation terms $\iota_e$ of T3a, the edge-fault
terms $\chi_{\widetilde s_j}$ of the interior T0 rows, and the readout terms
$\nu_e$ of T4a.  The sum of these edge terms over $e\in\mu_j$ is the deviation of the reported
edge readouts on $\mu_j$.  Add the T3b, T0 and T4b rows of the flux checks of a
2-chain of unit squares and parallel-copy cycles whose boundary is $\mu_j$
plus the tree path joining the ports of $s_j$.  These checks generate the
cycle space of the grid.  Each flux chain contributes the reported-readout
deviation around its cycle.  So this replaces the sum over $\mu_j$ by the
reported-readout deviation along the tree path, which is the commutator of
the gauging byproduct with $s_j$.
The telescoped sum is therefore the record of the check in round $t^\ast$ in
the realized frame, and it vanishes.  No record flip of $C$ occurs in round
$t^\ast$, so $s_{t^\ast}=r_{t^\ast}=0$, and no data mechanism of $C$ occurs
after round $t^\ast$, so $s_R=s_{t^\ast}=0$ and $\rho_R=r_{t^\ast}=0$.  A block
discarded inside the subchain has no right variables; its protected readout
outcome is part of the relative effect.  The global effect of
$C$ is the fault-free propagation of $(0,\lambda_R,0)$ through the rest of the
circuit, which is determined by $\lambda_R$ alone.  Moreover, $\lambda_R$, together
with the recorded outcomes inside the subchain, is the relative effect of $C$
because the incoming variables are zero.  The exhaustive check in
\texttt{frame\_propagation\_check.py} confirms $s=0$ at the output cut on all
$2^{16}$ patterns of a two-check, four-round idle window when a fault-free
round follows the cut.  The script \texttt{boundary\_composition\_check.py} confirms
the record-aware gluing on explicit blocks.
\end{proof}

\paragraph{Relative local rectangle distance.}
Consider a primitive or macro-rectangle with incoming variables $(s,\lambda,\rho)$. Define its \emph{relative} detector values and protected effects by subtracting the fault-free propagation of the same incoming variables:
\begin{equation}
\begin{aligned}
 \Delta\delta&=\delta+A s^{\rm in}+P\rho^{\rm in},\qquad
 \Delta\lambda=\lambda^{\rm out}+L\lambda^{\rm in}+Cs^{\rm in},\\
 \Delta o&=o+Q\lambda^{\rm in}+Gs^{\rm in}.
\end{aligned}
 \tag{A15-rel}
\end{equation}
The circuit is linear on Pauli deviations. So $(\Delta\delta,\Delta\lambda,\Delta o)=(De,Ee,Fe)$ depends only on the internal fault vector, not on the inherited boundary variables. Without the
$Cs^{\rm in}$ and $Gs^{\rm in}$ terms this independence fails. Consider an explicit layer-code block whose two cuts use slab representatives at different heights. The reduced law $\lambda^{\rm out}=L\lambda^{\rm in}$ fails for $986$ of $1979$ random inherited deviations with nonzero syndrome. By contrast, (A15b) holds for all $2000$, and (A15-rel) returns the internal effect in every case
(\texttt{frame\_propagation\_check.py}). Without the $P\rho^{\rm in}$ term, an
inherited record error would be charged to the rectangle as a detection
event of its own faults.

\paragraph{Relative spacetime cleaning.}
In the published version of Ref.~\cite{WilliamsonYoderGauging},
Williamson--Yoder Theorem~4 (fault tolerance) lower-bounds the gauging fault
distance.  It separates detector-trivial histories into spacelike and timelike
representatives.  The detailed spacetime-code statement is Theorem~5
(spacetime fault-distance) of the Supplementary Information of that published version, with its
Lemmas~4--7 (spacetime code, local spacetime stabilizers, time fault-distance,
decoupling of space and time faults).  We use that cleaning argument through
the explicit WY1--WY6 interface below, adapted to inherited boundary classes.
Table~\ref{tab:cleaning-map} gives the one-to-one correspondence with the
present local detector schedule.

\begin{proposition}[Spacetime-cleaning interface for the canonical schedule]
\label{prop:cleaning-interface}
Consider one ordinary gauging macro-rectangle, including its undeformed entry
round, $R_g$ repeated deformed-code rounds, and undeformed exit round.  Let
$\mathcal C_0$ and $\mathcal C_g$ be the undeformed and deformed check sets.
The spacetime-cleaning theorem of Ref.~\cite{WilliamsonYoderGauging} applies
to the relative problem used here because the following hypotheses hold.
\begin{enumerate}
\item[\textup{(WY1)}] The detector set contains consecutive-round comparison rows for every
check repeated within $\mathcal C_0$ or $\mathcal C_g$, the local
undeformed--deformed entry rows, and the local deformed--undeformed exit rows.
Bounded same-slice relations, when present, are included as additional local
detectors.
\item[\textup{(WY2)}] For every physical qubit and every adjacent pair of time slices, the
usual local spacetime stabilizer exists: equal Pauli faults on the two slices,
together with measurement faults on precisely the intervening checks that
anticommute with that Pauli.  At entry and exit the corresponding
initialization/readout versions exist.  These moves are detector-trivial and
have zero protected relative effect.
\item[\textup{(WY3)}] The deformed check set is repeated for exactly $R_g$ complete rounds, so
a genuinely timelike measurement fault must connect the two deformation
boundaries and has phenomenological weight at least $R_g$.
\item[\textup{(WY4)}] Every nontrivial spacelike protected class of the deformed code has
weight at least $d_g^{\rm space}\geq\beta_0d$.
\item[\textup{(WY5)}] The incoming boundary variables $(s,\lambda,\rho)$ are held fixed.
Hence the relevant quantity is the relative detector pattern and output
effect, not an absolute syndrome condition at an artificial perfect cut.
\item[\textup{(WY6)}] Phenomenological weight counts one for each data-Pauli,
initialization/readout, or check-record mechanism.  Cleaning preserves the
parity of occupied space/initialization faults on every fixed spatial
timeline.  Consequently, if cleaning leaves $w$ occupied spacelike timelines,
the original fault vector has weight at least $w$.
\end{enumerate}
Under these hypotheses every detector-trivial fault vector with nonzero
relative protected effect is equivalent, by multiplication with local
spacetime stabilizers, to a product of a spacelike protected fault on one time
slice and a purely timelike fault.  Therefore its weight is at least
$\min\{d_g^{\rm space},d,R_g\}$, where $d$ is the distance of the undeformed
code ($d_Z$ suffices when an $X$-type logical is gauged).  The term $d$ cannot
be omitted: a $Z$-type logical of the undeformed code that anticommutes with
the measured operator is detector-trivial when inserted before the window,
flips the reported outcome, and is not a logical of the deformed code, so
$d_g^{\rm space}$ does not bound it.
\end{proposition}
\begin{proof}
We verify the six cleaning conditions directly in the present detector and boundary notation.  For WY1, template T0 of Sec.~\ref{sec:catalog} is the repeated-check
detector of the gauging spacetime code.  T3 and T4 are respectively the
initialization/deformation and deformation/readout detector rows, including
the $B_p$ and $\widetilde s_j$ endpoint parities.  Template T1 adds only
bounded space-only local relations.  This is exactly the modification allowed
when a code has local meta-checks: adding valid detector rows cannot create a
new detector-trivial fault.

For WY2, the fixed bounded-depth extraction circuit gives the standard
adjacent-time spacetime stabilizers locally.  Take a Pauli $P$ inserted on a qubit
at time $t$ and the same $P$ at $t+1$, together with flips of the intervening
check records that anticommute with $P$.  This combination changes neither any physical detector
nor the propagated encoded Pauli class.  At the deformation boundaries an
edge-initialization fault is paired with the corresponding first-slice Pauli,
and a last-slice Pauli is paired with the corresponding edge readout fault.
These are precisely the local generators used in the spacetime-stabilizer
construction of Ref.~\cite{WilliamsonYoderGauging}.  Because they are actual
identity moves of the recorded Clifford schedule, they remain trivial for the
additional T1 local-dependency detectors as well.

WY3 is part of the canonical macro-rectangle definition.  Once the
spacelike Pauli support has been cleaned to one time slice, any residual
measurement-only logical is a temporal string with endpoints on the start and
end of the deformation window.  Consecutive-check detectors force such a
string through all $R_g$ repeated rounds, so it contains at least $R_g$
measurement/init/readout mechanisms.  WY4 is exactly the static distance
statement of Theorem~\ref{thm:local-gauging}; the corresponding
idle-memory value is $d$.

For WY5, Proposition~\ref{prop:local-suffices} and
Lemma~\ref{lem:rectangle-restriction} allow arbitrary inherited
variables $(s,\lambda,\rho)$ at the left cut. They also compare the faulty rectangle
with the fault-free propagation of the same variables, including the syndrome
and record terms of Eq.~(A15-rel).  Subtracting the two solutions
therefore produces the zero-input relative problem required by cleaning,
without imposing $s=0$ at a real boundary.

Finally, the weight step in WY6 is the point that prevents a hidden
weight-increasing projection.  The adjacent-time generators let us sweep every
paired data-Pauli occupation forward or backward along its spatial timeline.
At the first and last slices, the entry/exit versions terminate exactly the
occupations paired with the corresponding preparation/readout variables.
After this elimination, choose one reference slice and sweep every remaining
non-endpoint data occupation to that slice.  What remains separates into (i) a
single-slice Pauli representative carrying the spacelike protected class and
(ii) record/init/readout variables only.  Consecutive-round detector equations
force any nontrivial part of (ii) to form a temporal chain from one deformation
boundary to the other.  Otherwise its first or last endpoint would flip a local
T0/T3/T4 detector.  Hence the temporal part has weight at least $R_g$.

The same sweep preserves mod-2 occupancy on each fixed spatial timeline.
Every occupied timeline in the single-slice representative therefore contains
at least one mechanism of the original fault vector, including the endpoint
convention.  If the spacelike part is a nontrivial logical of the deformed code it has at
least $d_g^{\rm space}$ occupied timelines.  A spacelike part that is a logical
of the undeformed code anticommuting with the measured operator is not a logical of the deformed code.  Swept into a deformed slice, it leaves record
flips of the anticommuting Gauss-law checks in the first deformed round, and it
changes the reported outcome.  Such a part is bounded instead on an undeformed
slice, by the undeformed distance $d$; this is the $Z$-type part of
Proposition~\ref{prop:slice-bound}, with bound $\min\{d_Z,R_g\}$.  If the
spacelike part is protected-trivial, all nonzero relative effect resides in
the temporal part and costs at least $R_g$.  If both parts are present, either
lower bound already applies to the original vector.
Thus the desired relative distance is at least
$\min\{d_g^{\rm space},d,R_g\}$.  This is the Williamson--Yoder cleaning
argument written directly in the present boundary and detector notation.  The citation supplies its original spacetime-code formulation rather than an
additional unverified hypothesis.
\end{proof}

\begin{table*}[t]
\caption{Correspondence between the Williamson--Yoder spacetime-cleaning ingredients and the canonical schedule used here.  The final column records the two extensions needed for the present circuit: bounded local dependency rows and inherited boundary classes.}
\label{tab:cleaning-map}
\scriptsize
\setlength{\tabcolsep}{4pt}
\renewcommand{\arraystretch}{1.15}
\begin{tabular}{@{}p{1.1cm}p{2.6cm}p{4.8cm}p{6.8cm}@{}}
\toprule
Label & Williamson--Yoder ingredient & Verification in this manuscript & Modification in the present schedule \\
\midrule
WY1 & Local consecutive-round and deformation-boundary detectors (spacetime-code generators) & Proposition~\ref{prop:cleaning-interface}, WY1; Proposition~\ref{prop:uniform-local-detectors}; templates T0, T3, T4 and banded matrix T7 of Sec.~\ref{sec:catalog} & We additionally allow bounded same-slice T1 dependency rows.  They only shrink the detector-trivial set and are generated locally. \\
WY2 & Local spacetime stabilizers used for cleaning & Proposition~\ref{prop:cleaning-interface}, WY2; the bounded-depth circuit of Proposition~\ref{prop:nn-extraction} realizes the adjacent-time identity moves & Entry/exit versions include edge preparation/readout.  Complete boundary variables $(s,\lambda,\rho)$ are retained rather than imposing a perfect artificial cut. \\
WY3 & Timelike fault-distance lower bound & Proposition~\ref{prop:cleaning-interface}, WY3; $R_g$ repeated deformed rounds and open temporal endpoints & The macro-rectangle contains explicit undeformed entry/exit rounds; the protected temporal string must still cross all $R_g$ deformed rounds. \\
WY4 & Spacelike distance of the deformed code & Proposition~\ref{prop:cleaning-interface}, WY4; Theorem~\ref{thm:local-gauging}, giving $d_g^{\rm space}\ge\beta_0d$ (or the corresponding quotient statement at the raw port) & Grid ancillas are placed by the local port map; no expander-style nonlocal auxiliary connectivity is assumed. \\
WY5 & Zero-input / relative problem (perfect initial-final boundary convention) & Proposition~\ref{prop:cleaning-interface}, WY5; Proposition~\ref{prop:local-suffices}; Lemma~\ref{lem:rectangle-restriction} & Cleaning is applied to the \emph{relative} problem obtained by subtracting fault-free propagation of the same inherited $(s,\lambda,\rho)$ variables. \\
WY6 & Weight / timeline-parity preservation under cleaning & Proposition~\ref{prop:cleaning-interface}, WY6; not needed after Proposition~\ref{prop:slice-bound} & Timeline-parity preservation is stated explicitly: every occupied cleaned spatial timeline contains at least one original phenomenological mechanism.  The direct slice argument of Proposition~\ref{prop:slice-bound} proves the bound without any sweep. \\
\bottomrule
\end{tabular}
\end{table*}

\begin{corollary}[Canonical rectangle meets the Williamson--Yoder interface]
\label{prop:wy-bridge}
The canonical gauging macro-rectangle of Sec.~\ref{sec:ft} (undeformed entry,
$R_g$ repeated deformed rounds, and undeformed exit) satisfies WY1 to WY6 of
Proposition~\ref{prop:cleaning-interface}.  Therefore every detector-trivial fault
with nonzero relative protected effect has weight at least
$\min\{d_g^{\rm space},d,R_g\}$, with $d$ the distance of the undeformed code.
\end{corollary}
\begin{proof}
Table~\ref{tab:cleaning-map} gives the direct correspondence.  WY1 and WY2 are
implemented by the local detector/extraction catalog of
Propositions~\ref{prop:nn-extraction} and~\ref{prop:uniform-local-detectors}.
WY3 is the repeated-round definition.  WY4 is Theorem~\ref{thm:local-gauging}.
WY5 is the relative $(s,\lambda,\rho)$ reduction of
Proposition~\ref{prop:local-suffices} and Lemma~\ref{lem:rectangle-restriction}.
WY6 is the timeline-parity sweep proved in
Proposition~\ref{prop:cleaning-interface}.  Proposition~\ref{prop:cleaning-interface}
then gives the stated distance bound.
\end{proof}

\paragraph{A direct slice proof.}
Proposition~\ref{prop:cleaning-interface} reaches the rectangle bound through
the cleaning argument of Ref.~\cite{WilliamsonYoderGauging}. Its weight
step (WY6) is the delicate point: cleaning must not make the fault vector
heavier at any boundary. The proposition below proves the same bound, in a
slightly sharper form, without cleaning. Its only weight comparison is the
elementary fact that a qubit in the support of an accumulated error carries
at least one fault. We use the proposition below in the rest of this section.
Proposition~\ref{prop:cleaning-interface} records the correspondence with
Ref.~\cite{WilliamsonYoderGauging}.

We use the phenomenological model of a rectangle with rounds $1,\dots,T$. It has $n_{\rm pre}\ge1$ undeformed rounds, deformed rounds $t_{\rm in},\dots,t_{\rm out}$ with $R=t_{\rm out}-t_{\rm in}+1$, and $n_{\rm post}\ge1$ undeformed rounds. A data fault is a Pauli on a qubit in the gap before round $g$, for $1\le g\le T+1$. An edge qubit exists in the gaps $t_{\rm in}$ to $t_{\rm out}+1$. An $X$ fault in its first gap is a preparation fault, and in its last gap a readout fault. A record fault flips one check record in one round. Write $E_t$ for the product of all data faults in the gaps up to $t$; this is the error present when round $t$ is measured. Write $\sigma_c(E)\in\mathbb F_2$ for the commutator of $E$ with a check $c$. The record of $c$ in round $t$ is $\Delta r_{c,t}=\sigma_c(E_t)+m_{c,t}$, relative to the fault-free run with the same random outcomes; $m_{c,t}$ is its record fault. The relative problem has zero input at the left cut. So, for a detector-trivial fault vector, the rows that straddle the left cut give $\Delta r_{c,1}=0$ for every check measured in round $1$. At the right cut the syndrome and the records are zero in the realized frame, that is, after the frame update that the protocol computes from the edge readouts. This is the form supplied by Lemma~\ref{lem:contained-cut}. For the gauging of an $X$-type logical this update is $X$-type, so it changes only the records of $Z$ checks that meet $D$.

\begin{proposition}[Slice bound for a gauging rectangle]
\label{prop:slice-bound}
Consider the relative problem of one rectangle that gauges an $X$-type
logical $\overline P=X(D)$ of a CSS code $C$ (one block, or $C=C_a\otimes C_b$
for two blocks), with zero input at the left cut and zero syndrome and zero records at the right cut, the latter taken in the realized frame, that is, after the frame update that the protocol computes from the edge readouts.  Let $\widetilde d_X$ be the $X$ distance of the
deformed code and $d_Z$ the $Z$ distance of $C$.  Every detector-trivial
phenomenological fault vector $e$ with nonzero relative effect satisfies
\begin{equation}
 |e|\geq\min\{\widetilde d_X,d_Z,R\}.                                 \tag{A15s}
\end{equation}
More precisely, the $X$-type part of $e$ (the $X$ components of its data
and edge faults and its $Z$-check record faults) has a nonzero effect only if
it contains at least $\widetilde d_X$ faults, and the $Z$-type part only if it
contains at least $\min\{d_Z,R\}$.  An idle rectangle ($R=0$) obeys
$|e|\geq\min\{d_X,d_Z\}=d$.  The statement with $X$ and $Z$ exchanged holds
for the gauging of $Z$-type logicals.  The bound is attained.
\end{proposition}
\begin{proof}
\emph{Sectors.}  Every detector row and every effect is either $X$-type or
$Z$-type: $X$-type faults enter only the rows of $Z$-type checks, the edge
readouts and the $X$ frame, and $Z$-type faults only the rows of $X$-type
checks, the reported outcome and the $Z$ frame.  A $Y$ fault counts once and
contributes to both parts.  Hence each part of a detector-trivial $e$ is
detector-trivial, and the effect of $e$ is the sum of the effects of its parts.
Each part has at most $|e|$ faults.  It suffices to bound each part.

\emph{$X$-type part.}  Every $Z$-type check has a deterministic record when it
is first measured. This happens for the $Z$ checks of $C$ in round $1$ (zero input), and for the
deformed checks $\widetilde s=s\,Z(\mu_s)$ and the unit cycles in round
$t_{\rm in}$. Here the entry rows compare them with round $t_{\rm in}-1$ and
with the $|0\rangle$ edges.  Chaining the consecutive and entry rows from the left cut gives
$\Delta r_{c,t}=0$ for every $Z$-type check in every round $t\le t_{\rm out}$.
Let $z_e\in\mathbb F_2$ be the parity of the $X$ faults on edge $e$ during its
life, which is its relative readout.  The exit rows of the flux checks,
$\Delta r_{c,t_{\rm out}}=\sum_{e\in c}z_e$, give $\sum_{e\in c}z_e=0$ for every
measured cycle $c$ (unit squares and parallel-copy cycles). These generate
the cycle space of the connected grid.  So $z$ is orthogonal to the cycle
space, and $z=\delta T$ for a vertex set $T$, determined up to complement.  The
frame update that the protocol computes from the readouts changes by
$X(f^{-1}(T\cap U))$. The complementary choice of $T$ changes this by
$\overline P$, which acts trivially after the measurement.  Let $E_{\rm d}$ be
the $X$ error on the data at the right cut and
$L=E_{\rm d}\,X(f^{-1}(T\cap U))$ the residual error in the realized frame.
The right-cut condition gives $\sigma_s(L)=0$ for every $Z$ check $s$ of $C$.
The effect of the part is the class of $L$ modulo
$\langle S_X(C),\overline P\rangle$.  Because $\prod_{u\in T}A_u$ is a deformed
stabilizer, it commutes with every $\widetilde s=s\,Z(\mu_s)$. So
$\sigma_s(X(f^{-1}(T\cap U)))=|\mu_s\cap\delta T|$ and therefore
$\sigma_s(E_{\rm d})=|\mu_s\cap\delta T|$.  (By the exit rows the raw records
of $s$ after the window are $\sum_{e\in\mu_s}z_e=|\mu_s\cap\delta T|$, in
agreement; they need not vanish, and a minimum-weight deformed logical can
leave them nonzero.)

Now consider the single-time operator $O=E_{\rm d}\,X(\delta T)$ on data and
edges.  It commutes with every deformed check
$\widetilde s=s\,Z(\mu_s)$, since $\sigma_s(E_{\rm d})+|\mu_s\cap\delta T|=0$,
and with every cycle, since $|c\cap\delta T|$ is even.  So $O$ lies in the $X$
normalizer of the deformed code, and $O\prod_{u\in T}A_u=L$.  If $O$ were a
deformed stabilizer, $O=\sigma\prod_{u\in W}A_u$ with $\sigma\in S_X(C)$,
comparing edge supports would give $\delta W=\delta T$, hence $W\in\{T,V\setminus
T\}$ and $L\in\langle S_X(C),\overline P\rangle$; the converse is immediate.
Hence a nonzero effect means that $O$ is a nontrivial deformed logical and
$|O|\geq\widetilde d_X$.  Every data qubit in the support of $E_{\rm d}$ and
every edge with $z_e=1$ carries at least one $X$-type fault, and these faults
are distinct.  The part therefore has at least
$|E_{\rm d}|+|\delta T|=|O|\geq\widetilde d_X$ faults.  Record faults are not
needed in this count.

\emph{$Z$-type part.}  The $X$ checks of $C$ are measured in every round, with
zero input at the left cut.  So their consecutive rows give
$\sigma_a(E_t)=m_{a,t}$ for every $X$ check $a$ and every round.  The vertex
stars $A_u$ have random first records and are compared only between
consecutive deformed rounds.  So $\Delta r_{u,t}=b_u$ for every deformed round
$t$, and the reported outcome is flipped by $o=\sum_ub_u$.  Let $E_{\rm d}$ be
the $Z$ error on the data at the right cut.  By the right-cut condition it
commutes with every $X$ check of $C$, and the effect of the part is the pair
$(o,[E_{\rm d}])$.  If $[E_{\rm d}]\neq0$, then $E_{\rm d}$ is a nontrivial
$Z$ logical of $C$, so $|E_{\rm d}|\geq d_Z$, and every qubit of its support
carries a $Z$ fault.  Otherwise $o=1$.  If every deformed round contains a
record fault of some $X$-type check, the part has at least $R$ faults.  If
not, let $t^\ast$ be a deformed round without one.  Then $\sigma_a(E_{t^\ast})=0$
for every $X$ check $a$ of $C$ and $\sigma_{A_u}(E_{t^\ast})=b_u$ for every
vertex $u$.  Write $E_{t^\ast}=Z(B)Z(F)$ with $B$ on the data and $F$ on the
edges.  Every edge lies in two stars and every port in one, so
$\sum_u\sigma_{A_u}(E_{t^\ast})=|B\cap D|\pmod2$, which equals $o=1$.  Thus
$Z(B)$ commutes with every $X$ check of $C$ and anticommutes with
$\overline P$.  So it is a nontrivial $Z$ logical of $C$: $|B|\geq d_Z$, and
every qubit of $B$ carries a $Z$ fault in a gap before round $t^\ast$.  In all
cases the part has at least $\min\{d_Z,R\}$ faults.

\emph{Idle rectangle and attainment.}  With $R=0$ there are no edges and no
outcome, and the two end-slice arguments give $|E_{\rm d}|\geq d_X$ and
$|E_{\rm d}|\geq d_Z$.  The bound is attained by a minimum-weight deformed
logical inserted in one deformed round and by a minimum-weight $Z$ logical of
$C$ inserted before the window.  It is also attained by one vertex-star
record flipped in all $R$ rounds.
\end{proof}

We have $\widetilde d_X\geq\beta_0d$ (Theorem~\ref{thm:local-gauging}) and
$d_Z\geq d$. Eq.~(A15s) then gives $\min\{\beta_0d,R\}$. For two blocks,
$d_Z$ is the smaller block distance. The cut obstruction appears in the
$X$-type part. A thin interface makes $\widetilde d_X$ small. The $Z$-type
part is unaffected. The script \texttt{rectangle\_slice\_check.py} builds
the relative problem from the phenomenological model alone. It computes the
frame update from the edge readouts along a spanning tree, as in the
protocol. By exact CP-SAT minimization it finds that each part attains its
bound exactly (Table~\ref{tab:slice-check}). The script imposes the
right-cut condition before the frame update. This condition is stronger
than the realized-frame condition of Proposition~\ref{prop:slice-bound}. So
every fault admitted by the script is also admissible for the proposition.
The minima of the script are thus upper bounds on the minima of the
proposition.  Since they equal the proved lower bounds, the tabulated values
are exact in both conventions.

\begin{table}[t]
\caption{Exact minimum number of faults with a nonzero effect in the relative
problem of one gauging rectangle, for each CSS part, computed by CP-SAT from
the phenomenological model (\texttt{rectangle\_slice\_check.py},
\texttt{rectangle\_slice\_check.csv}).  The codes are periodic
three-dimensional toric codes with $L=3$ ($d_X=9$, $d_Z=3$), measured on the
membrane $\overline X$ (two blocks: $\overline X_a\overline X_b$) with a grid of
thickness $H$ and $m$ ancillas per edge; ``pads'' gives the undeformed rounds
before and after the $R$ deformed rounds, and $R=0$ is idle memory.
$\widetilde d_X$ is the exact static $X$ distance of the deformed code (for
$R=0$ the bound of the $X$ part is $d_X$).  Every entry is optimal and equals
the bound of Proposition~\ref{prop:slice-bound}.}
\label{tab:slice-check}
\centering
\small
\begin{tabular}{@{}ccccccccc@{}}
\toprule
Blocks & $H$ & $R$ & pads & $\widetilde d_X$ & $X$ part & $d_Z$ & $\min\{d_Z,R\}$ & $Z$ part \\
\midrule
2 & 1 & 0 & 1,1 & --- & 9 & 3 & 3 & 3 \\
2 & 1 & 1 & 1,1 & 3 & 3 & 3 & 1 & 1 \\
2 & 1 & 2 & 1,1 & 3 & 3 & 3 & 2 & 2 \\
2 & 1 & 4 & 1,1 & 3 & 3 & 3 & 3 & 3 \\
2 & 2 & 2 & 1,1 & 6 & 6 & 3 & 2 & 2 \\
2 & 2 & 4 & 1,1 & 6 & 6 & 3 & 3 & 3 \\
2 & 3 & 2 & 1,1 & 9 & 9 & 3 & 2 & 2 \\
2 & 3 & 4 & 1,1 & 9 & 9 & 3 & 3 & 3 \\
2 & 3 & 3 & 2,2 & 9 & 9 & 3 & 3 & 3 \\
2 & 3, $m=2$ & 1 & 1,1 & 9 & 9 & 3 & 1 & 1 \\
2 & 3, $m=2$ & 2 & 1,1 & 9 & 9 & 3 & 2 & 2 \\
2 & 3, $m=2$ & 4 & 1,1 & 9 & 9 & 3 & 3 & 3 \\
1 & 1 & 2 & 1,1 & 9 & 9 & 3 & 2 & 2 \\
1 & 3 & 4 & 1,1 & 9 & 9 & 3 & 3 & 3 \\
\bottomrule
\end{tabular}
\end{table}

The proof uses only the detector rows, the static normalizer structure, and the count of faults on the support of one operator. The same argument gives the quotient statements used below. Suppose effects are recorded modulo a subgroup $\mathcal Q$ in which the reported outcome acts only on a designated resource frame. Then a nonzero effect modulo $\mathcal Q$ forces one of the two end-slice operators ($O$, or the $Z$ error $E_{\rm d}$) to represent a class outside $\mathcal Q$. For $O$, the static quotient bounds of Lemmas~\ref{lem:bare-port-quotient} and~\ref{lem:encoded-port-quotient} then apply. For $E_{\rm d}$, a logical of the undeformed blocks acting outside $\mathcal Q$, the bound is the distance of the block it acts on.

\begin{lemma}[Protected relative rectangle distance]\label{lem:relative-rectangle-distance}

For an ordinary one- or two-block gauging rectangle with $R_g$ repeated
rounds, any detector-trivial phenomenological fault vector with nonzero
protected relative effect that leaves zero syndrome and zero records at the
right cut in the realized frame (as a contained component does, Lemma~\ref{lem:contained-cut}) has
weight at least
\begin{equation}
 \delta_g^{\mathrm{rel}}\geq\min\{\beta_0d,R_g\}.                     \tag{A15d}
\end{equation}
An idle-memory rectangle of any length obeys
$\delta_{\mathrm{mem}}^{\mathrm{rel}}\geq d$, and the
one-sided encoded birth and protected logical-readout rectangles obey the
corresponding bound for the logical eigenvalue or readout they protect.
\end{lemma}
\begin{proof}
Subtract the fault-free propagation of the same incoming boundary variables
$(s,\lambda,\rho)$.  The difference has zero relative input and the same
internal fault vector, and by hypothesis zero syndrome and zero records at
the right cut. So Proposition~\ref{prop:slice-bound} applies and gives
$\min\{\widetilde d_X,d_Z,R_g\}\geq\min\{\beta_0d,R_g\}$.  Idle memory of any
length is the case $R=0$, with bound $d$; the idle rounds on either side of a
window are part of the rectangle in that proposition.  The zero-syndrome
condition at the right cut is needed: without it a single data Pauli in the
last round would change the frame of an open cut.  For an encoded birth in
the $X$ basis the $X$ checks have deterministic first records, so the
$Z$-type argument applies with the chain starting at the birth, while $X$-type errors act trivially on the prepared eigenstates; for a birth in the
$Z$ basis exchange $X$ and $Z$.  For a logical readout in the $X$ basis the
transversal measurement returns every $X$ check and the logical.  The T5
readout rows force the $Z$ error just before the readout to commute with the
$X$ checks.  It flips the reported logical only if it is a nontrivial $Z$
logical, of weight at least $d$.
Proposition~\ref{prop:cleaning-interface} gives the same bounds by cleaning.
\end{proof}

\paragraph{Schedule invariants and paths between primitives.}
Every block occupies a fixed cell from its birth to its discard. A primitive
$P$ involves the cells of its participating blocks, $\beta(P)$. Its window
$W(P)$ is the set of rounds from the last undeformed round before its entry
to the first undeformed round after its exit. The \emph{region} of $P$ is the
set of mechanisms on the cells of $\beta(P)$, including its grid ancillas, at
rounds in $W(P)$. Adjacency in $\Gamma_{\rm un}$ means sharing a row of
$D^{\rm loc}$ in some branch, or sharing a location. The canonical schedule
satisfies four invariants.
\begin{enumerate}
\item[\textup{(I1)}] \emph{Cell locality.}  Every physical qubit, including
every extraction ancilla and routing site, belongs to one cell.  Every row of
$D^{\rm loc}$ either involves mechanisms of a single block only, or is a row of
one primitive $P$ and involves only mechanisms in the region of $P$.  No row
involves both a block discarded from a cell and a block later born in it.
\item[\textup{(I2)}] \emph{Padding.} If distinct primitives $P\neq P'$
involve the same block $B$, every round of $W(P)$ is at least
$R_{\rm pad}(B)$ rounds from every round of $W(P')$. Here
$R_{\rm pad}(B)=R$ for a data or factory block and $R_j$ for a courier block
$B_j$. So a block is in at most one window at a time.
\item[\textup{(I3)}] \emph{Dedication.}  A primitive that involves a dedicated
courier block or the bare qubit of an injection site involves no block or bare
qubit of another site. Each terminal transfer serves exactly one site.
\item[\textup{(I4)}] \emph{Just-in-time couriers.}  There is a constant
$C_L$ such that, for every courier block $B_k$, each gap between consecutive
windows of $B_k$ is at most $C_LR_k$ rounds. The windows are its birth, the
transfer that delivers the resource into it, the transfer that takes the
resource out of it, and its discard.
\end{enumerate}
(I1) holds because the extraction words of Proposition~\ref{prop:nn-extraction}
use routing sites within a fixed radius $R_\ast$ of their check. Giving every
cell a margin of width $R_\ast$, a constant overhead, keeps every idle word
inside its block's cell. It also keeps every word of a primitive inside the
cells it involves, where its grid box lies. Births and discards use the
one-sided T5 rows of a single block, which start from product states or end
in transversal readouts. (I2) is the padding rule of the schedule, applied to
every block including the factory block before and after each terminal
transfer. In a parallel layout, primitives that share a block are placed in
different time slots by a bounded-degree coloring. This coloring changes the
depth by a constant factor. The hypothesis $R_{\rm pad}(B)>\tau$ of the lemma
below holds because the parameters are chosen with $R>\tau$ and $d_0>\tau$
(Eq.~(A19) and the courier estimate). (I3) is the courier convention. (I4)
holds because each courier chain is placed backwards from the earliest round
at which its factory block can accept the terminal transfer. Every courier
block then waits exactly its padding between consecutive windows, so
$C_L=1$. A cell that is still occupied delays the remaining chain as a whole.
Without (I4) a courier block of small distance could idle for an unbounded
time, and its memory errors would not be charged at the scale of its own
distance. The branch alternatives at an adaptive slot share the slot's cells
and window, so (I1) holds for the union graph.

\paragraph{An executable schedule certificate.}
The invariants are rules for building the schedule, so we can check them on a schedule built this way.  The script \texttt{schedule\_verifier.py} builds one complete serial schedule on a fixed layout of $13$ cells.  It includes sixteen Steane $7\to1$ runs and one Reed--Muller $15\to1$ run with an adaptive $S$ slot after each $T$ teleportation.  These runs feed one data $T$ gate, which has its own adaptive $S$ slot.  Each of the $127$ raw candidates has its own bare qubit and courier chain ($d_0=2$, $d_1=3$, $R=5$), placed just in time as (I4) requires.  Two courier lanes per factory alternate, so courier cells are reused $246$ times.  Courier chains run while the factory blocks work; $557$ pairs of primitives on disjoint blocks overlap in time.

Births and discards are primitives with their own windows.  The script exports the schedule: $1419$ primitives over $5904$ rounds, including $127$ protected destination preparations, with blocks, cells, sites, slots, windows and branch flags.  From that export alone, it generates the detector rows of templates T0, T3, T4 and T5, with one vertex per owner and round.  It then checks several things.  It checks the lifecycle: one live block per cell, no primitive on a dead owner.  It checks the geometry: disjoint cells, and every routing ball inside its cell or inside the cells of its primitive, with margin $2$.  It checks the factory slots: one waiting resource per slot, and every consumption reads the slot its resource was delivered to.  It checks (I1) for six branch assignments and for the union graph.  It checks (I2) with $\tau=1$, (I3), and (I4); for (I4), every courier block waits exactly its padding between consecutive windows ($C_L=1$) and lives at most $20$ rounds.  In the union graph, it also checks the conclusions of Lemma~\ref{lem:primitive-paths} for every primitive and of Lemma~\ref{lem:resource-separation} for every pair of sites.  For every site it also constructs the stage regions from the entry cuts.  It checks that these regions are pairwise disjoint and that their union is exactly $A_\iota$, as (A15e$'''$) states.  The $762$ owner-rounds of factory padding within $\lceil R/2\rceil$ rounds of the $127$ terminal windows lie in no site neighborhood.  All checks pass.  The closest two site neighborhoods are $27$ edges apart, against the required $R/\tau=5$.  The rows of any branch assignment are a subset of the union rows.  Distances in a subgraph are not shorter.  So the union check covers all $2^{16}$ assignments.

Ten negative controls each break one rule: padding on the factory block, a shared courier block, early cell reuse, a two-block primitive across non-adjacent cells, a routing radius larger than the margin, a row joining two blocks, courier distance equal to $\tau$, an adaptive branch reaching another block, a consumption from the wrong slot, and couriers placed as early as their cells allow, which leaves courier blocks idle for up to about $4000$ rounds.  The script detects each of these ten controls.  It also detects an eleventh: a terminal stage region that includes the factory pads and so is not contained in $A_\iota$.  A twelfth control moves the courier chain of one site, so that its terminal transfer on the factory block follows that of another site after exactly the padding $R$.  This schedule satisfies (I1)--(I4) and passes, with site separation exactly $R/\tau=5$.  But when every $A_\iota$ is enlarged by the factory pads, the separation check fails at one edge.  A thirteenth control builds the data $T$ gate in the resource-retaining form of Sec.~\ref{sec:gates}.  There, the data block is read out and the data wire moves into the factory block.  A check detects this: it tests that every $T$ teleportation into data keeps the data wire in its block and is followed there by its conditional $S$ slot.  A further check confirms that every adaptive slot starts at least the padding of a shared block, and hence at least the decoder buffer, after the consumption whose outcome selects it (minimum gap $5=R$). Five additional controls remove the destination
preparation, change its slot, change its basis, omit its sign correction,
or put an uncertified factory Clifford between preparation and delivery.
All are detected. A separate two-$S_X$ fixture reuses slot zero with factory
padding $R=24,48,96$ and courier paddings $8,12$.

The rows are coarse, one vertex per owner and round.  So the script certifies the schedule rules and this schedule, not the lattice-level rows or the arbitrary-size theorems.  The routing sketch \texttt{factory\_3d\_routing.py} is schematic: its coordinates overlap, and it is not used as a physical allocation.

\begin{lemma}[Paths between primitives]\label{lem:primitive-paths}
Assume (I1) and (I2), with $R_{\rm pad}(B)>\tau$.  (a) An edge of
$\Gamma_{\rm un}$ with an endpoint outside every primitive region joins two
mechanisms of one block.  (b) No edge joins the regions of two distinct
primitives.  (c) Let $\gamma$ be a path that starts in the region of $P$ and
reaches the region of some other primitive; let $v'$ be its first vertex in
the region of a primitive $Q\neq P$, and $v$ its last vertex in the region of
$P$ before $v'$.  Then $v$ and $v'$ lie on one block $B$ involved in both $P$
and $Q$, and are joined by a subpath on $B$ with at least
$R_{\rm pad}(B)/\tau$ edges.
\end{lemma}
\begin{proof}
By (I2) a mechanism of a block lies in the region of at most one primitive, and grid mechanisms belong to their primitive.  (a) A mechanism outside every
region occurs in no primitive row, so its rows and its location involve one
block.  (b) A primitive row puts both mechanisms in the region of that
primitive.  A single-block row joins mechanisms at most $\tau$ rounds apart on
one block $B$. If they lay in the regions of $P\neq P'$, then $B$ would be in
both, and (I2) would separate them by $R_{\rm pad}(B)>\tau$ rounds.  (c) By
the choice of $v$ and $v'$, every vertex strictly between them lies outside
every region, and by (b) there is at least one such vertex.  By (a) the edges
from $v$ to $v'$
stay on one block $B$. So $v$ and $v'$ are mechanisms of $B$ in the regions
of $P$ and $Q$, and $B$ is involved in both.  Their rounds lie in $W(P)$ and
$W(Q)$, at least $R_{\rm pad}(B)$ apart by (I2), and each edge changes the
round by at most $\tau$.
\end{proof}

The lemma rules out short paths through any number of intermediate cells, whether shared or adjacent. A path between two primitives must stay on one block for that block's whole padding.

\begin{theorem}[Padded protected composition]\label{thm:padded-protected-composition}
Synchronize interacting active windows into single catalog primitives and
separate successive primitives sharing a retained block as in (I2), every
round of one window being at least $R_{\mathrm{pad}}$ rounds from every round of
the other (windows include their undeformed entry and exit rounds), and assume
(I1).  Let $\tau$ bound the time separation of
adjacent vertices in the phenomenological fault graph.  Then the protected
phenomenological fault distance of the composed data/factory schedule is at
least
\begin{equation}
 f_{\mathrm{ph}}\geq
 \min\!\left\{\min_g\delta_g^{\mathrm{rel}},\delta_{\mathrm{mem}}^{\mathrm{rel}},
 1+\left\lfloor\frac{R_{\mathrm{pad}}-\tau}{\tau}\right\rfloor\right\}.
                                                                    \tag{A15e}
\end{equation}
\end{theorem}
\begin{proof}

Let a detector-trivial fault pattern have nonzero protected effect and choose
a connected component $C$ with nonzero contribution to that effect.  If
$|C|$ is below the third term of (A15e), then $|C|-1\le\lfloor(R_{\rm pad}-\tau)/\tau\rfloor-1$,
and a path of at most $|C|-1$ fault-graph edges bounds its temporal span by
$\tau(|C|-1)\le R_{\mathrm{pad}}-2\tau$.  It therefore cannot fill an idle
pad. By Lemma~\ref{lem:primitive-paths}(c) it meets the region of at most
one active primitive, also when two primitives on disjoint blocks run at the
same time.  If it meets an active
primitive, each pad flanking that primitive keeps at least $2\tau\ge2$ rounds
free of $C$ on its far side.  If it meets none, it lies in idle rounds of
every block it touches. When a round free of $C$
follows it before the next active primitive, use the idle-memory rectangle
with cuts just before $C$ and after that round. Otherwise $C$ ends
immediately before an active primitive $g$, keeps at least $2\tau\ge2$
rounds free of it on its left, and the rectangle of $g$ with cuts in its
flanking pads contains it.  Place the cuts
in these pads, before the first mechanism of $C$ and after a round free of
$C$.  Lemma~\ref{lem:rectangle-restriction} then turns $C$ into a valid
relative idle or active rectangle solution. Lemma~\ref{lem:contained-cut}
shows that its cut syndromes and records vanish, so its relative effect
equals its nonzero global contribution.  Lemma~\ref{lem:relative-rectangle-distance} forces
$|C|$ to be at least the corresponding local relative distance.  If the
component is not short, the third term already lower-bounds it.  This proof
uses inherited boundary variables rather than perfect artificial cuts.
\end{proof}

\paragraph{Explicit resource courier.}
Let $B_j$ be a resource block of distance $d_j$.  Choose fixed constants
$1<\lambda_-\le\lambda_+<\infty$ and an encoded-stage subsequence satisfying
\begin{equation}
 \lambda_- d_j\le d_{j+1}\le\lambda_+ d_j.                       \tag{A15e$'$}
\end{equation}
Initialize to $|+\rangle$ the traveling slot of every courier block $B_j$
($j\geq0$). For every terminal delivery, reserve an unoccupied logical slot
$t$ of $F$ and perform the protected $X_t$ preparation above. Schedule it as
an ordinary factory-only primitive, using $R$ deformed rounds and the standard
full-distance gaps before and after its window. Keep the slot reserved through
delivery and consumption. The $Z_t^r$ sign is included in the terminal frame.
Place the courier chain backwards from the resulting terminal time, after
scheduling the preparation.  The fixed-factor geometric choice (A15e$'$) is
compatible with the bounded-density code-family hypothesis used below.  If
$d(N)$ lies between fixed positive multiples of $N^2$, request the next
available size above $\mu N_j$ for a fixed $\mu$ chosen large enough.
Bounded density gives a fixed upper overshoot and hence constants
$\lambda_->1$ and $\lambda_+<\infty$.  The raw stage injects a physical
resource qubit $q$ into $B_0$ by measuring $Z_qZ_{B_0}$ with the bare-port
gauging construction.  It then measures $X_q$ and discards $q$.  Encoded
courier stage $j\geq0$ transfers the state from $B_j$ to $B_{j+1}$ by
measuring $Z_{B_j}Z_{B_{j+1}}$.  It then measures $X_{B_j}$ and discards
$B_j$.  The one-bit teleportation correction is kept in the Pauli frame.
Encoded stage $j$ uses $R_j=d_j$ deformed rounds.  It is followed by $R_j$
idle rounds.  Courier blocks are dedicated: every logical qubit of $B_j$ other than the
traveling slot is prepared by encoded birth in a fixed state.  Such a qubit is
never read, and it is discarded together with $B_j$.  The terminal
transfer moves the resource from $B_J$ into a designated slot $t$ of a
factory block $F$ of the full distance $d$.  It uses the courier-pair
gauging of Theorem~\ref{thm:local-gauging} with $R$ deformed rounds.  The block $F$ keeps its standard padding of $R$ idle rounds before and after the transfer.
The distance-one bare port occurs only in the raw stage.  All later
transfers are between encoded blocks.

\paragraph{Stage frames and stage regions.}  The proof charges every fault of
a resource's lifetime to one stage.  For $k=0,\dots,J$, the \emph{entry
cut} of $B_k$ is the idle round of $B_k$ midway between the end of the window
that delivers the resource into $B_k$ (the raw injection for $k=0$) and the
start of the window that takes it out (the courier transfer of stage $k$ for
$k<J$, the terminal transfer for $k=J$).  By (I2) it lies at least
$\lfloor R_k/2\rfloor$ rounds from both windows.  The cut is placed immediately
after this round, which therefore belongs to the earlier stage.  This convention
makes the stage regions below disjoint.  Let $r_k\in\mathbb F_2^2$ be the traveling-resource
frame on $B_k$ at that cut, including the one-bit teleportation correction
from the final $X$ readout of $B_{k-1}$ (of $q$ for $k=0$).  With just-in-time
couriers this readout can occur later in time than the entry cut of $B_k$ (in
the certified schedule it always does).  It belongs to the delivering stage,
whose subchain ends on $B_k$ at the entry cut and on $B_{k-1}$ at its discard.
The frame $r_F$ below likewise includes the correction from the readout of
$B_J$.  On $F$, place cuts $\lceil R/2\rceil$ rounds before
and after the terminal window, inside its padding.  Let $r_F$ be the frame
of slot $t$ at the later one.  These two cuts bound the subchain on which the
terminal stage change is evaluated.  They do not enlarge any stage region.  The stages of a site $\iota$, in temporal order,
are the raw stage, the encoded stages $j=0,\dots,J-1$, and the terminal stage,
with regions
\begin{itemize}
\item $N_{\iota,{\rm raw}}$: the bare qubit, the grid of the raw injection,
and all mechanisms of $B_0$ from its birth to its entry cut;
\item $N_{\iota,j}$ ($0\le j<J$): all mechanisms of $B_j$ from its entry cut to
its discard, the grid of the transfer $P_j$ from $B_j$ to $B_{j+1}$, and all
mechanisms of $B_{j+1}$ from its birth to its entry cut;
\item $N_{\iota,{\rm term}}$: all mechanisms of $B_J$ from its entry cut to its
discard, the grid of the terminal transfer $T_\iota$, and the mechanisms of $F$
at rounds of its window $W(T_\iota)$.
\end{itemize}
Write $P^F_\iota$ for the mechanisms of $F$ between its two cuts and outside
$W(T_\iota)$; these are the two \emph{factory pads} of the terminal stage.  Call
$N_{\iota,{\rm term}}\cup P^F_\iota$ the \emph{terminal subchain}.  The
\emph{traveling slot} of $\iota$ is the traveling slot of its courier blocks
and, between the two cuts on $F$, slot $t$ of $F$.  Before the earlier cut on
$F$ and after the later one, slot $t$ is an ordinary logical qubit of the
factory block.  Its state in the realized frame at the earlier cut is $|+\rangle_t$.
The preceding protected $X_t$ preparation supplies this state for either
readout basis of the previous consumption. Its window ends before this cut
and belongs to the ordinary protected factory schedule.  This state is incoming data
of the terminal subchain.  An error on it is a protected factory error.
The pads belong to no stage region.  They are idle memory of the full-distance
block $F$.  A fault component confined to them is a protected fault of $F$
(Lemma~\ref{lem:witness-classification}), not a resource fault of $\iota$.
The stage regions are disjoint.  They cover every mechanism on the bare qubit and
on the courier blocks of $\iota$ during their lifetimes, including all courier
memory, births and discards.  They also cover the grids of the primitives of
$\iota$ and the mechanisms of $F$ in $W(T_\iota)$.  A mechanism of $B_k$
before its entry cut lies in the stage that delivers the resource into $B_k$.
A mechanism of $B_k$ after its entry cut lies in the stage that takes the resource out.
The union of the stage regions is therefore exactly the site neighborhood $A_\iota$ of
Lemma~\ref{lem:resource-separation},
\begin{equation}
 A_\iota=N_{\iota,{\rm raw}}\sqcup N_{\iota,0}\sqcup\cdots\sqcup
 N_{\iota,J-1}\sqcup N_{\iota,{\rm term}}.                         \tag{A15e$'''$}
\end{equation}  By (I4) and
bounded local density, $|N_{\iota,j}|\le C_0d_j^{3/2}R_j$, after enlarging $C_0$
by a factor depending only on $C_L$ and $\lambda_+$.  Likewise,
$|N_{\iota,{\rm term}}|\le C_0d^{3/2}R$.  The stage changes are
\begin{equation}
 \begin{aligned}
 &\Delta r_{\rm raw}=r_0,\qquad \Delta r_j=r_{j+1}+T_jr_j,\\
 &\Delta r_{\rm term}=r_F+T_{\rm term}r_J,
 \end{aligned}                                                         \tag{A15e$''$}
\end{equation}
where $T_j$ and $T_{\rm term}$ are the fault-free one-bit teleportation maps
(the identity in the convention of Supplemental Eq.~(S6)).  Every frame is
taken relative to the fault-free evolution from the same incoming data.  The
frames telescope: $r_F=\Delta r_{\rm term}+T_{\rm term}(\Delta
r_{J-1}+T_{J-1}(\cdots+T_0\Delta r_{\rm raw}))$.  So a fault set whose stage
changes all vanish leaves the delivered resource unchanged.  A nonzero
delivered Pauli implies a first stage with nonzero change.  Consider a component
$C$ that crosses a cut, meaning it has mechanisms on both sides of the cut, or in
the round before it.  For such a component, the stage changes are evaluated for
the restriction of $C$ to the corresponding stage subchain (for the terminal stage,
the terminal subchain), as in Lemma~\ref{lem:canonical-gluing}.  The charging
lemma below treats such components separately.

\begin{lemma}[Raw quotient spacetime distance]\label{lem:raw-quotient-distance}
Let $\mathcal R$ be the Pauli subgroup generated by the retained traveling
resource logical at the output of the raw injection macro-rectangle.  Modulo
$\mathcal R$, every detector-trivial phenomenological fault vector with
nonzero relative protected effect has weight at least
\begin{equation}
 \delta_{\rm raw}^{/\mathcal R}
 \geq\min\{\beta_0d_0,R_0\}.                                     \tag{A15f}
\end{equation}
Thus below this weight the only possible logical effect of the raw boundary is
on the traveling resource; every spectator logical and protected committed
outcome is unchanged.
\end{lemma}
\begin{proof}
Apply the slice argument of Proposition~\ref{prop:slice-bound} in the
$X\leftrightarrow Z$ dual convention, recording effects modulo $\mathcal R$.
The reported outcome of $Z_q\overline Z$ and the record of the final physical
$X_q$ measurement enter only the one-bit teleportation correction of the
traveling resource. So their flips lie in $\mathcal R$.  A nonzero effect
modulo $\mathcal R$ therefore forces one of the two end-slice operators to
represent a class outside $\mathcal R$.  For the end-slice operator of the
gauged type, a normalizer element of the deformed code, this class lies
outside the exceptional subgroup of Lemma~\ref{lem:bare-port-quotient}. So the
operator, and hence the part of the fault vector that produces it, has
weight at least $\beta_0d_0$.  For the error of the other type left on $B_0$
at the right cut ($q$ has been measured and discarded), a class outside
$\mathcal R$ is a nontrivial logical of $B_0$. This has weight at least
$d_0\geq\beta_0d_0$.  In both cases every qubit of the support carries a
fault, as in Proposition~\ref{prop:slice-bound}.  Supplemental Eq.~(S6) then
transports every remaining exceptional input/output Pauli into the designated
traveling-resource subgroup.  The bound $\min\{\beta_0d_0,R_0\}$ stated in
(A15f) is weaker than what this argument gives and is kept for uniformity.
\end{proof}

\begin{lemma}[Encoded courier relative distance]\label{lem:encoded-courier-distance}
Let $0\le j<J$ and let $C$ be a detector-trivial phenomenological fault
component whose mechanisms lie in $N_{\iota,j}$, strictly after the entry cut
of $B_j$ and with at least one complete round free of $C$ before the entry
cut of $B_{j+1}$.  There is a constant $c_{\rm cour}>0$ such that
$\Delta r_j(C)\neq0$ implies
\begin{equation}
 |C|\geq c_{\rm cour}\min\{\beta_0d_j,R_j\}.                           \tag{A15g}
\end{equation}
The incoming frame $r_j$ is a boundary condition and is not charged as a
fault.  Effects on the other logical qubits of full-distance blocks are
controlled separately by Lemma~\ref{lem:courier-spectators}.
\end{lemma}
\begin{proof}
Place the left cut on $B_j$ at its entry cut; $B_{j+1}$ needs no left cut,
because its birth starts from a product state with one-sided T5 rows.  Place
the right cut at the entry cut of $B_{j+1}$.  The enclosed macro-rectangle consists of the encoded birth of $B_{j+1}$, its idle
memory before the transfer (of any length), and the protected two-block
gauging rectangle of $Z_{B_j}Z_{B_{j+1}}$ with $R_j$ rounds.  It also includes
the protected logical readout $X_{B_j}$ and the discard of $B_j$, and the
idle memory of $B_{j+1}$ up to the right cut.  By Lemma~\ref{lem:relative-rectangle-distance} these rectangles
have relative distances at least $d_{j+1}$ (birth and memory of $B_{j+1}$, in
the protected eigenvalue and the logical classes it carries),
$\min\{\beta_0d_j,R_j\}$ (the gauging rectangle, whose product code has
distance $\min\{d_j,d_{j+1}\}=d_j$), and $d_j$ (the readout).  Successive windows on $B_j$ are separated by at least $R_j$
rounds and those on $B_{j+1}$ by at least $R_{j+1}\ge R_j$, by (I2).  By
Lemma~\ref{lem:canonical-gluing} the relative problem of the enclosed
subchain is the restriction of the global one with the inherited variables
$(s,\lambda,\rho)$ on $B_j$ at the left cut.  The relative effect subtracts
the fault-free evolution from the same incoming data, so $r_j$ enters only
through $T_jr_j$.  By the hypothesis on $C$ and Lemma~\ref{lem:contained-cut},
$C$ leaves zero syndrome and zero records at the right cut.  So
$\Delta r_j(C)$ is a nonzero relative change of the protected output data of
the macro-rectangle (the frame of the traveling slot of $B_{j+1}$).
Theorem~\ref{thm:padded-protected-composition} gives
$|C|\ge\min\{\min\{\beta_0d_j,R_j\},d_j,d_{j+1},1+\lfloor(R_j-\tau)/\tau\rfloor\}$,
and $d_{j+1}\ge\lambda_-d_j>d_j$.  This proves (A15g) after absorbing the
padding constant into $c_{\rm cour}$.  The length of the idle memory of
$B_{j+1}$ does not enter, because an idle rectangle of any length has
relative distance at least $d_{j+1}$.
\end{proof}

\begin{lemma}[Spectator protection at courier boundaries]\label{lem:courier-spectators}
At an encoded stage $j<J$ both participating blocks are dedicated courier
blocks, so the only logical effect of the stage that is ever read is the
traveling-resource frame change $\Delta r_j$ of
Lemma~\ref{lem:encoded-courier-distance}.  At the terminal transfer from
$B_J$ into slot $t$ of a full-distance block $F$, let $\mathcal R_{\rm term}$
be the group generated by all logical operators of $B_J$ and by the slot
logicals $\overline X_t,\overline Z_t$.  There is a constant $\alpha'>0$ such
that every detector-trivial phenomenological fault vector whose protected
effect is nonzero modulo $\mathcal R_{\rm term}$ has weight at least
$\alpha'\min\{\beta_0d,R\}$.
\end{lemma}
\begin{proof}
The first statement restates the courier convention.  The logical qubits of
$B_j$ other than the traveling slot are prepared in fixed states, never read,
and discarded.  A logical Pauli on one of them commutes with the logical
operators of the traveling slot, and hence with the stage's parity
measurement and readout.

Take a detector-trivial connected component $C$ with a nonzero spectator
effect. A component of size at least
$1+\lfloor(R-\tau)/\tau\rfloor$ already pays the temporal bound.
For a smaller component meeting the terminal operation, the path argument
of Lemma~\ref{lem:primitive-paths} and (I1)--(I3) isolates this window on
$F$. Place the left factory cut before all factory mechanisms of $C$ and
the right cut after a complete factory round free of $C$, in the far sides
of the pads. A component confined to idle factory memory pays $d$ by the
idle bound. Set other components to zero. The factory enters clean and
the edge qubits are fresh. The incoming courier may have arbitrary
syndrome, logical frame and last reported records.

For any courier Pauli $P_J$ and measured Pauli $Q$ the operator identity
$\Pi_a(Q)P_J=P_J\Pi_{a\oplus[P_J,Q]}(Q)$ holds on the entire Hilbert
space, where the bracket is the binary commutator. Iterating it relabels
the raw outcomes and leaves the Pauli on the discarded courier. Factory
checks, their deformed versions on factory plus edges, fluxes and edge
readouts commute with $P_J$. Their entry rows read only factory records
and fresh-edge data. Prior courier records therefore have no term in
these rows. The reported joint parity and the final courier readout may
change, but their corrections are supported on $t$. We work directly
with the observed factory and flux rows of $C$.

Use the orientation of the terminal $Z_JZ_t$ measurement. Let $A$ be the
net $Z$ support on $F$ and $u$ the parity of $Z$ faults on each physical
grid edge, including its preparation and readout. T3b and T0 fix the flux
records to their initial deviations of zero. T4b gives zero parity of $u$
on each unit square and each parallel-edge pair. Thus $u=\delta S$.
Explicitly, the copies have identical bits and integrating the copy-zero
bits from the origin along the three coordinate directions gives a vertex
potential. A square interchanges two successive perpendicular steps
without changing their sum, so this potential has difference $u$ on every
edge. The frame computed along any spanning tree has the same potential
up to a constant.

For each factory $X$ check $a$, chain T0 and T3a from the clean factory
entry through the last deformed record. T4a and the subsequent T0 rows
give the final raw record $\langle\mu_a,u\rangle$. In the final clean
round this equals $\langle a,A\rangle$. Each routed pair in $\mu_a$
telescopes against $\delta S$, so both factory reductions
$L=A\mathbin{\triangle}(S\cap U_F)$ and
$L'=A\mathbin{\triangle}(U_F\setminus S)$ commute with every factory
$X$ check. Here we identify a factory port with its data qubit.
They differ by $Z_t$. If the $Z$ sector has a spectator effect, both are
nontrivial factory logicals. Consequently
\[
d\leq |A|+\min\{|S\cap U_F|,\,|U_F\setminus S|\}.
\]
The two factory port counts are bounded by the corresponding counts on
all ports. The static relative expansion used in
Theorem~\ref{thm:local-gauging} bounds their minimum by
$|\delta S|/\beta_0$. Since $\beta_0\leq1$ and each qubit of $A$ and each
edge of $\delta S$ needs a distinct fault, $|C|\geq\beta_0d$.
This argument does not require the courier part of either reduction to
commute with its checks.

For the $X$ sector the factory $Z$ checks persist. Their T0 rows run
from the clean entry to the final clean round, so the net factory $X$
error commutes with all of them. The teleportation correction multiplies
it by a power of $X_t$. A spectator effect therefore requires a nontrivial
factory logical with at least $d$ occupied data qubits. A $Y$ fault counts
once in each separate sector argument. A harmful component has a harmful
sector, so the two lower bounds need not be added. Taking the minimum with
the temporal bound proves the assertion for $R>\tau$ with a fixed
$\alpha'>0$. At the multiplicity chosen in Theorem~\ref{thm:A24},
$\beta_0=1$.
\end{proof}

\begin{lemma}[Terminal courier relative distance]\label{lem:terminal-courier}
Let $C$ be a detector-trivial phenomenological fault component whose
mechanisms lie in the terminal subchain $N_{\iota,{\rm term}}\cup P^F_\iota$,
strictly after the entry cut of $B_J$ and the earlier cut on $F$, with at
least one complete round free of $C$ before the cut of $r_F$.  There is
a constant $c_{\rm term}>0$ such that $\Delta r_{\rm term}(C)\neq0$ implies
\begin{equation}
 |C|\geq c_{\rm term}\min\{\beta_0d_J,R_J\}.                          \tag{A15g$'$}
\end{equation}
If moreover $C$ contains no mechanism of $N_{\iota,{\rm term}}$, then
$\Delta r_{\rm term}(C)\neq0$ implies $|C|\geq d$.
The incoming frame $r_J$ is a boundary condition and is not charged.
\end{lemma}
\begin{proof}

Unlike Lemma~\ref{lem:courier-spectators}, nothing is quotiented: the slot
logicals $\overline X_t,\overline Z_t$ are the protected output.  Place the left
cuts at the entry cut of $B_J$ and at the earlier cut on $F$, and the right cut
at the cut of $r_F$; $B_J$ is discarded inside the
enclosed subchain.  By Lemma~\ref{lem:canonical-gluing} the relative problem of
the subchain is the restriction of the global one with the inherited
variables on $B_J$ and $F$.  The relative effect subtracts the fault-free
evolution from the same incoming data, so $r_J$ enters only through
$T_{\rm term}r_J$.  Also, by the hypothesis on $C$ and
Lemma~\ref{lem:contained-cut}, $C$ leaves zero syndrome and zero records at
the right cut.  The macro-rectangle consists of the courier-pair gauging
rectangle of $\overline Z_J\overline Z_t$ with $R$ rounds, the protected logical
readout of $\overline X_J$ and the discard of $B_J$, and idle memory of $F$.
Apply Proposition~\ref{prop:slice-bound} to the gauging rectangle on the
product code $B_J\otimes F$, with effects recorded on the frame of slot $t$.
Its deformed distance is at least $\beta_0\min\{d_J,d\}=\beta_0d_J$ by item~2
of Theorem~\ref{thm:local-gauging}, the other-type distance of the product code
is at least $d_J$, and the rectangle has $R\ge R_J$ rounds.  So a nonzero
effect of its fault vector, including a flip of the recorded outcome of
$\overline Z_J\overline Z_t$ that enters the frame of slot $t$, needs at least
$\min\{\beta_0d_J,R_J\}$ faults.  A flip of the $\overline X_J$ readout, which
also enters the frame of slot $t$, needs a nontrivial $Z$ logical of $B_J$
before the readout, of weight at least $d_J$
(Lemma~\ref{lem:relative-rectangle-distance}).  A logical error of slot $t$ in
the idle memory of $F$ needs at least $d\ge d_J$ faults.  The paddings are at
least $R_J$ on $B_J$ and $R$ on $F$, by (I2).
Theorem~\ref{thm:padded-protected-composition} gives
$|C|\ge\min\{\beta_0d_J,R_J,d_J,1+\lfloor(R_J-\tau)/\tau\rfloor\}$, which is
(A15g$'$).  With $R_J=d_J$ and $\beta_0=1$ this is the bound
$s_{\rm term}\ge\gamma d_J$ used in (A20).

For the second statement, suppose $C$ misses $N_{\iota,{\rm term}}$. Then $C$
has no mechanism on $B_J$, on the grid, or on $F$ during $W(T_\iota)$, so all
of its mechanisms are on $F$ in the two pads. An edge of $\Gamma_{\rm un}$
outside a primitive region stays on one block and changes the round by at
most $\tau$, while $W(T_\iota)$ spans more than $\tau$ rounds and its
mechanisms on $F$ lie in $N_{\iota,{\rm term}}$. Hence the connected set $C$
lies in a single pad, in idle memory of $F$.  Its effect on the frame of slot
$t$ is then a logical error of $F$ produced by a contained idle component, so
$|C|\geq d$ by Lemma~\ref{lem:relative-rectangle-distance}.
\end{proof}

\begin{lemma}[Earliest-stage charging]\label{lem:earliest-stage-charging}
Let $C$ be a connected detector-trivial component whose effect on the resource
delivered at site $\iota$ is nonzero and which meets the site neighborhood
$A_\iota$ (a component that misses $A_\iota$ is treated in
Lemma~\ref{lem:witness-classification}).  If $C$ crosses a cut of the courier
chain or of $F$, then $|C|\ge\gamma'\min\{d_{k},R_{k}\}$, where $B_k$ is the block
of that cut (with $d_k,R_k$ replaced by $d,R$ on $F$), and $C$ is anchored in a
stage region of $\iota$ that it meets.  Otherwise there is a
first stage $\sigma(C)$, in the order raw, $0,\dots,J-1$, term, with
$\Delta r_{\sigma}(C)\neq0$.  If $\sigma(C)={\rm raw}$, charge $C$ to the raw
stage, with $|C|\geq1$.  Otherwise, with $d_{\rm term}:=d_J$ and
$R_{\rm term}:=R_J$,
\begin{equation}
 |C|\geq\gamma\min\{\beta_0d_{\sigma(C)},R_{\sigma(C)}\}                \tag{A15h}
\end{equation}
for constants $\gamma,\gamma'>0$.  Every mechanism of the site's lifetime
belongs to exactly one stage region, so no fault location of a traveling
resource, in a transfer, in courier memory, at a birth or discard, or at the
terminal transfer, escapes this assignment, and no inherited resource Pauli is
charged again at a later stage.
\end{lemma}
\begin{proof}
Suppose first that $C$ crosses a cut of $B_k$ (or of $F$).  If $C$ meets no
primitive region, Lemma~\ref{lem:primitive-paths}(a) puts all of $C$ on one
block in idle memory.  Enclose it by two cuts in idle rounds of that block, one
round after its last mechanism and one before its first.  Its effect on the
resource is then a logical error of $B_k$ (or of slot $t$ of $F$) produced by a
contained idle component.  So $|C|\geq d_k$ (or $\ge d$) by
Lemma~\ref{lem:relative-rectangle-distance}.  If $C$ meets a primitive region,
it contains a path from that region to the cut, which lies at least
$\lfloor R_k/2\rfloor$ rounds (or $\lfloor R/2\rfloor$ on $F$) from every
window of the block by (I2), and $C$ reaches at least the round before the
cut; each edge outside the regions stays on one block and changes the round by
at most $\tau$.  So $|C|\geq(\lfloor R_k/2\rfloor-1)/\tau\geq R_k/(3\tau)$,
using $R_k\geq8$.  This gives the first statement with
$\gamma'=1/(3\tau)$.  For a cut of a courier block $B_k$, $C$ has mechanisms
of $B_k$ on both sides of the cut, hence in both adjacent stage regions.  It is
assigned to the earlier of the two (the stage that delivers the resource into
$B_k$).  Since $d_k$ and $R_k$ are at least that stage's distance and
number of rounds, it pays (A15h) for that stage.  For a cut of $F$, the
mechanisms of $C$ near the cut lie in a pad $P^F_\iota$ or beyond it, which
belong to no stage region.  By hypothesis $C$ meets $A_\iota$, hence by
(A15e$'''$) some stage region $N_{\iota,\sigma'}$, and $C$ is assigned to
$\sigma'$.  Since $d\geq d_{\sigma'}$ and $R\geq R_{\sigma'}$ for every stage,
$|C|\geq\gamma'\min\{d,R\}\geq\gamma\min\{\beta_0d_{\sigma'},R_{\sigma'}\}$ once
$\gamma\leq\gamma'$, so $C$ pays (A15h) for $\sigma'$.

Suppose now that $C$ crosses no cut.  Then $C$ lies within one stage subchain,
and since it meets $A_\iota$ it meets the region of that stage $\sigma$; its
stage changes vanish at every other stage.  The frames entering stage $\sigma$ carry no contribution of
$C$.  So $\Delta r_\sigma(C)$ is the relative quantity of
Lemma~\ref{lem:encoded-courier-distance} (for $\sigma=j$) or of
Lemma~\ref{lem:terminal-courier} (for $\sigma={\rm term}$), whose hypotheses
hold, and (A15g) or (A15g$'$) applies.  For $\sigma={\rm raw}$ the constant raw
charge $|C|\geq1$ applies.  Taking the smallest of the fixed constants and
$\gamma'$ gives $\gamma$.  A resource Pauli created at an earlier stage is part of the
incoming frame of every later stage and, by (A15e$''$), contributes to no later
stage change.  So it is never charged twice.  Exhaustiveness is the partition
property of the stage regions.
\end{proof}

\begin{lemma}[Resource-boundary separation]\label{lem:resource-separation}
For an injection site $\iota$ let $A_\iota$ be the set of mechanisms on its
bare qubit and on its dedicated courier blocks $B^\iota_0,\dots,B^\iota_J$
during their lifetimes, together with the regions of the raw injection, of the
courier transfers, and of the terminal transfer $T_\iota$ of $\iota$ (the last
on $B^\iota_J$, on the factory block $F$ at rounds of $W(T_\iota)$, and on its
grid).  By (A15e$'''$), $A_\iota$ is the disjoint union of the stage regions
of $\iota$; it contains no mechanism of the factory pads.  Under (I1)--(I3), for distinct sites $\iota\neq\iota'$ every path
in $\Gamma_{\rm un}$ from $A_\iota$ to $A_{\iota'}$ has at least $R/\tau$
edges, so
\begin{equation}
 \rho\geq \kappa R,\qquad \kappa=1/\tau.                           \tag{A15i}
\end{equation}
In particular, a connected witness meeting the neighborhoods of two sites has
more than $R/\tau$ mechanisms.
\end{lemma}
\begin{proof}
Let $\gamma$ be such a path, let $w$ be its first vertex in $A_{\iota'}$, and
let $v$ be its last vertex in $A_\iota$ before $w$.  First, every neighbor in
$\Gamma_{\rm un}$ of a mechanism on the bare qubit or on a dedicated block of
$\iota$, or on the grid of one of its primitives, lies in $A_\iota$.  By (I1)
such a neighbor shares a single-block row with it, and then lies on the same
dedicated block, or shares a row of a primitive that involves that block or
grid.  Then by (I3) this primitive is one of the raw injection, courier transfers or
terminal transfer of $\iota$, whose regions lie in $A_\iota$.  The neighbor of
$v$ on $\gamma$ lies outside $A_\iota$, so $v$ is none of these mechanisms;
it is a mechanism of the factory block $F$ in the region of $T_\iota$.  In
the same way $w$ is a mechanism of a full-distance block in the region of
$T_{\iota'}$, and $T_\iota\neq T_{\iota'}$ by (I3).

The subpath from $v$ to $w$ therefore starts in the region of $T_\iota$ and
reaches the region of another primitive.  Its vertices after $v$ lie outside
$A_\iota$ and hence outside the region of $T_\iota$.  So, in
Lemma~\ref{lem:primitive-paths}(c), applied with $P=T_\iota$, the last
vertex in the region of $T_\iota$ is $v$ itself.  The lemma gives a block $B$
containing $v$ and a subpath on $B$ with at least $R_{\rm pad}(B)/\tau$
edges.  The block containing $v$ is $F$, a factory block, so
$R_{\rm pad}(B)=R$.
\end{proof}

The proof uses no property of the layout beyond (I1)--(I3). A path can leave the courier chain of $\iota$ only through $T_\iota$. After that it must stay on $F$ for the whole padding separating $T_\iota$ from every other primitive on $F$, whatever cells it visits afterwards. Reuse of a physical cell by a later courier block creates no path, by the last clause of (I1). The small padding $R_j$ of the courier blocks never enters the bound, because the separating block is always a factory block. The terminal stage set $N_{\iota,{\rm term}}$ consists of the mechanisms of $B^\iota_J$ after its entry cut, the grid of $T_\iota$, and the mechanisms of $F$ in $W(T_\iota)$. It has $O(d^{3/2}R)$ mechanisms, as Theorem~\ref{thm:A16} requires.

We deliberately keep the factory pads out of $A_\iota$. If we enlarged $A_\iota$ by the pads, (I1)--(I3) would no longer give an $\Omega(R)$
separation. Two terminal transfers of different sites on the same factory
block may be separated by exactly the padding $R$. The enlarged
neighborhoods then lie on adjacent rounds of $F$, one edge apart, for every
$R$. The schedule verifier exhibits this case (control N12 of the paragraph
``An executable schedule certificate''). Instead, the following lemma shows that every fault component that acts on
a resource without meeting its neighborhood is large. We charge the pads to the protected memory of $F$.

\begin{lemma}[Witness classification]\label{lem:witness-classification}
Let $C$ be a connected detector-trivial component whose effect on some
committed value is nonzero: the resource delivered at a site, a protected
gauging outcome or logical readout, or a logical qubit of a data or factory
block.
\begin{enumerate}
\item[(a)] If $C$ misses $A_\iota$ and its effect on the resource delivered at
$\iota$ is nonzero, then $|C|\geq\min\{\alpha,\gamma_P\}\min\{\beta_0d,R\}$ with
$\gamma_P=1/(3\tau)$ and $\alpha$ the constant of item~1 of
Theorem~\ref{thm:A16}.  In particular this holds for every component confined
to the factory pads $P^F_\iota$.
\item[(b)] Exactly one of the following holds.
(P) $C$ meets no site neighborhood; then
$|C|\geq\min\{\alpha,\gamma_P\}\min\{\beta_0d,R\}$.
(R) $C$ meets $A_\iota$ for exactly one site $\iota$; then either its effect
is on the resource of $\iota$ only, and it is anchored in a stage region
$N_{\iota,\sigma}$ that it meets with $|C|\geq s_\sigma$, or
$|C|\geq\min\{\alpha,\alpha',\gamma_P\}\min\{\beta_0d,R\}$.
(M) $C$ meets the neighborhoods of two distinct sites; then $|C|>R/\tau$.
\end{enumerate}
\end{lemma}
\begin{proof}
(a) Since $C$ misses $A_\iota$, it has no mechanism on the bare qubit, on the
courier blocks or on the primitive grids of $\iota$, or on $F$ during
$W(T_\iota)$.  The raw and encoded stage changes of $\iota$ are evaluated on
restrictions of $C$ to subchains made of such mechanisms only, so they vanish.
The telescoping identity after (A15e$''$) is relative to the incoming data of
the chain. This data consists of fresh product states on the bare qubit and the courier
blocks, born inside the chain, and the state of $F$ at its earlier cut.  Hence
a nonzero delivered effect forces either $\Delta r_{\rm term}(C)\neq0$ or a
nonzero effect of $C$ on the logical state of $F$ at its earlier cut.  In the
second case $C$ has a nonzero effect on a logical qubit of the factory block
at an idle cut, away from every resource boundary (slot $t$ holds no resource
there).  Then item~1 of Theorem~\ref{thm:A16} gives
$|C|\geq\alpha\min\{\beta_0d,R\}$.  In the first case the restriction of $C$
to the terminal subchain is nonempty and lies in $P^F_\iota$.  If $C$ crosses
no cut of $F$, then $C$ lies in one pad, since mechanisms of the pads have
neighbors only on $F$ (I1) and $C$ contains no mechanism of $F$ in
$W(T_\iota)$. So $|C|\geq d$ by the second statement of
Lemma~\ref{lem:terminal-courier}.  If $C$ crosses a cut of
$F$ and meets no primitive region, it is a contained idle component of $F$
whose effect on slot $t$ is a logical error. Then again $|C|\geq d$.  If it
meets a primitive region, that primitive is not $T_\iota$, and its window lies
at least $R$ rounds from $W(T_\iota)$ by (I2), hence at least
$\lfloor R/2\rfloor$ rounds from the cut. Then the path argument of
Lemma~\ref{lem:earliest-stage-charging} gives $|C|\geq(\lfloor
R/2\rfloor-1)/\tau\geq R/(3\tau)$.  As $\beta_0\le1$ and $3\tau\geq1$,
$\min\{d,R/(3\tau),\alpha\min\{\beta_0d,R\}\}\geq
\min\{\alpha,\gamma_P\}\min\{\beta_0d,R\}$.

(b) The three cases are distinguished by the number of site neighborhoods that
$C$ meets, so exactly one holds.  In case (M),
Lemma~\ref{lem:resource-separation} gives $|C|>R/\tau$.  In case (P), an
effect on the resource of any site is covered by (a), and any other effect is
on a protected value or on a logical qubit of a data or factory block away from
every resource boundary, covered by item~1 of Theorem~\ref{thm:A16}.  In
case (R), an effect on the resource of a site $\iota'\neq\iota$ is covered by
(a) for $\iota'$.  An effect outside the resources is bounded by item~1 of
Theorem~\ref{thm:A16} and by Lemma~\ref{lem:courier-spectators}, with the
constant $\alpha'$.  An effect on the resource of $\iota$ alone is anchored
by Lemma~\ref{lem:earliest-stage-charging}, whose hypothesis that $C$ meets
$A_\iota$ holds.
\end{proof}

Every fault mechanism of the schedule, on the factory pads included, is thus
accounted for by exactly one of three disjoint classes of witness.  The first
class consists of resource
witnesses of a single site, anchored in its stage regions and counted in
(A13).  The second consists of witnesses of two sites, of size more than $R/\tau\geq f+1>f_\star$ (by (A19),
$R\geq b=\tau(f+1)$).  The third consists of
protected witnesses, of size at least a fixed fraction of
$\min\{\beta_0d,R\}$.  The last two classes are excluded together on the event
$G$ of Theorem~\ref{thm:A11}, after the constant $\alpha$ in (A19) is replaced
by $\alpha_\star:=\min\{\alpha,\alpha',\gamma_P\}$.  No mechanism is counted
both as a resource imperfection and as a protected fault, because the classes
are defined by the witness and not by the location of its mechanisms.
Sec.~\ref{sec:integrated-chain} tests these statements on a gate-level circuit
in which two resources share one factory block.

\paragraph{How the composition lemmas fit together.}
The next theorem is a direct assembly of six protections established above. Lemma~\ref{lem:relative-rectangle-distance} supplies the local relative distance of each active rectangle. Theorem~\ref{thm:padded-protected-composition} prevents a short detector-trivial component from canceling protected effects across gadget boundaries. Lemma~\ref{lem:raw-quotient-distance} isolates the unique distance-one raw-resource exception by quotienting out the traveling-resource subgroup. Lemmas~\ref{lem:encoded-courier-distance}, \ref{lem:terminal-courier} and~\ref{lem:earliest-stage-charging} ensure that inherited resource errors are transported as boundary data. They also ensure that the first stage that creates a new resource error pays that stage's distance. This holds whether the error arises in a transfer, in courier memory, or at the terminal transfer into the factory slot. Lemma~\ref{lem:courier-spectators} shows that the small courier blocks never lower the distance of any logical qubit of a full-distance block. Lemma~\ref{lem:resource-separation} keeps distinct resource boundaries at fault-graph distance at least $\kappa R$, proportional to the padding scale. Together with the bounded circuit-to-phenomenological spread of the extraction schedule, these statements make the global circuit-distance bound below a composition theorem rather than a new case analysis.

\begin{theorem}[Complete scheduled-circuit distance and courier locality]
\label{thm:A16}
For the canonical extraction schedule and courier above there are constants
$\alpha,C_0,\gamma,\kappa>0$, independent of block size and circuit length,
such that the complete adaptive scheduled circuit has the following
properties.
\begin{enumerate}
\item Any detector-trivial circuit fault set that flips a protected gauging
outcome or logical readout, or induces a nontrivial residual logical Pauli on
a data or factory subsystem away from a resource boundary, has size at least
\begin{equation}
 \alpha\min\{\beta_0d,R\}.                                        \tag{A16}
\end{equation}
\item Below this bound, every detector-trivial effect at a raw-injection or
courier boundary acts only on the designated traveling resource logical or
on never-read logical qubits of dedicated courier blocks.  Every other
logical qubit, including every logical qubit of a data or factory block
other than the designated slot, has trivial effect.
\item If a resource error is first created by faults at encoded courier stage
$j\geq0$, including the courier memory assigned to that stage, or at the
terminal stage ($j={\rm term}$, with $d_{\rm term}=d_J$, $R_{\rm term}=R_J$),
then any connected detector-trivial witness that creates it has size at least
\begin{equation}
 s_j\geq\max\{1,\gamma\min(\beta_0d_j,R_j)\}.                     \tag{A17}
\end{equation}
The physical raw-injection stage has a separate constant bound
$s_{\rm raw}\geq1$.
\item For the committed minimum-weight decoder, on the complement of the
large-cluster event every wrong commitment is a resource commitment at some
site $\iota$, and it has a connected half-dense witness $S_\iota$ that meets
$A_\iota$ and no other site neighborhood and is anchored in a stage set
$N_{\iota,j}$ that it meets, with
\begin{equation}
 |N_{\iota,j}|\leq C_0d_j^{3/2}R_j,
 \qquad |S_\iota|\geq s_j.                                       \tag{A17a}
\end{equation}
Witnesses confined to the factory pads, or meeting no site neighborhood, are
protected witnesses and lie in the large-cluster event.
At the terminal stage the first bound of (A17a) is replaced by
$|N_{\iota,{\rm term}}|\leq C_0d^{3/2}R$ (the region contains the mechanisms of
$F$ in $W(T_\iota)$), which is $O(f^{5/2})$ for the choice $d,R=\Theta(f)$ made in the proof of Theorem~\ref{thm:A24}.
\item The neighborhoods of distinct resource sites are at union-fault-graph
distance at least $\kappa R$.  Hence, after excluding a connected
quarter-dense set meeting two such boundaries, witnesses assigned to distinct
resource sites do not touch.
\end{enumerate}
Here $\alpha$ may be decreased to $\alpha_\star=\min\{\alpha,\alpha',\gamma_P\}$ of
Lemma~\ref{lem:witness-classification} without changing any other statement.
Consequently the complete universal schedule, including gadget boundaries,
raw resource injection, and encoded courier stages, has protected circuit
fault distance $\Omega(\min\{\beta_0d,R\})$ together with the weighted
resource-locality bounds used below.
\end{theorem}

\begin{proof}
First replace every circuit fault by at most $c_1$ phenomenological mechanisms
having the same complete detector and logical-effect vector.  This follows
from the bounded depth and bounded fan-in/fan-out of the canonical extraction
circuit, and division by $c_1$ only changes constants.

For data and factory operations, Lemma~\ref{lem:relative-rectangle-distance} and
Theorem~\ref{thm:padded-protected-composition} give a phenomenological distance
$\Omega(\min\{\beta_0d,R\})$ across the complete schedule, including
cancellation opportunities at shared gadget boundaries.  The proof uses the actual inherited boundary Pauli class supplied by Lemma~\ref{lem:rectangle-restriction}, so nonzero inherited syndrome, record, and frame data are carried through the composition explicitly.

At a raw injection boundary, Lemma~\ref{lem:raw-quotient-distance} excludes every
sub-distance logical effect outside the traveling-resource subgroup.  At the
terminal courier transfer, Lemma~\ref{lem:courier-spectators} excludes every
effect outside $\mathcal R_{\rm term}$ below $\alpha'\min\{\beta_0d,R\}$,
and earlier courier stages expose only never-read logical qubits of dedicated
blocks.  At
encoded courier stages, including their courier memory,
Lemma~\ref{lem:encoded-courier-distance} controls every new resource-frame
change.  At the terminal transfer, Lemma~\ref{lem:terminal-courier} controls a
new change of the frame of slot $t$, which Lemma~\ref{lem:courier-spectators}
quotients out; and Lemma~\ref{lem:earliest-stage-charging} assigns each
connected witness to exactly one stage, the first at which a change is
created or, for a witness that crosses a stage cut, the earlier adjacent
stage.  This
proves the first three clauses after the circuit-level constant is absorbed
into $\alpha$ and $\gamma$.

A stage-$j$ courier region contains a constant number of layer-code blocks
of volume $\Theta(d_j^{3/2})$, each for $O(R_j)$ rounds by (I4), and
bounded-degree ancilla circuitry. So its number of mechanism vertices is at
most $C_0d_j^{3/2}R_j$.  Lemma~\ref{lem:A9} supplies the half-dense connected
minimum-weight-decoder witness, a connected detector-trivial component of the
residual of one commitment, and Lemma~\ref{lem:witness-classification} places
it in exactly one of three classes.  Protected and two-site witnesses have size
at least $\min\{\alpha_\star\min\{\beta_0d,R\},R/\tau\}\geq f_\star$, with
$\alpha_\star=\min\{\alpha,\alpha',\gamma_P\}$ and (A19) read with $\alpha_\star$,
so they are excluded with the large-cluster event.  Every remaining witness is a
single-site resource witness anchored in a stage set it meets.  The same
argument at terminal distance gives $C_0d^{3/2}R=O(f^{5/2})$.  Finally, Lemma~\ref{lem:resource-separation}
derives the linking length $\rho\geq\kappa R$, with $\kappa=1/\tau$, from the
schedule invariants (I1)--(I3) alone, for every path through any number of
intermediate cells.  The local
catalog is finite and branch-uniform, so all constants are uniform over the
realized causal branch.  This proves the theorem.
\end{proof}

\begin{corollary}[Circuit-distance parameters]\label{thm:A17}
For the schedule of Theorem~\ref{thm:A16}, the padded composed circuit has
injection locality at scale
\begin{equation}
 f_{\mathrm{circ}}=\left\lceil\alpha\min(\beta_0d,R)\right\rceil    \tag{A18}
\end{equation}
and linking length $\rho=\Omega(R)$.  A courier witness first created at
encoded stage $j$ has size at least
$s_j=\lceil\gamma\min(\beta_0d_j,R_j)\rceil$, while the physical raw stage has
$s_{\rm raw}\geq1$.
\end{corollary}

If the phenomenological-to-circuit hook replacement uses at most $c_1$
mechanisms per circuit fault, the constant $\alpha$ above already contains the
factor $1/c_1$.  Equivalently, we obtain a target circuit distance $f$ by
choosing
\begin{equation}
 \begin{aligned}
 &\beta_0d\geq f/\alpha,\qquad R=R_{\mathrm{pad}}\geq\max\{f/\alpha,\ b\},\\
 &b:=\tau(f+1),
 \end{aligned}                                                        \tag{A19}
\end{equation}
with $\alpha$ read as $\alpha_\star=\min\{\alpha,\alpha',\gamma_P\}$ of
Lemma~\ref{lem:witness-classification}.  Here $b$ is the decoder buffer of
Theorem~\ref{thm:A11}.  The bound $R\geq8$, used in
Lemma~\ref{lem:earliest-stage-charging}, holds for $f\geq7$.  The condition
$R>\tau$ is the hypothesis
$R_{\rm pad}(B)>\tau$ of Lemma~\ref{lem:primitive-paths} for data and factory
blocks.  It follows from $R\geq b$.  This costs nothing asymptotically, since
$\tau=O(1)$.

\paragraph{Commitments precede the operations they select.}
The decoder commits a value due at $t_j$ only when the detectors through
$t_j+b$ are available.  So an operation whose template depends on that value
must not start before $t_j+b$.  Every adaptive operation of the compiled
circuit is the conditional $S$ slot of a $T$ teleportation.  The corrections
of $S$, $S_X$ and CNOT are Pauli.  The value that selects the slot is the
$Z_dZ_a$ outcome of that teleportation together with earlier frame bits.
The slot acts on the block of the retained wire.  That wire took part in
the teleportation window.  By (I2) the slot starts at least $R\geq b$ rounds
after that window ends.  So the committed value is available when it is
needed.  All other corrections are Pauli-frame updates and need no physical
operation.  If the simulated logical circuit itself contains classically
controlled gates, each such gate is delayed by $b$ rounds after the
commitment of its control.  This adds $O(f)$ rounds per adaptive logical
layer.  It does not change (A27).

\paragraph{Distance throughout the computation.}
Table~\ref{tab:distance-ledger} collects the logical qubits protected by every slot of the canonical catalog. It also lists the fault-distance bound that applies to them. Every logical qubit that is read later, other than a resource in transit, is protected at every step by circuit fault distance at least $\alpha\min\{\beta_0d,R\}\geq f$. With the edge multiplicity $m_0$ of Theorem~\ref{thm:local-gauging}, $\beta_0=1$, so gauging costs no fraction of the static distance.  With the copy-by-copy order of Lemma~\ref{lem:copy-order}, its $X$-type faults cost only the fixed fraction $1/6$ of $d_X$ at circuit level, independently of $\beta_1$. The only objects of smaller distance are the raw port and the dedicated courier blocks. Their errors can affect only the traveling resource. Lemma~\ref{lem:earliest-stage-charging} charges them to the stage that creates them. Distillation suppresses them. Thin measurement layers would lower the distance of joint measurements. Corollary~\ref{cor:thin-interface} excludes them.

\begin{table*}[t]
\caption{Distance ledger for the canonical schedule.  The table lists
phenomenological bounds.  The circuit-level bounds follow by dividing by the spread $c_1$ of Proposition~\ref{prop:nn-extraction}.  For the $X$-type faults of the gauging rows, Lemma~\ref{lem:copy-order} gives the circuit-level bound $d_X/6$ directly, without this division.  Here $d$ is the
common distance of data and factory blocks, $d_j$ the distance of courier
block $B_j$, and $R$ the number of repeated and padding rounds.  With the
edge multiplicity $m_0$, $\beta_0=1$.}
\label{tab:distance-ledger}
\begin{ruledtabular}
\begin{tabular}{p{0.2\textwidth}p{0.16\textwidth}p{0.24\textwidth}p{0.17\textwidth}p{0.15\textwidth}}
Slot & Blocks & Protected logical qubits & Bound & Source\\
\colrule
Idle extraction & data, factory & all & $d$ & Lemma~\ref{lem:relative-rectangle-distance}\\
One- or two-block gauging (gates, factories, consumption) & data, factory & all, and the measured outcome & $\min\{\beta_0d,R\}$ & Thm.~\ref{thm:local-gauging}, Lemma~\ref{lem:relative-rectangle-distance}\\
Encoded birth and readout & data, factory & all & $\min\{d,R\}$ & Lemma~\ref{lem:relative-rectangle-distance}\\
Raw injection & bare qubit, dedicated $B_0$ & traveling resource only & $s_{\rm raw}\geq1$ (charged) & Lemma~\ref{lem:raw-quotient-distance}\\
Courier stage $j<J$, with courier memory & dedicated $B_j,B_{j+1}$ & traveling resource only & $\gamma\min\{\beta_0d_j,R_j\}$ (charged) & Lemmas~\ref{lem:encoded-courier-distance}, \ref{lem:earliest-stage-charging}\\
Terminal transfer & $B_J$ and factory block $F$ & resource in slot $t$: $\gamma\min\{\beta_0d_J,R_J\}$ (charged); every other logical of $F$: $\alpha'\min\{\beta_0d,R\}$ & as listed & Lemmas~\ref{lem:terminal-courier}, \ref{lem:courier-spectators}\\
Successive primitives on one block & any & all & $1+\lfloor(R-\tau)/\tau\rfloor$ & Thm.~\ref{thm:padded-protected-composition}\\
\end{tabular}
\end{ruledtabular}
\end{table*}

\paragraph{Courier estimate.}
Let $M_j\leq C_0d_j^{3/2}R_j$ and $R_j=d_j$. Use the fixed-factor encoded
sequence $\lambda_-d_j\le d_{j+1}\le\lambda_+d_j$ with
$1<\lambda_-\le\lambda_+<\infty$.  Let $\gamma>0$ satisfy
$s_j\geq\gamma d_j$ for $j\geq0$.  Choose the fixed encoded starting
distance $d_0$ large enough that $\gamma d_0\geq1$, $d_0>\tau$ and $d_0\geq8$.  Since
$R_j=d_j\geq d_0$, every courier block then has $R_{\rm pad}(B_j)>\tau$, as
Lemma~\ref{lem:primitive-paths} requires.  The raw stage is kept
separate.  Its anchor has constant volume $M_{\rm raw}=O(d_0^{5/2})=O(1)$ and
$s_{\rm raw}\geq1$.  For the terminal stage,
$M_{\rm term}=O(f^{5/2})$ and $s_{\rm term}\geq\gamma d_J$.
With $a=2ez$ and absolute constants $C_{\rm raw},C_2>0$,
\begin{align}
 q_{\rm inj}\leq{}&C_{\rm raw}\,a^2p +C_2\sum_{j=0}^Jd_j^{5/2}(a^2p)^{\lceil\gamma d_j/2\rceil}\nonumber\\ &+C_2f^{5/2}(a\sqrt p)^{\gamma d_J}. \tag{A20}
\end{align}
Here a stage whose witnesses have size at least $s_a$ contributes $O((a^2p)^{\lceil s_a/2\rceil})$ by (A14), because the terms of sizes $2k-1$ and $2k$ together are at most $2(a^2p)^k$ and $a^2p\le1/2$; for the terminal stage we use $(a^2p)^{\lceil x/2\rceil}\le(a\sqrt p)^x$.  Set $p_0:=\min\{p_\star/2,\,1/(2a^2)\}$ and define
\begin{equation}
 \eta=\inf_{0<p\leq p_0}
 \frac{\log(1/(a\sqrt p))}{\log(1/p)}>0.                            \tag{A21}
\end{equation}
If
\begin{equation}
 d_J\geq d_{\rm base}
       +C_{\rm chain}\frac{\log f}{\log(1/p)},\qquad
 C_{\rm chain}>\frac{5}{2\gamma\eta},                              \tag{A22}
\end{equation}
then the terminal term is at most $C_2p$ once $\gamma\eta d_{\rm base}\geq1$.
For $p\leq p_0$, (A21) gives
$(a\sqrt p)^{\gamma d_J}\leq p^{\gamma\eta d_J}\leq p^{\gamma\eta d_{\rm base}}
f^{-\gamma\eta C_{\rm chain}}$, and $\gamma\eta C_{\rm chain}>5/2$.  The raw term is $O(p)$.  Because $\gamma d_0\geq1$, every encoded-stage exponent is at least one.  With $a^2p\le1/2$ and geometrically growing $d_j$, the encoded-stage sum is therefore at most $a^2p\sum_jd_j^{5/2}2^{1-\lceil\gamma d_j/2\rceil}=O(p)$, uniformly in $J$.  Hence $q_{\rm inj}\leq C_{\rm inj}p$ uniformly in $f$ for $p\leq p_0$.  This matches the injection bound of the cluster decoder in Theorem~\ref{thm:poly-decoding}.

The distillation constant in (A8) is $C_{\rm dist}$ of (A6). The injected family has parameter $q_0\le2q_{\rm inj}\le C_{\rm inj}p$, after enlarging $C_{\rm inj}$ by the factor two from the conditioning on $G$. One explicit safe threshold choice is
\begin{equation}
 p_{\mathrm{th}}:=\min\left\{p_0,\,
       \left(4C_{\rm dist}C_{\rm inj}\right)^{-1}\right\}.
                                                                    \tag{A23}
\end{equation}

\paragraph{Main architecture theorem and resource scaling.}
For this section, a \emph{balanced good CSS family} means a CSS LDPC family
indexed by its input-qubit length $N$ with the following properties.  It has $k=\Theta(N)$ and
$d_X,d_Z=\Theta(N)$.  It has uniformly bounded stabilizer weights and
qubit/check degrees.  It also has chosen bounded-weight $X$- and
$Z$-generator lists containing $n_X,n_Z=\Theta(N)$ rows.
Independence of every listed row is not required.  The layer-code
construction itself depends on the chosen check presentation
\cite{WilliamsonBaspinLayerCodes}.  The balance condition is exactly what
the layer-code parameter map
$[[\Theta(Nn_Xn_Z),k,\Omega(d\min\{n_X,n_Z\})]]$ needs (for bounded input
check weight).  This gives $n=\Theta(N^3)$, $K=\Theta(N)$, and
$d=\Theta(N^2)$ here.
A family has \emph{boundedly dense sizes} when there is $c_{\rm len}$ such
that every sufficiently large target $x$ has an available member with
$N\in[x,c_{\rm len}x]$.

\begin{lemma}[A bounded-density Quantum Tanner input family]
\label{lem:tanner-dense}
A fixed-degree Quantum Tanner code family of Leverrier and Z\'emor
\cite{LeverrierZemorTanner}, of the type used as a good CSS LDPC input for the
optimal layer-code construction of Ref.~\cite{WilliamsonBaspinLayerCodes},
can be chosen to satisfy all of the preceding hypotheses.  More explicitly,
for each fixed sufficiently large degree $\Delta=q+1$ with $q$ an odd prime
power, Dinur \emph{et al.}\ \cite{DinurLTC} supply (and Leverrier--Z\'emor
recall) an infinite family of left--right Cayley complexes over
$G_i=\mathrm{PSL}_2(q^i)$.  By Leverrier--Z\'emor Theorem~1, if finite
component codes $C_A,C_B$ satisfy the stated distance/robustness hypotheses,
then the Tanner construction on that infinite complex family yields an
asymptotically good CSS LDPC sequence.  By their Theorem~2, for all large
enough $\Delta$ a randomly chosen pair $(C_A,C_B)$ succeeds with positive
probability.  The underlying left--right Cayley complexes are themselves
explicit (LPS/Ramanujan-type Cayley graphs over $\mathrm{PSL}_2(q^i)$ as in
Dinur \emph{et al.}\ \cite{DinurLTC}).  The random-method guarantee is the unconditional input used here; no deterministic derandomization is assumed.  With one successful fixed pair in
hand, if $N_i$ denotes the input-code length then the available lengths are
boundedly dense; one may take
\begin{equation}
 c_{\rm len}=q(q^2+1).
 \tag{A24}
\end{equation}
\end{lemma}
\begin{proof}
The Quantum Tanner construction places qubits on the squares of a fixed-degree
left--right Cayley complex.  For each fixed large enough $\Delta=q+1$, the
underlying infinite family of left--right Cayley complexes over
$G_i=\mathrm{PSL}_2(q^i)$ is that of Dinur \emph{et al.}\ \cite{DinurLTC}, as
recalled by Leverrier and Z\'emor \cite{LeverrierZemorTanner}.  Leverrier--Z\'emor
Theorem~1 states that if the finite component codes $C_A,C_B$ meet the
distance/robustness hypotheses, then the Tanner codes on that complex family
are asymptotically good.  Their Theorem~2 supplies, for all large enough
$\Delta$, a positive-probability existence proof (random method) that some
fixed pair $(C_A,C_B)$ works.  We select one such pair existentially and reuse
it for every $i$, without claiming a deterministic construction of the pair.
Once $q$ and that fixed finite component pair are chosen, both generator-set
sizes are constant.  So the number of squares, and hence the input-code length,
has the form $N_i=c_{\rm sq}|G_i|$ for a constant $c_{\rm sq}>0$ independent of
$i$.  The selected pair yields $k,d_X,d_Z=\Theta(N_i)$, while local degrees and
component codes are fixed; hence stabilizer weights and qubit/check degrees are
constant.  In the standard local presentation a constant positive number of
$X$- or $Z$-type constraint rows is attached per vertex of the corresponding
bipartition.  Since the number of vertices is $\Theta(|G_i|)=\Theta(N_i)$, the
chosen generator lists satisfy $n_X,n_Z=\Theta(N_i)$.

Because $Q=q^i$ is odd,
$|\mathrm{PSL}_2(Q)|=Q(Q^2-1)/2$.  The factor $1/2$ and the constant
$c_{\rm sq}$ cancel in successive length ratios, and an elementary calculation
on this paper's part gives
\begin{equation}
 \frac{N_{i+1}}{N_i}
 =q\,\frac{q^{2i+2}-1}{q^{2i}-1}
 =q\left(q^2+\frac{q^2-1}{q^{2i}-1}\right)
 \le q(q^2+1).                                                       \tag{A24a}
\end{equation}
Thus the next available length above any sufficiently large target is at most
a factor $q(q^2+1)$ larger.  With the existentially selected fixed component
pair applied uniformly along the infinite sequence, this proves the
bounded-density input-family existence needed for the resource theorem.
\end{proof}

\paragraph{Coarse fragmentation parameter.}
Let $A\subset\mathbb Z^3$ be the finite set of allocated logical sites, with $W=|A|$. Fix an integer $b\ge1$. Partition the logical lattice into axis-aligned $b\times b\times b$ coarse boxes. Let $Q_b(A)$ be the number of coarse boxes that meet $A$. Let $B_b(A)$ be the number of those boxes that are not completely filled by sites of $A$. So $B_b(A)$ measures boundary and fragmentation at scale $b$, rather than microscopic surface area.

\begin{lemma}[Architecture packing with an explicit fragmentation penalty]
\label{lem:architecture-packing}
Let a layer-code cell encode $K$ logical qubits.  Choose an integer
$b=\Theta(K^{1/3})$ with $b^3\le K$.  Any finite nearest-neighbor logical
region $A\subset\mathbb Z^3$ can be assigned to
\begin{equation}
 O\!\left(\frac{W}{K}+B_b(A)+1\right)                                \tag{A24b}
\end{equation}
data cells.  With all cells oriented using the same $X$- and $Z$-slab axes,
every nearest-neighbor logical interaction is either intra-cell or between
coarse-neighbor cells.  Boundary interactions admit an $O(1)$ color
schedule, and a constant-factor enlargement of the coarse cell lattice
provides neighboring factory/courier positions while preserving the count in
(A24b).
\end{lemma}
\begin{proof}
Assign one layer-code cell to every occupied coarse box.  A full occupied box
contains exactly $b^3=\Theta(K)$ allocated sites and fits in one cell because
$b^3\le K$.  If $F_b(A):=Q_b(A)-B_b(A)$ is the number of full boxes, then
$F_b(A)b^3\le W$, and hence
\begin{align*}
 Q_b(A)&=F_b(A)+B_b(A)\\
 &\le \frac{W}{b^3}+B_b(A)\\
 &=O\!\left(\frac{W}{K}+B_b(A)\right).
\end{align*}
The additive one in (A24b) covers the one-cell convention at very small $W$.

Two nearest-neighbor logical sites lie either in the same coarse box or in
boxes sharing a coarse face.  Contracting occupied boxes therefore gives a
subgraph of the bounded-degree cubic coarse lattice.  Its inter-cell edges
have an $O(1)$ edge coloring, so crossing gates can be serialized by only a
constant factor.  Every interacting pair remains at fixed bounded cell
separation, as required by Theorem~\ref{thm:local-gauging}.  A
common physical orientation aligns the slab axes.  Finally, replace each
coarse lattice site by a fixed constant-size supercell containing one data
position and a constant number of factory/courier reserve positions.  This
constant refinement preserves bounded separation and multiplies the cell
count by only a constant.
\end{proof}

\begin{figure*}[t]
\centering
\includegraphics[width=0.92\textwidth]{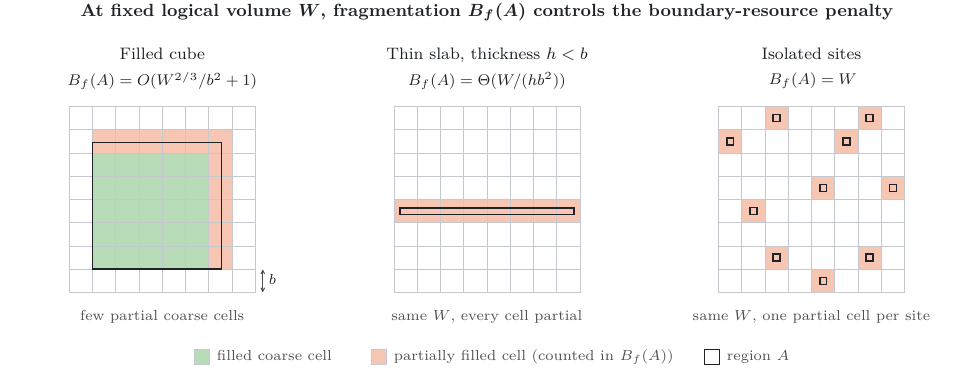}
\caption{Qualitative role of the coarse fragmentation term $B_f(A)$ at fixed logical volume $W$. Coarse boxes have side $b=\Theta(f^{1/6})$. A filled bounded-aspect cube has $B_f(A)=O(W^{2/3}/b^2+1)$. The partial-cell term $f^{3/2}B_f$ is then subleading once $W\gtrsim\sqrt f$. A thin slab of thickness $h<b$ has $B_f(A)=\Theta(W/(hb^2))$. Its partial-cell cost is $\Theta(Wf^{7/6}/h)$, which exceeds the extensive $Wf$ term. Isolated sites at mutual spacing at least $b$ give $B_f(A)=W$. The cost is then $\Theta(Wf^{3/2})$. These terms enter the space bound $O\!\bigl(Wf+(B_f(A)+1)f^{3/2}\bigr)$ of Theorem~\ref{thm:A24}/Eq.~(A26).}
\label{fig:fragmentation}
\end{figure*}

\begin{corollary}[Bounded-aspect specialization]
\label{cor:bounded-aspect-packing}
If $A$ is a connected bounded-aspect three-dimensional grid box, then at the
packing scale above
\begin{equation*}
 B_b(A)=O\!\left((W/K)^{2/3}+1\right),
\end{equation*}
and the number of data/factory cells is $O(W/K+1)$.
\end{corollary}
\begin{proof}
Only coarse boxes intersecting the $O(1)$ outer faces can be partial.  For a
bounded-aspect box the number of such boxes is at most a constant times its
coarse surface area, $O((W/b^3)^{2/3}+1)$.  Since $b^3=\Theta(K)$ this is the
stated bound.  When $W\ge K$, $(W/K)^{2/3}\le W/K$; when $W<K$ the additive
one dominates.
\end{proof}

\paragraph{Constant and ceiling ledger.}
The constants $\beta_0$ (static gauging), $c_1$ (circuit-to-phenomenological
spread), $\alpha$ (composed circuit distance), $\gamma$ (earliest-stage courier
charge), $C_0$ (stage volume), $\kappa$ (resource-boundary linking),
$C_{\rm dist}$ (distillation pairs), $p_\star$ (cluster counting), and the
chosen $p_{\rm th}$ depend only on the fixed input family constants, the
finite local cell/template catalog, and the fixed scheduling conventions.
They are independent of $W,T,N,f$ and of the realized adaptive
branch.  Ceilings change the displayed distance and padding inequalities only
by additive $O(1)$ terms, which are absorbed by $f_{\min}$.  The physical raw
stage remains separate with $s_{\rm raw}\ge1$ and is never assigned encoded
distance.

\paragraph{Informal corollary (connected bounded-aspect regions).}
\label{par:informal-resource}
Consider a connected bounded-aspect logical region $A$.
Corollary~\ref{cor:bounded-aspect-packing} reduces the cell count to $O(W/K+1)$.
We work below threshold at target failure $\varepsilon$.
We fix $p<p_{\mathrm{th}}$ and set $f=\Theta(\log(WT/\varepsilon))$.
Universal nearest-neighbor computation then uses roughly
\begin{equation*}
 O\bigl(Wf+f^{3/2}\bigr)
\end{equation*}
physical qubits, together with the polylogarithmic depth factor $\Psi$ of
(A27).
We state the fully general fragmentation-aware resource theorem next.

\paragraph{Dependency map.}
Figure~\ref{fig:ft-dependency} separates the theorem chain from cited inputs and finite supporting checks.

\begin{theorem}[Universal fault-tolerant resource theorem]\label{thm:A24}
Use the fixed-degree Quantum Tanner family of Lemma~\ref{lem:tanner-dense}, or more generally any balanced good CSS family with boundedly dense sizes, and apply the explicit layer-code realization of Sec.~\ref{sec:explicit-realization} to it, using the slab representatives of
Theorem~\ref{thm:slab-resolved} and the distance bound of Theorem~\ref{thm:explicit-distance}.  Use the explicit resource-coordinate
convention of Lemma~\ref{lem:A5} and Tables~\ref{tab:steane-map} and~\ref{tab:rm-map}, together
with the canonical extraction schedule and encoded courier of
Theorem~\ref{thm:A16}.  Under the local-stochastic Pauli noise model (A1)
(and, by Theorem~\ref{thm:A24q}, under the quantum model (A1q) of
Sec.~\ref{sec:general-noise}),
and with classical processing (decoding, frame tracking and branch selection)
treated as instantaneous, as in the standard threshold theorems,
there are constants $p_{\mathrm{th}},c,f_{\min}>0$ such that, for
$0<p<p_{\mathrm{th}}$, a nearest-neighbor three-dimensional logical circuit
whose finite allocated region is $A\subset\mathbb Z^3$, with $W=|A|$, depth
$T$, and target error $0<\varepsilon<1/2$ can be simulated, in the sense that
the joint distribution of its classical outputs is reproduced within total
variation distance $\varepsilon$, with
\begin{equation}
 f=\max\left\{f_{\min},
 \left\lceil\frac{c\log(WT/\varepsilon)}{\log(p_{\mathrm{th}}/p)}\right\rceil
 \right\}.                                                         \tag{A25}
\end{equation}
Let $K=\Theta(\sqrt f)$ be the number of logicals in the selected
layer-code cell, choose $b=b(f)=\Theta(K^{1/3})=\Theta(f^{1/6})$ as in
Lemma~\ref{lem:architecture-packing}, and abbreviate
$B_f(A):=B_{b(f)}(A)$.  The simulation uses
\begin{equation}
 O\!\left(Wf+(B_f(A)+1)f^{3/2}\right)                             \tag{A26}
\end{equation}
physical qubits and depth
\begin{equation}
 O(Tf^{3/2}\Psi),\qquad
 \Psi=O(15^\ell)=O\bigl(f^{\log_215}\bigr),              \tag{A27}
\end{equation}
where the number $\ell$ of distillation levels obeys
$2^\ell=O(\min\{f,\log(WT/\varepsilon)\})$.  Thus the depth is
$O(Tf^{3/2+\log_215})\subseteq O(Tf^{5.41})$ for the minimal-space factory
schedule.
Every persistent data logical is stored in a layer-code block.  Reserved gate
ancillas and live factory resources are included in the physical-space count.
\end{theorem}
\begin{proof}
Fix the edge multiplicity $m_0$ of Theorem~\ref{thm:local-gauging}, so that
$\beta_0=1$; any other fixed multiplicity changes only constants.  Throughout,
$\alpha$ denotes $\alpha_\star=\min\{\alpha,\alpha',\gamma_P\}$ of
Lemma~\ref{lem:witness-classification}.  Choose the
input size so that $\beta_0d\ge f/\alpha$.  By
Theorem~\ref{thm:A16} the resource boundaries have linking
$\rho\geq\kappa R$ with $\kappa=1/\tau$.  Define
\begin{equation*}
 \begin{aligned}
 &C_R:=\max\{1/\alpha,\,2\tau\},\qquad
 R=R_{\mathrm{pad}}=\lceil C_R f\rceil,\\
 &b=\tau(f+1).
 \end{aligned}
\end{equation*}
Then $\alpha\min\{\beta_0d,R\}\ge f$, $\kappa R\ge 2f$ and $R\geq b$ for
$f\geq1$, so (A19) holds.  Theorem~\ref{thm:A11} applies with this buffer and
$f_\star=\min\{f,\rho\}=f$.  By the paragraph ``Commitments precede the
operations they select'', every adaptive operation starts after the
commitment that selects it.  Finite endpoint offsets are absorbed in the
already fixed $f_{\min}$, which we also take to satisfy $f_{\min}\geq7$, so that
$R\geq b\geq8$ as Lemmas~\ref{lem:earliest-stage-charging}
and~\ref{lem:witness-classification} require.  Fix the courier chain of every
site by letting $J$ be the least index with
$d_J\geq d_{\rm base}+C_{\rm chain}\log f/\log(1/p)$, so that (A22) holds.  If
$J\geq1$, then (A15e$'$) and $p<p_{\rm th}$ give
$d_J\leq\lambda_+d_{J-1}<\lambda_+\bigl(d_{\rm base}+C_{\rm chain}\log f/\log(1/p_{\rm th})\bigr)$,
and if $J=0$ then $d_J=d_0$; in both cases $d_J=O(\log f)$.  After increasing
$f_{\min}$, therefore, $d_J\leq d$ and $R_J=d_J\leq R$, as
Lemma~\ref{lem:terminal-courier} uses. The geometric sequence of preterminal
courier transfers costs $O(d_J)$ rounds. Including the terminal window and
factory preparation gives $O(R+d_J)=O(f)$ rounds per delivery. The
preparation uses the existing factory cell and its ordinary one-block grid.
It adds one primitive of $O(f)$ rounds per raw leaf. This multiplies the
number of serialized gadget slots counted below by a constant and leaves
every bound in $f$ and $\Psi$ unchanged.
  Lemma~\ref{lem:tanner-dense} supplies bounded density for the
Quantum Tanner input family (or use the assumed bound for a general family),
giving $N=\Theta(\sqrt f)$, $K=\Theta(\sqrt f)$, and
$n=\Theta(f^{3/2})$.  Lemma~\ref{lem:architecture-packing} gives
$O(W/K+B_f(A)+1)$ data/factory cells and makes the fixed-separation two-cell
requirement explicit.  Multiplying by the cell volume $n=\Theta(f^{3/2})$
gives (A26), since $(W/K)f^{3/2}=\Theta(Wf)$.  Data $T$, $S$ and $S_X$ gates use the
data-retaining form of Sec.~\ref{sec:gates}, and CNOT retains its control and
target.  So every data logical stays in the cell to which the packing lemma
assigns it for the whole computation, and every two-qubit logical gate remains
intra-cell or between coarse-neighbor cells.  Each factory's live courier uses only
a constant number of additional blocks at any one time.  These occupy the
factory/courier reserve positions of the supercells of
Lemma~\ref{lem:architecture-packing} and are already included in the cell count.

Apply Theorem~\ref{thm:A11}, (A20), and the defective-resource lemmas.
Conditional on the large-cluster complement, the injected resources form a
local-stochastic defective family (Definition~\ref{def:defective-family})
with parameter $q_0\le C_{\rm inj}p$ after enlarging the fixed constant if necessary. Then (A8) makes the final resource error at most
$\varepsilon/(2c_{\rm res}WT)$ after the stated number of levels, where
$c_{\rm res}=O(1)$ bounds the number of final resources allocated per logical
site and layer in the fixed schedule, consumed or not, including the
preallocated conditional-correction candidates.  The complete
fixed skeleton, including factory and courier locations, has
$M\leq C_MWT\Psi f^{a_M}$ mechanisms for fixed $C_M,a_M$.  Put
$X=WT/\varepsilon$, $L=\log(p_{\mathrm{th}}/p)$, and
$\delta=\log(p_\star/p_{\mathrm{th}})\geq\log2$.  Then
\begin{equation}
 (p/p_\star)^{f/4}=\exp[-f(L+\delta)/4].                            \tag{A28}
\end{equation}
If the second term in (A25) determines $f$, the factor $e^{-fL/4}$
is at most $X^{-c/4}$.  If instead $f=f_{\min}$, then
$c\log X/L\leq f_{\min}$, so again $e^{-fL/4}\leq X^{-c/4}$.
The remaining $f^{a_M} e^{-\delta f/4}$ is uniformly bounded for
$f\geq f_{\min}$, and $\Psi=(\log X)^{O(1)}$.  Choosing $c$ larger than
the fixed polynomial exponents therefore makes (A12) at most
$\varepsilon/2$, uniformly for every $0<p<p_{\mathrm{th}}$.  For the final probability comparison, use marks depending only on the
sampled fault set of the fixed union skeleton. Mark a raw site if its
anchor meets a connected half-dense set in the union graph of at least
the corresponding stage size. Take the union over its anchors. On $G$,
the witness theorem marks every defective raw site on every realized
branch. For distinct marked sites, touching witnesses would give a union
that is connected, quarter-dense and at least
$\rho$ in size, contrary to $G$. The same sum over disjoint witnesses as in (A13)--(A14)
therefore bounds the joint probability of these marks and $G$, including
marks that never cause an actual error. Conditioning on $G$ gives the
same local-stochastic bound $q_0$, after the stated factor of two.

Propagate marks through the preassigned candidate trees, marking a run
when two distinct input slots are marked. Include every allocated
conditional-correction slot and every potential final resource among the
fixed slots. Distinct runs use disjoint sets of children. At level $\ell$,
a marked root has a binary witness with $2^\ell$ distinct marked raw
leaves. Each of its $2^\ell-1$ internal nodes selects one of at most
$C_{\rm dist}$ unordered slot pairs of (A6) ($\binom{30}{2}=435$ for
$c_Y=15$). Counting these witnesses gives
conditional mark probability at most
$C_{\rm dist}^{2^\ell-1}q_0^{2^\ell}$, as in (A8). The same count before
conditioning bounds the joint probability of the mark and $G$ by
$C_{\rm dist}^{2^\ell-1}q_{\rm inj}^{2^\ell}$. By
Lemma~\ref{lem:A5} and induction, an unmarked final resource is ideal
on every reachable branch on $G$. The union bound over the at most
$c_{\rm res}WT$ potential final resources gives conditional probability
at most $\varepsilon/2$ that any is marked. Let $H$ be $G$ with all final
roots unmarked. Then $\Pr(H^c)\leq\varepsilon$, and $H$ is a function
of the sampled faults alone. For each fixed fault set in $H$, every
noninjection channel acts ideally on its realized inputs and every final
resource is ideal. Composing these channels, including their classical
outcomes and feedforward, gives the ideal output law. The independence
assumption of (A1) leaves the ideal measurement randomness unchanged upon
conditioning on this fault set. Averaging gives total variation distance
at most $\Pr(H^c)$. The quantum-noise extension is treated separately in
Theorem~\ref{thm:A24q}.

The recurrence may be stopped at the least $\ell$ satisfying
$2^\ell\log(1/(C_{\rm dist}q_0))\geq c'\log X$ for a fixed $c'$.
Because $q_0\leq C_{\rm inj}p$ and (A23) gives $C_{\rm dist}C_{\rm inj}\leq1/(4p_{\rm th})$, we have $C_{\rm dist}q_0\leq\tfrac14\,p/p_{\rm th}$ and hence $\log(1/(C_{\rm dist}q_0))\geq\log4+L$.  Minimality of $\ell$ therefore gives $2^\ell\leq\max\{1,\,2c'\log X/(\log4+L)\}$.  This is $O(\log X)$.  Since (A25) gives $\log X\leq fL/c$, it is also at most $\max\{1,2c'f/c\}=O(f)$,
including the regime $f=f_{\min}$.  Consequently
$\ell\leq\log_2f+O(1)$ and
$\Psi=O(15^\ell)=O((2^\ell)^{\log_215})=O(f^{\log_215})$, with
$\log_215\approx3.907$.  A depth-first factory schedule
stores only $O(\ell)$ completed candidate resources at once (with a constant
factor for the branching protocol), which fits among $K=\Theta(\sqrt f)$
factory logicals after increasing $f_{\min}$.  One distilled resource uses $O(\Psi)$ serialized gadget slots, each of
$O(f)$ rounds, hence costs $O(f\Psi)$ rounds.  A logical layer requires
$O(K)$ resources per data block; producing the batch costs
$O(Kf\Psi)=O(f^{3/2}\Psi)$ rounds, proving (A27).  This serial,
depth-first schedule is chosen to keep the space bound (A26); running several
factories in parallel per data block would shorten the depth at the cost of
additional factory cells.
\end{proof}

For a connected bounded-aspect allocated box, Corollary~\ref{cor:bounded-aspect-packing} gives $B_f(A)=O((W/\sqrt f)^{2/3}+1)$. If $W\ge\sqrt f$, its contribution $f^{3/2}B_f(A)=O(W^{2/3}f^{7/6}+f^{3/2})$ is $O(Wf+f^{3/2})$. If $W<\sqrt f$, one-cell/additive terms dominate instead. We thus recover the previous compact space bound $O(Wf+f^{3/2})$ in the bounded-aspect regime. The bound (A26) quantifies the extra cost of thin, holed, or fragmented regions.

\begin{corollary}[Transfer to uniformly slab-supported 3D CSS families]
\label{cor:slab-transfer}
The layer-code origin of the slabs is not used after
Theorem~\ref{thm:slab-resolved}.  Let $\{\mathcal C_N\}$ instead be any
three-dimensional local CSS family satisfying all of the following uniformly:
(i) an embedding in a fixed finite-type three-dimensional lattice with bounded
qubit/check density, check weight, check degree, and stabilizer diameter;
(ii) physical block aspect ratio $O(1)$;
(iii) parameters $n=\Theta(N^3)$, $K=\Theta(N)$, and
$d_X,d_Z=\Theta(N^2)$; (iv) boundedly dense available values of $N$; and
(v) fixed coordinate axes such that every pure $X$ logical class and every
pure $Z$ logical class has a representative supported in at most $t_0=O(1)$
parallel coordinate planes of the appropriate orientation.  Then the local
gauging, detector, spacetime-composition, courier, and threshold arguments of
Secs.~\ref{sec:gauging}--\ref{sec:ft} apply verbatim, and Theorem~\ref{thm:A24} holds for this family
with the same asymptotic bounds, including the fragmentation term in (A26).
\end{corollary}
\begin{proof}
The layer-code defect network is used in the architecture proof only to
establish the uniform slab representatives and the parameter scaling.  Under
assumptions (i)--(v), those inputs are supplied directly.
Corollary~\ref{cor:cubic-box-relative-expansion} and
Lemma~\ref{lem:reserved-ports} give constant relative expansion
after the same constant refinement;
Theorem~\ref{thm:local-gauging} then gives constant-factor deformed
distance and bounded local incidence.  The finite-radius extraction and
detector-template arguments of Proposition~\ref{prop:nn-extraction} and
Proposition~\ref{prop:uniform-local-detectors} use only those uniform locality
bounds.  Boundary gluing, relative cleaning, padded composition, and the
courier lemmas are code-family agnostic once the static space-distance and
local-template hypotheses hold.  Finally $n=\Theta(N^3)$,
$K=\Theta(N)$, $d=\Theta(N^2)$ and boundedly dense sizes reproduce
$N=\Theta(\sqrt f)$ and the resource accounting in
Theorem~\ref{thm:A24}.
\end{proof}

For very small $p$, scaling statements should use
$\max\{1,\log(WT/\varepsilon)/\log(1/p)\}$. Otherwise a displayed qubit count
would incorrectly tend to zero. The extensive lower bound
$\Omega(Wf)$ matches (A26) only when $W=\Omega(\sqrt f)$. This condition
ensures that the additive one-block term does not dominate. The occupancy
condition $k=O(\sqrt f)$ alone does not establish constant-factor optimality
in the small-$W$ regime.  For blocks that fill boxes of bounded aspect ratio,
Eq.~\eqref{eq:storage-volume-box} supplies the missing lower bound
$\Omega(f^{3/2})$ for one block.
\subsection{Integrated circuit-level test of the resource path}
\label{sec:integrated-chain}
The lemmas above are proved for arbitrary sizes.  The schedule certificate
checks the schedule rules on coarse owner-round rows.  The script
\texttt{integrated\_chain.py} adds one gate-level circuit that composes and
decodes the whole resource path of two sites.  The blocks are rotated
surface-code patches.  For these patches the gauging measurement of
Theorem~\ref{thm:local-gauging} is lattice surgery.  Every statement tested
here (the stage regions, the factory pads, the site neighborhoods and the
committed decoder) uses only the relative distances, the padding and the
locality of the blocks.  None of them uses the layer-code geometry.

The factory block $F$ is one connected $11\times5$ patch with six boundary
segments.  It therefore has two logical qubits (slots $1$ and $2$) and
distance $4$.  For each site $\iota\in\{a,b\}$ the raw resource is half of a
Bell pair with a noiseless reference qubit.  We inject it at a corner of a
$2\times5$ courier block $B_0$.  We then transfer it to a $3\times5$ block
$B_1$ by $\overline Z\,\overline Z$ surgery ($R_0=2$ rounds) and transversal
$X$ readout of $B_0$.  Finally we transfer it into slot $1$ ($a$) or $2$ ($b$)
of $F$ by surgery with $R=5$ rounds and transversal readout of $B_1$.  The
couriers have distance $2$ and $3$ against $X$-type logical errors.  The two
terminal windows on $F$ are separated by $g$ idle rounds of $F$ ($g=R$; since
(I2) asks that every round of one window be at least $R$ rounds from every
round of the other, it already allows $g=R-1$).  After a further padding, a
one-block deformation of $F$ measures $\overline Z_1\overline Z_2$ (the
factory operation).  After another padding, $F$ is read out (the commitment
after consumption).

The noise is the uniform circuit model of strength $p$.  It acts on every
operation, including preparations, measurements, idling and the injected
corner qubit.  One local rule generates the detectors at every deformation,
and the script verifies that they are deterministic ($\IntegDetZ$
detectors).  The logical observables are not assumed.  The script obtains them
as parities of the candidate values (merge outcomes, split byproducts,
readouts and reference readouts); it keeps the parities that are
deterministic in noiseless samples.
Pauli-frame propagation gives the effect of every fault on every measurement.
This includes committed values that are random and are therefore not stim
observables.  Restricted to detectors and observables, the propagation
reproduces stim's detector error model ($\IntegSymZ$ distinct symptom sets in
the $Z$ sector).

\begin{table}[t]
\caption{Exact minimum numbers of circuit faults with zero syndrome and odd
effect on the delivered resource of site $a$ (or, where stated, on both
delivered resources).  The faults are restricted to the given region, and
$g=R=5$.  All minima are computed with CP-SAT, and all are optimal.  $Z$
sector: $X$-type faults and $\overline Z$ observables.  $X$ sector: the
converse, without the factory operation.}
\label{tab:integrated-chain}
\centering
\begin{tabular}{lcc}
\toprule
Faults allowed in & $Z$ sector & $X$ sector \\
\midrule
all faults & 1 & 1 \\
all but the raw stage of $a$ & 2 & 3 \\
terminal stage region $N_{a,{\rm term}}$ & 3 & 3 \\
factory pads $P^F_a$ only & 4 & 3 \\
$F$ outside $W(T_a)$ & 4 & 3 \\
complement of $A_a$ & 4 & 3 \\
terminal stages and $F$; both resources & 6 & 3 \\
outside $A_a\cup A_b$; both resources & 9 & 3 \\
\bottomrule
\end{tabular}

\end{table}

\begin{figure*}[t]
\centering
\includegraphics[width=0.95\textwidth]{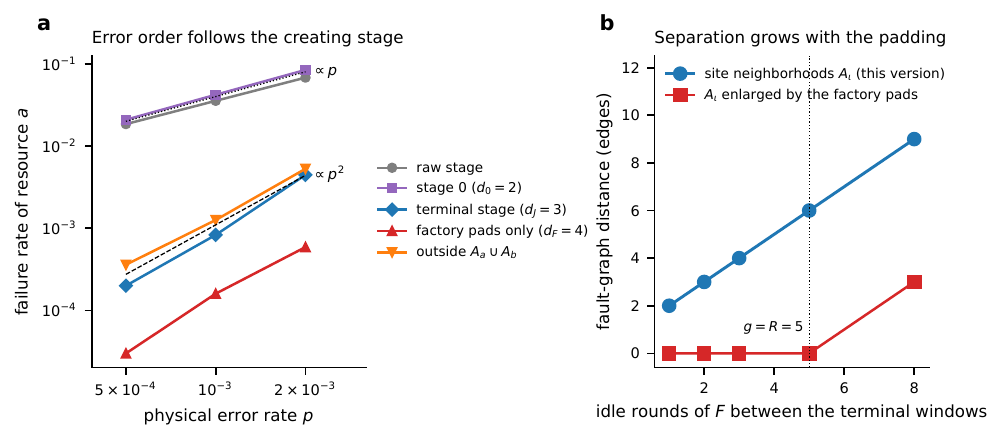}
\caption{Integrated circuit-level test (Sec.~\ref{sec:integrated-chain}).
(a)~Failure rate of the resource of site $a$ under the committed decoder.
Noise acts only in the indicated region of Sec.~\ref{sec:ft} ($Z$ sector,
$10^5$ shots per point, $g=R$).  Raw-stage errors and errors of the
distance-$2$ courier are of first order.  Terminal-stage, factory-pad and
protected errors are of second order.  (b)~Shortest path in the circuit-level
fault graph between the neighborhoods of the two sites, as a function of the
number of idle rounds of $F$ between the two terminal windows.  The path is
shown for $A_\iota$ of Lemma~\ref{lem:resource-separation} and for $A_\iota$
enlarged by the factory pads ($\lceil R/2\rceil$ rounds on each side of each
terminal window).}
\label{fig:integrated-chain}
\end{figure*}

\paragraph{Distances.}  Table~\ref{tab:integrated-chain} lists the exact minima.
In the $Z$ sector they are the stage distances of
Lemmas~\ref{lem:raw-quotient-distance}--\ref{lem:terminal-courier}.  The
minimum is one fault at the raw port, two once the raw stage is excluded
($d_0=2$), and three in the terminal stage region ($d_J=3$).  It is four, the
distance of $F$, for faults confined to the factory pads, for faults anywhere
on $F$ outside $W(T_a)$, and for faults anywhere outside $A_a$, as
Lemma~\ref{lem:witness-classification}(a) states.  In the $X$ sector the
couriers have distance $5$.  The circuit distance of $F$ itself is $3$, one
less than its code distance.  The reason is that the boundary string that
represents $\overline Z_1\overline Z_2$ runs parallel to the hook direction of
the $Z$ checks.  The pad-only minimum is again the circuit distance of $F$.
The bound of the lemma is the protected distance of the factory block,
whatever that distance is at circuit level.  In the $Z$ sector, corrupting
both delivered resources needs six faults, which form two separate terminal
witnesses, and nine faults outside both neighborhoods.  In the $X$ sector
three faults flip both resources.  They do so through a logical error of $F$,
which is a protected fault of class (P) and not a resource witness.

\paragraph{Exhaustive low-weight enumeration.}  We listed every
zero-syndrome set of at most three faults with a logical effect
($\IntegEnumZ$ sets in the $Z$ sector, $\IntegEnumX$ in the $X$ sector).  For
each delivered resource that a set flips, we classified the set by the stage
regions and neighborhoods it meets.  Every set of one or two faults meets the
raw stage or stage~$0$ of its site.  Every set of three faults meets the
neighborhood of the resource it flips, with one exception.  In the $X$
sector, the $\IntegBothFlipX$ logical errors of $F$ just described flip both
resources: $\IntegBothNoNbhdX$ of them meet no neighborhood, and each of the
other $\IntegBothTermX$ meets the terminal stage region of one site but not
the neighborhood of the other resource ($\IntegOutsideThreeX$ set--resource
assignments outside the neighborhood of the resource).  No set meets both
neighborhoods ($\IntegBothZ$ in the $Z$ sector, $\IntegBothX$ in the $X$
sector).  Sets confined to the factory pads occur only in the $X$ sector
($\IntegPadsX$ sets, all of three faults, the circuit distance of $F$).  In
the $Z$ sector there are $\IntegPadsZ$, since $F$ has circuit distance $4$
there.  These sets have supports on both sides of every stage cut.  They
include hook, preparation, readout and check-record faults.

\paragraph{Separation.}  The circuit-level fault-graph distance between $A_a$
and $A_b$ is $g+1$ edges ($\IntegSepOne$ at $g=1$, $\IntegSepFive$ at the
spacing $g=R$, $\IntegSepEight$ at $g=8$; Fig.~\ref{fig:integrated-chain}b).
With the neighborhoods enlarged by the factory pads, the distance is
$\IntegSepEnlFive$ for every $g\leq R$ and $\IntegSepEnlEight$ at $g=8$.  This
is the gate-level form of control N12.

\paragraph{Committed decoder.}  The committed decoder fixes each value at
its commitment and never revises it.  At every commitment (the end of each
transfer window, the factory operation, the final readout) it runs a fresh
minimum-weight matching.  The matching uses all detectors available up to the
commitment round plus a lookahead $b$.  The decoder keeps only the values
committed there and predicts each observable as the sum of its frozen terms.
The global decoder instead matches the complete history once.  With all
noise on, the failure rate of resource $a$ at $p=10^{-3}$ is $\IntegAllOa\%$
for both decoders with $b=3$, and $\IntegAllOaCzero\%$ for $b=0$.  The raw
stage ($\IntegRawOa\%$) and the distance-$2$ courier ($\IntegStageZeroOa\%$)
dominate it, as expected for those distances.  The terminal stage contributes
$\IntegTermOa\%$, the factory pads $\IntegPadsOa\%$, and faults outside both
neighborhoods $\IntegOutOa\%$.  The failure rate scales with $p$
(Fig.~\ref{fig:integrated-chain}a) at first order for the raw stage and stage
$0$ and at second order for the others.  These are the orders $\lceil
s/2\rceil$ of the stage weights $s=1,2,3,4$.  For $b=3$ the committed and
global predictions agree on at least $\IntegAgreeMin\%$ of shots in every
configuration.  A further set of runs makes the raw and first courier
stages noiseless and uses $g=1,3,5,8$ ($\IntegJointShots$ shots each, about $25$
joint failures per point).  The probability that both resources fail is then
$\IntegJointRatioMin$ to $\IntegJointRatioMax$ times the product of the single
failure probabilities.  This ratio is consistent with independence.

\paragraph{Limits.}  The blocks are surface-code patches of distance at most
$5$.  The test therefore checks the composition of the stages, not the
layer-code gauging rectangles.  The detector rows of those rectangles are
tested separately (Sec.~\ref{sec:two-block} and
\texttt{boundary\_composition\_check.py}).  At these distances the cheapest
joint corruption is two independent terminal witnesses, even at $g=1$.  The
joint failure rate therefore cannot detect a violation of (I2); the
fault-graph separation is the quantity that does.  The courier chain has two
stages, not a number that grows with $f$.

\subsection{Beyond Pauli faults: quantum, twirled, leaked and persistent noise}
\label{sec:general-noise}
The proof of Theorem~\ref{thm:A24} uses Pauli faults in four places.  The
first is the definition of a fault set as one Pauli label per location;
through it, a commitment is wrong exactly when $F\oplus M_j$ has an odd
effect.  The second is the statement that correct commitments and logically
trivial residuals give the ideal logical action.  The third is the form
$P_\iota|R\rangle$ of the injected resources.  The fourth, in the last step,
is the independence of the fault set from the ideal measurement randomness.
Every counting step depends only on which locations are faulty: (A12)--(A14),
the separation and distance lemmas and the courier estimate.  The resource
formalism of Definition~\ref{def:defective-family} already allows a defective
slot to be in any state.  This subsection proves the theorem for
local-stochastic quantum noise (Theorem~\ref{thm:A24q}).  In this model the
faulty operations are arbitrary and may depend on the classical history.  The
subsection then reduces three physical noise classes to this model or to
(A1).  The reductions are sufficient conditions.  The remark at the end
compares their hypotheses with the hardware runs.

\begin{definition}[Local-stochastic quantum noise]\label{def:lsq-noise}
A noisy run of the compiled circuit is described by a random set $L$ of
locations of the fixed causal skeleton and, conditional on $L$, a physical
process in which every location outside $L$ performs its ideal operation and
the locations of $L$ perform arbitrary operations on their qubits and
classical outcome bits jointly with an environment $E$.  The operations on
$L$ form a quantum comb: they may be correlated through $E$, may depend on
$L$, and may depend on the classical history (raw outcomes, committed values
and controller choices) available when they act.  The noise is
\emph{local-stochastic with parameter $p$} if the law of $L$ obeys
\begin{equation}
 \Pr[L\supseteq A]\leq p^{|A|}\qquad\text{for every set $A$ of locations.}
 \tag{A1q}
\end{equation}
\end{definition}

A Pauli model in which each location of $L$ applies one Pauli after its
ideal operation obeys (A1) with the same $p$.  Conversely, (A1) with
parameter $p$ gives (A1q) with parameter $a_{\rm loc}p$ for the set of faulty
locations, since a location is faulty only if one of its at most $a_{\rm loc}$
labels is (Lemma~\ref{lem:A2}).  (A1q) also allows the Pauli to be chosen
from the classical history.  Coherent, nonunital, correlated and adversarial
faults are included, provided they are confined to $L$.  A faulty measurement
may report an arbitrary, environment-dependent outcome.  This is the
adversarial local-stochastic model of the constant-overhead framework
\cite{GottesmanFTThreshold}.  Markovian noise that acts at every location is
not of this form; examples are a fixed coherent rotation or amplitude damping
after every gate.  The Choi state of such a channel would have to contain the
Choi state of the ideal operation with weight $1-p$.  This fails for every
$p<1$ for a coherent rotation, whose Choi state is pure.  It also fails for
amplitude damping, whose Choi matrix minus $(1-p)$ times the ideal one has a
negative eigenvalue unless $p\geq1$.  Proposition~\ref{prop:twirl} reduces
such noise to (A1) by Pauli dressing.  Leakage is not included, since a
location of $L$ still acts on qubits; Corollary~\ref{cor:leakage} reduces it
to (A1q).  We take the label set of every location to consist of all
nonidentity Paulis on its output qubits and output record bits.  This
enlarges $a_{\rm loc}$ in Lemma~\ref{lem:A2} and changes only the constant
$z$ of (A3).

\paragraph{Purified run.}
Fix $L$.  We describe the run as an isometry, with the following
conventions.  Every preparation, including a reset, acts on a fresh qubit.
Every measurement copies the eigenvalue of the measured Pauli, by a Clifford
circuit, into a fresh record qubit; afterwards this record qubit is used only
as a control.  The decoder and controller are noiseless, as in
Theorem~\ref{thm:A24}.  They are reversible classical circuits from record
registers to work registers and to \emph{committed registers}, which hold the
committed values.  A raw-resource preparation is a fresh slot in its ideal raw
state.  Every faulty location is replaced by a Stinespring isometry with $E$,
controlled by the registers of the classical history it may depend on.  Let
$\mathcal H_{\rm in}$ be the space of all fresh qubits, raw slots and
registers, and let $|{\rm in}\rangle$ be its standard input.  Let $U$ be the
purified noiseless circuit, a unitary on $\mathcal H_{\rm in}$.  Let $W$ be
the purified noisy run, an isometry on $\mathcal H_{\rm in}\otimes\mathcal
H_E$, and let $\xi$ be the initial state of $E$.  For a value $y$ of the
classical outputs of the computation, let $\Pi_y$ be the projector onto the
committed output registers holding $y$.  The run outputs $y$ with probability
$\|\Pi_yW(|{\rm in}\rangle\otimes|\xi\rangle)\|^2$.  The ideal circuit outputs
$y$ with probability $\Pr\nolimits_{\rm id}(y)=\|\Pi_yU|{\rm in}\rangle\|^2$.

\paragraph{Conventions for the purified circuit.}  The analysis uses three
properties of the purified circuit.  (P1) The decoder and controller read the
records only in two ways.  They use the detector values, which they compute
as parities into fresh registers, and the raw parities of the logical
supports of the observables they commit.  Every register they write, garbage
included, is a function of these quantities and of earlier committed values.
The estimate of either decoder of this section is a function of the available
detector values.  It is empty when they all vanish: the empty set is then the
unique minimum-cardinality solution, and the cluster decoder has no defects to
process.  So on such records every committed value is the raw parity of its
logical support plus its frame terms.  (P2) The frame correction of a
delivered resource is applied at its delivery, as a Pauli on the delivered
block controlled by the committed frame registers of its site.  After this
rewriting, the frame registers of a site are read only by that controlled
Pauli.  The frame terms and branch choices of every later injection, courier
or factory commitment come from committed registers of that site or factory.
Those of every later data commitment come from committed registers of data
values.  The values committed inside a factory control only operations of
that factory.  The rewriting of Pauli-frame tracking is exact.  The controlled
Pauli is introduced in the analysis only and is noiseless.  The rewritten run
is the original run with every later faulty operation conjugated by the frame
Pauli.  This is again a history-dependent comb on the same locations, so the
rewritten noise still obeys (A1q) with the same $L$.  The \emph{branch
registers} are the committed registers of data and factory values and the
controller choices computed from them.  (P3) Every register is written once,
and no register that controls a faulty location is later uncomputed.

\begin{lemma}[Pauli-path expansion]\label{lem:pauli-path}
There are operators $\mathcal A_{\mathcal E}$ on $E$, one for each Pauli
pattern $\mathcal E$ supported on $L$ (one Pauli, possibly the identity, after
each location of $L$), each controlled by record and committed registers, such
that
\begin{equation}
 W=\sum_{\mathcal E}\mathcal A_{\mathcal E}\,U_{\mathcal E},            \tag{A29}
\end{equation}
where $U_{\mathcal E}$ is $U$ with the pattern $\mathcal E$ inserted.
\end{lemma}
\begin{proof}
In the purified run every location is a unitary on its qubits and registers:
a preparation acts on a fresh qubit in its standard state, and a measurement
acts on the measured qubit and its record qubit.  A faulty location therefore
equals its ideal unitary followed by an operator $V_l$ on those systems and
$E$.  Here $V_l=\sum_PP\otimes A_{l,P}$, where $P$ runs over the Paulis on the
qubits and record qubit of $l$, and $A_{l,P}$ acts on $E$, controlled by the
registers available to $l$.  Multiplying in time order expresses $W$ as a sum
over patterns of $U_{\mathcal E}$ interleaved with the operators
$A_{l,\mathcal E_l}$.  These act on $E$ and on no qubit, and by (P3) their
controls are registers that no later operation changes.  They therefore
commute with every later operation except the later $A$'s.  Moving them to
the end in their time order gives (A29).
\end{proof}

Propagating an inserted Pauli through the Clifford part of $U$ keeps it a
Pauli.  The propagated Pauli flips every record qubit whose measured operator
it anticommutes with.  The raw-resource preparation is the only non-Clifford
operation on quantum data, and its fault acts after it.
Proposition~\ref{prop:consistency}(iv) treats reversible classical steps and
register-controlled Cliffords through (P1) and the unchanged controls.  Let
$\mathcal S_0\subseteq\mathcal H_{\rm in}$ be the span of the inputs $v$ for
which $Uv$ is supported on records whose detector values all vanish.  The
standard input satisfies $|{\rm in}\rangle\in\mathcal S_0$.

Write $G_L$ for the event of Theorem~\ref{thm:A11} with the faulty locations
in place of $F$: $\Gamma_{\rm un}$ contains no connected set $S$ with
$|S|\geq f_\star$ whose mechanisms lie on at least $|S|/4$ distinct locations
of $L$.  Let $B(L)$ be the set of sites $\iota$ with the following property:
for some Pauli pattern $\mathcal E$ supported on $L$ and some record
consistent with it, the committed frame of $\iota$ is wrong for the fault set
$\mathcal E$ (the event $E_\iota$ for $\mathcal E$).  Both $G_L$ and $B(L)$
are functions of $L$ alone.

\begin{proposition}[Consistency on the location-level good event]
\label{prop:consistency}
Assume the parameter choices of Theorem~\ref{thm:A24}.  Items (i) and (ii)
hold for every $L\in G_L$, every record $o$ and every Pauli pattern
$\mathcal E$ supported on $L$ with $\sigma(\mathcal E)$ equal to the detector
values of $o$; item (iv) holds for every $L\in G_L$ and every Pauli pattern
$\mathcal E$ supported on $L$; item (iii) is a statement about the law of
$L$.
\begin{enumerate}
\item[(i)] every committed value of a data or factory operation is correct for
$\mathcal E$, relative to the delivered resources;
\item[(ii)] for every site $\iota\notin B(L)$ the delivered resource frame is
correct for $\mathcal E$;
\item[(iii)] $\Pr[B(L)\supseteq A,\ G_L]\leq q_{\rm inj}^{|A|}$, with
$q_{\rm inj}$ bounded as in (A14) and (A20), and
$\Pr[G_L^c]\leq4M(p/p_\star)^{f_\star/4}$;
\item[(iv)] let $U^{(\mathcal E)}$ be $U$ in which the resource delivered at
each site $\iota\in B(L)$ is multiplied, in the idle round of its delivery, by
a fixed logical representative of a Pauli $P_\iota(\mathcal E)$ of its
traveling slot, chosen as a function of the branch registers written before
the delivery.  For a suitable such choice there is a unitary
$\widetilde P_{\mathcal E}$ with
$U_{\mathcal E}v=\widetilde P_{\mathcal E}\,U^{(\mathcal E)}v$ for every
$v\in\mathcal S_0$ for which $U^{(\mathcal E)}v$ also has vanishing detector
values, and $\widetilde P_{\mathcal E}$ commutes with $\Pi_y$ for
every $y$ and with the projectors onto the values of every committed register
of a data or factory value.  The vectors to which (iv) is applied,
$|{\rm in}\rangle$ and the vectors $v_y$ of Lemma~\ref{lem:born}, satisfy this
condition (see the remark after (A30)).
\end{enumerate}
\end{proposition}
\begin{proof}
A Pauli pattern supported on $L$ is a fault set in the sense of (A1), with one
mechanism on each of some distinct locations of $L$.  Lemma~\ref{lem:A9}, the
argument for $E_\iota$ that follows Corollary~\ref{cor:causal-invariant}, and
Lemma~\ref{lem:witness-classification} apply to it verbatim.  A witness $S$
that is half-dense for $\mathcal E$ has at least $|S|/2$ mechanisms on distinct
locations of $L$, so it is half-dense with respect to $L$.  The union of two
touching witnesses, possibly for different patterns, is quarter-dense with
respect to $L$, as in the proof of Theorem~\ref{thm:A11}.  The proof that
$G\subseteq G_{\rm res}$, run with $\mathcal E$ in place of $F$ and $G_L$ in
place of $G$, gives (i).  The witness argument gives (ii), since a wrong
frame at $\iota$ for some pattern puts $\iota$ in $B(L)$.

For (iii), every site of $B(L)$ has, on $G_L$, a connected witness that is
half-dense with respect to $L$, anchored in a stage region of that site and of
the size of Theorem~\ref{thm:A16}.  The witnesses of distinct sites do not
touch.  Mechanisms at one location are adjacent in $\Gamma_{\rm un}$
(Lemma~\ref{lem:A2}), so witnesses that do not touch occupy disjoint sets of
locations.  The counting of (A12) and (A13) gives both bounds, with a subset
of at least a quarter (respectively half) of the locations of a connected set
chosen in $L$ and with (A1q) in place of (A1).  A connected set $S$ has at
most $|S|$ distinct locations, so the number of choices is still at most
$2^{|S|}$.

For (iv), let $P_\iota(\mathcal E)$ be the logical Pauli that the resource
delivered at $\iota$ carries in the realized frame of $U_{\mathcal E}$.  By
(P1) the decoder's estimates at the commitments of the frame bits of $\iota$
are functions of the detector values, which are $\sigma(\mathcal E)$ in the
realized branch.  The raw outcomes enter the frame and the resource in the
same way in both runs.  So $P_\iota(\mathcal E)$ is a function of $\mathcal E$
and of the branch registers, which are written before the delivery (paragraph
``Commitments precede the operations they select'').  By (ii),
$P_\iota(\mathcal E)=I$ for $\iota\notin B(L)$.  A logical representative is a
normalizer element of the delivered block's code; inserted in an idle round it
flips no check record.  This alone does not show that $U^{(\mathcal E)}v$ has
vanishing detector values whenever $Uv$ has.  The reason is that the inserted Paulis change later
committed values and hence the branch, and a branch that $U$ never takes on
$v$ may use fresh qubits that $v$ holds in a nonstandard state.  The
statement therefore assumes it; for the vectors to which (iv) is applied it is
verified in the proof of Lemma~\ref{lem:born}.

Compare $U_{\mathcal E}v$ and $U^{(\mathcal E)}v$ operation by operation.  We
show by induction that after each operation the state of $U_{\mathcal E}$ is
$D_t$ applied to the state of $U^{(\mathcal E)}$.  Here $D_t$ is a product of
four kinds of factors: a Pauli on qubits conditioned on committed registers,
flips of record qubits conditioned on committed registers, permutations of
work registers controlled by records and committed registers, and flips of
the frame registers of the sites of $B(L)$.  Every such $D_t$ commutes with
the projectors onto the values of the committed registers of data and factory
values and of the output registers.  Initially $D_0=I$.  A Clifford unitary
conjugates the Pauli factor into a Pauli; an inserted Pauli of $\mathcal E$
multiplies it; a measurement copy adds a flip of the record when the Pauli
factor anticommutes with the measured operator.  A reversible classical step
reads, by (P1), only detector values and raw logical parities.  On the work
registers the difference of its outputs on the two record strings is a
record-controlled permutation.  On a committed register of a data or factory
value the two outputs agree, by (i): the state of $U^{(\mathcal E)}$ is
supported on records with vanishing detector values.  The value committed
from the flipped records, whose detector values are $\sigma(\mathcal E)$, is
the correct value for $\mathcal E$ relative to the delivered resources, and
this is the value $U^{(\mathcal E)}$ commits.  A controlled Clifford is
selected by committed registers that $D_t$ leaves unchanged, so it conjugates
the Pauli factor into a Pauli conditioned on those registers.  At a delivery
the frame registers of a site $\iota\notin B(L)$ agree in the two runs by
(ii); for $\iota\in B(L)$ they differ by a flip determined by $\mathcal E$ and
the branch.  By (P2) they control only the frame correction at the delivery.
The corrected block of $U_{\mathcal E}$ differs from that of
$U^{(\mathcal E)}$, which carries $P_\iota(\mathcal E)$, by a Pauli whose
logical part on the traveling slot is trivial by the choice of
$P_\iota(\mathcal E)$.  This Pauli joins the Pauli factor, and the flip of the
frame registers joins the fourth kind.  At the end,
$\widetilde P_{\mathcal E}:=D_t$ has the stated properties.
\end{proof}

\begin{lemma}[Seed-independent single-defect recovery]\label{lem:A5-seed}
In Lemma~\ref{lem:A5} let $\mathrm{Enc}_Q$ prepare an arbitrary encoded state
$|\overline\psi\rangle$ of $Q$ in place of encoded $|+\rangle$.  If at most one
coordinate is defective, then in every branch the decoded output is the ideal
logical image of $\psi$ under $U_Q^{\rm tr}$, in tensor product with a vector
of the defective slots and $E$ that does not depend on $\psi$.
\end{lemma}
\begin{proof}
In the proof of Lemma~\ref{lem:A5} the operators $K_I$ and $K_Z$ of
Lemma~\ref{lem:defective-teleport} do not depend on the input state.  Neither
the syndrome of $Z_i$ nor the recovery $\mathcal R_Q$ depends on $\psi$.  The
state after recovery is therefore
$U_Q^{\rm tr}|\overline\psi\rangle\otimes|\kappa'\rangle$ with $|\kappa'\rangle$
independent of $\psi$, and $\mathrm{Dec}_Q$ acts on the first factor only.
\end{proof}

\begin{lemma}[Ideal output distribution on the good event]\label{lem:born}
Assume the parameter choices of Theorem~\ref{thm:A24}, let $L\in G_L$, define
the defective runs of every level from $B(L)$ by the rule of
Lemma~\ref{lem:A7} (a run is defective when two of its coordinates are), and
suppose that no final-level run whose output is consumed by the data path is
defective.  Then $\|\Pi_yW(|{\rm in}\rangle\otimes|\xi\rangle)\|^2=\Pr\nolimits_{\rm id}(y)$
for every $y$.
\end{lemma}
\begin{proof}
\emph{Factorization.}  Let $U_F$ consist of the injection, courier and
factory operations through the delivery of the consumed final resources, with
their frame corrections applied (P2), and $U_D$ of all other operations.  The
minimum-cardinality estimate at a commitment of $U_F$ may depend, besides the
detector values, on the realized branch of the data path, which fixes the
available detector rows.  An estimate in $U_D$ may depend likewise on the
branch of the factories.  (P1) allows both, since it lets the decoder use
earlier committed values.  We therefore replace the decoders by their action
on vanishing detector values.  Let $\widetilde U$ be $U$ in which every
decoder reads the constant $0$ in place of each detector register.  By (P1)
its estimates are empty, so every committed value of $\widetilde U$ is the raw
parity of its logical support plus its frame terms.  We use the following as
part of (P2).  The frame terms and branch choices of an injection, courier or
factory operation are committed registers of that site or factory.  Those of
a data operation are committed registers of data values (the frame of a
consumed resource is corrected at its delivery).  Hence no operation of
$\widetilde U_F$ reads a register written by $\widetilde U_D$, and
$\widetilde U=\widetilde U_D\widetilde U_F$ exactly, since $U_F$ acts only on
systems that $U_D$ does not touch before the deliveries.  Moreover
$U=\widetilde U$ on $\mathcal S_0$, and $\mathcal S_0$ is also the span of the
inputs whose image under $\widetilde U$ has vanishing detector values.  To see
this, suppose that the final state of either circuit is supported on vanishing
detector values.  Then by (P3) so is its state at every commitment, because
detector registers are written once and every later operation is diagonal in
them, and there the estimate of $U$ is empty, as in $\widetilde U$.  The same
argument gives $U^{(\mathcal E)}x=\widetilde U^{(\mathcal E)}x$ for every input
$x$ for which $\widetilde U^{(\mathcal E)}x$ has vanishing detector values; the
inputs used below are of this kind (see after (A30)).  Below we work with
$\widetilde U$ and $\widetilde U^{(\mathcal E)}$ and write them $U$ and
$U^{(\mathcal E)}$, and $U_D,U_F$ for $\widetilde U_D,\widetilde U_F$.  Every
vector to which the result is applied lies in $\mathcal S_0$.  Let $d$ be the
standard input of $U_D$ other than the delivered blocks.  For a state
$\omega$ of the logical qubits of the consumed final resources, let
$s(\omega)$ be the input of the fresh qubits of the encoders of the
corresponding final-level runs for which the noiseless preparation and
$\mathrm{Enc}_Q$ produce the encoded states whose images under the
transversal layers are $\omega$.  This input exists, and depends linearly and
isometrically on $\omega$, because the noiseless preparation, the encoders and
the transversal logical layers are unitary.  Let $r$ be the standard state of
the other inputs of $U_F$; then $|{\rm in}\rangle=s(\omega_0)\otimes r\otimes d$,
with $\omega_0$ the product of the ideal resources.  By Lemmas~\ref{lem:A5},
\ref{lem:A5-seed} and~\ref{lem:A7}, applied in each branch,
$U_F(s(\omega)\otimes r)=|\overline\omega\rangle\otimes|j\rangle$.  Here
$|\overline\omega\rangle$ is the encoded state of the delivered blocks with
ideal syndrome, and $|j\rangle$, the state of the systems that the factories
leave behind, does not depend on $\omega$.  The records in $|j\rangle$ have
vanishing detector values, since $U_F$ is noiseless.  An operation of $U_D$
reads the left-behind systems only where a detector straddles a delivery cut,
and then only to add the parity of its records before the cut to the detector
register.  This parity vanishes on $|j\rangle$ and on the states
$|j_{\mathcal E,c}\rangle$ below.  So on such states $U_D=U_D'\otimes I$,
where $U_D'$ is $U_D$ with these parities set to zero.

\emph{The defective circuit, (A30).}  Each Pauli inserted in
$U^{(\mathcal E)}$ is selected by branch registers that are written before it
and, by (P3), never changed afterwards.  Hence
$U^{(\mathcal E)}=\sum_c\Pi_cU^{(\mathcal E)}_c$, where $\Pi_c$ projects the
branch registers on the value $c$ and $U^{(\mathcal E)}_c$ inserts the Paulis
selected by $c$ unconditionally.  For fixed $c$ the reordering above is exact,
$U^{(\mathcal E)}_c=U_DU_F^{(\mathcal E,c)}$.  The resources of the sites of
$B(L)$ are then defective slots in the sense of
Definition~\ref{def:defective-family}, and the same lemmas apply.  They give
$U_F^{(\mathcal E,c)}(s(\omega)\otimes r)=|\overline\omega\rangle\otimes
|j_{\mathcal E,c}\rangle$ with $|j_{\mathcal E,c}\rangle$ independent of
$\omega$.  The records of this state again have vanishing detector values,
because the inserted logical representatives flip no check record.  With
$U_D=U_D'\otimes I$ on both left-behind states,
\begin{equation}
 U^{(\mathcal E)}\bigl(s(\omega)\otimes r\otimes d'\bigr)
 =\mathcal C_{\mathcal E}\,U\bigl(s(\omega)\otimes r\otimes d'\bigr), \tag{A30}
\end{equation}
with
\begin{equation*}
 \mathcal C_{\mathcal E}=\sum_c\Pi_c\bigl(I\otimes|j_{\mathcal E,c}\rangle\langle j|\bigr),
\end{equation*}
where $\Pi_c$ is diagonal in the committed registers, so that
$\mathcal C_{\mathcal E}$ commutes with $\Pi_y$.  Identity (A30) holds for
every $\omega$ and every input $d'$ of $U_D'$, and by linearity on the span of
such inputs.  For $x\in\mathcal S_0$ in this span, $Ux$ has vanishing detector
values.  The same holds for $U^{(\mathcal E)}x=\mathcal C_{\mathcal E}Ux$,
because $\Pi_c$ is diagonal in committed registers, which carry no detector
value, and $|j_{\mathcal E,c}\rangle$ has vanishing detector values.  By the
factorization paragraph the original circuit $U^{(\mathcal E)}$, with its
decoders, therefore agrees with $\widetilde U^{(\mathcal E)}$ on $x$ and gives
$x$ vanishing detector values.  So $x$ satisfies the hypothesis of
Proposition~\ref{prop:consistency}(iv).  This applies to $x=|{\rm in}\rangle$
and to the vectors $v_y$ below.

\emph{Code space.}  Let $\Gamma_y=U_D'^\dagger\Pi_yU_D'$, an orthogonal
projector on the delivered blocks and the inputs of $U_D'$.  Let $\mathcal K$
be the span of the states $|\overline\omega\rangle\otimes d$ with
$|\overline\omega\rangle$ in the code space and $d$ the standard input.  We
show that $S\Gamma_yx=\Gamma_yx$ for every stabilizer $S$ of a delivered block
and every $x$ in $\mathcal K$.  Since $Sx=x$, it suffices that
$S'=U_D'SU_D'^\dagger$ commutes with $\Pi_y$ on $U_D'\mathcal K$.  Follow $S$
forward through $U_D'$ in time order, in the branch selected by the committed
registers.  Through Clifford unitaries it stays a Pauli.  At a measurement
copy it flips the record when it anticommutes with the measured operator.  At
a reversible classical step it becomes a record-controlled permutation of the
work registers.  The flips of the records on a detector, or on the logical
support of a committed observable, have total parity equal to the commutator
of $S$ with the product of the measured operators of those records, pulled
back to the delivery cut.  For a detector this product is, up to sign, an
element of the stabilizer group of the input space: it is deterministic for
every input in $\mathcal K$.  The delivery cut lies in an idle pad of the
factory block.  So a detector that straddles it compares checks of the block
across the cut, and its records before the cut are those of the ideal
syndrome.  For a committed observable the product is a logical operator of the
delivered blocks times a Pauli on the other inputs.  In both cases it
commutes with $S$, so the flips preserve every detector value and every raw
logical parity.  By (P1) they change no committed register, hence no branch
selection.  Inductively, every controlled Clifford is selected by unchanged
registers, and $S'$ is a Pauli on unmeasured qubits times record flips times a
permutation of work registers that fixes every committed register.  Such an
operator commutes with $\Pi_y$.  This covers gauging measurements, whose
individual outcomes may anticommute with $S$: the flips of their records have
even parity on every detector and on the reported outcome.

Hence $\Gamma_y$ maps $\mathcal K$ into the code space of the delivered
blocks tensored with the inputs of $U_D'$, and
$\Gamma_y(|\overline{\omega_0}\rangle\otimes d)=\sum_k|\overline{\omega_k}\rangle
\otimes d_k$ for logical states $\omega_k$ and inputs $d_k$.  Put
$v_y=\sum_ks(\omega_k)\otimes r\otimes d_k$.  Then
\begin{equation*}
 \begin{aligned}
 Uv_y&=U_D'\Gamma_y\bigl(|\overline{\omega_0}\rangle\otimes d\bigr)\otimes|j\rangle
 =\Pi_yU|{\rm in}\rangle,\\
 \|v_y\|^2&=\bigl\|\Gamma_y(|\overline{\omega_0}\rangle\otimes d)\bigr\|^2
 =\Pr\nolimits_{\rm id}(y),
 \end{aligned}
\end{equation*}
so $Uv_y$ has vanishing detector values, $v_y\in\mathcal S_0$, as is
$|{\rm in}\rangle$, and both lie in the span on which (A30) holds.

\emph{Conclusion.}  The committed output registers commute with every
$\mathcal A_{\mathcal E}$ and every $\mathcal C_{\mathcal E}$, which they
control or leave alone, and with every $\widetilde P_{\mathcal E}$ by
Proposition~\ref{prop:consistency}(iv).  Hence, by (A29),
Proposition~\ref{prop:consistency}(iv) and (A30),
\begin{equation*}
 \begin{aligned}
 \Pi_yW(|{\rm in}\rangle\otimes|\xi\rangle)
 &=\sum_{\mathcal E}\mathcal A_{\mathcal E}\widetilde P_{\mathcal E}
  \mathcal C_{\mathcal E}\,\Pi_yU|{\rm in}\rangle\otimes|\xi\rangle\\
 &=\sum_{\mathcal E}\mathcal A_{\mathcal E}\widetilde P_{\mathcal E}
  \mathcal C_{\mathcal E}\,Uv_y\otimes|\xi\rangle
 =W(v_y\otimes|\xi\rangle).
 \end{aligned}
\end{equation*}
Since $W$ is an isometry, the squared norm is $\|v_y\|^2=\Pr\nolimits_{\rm id}(y)$.
\end{proof}

The proof never compares the run with a classical mixture over fault sets.
Interference between patterns that lead to the same record is allowed.  The
identity $\Pi_yW|{\rm in}\rangle=Wv_y$ transfers the ideal Born weight through
the isometry $W$.

\begin{theorem}[Universal theorem under local-stochastic quantum noise]
\label{thm:A24q}
Theorem~\ref{thm:A24} holds under the noise model (A1q), with the same space
and depth bounds and with modified constants $p_{\rm th}$, $c$ and $f_{\min}$.
It covers Pauli faults whose labels depend on the classical history, and
Pauli faults at adaptively chosen locations when every location is faulty with
probability at most $p$ conditional on everything before it: the classical
history and all earlier choices of the noise, including which earlier
locations are faulty.
\end{theorem}
\begin{proof}
Let $\mathcal G$ be the set of $L\in G_L$ for which no final-level run that
the data path consumes on some branch is defective.  It depends on $L$
alone, and every $L\in\mathcal G$ satisfies the hypotheses of
Lemma~\ref{lem:born}.  For $L\in\mathcal G$ the run outputs $y$ with
probability exactly $\Pr\nolimits_{\rm id}(y)$.  So the output distribution
is the ideal one with weight $\Pr[L\in\mathcal G]$ plus another distribution,
and its total variation distance from the ideal one is at most
$\Pr[L\notin\mathcal G]$.  By Proposition~\ref{prop:consistency}(iii),
$\Pr[G_L^c]\leq4M(p/p_\star)^{f_\star/4}$, and
$\Pr[B(L)\supseteq A\mid G_L]\leq(2q_{\rm inj})^{|A|}$ when
$\Pr[G_L^c]\leq1/2$.  The union bound in the proof of Lemma~\ref{lem:A7} uses
only this inequality.  So each potential final resource, consumed or not,
is defective with probability at most $q_\ell$ given $G_L$, with $q_\ell$
from (A8) and $q_0\leq2q_{\rm inj}\leq C_{\rm inj}p$.  The union bound over
the at most $c_{\rm res}WT$ potential final resources, with the parameter
choices and estimates of the proof of Theorem~\ref{thm:A24}, then gives
$\Pr[L\notin\mathcal G]\leq\varepsilon$, with $z$ computed from the enlarged
label sets.  The space and depth bounds do not involve the noise model.
\end{proof}

The last step of the proof of Theorem~\ref{thm:A24} uses that the fault set is
drawn independently of the ideal measurement randomness.  Lemma~\ref{lem:born}
does not use this, but (A1q) still draws the location set $L$ before the run,
so the relaxation covers two cases.  First, it covers Pauli faults whose
labels depend on the classical history.  Second, it covers adaptively chosen
locations under the sequential condition $\Pr[l\in F\mid\text{everything
before }l]\leq p$, where everything before $l$ includes the earlier fault
events and the randomness of the noise.  To see this, take independent
uniform variables $u_l$, and let $l$ be faulty when $u_l\leq c_l$, where
$c_l\leq p$ is this conditional probability.  Then $L=\{l:u_l\leq p\}$ obeys
(A1q) and contains $F$, and the operation at $l\in L$ depends only on $u_l$,
which is placed in $E$, and on the past.  The unconditional bound (A1) alone
does not bring such noise into the form (A1q) when the set of faulty locations
depends on the history.  Whether Theorem~\ref{thm:A24} itself extends to that
case is not addressed here.  A location that is faulty exactly when earlier
ideal outcomes realize an event of probability $p$ satisfies (A1).  However,
any location set drawn before the run that covers it must contain it with
probability one, unless it also contains the measurements that define the
event.

\paragraph{Reductions.}
The remaining results reduce three physical noise classes to (A1) or (A1q).
They use the following counting lemma.

\begin{lemma}[Bounded spread]\label{lem:bounded-spread}
Let $L_e$ be a random set of events, each event $e$ carrying a set
$\mathrm{Sp}(e)$ of locations, with $\Pr[L_e\supseteq D]\leq p_e^{|D|}$ for
every set $D$ of events and $p_e\leq1$.  If $|\mathrm{Sp}(e)|\leq c_{\rm out}$
for every $e$ and every location lies in $\mathrm{Sp}(e)$ for at most
$c_{\rm in}$ events, then $L=\bigcup_{e\in L_e}\mathrm{Sp}(e)$ obeys
\begin{equation}
 \Pr[L\supseteq A]\leq\bigl(c_{\rm in}\,p_e^{1/c_{\rm out}}\bigr)^{|A|}.  \tag{A31}
\end{equation}
If random sets $L_0$ and $L_1$ on one probability space obey (A1q) with
parameters $p_0$ and $p_1$, then $L_0\cup L_1$ obeys (A1q) with
$p=\sqrt{p_0}+\sqrt{p_1}$, without any independence assumption.  If, in
addition, $\Pr[L_0\supseteq A_0,\ L_1\supseteq A_1]\leq p_0^{|A_0|}p_1^{|A_1|}$
for all sets $A_0$ and $A_1$ (for example, if $L_0$ and $L_1$ are
independent), then $L_0\cup L_1$ obeys (A1q) with $p=p_0+p_1$.
\end{lemma}
\begin{proof}
If $L\supseteq A$, choose for every $a\in A$ an event $e(a)\in L_e$ with
$a\in\mathrm{Sp}(e(a))$.  The set $D=e(A)\subseteq L_e$ has
$|D|\geq|A|/c_{\rm out}$, and there are at most $c_{\rm in}^{|A|}$ maps
$a\mapsto e(a)$; a union bound gives (A31).  For the union,
$\Pr[L_0\cup L_1\supseteq A]\leq\sum_{A_0\subseteq A}
\min\{p_0^{|A_0|},p_1^{|A\setminus A_0|}\}
\leq\sum_{A_0\subseteq A}p_0^{|A_0|/2}p_1^{|A\setminus A_0|/2}
=(\sqrt{p_0}+\sqrt{p_1})^{|A|}$.  Under the joint bound the minimum is replaced
by the product $p_0^{|A_0|}p_1^{|A\setminus A_0|}$, and the sum is
$(p_0+p_1)^{|A|}$.  Without a joint bound the square root cannot be removed.
For $A=\{a,b\}$ let $(L_0,L_1)$ equal $(\{a\},\{b\})$ or $(\{b\},\{a\})$, each
with probability $q$, and $(\emptyset,\emptyset)$ otherwise.  Both sets obey
(A1q) with parameter $q$, while $\Pr[L_0\cup L_1\supseteq A]=2q$, which exceeds $(4q)^{|A|}=16q^2$ for $q<1/8$.
\end{proof}

\begin{proposition}[Pauli dressing of Markovian noise]\label{prop:twirl}
In the dressed compilation the controller draws, independently for every
location $l$, a uniformly random Pauli $Q_l$ on the qubits of $l$ and keeps a
Pauli frame $F$.  A gate or idle location applies $U_lQ_l$ and updates
$F\mapsto U_lQ_lFU_l^\dagger$; a preparation applies $Q_l$ after the
preparation and sets the frame of its qubit to $Q_l$; a measurement applies
$Q_l$ before measuring and reports the outcome flipped when $Q_lF$
anticommutes with the measured Pauli; measured qubits are afterwards reset or
discarded.  At a raw-resource preparation the controller also draws a uniform
bit $b_l$ and applies $W_R^{b_l}Q_l$ after preparing, with
$W_A=e^{-i\pi/4}SX$ for $|A\rangle$ and $W_Y=Y$ for $|Y\rangle$, and records
$W_R^{b_l}Q_lW_R^{-b_l}$ as the frame.  Assume Markovian dressing-independent
noise: the dressed operation at $l$ is implemented as its ideal operation
followed by a channel $\Lambda_l$ on the qubits of $l$ (for a measurement,
preceded by it, after $Q_l$), and a raw-resource preparation outputs an
arbitrary state $\sigma_l$ before its dressing; $\Lambda_l$ and $\sigma_l$ do
not depend on $Q_l$ or $b_l$, and channels of distinct locations are composed
in circuit order without shared memory.  Then the frame-corrected dressed run,
averaged over the dressing, has the joint distribution of records and the
output state of the undressed circuit in which every location is followed
(preceded, for a measurement) by the Pauli channel
\begin{equation*}
 \begin{aligned}
 \mathcal T(\Lambda_l)(\rho)&=\sum_P\chi_l(P)\,P\rho P^\dagger,\\
 \chi_l(P)&=\frac{1}{d_l^2}\sum_k|\mathrm{tr}(P^\dagger K_{l,k})|^2,
 \end{aligned}
\end{equation*}
with Kraus operators $K_{l,k}$ of $\Lambda_l$ and $d_l$ the dimension of the
qubits of $l$, and every raw resource is $P|R\rangle$ for a random Pauli $P$
with $\Pr[P\neq I]\leq\epsilon_l+1-\chi_l(I)$, $\epsilon_l=1-\langle
R|\sigma_l|R\rangle$, independently over locations.  This is the model (A1)
with $p=\max_l\{1-F_e(\Lambda_l)+\epsilon_l\}$, where
$F_e(\Lambda_l)=\chi_l(I)$ is the entanglement fidelity and $\epsilon_l=0$
away from raw preparations.  If the channels instead act jointly on fixed
groups of at most $c_g$ locations of one layer, with group channels
$\Lambda_g$ that do not depend on the dressing, the dressed run is the model
(A1) with $p=\max_g(1-F_e(\Lambda_g)+\sum_{l\in g}\epsilon_l)^{1/c_g}$.
\end{proposition}
\begin{proof}
At a gate the corrected state after $l$ is
$R\Lambda_l(U_lQ_lF\rho FQ_lU_l^\dagger)R$ with $R=U_lQ_lFU_l^\dagger$, where
$\rho$ is the corrected state before $l$.  Because $Q_l$ is uniform and
independent of $F$, $Q_lF$ is uniform, so the average over $Q_l$ is
$\mathcal T(\Lambda_l)(U_l\rho U_l^\dagger)$.  The identity weight
$\chi_l(I)$ is the overlap of the Choi state of $\Lambda_l$ with the maximally
entangled state, which is $F_e(\Lambda_l)$.  A preparation is the case of an
ideal state $\rho_0$ and $U_l=I$.  At a measurement the reported outcome is
$r$ with probability
$d_l^{-2}\sum_Q\mathrm{tr}[\Pi_{r\oplus x(Q)}\Lambda_l(Q\rho Q)]
=\mathrm{tr}[\Pi_r\,\mathcal T(\Lambda_l)(\rho)]$, where $x(Q)$ marks
anticommutation with the measured Pauli and $\Pi_{r\oplus x(Q)}=Q\Pi_rQ$.  At
a raw preparation the average over $Q_l$ gives
$\mathcal T(\Lambda_l)(W^{b}\sigma_lW^{-b})$.  The average over $b$ replaces
$\sigma_l$ by $(1-\epsilon_l)|R\rangle\langle R|+\epsilon_lZ|R\rangle\langle
R|Z$, because $W_R$ has eigenvalue $+1$ on $|R\rangle$ and $-1$ on
$Z|R\rangle$.  Induction over the locations in circuit order, with the frame
a known Pauli, gives the claim.  Independence of the dressing and of the
channels gives $\Pr[F\supseteq A]\leq\prod_{l\in A}(1-\chi_l(I)+\epsilon_l)$.
For groups the same average gives a Pauli channel on each group, independent
over groups.  A set $A$ of locations meets at least $|A|/c_g$ groups, each of
which must apply a nonidentity Pauli.
\end{proof}

\begin{corollary}[Leakage with leakage-reduction units]\label{cor:leakage}
Let every qubit be a system $\mathbb C^2\oplus\mathcal H_{\rm lk}$ and every
location act on at most two qubits.  Suppose
the compiled circuit contains a leakage-reduction unit (LRU) on every qubit
among every $k_L$ consecutive locations acting on it, and that with these
units it satisfies the hypotheses of Theorem~\ref{thm:A24}.  Let the noise be
described by a random set $L_0$ of locations and a random set $L_d$ of
leakage events, pairs $(l,q)$ of a location and one of its qubits, with
$\Pr[L_0\supseteq A]\leq p^{|A|}$ and $\Pr[L_d\supseteq D]\leq p_L^{|D|}$.
Assume that, conditional on $L_0$ and $L_d$, a qubit $q$ leaves $\mathbb C^2$
only at an event $(l,q)$ and returns to it at the first LRU on $q$ after
$l$ unless that LRU is the location of a further event $(l',q)$; that a
location outside $L_0$ which acts only on unleaked qubits and is not the
location of an event performs its ideal operation; and that all other
locations act arbitrarily, jointly with $E$ and the leaked levels.  Then the
noise obeys (A1q) with
\begin{equation*}
 p_{\rm eff}=\sqrt p+\sqrt{p_1},\qquad
 p_1=2(k_L+1)\,p_L^{1/(k_L+1)},
\end{equation*}
and Theorem~\ref{thm:A24q} applies for $p_{\rm eff}<p_{\rm th}$.  If
$\Pr[L_0\supseteq A,\ L_d\supseteq D]\leq p^{|A|}p_L^{|D|}$ for all $A$ and
$D$ (for example, if $L_0$ and $L_d$ are independent), the same holds with
$p_{\rm eff}=p+p_1$.
\end{corollary}
\begin{proof}
Embed $\mathbb C^2\oplus\mathcal H_{\rm lk}$ in $\mathbb C^2\otimes(\mathbb
C\oplus\mathcal H_{\rm lk})$ by $|c\rangle\mapsto|c\rangle|0\rangle$ and
$|j\rangle\mapsto|0\rangle|j\rangle$, and include the second factors of all
qubits in $E$.  Let $\mathrm{Sp}(l,q)$ be $l$ together with the locations that
act on $q$ after $l$, up to and including the first LRU on $q$ after $l$.  A
qubit that is leaked at a location $m$ was leaked by an event $(l,q)$ with
$m\in\mathrm{Sp}(l,q)$, possibly through a chain of events at failed LRUs.  So
every location outside $L=L_0\cup\bigcup_{e\in L_d}\mathrm{Sp}(e)$ performs its
ideal operation on unleaked qubits, while the locations of $L$ act
arbitrarily on their qubits and $E$.  This is the form of
Definition~\ref{def:lsq-noise}.  Each $\mathrm{Sp}(e)$ has at most $k_L+1$
locations.  A location $m$ lies in $\mathrm{Sp}(l,q)$ only if $q$ is one of its
at most two qubits and $l$ is $m$ or one of the locations on $q$ from the last
LRU on $q$ before $m$ onwards.  So at most $2(k_L+1)$ events cover $m$.
Lemma~\ref{lem:bounded-spread} gives the bound.  Under the joint bound, the
union bound over the maps $a\mapsto e(a)$ in the proof of (A31) gives
$\Pr[L_0\supseteq A_0,\ L_1\supseteq A_1]\leq p^{|A_0|}p_1^{|A_1|}$ for
$L_1=\bigcup_{e\in L_d}\mathrm{Sp}(e)$, and the second part of
Lemma~\ref{lem:bounded-spread} gives $p_{\rm eff}=p+p_1$.
\end{proof}

The hypothesis on the LRU-augmented circuit is an assumption about the
compiled schedule, as in the concatenated setting \cite{AliferisTerhalLeakage}.
An LRU is a circuit element designed to return a leaked qubit to the two levels that form the qubit.  An LRU realized as a
SWAP with a freshly reset neighbor is a bounded-depth nearest-neighbor
Clifford circuit with a preparation.  It therefore stays within the template
class of Sec.~\ref{sec:catalog}.  The distance and separation constants of an
augmented schedule, however, have not been computed here.

\begin{corollary}[Faults of bounded duration]\label{cor:persistent}
Suppose that every location acts on at most two qubits, that every qubit
takes part in at most one location per time step, and that, in addition
to a random set $L_0$ obeying (A1q) with parameter
$p$, there is a random set $L_p$ of onset locations with
$\Pr[L_p\supseteq D]\leq p_{\rm tr}^{|D|}$, and that conditional on $L_0$ and
$L_p$ every location that acts on a qubit of an onset $l\in L_p$ within the
$k_p$ time steps starting at the time of $l$ may act arbitrarily, jointly with
$E$, while every other location outside $L_0$ acts ideally.  Then the noise
obeys (A1q) with
$p_{\rm eff}=\sqrt p+\sqrt{p_2}$ and $p_2=2k_p\,p_{\rm tr}^{1/(2k_p)}$, and with
$p_{\rm eff}=p+p_2$ if $\Pr[L_0\supseteq A,\ L_p\supseteq D]\leq
p^{|A|}p_{\rm tr}^{|D|}$ for all $A$ and $D$ (by the argument at the end of
the proof of Corollary~\ref{cor:leakage}).
\end{corollary}
\begin{proof}
Each qubit takes part in at most one location per time step, and a location
acts on at most two qubits.  So the set of locations affected by an onset has
at most $2k_p$ elements, and a location is affected by at most $2k_p$ onsets.
Lemma~\ref{lem:bounded-spread} gives the bound.
\end{proof}

Without a joint bound the condition $p_{\rm eff}<p_{\rm th}$ requires
$p<p_{\rm th}^2$; for $p\leq p_{\rm th}^2/4$ it holds when
$p_{\rm tr}<\bigl(p_{\rm th}^2/(8k_p)\bigr)^{2k_p}$.  Under the joint bound and
for $p\leq p_{\rm th}/2$ it holds when
$p_{\rm tr}<\bigl(p_{\rm th}/(4k_p)\bigr)^{2k_p}$.  Either threshold decreases
exponentially with the duration.  This is a sufficient condition obtained by
charging every affected location separately.  Faults whose duration grows
with the computation are not covered.

\paragraph{Hypotheses and the hardware runs.}
Proposition~\ref{prop:twirl} is a sufficient condition for the proof.  It is
not a claim that dressing lowers the error of a given device.  On
\texttt{ibm\_fez}, Pauli twirling of gates and measurements raised the error
of the compressed grid B by a factor \hwTwB{}
(Sec.~\ref{sec:hardware-compressed}).  So the excess there is not a coherent
error that twirling removes, and those runs do not test the hypothesis of
dressing-independent noise.  The faults that limit the repeated-round runs on
\texttt{ibm\_kingston} repeat the same wrong outcome in successive rounds
(Sec.~\ref{sec:hardware-followup}).  The error falls by a factor of only about
\hwHerPerRound{} per added round up to four rounds.  Those runs used no
twirling, and the duration of the faults was not measured.  It is therefore
not known whether these faults satisfy the hypothesis of
Corollary~\ref{cor:persistent}, and with which $k_p$.

\paragraph{Not covered.}
Theorem~\ref{thm:A24q} and its corollaries do not cover four kinds of noise.
The first is Markovian coherent or nonunital noise without dressing.  It is
not of the form (A1q) and would require an operator-norm fault-path
expansion.  The second is noise with correlations whose joint law is not
dominated as in (A1q), for example with slowly decaying correlations in time
or space.  The third is leakage without LRUs, or with an LRU placement whose
augmented schedule has not been verified.  The fourth is faults whose
duration grows with the computation.

\paragraph{Checks.}
The script \texttt{noise\_reduction\_check.py} checks the identities used
above.  The first test takes a CNOT followed by a random gate-independent
coherent and amplitude-damping channel.  For this gate the frame-corrected
dressed average equals the Pauli twirl applied after the ideal gate to within
$\NrDressDev$.  The identity weight of the average equals the entanglement
fidelity, and its Pauli transfer matrix is diagonal.  The raw-resource
symmetrization reproduces
$(1-\epsilon)|R\rangle\langle R|+\epsilon Z|R\rangle\langle R|Z$ for random
states to within $\NrSymDev$ for both $|A\rangle$ and $|Y\rangle$.  The
reported-outcome POVM of a dressed noisy measurement has off-diagonal entries
below $\NrMeasOff$.  Exact enumeration of ten locations with events of
probability $0.2$ and spread three gives at most $\NrSpreadRatio$ times the
bound (A31).  The last test uses a repetition-code circuit with three data
qubits, two ancillas, two rounds and $\NrLocs$ locations.  In it, every qubit
of every location undergoes a rotation $e^{-i\theta X/2}$ with
$\theta=\NrTheta$ and amplitude damping with $\gamma=\NrGamma$ (before a
measurement, after every other operation).  We average the dressed circuit
over $\NrSamples$ dressings, with exact branching over outcomes for each
dressing.  This average differs from the exact Pauli-twirled circuit by total
variation $\NrTVDressed$ over all records, against $\NrTVFloor$ between two
independent halves of the dressing sample.  The undressed circuit differs from
the twirled circuit by $\NrTVRaw$.  The logical failure rates are $\NrFailPauli\%$ (twirled),
$\NrFailDressed\pm\NrFailDressedSE\%$ (dressed) and $\NrFailRaw\%$
(undressed).  The coherent part of the noise thus changes the failure rate
when it is not dressed, so the undressed circuit is not described by the
twirled model.

\subsection{Geometric fault distance}
\label{sec:geometric-distance}

The distance bounds of Table~\ref{tab:distance-ledger} count faults.  The
polynomial-time decoder of Sec.~\ref{sec:poly-decoding} controls the
geometric size of the residual it leaves, not its cardinality.  It therefore
needs lower bounds on how far a harmful fault set must extend.  This
subsection derives them from Theorem~\ref{thm:slab-resolved}.  Throughout, we
assign points to faults and qubits as follows.  A mechanism carries the
lattice site and the round assigned in the proof of
Lemma~\ref{lem:ball-growth}.  A data or edge qubit carries its edge midpoint,
and a record fault carries the site of its check.  The \emph{extent}
$\mathrm{ext}(X)$ of a set $X$ of such points is the larger of two numbers:
the $\ell_\infty$ diameter of its spatial points and its span in rounds.

\begin{lemma}[Geometric distance of a block]\label{lem:geo-block}
Let a block of the explicit realization occupy $0\le x\le L_x$,
$0\le z\le L_z$, and put $\Lambda=\min\{L_x,L_z-1\}$.  Every nontrivial
logical operator $P$ of the block satisfies $\mathrm{ext}(\mathrm{supp}\,P)\ge
\Lambda$.  More precisely, if the $X$ part of $P$ is a nontrivial logical,
then $P$ acts on a qubit in every plane $x=x_0$, $0\le x_0\le L_x$; if its
$Z$ part is, then $P$ acts on a $z$-edge spanning $[z_0,z_0+1]$ for every
$0\le z_0<L_z$.  For the balanced good family
$c_{\rm geo}\sqrt d\le\Lambda\le C_{\rm geo}\sqrt d$ with constants
$0<c_{\rm geo}\le C_{\rm geo}$, uniform over the members with $d\geq d_0$
(finitely many smaller members are absorbed into the constants).
\end{lemma}
\begin{proof}
The code is CSS, so $P=X(a)Z(b)$ with both factors in the normalizer, and $P$
is nontrivial exactly when one of them is.  Suppose $X(a)$ is a nontrivial
logical.  It anticommutes with some pure-$Z$ logical class, and commutation
with a normalizer element does not depend on the representative.  By
Theorem~\ref{thm:slab-resolved}(4) the class has a representative in the
plane $x=x_0$ for every $0\le x_0\le L_x$.  If $a$ missed that plane, $X(a)$
would commute with it.  So $a$ meets the planes $x=0$ and $x=L_x$, and the
$x$-extent of $\mathrm{supp}\,P$ is at least $L_x$.  If $Z(b)$ is a
nontrivial logical, the same argument with the single-layer $X$
representatives of Theorem~\ref{thm:slab-resolved}(4) shows that $b$ meets
the layers $[0,1]$ and $[L_z-1,L_z]$.  The $z$-edge midpoints of these layers
are $L_z-1$ apart.  In the explicit realization $L_x=s(m_Z+1)$ and
$L_z=s(m_X+1)$ for spacing $s$ and $m_X,m_Z$ input checks.  For a balanced
good family both are $\Theta(N)$, while $d=\Theta(N^2)$, which gives the last
statement, in both directions.
\end{proof}

The bound is attained.  On the blocks of Table~\ref{tab:geo-check},
\texttt{geometric\_\allowbreak distance\_\allowbreak check.py} finds by exact
region tests that the least side of an axis-parallel cube containing a
nontrivial logical equals $\Lambda$.

\begin{lemma}[Geometric distance under local gauging]\label{lem:geo-deformed}
In the setting of Theorem~\ref{thm:local-gauging} without a bare injection
qubit, let every port lie within $\ell_\infty$ distance $r_{\rm p}$ of its
data qubit, let $h\le1$ be the spacing of the refined grid, and let
$\Lambda_{\min}$ be the least $\Lambda$ of the participating blocks.  Every
nontrivial logical operator of the deformed code has extent at least
$\Lambda_{\min}-2r_{\rm p}-h$.  For a courier pair, every logical operator
whose class lies outside the group $\mathcal Q_1$ of
Lemma~\ref{lem:encoded-port-quotient} has extent at least
$\Lambda_{\rm large}-2r_{\rm p}-h$.  With a bare injection qubit the deformed
code has distance one and no geometric bound is claimed.
\end{lemma}
\begin{proof}
Let $L'$ be such an operator, contained in an axis-parallel cube $Q$ of side
$\ell<\Lambda_{\min}-2r_{\rm p}-h$, and let $Q'$ be the concentric cube of side
$\ell+h$.  A grid edge whose midpoint lies in $Q$ has both endpoints in $Q'$.
The grid box spans the participating blocks, so its $x$- and $z$-sides are at
least $\Lambda_{\min}>\ell+h$.  On both axes there are therefore grid
coordinates outside the projection of $Q'$.  The grid with the vertices in
$Q'$ removed is connected.  A remaining vertex has a coordinate outside the
projection of $Q'$, so it lies on a coordinate plane of the box that misses
$Q'$.  Planes normal to $x$ and to $z$ that miss $Q'$ exist.  Any two such
planes of different orientation meet in a line that misses $Q'$, and a plane
normal to $y$ that misses $Q'$ meets every plane normal to $x$.

Consider first a logical of the gauged type, written as in
Proposition~\ref{prop:gauging-distance} as $L'=X(A)X(F)$ with $F=\delta T$.
No edge of $F$ joins two vertices outside $Q'$.  So $T\setminus Q'$ is a
union of components of the remaining grid and is either empty or everything
outside $Q'$.  Replacing $T$ by its complement if necessary, which exchanges
the two reductions $L''$ and $L''\overline P$, we may take $T\subseteq Q'$.
The reduction is then supported on $A$ and on the data qubits of the ports in
$T$, all within $r_{\rm p}$ of $Q'$.  It is a logical operator of the block
code that is not a stabilizer (the proof of
Proposition~\ref{prop:gauging-distance}).  So it has a nontrivial restriction
to some block, whose extent is at most $\ell+h+2r_{\rm p}<\Lambda_{\min}$,
contradicting Lemma~\ref{lem:geo-block}.  Every participating block is a
block of the explicit realization, since no bare qubit takes part.  For a
logical of the other type, $L'=Z(B)Z(F)$, the factor $Z(B)$ is a nontrivial
logical of the block code supported in $Q$, again a contradiction.  Mixed
operators split into pure parts.  For a courier pair the same steps apply to
the reductions of Lemma~\ref{lem:encoded-port-quotient}: a class outside
$\mathcal Q_1$ has a reduction whose part on the larger block is a nontrivial
logical of that block, of extent at least $\Lambda_{\rm large}$.
\end{proof}

For the spanning grid box the exact tests give a least cube side equal to
$\Lambda$ itself, for one block at $s=2,3$ and for two blocks at $s=2$
(Table~\ref{tab:geo-check}).  The hypothesis that the grid box spans the
blocks is needed.  The planar grids of Sec.~\ref{sec:two-block} cover only
the port slab.  They admit a deformed logical that cuts the grid across its
width.  At $s=3$ this logical fits in a cube of side
\GeoPlanarCubeSthree{} against $\Lambda=\GeoPlanarLambdaSthree{}$, below the
spanning-box bound \GeoPlanarBoundSthree{} (Table~\ref{tab:geo-check}).  Its
weight still meets the distance $d$.  So the planar grid preserves the fault
distance but not the geometric one.

\begin{proposition}[Geometric distance ledger]\label{prop:geo-ledger}
For a block $B_k$ (data, factory, or courier block $B_j$) write $\Lambda_k$
for its geometric distance $\min\{L_x,L_z-1\}$ (Lemma~\ref{lem:geo-block}),
with $\Lambda$ for data and factory blocks, and for a gauging rectangle $g$
write $\widetilde\Lambda_g=\Lambda_{\min}(g)-2r_{\rm p}-h$ for the bound of
Lemma~\ref{lem:geo-deformed}.  Assume
\begin{enumerate}
\item[(H1)] $\Lambda_k\geq4r_{\rm p}+2h$ and $R_k\geq\max\{3\tau,8\}$ for every block, and
\item[(H2)] $\Lambda_{k'}\geq c_\Lambda\Lambda_k$ whenever $d_{k'}\geq d_k$,
for a constant $0<c_\Lambda\le1$.
\end{enumerate}
Then every bound of Table~\ref{tab:distance-ledger} holds with the fault count
replaced by the extent and each distance by its geometric counterpart.  For a
detector-trivial phenomenological fault vector or component $C$ with the
nonzero effect named in each item:
\begin{enumerate}
\item[(G1)] \emph{gauging rectangle} (Proposition~\ref{prop:slice-bound},
Lemma~\ref{lem:relative-rectangle-distance}) with $R_g$ deformed rounds
($R_g=R$ for data and factory blocks, $R_g=R_j$ for courier stage $j$):
$\mathrm{ext}(C)\geq\min\{\widetilde\Lambda_g,\Lambda_{\min}(g),R_g-1\}$;
\emph{idle memory, encoded birth, protected readout} of a block $B_k$:
$\mathrm{ext}(C)\geq\Lambda_k$; with $X$ and $Z$ exchanged for the gauging
of $Z$-type logicals;
\item[(G2)] \emph{padded composition}
(Theorem~\ref{thm:padded-protected-composition}): $\mathrm{ext}(C)$ is at
least the smallest (G1) bound of the rectangles involved or
$R_{\rm pad}-2\tau$;
\item[(G3)] \emph{encoded courier stage} $j<J$
(Lemma~\ref{lem:encoded-courier-distance}) and \emph{terminal stage}
(Lemma~\ref{lem:terminal-courier}):
$\mathrm{ext}(C)\geq c_{\rm s}\min\{\Lambda_\sigma,R_\sigma\}$ for
$\sigma=j$ or ${\rm term}$ ($\Lambda_{\rm term}=\Lambda_J$,
$R_{\rm term}=R_J$); a terminal-subchain component that misses
$N_{\iota,{\rm term}}$ has $\mathrm{ext}(C)\geq\Lambda$;
\item[(G4)] \emph{spectators at the terminal transfer}
(Lemma~\ref{lem:courier-spectators}), effect nonzero modulo
$\mathcal R_{\rm term}$: $\mathrm{ext}(C)\geq c_{\rm s}\min\{\Lambda,R\}$;
\item[(G5)] \emph{earliest-stage charging}
(Lemma~\ref{lem:earliest-stage-charging}): a component that crosses a cut of
$B_k$ has $\mathrm{ext}(C)\geq\min\{\Lambda_k,\lfloor R_k/2\rfloor-1\}$ and pays
(G3) for the stage it is assigned to (nothing for the raw stage); otherwise
it is charged to its first stage $\sigma(C)$ with a nonzero change and pays
(G3) for $\sigma(C)$, with no bound when $\sigma(C)={\rm raw}$;
\item[(G6)] \emph{protected values} (items~1 and~2 of Theorem~\ref{thm:A16}):
$\mathrm{ext}(C)\geq c_{\rm s}\min\{\Lambda,R\}$;
\item[(G7)] \emph{witness classification} (Lemma~\ref{lem:witness-classification}), for a connected component $C$ with a nonzero effect on a committed value: in part~(a), if $C$ misses $A_\iota$ and its effect on the resource delivered at $\iota$ is nonzero, then $\mathrm{ext}(C)\ge c_{\rm g}\min\{\Lambda,R\}$; in part~(b),
\begin{equation}
 \begin{aligned}
 &\text{(P)}:\ \mathrm{ext}(C)\ge c_{\rm g}\min\{\Lambda,R\},\\
 &\text{(R)}:\ \mathrm{ext}(C)\ge c_{\rm g}\min\{\Lambda_\sigma,R_\sigma\}   \ \text{(anchored)},\\
  &\qquad\ \text{or anchored in }N_{\iota,{\rm raw}},\\
  &\qquad\ \text{or }\mathrm{ext}(C)\ge c_{\rm g}\min\{\Lambda,R\},
  \end{aligned}                                                           \tag{A15x}
\end{equation}
where ``anchored'' means anchored in a stage region $N_{\iota,\sigma}$,
$\sigma\neq{\rm raw}$, that $C$ meets, and the raw alternative carries no bound
because the raw anchor has constant volume; case (M) is unchanged: a connected set
meeting two site neighborhoods has
$\Gamma_{\rm un}$-diameter at least $\rho\geq R/\tau$.
\end{enumerate}
Here $c_{\rm s}=c_\Lambda/3$ and $c_{\rm g}=c_\Lambda/3$.  The raw stage keeps the
trivial bound: its anchor has constant volume, and its outcomes enter only the
frame of the traveling resource.  Hypothesis (H1) holds for all blocks once
$f\geq f_{\min}$ and the fixed courier starting distance $d_0$ is large
enough; (H2) holds for the balanced good family with
$c_\Lambda=c_{\rm geo}/C_{\rm geo}$ (Lemma~\ref{lem:geo-block}).
\end{proposition}
\begin{proof}
Two facts replace counting.  (F1) If $C$ contains a fault on every qubit of
the support of an operator $O$, the spatial points of $C$ include that
support, so $\mathrm{ext}(C)\geq\mathrm{ext}(\mathrm{supp}\,O)$.  (F2) If $C$
contains mechanisms in rounds $t$ and $t'$, then
$\mathrm{ext}(C)\geq|t-t'|$.  Each item below follows the proof of the cited
fault-count result step by step; only the steps that count faults change.  By
(H1), $\widetilde\Lambda_g\geq\Lambda_{\min}(g)/2$,
$R_k-1\geq R_k/2$ and $R_k-2\tau\geq R_k/3$.  Since $R_k\geq8$, also
$\lfloor R_k/2\rfloor-1\geq R_k/3$.

\emph{(G1).}  In the proof of Proposition~\ref{prop:slice-bound} the $X$-type
part of $C$ has a fault on every qubit of the deformed logical
$O=E_{\rm d}X(\delta T)$, which is nontrivial when the part has a nonzero
effect.  By (F1) and Lemma~\ref{lem:geo-deformed}, $\mathrm{ext}(C)\geq
\widetilde\Lambda_g$.  The $Z$-type part has a nonzero effect only in three
ways.  In the first, $E_{\rm d}$ is a nontrivial $Z$ logical of the block code
with a fault on every qubit of its support.  In the second, every one of the
$R_g$ deformed rounds contains a record fault.  In the third, $Z(B)$ at a
round $t^\ast$ is a nontrivial $Z$ logical with a fault on
every qubit of $B$.  Consider the code of several disjoint blocks, whose
stabilizer group is the product of the block stabilizer groups.  A nontrivial
logical of this code restricts to a nontrivial logical of at least one block,
because the checks act on each block separately.  By (F1) and
Lemma~\ref{lem:geo-block}, the first and third ways give
$\mathrm{ext}(C)\geq\Lambda_{\min}(g)$, and by (F2) the second gives
$\mathrm{ext}(C)\geq R_g-1$.  For idle memory ($R_g=0$) the two end-slice
operators are nontrivial logicals of the block, so $\mathrm{ext}(C)\geq
\Lambda_k$.  Lemma~\ref{lem:relative-rectangle-distance} subtracts a
fault-free propagation, which leaves the fault vector and hence its extent
unchanged.  Its birth and readout cases use the same end-slice operators (a
nontrivial logical of $B_k$ with a fault on every qubit), so they give
$\Lambda_k$.

\emph{(G2).}  The proof of Theorem~\ref{thm:padded-protected-composition}
uses $|C|$ once, to bound the temporal span of $C$ by
$\tau(|C|-1)\leq R_{\rm pad}-2\tau$.  If the span of $C$ exceeds
$R_{\rm pad}-2\tau$, then $\mathrm{ext}(C)>R_{\rm pad}-2\tau$ by (F2).
Otherwise every later step applies as written.  By
Lemma~\ref{lem:primitive-paths}(c) a path between the regions of two
primitives joins rounds at least $R_{\rm pad}$ apart, so $C$ meets at most one
active primitive.  Each flanking pad keeps $2\tau$ rounds free of $C$.
Lemmas~\ref{lem:rectangle-restriction} and~\ref{lem:contained-cut} make $C$,
with the same mechanisms, a contained relative rectangle solution with its
nonzero global effect.  (G1) then bounds $\mathrm{ext}(C)$.

\emph{(G3), encoded stage.}  The proof of
Lemma~\ref{lem:encoded-courier-distance} encloses $C$ in a macro-rectangle and
applies Theorem~\ref{thm:padded-protected-composition}.  The macro-rectangle
is made of the birth and idle memory of $B_{j+1}$, the two-block gauging
rectangle of $Z_{B_j}Z_{B_{j+1}}$ with $R_j$ rounds, and the readout and
discard of $B_j$, with paddings $R_j$ and $R_{j+1}\geq R_j$.  By (G1) and (G2),
$\mathrm{ext}(C)\geq\min\{\Lambda_{j+1},\widetilde\Lambda_g,\Lambda_{\min}(g),
R_j-1,\Lambda_j,R_j-2\tau\}$ with $\Lambda_{\min}(g)=\min\{\Lambda_j,
\Lambda_{j+1}\}\geq c_\Lambda\Lambda_j$ by (H2), since $d_{j+1}>d_j$.  With
(H1) this is at least $(c_\Lambda/3)\min\{\Lambda_j,R_j\}$.
\emph{Terminal stage.}  The proof of Lemma~\ref{lem:terminal-courier} uses the
courier-pair gauging rectangle of $\overline Z_J\overline Z_t$ on
$B_J\otimes F$ with $R\geq R_J$ rounds, the readout of $\overline X_J$, and
idle memory of $F$.  Its $X$-type end-slice operator is a nontrivial deformed
logical, of extent at least $\min\{\Lambda_J,\Lambda\}-2r_{\rm p}-h$ by
Lemma~\ref{lem:geo-deformed}.  Its $Z$-type end-slice operators are
nontrivial logicals of $B_J$ or of $F$, of extent at least
$\min\{\Lambda_J,\Lambda\}$.  A chain of record faults spans
$R-1\geq R_J-1$ rounds.  A flip of the $\overline X_J$ readout needs a
nontrivial $Z$ logical of $B_J$, of extent $\Lambda_J$.  A logical error of
slot $t$ in the idle memory of $F$ has extent $\Lambda$.  With the paddings
$R_J$ and $R$ and (H2) ($d\geq d_J$),
$\mathrm{ext}(C)\geq(c_\Lambda/3)\min\{\Lambda_J,R_J\}$.  The second statement
of that lemma places $C$ in a single pad by an argument about edges and
rounds that does not count faults.  Then $C$ is a contained idle component of
$F$, and (G1) gives $\mathrm{ext}(C)\geq\Lambda$.

\emph{(G4).}  In the proof of Lemma~\ref{lem:courier-spectators}, if the span
of $C$ is at least $R-2\tau$, the claim follows from (F2).  Otherwise the span
is below $R$, which is all the proof uses to exclude other primitives on $F$.
The restriction to the terminal subchain is then a subset of $C$ with the same
nonzero effect modulo $\mathcal R_{\rm term}$.  Its end-slice operator of the
gauged type has class outside $\mathcal Q_1$ and extent at least
$\Lambda-2r_{\rm p}-h$ by the courier-pair statement of
Lemma~\ref{lem:geo-deformed} ($\Lambda_{\rm large}=\Lambda$).  The other
end-slice operator is a nontrivial logical of $F$, of extent at least
$\Lambda$.  Each has a fault on every qubit of its support, so (F1) gives
$\mathrm{ext}(C)\geq\min\{\Lambda/2,R/3\}$.

\emph{(G5).}  In the proof of Lemma~\ref{lem:earliest-stage-charging}, a
component that crosses a cut and meets no primitive region is a contained idle
component of one block, so $\mathrm{ext}(C)\geq\Lambda_k$ by (G1).  One that
meets a primitive region contains a vertex in a window and a vertex in the
cut round or the round before it.  The cut lies at least $\lfloor
R_k/2\rfloor$ rounds from every window of $B_k$ by (I2), so
$\mathrm{ext}(C)\geq\lfloor R_k/2\rfloor-1$ by (F2).  This replaces the count
$|C|\geq(\lfloor R_k/2\rfloor-1)/\tau$.  The assignment of $C$ to a stage
does not use $|C|$.  For a cut of a courier block $B_k$ with $k\geq1$ the
assigned stage $\sigma=k-1$ has $\Lambda_\sigma\leq\Lambda_k/c_\Lambda$ by
(H2), since $d_k>d_{k-1}$, and $R_\sigma\leq R_k$ by the monotone choice
$R_j=d_j$.  A cut of $B_0$ is assigned to the raw stage, which needs no
bound.  For a cut of $F$ the assigned stage has
$\Lambda_{\sigma'}\leq\Lambda/c_\Lambda$ by (H2), since $d\geq d_{\sigma'}$,
and $R_{\sigma'}\leq R$.  In each case the component pays
$(c_\Lambda/3)\min\{\Lambda_\sigma,R_\sigma\}$.  A component that crosses no
cut lies in one stage subchain and pays (G3).

\emph{(G6).}  Items~1 and~2 of Theorem~\ref{thm:A16} combine
Lemma~\ref{lem:relative-rectangle-distance},
Theorem~\ref{thm:padded-protected-composition},
Lemma~\ref{lem:courier-spectators} and Lemma~\ref{lem:raw-quotient-distance}
by taking minima.  The first three have the geometric versions (G1), (G2),
(G4).  The proof of that theorem uses no other fault count, apart from the
circuit-to-phenomenological factor $c_1$ in its first paragraph.  The raw
boundary needs none: by (I3) the raw injection involves only the bare qubit
and the dedicated block $B_0$, whose logical qubits other than the traveling
slot are never read.  Its reported outcomes enter only the frame of the
traveling resource.  An effect on any other committed value that a component
inside $A_\iota$ can change is therefore the delivered resource of $\iota$,
apart from logicals of $F$ other than slot $t$.  Only the terminal transfer
reaches those logicals, and (G4) controls them.

\emph{(G7).}  The proof of Lemma~\ref{lem:witness-classification}(a) has four
cases.  The first is an effect on a logical of $F$ at an idle cut, bounded by
(G6).  The second is a component in one pad.  The third is a component that
crosses a cut of $F$ without meeting a primitive region; like the previous
one, it is a contained idle component of $F$ with
$\mathrm{ext}(C)\geq\Lambda$.  The fourth is a component that meets the
region of a primitive other than $T_\iota$.  The window of that primitive lies
at least $\lfloor R/2\rfloor$ rounds from the cut, so that
$\mathrm{ext}(C)\geq\lfloor R/2\rfloor-1$ by (F2).  In part (b) the three
cases are defined by the site neighborhoods that $C$ meets, not by its size.
Case (P) uses (a) and (G6).  Case (R) uses (a), (G6), (G4), and (G5) for the
anchored alternative.  Case (M) uses Lemma~\ref{lem:resource-separation},
which bounds path lengths in $\Gamma_{\rm un}$ and needs no change.  All
constants above are at least $c_\Lambda/3$.  Finally, the committed witness
(A10) of Lemma~\ref{lem:A9} is not used: the polynomial-time decoder replaces
it by the residual structure of Lemma~\ref{lem:hcd-sparse}.
\end{proof}

\begin{corollary}[Diameter of harmful residual components]\label{cor:geo-diameter}
For a stage region or site neighborhood $N$, which is defined by blocks, grids
and rounds, let $N^+$ be the set of circuit mechanisms on the same blocks and
grids at rounds within $L_*$ of those of $N$, where $L_*$ is the light-cone
bound of the proof of Proposition~\ref{prop:nn-extraction}.  There are constants
$c_{\rm D},C_{\rm D}>0$ with the following property.  Let $S$ be a set of
circuit mechanisms that is connected in $\Gamma_{\rm un}$, has zero available
syndrome and has a nonzero effect on a value committed at $t_j$, or that has
zero full syndrome and a nonzero effect on a logical qubit of a data or
factory block, evaluated at idle cuts placed around $S$.  Then one of the
following holds:
\begin{enumerate}
\item[(i)] $S$ reaches the availability boundary, and
$\mathrm{diam}_\delta S\ge(b-\tau)/(2r_{\rm det})$;
\item[(ii)] $S$ meets the enlarged neighborhoods $A_\iota^+$ and
$A_{\iota'}^+$ of two sites, and $\mathrm{diam}_\delta S\ge\rho-C_{\rm D}$;
\item[(iii)] $\mathrm{diam}_\delta S\ge c_{\rm D}\min\{\Lambda,R\}-C_{\rm D}$;
\item[(iv)] the effect is on the resources of a single site $\iota$ only, $S$
meets an enlarged stage region $N_{\iota,\sigma}^+$, and
$\mathrm{diam}_\delta S\ge c_{\rm D}\min\{\Lambda_\sigma,R_\sigma\}-C_{\rm D}$
(no bound for $\sigma={\rm raw}$).
\end{enumerate}
Moreover $|N_{\iota,\sigma}^+|\leq C_+|N_{\iota,\sigma}|$, and enlarged
neighborhoods of distinct sites are at $\delta$-distance at least
$\rho-C_{\rm D}$.
\end{corollary}
\begin{proof}
\emph{Conventions.}  Here $\delta$ is the shortest-path metric of $\Gamma^+$ on
circuit mechanisms and detectors.  Mechanisms adjacent in $\Gamma_{\rm un}$
are at $\delta$-distance at most $2$, and $\delta$ dominates the distance of
$\Gamma_{\rm un}$.  The graph $\Gamma_{\rm un}$ is the union graph of the
circuit, built from the rows of $D^{\rm loc}$.
Lemmas~\ref{lem:primitive-paths} and~\ref{lem:resource-separation} are
statements about it and use only (I1)--(I3).  Each edge of $\Gamma^+$ moves
the assigned point by at most $2r_{\rm det}$ in every spatial coordinate and
in the round (proof of Lemma~\ref{lem:ball-growth}), so
$\mathrm{ext}(S)\le2r_{\rm det}\,
\mathrm{diam}_\delta S$.  By Proposition~\ref{prop:nn-extraction} and the
first paragraph of the proof of Theorem~\ref{thm:A16}, each circuit mechanism
has the same detector values and the same effect on every committed value and
on the logical state at every idle cut as a set of at most $c_1$
phenomenological mechanisms.  These lie on the same block or primitive
region, at rounds and points within $L_*$ of its own.  The enlargement adds at
most $2L_*$ rounds to each block of $N$, so $|N^+|\leq C_+|N|$ by bounded
density.  A mechanism of $A_\iota^+$ is joined to $A_\iota$ by a path of at
most a constant number of $\Gamma_{\rm un}$ edges along idle rounds of its
block.  So (A15i) gives the separation of enlarged neighborhoods after
enlarging $C_{\rm D}$.

Stage regions and site neighborhoods are unions of block-round sets and of
whole primitive regions.  So a circuit mechanism whose image meets $N$ lies in
$N^+$.  The spatial point of a qubit mechanism is the midpoint of its edge,
which differs from the lattice site of Lemma~\ref{lem:ball-growth} by at most
$1/2$ per coordinate.  The resulting additive constant in $\mathrm{ext}(S)\le
2r_{\rm det}\,\mathrm{diam}_\delta S+1$ is absorbed into $C_{\rm D}$.

\emph{Cases.}  Suppose that $S$ touches an unavailable detector.  Apply the
path argument of Lemma~\ref{lem:A9} between a mechanism within $\tau$ of
$t_j+b$ and the causal support of the committed value.  It gives a span of at
least $b-\tau$ rounds, which is (i); by hypothesis this case concerns
committed values only.  Otherwise $S$ is detector-trivial.  Let $S^{\rm ph}$
be its phenomenological image: it is detector-trivial, has the same effect,
and $\mathrm{ext}(C)\le\mathrm{ext}(S)+2L_*$ for every subset $C$.  The effect
is the sum of the effects of the components of $S^{\rm ph}$, so the set
$\mathcal C$ of components with nonzero effect is not empty.  Classify each
$C\in\mathcal C$ by Lemma~\ref{lem:witness-classification}(b) and
Proposition~\ref{prop:geo-ledger}.  A component in case (M), or two
components of $\mathcal C$ that meet the neighborhoods of distinct sites, are
images of mechanisms of $S$ in two enlarged neighborhoods, which gives (ii).
A component in case (P), or in the non-anchored alternative of case (R), has
$\mathrm{ext}(C)\ge c_{\rm g}\min\{\Lambda,R\}$ by (A15x).  This gives (iii)
with $c_{\rm D}=c_{\rm g}/(2r_{\rm det})$ and $C_{\rm D}\geq(2L_*+1)/(2r_{\rm det})$, which also absorbs the offset $+1$ of the point assignment.
Otherwise every component of $\mathcal C$ is anchored at one site $\iota$ and
acts on its resource only, so the effect of $S$ is on the resources of $\iota$
only.  Any such component meets some $N_{\iota,\sigma}$, so $S$ meets
$N_{\iota,\sigma}^+$, and (A15x) gives (iv), with no bound when it is the raw
alternative.
\end{proof}

Two spacetime checks agree with Proposition~\ref{prop:geo-ledger}.  Both use
exact rank tests on phenomenological error models
(\texttt{spacetime\_\allowbreak extent\_\allowbreak check.py}).  The first is
a memory of the $[[4,2,2]]$ block over three noisy rounds ($X$-error sector).
Consider the least spatial cube whose mechanisms, over all rounds, contain a
detector-trivial fault set with a logical effect.  Its side is
\GeoMemCubeTwo{} at $s=2$ and \GeoMemCubeThree{} at $s=3$, equal to $L_x$
(\GeoMemLxTwo{} and \GeoMemLxThree{}), the bound of
Lemma~\ref{lem:geo-block} for $X$ logicals.  Spreading the faults over rounds
therefore does not shorten the logical.  The least ball of the
incidence-graph metric $\delta$ that contains such a set has radius
\GeoMemBallTwo{} and \GeoMemBallThree{}.  The second check is a one-block
measurement of $\overline X_1$ with the spanning grid box ($Z$-error sector,
reported outcome as the observable).  The least $\delta$-ball containing a
detector-trivial set that flips the outcome has radius \GeoGaugeBalls{} for
\GeoGaugeRounds{} deformed rounds, respectively.  The radius grows with the
number of rounds, through the chain of record faults on one Gauss operator,
until a spacelike set takes over.  This is what the minimum in the gauging
entry of the proposition says.

\begin{table*}[t]
\caption{Exact region tests for Lemmas~\ref{lem:geo-block}
and~\ref{lem:geo-deformed}.  For each code the table gives three quantities:
the least $x$-extent of a slab that supports a nontrivial $X$ logical, the
least $z$-extent for a $Z$ logical, and the least side of an axis-parallel
cube that supports any nontrivial logical.  Each is compared with $\Lambda$
(in parentheses: the bound $\Lambda-2r_{\rm p}-h$ of Lemma~\ref{lem:geo-deformed}, with $r_{\rm p}=h=\GeoGridH$).}
\label{tab:geo-check}
\footnotesize
\begin{ruledtabular}
\begin{tabular}{lrrrrrr}
Code & $n$ & $K$ & $\Lambda$ & $X$ slab & $Z$ slab & cube \\
\hline
$[[4,2,2]]$ block, $s=2$ & 224 & 2 & 3 & 4 & 3 & 3 \\
$[[4,2,2]]$ block, $s=3$ & 504 & 2 & 5 & 6 & 5 & 5 \\
$[[6,4,2]]$ block, $s=2$ & 352 & 4 & 3 & 4 & 3 & 3 \\
Steane block, $s=2$ & 1792 & 1 & 7 & 8 & 7 & 7 \\
$[[4,2,2]]$ one-block gauging, 3D box, $s=2$ & 4280 & 1 & 3 ($\geq1.5$) & -- & -- & 3 \\
$[[4,2,2]]$ two-block gauging, 3D box, $s=2$ & 9076 & 3 & 3 ($\geq1.5$) & -- & -- & 3 \\
$[[4,2,2]]$ one-block gauging, 3D box, $s=3$ & 12006 & 1 & 5 ($\geq3.5$) & -- & -- & 5 \\
$[[4,2,2]]$ two-block gauging, planar grid, $s=2$ & 632 & 3 & 3 & -- & -- & 2 \\
$[[4,2,2]]$ two-block gauging, planar grid, $s=3$ & 1378 & 3 & 5 & -- & -- & 3 \\
\end{tabular}
\end{ruledtabular}

\end{table*}

\subsection{Polynomial-time decoding}
\label{sec:poly-decoding}

Theorems~\ref{thm:A24} and~\ref{thm:A24q} are stated for the committed
minimum-cardinality decoder, which picks the explanation with the fewest
faults.  Minimum-weight decoding of a general detector error model is
NP-hard, and no efficient algorithm is known for the windows used here.  The
decoder enters the two proofs only through Lemma~\ref{lem:A9}, which turns a
wrong commitment into a connected half-dense set inside the residual.
Lemmas~\ref{lem:contained-cut}--\ref{lem:witness-classification} and
items~1--3 and~5 of Theorem~\ref{thm:A16} are statements about connected
detector-trivial sets and do not involve the decoder.  This subsection
replaces the minimum-cardinality decoder by a hierarchical cluster decoder
that runs in polynomial time, and proves the universal theorem for it.  Such
a decoder groups nearby detection events, at larger and larger scales, and
corrects each group separately.  The analysis follows the
renormalization-group argument of Bravyi and Haah~\cite{BravyiHaahRG}.
Cluster decoders with provable thresholds for layer-code memories are
analysed in Refs.~\cite{GuRandomLayerCodes2026,WilliamsonPartialSelfCorrection2025}.
The price is a weaker tail.  The failure probability decays as
$\exp(-\Omega(f^{1/\vartheta}))$ with $\vartheta=2\log_2Q$ instead of
$(p/p_\star)^{\Omega(f)}$.  So the fault distance required for a target error
$\varepsilon$ grows as the $\vartheta$-th power of $\log(WT/\varepsilon)$
instead of the first power.  The factor $2$ uses the geometric distance of
Sec.~\ref{sec:geometric-distance}.

\paragraph{Spacetime metric.}
Let $\Gamma^+$ be the graph whose vertices are the mechanisms and detectors of
the union catalog.  It has an edge between a mechanism and every detector it
flips, and an edge between two mechanisms at one location.  Let $\delta$ be
its graph distance, $B(X,r)$ the set of vertices within distance $r$ of $X$,
$\mathrm{diam}\,X$ the largest distance between two elements of $X$, and
$V(r)$ the largest number of mechanisms in a ball $B(v,r)$.  A path of
$\Gamma^+$ between two mechanisms passes from each mechanism to the next
through a shared detector (two edges) or a shared location (one edge), that
is, along an edge of $\Gamma_{\rm un}$.  Hence $\delta\geq\delta_{\Gamma_{\rm
un}}$ on mechanisms, and $\delta\le2\delta_{\Gamma_{\rm un}}$ because
mechanisms adjacent in $\Gamma_{\rm un}$ are at $\delta$-distance $1$ or
$2$.

\begin{lemma}[Ball growth]\label{lem:ball-growth}
There is a constant $c_V\geq1$, independent of $f$, $W$, $T$ and the branch,
such that $V(r)\leq c_V(r+1)^4$ for every $r\geq0$.
\end{lemma}
\begin{proof}
Assign to every location the lattice site of a qubit it acts on and its round,
to every mechanism the point of its location, and to every detector the point
of its last measurement.  The architecture is nearest-neighbor in
$\mathbb Z^3$ with a bounded number of qubits per site, and there are finitely
many branch operations.  So each site and round carries at most $\nu_0=O(1)$
locations and, by Lemma~\ref{lem:A2}, at most $a_{\rm loc}\nu_0$ mechanisms.
By Proposition~\ref{prop:uniform-local-detectors}(i) a detector and every
mechanism that flips it lie within a spacetime ball of radius $r_{\rm det}$,
and two mechanisms at one location share their point.  Hence each edge of
$\Gamma^+$ moves the assigned point by at most $2r_{\rm det}$ in every spatial
coordinate and in the round.  Every vertex of $B(v,r)$ therefore lies in a
box of side $4r_{\rm det}r+1$ in each of the four coordinates around the point
of $v$, and
$V(r)\leq a_{\rm loc}\nu_0(4r_{\rm det}r+1)^4\leq c_V(r+1)^4$ with
$c_V=256a_{\rm loc}\nu_0r_{\rm det}^4$ for $r_{\rm det}\geq1$.
\end{proof}

\begin{definition}[Committed hierarchical cluster decoder]\label{def:hcd}
Fix $Q=10$ and $s_0=6$, and put
\begin{equation}
 \begin{aligned}
 \ell_m&=\Bigl(1+\frac{4}{Q-1}\Bigr)s_0Q^m+2,\\
 r_m&=2s_0Q^m+5,\qquad \hat r_m=5s_0Q^m.
 \end{aligned}                                                        \tag{A32}
\end{equation}
At commitment $t_j$, let $\mathcal M_j$ be the set of mechanisms of the
realized branch through round $t_j+b$, let $\sigma$ denote the syndrome on the
available detectors, and let $D$ be the set of available detectors with value
$1$.  Start with $M_j=\emptyset$.  For $m=0,1,\dots,m_\star$, split $D$ into
the components of the graph on $D$ that joins $u$ and $v$ when
$\delta(u,v)\leq\ell_m$.  For every component $K$ with
$\mathrm{diam}\,K\leq\ell_m$, solve the linear system over $\mathbb F_2$ for
$X\subseteq B(K,r)\cap\mathcal M_j$ with $\sigma(X)=K$, for $r$ running
through a fixed increasing list ending at $r_m$, and stop at the first
solvable one.  If a solution exists, replace $M_j$ by $M_j\oplus X$ and
remove $K$ from $D$.  Defects that remain after level $m_\star$ are ignored.
Committed values are computed from the raw outcomes and $M_j$ exactly as for
the minimum-cardinality decoder.
\end{definition}

In words, at level $m$ the decoder splits the defects into components that
join defects within distance $\ell_m$ of each other.  It corrects every
component of diameter at most $\ell_m$ by a set of mechanisms that has exactly this syndrome and lies within distance $r$ of it, for the first radius $r$ of the fixed list (which ends at $r_m$) for which such a set exists.  At each
level the decoder forms the components with one breadth-first search per
defect.  For each component it solves at most one linear system per radius of
the fixed list.  Each system has at most $V(r_{m_\star}+\ell_{m_\star})$
unknowns, since $B(K,r)\subseteq B(k,r+\ell_m)$ for $k\in K$.  The decoder
therefore runs in time polynomial in $|\mathcal M_j|$ per commitment, and in
time polynomial in $W$, $T$ and $f$ overall.  It uses only the union graph and
the realized detector values.

\paragraph{Chunks and clusters.}
The analysis groups the faults into chunks at a growing sequence of length
scales.  Let $F$ be a finite set of mechanisms with at most one mechanism per
location.  The level-$0$ chunks are the singletons $\{e\}$, $e\in F$.  For
$m\geq1$, a level-$m$ chunk is a union $C_1\cup C_2$ of two disjoint
level-$(m-1)$ chunks with $\mathrm{diam}(C_1\cup C_2)\leq s_0Q^m/2$; it has
$2^m$ elements.  Let $F_m$ be the union of the level-$m$ chunks, so that
$F=F_0\supseteq F_1\supseteq\cdots$.  Call $F$ \emph{$m$-sparse} when
$F_{m+1}=\emptyset$.  A chunk of a subset of $F$ is a chunk of $F$, so subsets
of $m$-sparse sets are $m$-sparse.  For $x\in F$ let
$\lambda(x)=\max\{m:x\in F_m\}$ and $G_m=\{x:\lambda(x)=m\}$.  An
\emph{$m$-core} is a component of $G_m$ under the relation
$\delta\leq s_0Q^m$.  Clusters are built from the top level down.  At level
$m$, an $m$-core $U$ with $\delta(U,F_{m+1})\leq s_0Q^m$ joins the cluster
that contains a point of $F_{m+1}$ nearest to $U$ (ties broken by a fixed
order).  Every other $m$-core $U$ starts a new cluster $W$ of level
$m(W)=m$ with core $K_W=U$.  Write $W^+$ for the final point set of $W$ and
put $e_m=2s_0(Q^m-1)/(Q-1)$.

\begin{lemma}[Cluster decomposition]\label{lem:cluster-decomposition}
Let $Q\geq6$.
\begin{enumerate}
\item[(i)] If $x\in G_m$, $y\in F_m$ and $\delta(x,y)\leq s_0Q^{m+1}/3$, then
$\delta(x,y)\leq s_0Q^m$.
\item[(ii)] Every $m$-core has diameter at most $s_0Q^m$.  If $K_W$ is the core
of a cluster of level $m$, then $\delta(K_W,F_m\setminus K_W)>s_0Q^{m+1}/3$,
and every $x\in K_W$ lies in a level-$m$ chunk contained in $K_W$.
\item[(iii)] The sets $W^+$ partition $F$, and $W^+\subseteq B(K_W,e_{m(W)})$.
\item[(iv)] If $W\neq H$ and $m(H)\geq m(W)=m$, then
$\delta(W^+,H^+)>s_0Q^{m+1}/3-2e_m$.
\end{enumerate}
\end{lemma}
\begin{proof}
(i) Let $C_x\ni x$ and $C_y\ni y$ be level-$m$ chunks.  If they were disjoint,
$C_x\cup C_y$ would have diameter at most
$s_0Q^m+s_0Q^{m+1}/3\leq s_0Q^{m+1}/2$, since $Q\geq6$, and would be a
level-$(m+1)$ chunk containing $x$, contradicting $\lambda(x)=m$.  So they
share a point and $\delta(x,y)\leq s_0Q^m$.

(ii) Let $U$ be an $m$-core, $x\in U$, and $x=x_0,x_1,\dots,x_k$ a chain in
$U$ with $\delta(x_{i-1},x_i)\leq s_0Q^m$.  If
$\delta(x,x_{k-1})\leq s_0Q^m$, then $\delta(x,x_k)\leq2s_0Q^m\leq
s_0Q^{m+1}/3$ and (i) gives $\delta(x,x_k)\leq s_0Q^m$; by induction on $k$,
$\mathrm{diam}\,U\leq s_0Q^m$.  Now let $U=K_W$ start a cluster, $x\in U$ and
$y\in F_m\setminus U$ with $\delta(x,y)\leq s_0Q^{m+1}/3$.  By (i)
$\delta(x,y)\leq s_0Q^m$.  If $\lambda(y)=m$, then $y\in U$ by the definition
of cores; if $\lambda(y)>m$, then $\delta(U,F_{m+1})\leq s_0Q^m$ and $U$
would have joined an existing cluster.  Both are excluded.  A level-$m$ chunk
through $x$ lies in $F_m\cap B(x,s_0Q^m/2)$ and hence in $U$.

(iii) Every point of $F$ lies in exactly one core and every core in exactly one
cluster.  A core $U$ of level $l<m(W)$ that joined $W$ has all its points
within $s_0Q^l+\mathrm{diam}\,U\leq2s_0Q^l$ of a point of $W^+$ of level
larger than $l$.  Following these links, every point of $W^+$ is joined to
$K_W$ by a sequence of points of strictly increasing levels below $m(W)$, with
a step of at most $2s_0Q^i$ from level $i$.  Summing over the distinct levels
gives $\delta(\cdot,K_W)\leq\sum_{i<m(W)}2s_0Q^i=e_{m(W)}$.

(iv) A point $y\in H^+$ with $\lambda(y)\geq m$ lies in $F_m\setminus K_W$, so
$\delta(K_W,y)>s_0Q^{m+1}/3$ by (ii).  A point of $H^+$ of level $l<m$ is
joined, by the sequence of (iii) stopped at its first point of level at least
$m$, to such a $y$ within distance $\sum_{l\leq i<m}2s_0Q^i\leq e_m$.  Together
with $W^+\subseteq B(K_W,e_m)$ this gives the bound.
\end{proof}

For $Q=10$ and $s_0=6$ the lemma gives $\mathrm{diam}\,W^+\leq
s_0Q^m+2e_m<\tfrac{13}{9}s_0Q^m$ and $\delta(W^+,H^+)>\tfrac{26}{9}s_0Q^m$.
These two bounds fix the constants in (A32).

\begin{lemma}[Decoder on sparse windows]\label{lem:hcd-sparse}
Let $F_j\subseteq\mathcal M_j$ be the set of faulty mechanisms of commitment
$t_j$, and suppose that $F_j$ is $m_\star$-sparse.  Then the residual
$\mathrm{Res}_j=F_j\oplus M_j$ of the decoder of Definition~\ref{def:hcd} is
a symmetric difference $\bigoplus_WY_W$ over the clusters $W$ of $F_j$, where
$\sigma(Y_W)=\emptyset$ and $Y_W\subseteq B(x,\hat r_{m(W)})$ for every
$x\in K_W$.
\end{lemma}
\begin{proof}
We follow the decoder level by level and attach every applied correction to
one cluster.  Put $r_{-1}=-1$, so that $B(X,r_{-1}+1)=X$.  Before level $m$ the
following hold: (a) $\mathrm{Res}_j=\bigoplus_WY_W$; (b) if $m(W)<m$, then
$\sigma(Y_W)=\emptyset$ and $Y_W\subseteq B(W^+,r_{m(W)}+1)$; (c) if
$m(W)\geq m$, then $\sigma(Y_W)\subseteq\sigma(W^+)$ and
$Y_W\subseteq B(W^+,r_{m-1}+1)$; (d) the current defect set is the disjoint
union $D=\bigsqcup_{m(W)\geq m}\sigma(Y_W)$.  Initially $Y_W=W^+$, and (a)--(d)
hold because the sets $\sigma(W^+)\subseteq B(W^+,1)$ are pairwise disjoint by
Lemma~\ref{lem:cluster-decomposition}(iv).

Fix $m$.  For $m(W)=m$ we have
$\mathrm{diam}\,\sigma(Y_W)\leq\mathrm{diam}\,W^++2<\ell_m$.  Two defects
belonging to distinct clusters of level at least $m$ are at distance more than
$\tfrac{26}{9}s_0Q^m-2>\ell_m$, because $s_0\geq3$.  Hence every component
$K$ formed at level $m$ lies in a single $\sigma(Y_H)$ with $m(H)\geq m$.  For
$m(W)=m$ the set $\sigma(Y_W)$, if nonempty, is therefore a whole component,
of diameter at most $\ell_m$.

Let $m(W)=m$, $K=\sigma(Y_W)\neq\emptyset$ and $k\in K$.  For $y\in Y_W$, (c)
and $k\in B(W^+,1)$ give
$\delta(y,k)\leq r_{m-1}+1+\mathrm{diam}\,W^++1\leq r_m$, by (A32) (for
$m\geq1$ this is $\tfrac{1}{5}s_0Q^m+\tfrac{13}{9}s_0Q^m+7\leq2s_0Q^m+5$).
So $Y_W\subseteq B(K,r_m)\cap\mathcal M_j$, and $Y_W$ solves the linear system
for $K$: its elements are faults of $F_j$ or earlier corrections, all in
$\mathcal M_j$.  The decoder therefore applies some $X\subseteq B(K,r_m)$ with
$\sigma(X)=K$.  Attach $X$ to $W$.  Then $\sigma(Y_W\oplus X)=\emptyset$ and
$Y_W\oplus X\subseteq B(W^+,r_m+1)$.  Every other component $K$ on which the
decoder acts at level $m$ lies in $\sigma(Y_H)$ with $m(H)>m$; attach its
$X\subseteq B(K,r_m)$ to $H$.  Then
$\sigma(Y_H\oplus X)=\sigma(Y_H)\setminus K\subseteq\sigma(H^+)$ and
$Y_H\oplus X\subseteq B(H^+,r_m+1)$, since $K\subseteq B(H^+,1)$.  Components
that fail the diameter test or have no solution are left unchanged.  This
re-establishes (a)--(d) before level $m+1$.

By sparseness every cluster has level at most $m_\star$, so after level
$m_\star$ statement (b) holds for every cluster.  For $x\in K_W$, items (ii)
and (iii) of Lemma~\ref{lem:cluster-decomposition} give
$Y_W\subseteq B(W^+,r_m+1)\subseteq B(x,s_0Q^m+e_m+r_m+1)\subseteq
B(x,\hat r_m)$, with $m=m(W)$.
\end{proof}

\begin{lemma}[Chunk probability]\label{lem:chunk-probability}
Call a set of mechanisms at distinct locations that satisfies the definition
of a level-$m$ chunk a potential level-$m$ chunk.  For every mechanism $v$ and
$m\geq0$,
\begin{equation} \phi_m(v):=\sum_{C\ni v}(a_{\rm loc}p)^{|C|}\leq(C_Qp)^{2^m},            \tag{A33}
\end{equation}
with $\log C_Q:=\log a_{\rm loc}+\sum_{k\geq1}2^{-k}\log\bigl(c_V(s_0Q^k/2+1)^4\bigr)$, a constant that depends only on $a_{\rm loc}$, $c_V$, $Q$ and $s_0$ (the proof gives the bound with $V(s_0Q^k/2)$, and $V(r)\le c_V(r+1)^4$ by Lemma~\ref{lem:ball-growth}), the sum running over potential level-$m$ chunks through $v$.  Potential chunks
$C_1,\dots,C_n$ with pairwise disjoint location sets satisfy
$\Pr[L\supseteq\bigcup_i{\rm loc}(C_i)]\leq\prod_i(a_{\rm loc}p)^{|C_i|}$,
with $L$ the set of faulty locations under (A1) and the random location set
under (A1q).
\end{lemma}
\begin{proof}
A level-$m$ chunk through $v$ is $C_1\cup C_2$ with $v\in C_1$, where $C_1$
and $C_2$ are level-$(m-1)$ chunks and $C_2$ contains a mechanism $u$ with
$\delta(u,v)\leq s_0Q^m/2$.  Since the weight $(a_{\rm loc}p)^{|C|}$ is
multiplicative over disjoint unions,
$\phi_m(v)\leq\phi_{m-1}(v)\sum_{u\in B(v,s_0Q^m/2)}\phi_{m-1}(u)$.  With
$\phi_m=\sup_v\phi_m(v)$ this gives $\phi_m\leq V(s_0Q^m/2)\phi_{m-1}^2$ and
$\phi_0\leq a_{\rm loc}p$, so $\log\phi_m\leq2^m\log(a_{\rm loc}p)+
\sum_{k=1}^m2^{m-k}\log V(s_0Q^k/2)\leq2^m\log(C_Qp)$.  The series
defining $C_Q$ converges by Lemma~\ref{lem:ball-growth}.  For the last
statement, under (A1) a location of the union is faulty only if one of its at
most $a_{\rm loc}$ mechanisms is, so a union bound over the label choices
gives the factor $a_{\rm loc}^{|S|}$ for a location set $S$.  Under (A1q) the
bound holds with $p$ in place of $a_{\rm loc}p$.  The union has
$\sum_i|C_i|$ locations.
\end{proof}

\begin{theorem}[Universal theorem with a polynomial-time decoder]
\label{thm:poly-decoding}
Let
\begin{equation*}
 D(f)=\min\Bigl\{c_{\rm D}\min\{\Lambda,R\}-C_{\rm D},\ \rho-C_{\rm D},\
   \frac{b-\tau}{2r_{\rm det}}\Bigr\}
\end{equation*}
with the constants of Corollary~\ref{cor:geo-diameter}, and take $f_{\min}$
large enough that $D(f)>3\hat r_0$ for $f\geq f_{\min}$.  Theorems~\ref{thm:A24}
and~\ref{thm:A24q} hold with the committed minimum-cardinality decoder
replaced by the decoder of Definition~\ref{def:hcd}, run with
$m_\star=\max\{m:3\hat r_m<D(f)\}$, after three changes.  First, (A25) becomes
\begin{equation}
 f=\max\left\{f_{\min},\left\lceil\left(\frac{c\log(WT/\varepsilon)}
   {\log(p_{\mathrm{th}}/p)}\right)^{\vartheta}\right\rceil\right\},        \tag{A34}
\end{equation}
with $\vartheta=2\log_2Q=2\log_210<6.65$.  Second, (A22) becomes
$d_J\geq(d_{\rm base}'+C_{\rm chain}'\log f/\log(1/p))^{\vartheta}$, with
constants $d_{\rm base}'$ and $C_{\rm chain}'$ fixed in the proof.  Third, the
injected family has parameter $q_0\leq C_{\rm inj}p$ and
$2^\ell=O(\log(WT/\varepsilon))$.  The space and depth bounds (A26) and (A27)
hold with this $f$ and $\Psi=O(\log^{\log_215}(WT/\varepsilon))$.  The
classical decoding work is polynomial in $W$, $T$ and $f$.
\end{theorem}
\begin{proof}
\emph{Good event.}  Let $L$ be the set of faulty locations under (A1), and
the random location set under (A1q).  Let $G_{\rm H}$ be the event that no
potential level-$(m_\star+1)$ chunk has all its locations in $L$.  On
$G_{\rm H}$ every window fault set $F_j$, and under (A1q) every Pauli pattern
supported on $L$, is $m_\star$-sparse.  By Lemma~\ref{lem:chunk-probability},
$\Pr[G_{\rm H}^c]\leq M(C_Qp)^{2^{m_\star+1}}$.

\emph{Replacement of Lemma~\ref{lem:A9}.}  Suppose that a value committed at
$t_j$ is wrong on $G_{\rm H}$.  The committed value is the raw value corrected
by the effect of $M_j$.  So its error is the effect of $\mathrm{Res}_j$, which
by Lemma~\ref{lem:hcd-sparse} is the sum of the effects of the $Y_W$.  Some
$Y_W$ has a nonzero effect, and so does one of its connected components $S$ in
$\Gamma_{\rm un}$.  Distinct components share no detector, so $S$ has zero
available syndrome, and
$\mathrm{diam}_\delta S\le\mathrm{diam}_\delta Y_W\le2\hat r_{m(W)}\le2\hat
r_{m_\star}<D(f)$.  Corollary~\ref{cor:geo-diameter} therefore excludes its
cases (i)--(iii), and $S$ is in case (iv).  That is, its effect is on the
resources of a single site $\iota$, it meets an enlarged stage region
$N_{\iota,\sigma}^+$, and
$\mathrm{diam}_\delta S\ge D_\sigma:=c_{\rm D}\min\{\Lambda_\sigma,R_\sigma\}-C_{\rm D}$
($D_{\rm raw}:=0$).  Hence, on $G_{\rm H}$, every value of a data or factory
operation is committed correctly, and every wrong commitment is a resource
commitment at a single site.  Corollary~\ref{cor:causal-invariant} and the
argument for $E_\iota$ that follows it then hold with $G_{\rm H}$ in place of
$G$; that argument uses only the linearity of the committed estimates.

\emph{Inclusion $G_{\rm H}\subseteq G_{\rm res}$.}  The proof that
$G\subseteq G_{\rm res}$ (paragraph ``Residual components and the event
$G_{\rm res}$'') excludes three kinds of residual components by their size.
The first is a component with a nonzero effect that crosses a delivery cut.
The second is a component with zero full syndrome and a nonzero effect on a
committed data or factory outcome or on a data or factory logical away from a
resource boundary.  The third is a component at the terminal transfer or in
the factory pads with a nonzero effect on a logical of the factory block other
than the designated slot, or on the
delivered resource.  On $G_{\rm H}$, $\mathrm{Res}_j=\bigoplus_WY_W$ by
Lemma~\ref{lem:hcd-sparse}.  The sets $Y_W$ of distinct clusters need not be
disjoint or nonadjacent, since (A32) separates the defects of distinct
clusters but not their boxes $B(K,r_m)$.  So a component of $\mathrm{Res}_j$
need not lie in a single $Y_W$.  For the cluster decoder we therefore
decompose $\mathrm{Res}_j$ into \emph{pieces}, the components in
$\Gamma_{\rm un}$ of the individual sets $Y_W$.  We read ``component of a
residual'' as ``piece'' in the definition of $G_{\rm res}$ and in the rest of
this paragraph.  Every piece $S$ has zero available syndrome, because
$\sigma(Y_W)=\emptyset$ and distinct components of $Y_W$ share no detector,
and $\mathrm{diam}_\delta S\le\mathrm{diam}_\delta Y_W\le2\hat r_{m_\star}<D(f)$.
The effect of $\mathrm{Res}_j$ on every value and on every logical is the sum
of the effects of its pieces.  So correct outcomes and pieces without logical
effect again give the ideal logical action, which is the property of
$G_{\rm res}$ used in the proof of Theorem~\ref{thm:A24}.  Let the piece $S$
have zero full syndrome.  Its phenomenological image is detector-trivial with
the same effect, and $\mathrm{ext}$ grows by at most $2L_*$ in passing to it.
If $S$ crosses a delivery cut with a nonzero effect that does not split into
effects on the two sides, some component of the image crosses the cut with a
nonzero effect.  (G5) of Proposition~\ref{prop:geo-ledger} gives this
component extent at least
$\min\{\Lambda,\lfloor R/2\rfloor-1\}\ge c_{\rm g}\min\{\Lambda,R\}$.  Then
$2r_{\rm det}\,\mathrm{diam}_\delta S+1\ge c_{\rm g}\min\{\Lambda,R\}-2L_*$, so
$\mathrm{diam}_\delta S\ge c_{\rm D}\min\{\Lambda,R\}-C_{\rm D}\ge D(f)$, a
contradiction.  The second kind, and the first part of the third, are effects
on committed values or on data or factory logicals at idle cuts, which
Corollary~\ref{cor:geo-diameter} covers.  Only its case (iv), an effect on a
resource, is compatible with $\mathrm{diam}_\delta S<D(f)$, so these
components do not occur.  A pad component with an effect on the delivered
resource falls into one of two cases.  Either it has an image component that
misses $A_\iota$; this image component has extent at least
$c_{\rm g}\min\{\Lambda,R\}$ by Lemma~\ref{lem:witness-classification}(a) and
(G7) and is excluded in the same way.  Or it is an anchored resource witness
of $\iota$, part of the event $E_\iota$ and counted in (A35) below;
$G_{\rm res}$ constrains only noninjection values.  Residual components that
touch an unavailable detector are constrained only through the values
committed at $t_j$, as in the definition of $G_{\rm res}$.  Hence
$G_{\rm H}\subseteq G_{\rm res}$.

\emph{Injection certificates.}  Write $\widetilde V(r)=c_V(r+1)^4$ and let
$\mu_\sigma=\min\{m:2\hat r_m\ge D_\sigma\}$.  In the situation just described
$2\hat r_{m(W)}\ge\mathrm{diam}_\delta S\ge D_\sigma$, so $m(W)\ge\mu_\sigma$.
Every $x\in K_W$ satisfies $\delta(x,N_{\iota,\sigma}^+)\le\hat
r_{m(W)}$, since $S\subseteq Y_W\subseteq B(x,\hat r_{m(W)})$ meets
$N_{\iota,\sigma}^+$.  By Lemma~\ref{lem:cluster-decomposition}(ii), $x$ lies
in a level-$m(W)$ chunk $C_\iota\subseteq K_W\subseteq F$.  Hence
$E_\iota\cap G_{\rm H}$ implies that for some $\sigma$ and some
$m\ge\mu_\sigma$ a potential level-$m$ chunk through a mechanism of
$B(N_{\iota,\sigma}^+,\hat r_m)$ has all its locations in $L$.  These chunks
lie within $\hat r_{m_\star}+s_0Q^{m_\star}/2<\tfrac{11}{30}D(f)$ of
$A_\iota^+$.  Distinct enlarged neighborhoods are at $\delta$-distance at
least $\rho-C_{\rm D}\ge D(f)$ (Corollary~\ref{cor:geo-diameter}).  So chunks
for distinct sites are at distance more than $\tfrac{8}{30}D(f)\ge2$ and have
disjoint location sets, since mechanisms at one location are adjacent.
Lemma~\ref{lem:chunk-probability} gives
\begin{equation}
 \begin{aligned}
 &\Pr\Bigl[\bigcap_{\iota\in I}E_\iota\cap G_{\rm H}\Bigr]\leq q_{\rm H}^{|I|},\\  &q_{\rm H}=\sup_\iota\sum_\sigma|N_{\iota,\sigma}^+|
   \sum_{m\geq\mu_\sigma}\widetilde V(\hat r_m)(C_Qp)^{2^m}.
 \end{aligned}                                                        \tag{A35}
\end{equation}
Under (A1q), $G_L$ is replaced by $G_{\rm H}$, defined with the random
location set $L$, and $B(L)$ is defined as before with the cluster decoder.  On
$G_{\rm H}$ every Pauli pattern $\mathcal E$ supported on $L$ is a fault set
with at most one mechanism per location of $L$ and is $m_\star$-sparse, so the
argument above applies to it.  If $\iota\in B(L)$, a pattern with a wrong
frame at $\iota$ yields a cluster core $K_W\subseteq\mathcal E$ and a chunk
$C_\iota\subseteq K_W$ as above, whose locations lie in $L$.  For distinct
sites these chunks have disjoint location sets.  So (A1q) gives
$\Pr[B(L)\supseteq A,\ G_{\rm H}]\leq q_{\rm H}^{|A|}$, which is
Proposition~\ref{prop:consistency}(iii) with $q_{\rm H}$ and $G_{\rm H}$.
Items (i), (ii) and (iv) and Lemma~\ref{lem:born} use the decoder only
through the facts proved above and through (P1).

\emph{Courier estimate.}  Assume $C_Qp\leq1/(2Q^4)$.  Since $\widetilde
V(\hat r_{m+1})\leq Q^4\widetilde V(\hat r_m)$,
consecutive terms of the inner sum in (A35) have ratio at most
$Q^4(C_Qp)^{2^m}\leq1/2$.  So the inner sum is at most twice its first term.
The raw stage has $|N_{\rm raw}|=O(1)$ and $\mu=0$, so it contributes $O(p)$.
For an encoded or terminal stage, $R_\sigma=d_\sigma$ and
Lemma~\ref{lem:geo-block} give $c_5\sqrt{d_\sigma}\le D_\sigma\le
c_{\rm D}d_\sigma$ for $d_\sigma\ge d_0$, with a constant $c_5>0$.  Take $d_0$
large enough that $c_5\sqrt{d_0}>2\hat r_0$.  Then $\mu_\sigma\geq1$, and
minimality of $\mu_\sigma$ gives $2\hat r_{\mu_\sigma-1}<D_\sigma$.  Hence
$\hat r_{\mu_\sigma}<QD_\sigma/2$ and $\widetilde V(\hat r_{\mu_\sigma})=
O(d_\sigma^4)$.  Moreover, $10s_0Q^{\mu_\sigma}\ge
D_\sigma$ gives $2^{\mu_\sigma}=(Q^{\mu_\sigma})^{1/\log_2Q}\ge
c_2d_\sigma^{1/\vartheta}$ for a constant $c_2>0$.  With
$|N_{\iota,j}^+|\leq C_+C_0d_j^{5/2}$ and geometrically growing $d_j$, the
encoded stages contribute at most a constant times
$(C_Qp)^{c_2d_0^{1/\vartheta}/2}$, which is $O(p)$ once
$c_2d_0^{1/\vartheta}\geq2$.  The terminal stage has
$|N_{\rm term}^+|=O(f^{5/2})$ and contributes at most
$C_{\rm t}f^{5/2}d_J^4(C_Qp)^{c_2x}$ with $x=d_J^{1/\vartheta}$, so that
$d_J^4=x^{4\vartheta}$.  Since $p_{\rm th}\leq C_Q^{-2}$,
$\log(1/(C_Qp))\geq\tfrac12\log(1/p)$, and $C_Qp\leq\tfrac12$.  Split
$(C_Qp)^{c_2x}$ into three factors $(C_Qp)^{c_2x/3}$.  Choose $d_{\rm base}'$
so that $x^{4\vartheta}2^{-c_2x/3}\leq1$ and $c_2x/3\geq1$ for $x\geq
d_{\rm base}'$, and $C_{\rm chain}'=15/c_2$.  The modified (A22) gives $x\geq
d_{\rm base}'$ and $x\geq C_{\rm chain}'\log f/\log(1/p)$.  So the three
factors absorb $x^{4\vartheta}$, absorb $f^{5/2}$ (as
$(C_Qp)^{c_2x/3}\leq f^{-c_2C_{\rm chain}'/6}=f^{-5/2}$), and leave at most
$C_Qp$.  The terminal contribution is therefore $O(p)$.  Since
$(\log f)^\vartheta=o(f)$, this $d_J$, with $J$ the least index satisfying the
modified (A22) as in the proof of Theorem~\ref{thm:A24}, is at most
$\min\{\beta_0d,R\}$ after increasing $f_{\min}$, as
Lemma~\ref{lem:terminal-courier} uses.  Hence $q_{\rm H}\leq C_{\rm inj}p/2$
and $q_0\leq2q_{\rm H}\leq C_{\rm inj}p$.

\emph{Parameters.}  Choose $p_{\rm th}\leq\min\{C_Q^{-2},(2Q^4C_Q)^{-1},(4C_{\rm
dist}C_{\rm inj})^{-1}\}$, and put $X=WT/\varepsilon$, $L=\log(p_{\rm th}/p)$
and $\delta'=\tfrac12\log(1/p_{\rm th})\geq\log2$.  Then
$\log(1/(C_Qp))\geq L+\delta'$.  With $d=\Theta(f)$, $R\ge2\tau f$,
$\rho\ge2f$ and $b=\tau(f+1)$, Lemma~\ref{lem:geo-block} gives
$D(f)\ge c_4\sqrt f$ for $f\ge f_{\min}$.  Maximality of $m_\star$ gives
$3\hat r_{m_\star+1}=15s_0Q^{m_\star+1}\ge D(f)\ge c_4\sqrt f$.  Hence
$2^{m_\star+1}=(Q^{m_\star+1})^{1/\log_2Q}\geq c_3f^{1/\vartheta}$, and
$\Pr[G_{\rm H}^c]\leq C_MX\Psi f^{a_M}\exp[-c_3f^{1/\vartheta}(L+\delta')]$.  If
the second term of (A34) determines $f$, then $f^{1/\vartheta}L\geq c\log X$.
If $f=f_{\min}$, then $c\log X/L\leq f_{\min}^{1/\vartheta}$.  In both cases
$e^{-c_3f^{1/\vartheta}L}\leq X^{-c_3c}$.  The factor $f^{a_M}e^{-c_3\delta'
f^{1/\vartheta}}$ is bounded uniformly in $f$ and $\Psi=(\log X)^{O(1)}$, so a
large enough $c$ makes $\Pr[G_{\rm H}^c]\leq\varepsilon/4$.  For
distillation, $C_{\rm dist}q_0\leq\tfrac14p/p_{\rm th}$, so
$\log(1/(C_{\rm dist}q_0))\geq\log4+L$.  The least $\ell$ with
$2^\ell\log(1/(C_{\rm dist}q_0))\geq c'\log X$ then satisfies
$2^\ell\leq2c'\log X/(\log4+L)=O(\log X)$; thus
$\Psi=O(15^\ell)=O((\log X)^{\log_215})$.  The remaining steps of the proofs
of Theorems~\ref{thm:A24} and~\ref{thm:A24q} (packing, depth-first factory
schedule, union bound over consumed resources, and Lemma~\ref{lem:born}) do
not involve the decoder.  The courier chain to distance $d_J$ uses a constant
number of live blocks of distance at most $d$ and $O(d_J)=O(f)$ rounds, so
(A26) and (A27) are unchanged in form.
\end{proof}

\paragraph{What the efficient decoder costs.}
The exponent $\vartheta=2\log_2Q$ has two sources.  The doubling structure of
chunks places $2^m$ faults at scale $Q^m$, which gives the factor $\log_2Q$.
The factor $2$ comes from the geometry of the blocks.  A block of distance $d$
has linear size $\Theta(\sqrt d)$, and Lemma~\ref{lem:geo-block} shows that
this is the scale a harmful residual must span.  Excluding failures by
cluster volume instead ($|S|\le V(\hat r_m)<f$) uses only the fault-count
ledger.  It gives $\vartheta=4\log_2Q$, however, because a ball of radius $r$
holds $O(r^4)$ mechanisms.  The value $Q=10$ is not optimized.
Lemma~\ref{lem:cluster-decomposition} holds for $Q\ge6$, but the defect
separation in the proof of Lemma~\ref{lem:hcd-sparse}, with (A32) written for
general $Q$, needs more.  The script
\texttt{decoder\_\allowbreak constants\_\allowbreak check.py} evaluates
exactly all inequalities of (A32) and
Lemmas~\ref{lem:cluster-decomposition} and~\ref{lem:hcd-sparse}.  This
evaluation excludes $Q=6$ and admits $Q=7$ and $Q=8$ with $s_0=6$.  No other
step of the proof depends on $Q$ except through $p_{\rm th}$, so $Q=7$ would
give $\vartheta=2\log_27<5.62$.  For a layer-code memory alone, the cluster
decoder of Ref.~\cite{GuRandomLayerCodes2026} has failure probability at most
$\exp(-\Omega(L^\eta))$ in the linear size $L$.  Its proof, like ours,
corrects every error that contains no chunk at the scale of $L$
\cite{BravyiHaahRG}.  This gives $\eta=1/\log_2Q$ and, with $L=\Theta(\sqrt
d)$, the exponent $\vartheta$ above.  Theorem~\ref{thm:poly-decoding} extends
this memory bound to the complete computation.  The minimum-cardinality
decoder of Theorem~\ref{thm:A24} corresponds to $\vartheta=1$.  Whether a
polynomial-time decoder attains $\exp(-\Omega(f))$ suppression on these
circuits is open.  Section~\ref{sec:decoder-comparison} compares the decoders
numerically.

\subsection{Numerical comparison of decoders}
\label{sec:decoder-comparison}

\begin{figure*}[t]
\centering
\includegraphics[width=\textwidth]{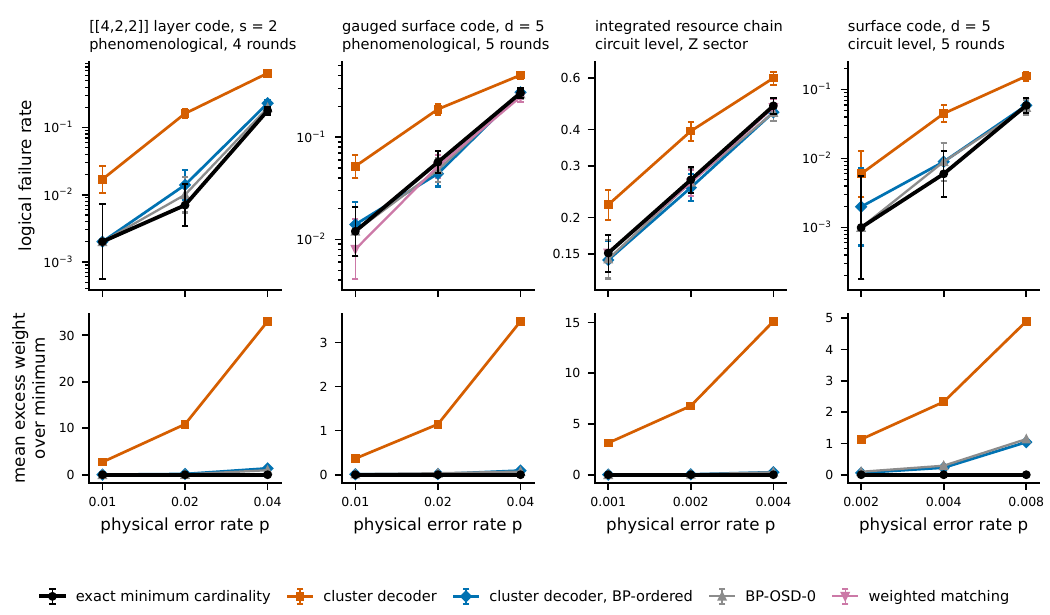}
\caption{Decoder comparison.  Top: logical failure rate against physical error
rate $p$ (Wilson 95\% intervals, $\DgShots$ shots per point).  The decoders
are exact minimum-cardinality decoding, the cluster decoder of
Definition~\ref{def:hcd} with unweighted and with BP-ordered box solutions,
BP-OSD-0, and weighted matching where available.  Bottom: mean excess of the
correction weight over the minimum cardinality.  The $Q=2$ variant of the
cluster decoder is within $\DgQtwoMaxDiff$ failures of the $Q=10$ decoder at
every point and is listed only in Table~\ref{tab:decoder-gap}.}
\label{fig:decoder-gap}
\end{figure*}

\begin{figure}[t]
\centering
\includegraphics[width=\columnwidth]{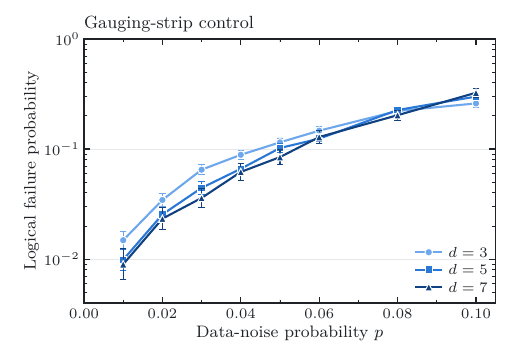}
\caption{MWPM sanity check for the gauging-rectangle building block at $d\in\{3,5,7\}$.  The curves illustrate the expected distance-like suppression for the finite deformed surface-code/path-strip test instance.}
\label{fig:supp-gauging-mwpm}
\end{figure}

Theorem~\ref{thm:poly-decoding} bounds the cluster decoder on sparse fault
sets.  It does not say how the decoder compares with minimum-cardinality
decoding at the sizes that can be simulated.  We compare six decoders on four
circuits (Table~\ref{tab:decoder-gap}, Fig.~\ref{fig:decoder-gap}).  The first
circuit is the $[[4,2,2]]$ explicit layer code at $s=2$ ($n=224$) with
phenomenological noise (data errors and wrong measurement results only) over
four rounds.  The second is the $d=5$ rotated surface code with a path-strip
gauging graph on its logical $Z$, the deformed code of
Fig.~\ref{fig:supp-gauging-mwpm}, with phenomenological noise over five
rounds.  The third is the $Z$ sector of the circuit-level detector error model
of the integrated resource chain of Sec.~\ref{sec:integrated-chain}.  The
fourth, a reference, is a $d=5$ rotated surface-code memory with
circuit-level noise over five rounds.

The first decoder is exact minimum-cardinality decoding, the decoder of
Theorem~\ref{thm:A24}.  It is implemented by integer programming, or by
uniform-weight matching when the model is graphlike, that is, when every
fault flips at most two detectors.  The second is the cluster decoder of
Definition~\ref{def:hcd}; its box solutions take pivots in order of distance
from the defects and then of prior probability.  The third is the same
decoder with $Q=2$ and $s_0=1$, outside the constants of
Lemma~\ref{lem:hcd-sparse}.  The fourth is the cluster decoder whose box
solutions take pivots in order of the posterior log-likelihood ratios of a
belief-propagation pass.  Lemma~\ref{lem:hcd-sparse} permits this ordering,
because any solution inside the box is admissible.  The fifth is
BP-OSD-0~\cite{PanteleevKalachevOSD,RoffeBPOSD}, belief propagation followed
by ordered-statistics decoding of order zero.  The sixth is weighted
matching~\cite{HiggottGidneySparseBlossom} where the model is graphlike.
Each point uses $\DgShots$ shots shared by all decoders.

Over the twelve points the cluster decoder fails $\DgHcdRatioMin$ to
$\DgHcdRatioMax$ times as often as exact decoding.  Its corrections exceed the
minimum cardinality by up to $\DgHcdExcessMax$ mechanisms on average.  Points
with few exact failures (as few as $\DgExactLowMin$) make the individual
ratios uncertain by large factors: the 95\% interval of a single failure in
$\DgShots$ shots spans a factor of about thirty.  Even so, the cluster decoder
has more failures than exact decoding at every point.  The variant with $Q=2$
differs from it by at most $\DgQtwoMaxDiff$ failures per point.  At these
sizes the level-$0$ box already contains logical operators, so the choice of
solution inside a box, not the hierarchy, decides the outcome.  Ordering the
box solutions by belief-propagation reliabilities gives $\DgHbpRatioMin$ to
$\DgHbpRatioMax$ times the exact failure count, with a mean excess weight of
at most $\DgHbpExcessMax$.  BP-OSD-0 gives $\DgBposdRatioMin$ to
$\DgBposdRatioMax$ times.  Ratios below one have two causes.  Minimum
cardinality is not maximum likelihood when the prior probabilities differ or
degenerate classes have different sizes, and the samples fluctuate.

The unit tests point the same way.  On circuit-level rotated surface-code
memories with $d$ rounds, the cluster decoder corrects every tested single
fault (all $\DgSingleFive$ mechanisms at $d=5$ and random samples of
$\DgSingleSeven$ and $\DgSingleNine$ mechanisms at $d=7$ and $9$,
$\DgSingleFails$ failures).  It fails on $\DgUnifFive\%$ and $\DgUnifSeven\%$
of uniformly random fault sets of weight $(d-1)/2$ at $d=5$ and $7$ ($\DgWtN$
each), on which matching never fails.  On weight-$(d-1)/2$ subsets of a
minimum-weight logical operator, which minimum-weight decoding always
corrects, it fails in $\DgHalfFive\%$ and $\DgHalfSeven\%$ of cases.  Its
fault distance on small codes is therefore below $\lceil d/2\rceil$.

We checked the deterministic part of the analysis separately.  On
$\DgLemmaSamples$ random hierarchical point sets in $\mathbb Z^4$ with the
$\ell_1$ metric ($\DgLemmaPoints$ points, $\DgLemmaClusters$ clusters, of which
$\DgLemmaAbsorbed$ absorb lower cores), all statements of
Lemma~\ref{lem:cluster-decomposition} hold.  We also ran the decoder at
$Q=10$, $s_0=6$ on $\DgLemmaRuns$ random fault sets.  They lie on a
distance-$101$ repetition-code memory with $101$ rounds (up to
$\DgLemmaMaxFaultsRep$ faults) and on a distance-$15$ surface-code memory with
$15$ rounds (up to $\DgLemmaMaxFaultsSurf$ faults).  In these runs every
correction of the decoder is attributed to a single cluster.  Every $Y_W$ is
syndrome-free, lies in $B(x,\hat r_{m(W)})$ for every core point $x$ and is
completed by level $m(W)$, with $\DgLemmaPremature$ premature corrections.
The number of violations is $\DgLemmaViolations$.  Larger fault sets were
skipped because enumerating all chunks becomes too expensive.  The lemma does
not need the enumeration; only the check does.

These numbers do not test the asymptotic statement, which concerns fault
distances far beyond any simulable circuit.  They show that the unweighted
choice of box solutions, which is enough for the proof, costs a large factor
at simulable sizes.  Two decoders come close to exact decoding here.  BP-OSD-0
has no proof of a threshold for these circuits.  The BP-ordered cluster
decoder is covered by Theorem~\ref{thm:poly-decoding}, with its weaker tail.
Neither has a proof of the minimum-cardinality tail.

\begin{table*}[t]
\caption{Logical failures out of $\DgShots$ shots for exact minimum-cardinality
decoding and the decoders of Sec.~\ref{sec:decoder-comparison}.  Here
$\langle\Delta w\rangle$ is the mean excess of the correction weight over the
minimum cardinality for the cluster decoder and its BP-ordered form.  A dash
marks a model that is not graphlike.}
\label{tab:decoder-gap}
\footnotesize
\begin{ruledtabular}
\begin{tabular}{llrrrrrrr}
Circuit & $p$ & exact & cluster & cluster, $Q=2$ & cluster, BP & BP-OSD-0 & matching & $\langle\Delta w\rangle$ cluster / BP \\
\hline
{$[[4,2,2]]$ layer code, $s=2$} & 0.01 & 2 & 17 & 16 & 2 & 2 & -- & 2.72 / 0.02 \\
{$[[4,2,2]]$ layer code, $s=2$} & 0.02 & 7 & 162 & 159 & 14 & 10 & -- & 10.86 / 0.16 \\
{$[[4,2,2]]$ layer code, $s=2$} & 0.04 & 179 & 646 & 646 & 230 & 197 & -- & 33.00 / 1.37 \\
{gauged surface code, $d=5$} & 0.01 & 12 & 52 & 53 & 14 & 12 & 8 & 0.37 / 0.01 \\
{gauged surface code, $d=5$} & 0.02 & 57 & 188 & 184 & 44 & 48 & 52 & 1.15 / 0.01 \\
{gauged surface code, $d=5$} & 0.04 & 271 & 405 & 403 & 275 & 265 & 248 & 3.48 / 0.09 \\
{integrated resource chain} & 0.001 & 151 & 221 & 221 & 143 & 144 & 151 & 3.13 / 0.01 \\
{integrated resource chain} & 0.002 & 269 & 395 & 395 & 253 & 264 & 263 & 6.78 / 0.04 \\
{integrated resource chain} & 0.004 & 482 & 600 & 600 & 458 & 457 & 476 & 15.10 / 0.25 \\
{surface code, $d=5$} & 0.002 & 1 & 6 & 6 & 2 & 1 & -- & 1.13 / 0.06 \\
{surface code, $d=5$} & 0.004 & 6 & 45 & 45 & 9 & 9 & -- & 2.33 / 0.23 \\
{surface code, $d=5$} & 0.008 & 59 & 157 & 157 & 59 & 55 & -- & 4.90 / 1.04 \\
\end{tabular}
\end{ruledtabular}

\end{table*}

\section{Storage benchmark}\label{app:storage-details}
\subsection{Statement and scope}\label{sec:lower}
Related volume limits on quantum storage appear in Ref.~\cite{FlammiaStorage}.
For comparison only, we consider fully occupied unknown-data blocks stored
through independent depolarizing noise with $0<p\leq3/4$, target infidelity
$0<\varepsilon\leq1/2$, and maximally entangled logical inputs.  Define
$q=p(1-p)/3$.  The reference-system Pauli-twirl argument below gives
\begin{equation}
 F_e\leq\prod_{b=1}^{B}\bigl(1-q^{\lceil d_b/2\rceil}\bigr),
 \label{eq:exact-storage}
\end{equation}
and therefore, whenever $F_e\geq1-\varepsilon$,
\begin{equation}
 \sum_b q^{\lceil d_b/2\rceil}\leq-\log(1-\varepsilon)\leq2\varepsilon.
 \label{eq:sum-storage}
\end{equation}
For equal $[[n,k,d]]$ blocks with $B=W/k$, this implies $d\geq2\log(W/(2k\varepsilon))/\log(1/q)-1$, because $\lceil d/2\rceil\le(d+1)/2$.  A valid nonnegative distance
for the Bravyi--Poulin--Terhal (BPT) inequality $kd^{2/(D-1)}\le c_Dn$ in $D$
dimensions is
\begin{equation}
 d_* = \max\left\{1,\;2\left\lceil\frac{\log(1/(2\varepsilon))}{\log(1/q)}\right\rceil-1\right\},
 \label{eq:distance-floor}
\end{equation}
so a valid nonuniform volume benchmark is
\begin{equation}
 \sum_b n_b\geq \frac{W}{c_D}\,d_*^{\,2/(D-1)}.
 \label{eq:storage-volume}
\end{equation}
A second term bounds the size of a single block.  Suppose every block fills
a box with sides between $L_b$ and $AL_b$ and contains at least
$\rho_0L_b^D$ qubits, for fixed $A$ and $\rho_0>0$.  A local stabilizer code
in such a box has $d_b\le c'_DL_b^{D-1}$ \cite{BravyiTerhal2009}, where
$c'_D$ depends on $A$ and on the density and range of the checks.  Every block
has $d_b\ge d_*$, because each term of Eq.~\eqref{eq:sum-storage} is at most
$2\varepsilon$.  Hence $n_b\ge\rho_0(d_*/c'_D)^{D/(D-1)}$ for every block, and
\begin{equation}
 \sum_b n_b\geq \max\left\{\frac{W}{c_D}\,d_*^{\,2/(D-1)},\;
 \rho_0\Bigl(\frac{d_*}{c'_D}\Bigr)^{D/(D-1)}\right\}.
 \label{eq:storage-volume-box}
\end{equation}
For $D=3$ the second term is of order $d_*^{3/2}$, the size of one block.

This comparison keeps $k$ inside $\log(W/(k\varepsilon))$.  It does not yield
a uniform $\log(W/\varepsilon)$ bound over arbitrary occupancies.  We claim
matching to the upper space bound only in the stated comparable regime.  With
Eq.~\eqref{eq:storage-volume} alone this requires $W=\Omega(\sqrt f)$.  For
blocks that fill boxes of bounded aspect ratio,
Eq.~\eqref{eq:storage-volume-box} also matches the one-block term $f^{3/2}$.
Reserved gate/factory ancillas are not
counted as stored unknown data in the same $W$.

The proof of Eqs.~\eqref{eq:exact-storage}--\eqref{eq:storage-volume} follows.

\begin{proof}
Choose a minimum-weight nonidentity logical Pauli $L_b$ in block $b$, and split its support into sets of sizes $a_b=\lceil d_b/2\rceil$ and $d_b-a_b$. Let $E_1,E_2$ be the restrictions of $L_b$ to those sets. For each Pauli $F$ outside this support, the independent depolarizing channel assigns probabilities
\begin{align}
 P_1(F)&=(p/3)^{a_b}(1-p)^{d_b-a_b}\Pr(F),\\
 P_2(F)&=(p/3)^{d_b-a_b}(1-p)^{a_b}\Pr(F).
\end{align}
Set $m_F=\min(P_1(F),P_2(F))$ and $M_b=\sum_F m_F$. Since $p/3\leq1-p$,
\begin{equation}
 M_b=(p/3)^{a_b}(1-p)^{d_b-a_b}\geq q^{a_b}.
\end{equation}
Pairing these two errors decomposes the block channel into a component of weight $2M_b$ of the form $\mathcal N_b\circ\mathcal D_{L_b}$ and a remaining channel, where
\begin{equation}
 \mathcal D_{L_b}(\rho)=\tfrac12(\rho+L_b\rho L_b^\dagger)
\end{equation}
and $\mathcal N_b$ is a mixture of the errors $E_1F$. On half of a maximally entangled logical state, $\mathcal D_{L_b}$ can equivalently act by $L_b^T$ on the reference. It then commutes with every subsequent operation on the physical system.

Expand the product of block channels and let $S$ be the subset of blocks selecting the twirled component. The $|S|$ independent reference Paulis map the maximally entangled target projector to $2^{|S|}$ orthogonal rank-one projectors with equal weights. The pinched target therefore has operator norm $2^{-|S|}$. The conditional output fidelity is at most that norm, even after an arbitrary joint recovery. Averaging gives
\begin{equation}
 F_e\leq\mathbb E_S 2^{-|S|}=\prod_b(1-M_b)\leq\prod_b(1-q^{a_b}).
\end{equation}
Taking logarithms and using $-\log(1-x)\geq x$ proves Eq.~\eqref{eq:sum-storage}. Inverting $q^{\lceil d/2\rceil}\leq u$ requires $\lceil d/2\rceil\geq\lceil\log(1/u)/\log(1/q)\rceil$. Hence $d\geq2\lceil\log(1/u)/\log(1/q)\rceil-1$. This yields Eq.~\eqref{eq:distance-floor}. The BPT tradeoff then gives the volume bound.  Equation~\eqref{eq:storage-volume-box} was derived in the text from the same distance floor.
\end{proof}

\paragraph{Median-distance consequence.}
Put $a=\log(B/(4\varepsilon))/\log(1/q)$. Fewer than half the blocks satisfy
\begin{equation}
 d_b<2\lceil a\rceil-1.
 \label{eq:median}
\end{equation}
This inequality implies $\lceil d_b/2\rceil<a$, so $q^{\lceil d_b/2\rceil}>4\varepsilon/B$. Summing proves the count. The ceiling is essential. For example, one unencoded qubit with $B=n=k=d=1$ and $\varepsilon=p=0.01$ has $q=0.0033$ and $2a\simeq1.12670$. The integer cutoff in Eq.~\eqref{eq:median} is instead $1$.

\paragraph{Scope of the benchmark.}
The comparison keeps $k$ inside $\log(W/(k\varepsilon))$. It does not imply a lower bound with $\log(W/\varepsilon)$ uniformly over arbitrary occupancies. Consider the bounded-aspect logical regions in which the architecture upper bound reduces to $O(Wf+f^{3/2})$. For them, the $W<\sqrt f$ regime is dominated by one layer-code block. Eq.~\eqref{eq:storage-volume} supplies only a bound of order $Wf$ in the comparable logarithmic regime. The layer-code cells fill boxes of bounded aspect ratio, so Eq.~\eqref{eq:storage-volume-box} applies and adds a bound of order $f^{3/2}$ in the same regime. The upper bound $O(Wf+f^{3/2})$ is then matched up to constants for every $W$, within the stated occupancy, depth, geometry, and noise restrictions. Irregular regions additionally incur the fragmentation term in (A26).

The storage benchmark applies to fully occupied unknown-data blocks. Reserved logical qubits used for known gate ancillas or factory states do not count as stored unknown data in the same $W$. Comparisons of computational space must therefore account for working logical capacity separately.

\section{Reusable boundary-state composition theorem}
\label{app:abstract-composition}
The complete-circuit proof uses the schedule-specific restriction lemma, Lemma~\ref{lem:rectangle-restriction}. We record its abstract connected-component form here for reuse. This section introduces no additional hypothesis into Theorem~\ref{thm:A24}.

\begin{proposition}[Canonical rectangle restriction]
\label{prop:canonical-rectangle-restriction}
For every realized causal branch of the canonical finite slot catalog, the
global detector/effect matrix satisfies the rectangle restriction property:
if a connected detector-trivial component meets at most one active primitive (in the sense of Lemma~\ref{lem:rectangle-restriction}; primitives may run at the same time on other blocks),
then its restriction to a surrounding padded subchain is a valid relative
rectangle solution with the inherited boundary syndrome, last-round
records, and logical frame left arbitrary, and with exactly the same
protected relative effect.
\end{proposition}
\begin{proof}
This is Lemma~\ref{lem:rectangle-restriction}.  The required physical rows are
the uniformly local rows of $D^{\mathrm{loc}}$ from
Proposition~\ref{prop:uniform-local-detectors}.  Proposition~\ref{prop:local-suffices}
and Lemma~\ref{lem:canonical-gluing} show that complete boundary variables
suffice to glue and restrict them.  The full space
$\mathcal R_g^{\mathrm{full}}$ is only the algebraic closure used to audit boundary
relations.  Hence no nonlocal left-kernel basis is inserted into the fault
graph, and no perfect-cut assumption is introduced.
\end{proof}

\begin{theorem}[Abstract padded connected-component composition]
\label{thm:abstract-padded-composition}
Consider a linear phenomenological detector model whose mechanisms and
locations each belong to one block and one round, and let $\tau$ bound the
round separation of mechanisms adjacent in the fault graph (sharing a detector
row or a location).  The \emph{region} of an active rectangle is the set of
mechanisms on its blocks at rounds in its window.  Suppose that
(i) every detector row either involves mechanisms of a single block only, or
involves only mechanisms in the region of one active rectangle;
(ii) any two distinct active rectangles involving the same block are separated
on that block by at least $R_{\mathrm{pad}}>\tau$ idle rounds;
(iii) every detector-trivial connected component meeting the region of at most
one active rectangle has a valid relative restriction with its protected
effect preserved; and
(iv) protected active rectangles have relative fault distances
$\delta_g^{\mathrm{rel}}$ and idle rectangles have relative fault distance
$\delta_{\mathrm{mem}}^{\mathrm{rel}}$.  Then
\begin{equation}
 f_{\mathrm{ph}}\geq
 \min\left\{
   \min_g\delta_g^{\mathrm{rel}},\ \delta_{\mathrm{mem}}^{\mathrm{rel}},\
   1+\left\lfloor\frac{R_{\mathrm{pad}}-\tau}{\tau}\right\rfloor
 \right\}.                                                        \label{eq:composed-distance}
\end{equation}
If the detector/effect vector of every circuit mechanism is the sum of the
vectors of at most $c_1$ phenomenological mechanisms, then
\begin{equation}
 f_{\mathrm{circ}}\geq\left\lceil f_{\mathrm{ph}}/c_1\right\rceil.           \label{eq:circuit-distance}
\end{equation}
\end{theorem}
\begin{proof}
Take a detector-trivial pattern with nonzero protected effect.  By
Lemma~\ref{lem:componentwise}, one of its connected components $C$ is
itself detector trivial and has nonzero protected contribution.  Hypotheses
(i) and (ii) are (I1) and (I2) with a uniform padding, so the argument of
Lemma~\ref{lem:primitive-paths} applies verbatim: no edge joins the regions
of two distinct active rectangles.  A path from one region to another
contains a subpath that stays on one block between rounds at least
$R_{\mathrm{pad}}$ apart, so this subpath has at least $R_{\mathrm{pad}}/\tau$
edges.  If $C$ meets two regions, it therefore has at least
$R_{\mathrm{pad}}/\tau+1>\lfloor R_{\mathrm{pad}}/\tau\rfloor
=1+\lfloor(R_{\mathrm{pad}}-\tau)/\tau\rfloor$ mechanisms.  Otherwise $C$
meets the region of at most one active rectangle.  Hypothesis (iii) then
places it in one active or idle rectangle without changing its protected
relative effect, so its size is at least the corresponding local relative
distance.  The circuit-level statement follows by replacing each circuit
mechanism by its bounded phenomenological image.  Connectivity of that
image is not required.
\end{proof}

Hypothesis (i) cannot be dropped, even when (ii)--(iv) hold.  Let two active
rectangles run at the same time on different blocks.  Let a mechanism $a$ of
the first and a mechanism $b$ of the second flip exactly the same nonempty set
of detector rows, all counted as rows of the first rectangle.  Then $\{a,b\}$
is detector trivial, but it lies in neither rectangle.  Its restriction
$\{a\}$ to the first rectangle violates those rows, so neither relative
distance bounds it.  Such a pair can carry a nonzero protected effect while
every term on the right of Eq.~\eqref{eq:composed-distance} exceeds $2$.

For the canonical schedule, invariants (I1) and (I2),
Proposition~\ref{prop:canonical-rectangle-restriction} and Lemma~\ref{lem:relative-rectangle-distance}
verify the hypotheses of Theorem~\ref{thm:abstract-padded-composition} on data and factory blocks.
Eq.~\eqref{eq:composed-distance} then coincides with Eq.~(A15e) of
Theorem~\ref{thm:padded-protected-composition}, which is the protected composition input used in Theorem~\ref{thm:A16}.
The raw resource boundary lies outside the ordinary protected class. Lemma~\ref{lem:raw-quotient-distance}
handles it. Lemmas~\ref{lem:encoded-courier-distance} and~\ref{lem:earliest-stage-charging} handle
encoded courier changes.

\section{Reproducibility package}\label{sec:repro}

The submission includes \texttt{reproducibility\_checks.py}, \texttt{glue\_example\_check.py}, and \texttt{operational\_anchor.py}.  Running
\begin{equation*}
\texttt{python reproducibility\_checks.py}
\end{equation*}
checks the slab-cell boundary matrices derived below from the published condensation generators, including the $110$ pass-through and their $X\leftrightarrow Z$ duals.  It also tests all even prefix-parity words of lengths $2$ to $8$, longer deterministic stress words, and the GF(2) support-rank formula used by the slab criterion.  For the logical and detector layers, it checks the seven- and fifteen-qubit single-$Z$ syndrome maps; the $S$, $T$, $S_X$, and CNOT Kraus identities; T0--T7 detector matrices; boundary-state and gluing identities; one-bit teleportation and Pauli transport; and $SS_XS=e^{i\pi/4}H$ up to global phase.  Finally, it propagates single-location Paulis through the T8 master words for support weights $1$--$8$ and shuttle lengths $0$--$2$.  It transcribes the WB Sec.~VI~B items 3--8 junction supports in unit-cubic edge coordinates.  It checks the two surface-code subdivision identities.  The separate script \texttt{factory\_map\_audit.py} checks the Steane and punctured Reed--Muller transversal phase orientations and writes \nolinkurl{factory_map_audit.csv}.

The scripts above write \nolinkurl{t8_single_fault_audit.csv}, \nolinkurl{t8_master_routing_catalog.csv}, \nolinkurl{slab_cell_audit.csv}, \nolinkurl{wb_junction_support_catalog.csv}, and \nolinkurl{refinement_move_audit.csv}.  The matrix comparisons use tolerance $10^{-12}$.  The package includes a pinned \nolinkurl{requirements.txt} and \nolinkurl{environment-known-good.json}. The latter records the Python and package versions used for the archived numerical campaign.

The slab-cell calculation derives $H_{\rm end}=[1\;1]$ and $H_{\rm mid}=[1\;1\;1]$ from the published condensation generators. Their kernels are $\{00,11\}$ and $\{000,110,101,011\}$, including the $110$ pass-through.

\paragraph{Construction, distance, composition, and resource scripts.}
\texttt{layer\_code\_explicit.py} generates the complete check matrices of the
explicit realization (and of the single-chart transcription, as a negative
control) for any CSS input.  \texttt{slab\_gluing\_certificate.py} runs the
certificate of Sec.~\ref{sec:certificate} and writes
\nolinkurl{slab_cert_A_archived_all_words.csv},
\nolinkurl{slab_cert_A_archived_full_syndrome.csv},
\nolinkurl{slab_cert_B_complete_codes.csv}, \nolinkurl{slab_cert_C_forms.csv},
\nolinkurl{slab_cert_D_exhaustive_words.csv}, and
\nolinkurl{slab_cert_E_wall_controls.csv}.  Two instances are also exported with all check and qubit labels (\nolinkurl{explicit_layer_code_422_s2.npz},
\nolinkurl{explicit_layer_code_steane_s2.npz}).
\texttt{explicit\_layer\_code\_distance.py} computes the distances of
Table~\ref{tab:explicit-distance} with the CP-SAT solver wrapped in
\texttt{min\_weight\_logical.py}.  \texttt{distance\_lower\_bound\_check.py}
checks the plane-restriction and shortest-side steps of
Theorem~\ref{thm:explicit-distance} and compares its bound with these
distances (\nolinkurl{distance_lower_bound_check.csv},
\nolinkurl{distance_bound_vs_exact.csv}).  \texttt{frame\_propagation\_check.py}
checks the syndrome terms of (A15b) and the contained-component lemma.
\texttt{glue\_example\_check.py} checks the record-aware worked example.
\texttt{boundary\_composition\_check.py} compares the direct and composed
detector/effect maps on explicit blocks
(\nolinkurl{boundary_composition_check.csv}).
\texttt{integrated\_chain.py} builds, verifies and analyzes the integrated
circuit of Sec.~\ref{sec:integrated-chain} and writes
\nolinkurl{integrated_chain_results.json} (about eight minutes).
\texttt{make\_integrated\_outputs.py} turns it into
Table~\ref{tab:integrated-chain}, Fig.~\ref{fig:integrated-chain} and the
macros quoted in the text.
\texttt{resource\_defect\_check.py} checks the defective-resource lemmas, the
single-defect exactness of both factories, and the malignant-pattern counts
(\nolinkurl{resource_defect_check.csv}).  \texttt{two\_block\_measurement.py}
builds and analyzes the circuits of Sec.~\ref{sec:two-block}, with recorded
integer seeds (\texttt{tighten\_two\_block.py} reruns selected solves with a
longer time limit).  \texttt{resource\_estimate.py} produces the estimate of
Sec.~\ref{sec:resource-estimate}.  \texttt{make\_junction\_figure.py} draws
Fig.~\ref{fig:junction-geometry} from a generated instance.  These scripts
need NumPy, SciPy, Stim, ldpc (GF(2) rank and BP+LSD decoding), OR-Tools, and
Matplotlib.  The versions are pinned in \nolinkurl{requirements-revision.txt}
and installed with \texttt{pip install -r requirements-revision.txt}.
\nolinkurl{REVISION_RUNS.md} lists the exact commands and the time limits of
the CP-SAT runs.

The directory \nolinkurl{lean_threshold_repair/} contains Lean~4 proofs
(Lean 4.16.0, standard axioms only) of the destination-slot preparation of
Sec.~\ref{sec:gates}, the flux--cut identity and factory spectator bound in
the proof of Lemma~\ref{lem:courier-spectators}, and the mark-counting union
bound in the proof of Theorem~\ref{thm:A24}; they do not cover the full
threshold theorem, the translation of a compiled circuit into the detector
rows they model, or the quantum-noise extension.
The directory \nolinkurl{lean_universal_ft/} proves the accuracy part of
Theorem~\ref{thm:A24} in Lean~4, with the same version and axioms, from
explicitly named hypotheses: the bounds (A12)--(A14) of Theorem~\ref{thm:A11}
(from (A1), with $z^2$ in place of $ez$), the classical part of
Lemma~\ref{lem:A5} and the budget inequality from parameter conditions of the
form (A23), (A25) and (A28) are proved there, while Lemma~\ref{lem:A2}, the
parts of Lemma~\ref{lem:A9}, Lemma~\ref{lem:witness-classification} and
Theorem~\ref{thm:A16} that the proof uses, the quantum part of
Lemma~\ref{lem:A5} and the ideal-output step remain hypotheses, listed in
\nolinkurl{lean_universal_ft/LEAN_LEDGER.md}.

The scripts \texttt{wb\_microscopic\_\allowbreak bridge\_audit.py} and
\texttt{wb\_exact\_cell\_\allowbreak patch\_audit.py} audit finite patches of
the single-chart transcription (Table~\ref{tab:wb-support}).  Their cell
certificate omits the ordinary checks that touch a designated port and does not
evaluate frontier syndrome, so it does not certify $\ker H_{\rm end}$ or
$\ker H_{\rm mid}$.  Part~A of \texttt{slab\_gluing\_\allowbreak certificate.py}
shows this: it feeds every boundary word to the same cell solver
(\nolinkurl{slab_cert_A_archived_all_words.csv}) and evaluates each witness on
every check of its patch (\nolinkurl{slab_cert_A_archived_full_syndrome.csv}).
No result in this Supplement uses these two scripts; the slab statements rest on
the complete-code certificate of Sec.~\ref{sec:certificate}.
\texttt{wb\_layer\_code\_\allowbreak instance.py} builds the truncated
single-chart incidence family, which serves only as a negative control
(Sec.~\ref{sec:supp-negative}).

\paragraph{Operational-anchor files.}
Running \texttt{python operational\_anchor.py} regenerates four items. (i) It recomputes the incidence values $r_{\mathrm{inc}}^{(\infty)}=1$, $r_{\mathrm{inc}}^{(G)}=2$, and the maximum support weight $6$, from \texttt{wb\_junction\_support\_catalog.csv}. (ii) It regenerates \texttt{finite\_instance\_slab\_certificate.csv} for a stacked $4\times4$ toric CSS code ($n=96$, $k=6$), with minimum passing thickness $t_{\min}=3$. (iii) It regenerates \texttt{phenomenological\_mw\_demo.csv} for distance-$3$ and $5$ toric codes. (iv) It regenerates \texttt{operational\_constants.csv}. The complete script sequence is listed in \texttt{run\_verification.sh}.

\section{Canonical schedule, local detectors, and boundary-state gluing}\label{sec:catalog}

For each primitive $g$, the physical decoder uses a uniformly local detector catalog $D_g^{\mathrm{loc}}$. The complete stabilizer transition space $\mathcal R_g^{\mathrm{full}}$ is a separate algebraic closure for boundary-state consistency. Its elements are not automatically physical detector rows. They are not inserted into the fault graph merely because they belong to a left kernel.

\subsection{Binary Pauli boundary coordinates}
We represent an $n$-qubit Pauli, modulo phase, by a binary symplectic vector
$p=(x\mid z)\in\mathbb F_2^{2n}$.  $J$ denotes the standard symplectic
form.  At every cut, we choose an independent stabilizer generator matrix
$H\in\mathbb F_2^{r\times 2n}$ and a complete symplectic logical basis.  The
boundary syndrome is
\begin{equation}
 s=HJp^T,
 \tag{S1}
\end{equation}
and the logical-frame vector $\lambda$ is the vector of commutators of $p$
with the chosen logical partners.  The map $p\mapsto(s,\lambda)$ has kernel
exactly the stabilizer row space.  Thus $(s,\lambda)$ is a complete coordinate
for the Pauli class modulo stabilizers.  An inherited error at a fault-free cut
need not have $s=0$.  The classical boundary datum is the vector $\rho$ of
reported-record deviations of the last round before the cut:
$\rho=\Pi s+\mu_\partial$.  Here $\Pi$ gives the syndrome of each measured
check through the generators, and $\mu_\partial$ are the record flips of that
round (Eq.~(A15-rec)).  A cut carries $(s,\lambda,\rho)$.

For each primitive $g$, let $e_g$ denote its phenomenological fault bits.
Let $\delta_g$ denote the values of its detector rows, including the rows
that straddle its input cut.  The physical local detector/effect system
has the form \begin{align}
 \delta_g&=D_g^{\mathrm{loc}}e_g+A_g^{\mathrm{loc}}s_g^{\rm in}
 +P_g^{\mathrm{loc}}\rho_g^{\rm in},\tag{S2}\\
 \lambda_g^{\rm out}&=L_g\lambda_g^{\rm in}+C_gs_g^{\rm in}+E_ge_g,\tag{S3}\\
 o_g&=Q_g\lambda_g^{\rm in}+G_gs_g^{\rm in}+F_ge_g,\tag{S4}
\end{align} with the output variables of (A15a$'$).  Here $o_g$
contains any committed protected effect of the slot.  A pattern is
detector-trivial when every $\delta_g$ vanishes.  The syndrome terms $C_g$,
$G_g$ record how the representatives chosen at the two cuts differ by
stabilizers (see the discussion of (A15b)).  They vanish in the idle example
below, where both cuts use the same representatives.

\subsection{Uniformly local physical detector catalog}
We generate the local rows from the following finite set of \emph{master templates}. We obtain a block-size-dependent row only by translating one of these templates to one of the finitely many labeled local geometries of the refined lattice. Hence there are constants $r_{\rm det},a_{\rm det},b_{\rm det}=O(1)$ with the following properties. Every row is contained in a radius-$r_{\rm det}$ spacetime ball. Every row touches at most $a_{\rm det}$ phenomenological mechanisms. Every mechanism touches at most $b_{\rm det}$ rows. These bounds arise from the finite template types, not from the dimension of a block-size-dependent relation space.

We write $m_t(C)\in\mathbb F_2$ for a flip of the reported eigenvalue of a
measured Pauli check $C$ at the indicated half-integer measurement time.
Let $E$ be the net phenomenological Pauli mechanism in a bounded interval.
We write $\chi_C(E)=1$ when $E$ anticommutes with $C$ after propagation to
the relevant slice.  For an edge ancilla, $\iota_e$ denotes a wrong $Z_e$
eigenvalue at $|0\rangle$ preparation.  $\nu_e$ denotes a flipped final $Z_e$
readout.  All sums below are over $\mathbb F_2$.  We understand the
$X\leftrightarrow Z$ dual templates to apply wherever the opposite CSS type
is extracted.

\paragraph{T0: consecutive measurement of one persistent check.}
For any check $C$ measured in two consecutive rounds,
\begin{align}
 d_C^t&=m_{t-1/2}(C)+m_{t+1/2}(C)+\chi_C(E_t)=0,
 \tag{T0a}\\
 D_C^t&=[\,1\;1\mid\chi_C\,].
 \tag{T0b}
\end{align}
This is the only temporal template in an idle window and is also used for
$A_v$, $B_p$, and $\widetilde s_j$ during repeated gauged rounds.

\paragraph{T1: bounded same-slice dependency.}
If a bounded local set of simultaneously measured checks obeys
$C_1\cdots C_r=I$ (including the known sign convention), then
\begin{equation}
 d_{\rm dep}^t=\sum_{i=1}^r m_t(C_i)=0,
 \qquad D_{\rm dep}^t=[\,1\;1\;\cdots\;1\,].
 \tag{T1}
\end{equation}
The number $r$ is uniformly bounded. These are the optional space-only
meta-check rows mentioned in the spacetime-code construction. Adding them can
only further restrict the detector-trivial set.

\paragraph{T2: bounded merge/split relation.}
Suppose a local transition has input checks $A_1,\ldots,A_r$ and output checks
$B_1,\ldots,B_s$. Their Pauli products agree on the common boundary,
$\prod_iA_i=\prod_jB_j=:C$.  The physical transition row is
\begin{align}
 d_{A\to B}&=\sum_i m_-(A_i)+\sum_j m_+(B_j)
   +\chi_C(E_\partial)=0,
 \tag{T2a}\\
 D_{A\to B}&=[\,\mathbf1_r\;\mathbf1_s\mid\chi_C\,].
 \tag{T2b}
\end{align}
The construction instantiates only relations supported inside one bounded transition cell.
T0 is the special case $r=s=1$ with no change of check type.

\paragraph{T3: explicit gauging-entry rows.}
Let the modified check be
$\widetilde s_j=s_j\prod_{e\in\mu_j}Z_e$, where the pairing path $\mu_j$ has
uniformly bounded length. Let $p$ be a unit-square cycle, or a bundle cycle $p=\{(e,c),(e,c')\}$ of two parallel copies of one edge (Corollary~\ref{cor:edge-multiplicity}).  For a bundle cycle the sums in (T3b) and (T4b) run over the two copies, so these rows have weight three.  At the first deformed round the two endpoint rows are
\begin{align}
 d_{\widetilde s_j}^{\rm in}
 &=m_-(s_j)+m_+(\widetilde s_j)
   +\sum_{e\in\mu_j}\iota_e+\chi_{\widetilde s_j}(E_{\rm in})=0,
 \tag{T3a}\\
 d_{B_p}^{\rm in}
 &=m_+(B_p)+\sum_{e\in p}\iota_e+\chi_{B_p}(E_{\rm in})=0.
 \tag{T3b}
\end{align}
There is no additional macroscopic entry row for the product of all $A_v$
outcomes. That product is the committed logical-measurement effect. The
$A_v$ records use T0 once a second deformed round exists. Their open temporal
endpoint is exactly the endpoint used in the timelike-distance argument.

\paragraph{T4: explicit gauging-exit rows.}
At the return to the undeformed code,
\begin{align}
 d_{\widetilde s_j}^{\rm out}
 &=m_-(\widetilde s_j)+m_+(s_j)
   +\sum_{e\in\mu_j}\nu_e+\chi_{s_j}(E_{\rm out})=0,
 \tag{T4a}\\
 d_{B_p}^{\rm out}
 &=m_-(B_p)+\sum_{e\in p}\nu_e+\chi_{B_p}(E_{\rm out})=0.
 \tag{T4b}
\end{align}
T3, T0 on the repeated deformed checks, and T4 are the local detector
generators listed for gauging measurement in the Williamson--Yoder gauging construction~\cite{WilliamsonYoderGauging}.
T1 is added when the code has bounded local relations.

\paragraph{T5: product-state birth and terminal readout.}
For a bounded-support $Z$ check $C=\prod_{q\in S}Z_q$ following $|0\rangle$
preparation, and for the dual terminal $Z$ readout of the same support,
\begin{align}
 d_C^{\rm birth}&=m_+(C)+\sum_{q\in S}\iota_q+\chi_C(E_{\rm birth})=0,
 \tag{T5a}\\
 d_C^{\rm death}&=m_-(C)+\sum_{q\in S}\nu_q+\chi_C(E_{\rm death})=0.
 \tag{T5b}
\end{align}
The $X$-basis versions are identical after exchanging $X$ and $Z$. T0--T2
and these endpoint rows tile encoded $|0\rangle/|+\rangle$ birth, protected
logical readout, and encoded discard.

\paragraph{T6: raw injection, courier, and factory slots.}
These introduce no new detector-row species.  The protected
$Z_qZ_{B_0}$ or $Z_{B_j}Z_{B_{j+1}}$ measurement is a one- or two-block
instance of T0--T4.  The final $X_q$ or $X_{B_j}$ readout is an instance
of T5.  The two teleportation outcome bits and the product of Gauss outcomes
are protected effects stored in $o_g$ or the Pauli frame, not extra detector
vertices.  Factory slots are finite compositions of the same templates.

\paragraph{Displayed measurement/preparation submatrix.}
For one modified check with $\mu_j=\{e_1,\ldots,e_\ell\}$ and $R$ deformed
rounds, order the measurement columns as
$(m_0(s_j),m_1(\widetilde s_j),\ldots,m_R(\widetilde s_j),m_{R+1}(s_j))$.
Let
\begin{equation}
 B_R=
 \begin{bmatrix}
 1&1&0&\cdots&0\\
 0&1&1&\ddots&\vdots\\
 \vdots&\ddots&\ddots&\ddots&0\\
 0&\cdots&0&1&1
 \end{bmatrix}
 \in\mathbb F_2^{(R+1)\times(R+2)}
 \tag{T7a}
\end{equation}
be the path-incidence matrix in time. Let $\mathbf u_1,\mathbf u_{R+1}$ denote
the first and last standard basis columns of $\mathbb F_2^{R+1}$.  If we
suppress only the appended local Pauli-commutator columns, the exact
preparation/measurement submatrix is
\begin{equation}
 D_{\widetilde s_j}^{(0)}=
 \left[\,B_R\;\middle|\;\mathbf u_1\mathbf1_\ell^T\;\middle|\;
 \mathbf u_{R+1}\mathbf1_\ell^T\,\right],
 \tag{T7b}
\end{equation}
with column groups $(m_0,\ldots,m_{R+1}\mid
\iota_{e_1},\ldots,\iota_{e_\ell}\mid
\nu_{e_1},\ldots,\nu_{e_\ell})$.  Thus the first row is T3a, the last row is
T4a, and all interior rows are T0.  The $B_p$ block is the same construction
with the two undeformed-$s_j$ measurement columns deleted.  The $A_v$ block
is the interior bidiagonal temporal part because $A_v$ has open deformation
endpoints.  Appending the $\chi$ columns leaves row weight and column
incidence uniformly bounded, because all supports and transition circuits
are local.

\paragraph{Nearest-neighbor extraction circuit words.}
For each labeled support $C$, choose the canonical radius-$R_*$ interaction ball
from Proposition~\ref{prop:nn-extraction}. It has a reserved routing ancilla
and one reserved contact microvertex adjacent to each possible support label.
On this refined nearest-neighbor routing graph, root the lexicographically
first spanning tree at the ancilla site. Then take its depth-first traversal.
The route segments $R_{C,i}$ below are the consecutive pieces of this fixed
walk between first visits to the contact microvertices assigned to
$q_1,\ldots,q_w$. For
$C=Z_{q_1}\cdots Z_{q_w}$, the measured circuit word is
\begin{align}
 |0\rangle_a;&\;R_{C,1};\mathrm{CNOT}_{q_1\to a};R_{C,2};\cdots
 \notag\\[-2pt]
 &\mathrm{CNOT}_{q_w\to a};R_{C,w+1};M_Z(a),
 \tag{T8a}
\end{align}
and for $C=X_{q_1}\cdots X_{q_w}$ the measured circuit word is
\begin{align}
 |+\rangle_a;&\;R_{C,1};\mathrm{CNOT}_{a\to q_1};R_{C,2};\cdots
 \notag\\[-2pt]
 &\mathrm{CNOT}_{a\to q_w};R_{C,w+1};M_X(a).
 \tag{T8b}
\end{align}
Retracing the tree completes the traversal, so every moved data or ancilla
label returns to its canonical site.  If $V_*$ is the largest number of
interaction sites in a radius-$R_*$ ball, the shuttle uses at most
$2(V_*-1)$ nearest-neighbor SWAPs and at most $w_{\max}$ data--ancilla
CNOTs.  Thus the T8 word length is uniformly bounded by the explicit canonical routing construction.  Bounded local density gives a
bounded-degree conflict graph for these words. This yields an $O(1)$ coloring,
constant extraction depth, and bounded fault spread.  Equations T0--T8 form
the explicit local detector and extraction catalog used by the proof.

\paragraph{Catalog bounds.}
Let $w_{\max}$ be the largest extracted-check weight. Let $\ell_{\max}$ be
the largest pairing-path length. Let $r_{\max}$ be the largest number of
check records participating in one bounded local dependency/merge/split
relation. Let $q_{\rm ball}$ be the largest number of phenomenological
data-Pauli mechanisms whose propagated support can meet one catalog
neighborhood during one slot. All four are constants fixed by the finite
local geometry. The displayed rows then touch at most
\begin{equation}
 \begin{split}
 a_{\rm det}\leq\max\{&2+q_{\rm ball},\,r_{\max},\,
 r_{\max}+q_{\rm ball},\\
 &2+\ell_{\max}+q_{\rm ball},\,5+q_{\rm ball},\,
 1+w_{\max}+q_{\rm ball}\}.
 \end{split}
 \tag{T9}
\end{equation}
Here the $5$ is the worst unit-square endpoint row (one check record plus four
edge preparation/readout bits). Harmless zero terms are omitted for a
particular template. Conversely, a record column occurs in at most two T0
rows plus $O(1)$ same-slice/transition rows. An edge preparation or readout
column occurs only in the bounded set of endpoint rows incident on that edge.
A data-Pauli column can meet only catalog neighborhoods intersecting one
constant-radius spacetime ball. Let $n_{\rm nb}$ be the maximum number of such
neighborhoods and $c_{\rm row}$ the maximum number of their rows containing
one mechanism. Then $b_{\rm det}\leq 2+n_{\rm nb}c_{\rm row}=O(1)$.
Thus both row weight and column incidence are bounded by inspectable catalog
constants, not by the dimension of the full relation space.

\subsection{T8 single-fault circuit check}
The circuit-level reduction in the preceding analysis is analytic. The source package also contains an exhaustive finite regression check of the displayed T8 master words. The check faults each circuit location in turn with every nonidentity Pauli on the support of that location (three possibilities after a one-qubit preparation or before measurement, and fifteen after a CNOT or SWAP). The remaining Clifford word then propagates the fault. The resulting row records
\begin{align}
 v_{\rm ph}&=(e_{\rm bdry},m,\chi_C(e_{\rm bdry}),d_{T0}), \notag\\
 d_{T0}&=m+\chi_C(e_{\rm bdry})\pmod 2 . \tag{T10}
\end{align}
The calculation instantiates both $Z$- and $X$-check T8 words for check weights $1\le w\le8$ and reversible nearest-neighbor shuttle words of route lengths $0,1,2$. The file \texttt{t8\_master\_routing\_catalog.csv} records all 48 master words, including the operation word, return-to-canonical flag, location count, and maximum single-fault phenomenological image weight. The regression check enumerates 10,008 single-location Pauli faults and finds a maximum image weight of $10$ on this regression family. The detailed spanning-tree construction supplies the route for any bounded local support.

\subsection{The full transition-relation space is an algebraic closure}
We embed both sides of a transition in the union of qubits present at that
boundary.  We supply fresh ancillas with their known product-state
stabilizers.  We supply departing qubits with their final readout
observables.  Let $H^-$ and $H^+$ be the resulting binary symplectic
generator matrices.  The complete algebraic space of fault-independent
stabilizer relations is
\begin{equation}
 \mathcal R_g^{\mathrm{full}}
 =\{(u,v):uH^-=vH^+\}.
 \tag{S5}
\end{equation}
Equivalently, it is the left kernel of the vertically stacked matrix
$[H^-;H^+]$.  Equation~(S5) characterizes the \emph{algebraic closure} of
valid transition relations.  We do not take an arbitrary basis of this space
as the physical detector catalog.  A macroscopic dependency in
$\mathcal R_g^{\mathrm{full}}$ is a derived algebraic relation, not a
fault-graph detector vertex.

Every local row listed above becomes an element of the appropriate transition relation space once its boundary coordinates are included. Eq.~(S5) is therefore a useful consistency check. Conversely, the proof of Proposition~\ref{prop:local-suffices} needs only the listed local rows together with the complete boundary variables $(s,\lambda,\rho)$. The proof does not assert $\operatorname{rowspan}D_g^{\mathrm{loc}}=\mathcal R_g^{\mathrm{full}}$ for an entire block. Additional full-space relations remain valid algebraic identities. The restriction/gluing proof does not require choosing them as primitive rows or expressing them as physical detector vertices.

\subsection{Canonical gluing table}
We glue adjacent slots only by identifying the complete syndrome, last-round
records, and logical frame of every retained block.  A discarded block has no
identification.  A newly born block instead receives the fixed product-state
input boundary specified above.  We list the allowed local adjacencies below.
All others are compositions of these rows or are disjoint simultaneous slots.

\begin{table}[t]
\caption{Allowed local adjacencies.  At every retained wire, the complete
$(s,\lambda,\rho)$ output is identified with the next input.  The rows give the
order of slots along a wire.  By (I2), two primitives that share a block are
separated on it by $R_{\rm pad}(B)$ idle rounds. These rounds are left implicit where
the right slot is itself a primitive.}
\label{tab:gluing}
\centering
\begin{tabular}{l l}
\hline\hline
Left slot & Right slot \\
\hline
idle & idle / gauging entry / readout / \\
 & raw injection / encoded courier / factory \\
gauging exit & idle / protected readout \\
birth & idle / gauging entry \\
raw injection & idle / encoded courier \\
encoded courier & idle / encoded courier / factory \\
factory & idle / gauging / readout \\
readout & discard or retained-wire idle \\
\hline\hline
\end{tabular}
\end{table}

We obtain the global \emph{physical} detector/effect system by taking the
block direct sum of Eqs.~(S2)--(S4), identifying the complete
$(s,\lambda,\rho)$ variables on retained wires, and eliminating internal
boundary variables. Because $(s,\lambda)$ is a complete Pauli-class
coordinate, future records and protected effects depend on the past faults
only through it. Because every catalog row compares at most two consecutive
rounds, future detector rows read past records only through $\rho$. This
fiber product is therefore exact for the local physical detector system, as
\texttt{boundary\_composition\_check.py} confirms on explicit blocks. Equation~(S5) separately checks the algebraic
consistency of the boundary semantics. It is not a prescription to add all
left-kernel rows to the graph.

\paragraph{Worked two-idle expansion of the gluing example of Lemma~\ref{lem:canonical-gluing}.}
\label{ex:gluing-supp}
We use the notation of (S2)--(S4) and (A15a$'$). The worked example has two idle primitives of one round each on one persistent check $C$, with fault bits
$e_t=(f_t,\mu_t)^\top$. These primitives have
\begin{align*}
 D_t^{\mathrm{loc}}&=[\,1\;1\,],\quad A_t^{\mathrm{loc}}=P_t^{\mathrm{loc}}=[1],\\
 \delta_t&=\rho^{\rm in}_t+s^{\rm in}_t+f_t+\mu_t,\\
 s^{\rm out}_t&=s^{\rm in}_t+f_t,\qquad \rho^{\rm out}_t=s^{\rm out}_t+\mu_t,\\
 L_t&=[1],\quad C_t=0,\quad E_t=[\,1\;0\,],\\
 \lambda^{\rm out}_t&=\lambda^{\rm in}_t+f_t .
\end{align*}
We identify $(s,\rho,\lambda)$ at the mid-cut and eliminate it. This gives
Eqs.~(A15-ex2)--(A15-ex3), identical to the two-round idle circuit written as a single
primitive. The script \texttt{glue\_example\_check.py} checks this on all $2^7$ assignments of
$(f_1,\mu_1,f_2,\mu_2,s_{\rm in},\rho_{\rm in},\lambda_{\rm in})$. It also checks a variant of the
example whose rows
$f_t+\mu_t+s^{\rm in}_t+s^{\rm out}_t=0$ accept a record error as a syndrome change. This
illustrates local-catalog sufficiency with complete boundary variables. It does not replace
the general gluing proof.

To restrict, set all fault components to zero except one connected component $C$. Keep the induced boundary variables at the cuts around $C$. The restricted subchain still satisfies the same local physical equations. We compare the restricted subchain with fault-free propagation of the same inherited boundary variables, so $s_L$, $\rho_L$, $s_R$ and $\rho_R$ may be nonzero. This is the precise sense in which local detector generation suffices for Lemma~\ref{lem:rectangle-restriction} and Proposition~\ref{prop:canonical-rectangle-restriction}.

\subsection{Courier identity and relative resource frame}
For both the raw courier and the encoded courier, the ideal logical algebra is one-bit
teleportation.  Let $m$ be the outcome bit of $Z_qZ_b$ and $n$ be the outcome
bit of $X_q$, with $b$ initialized to $|+\rangle$. Then
\begin{equation}
 X_b^m Z_b^n\,\langle n_X|_q\,\Pi_m(Z_qZ_b)
 \bigl(|\psi\rangle_q|+\rangle_b\bigr)
 = e^{i\phi_{mn}}\frac{|\psi\rangle_b}{2}.
 \tag{S6}
\end{equation}
The same identity holds for logical Paulis on encoded blocks.  An incoming
resource Pauli is therefore a boundary condition transported to the retained
block.  The stage-relative error variable is the difference between the
actual outgoing frame and this fault-free transported frame.  This is the
$\Delta r_j$ used by the encoded-courier and earliest-stage lemmas.

\subsection{Scripts and outputs}
The script \texttt{reproducibility\_checks.py} derives the slab-cell parity matrices, writes \texttt{slab\_cell\_audit.csv}, enumerates the T8 single-location fault images in \texttt{t8\_single\_fault\_audit.csv}, and writes the 48 routing words to \texttt{t8\_master\_routing\_catalog.csv}. \texttt{glue\_example\_check.py} checks the worked two-idle gluing example above. The fault CSV records the circuit location, inserted Pauli, boundary Pauli image, measurement-record flip, commutator with the extracted check, and local T0 detector signature.

\section{Single-error resource-coordinate maps}\label{sec:resource-maps}

The detailed factory map is
\begin{equation}
 \mathcal F_Q=\mathrm{Dec}_Q\circ\mathcal R_Q\circ\mathrm{Syn}_Q
 \circ U_Q^{\rm tr}\circ\mathrm{Enc}_Q .
 \tag{S6a}
\end{equation}
For the Steane $7\!\to\!1$ factory, $Q=[[7,1,3]]$. $\mathrm{Enc}_Q$
prepares encoded $|+\rangle$. $U_Q^{\rm tr}$ is the fixed transversal
$S/S^\dagger$ orientation. Its ideal output is encoded $|Y\rangle$.
Seven preassigned $|Y\rangle$ candidates supply the seven physical phase
rotations through the phase-teleportation identity. For the punctured
Reed--Muller $15\!\to\!1$ factory, $Q=[[15,1,3]]$. $U_Q^{\rm tr}$ is the
standard transversal $T/T^\dagger$ orientation. Its ideal output is encoded
$|A\rangle$. This transversal operation is implemented coordinatewise with fifteen preassigned
$|A\rangle$ candidates. We read the syndrome map $\mathrm{Syn}_Q$ from the
$X$-check columns below. $\mathcal R_Q$ maps each weight-one syndrome to the
corresponding single-$Z$ correction, and $\mathrm{Dec}_Q$ keeps the one
logical output. This is the always-output version of the standard
code-based factories. It corrects the syndrome rather than using it for
postselection. Script \texttt{factory\_map\_audit.py} enumerates the two
CSS codeword cosets. It checks directly that $(S^\dagger)^{\otimes7}$
gives logical $S$ on the Steane code, and that $(T^\dagger)^{\otimes15}$
gives logical $T$ on the punctured Reed--Muller code. It also rechecks
uniqueness of all single-$Z$ syndrome columns.

We use the following circuit-to-coordinate convention for the single-defect recovery of Lemma~\ref{lem:A5}. Coordinate permutations give equivalent descriptions. For the Steane block, we label the seven coordinates by the nonzero vectors $v\in\mathbb F_2^3$. For the punctured Reed--Muller block, we label the fifteen coordinates by the nonzero vectors $v\in\mathbb F_2^4$. The $X$-check syndrome of a single $Z_i$ is the column $v_i$. All listed columns are nonzero and distinct, so every single-coordinate $Z$ error has a distinct nonzero syndrome.

A defective slot assigned to coordinate $i$ may be in any state and may be entangled with other systems. It acts after the pure-$X/Z$ teleportation identity and Pauli-frame update as an operator $I\otimes K_I+Z_i\otimes K_Z$, where $K_I,K_Z$ act only on the defective slots and the other systems. This is an element of $\operatorname{span}\{I,Z_i\}$ tensored with operators on those systems, in general not a product (Lemma~\ref{lem:defective-teleport}). Suppose a conditional sign-correction resource is preallocated. Its slot is attached to the same coordinate $i$ as the principal injection it corrects. A defect of either slot, or of both, then stays in this span. This is the explicit map used by the single-defect recovery argument (Lemma~\ref{lem:A5}).

\begin{table}[t]
\caption{Steane $[[7,1,3]]$ coordinate convention. The syndrome column also serves as the coordinate label $v_i$. A defective slot at coordinate $i$ acts within $\operatorname{span}\{I,Z_i\}$.}
\label{tab:steane-map}
\centering
\begin{tabular}{c c}
\hline\hline
$i$ & $v_i\in\mathbb F_2^3$ ($X$-check syndrome of $Z_i$) \\
\hline
1 & 001\\
2 & 010\\
3 & 011\\
4 & 100\\
5 & 101\\
6 & 110\\
7 & 111\\
\hline\hline
\end{tabular}
\end{table}

\begin{table}[t]
\caption{Coordinate convention for the punctured Reed--Muller $[[15,1,3]]$ code. The fifteen transversal rotation labels are the nonzero linear forms $x\mapsto v_i\!\cdot x$ on $\mathbb F_2^4$. $v_i$ is also the single-$Z_i$ syndrome column. A defective slot at coordinate $i$ acts within $\operatorname{span}\{I,Z_i\}$.}
\label{tab:rm-map}
\centering
\begin{tabular}{c c}
\hline\hline
$i$ & $v_i\in\mathbb F_2^4$ ($X$-check syndrome of $Z_i$)\\
\hline
1 & 0001\\
2 & 0010\\
3 & 0011\\
4 & 0100\\
5 & 0101\\
6 & 0110\\
7 & 0111\\
8 & 1000\\
9 & 1001\\
10 & 1010\\
11 & 1011\\
12 & 1100\\
13 & 1101\\
14 & 1110\\
15 & 1111\\
\hline\hline
\end{tabular}
\end{table}

\begin{table*}[t]
\caption{Factory map fixed in the preceding analysis. We fix the phase orientation ($S$ versus $S^\dagger$, or $T$ versus $T^\dagger$) once, so that the ideal decoded output is the displayed resource. Different conventional orientations differ only by known Clifford/frame updates.}
\label{tab:factory-map}
\centering
\begin{tabular}{@{}l c c c c@{}}
\toprule
Output & Code & Candidate layer & Syndrome used for recovery & Output rule \\
\midrule
$|Y\rangle$ & Steane $[[7,1,3]]$ & 7 coordinatewise phase injections & 3-bit $X$-check syndrome & correct, then decode \\
$|A\rangle$ & punctured RM $[[15,1,3]]$ & 15 coordinatewise $T/T^\dagger$ injections & 4-bit $X$-check syndrome & correct, then decode \\
\bottomrule
\end{tabular}
\end{table*}

\paragraph{What the tables establish.}
For either code, no two weight-one $Z$ errors share an $X$-check syndrome. Every weight-one syndrome is nonzero. Thus any predetermined decoder that maps each weight-one syndrome to its weight-one representative returns the ideal encoded state when at most one coordinate is defective, whatever the defective state is. A defective output therefore requires defective slots at two distinct coordinates. This is the finite input needed for the quadratic local-stochastic recursion in Sec.~\ref{sec:ft}. With the recovery used here, every pair of $Z$ errors is malignant ($105$ pairs for the Reed--Muller factory, $21$ for the Steane factory). The output error of the ideal always-output Reed--Muller factory is therefore $105q_c^2+O(q_c^3)$, with $q_c$ the per-coordinate error, not the $35q_c^3$ of postselected distillation. \texttt{resource\_defect\_check.py} enumerates both.

\paragraph{Role in the complete proof.}
These tables complete the mapping from circuit elements to coordinates for the standard transversal candidate assignment. Together with the explicit factory map (S6a), the courier identity, and the finite slot catalog, they give the resource-interface data used in the scheduled-circuit theorem (Theorem~\ref{thm:A16}).

\section{Incidence and refinement verification}\label{sec:incidence-refinement}
\label{sec:wb-support-reconstruction}\label{sec:refinement-certificate}
Table~\ref{tab:wb-support} lists the six junction supports. Lemma~\ref{lem:constant-refinement}
gives the two local-Clifford subdivision identities. The files
\nolinkurl{wb_junction_support_catalog.csv} and \nolinkurl{refinement_move_audit.csv} record the
corresponding coordinates and GF(2) row-space checks. These coordinates specify a
combinatorial transcription. The asymptotic arguments require only a uniform finite cell radius.
\section{Operational outputs}
\label{sec:supp-operational}

The following table collects the numerical values referenced in the preceding analysis.

\begin{table*}[t]
\caption{Selected operational values used by the main text.}
\label{tab:supp-operational-summary}
\scriptsize
\setlength{\tabcolsep}{5pt}
\renewcommand{\arraystretch}{1.12}
\begin{tabular}{@{}p{3.3cm}p{4.1cm}p{8.0cm}@{}}
\toprule
Anchor & Regenerated value & Scope \\
\midrule
WB junction support / radii & max support weight $6$; $r_{\rm inc}^{(\infty)}=1$, $r_{\rm inc}^{(G)}=2$ & Six WB Sec.~VI~B line-junction cells; junction-incidence transcription \\
T8 extraction & $48$ master words; $10{,}008$ single-location Pauli faults; max phenomenological image weight $10$ & T8 master-word family \\
Factory phase map & Steane $(S^\dagger)^{\otimes7}\mapsto S_L$; RM15 $(T^\dagger)^{\otimes15}\mapsto T_L$ & codeword-phase and syndrome check \\
Slab-rank demo & stacked toric CSS instance, $n=96$, $k=6$, minimum passing $t=3$ & rank-criterion example \\
Explicit realization & seven inputs, $n$ up to $10{,}936$; $k=K$; slab operators at every height/column & complete-code certificate (Table~\ref{tab:slab-certificate}) \\
Decoder sanity checks & toric $d=3,5$; gauging strip $d=3,5,7$ & MWPM sanity checks under simplified noise \\
Single-chart BP--OSD memory sweep (negative control) & $L=3,4,5,6$; finite crossing near $p\approx0.10$ & CSS code-capacity memory data; not architecture schedule $p_{\rm th}$ \\
Numerical campaign scope & finite memory, primitive, stage-composed, and continuous algebraic code-switch diagnostics & Finite-size checks only; no architecture threshold is inferred \\
\bottomrule
\end{tabular}
\end{table*}

\paragraph{Incidence radius.}
Every endpoint listed in \texttt{wb\_junction\_support\_catalog.csv} has $L^\infty$ distance at most $1$ from the junction vertex $(0,0,0)$ on the unit cubic lattice. The cubic-lattice vertex-graph ($L^1$) distance is at most $2$ (e.g.\ endpoint $(0,1,1)$). Every support weight is at most $6$. The resulting constants are $r_{\mathrm{inc}}^{(\infty)}=1$ (max $L^\infty$ endpoint radius) and $r_{\mathrm{inc}}^{(G)}=2$ (max vertex-graph distance). The max support weight is $6$. These values describe the single-chart transcription kept as a negative control. The slab theorem is stated for the explicit realization, whose block-size-independent locality constant is supplied by Lemma~\ref{lem:wb-cell-locality} (every check in the unit $L^\infty$ ball of one vertex, weight at most six). The exported explicit instances have the same values: $L^\infty$ radius $1$, vertex-graph radius at most $2$ and weight at most $6$.

\paragraph{Finite-instance slab ledger.}
The stacked code is the direct sum of three independent periodic $4\times4$ toric codes. We partition the columns of $H_X$ and $H_Z$ into three contiguous layer blocks of $32$ qubits. For $S=$ the first $t$ blocks, Eqs.~\eqref{eq:slab-rank-x} and~\eqref{eq:slab-rank-z} give left-hand sides $2,4,6$ for $t=1,2,3$ respectively. These equal $k=6$ only at $t=3$. Both CSS sectors agree. The CSV columns are \texttt{code\_id}, \texttt{n}, \texttt{k}, \texttt{t}, \texttt{S\_size}, \texttt{lhs\_X}, \texttt{lhs\_Z}, pass/fail flags, and a scope note.

\paragraph{Code-capacity MWPM demo (toric).}
We apply independent bit-flip and phase-flip code-capacity noise of probability $p$ to each data qubit, with one perfect syndrome measurement. We decode the $X$ and $Z$ sectors separately, using minimum-weight perfect matching on the toric check graph (PyMatching). A shot is a logical failure if either residual anticommutes with a nontrivial logical of the opposite type. We report Wilson score intervals. The CSV records the decoding convention used for this finite sanity check. The CSV labels this demo ``phenomenological''; the noise is code-capacity as stated here.
\begin{figure}[t]
\centering
\includegraphics[width=\columnwidth]{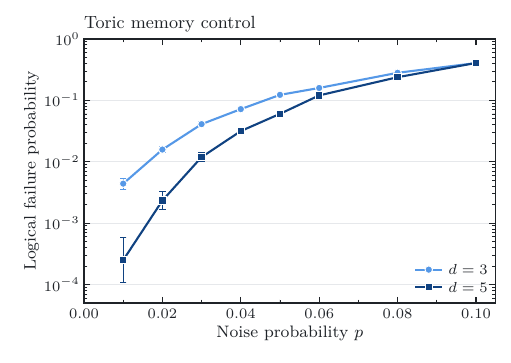}
\caption{Sanity check of minimum-weight perfect-matching (MWPM) decoding under code-capacity noise, on toric codes at distances $3$ and $5$. The plot shows the logical error rate under the finite code-capacity decoder test described in the surrounding text.}
\label{fig:supp-mw-demo}
\end{figure}

\paragraph{Gauging-rectangle sanity check (MWPM).}
The script \texttt{gauging\_rectangle\_mwpm.py} attaches a lattice-surgery-style path-strip gauging graph to a rotated surface-code logical $Z$ at $d\in\{3,5,7\}$. It decodes the deformed CSS code with PyMatching, under code-capacity $X/Z$ data noise. It writes the results to \texttt{gauging\_rectangle\_mwpm.csv}. The observed suppression resembles that of a growing distance: the logical error rate at $d{=}5$ is below that at $d{=}3$ for $p\le0.06$. This is a sanity check of a deformed surface-code/path-strip building block, under code-capacity $X/Z$ data noise.

\paragraph{Analytic illustrations moved from the preceding analysis.}
The following plots visualize two closed-form bounds used in the proofs. They contain no fitted or simulated data. We keep them here so the main text can prioritize the slab and architecture schematics.
\begin{figure}[t]
\centering
\includegraphics[width=\columnwidth]{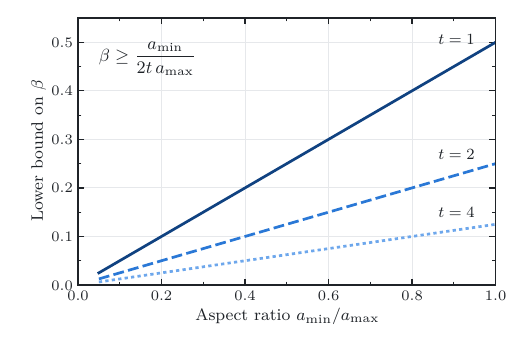}
\caption{An analytic bound on relative expansion, used in the local gauging argument.}
\label{fig:supp-relative-expansion}
\end{figure}

\begin{figure}[t]
\centering
\includegraphics[width=\columnwidth]{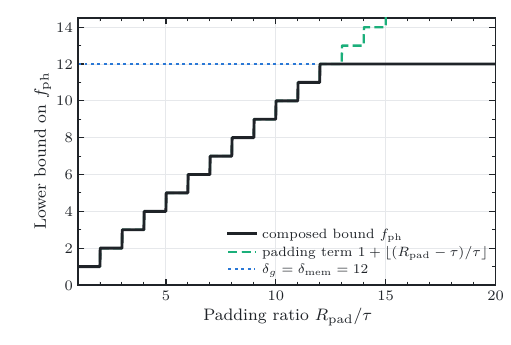}
\caption{Representative behavior of the padding term in the composed-distance bound.}
\label{fig:supp-padded-composition}
\end{figure}

\paragraph{Verification workflow.}
\nolinkurl{run_verification.sh} records the complete finite verification sequence. \nolinkurl{run_bridge_verification.sh} records the cell-specific sequence. The revised package also records the deterministic checks rerun during preparation of these documents.

\section{Extended numerical results}
\label{sec:supp-numerics}
The numerical campaign combines algebraic checks with Monte Carlo tests of memory decoding, a local gauging primitive, a stage-composed schedule, and a continuous algebraic base$\rightarrow$gauged$\rightarrow$base code switch with persistent encoded data. The scripts cover the source transcription, local incidence, detector identities, refinement moves, resource maps, and fault propagation. These calculations characterize the implemented finite-size models. They do not assign a numerical value to the asymptotic threshold in Theorem~\ref{thm:A24}.

The circuit-level campaigns that show a clean crossing all use surface codes. The gauging primitive uses the rotated surface code of distance $d$. The stage-composed and continuous campaigns use the unrotated planar surface code of distance $L$. This code is built as the hypergraph product of two length-$L$ repetition codes, with $n=L^2+(L-1)^2$ data qubits. These two campaigns gauge a weight-$L$ logical representative with a strip of $L$ ancilla qubits. They therefore test the gauging interface and the detector bookkeeping of a code switch, not the layer-code geometry. The complete two-block measurement of Sec.~\ref{sec:two-block} runs on explicit layer-code blocks. The truncated layer-code family built from the single-chart cells serves only as the negative control of Sec.~\ref{sec:supp-negative}.

\subsection{Campaign setup}
The continuous code-switch circuit removes the main weakness of the stage-composed model (Sec.~\ref{sec:stage-composed}). It never resets the data block between the undeformed and deformed stages. Its transition rules are algebraic rather than a gate-by-gate rendering of every Williamson--Baspin defect cell. Hence the three-dimensional realization still enters through the slab proof and junction-incidence construction.

The SI1000-like baseline assigns two-qubit depolarizing strength $p$, single-qubit and ordinary idle strength $p/10$, measurement flips $5p$, reset noise $2p$, and data idle-wait noise $2p$. PyMatching decodes Stim detector error models (DEMs) using MWPM. The heavy and continuous headline runs use exact graphlike DEMs.

\begin{table*}[t]
\caption{Summary of the checks and numerical campaigns.}
\label{tab:supp-final-campaign}
\begin{tabular}{p{0.26\textwidth}p{0.48\textwidth}p{0.18\textwidth}}
\toprule
Item & Test & Result\\ \midrule
Explicit layer-code realization & complete check matrices, seven inputs; gluing forms, exhaustive words, walls & $k=K$; slab operators at every height (Table~\ref{tab:slab-certificate})\\
Two-block layer-code measurement & complete circuits, Choi-state input, exact fault distance & Table~\ref{tab:two-block}\\
T8 extraction & single-location Pauli propagation & 10,008 faults; max image wt. 10\\
Resource maps & Steane and punctured RM15 algebraic maps & passed\\
Single-chart memory control (negative control) & BP--OSD, $L=3,4,5,6$ & crossing near $0.10$\\
Gauging primitive (rotated surface code) & exact-DEM SI1000-like MWPM, $d=3,5,7,9,11$ & crossing $\simeq4.12\times10^{-3}$\\
Stage-composed (planar surface code) & exact-DEM, $L=3,5,7,9,11$ & $4.64\times10^{-3}$ ($R=d$), $4.43\times10^{-3}$ ($R=2d$)\\
Continuous code switch (planar surface code) & base$\to$gauged$\to$base, $L=3,5,7,9,11$; $4.534\times10^6$ shots & Jeffreys crossing medians $4.47,4.43,4.33\times10^{-3}$ for $G=d,2d,3d$\\
Thin vs.\ thick interface & deformed-code construction on two 3D toric codes, $L=3$--$6$ & cut obstruction confirmed (Table~\ref{tab:interface-check})\\
Truncated single-chart SI1000-like (negative control) & incidence-based control & no clean four-size crossing\\
\bottomrule
\end{tabular}
\end{table*}

\subsection{Deterministic checks}
The source-cell script derives $H_{\rm end}$ and $H_{\rm mid}$ from the published condensation generators, including the $110$ middle-cell pass-through and the $X\leftrightarrow Z$ duals.  We check the slab theorem itself on complete explicit codes (Sec.~\ref{sec:certificate}).

We check the prefix-parity recurrence on all even words through length eight and on longer deterministic stress words. We evaluate the rank criterion on concrete CSS instances. The stacked-toric control has minimum passing slab thickness $t=3$. We check the two surface-code subdivision identities used for constant refinement at the stabilizer level.

For the detector schedule, the scripts check T0--T7 parity matrices, boundary-state coordinates, transition relations, and fiber-product gluing. The T8 routing calculation covers both CSS orientations, check weights $1$--$8$, and reversible shuttle words. It enumerates 10,008 single-location nonidentity Pauli faults. It finds maximum phenomenological image weight ten on this regression family. The bounded-radius construction in the preceding analysis supplies the general route.

The resource calculations separately check one-bit teleportation, Pauli transport, $SS_XS=e^{i\pi/4}H$ up to phase, and the Steane $7\to1$ and punctured Reed--Muller $15\to1$ phase orientations.  The factory circuit has zero logical failure in the noiseless checks.

The core scripts are \texttt{reproducibility\_checks.py}, \texttt{slab\_interface\_audit.py}, \texttt{glue\_example\_check.py}, and \texttt{factory\_map\_audit.py}.  CSV ledgers retain the slab cells, junction supports, refinement moves, T8 words and fault images, factory maps, and operational constants.

\subsection{Memory, gauging, and stage-composed controls}\label{sec:stage-composed}
\begin{figure*}[t]
\centering
\includegraphics[width=\textwidth]{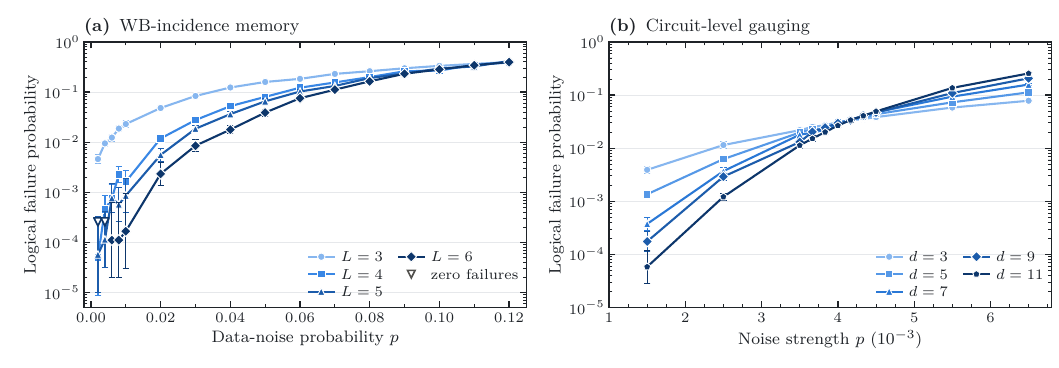}
\caption{Finite building-block diagnostics. Panel (a) shows code-capacity BP--OSD decoding on the
truncated single-chart incidence family. This is a negative control. Panel (b) shows the exact-DEM circuit-level
gauging primitive under SI1000-like noise. Error bars show pointwise Wilson
95\% intervals. Open downward triangles mark the upper end of the Wilson
interval for a zero-failure observation. These are finite-model controls.}
\label{fig:building-controls}
\end{figure*}
\paragraph{Memory.}
We decoded the truncated single-chart incidence family (negative control; Sec.~\ref{sec:supp-negative}), at $L=3,4,5,6$, under independent code-capacity $X/Z$ noise, using BP--OSD in each CSS sector; a shot fails if either residual anticommutes with a logical of the opposite type. Consecutive sizes are Wilson-separated at $p=0.02$--$0.04$, $0.06$ and $0.07$ (at $p\le0.01$ the larger sizes have too few failures to separate). The four curves merge between $p\simeq0.10$ and $0.12$. The $L=3$ and $L=6$ curves meet only at $p=0.12$. A separate growing HGP memory family gives the same qualitative control behavior.

\paragraph{Gauging primitive.}
We extended the local SI1000-like gauging primitive to $d=3,5,7,9,11$ on the rotated surface code. All five sizes show monotone suppression at $p=1.5,2.5,3.5\times10^{-3}$. The smallest-versus-largest crossing is $p_\times\simeq4.12\times10^{-3}$.

\paragraph{Stage-composed schedule.}
A stage-composed protocol decodes the idle, noisy gauging, and final stages separately. The campaign used five sizes through $L=11$, exact graphlike DEMs, and $2.475\times10^6$ Monte Carlo shots over 120 parameter points. The archived run also contains the gauging primitive above, with $1.48\times10^6$ shots over 60 points, for a total of $3.955\times10^6$ shots over 180 points. For $R=d$ the five-size ordering is Wilson-separated at $p=0.0015,0.0025,0.0035$, with crossing $4.64\times10^{-3}$. For $R=2d$ the ordering remains separated through $p=0.004$, with crossing $4.43\times10^{-3}$. In both schedules the fitted slope of $\log p_L$ changes sign across the crossing.

\begin{figure*}[t]
\centering
\includegraphics[width=0.94\textwidth]{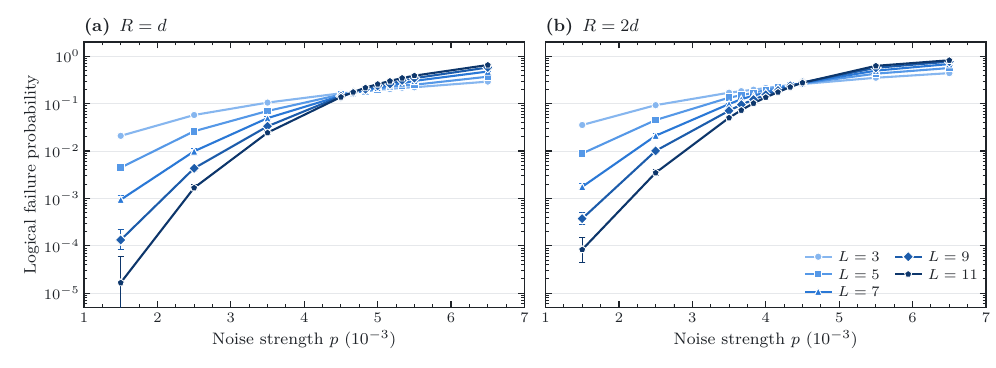}
\caption{Stage-composed SI1000-like stress test on planar surface codes (hypergraph products of repetition codes). Five sizes, $L=3,5,7,9,11$, keep the suppression of errors at low $p$ for both $R=d$ and $R=2d$. The crossings between the smallest and largest size occur at about $4.64\times10^{-3}$ and $4.43\times10^{-3}$.}
\label{fig:supp-heavy-stage}
\end{figure*}

\subsection{Continuous algebraic base$\rightarrow$gauged$\rightarrow$base code-switch circuits}
The largest numerical experiment keeps the same encoded data block, a planar surface code of distance $L$, through the entire algebraic code switch. At entry, a modified gauged generator, together with strip operators, represents each old $X$ stabilizer. The product of these operators reproduces the undeformed check. The switch introduces the deformed $ZZ$ joints at the same time. The code verifies $H_X^{\rm gauge}(H_Z^{\rm gauge})^T=0$ rather than deleting residual anticommuting rows. The exit step implements the inverse boundary relation. Detector records span both the transition edges and the repeated deformed rounds in one Stim circuit.

\begin{figure*}[t]
\centering
\includegraphics[width=0.325\textwidth]{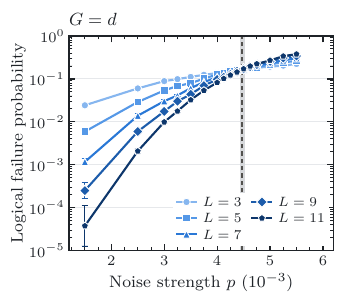}\hfill
\includegraphics[width=0.325\textwidth]{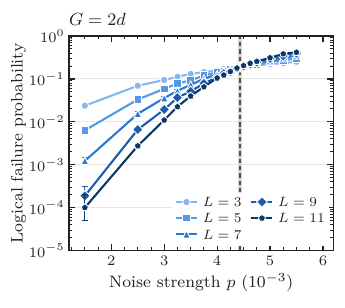}\hfill
\includegraphics[width=0.325\textwidth]{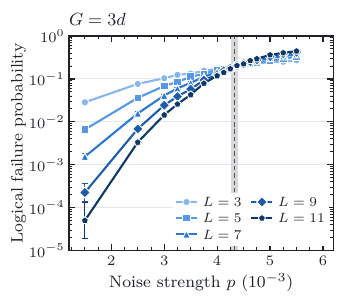}
\caption{Continuous algebraic base$\rightarrow$gauged$\rightarrow$base code-switch circuit on the planar surface code of distance $L$ under the SI1000-like parameterization for $G=d,2d,3d$ (left to right).  The same encoded block is used throughout.  Pointwise bars are Wilson $95\%$ intervals. The vertical markers and gray bands show the medians and conditional 95\% intervals of the smallest-versus-largest Jeffreys posterior crossing.  The transition rules implement the stabilizer/check relations used by the model rather than a gate-by-gate rendering of every Williamson--Baspin defect cell.}
\label{fig:supp-continuous}
\end{figure*}

For each $L=3,5,7,9,11$, the final campaign tests $G=d,2d,3d$ (Fig.~\ref{fig:supp-continuous} and Table~\ref{tab:supp-continuous-crossing}).  The dataset contains 255 parameter points and $4.534\times10^6$ shots.  All 15 $p=0$ controls have zero failures.  Every transition-identity check passes.  Every headline DEM is graphlike.  At $p=0.0035$ the end-to-end failure probabilities are
\begin{equation*}
\begin{array}{c|ccccc}
G & L=3&5&7&9&11\\\hline
 d &.1111&.0795&.0609&.0438&.0324\\
2d &.1308&.0924&.0729&.0511&.0399\\
3d &.1326&.1125&.0811&.0576&.0428
\end{array}
\end{equation*}
and the consecutive-size Wilson intervals are separated for these rows.  Five-size suppression remains monotone through at least $p=0.004$ for all three durations.  Consecutive-size Wilson intervals are separated at every tested $p$ from $0.0025$ to $0.00375$ for all three durations, and also at $p=0.0015$ for $G=d$ and $3d$.  For $G=2d$ at $p=0.0015$ the $L=9$ and $L=11$ intervals overlap.

We sample independent Jeffreys posteriors for the $L=3$ and $L=11$ binomial rates and linearly interpolate the first crossing. This gives medians $4.471\times10^{-3}$, $4.431\times10^{-3}$, and $4.328\times10^{-3}$ for $G=d,2d,3d$. The corresponding conditional $95\%$ posterior crossing bands are $[4.426,4.522]$, $[4.392,4.466]$, and $[4.265,4.393]\times10^{-3}$. Their full envelope is therefore $[4.265,4.522]\times10^{-3}$. This envelope describes Monte Carlo/interpolation uncertainty only. It does not include finite-size-scaling or microscopic-model systematics. Tripling the noisy gauged interval shifts the median crossing by about $3.2\%$.

\subsection{Finite-size scaling diagnostics}
A crossing seen between only two sizes could be accidental. The final campaign therefore also records all-size monotonicity, the Wilson-separated intervals between consecutive sizes, and the slope of $\log p_L$ versus $\log L$. For each duration, the slope is strongly negative at low $p$ and changes sign in the same $4.3$--$4.5\times10^{-3}$ region as the endpoint crossing. This all-size trend does not depend on the posterior calculation, which uses only the smallest and largest sizes.

\begin{table*}[t]
\caption{Continuous-circuit finite-size diagnostics.  The posterior bands are conditional on the smallest-versus-largest interpolation and are not systematic uncertainty bands for an asymptotic threshold.}
\label{tab:supp-continuous-crossing}
\scriptsize
\setlength{\tabcolsep}{4pt}
\begin{tabular}{c c c c c}
\toprule
$G$ & monotone through & Wilson-separated at & Jeffreys crossing median & conditional $95\%$ band\\\midrule
$d$  & $0.00425$  & $0.0015$--$0.00375$ & $4.471\times10^{-3}$ & $[4.426,4.522]\times10^{-3}$\\
$2d$ & $0.004125$ & $0.0025$--$0.00375$ & $4.431\times10^{-3}$ & $[4.392,4.466]\times10^{-3}$\\
$3d$ & $0.004125$ & $0.0015$--$0.00375$ & $4.328\times10^{-3}$ & $[4.265,4.393]\times10^{-3}$\\
\bottomrule
\end{tabular}
\end{table*}

At $p=0.0015$, the logical error rate of the $G=d$ circuit decreases from $p_L=2.425\times10^{-2}$ at $L=3$ to $3.75\times10^{-5}$ at $L=11$, a decrease by a factor of about $6.5\times10^2$. This checks that the suppression seen at $L=3,5,7$ continues when $L=9,11$ are added.

Point-level CSV output includes shots, failures, Wilson bounds, exact-DEM and transition-check flags, detector/error counts, code sizes, round counts, and stopping conditions.  The final dataset and deterministic crossing analysis are in \nolinkurl{numerical/continuous_transition/threshold_estimate/}.

\subsection{Negative controls, factories, and interpretation}\label{sec:supp-negative}
\texttt{wb\_layer\_code\_\allowbreak instance.py} builds the truncated single-chart incidence family from the single-chart junction incidences. For the $3$-qubit repetition input ($L=3$), the family has $n=66$ and $k=1$. The construction discards noncommuting candidate checks and condenses spurious boundary modes until $k=1$. Hence the family is not a layer code, and it is not evidence for the slab theorem. The family does not show a clean $L=3>4>5>6$ SI1000-like circuit-level crossing under the tested schedule. The circuit-level runs on this family also required approximate DEM decomposition. For that reason, the headline circuit results use planar surface codes. Their detector error models are exactly graphlike. They do not test the layer-code geometry.

The source package retains the Steane and punctured Reed--Muller factory maps, finite SI1000-like probes with correct noiseless behavior, and three-dimensional routing coordinates. These check the displayed gadget maps. They are not a multilevel factory-threshold calculation. Coherent-overrotation and leakage toy models are also exploratory. The local-stochastic Pauli theorem is not extended to general CPTP or leakage noise. No efficient-decoder threshold is inferred from MWPM or BP--OSD performance.

\begin{figure*}[t]
\centering
\begin{minipage}{0.48\textwidth}\centering
\includegraphics[width=\linewidth]{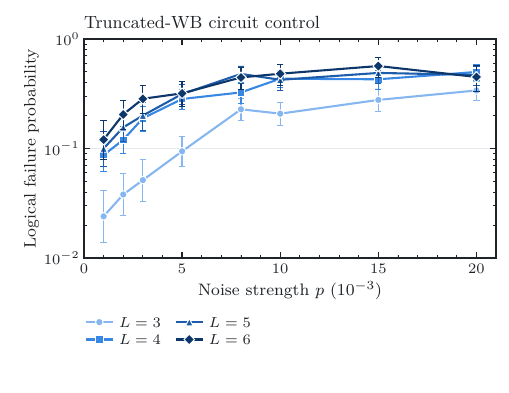}
\end{minipage}\hfill
\begin{minipage}{0.48\textwidth}\centering
\includegraphics[width=\linewidth]{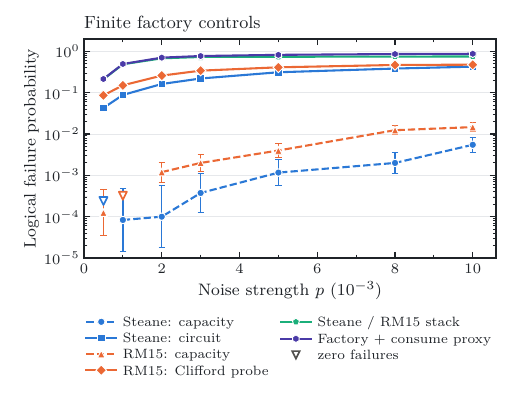}
\end{minipage}
\caption{Diagnostic controls. Left: the truncated single-chart SI1000-like schedule. This is a negative control: it lacks the clean all-size ordering used for the headline result. Right: finite Steane and Reed--Muller capacity, Clifford-circuit, and consumption-proxy controls with the proper noiseless convention. Open downward triangles mark the upper end of a Wilson 95\% interval when zero failures were observed.}
\label{fig:supp-controls}
\end{figure*}

\subsection{Files and interpretation boundary}
The principal files are \nolinkurl{numerical/continuous_transition/final_transition_heavy.py}, the final crossing campaign in \nolinkurl{numerical/continuous_transition/threshold_estimate/} (including \nolinkurl{all_points.csv} and \nolinkurl{fit_threshold_estimate.py}), \nolinkurl{numerical/stage_composed/paper_stim_validation.py}, \nolinkurl{numerical/stage_composed/all_points.csv}, and \nolinkurl{numerical/stage_composed/HEAVY_VERIFICATION_REPORT.md}, together with the core verification scripts listed in \nolinkurl{run_verification.sh}.  The final continuous crossing campaign contains $4.534\times10^6$ shots. The stage-composed campaign contains $2.475\times10^6$ shots ($3.955\times10^6$ together with the gauging primitive, which shares its output file).

The arbitrary-size slab theorem for the explicit realization, Williamson--Yoder spacetime cleaning, the global restriction/composition proof, the existence of a positive committed-MW threshold, and the asymptotic resource bounds are analytic results. The continuous model is an algebraic surface-code code-switch schedule with noisy detector histories and persistent encoded data. It does not reconstruct each published Williamson--Baspin defect cell as a gate-by-gate Stim circuit. Accordingly, the observed $4.3$--$4.5\times10^{-3}$ structure is only a finite-size diagnostic of that model.

\section{Complete two-block measurement on explicit layer-code blocks}
\label{sec:two-block}

The surface-code campaigns of Sec.~\ref{sec:supp-numerics} prepare $Z$-basis
data and check one final logical-$Z$ observable. As a result, they do not
test the reported measurement bit, both logical sectors, spectator
logicals, or the action on an unknown, entangled input.  The script
\texttt{two\_block\_measurement.py} tests all four on a complete circuit for
one joint logical measurement between two explicit layer-code blocks.

\paragraph{Circuit.}
Each block is the explicit realization of the $[[4,2,2]]$ input at spacing
$s=2$ ($n=224$, $K=2$, $d_X=5$, $d_Z=4$; Table~\ref{tab:explicit-distance}).
We measure logical qubit~1 of each block jointly, $P=\overline X_1^{(a)}
\overline X_1^{(b)}$, using Williamson--Yoder gauging. The gauging attaches
a planar grid $G$ to the single-layer slab representatives of
Theorem~\ref{thm:slab-resolved} ($12$ port qubits per block), with an
ancilla qubit on every edge of the grid. The checks are Gauss-law checks on
the grid vertices, unit-square flux checks, and the original $Z$ checks
deformed along shortest grid paths. Logical qubit~2 of each block is a
spectator. We measure every check with its own ancilla qubit and CNOTs, $X$
checks before $Z$ checks in each round, for $2s=4$ rounds before, during,
and after the deformation. We prepare the edges in $|0\rangle$ and read
them in $Z$. The edge readouts fix a gauging byproduct, which we apply to
the Pauli frame. The noise model is uniform circuit noise of strength $p$:
two-qubit depolarizing after every CNOT, one-qubit depolarizing on every
data and edge qubit in every round, and flips after every reset and before
every measurement, including the final data readout.

\paragraph{Input and observables.}
Each of the four logical qubits starts maximally entangled with a noiseless
reference qubit. Noiseless multi-qubit measurements prepare the entangled
input, and their outcomes enter the observables. After the protocol, eight
stabilizer generators fix the output Choi state. We test these generators in
two experiments. An $X$-basis readout tests the reported bit,
$m+x_{R_1^a}+x_{R_1^b}$, and the four $X$-sector frames
$\overline X_j^{(\cdot)}+x_{R_j^{(\cdot)}}$. A $Z$-basis readout tests
$\overline Z_1^{(a)}\overline Z_1^{(b)}+z_{R_1^a}+z_{R_1^b}$ and the two
spectator $Z$ frames. Without noise, all detectors and all eight observables
are deterministic, and the protocol has zero failures. This certifies that,
for an arbitrary entangled input, the circuit implements the projective
measurement of $P$ with the correct reported outcome. It also certifies that, for such an input, the circuit acts as the identity on both spectators.

\paragraph{Interfaces.}
We compare several grids. Three of them join the two port regions through a bridge of $w=1,2,3$
parallel rows, with each block's ports kept on their own planar grid. One grid is a single
planar grid spanning both blocks. The last grid is the same single grid, but with two ancillas on every edge instead of one. The cut between the two blocks' ports has $1,2,3,5$ and $10$ edges,
respectively.

\paragraph{Short undetectable fault patterns.}
For every observable we compute the fault distance of the complete circuit: the fewest fault mechanisms that flip the observable without firing a detector. We obtain it with the CP-SAT formulation of \texttt{min\_weight\_logical.py} and the CSS sector reduction described there (Table~\ref{tab:two-block}). The value is exact wherever the solver proves optimality, and given as a bracket otherwise. We compute the deformed-code distances the same way, at the code level. Cut obstruction: the deformed code's $X$ distance equals the bridge width. In the circuit, a single fault on the one-edge bridge flips $\overline Z_1^{(a)}\overline Z_1^{(b)}$ without firing a detector. This is the logical $X(\delta T)$ from Proposition~\ref{prop:cut-obstruction}. It is realized as an $X$ fault on the bridge edge, which changes the byproduct frame by $\overline X_1^{(a)}$.

\paragraph{Results.}
The reported bit $m$ has fault distance $4$ for every interface.  This equals
the number of deformed rounds.  That number bounds a timelike string of
flipped Gauss-law records.  The block distance $d_Z=4$ does not limit it.
The weight-$4$ $Z$ logicals flip only the spectator.  The lightest $Z$-type
operator of one block that anticommutes with $\overline X_1$ has weight $10$
(exact; \texttt{reported\_bit\_spacelike\_check.py}).  With $R=5$ rounds the
fault distance of $m$ is exactly $5$ through the three bridges and the
spanning grid (Sec.~\ref{sec:two-block-scaling}).  The spectators are
unaffected by the interface.  Their $X$ frames have fault distance $4=d_Z$
for every interface, and their $Z$ frames are at least $4$ (at least $5$ for
four of the five interfaces).  The measured pair's $Z$ sector is where the
interface matters.  With a bridge of $w$ rows, the fault distance of
$\overline Z_1^{(a)}\overline Z_1^{(b)}$ is exactly $w$ for $w=1,2,3$.  A
single fault on a one-edge bridge flips it undetectably, although both
blocks have distance at least four.  The planar grid spanning both blocks
restores it to exactly $5$, the blocks' $X$ distance.  With two ancillas per
edge the solver proves at least $4$ and finds a pattern of weight $5$.  The
deformed-code distance $\widetilde d_X$ shows the same pattern at the code
level ($w$ for the bridges, $5$ for both grids).  The sampled failure rates
of $\overline Z_1^{(a)}\overline Z_1^{(b)}$ follow the same ordering: $71$,
$68$ and $5$ failures in $1000$ shots for $w=1,2,3$ (Wilson $95\%$ intervals
$[5.7,8.9]\%$, $[5.4,8.5]\%$ and $[0.2,1.2]\%$), none for the grid (upper end
$0.38\%$), and $2$ for the doubled grid ($[0.05,0.73]\%$).  The one- and
two-row bridges fail at similar rates because an even width detects a single
bridge fault but cannot correct it (Sec.~\ref{sec:two-block-scaling}).  The
failure rate of the reported bit, $1.8$--$6.1\%$, does not improve with the
interface.  This is consistent with its interface-independent fault
distance.  It is highest for the doubled grid, whose Gauss-law checks have
twice the weight.  The spectator frames fail in at most $3$ of $1000$ shots
in the $X$ sector and never in the $Z$ sector.  Every run uses a recorded
integer seed, listed in \nolinkurl{two_block_mc.csv}.  These blocks are small
($d\le5$).  The extraction measures each check with its own ancilla rather
than through the routed schedule of Proposition~\ref{prop:nn-extraction}.
The experiment tests the complete logical action and the interface
mechanism.  Section~\ref{sec:two-block-scaling} repeats it at four block
sizes, and Sec.~\ref{sec:two-block-routed} with the routed schedule on three
input codes.

\begin{table*}[t]
\caption{Complete two-block measurement on explicit $[[4,2,2]]$ layer-code
blocks ($s=2$, four rounds per phase).  ``Cut'' is the number of grid edges
separating the two blocks' ports.  $\widetilde d_X$, $\widetilde d_Z$ are the
distances of the deformed code (exact; $^\ast$exact because the solver found
$4$ and Proposition~\ref{prop:gauging-distance} gives
$\widetilde d_Z\ge d_Z=4$).  The fault distances are for the complete
circuit and each observable.  An entry $a$--$b$ means the solver proved a lower
bound $a$ and found an undetectable fault pattern of weight $b$ within its
time limit.  Failure rates come from decoding with BP+LSD at $p=0.002$ with
$1000$ shots per basis (four runs of $250$ with recorded seeds).  A rate of
$0.0\%$ has Wilson $95\%$ upper end $0.38\%$.  ``Spect.'' labels the spectator frames $\overline X_2^{(a)}$ and $\overline Z_2^{(a)}$.}
\label{tab:two-block}
\centering
\scriptsize
\setlength{\tabcolsep}{3.5pt}
\begin{tabular}{@{}lrrrrrrrrrrrr@{}}
\toprule
 & & & & & \multicolumn{5}{c}{circuit fault distance} & \multicolumn{3}{c}{failure rate} \\
\cmidrule(lr){6-10}\cmidrule(l){11-13}
Interface & edges & cut & $\widetilde d_X$ & $\widetilde d_Z$ & $m$ & $\overline X_1^{(a)}$ & $\overline X_2^{(a)}$ & $\overline Z_1\overline Z_1$ & $\overline Z_2^{(a)}$ & $m$ & $\overline Z_1\overline Z_1$ & spect.\ $X$/$Z$ \\
\midrule
bridge, $w=1$ & 156 & 1 & 1 & 4$^{\ast}$ & 4 & 4--10 & 4 & 1 & 4--12 & 2.7\% & 7.1\% & 0.1\%/0.0\% \\
bridge, $w=2$ & 163 & 2 & 2 & 4$^{\ast}$ & 4 & 4--12 & 4 & 2 & 5--12 & 1.8\% & 6.8\% & 0.2\%/0.0\% \\
bridge, $w=3$ & 170 & 3 & 3 & 4$^{\ast}$ & 4 & 4--10 & 4 & 3 & 5--13 & 3.2\% & 0.5\% & 0.2\%/0.0\% \\
grid, multiplicity 1 & 184 & 5 & 5 & 4$^{\ast}$ & 4 & 4--10 & 4 & 5 & 5--12 & 3.1\% & 0.0\% & 0.3\%/0.0\% \\
grid, multiplicity 2 & 368 & 10 & 5 & 4$^{\ast}$ & 4 & 4--10 & 4 & 4--5 & 5--12 & 6.1\% & 0.2\% & 0.1\%/0.0\% \\
\bottomrule
\end{tabular}
\end{table*}

\subsection{Scaling with block size}
\label{sec:two-block-scaling}
A second campaign repeats the measurement at four block sizes.  The circuits
come from \texttt{two\_block\_measurement.py}, generalized to iceberg inputs
$[[k+2,k,2]]$ and free spacing.  For the parameters of
Table~\ref{tab:two-block}, the generator produces the same circuits,
character for character.  Each block is the explicit realization of one of two inputs. The first is the $[[4,2,2]]$ input at spacing $s=2,3,4,5$ ($n=224$, $504$, $896$, $1400$; $d_X=2s+1$ and $d_Z=2s$, Table~\ref{tab:explicit-distance}). The second is the $[[6,4,2]]$ input ($K=4$) at $s=2,3,4$.  Every phase has $R=2s+1$ rounds, at least as large as both block
distances.  The interfaces are the one-row bridge at every size, bridges of
$w=2,3$ rows at $s=3,4$, and the spanning grid with one or two ancillas per
edge.  As a baseline, the same blocks idle for the same $3R$ rounds without
gauging.  The noise model, input and observables are the same as those
described above, at $p\in\{0.5,1,2,3,4,6\}\times10^{-3}$.

\begin{figure*}[t]
\centering
\includegraphics[width=\textwidth]{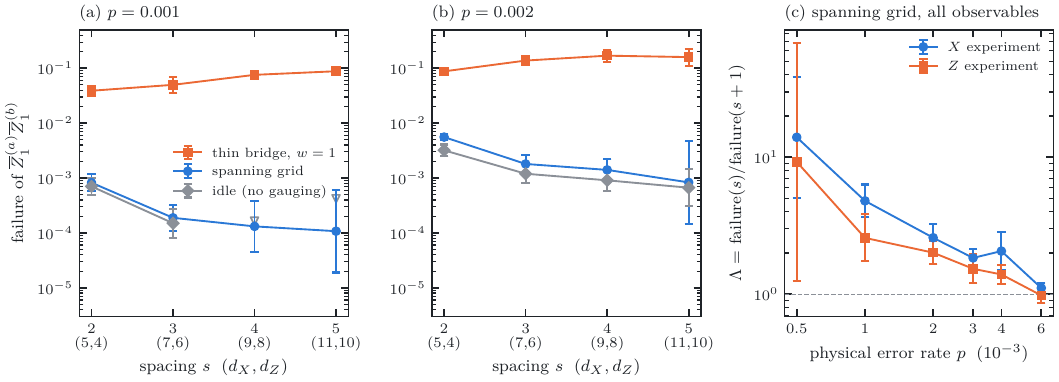}
\caption{Joint measurement at growing block size.  Panels (a) and (b) show the failure rate of the $Z$ sector of the measured pair. The curves are for the one-row bridge, the spanning grid, and the same blocks idling without gauging, at $p=10^{-3}$ and $2\times10^{-3}$. Bars give Wilson $95\%$ intervals; open triangles mark the upper end when zero failures occur. The bridge gets worse as the blocks grow. The grid gets better and agrees with the idle blocks within the Wilson intervals at $p=10^{-3}$, and at $p=2\times10^{-3}$ for $s\ge3$. At $s=2$ and $p=2\times10^{-3}$, however, it fails $1.7$ times as often as idle memory. Panel (c) shows the suppression factor per unit of spacing for the spanning grid, using all observables of each experiment. The weighted fit spans the available sizes, with $95\%$ intervals. The factor reaches one near $p\approx6\times10^{-3}$.}
\label{fig:two-block-scaling}
\end{figure*}

\paragraph{Decoding and sampling.}
At these sizes the full-model decoder of Table~\ref{tab:two-block} takes
seconds per shot. We decode each experiment on the detectors of its own
CSS sector instead (the $X$ checks and Gauss laws for the $X$ experiment, the
$Z$ and flux checks for the $Z$ experiment), with the same BP and LSD
settings. We merge mechanisms with the same restricted syndrome and
observable effect. Every fault is still sampled. The decoder only ignores
the correlation that a $Y$ fault induces between the sectors. A paired check
on identical shots at $s=2$ (\texttt{decoder\_check.py}, $2000$ shots per
point) compares the per-sector decoder with the full-model decoder.
Through the spanning grid at $p=3\times10^{-3}$, the full-model decoder
fails in $79$ shots of the $X$ experiment against $162$ for the per-sector
decoder (exact McNemar test on the discordant shots, $p$-value
$7\times10^{-10}$). In the $Z$ experiment it fails in $20$ against $31$ shots ($p$-value $0.11$). Through the one-row bridge at $p=2\times10^{-3}$, it
fails in $212$ against $224$ shots ($p$-value $0.07$). The per-sector
decoder is therefore pessimistic for the spanning grid, by up to a factor of
two at this point. It nearly matches the full-model decoder for the bridge,
whose failures are undetectable faults. The contrast between the interfaces
reported below is, if anything, understated. The per-sector decoder is $34$
to $62$ times faster. We draw shots in batches of fixed size and record the
seeds. Each point ran until $200$ failed shots, a shot cap, or the end of a
$36$-hour budget on eight cores, with unfinished points sharing the
remaining time. The totals are $3.0\times10^6$ shots and $237$ core-hours.
At $s\ge4$ and $p\ge3\times10^{-3}$, the decoder exceeded the $16$\,GB
memory in several runs. Hence ten of the $206$ points have no data, and several
have few shots. These points lie near or above the crossing and are not
used below. The runner, the circuits and every batch with its seed are in
\nolinkurl{scaling_campaign/} and \nolinkurl{numerical/scaling_campaign/}.
\texttt{make\_scaling\_figure.py} generates Table~\ref{tab:two-block-scaling},
Fig.~\ref{fig:two-block-scaling} and every number quoted here from the batch
file, the paired-check file and the distance files.

\paragraph{Thin bridge versus spanning grid.}
With the one-row bridge, the failure rate of
$\overline Z_1^{(a)}\overline Z_1^{(b)}$ rises with the block size: from
$3.9\%$ at $s=2$ to $8.8\%$ at $s=5$ at $p=10^{-3}$, and from $2.3\%$ to
$4.8\%$ at $p=5\times10^{-4}$. A fault on the bridge edge is never detected.
The edge is exposed in every one of the $R$ deformed rounds, and $R$ grows
with the block size. With the spanning grid, the same observable falls
instead: from $8.2\times10^{-4}$ at $s=2$ to $1.1\times10^{-4}$ at $s=5$
(one failure in $9300$ shots) at $p=10^{-3}$. At this $p$ it agrees with the idle blocks within the Wilson intervals at every size. At $s=5$ the two interfaces
differ by more than two orders of magnitude
(Table~\ref{tab:two-block-scaling}, Fig.~\ref{fig:two-block-scaling}a,b).
This is Proposition~\ref{prop:cut-obstruction} at growing size: the block
distance grows, the cut does not.

\paragraph{Fault distances at two sizes.}
We recomputed the fault distances of $\overline Z_1^{(a)}\overline Z_1^{(b)}$
and of the reported bit in Table~\ref{tab:two-block}, for the circuits of
this section ($R=2s+1$ rounds per phase) at $s=2$ and $s=3$. We did this for
the three bridges and the spanning grid with one ancilla per edge, using the
same CP-SAT formulation and $30$ minutes per observable
(\texttt{run\_distances.py},
\nolinkurl{numerical/scaling_campaign/fault_distance.csv}).  For a bridge of
$w=1,2,3$ rows, the fault distance of $\overline Z_1^{(a)}\overline Z_1^{(b)}$
is exactly $w$ at both sizes, although the blocks' $X$ distance grows from
$5$ to $7$.  For the spanning grid it is exactly $5=d_X$ at $s=2$.  At
$s=3$ the solver finds an undetectable pattern of weight $7=d_X$ and proves a
lower bound of $4$.  The reported bit has fault distance exactly $5=R$ for
all four interfaces at $s=2$, and between $5$ and $7=R$ at $s=3$.  This is
consistent with a limit set by the number of rounds, as at $R=4$: the
lightest spacelike $Z$ operator that flips it has weight $10$ at $s=2$ and
$15$ at $s=3$.

\paragraph{Suppression with size.}
For the spanning grid, the failures of each experiment as a whole, and of the measured pair, fall with size below the crossing. The spectator $Z$ frames, with at most a few failures per point, show no resolved trend and rise from $s=2$ to $s=3$ at some $p$, in idle memory as well. We fit $\ln(\text{failure})$ linearly in $s$, weighted by the failure counts. At $p=10^{-3}$ this gives a suppression factor per unit of spacing $\Lambda=4.8$ $[3.6,6.3]$ for the $X$ experiment (reported bit and all $X$ frames) and $\Lambda=2.6$ $[1.7,3.8]$ for the $Z$ experiment. The two factors decrease to $1.11$ $[1.01,1.21]$ and $0.98$ $[0.86,1.12]$ at
$p=6\times10^{-3}$ (Fig.~\ref{fig:two-block-scaling}c; brackets are $95\%$
intervals of the weighted fit, which assumes $\ln(\text{failure})$ linear in $s$ and omits sizes with no failure). At $p=6\times10^{-3}$ the $X$-experiment rates are not monotone in $s$ ($40\%$, $30\%$, $37\%$ at $s=2,3,4$; $\chi^2=7.4$ on one degree of freedom). Scaling its interval by $\sqrt{\chi^2}$ gives $[0.87,1.42]$. With this decoder the finite-size crossing of the complete joint
measurement therefore lies near or somewhat below $p\approx6\times10^{-3}$. The reported bit alone fails in $101$ of $58000$ shots at $s=2$, and in $3$ of $22200$ at $s=4$
($p=10^{-3}$).

\paragraph{Bridge width.}
At $s=3$ and $4$ and $p=2\times10^{-3}$, the two-row bridge fails in $10.8\%$
and $16.0\%$ of shots. This is hardly better than the one-row bridge, which
fails in $13.8\%$ and $17.0\%$ of shots. The three-row bridge fails in
$2.6\%$ and $2.4\%$ of shots. This is the pattern expected for an even
distance. The two bridge edges that cross the cut bound the same flux
square. Hence an $X$ fault on either edge has the same syndrome. The two
corrections then differ by the cut logical $X(\delta T)$. A single bridge
fault is detected but not corrected. Three rows correct it.

\paragraph{More logical qubits and doubled edges.}
The $[[6,4,2]]$ blocks show the same ordering. At $p=10^{-3}$,
$\overline Z_1^{(a)}\overline Z_1^{(b)}$ fails in $4.9\%$, $5.2\%$ and $8.7\%$
of shots through the bridge, at $s=2,3,4$. Through the grid it fails at
rates $1.2\times10^{-3}$, $1.8\times10^{-4}$ and $1.3\times10^{-4}$ at
$s=2,3,4$. The six spectator $X$ frames have $240$, $42$ and $2$ failures
in $26000$, $20400$ and $17100$ shots.  At $p=10^{-3}$, two ancillas per
edge leave the rates of $\overline Z_1^{(a)}\overline Z_1^{(b)}$ within the
intervals of one ancilla per edge. However, two ancillas per edge make the
reported bit worse at the smallest size ($5.6\times10^{-3}$ against
$1.7\times10^{-3}$ at $s=2$, $p=10^{-3}$), because each Gauss law then has
twice the weight. This difference closes with size ($1.7\times10^{-4}$
against $1.4\times10^{-4}$ at $s=4$).

\paragraph{Scope.}
These are finite sizes of a family that grows the spacing of $d_{\rm in}=2$
inputs. The family uses one ancilla per check, rather than the routed
schedule of Proposition~\ref{prop:nn-extraction} (Sec.~\ref{sec:two-block-routed}
uses it). The decoder is a particular heuristic decoder. The results show
the cut obstruction and the protection of the spanning grid at growing
size. They also show a suppression factor above one for the complete
joint measurement below $p\approx6\times10^{-3}$. They do not estimate the
threshold of Theorem~\ref{thm:A24}, which concerns the committed minimum-cardinality decoder.

\begin{table*}[t]
\caption{Failures of $\overline Z_1^{(a)}\overline Z_1^{(b)}$ (failed
shots/shots) in the scaling campaign. The campaign uses two $[[4,2,2]]$-input
blocks at spacing $s$, with block distances $(d_X,d_Z)=(2s+1,2s)$, $R=2s+1$
rounds per phase, uniform circuit noise $p$, and per-sector BP+LSD decoding.
``Idle'' is the same blocks for the same time without gauging. An entry $0/n$
has Wilson $95\%$ upper end about $3.8/n$. ``--'' was not run.}
\label{tab:two-block-scaling}
\centering
\small
\begin{tabular}{@{}llrrrr@{}}
\toprule
 & & \multicolumn{4}{c}{spacing $s$ \;$(d_X,d_Z)$} \\
\cmidrule(l){3-6}
$p$ & interface & $2$ \;$(5,4)$ & $3$ \;$(7,6)$ & $4$ \;$(9,8)$ & $5$ \;$(11,10)$ \\
\midrule
$0.5\times10^{-3}$ & thin bridge, $w=1$ & 46/2000 & 279/9600 & 145/3600 & 72/1500 \\
 & spanning grid & 24/196000 & 1/72600 & 0/23400 & 0/9450 \\
 & idle & 27/264000 & 0/78000 & 0/23100 & 0/9000 \\
\addlinespace[2pt]
$1\times10^{-3}$ & thin bridge, $w=1$ & 78/2000 & 30/600 & 342/4500 & 252/2850 \\
 & spanning grid & 28/34000 & 13/69000 & 3/22800 & 1/9300 \\
 & idle & 31/44000 & 10/66600 & 0/23400 & 0/9150 \\
\addlinespace[2pt]
$2\times10^{-3}$ & thin bridge, $w=1$ & 176/2000 & 83/600 & 51/300 & 24/150 \\
 & spanning grid & 212/38000 & 26/14400 & 19/13500 & 1/1200 \\
 & idle & 64/20000 & 23/19200 & 18/19800 & 6/9000 \\
\addlinespace[2pt]
$3\times10^{-3}$ & thin bridge, $w=1$ & 315/2000 & 135/600 & 56/300 & 36/150 \\
 & spanning grid & 32/2000 & 49/4200 & 26/5100 & 0/150 \\
 & idle & 178/16000 & 34/5400 & 22/5700 & 22/4800 \\
\addlinespace[2pt]
$2\times10^{-3}$ & thin bridge, $w=2$ & -- & 65/600 & 48/300 & -- \\
$2\times10^{-3}$ & thin bridge, $w=3$ & -- & 46/1800 & 22/900 & -- \\
\bottomrule
\end{tabular}
\end{table*}

\subsection{Routed nearest-neighbor extraction and growing inputs}
\label{sec:two-block-routed}
The circuits of Secs.~\ref{sec:two-block} and~\ref{sec:two-block-scaling} measure every check with its own ancilla. They grow only the spacing of inputs with $d^{\rm in}=2$. A third campaign replaces that extraction by the routed schedule of Proposition~\ref{prop:nn-extraction}. It grows the input code at fixed spacing $s=2$. It reports noiseless certification and exact fault distances. It reports no failure rates, for the reasons given at the end of this subsection. A shorter routed schedule follows in Sec.~\ref{sec:two-block-routed-short}. It does compare the interfaces by sampling.

\paragraph{Circuit.}
Every check has one routing ancilla, prepared and measured in the basis of
the check. The ancilla moves by nearest-neighbor SWAPs along a depth-first
traversal of the lexicographically first spanning tree of a reserved routing
graph. It applies the data--ancilla CNOT on its first visit to the contact
site of each support qubit, and it retraces its path before readout.
A greedy coloring separates extraction words whose sites overlap, and the
resulting color classes run in sequence. The routing sites form an explicit
three-dimensional embedding of the layer-code edges. An additional sheet
holds the gauging edge qubits. The noise is that of
Sec.~\ref{sec:two-block} with the routing included: two-qubit depolarizing
noise of strength $p$ after every CNOT and every SWAP; flips of probability
$p$ at every preparation and measurement; and one-qubit depolarizing noise
of strength $p$ on every data qubit, and on every routing qubit of the active
color class, in every time step in which it waits. Each phase (before,
during and after the deformation) has $R$ rounds. The interfaces are the
one-row bridge and the spanning grid with one ancilla per edge. The control
uses the same blocks idling for $3R$ rounds.

\paragraph{Inputs.}
The inputs are three codes: the $[[4,2,2]]$ code of Sec.~\ref{sec:two-block}; a six-qubit band code with $H_X=H_Z$, formed by the checks $111100$ and $001111$, which is a $[[6,2,2]]$ code with $\eta=2$; and the Steane code $[[7,1,3]]$. At $s=2$, their realizations have $n=224$, $720$ and $1792$ qubits, with $L_x=L_z=4$, $6$ and $8$. The realization of the first code has $(d_X,d_Z)=(5,4)$ (Table~\ref{tab:explicit-distance}). That of the second code has $d_X=7$ and $d_Z=6$; Theorem~\ref{thm:explicit-distance} gives both values as lower bounds, and CP-SAT attains them (Sec.~\ref{sec:explicit-realization}). That of the third code has $d_X=20$ and $d_Z=19$; the same theorem gives the bounds $18$ and $16$, and a solver search that uses its inequality as a constraint proves the exact values (Sec.~\ref{sec:explicit-realization}). The routed circuits have $2352$ to $3144$, $7200$ to $9842$, and $14118$ to $16293$ qubits, ranging from idle memory to the spanning grid. Of these, $2507$, $7448$ and $12085$ qubits are routing sites in the grid circuit. The coloring uses $7$, $10$ to $11$, and $11$ to $13$ classes for the $X$ and $Z$ checks of the blocks. It uses $8$ to $11$, $20$ to $31$, and $12$ to $19$ classes for the Gauss-law and flux checks. The median ancilla tour has $24$, $26$ and $24$ shuttle steps (the longest $143$, $189$ and $123$). For every input, the bridge between the two blocks crosses in one edge. The grid crosses in $5$, $17$ and $9$ edges.

\paragraph{Noiseless behavior.}
Without noise, every detector stays silent in all $40$ circuits that we run: $28$ measurements and $12$ idle-memory circuits, covering three inputs, both bases, and the round numbers listed in
Table~\ref{tab:two-block-routed}. Every observable also takes its correct value: the reported bit, the $X$ and $Z$ frames of
the measured pair, and those of the spectators. The routed circuit therefore
implements the projective measurement with the correct outcome. It leaves the
spectators untouched, as the colocated circuit does.

\paragraph{Fault distances.}
We compute the fault distances with the CP-SAT formulation and sector reduction of
Sec.~\ref{sec:two-block}, using a time limit per observable between a few
minutes and a few hours. For the band grid and idle circuits at $R=7$, the solver instead
decides whether an undetectable pattern of weight at most six exists, running for up
to $8.7$ hours (Table~\ref{tab:two-block-routed}). Four results hold.

(i) The cut obstruction survives routing and growing inputs. Through the
one-row bridge, the fault distance of $\overline Z_1^{(a)}\overline Z_1^{(b)}$
is exactly one for all three inputs and every $R$ tested. In contrast, the
blocks' $X$ distance grows from $5$ to at least $7$ and to $20$.

(ii) On the $[[4,2,2]]$ blocks, the routed grid keeps the full distance.
Its fault distance for $\overline Z_1^{(a)}\overline Z_1^{(b)}$ is exactly $5$ at
$R=2$, $3$ and $5$. The same blocks left idle also give exactly $5$, as do
the colocated circuits (Table~\ref{tab:two-block}). The grid therefore removes nothing from the distance that storage alone provides. For the band and
Steane blocks, the grid distance is not resolved. The lower bounds are $4$
to $5$. The lightest patterns found have weight $17$ and $9$. This weight is
the number of grid edges crossing between the blocks. For the Steane input,
that number is $9$. Hence, by Proposition~\ref{prop:cut-obstruction}, the
deformed code has $X$ distance at most $9$, below the block's $d_X=20$.
This is the case in which Corollary~\ref{cor:edge-multiplicity} needs more
than one ancilla per edge. A run with two (crossing number $18$) was prepared but not carried out.  By the same proposition it could reach at most $18<20$; the full distance needs at least three ancillas per edge.

(iii) The reported bit is limited by the number of rounds or by the lightest
$Z$-type operator that anticommutes with the measured logical, whichever is
smaller. On the $[[4,2,2]]$ blocks, its fault distance is exactly $R$ for
$R=2$, $3$ and $5$ through both interfaces. The lightest such operator has
weight $10$ (Sec.~\ref{sec:two-block}). On the band blocks it is exactly $R$
for $R=2$ and $4$. At $R=7$, the solver finds undetectable patterns of
weight $6$ through both interfaces, which flip $\overline X_1^{(a)}$
together with the bit. It also finds a pattern of weight $6$ for the
$\overline X_1^{(a)}$ frame of the idle blocks. A spacelike operator of the
block accounts for this weight. The lightest $Z$-type operator of the band
block that anticommutes with $\overline X_1$ has weight exactly $6$
(\texttt{band\_spacelike\_check.py}). This weight is the block's $Z$
distance, so no extraction schedule can give the bit more than
$\min\{R,6\}$. Thus $R=7$, the lower bound on $d_X$, cannot give it $7$.
This is consistent with the bound
$\delta_g^{\rm rel}\ge\min\{\beta_0d,R_g\}$ of Eq.~(A15d). Here, $d$ is the
least distance of the blocks involved. The solver proves only $4$ (bridge)
and $2$ (grid, idle), so whether routing adds lighter patterns is open. The
spacelike limit depends on the logical class. For the class of the input
word $110000$, the lightest anticommuting $Z$-type operator has weight $16$
to $24$ (CP-SAT bracket). For $\overline X_1$ and for the third class, it is
$6$.

(iv) The frames of the blocks do not depend on the interface.  On the
$[[4,2,2]]$ blocks at $R=5$, the spectator $X$ frames have fault distance
exactly $4=d_Z$ for the bridge, the grid and idle memory.  This value, $4$,
is also the weight of the lightest $Z$-type operator anticommuting with
$\overline X_2$ (Sec.~\ref{sec:two-block}).  For all three, the measured $X$
frames have patterns of weight $10$, the spacelike value, with lower bounds
$5$ to $6$.  The spectator $Z$ frames have patterns of weight $12$ with
lower bound $6$.  On the band blocks the spectator frames are not resolved
(lower bounds $3$ to $5$).

\paragraph{Sampled failure rates and the decoder.}
We sampled at $R\le2$ and $p=5\times10^{-4}$ to $2\times10^{-3}$, with the per-sector BP+LSD decoder of Sec.~\ref{sec:two-block-scaling}. In these runs the target observable fails in between a quarter and two thirds of the shots for every input,
interface and noise strength, including idle memory (for example, $41$ of $80$ shots for the idle $[[4,2,2]]$
blocks at $p=5\times10^{-4}$). These runs therefore do not compare interfaces.
Two features of these runs limit what they can show. The routed schedule is
long. The longest ancilla tour on
the $[[4,2,2]]$ blocks has $143$ shuttle steps, so a round lasts at least
that many time steps. In each of these time steps almost every data qubit receives
depolarizing noise of strength $p$; at $p=5\times10^{-4}$ this alone gives
each data qubit an error probability of about $0.07$ per round.
The decoder is also not minimum weight. An exhaustive test of every single
mechanism on the $[[4,2,2]]$ blocks at $R=3$ finds that it leaves $56$ of $81{,}332$ uncorrected in the
$Z$ sector of idle memory, $102$ of $85{,}260$ in its $X$ sector, and $2943$
of $93{,}385$ for the reported bit through the bridge. A minimum-weight decoder, however,
corrects every single mechanism at these fault distances, and none of them is undetectable.
The detector error models are
not graphlike, so matching does not apply. For these routed circuits we
therefore use exact fault distances only. Both limitations belong to this
schedule. With the short schedule of Sec.~\ref{sec:two-block-routed-short}, the
same decoder corrects every single mechanism and separates the interfaces.

\paragraph{Scope.}
The inputs grow in length but stay far from the balanced regime
($n^{\rm in}\le7$, $K\le2$). The grid has one ancilla per edge. We resolve
the grid distance only for the $[[4,2,2]]$ blocks. The band grid, the band
idle $Z$ frame and a long-schedule Steane run remain open. The campaign
tests the routed construction of Proposition~\ref{prop:nn-extraction} at
finite size and does not estimate a threshold. The directory
\nolinkurl{numerical/routed_campaign/} holds every table, the noiseless
certification, the solver logs and the lightest undetectable pattern found
for every observable with an upper bound. \texttt{routed\_campaign\_check.py}
checks the certification rows and that every archived pattern is
undetectable and flips its observable.

\begin{table*}[t]
\caption{Fault distances of the routed two-block circuits
(Proposition~\ref{prop:nn-extraction}; spacing $s=2$, one ancilla per grid
edge, $R$ rounds per phase).  An entry $a$--$b$ means the solver proved a
lower bound $a$ and found an undetectable pattern of weight $b$.  An entry
${\ge}a$ means the solver proved a lower bound without finding a pattern.
An entry ``--'' means the value was not computed.  ``Cut'' is the number of
edges crossing between the blocks (bridge/grid).  The block distances of
the band and Steane inputs are the bounds of Theorem~\ref{thm:explicit-distance}.
The exception is $d_Z=6$ for the band, which is attained (see text).  The
lightest $Z$-type operator anticommuting with $\overline X_1$ has weight
$10$ for $[[4,2,2]]$ and weight $6$ for the band block.  The lightest
$Z$-type operator anticommuting with $\overline X_2$ has weight $4$ for
$[[4,2,2]]$.}
\label{tab:two-block-routed}
\centering
\scriptsize
\setlength{\tabcolsep}{3.2pt}
\begin{tabular}{@{}lccrrrrrrrrrrrr@{}}
\toprule
 & & & & \multicolumn{3}{c}{$\overline Z_1^{(a)}\overline Z_1^{(b)}$} & \multicolumn{2}{c}{reported bit $m$} & \multicolumn{3}{c}{$\overline X_1^{(a)}$} & \multicolumn{3}{c}{spectator $\overline X_2^{(a)}$} \\
\cmidrule(lr){5-7}\cmidrule(lr){8-9}\cmidrule(lr){10-12}\cmidrule(l){13-15}
Input & $(d_X,d_Z)$ & cut & $R$ & bridge & grid & idle & bridge & grid & bridge & grid & idle & bridge & grid & idle \\
\midrule
$[[4,2,2]]$ & $(5,4)$ & 1/5 & 2 & 1 & 5 & -- & 2 & 2 & -- & -- & -- & -- & -- & -- \\
 & & & 3 & 1 & 5 & 5 & 3 & 3 & -- & -- & 6--10 & -- & -- & -- \\
 & & & 5 & 1 & 5 & 5 & 5 & 5 & 5--10 & 5--10 & 6--10 & 4 & 4 & 4 \\
\addlinespace[2pt]
band $[[6,2,2]]$ & $({\ge}7,6)$ & 1/17 & 2 & 1 & 5--17 & -- & 2 & 2 & -- & -- & -- & -- & -- & -- \\
 & & & 4 & 1 & 5--17 & -- & 4 & 4 & -- & -- & -- & -- & -- & -- \\
 & & & 7 & 1 & ${\ge}4$ & ${\ge}4$ & 4--6 & 2--6 & 4--6 & 4--6 & 2--6 & 5--24 & ${\ge}3$ & -- \\
\addlinespace[2pt]
Steane $[[7,1,3]]$ & $({\ge}18,{\ge}16)$ & 1/9 & 1 & 1 & 4--9 & -- & 1 & 1 & -- & -- & -- & -- & -- & -- \\
\bottomrule
\end{tabular}
\end{table*}

\subsection{Short routed schedule and sampled failure rates}
\label{sec:two-block-routed-short}
The length of that routed schedule limits the sampled rates of Sec.~\ref{sec:two-block-routed}.
Its circuit generator is not part of this package.
\texttt{numerical/routed\_campaign\_short/routed\_nn.py} produces the circuits of this subsection.
It builds on the gauging construction, detectors and observables of
Sec.~\ref{sec:two-block}.  The circuits measure $\overline X_1^{(a)}\overline X_1^{(b)}$ on two $[[4,2,2]]$-input blocks at
spacings $s=2$, $3$ and $4$ ($n=224$, $504$ and $896$ per block), with $R=2s+1$
rounds in each of the three phases.

\paragraph{Schedule.}
The routing sites form a cubic lattice with nearest-neighbor couplings. Each lattice-edge qubit sits at four times its midpoint. Coincident qubits of different sheets are displaced by fixed offsets. The gauging grid occupies an empty plane directly above the ports, so that every port lies below its Gauss-law vertex. Each check has one ancilla. The ancilla moves by SWAPs along the shortest tour that visits a contact site of every support qubit (exact dynamic programming over subsets and contact choices). We measure it where the tour ends, without retracing. Routing qubits only ever swap with an ancilla. Each extraction word runs as one fixed timeline. We place it at the earliest time step free of conflicts in site occupancy and in gates per data qubit, instead of in sequential color classes. In every round, each data qubit receives all of its $Z$-check CNOTs before any $X$-check CNOT. This keeps every extracted operator correct. The noise is that of Sec.~\ref{sec:two-block-routed}: two-qubit depolarizing noise of strength $p$ after every CNOT and SWAP, flips of probability $p$ at every preparation and measurement, and one-qubit depolarizing noise of strength $p$ on every data and grid-edge qubit in every time step in which it takes part in no CNOT. A round lasts $34$ or $35$ time steps at every size (Table~\ref{tab:routed-short-schedule}), within one step of its lower bound, the longest $Z$ word plus the longest $X$ word. One ancilla tour of the earlier schedule lasted up to $143$ steps. The round depth does not grow with the block, as Proposition~\ref{prop:nn-extraction} requires. Without noise, every detector is silent. Every observable (the reported bit and the $X$ and $Z$ frames of the measured pair and of the spectators) is correct in all $18$ circuits.

\paragraph{Fault distances.}
We apply the CP-SAT formulation of Sec.~\ref{sec:two-block}, with $15$ minutes
per observable (Table~\ref{tab:routed-short-fd}). The cut obstruction
survives the new routing: through the bridge, the fault distance of
$\overline Z_1^{(a)}\overline Z_1^{(b)}$ is exactly $1$. The frame of the
spectator $\overline X_2^{(a)}$ through the grid has exactly $4=d_Z$. For the
measured pair through the grid and in idle memory, and for the reported bit,
the lightest undetectable patterns have weight $5$ and $5=R$. These weights
match the colocated values of Table~\ref{tab:two-block}. The proved lower
bounds are $3$ to $4$, so equality is not shown.

\paragraph{Decoder.}
The per-sector BP+LSD decoder of Sec.~\ref{sec:two-block-scaling} ($30$
iterations, LSD order $4$) leaves none of the $126{,}927$ testable single
mechanisms of the six sector models at $s=2$ uncorrected. The $20$ mechanisms
of the bridge $Z$ model excluded as ambiguous are the cut obstruction itself.
The single-fault failures of the long schedule do not occur on these circuits.
On $3000$ uniformly drawn and $3000$ adjacent pairs of mechanisms in each of the idle-$Z$, grid-$Z$ and grid-$X$ models, no
uniform pair fails. At most $2$ adjacent pairs flip the target observable, and CP-SAT
proves each of these correctable by minimum weight. In the grid-$X$ model, $4$ (BP+LSD) or $5$ (BP+OSD-0) adjacent pairs flip an $X$ frame but not the reported bit. The archived \texttt{exact\_injection.csv} holds the single-mechanism and pair results of these three models ($64{,}012$ single mechanisms). The counts for the bridge and idle-$X$ models are in \texttt{routed\_campaign\_report.md}.  On identical shots ($s=2$,
$p=5\times10^{-4}$, $2000$ shots per sector), BP+OSD-0 (min-sum, scaling
$0.9$, serial schedule, $30$ iterations) fails $1.08$ to $2.05$ times less
often than BP+LSD in every sector, at the same cost. The difference is
significant in four of six sectors (sign test over $20$ batches,
$p\le3.4\times10^{-3}$).  The campaign therefore
decodes each CSS sector with BP+OSD-0.  Exact minimum-weight decoding of whole
noisy shots is out of reach at this size (about $200$ fired detectors and
$22{,}000$ variables, with CP-SAT lower bounds near zero after $90$ s). We
audited three failing grid shots with \texttt{mw\_audit.py}. In each case, the
lightest correction found lies in the wrong class. This is consistent with a
failure of exact minimum weight as well, but not certified.

\begin{figure*}[t]
\centering
\includegraphics[width=\textwidth]{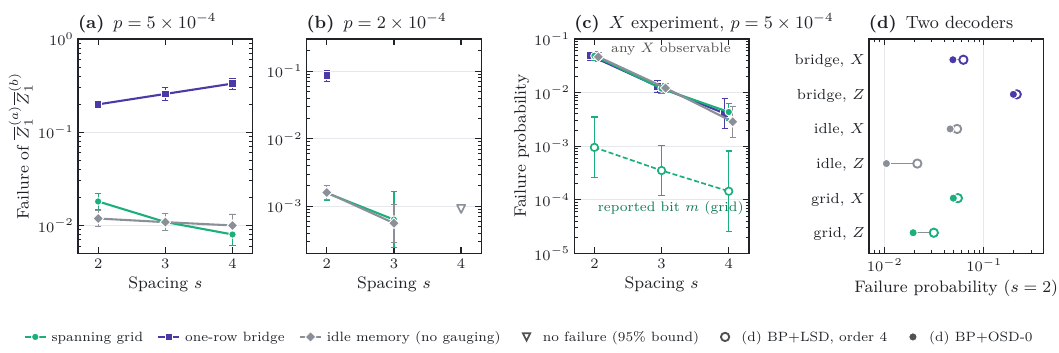}
\caption{Short routed schedule on $[[4,2,2]]$-input blocks
(Sec.~\ref{sec:two-block-routed-short}).  (a,b)~Failure of the $Z$ sector
$\overline Z_1^{(a)}\overline Z_1^{(b)}$ of the measured pair, through the
one-row bridge, through the spanning grid, and for the same blocks idling for
the same time, at $p=5\times10^{-4}$ and $2\times10^{-4}$.  (c)~$X$
experiment: failure of any $X$ observable (reported bit and all four $X$
frames) for the three interfaces, and failure of the reported bit alone
through the grid.  (d)~BP+LSD (open circles) and BP+OSD-0 (filled) on identical shots ($s=2$, $p=5\times10^{-4}$): failure of any observable of each sector.  Bars show Wilson 95\% intervals. The open triangle
marks the upper end at zero failures.}
\label{fig:routed-short}
\end{figure*}

\paragraph{Failure rates.}
Table~\ref{tab:routed-short-mc} and Fig.~\ref{fig:routed-short} report
$264{,}000$ shots in $2{,}640$ batches with recorded seeds.  Under identical
noise the two interfaces separate.  At $p=5\times10^{-4}$ the failure rate
of $\overline Z_1^{(a)}\overline Z_1^{(b)}$ through the bridge rises from
$20\%$ at $s=2$ to $33\%$ at $s=4$ ($\Lambda=0.77$ at each step,
Table~\ref{tab:routed-short-lambda}).  The reason is that the single bridge edge is never protected and is exposed in all $R=2s+1$ gauged rounds.  Through the grid
it falls from $1.8\%$ to $0.80\%$.  From $s=3$ on it agrees with idle memory
within the intervals.  The ratio of bridge to grid grows from $11$ to $42$.
The $X$ experiment is suppressed by $\Lambda\approx3$--$4$ per unit of spacing
for every interface.  The reported bit through the grid fails once in $6900$
shots at $s=4$.  As in Sec.~\ref{sec:two-block-scaling}, the interface
affects only the $Z$ sector of the measured pair.  At $p=10^{-3}$ no curve
falls monotonically (grid and idle stay between $10$ and $14\%$).  The routed
circuits are at their finite-size crossing there, and the idle $Z$ sector has
$\Lambda\approx1.1$ already at $5\times10^{-4}$.  At $s=2$ and
$p=5\times10^{-4}$ the routed failure rate of
$\overline Z_1^{(a)}\overline Z_1^{(b)}$ is about $150$ times the colocated
one of Table~\ref{tab:two-block-scaling} through the grid and $120$ times in
idle memory (the $X$ experiment about $65$ times; at $s=3$ the ratios are
larger, because the colocated rates fall faster with $s$).  The ratios are this large because each routed round carries $34$ to $35$ time steps of idle noise instead of
one, so the crossing lies near $10^{-3}$ rather than $6\times10^{-3}$.  With
the short schedule, BP+LSD also separates the interfaces ($63$, $43$ and
$430$ failures in $2000$ shots for grid, idle and bridge). Hence the length of the schedule, not the decoder, prevented the comparison in
Sec.~\ref{sec:two-block-routed}.

\paragraph{Scope and files.}
Only the $[[4,2,2]]$ input is run. The band and Steane inputs, $s=5$, two
ancillas per edge and a threshold of the committed minimum-cardinality decoder are
not covered.  The spectator $Z$ frames worsen slightly with size at
$5\times10^{-4}$ ($0.12$, $0.18$, $0.37\%$ through the grid and $0.11$, $0.23$,
$0.30\%$ in idle memory). This happens equally with and without gauging. It is
a property of the routed memory near its $Z$-sector crossing, not of the
interface.  The grid and idle points at $s=4$ and $p\le5\times10^{-4}$ have
$4{,}200$ to $6{,}900$ shots (idle $X$: $2{,}800$). The bridge points and all
points at $p=10^{-3}$ have $300$ to $2{,}200$.  The directory
\nolinkurl{numerical/routed_campaign_short/} holds the generator
(\texttt{routed\_nn.py}, \texttt{build\_routed.py}), the sampler
(\texttt{run\_routed\_mc.py}, \texttt{lane.ps1}), the decoders
(\texttt{decoders\_mw.py}), the exact benchmarks (\texttt{exact\_injection.py},
\texttt{fault\_distance.py}, \texttt{mw\_audit.py}), every batch with its seed,
\texttt{make\_routed\_tables.py}, and \texttt{make\_routed\_figure.py}. The last two write the tables of this subsection and Fig.~\ref{fig:routed-short} from the archived CSVs.

\begin{table}[t]
\caption{Short routed schedule on two $[[4,2,2]]$-input blocks (Sec.~\ref{sec:two-block-routed-short}).
Time steps per extraction round for the blocks alone and with the gauging grid in place, median and largest
number of time steps of one extraction word, and the number of edges crossing between the blocks (grid/bridge).
Without noise every circuit (two bases, three interfaces) has silent detectors and correct observables.}
\label{tab:routed-short-schedule}
\centering\footnotesize\setlength{\tabcolsep}{3pt}
\begin{tabular}{@{}rrrrrrc@{}}
\toprule
$s$ & $n$ per block & $R$ & round & round, gauged & word median/max & cut \\
\midrule
2 & 224 & 5 & 35 & 34 & 12/17 & 5/1 \\
3 & 504 & 7 & 34 & 35 & 12/17 & 7/1 \\
4 & 896 & 9 & 34 & 35 & 12/17 & 9/1 \\
\bottomrule
\end{tabular}
\end{table}

\begin{table}[t]
\caption{Exact circuit fault distances of the short routed circuits at $s=2$, $R=5$ (CP-SAT,
sector reduction of Sec.~\ref{sec:two-block}).  An entry $a$--$b$ is a proved lower bound $a$ and an undetectable
pattern of weight $b$; a single number is exact.}
\label{tab:routed-short-fd}
\centering\small
\begin{tabular}{@{}llc@{}}
\toprule
Interface & Observable & Fault distance \\
\midrule
bridge & $\overline Z_1^{(a)}\overline Z_1^{(b)}$ & 1 \\
bridge & reported bit $m$ & 4--5 \\
idle & $\overline Z_1^{(a)}\overline Z_1^{(b)}$ & 4--5 \\
grid & reported bit $m$ & 4--5 \\
grid & $\overline Z_1^{(a)}\overline Z_1^{(b)}$ & 3--5 \\
grid & $\overline X_1^{(a)}$ & 5--10 \\
grid & spectator $\overline Z_2^{(a)}$ & 5--12 \\
grid & spectator $\overline X_2^{(a)}$ & 4 \\
\bottomrule
\end{tabular}
\end{table}

\begin{table*}[t]
\caption{Sampled failures of the short routed circuits (failed shots/shots, with the rate), decoded
per CSS sector by BP+OSD-0.  $Z$ experiment: the measured pair $\overline Z_1^{(a)}\overline Z_1^{(b)}$.
$X$ experiment: any $X$ observable (reported bit and the four $X$ frames) and the reported bit $m$ alone.
Every point ran to $100$ failed shots, a shot cap or a time budget; ``--'' was not run.}
\label{tab:routed-short-mc}
\centering\small
\begin{tabular}{@{}llllll@{}}
\toprule
Observable & $p$ & Interface & $s=2$ & $s=3$ & $s=4$ \\
\midrule
$\overline Z_1^{(a)}\overline Z_1^{(b)}$ & $2\times10^{-4}$ & grid & 63/40000 (0.16\%) & 4/6300 (0.063\%) & -- \\
 &  & idle & 64/40000 (0.16\%) & 9/16000 (0.056\%) & 0/4200 \\
 &  & bridge & 103/1200 (8.6\%) & -- & -- \\
\addlinespace[2pt]
 & $5\times10^{-4}$ & grid & 94/5200 (1.8\%) & 86/7900 (1.1\%) & 48/6000 (0.80\%) \\
 &  & idle & 89/7500 (1.2\%) & 90/8300 (1.1\%) & 47/4700 (1.0\%) \\
 &  & bridge & 398/2000 (20\%) & 103/400 (26\%) & 133/400 (33\%) \\
\addlinespace[2pt]
 & $10^{-3}$ & grid & 95/700 (14\%) & 89/900 (9.9\%) & 88/800 (11\%) \\
 &  & idle & 99/800 (12\%) & 97/1000 (9.7\%) & 96/900 (11\%) \\
 &  & bridge & 113/300 (38\%) & 126/300 (42\%) & 139/300 (46\%) \\
\addlinespace[2pt]
any $X$ observable & $5\times10^{-4}$ & grid & 102/2100 (4.9\%) & 101/8500 (1.2\%) & 30/6900 (0.43\%) \\
 &  & idle & 102/2200 (4.6\%) & 100/8200 (1.2\%) & 8/2800 (0.29\%) \\
 &  & bridge & 103/2100 (4.9\%) & 63/4800 (1.3\%) & 9/2200 (0.41\%) \\
\addlinespace[2pt]
reported bit $m$ & $5\times10^{-4}$ & grid & 2/2100 (0.095\%) & 3/8500 (0.035\%) & 1/6900 (0.014\%) \\
 &  & bridge & 8/2100 (0.38\%) & 2/4800 (0.042\%) & 0/2200 \\
\bottomrule
\end{tabular}
\end{table*}

\begin{table*}[t]
\caption{Suppression factor $\Lambda=P_{\rm fail}(s)/P_{\rm fail}(s+1)$ of the short routed circuits at
$p=5\times10^{-4}$, with 95\% intervals.  $\Lambda>1$: failures fall as the blocks grow.}
\label{tab:routed-short-lambda}
\centering\small
\begin{tabular}{@{}llccc@{}}
\toprule
Observable & Step & grid & idle & bridge \\
\midrule
$\overline Z_1^{(a)}\overline Z_1^{(b)}$ & $s=2\to3$ & 1.66 [1.24, 2.22] & 1.09 [0.82, 1.46] & 0.77 [0.64, 0.93] \\
 & $s=3\to4$ & 1.36 [0.96, 1.93] & 1.08 [0.76, 1.54] & 0.77 [0.62, 0.96] \\
any $X$ & $s=2\to3$ & 4.09 [3.12, 5.36] & 3.80 [2.90, 4.99] & 3.74 [2.74, 5.09] \\
 & $s=3\to4$ & 2.73 [1.82, 4.10] & 4.27 [2.08, 8.76] & 3.21 [1.60, 6.44] \\
\bottomrule
\end{tabular}
\end{table*}

\section{Hardware demonstrations}
\label{sec:hardware}

\paragraph{The idea in plain terms.}
The distance results of Sec.~\ref{sec:gauging} rest on three mechanisms that
already appear in very small circuits. A few faults on a narrow interface can
undo a joint logical measurement through it
(Proposition~\ref{prop:cut-obstruction}). Parallel ancillas (helper qubits)
on an interface edge widen every cut that crosses it
(Corollary~\ref{cor:edge-multiplicity}). A wrong outcome in one round of the
measurement is caught by the next round
(Proposition~\ref{prop:slice-bound}). This section tests each mechanism on
superconducting processors with blocks of three qubits. It does not test
layer codes, the grid expansion, or the architecture, which need far larger
devices.

\begin{figure*}[t]
\centering
\includegraphics[width=\textwidth]{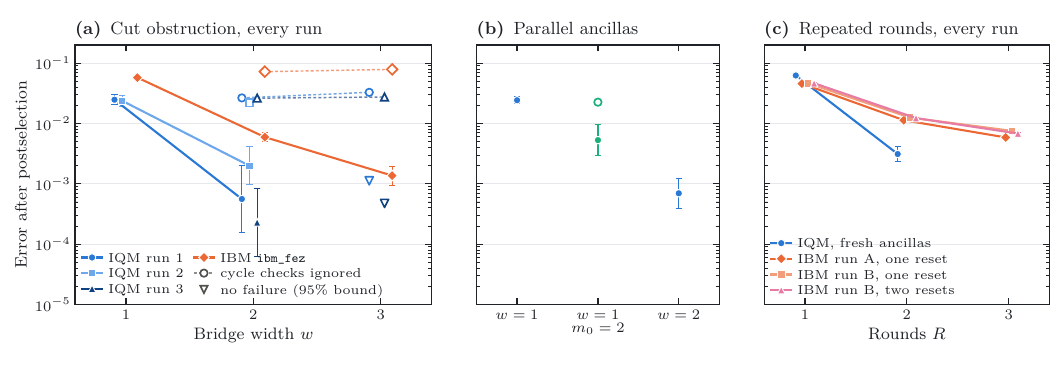}
\caption{We plot each hardware run separately. (The main-text hardware figure pools the IQM runs.) We show the error after postselection on every detector, with Wilson 95\% intervals. Open triangles mark the Wilson upper ends for zero counts. (a)~A bridge of $w$ edges joins two three-qubit blocks. Open symbols show the same samples with the bridge cycle checks ignored. (b)~On IQM, we compare one bridge edge with two parallel ancillas ($m_0=2$, aqua) against one bridge qubit and two bridge edges. For each width, we pool every IQM run that has it. The open symbol shows the same samples with the bundle cycle ignored. (c)~The error in the reported bit (the measured value of the logical measurement) is plotted against the number of rounds. IQM uses fresh ancillas in every round. IBM measures and resets its ancillas once or twice. Data appear in Tables~\ref{tab:hardware-cut} and~\ref{tab:hardware-rounds}.}
\label{fig:hardware-sm}
\end{figure*}

\begin{table*}[t]
\caption{Cut obstruction and edge multiplicity on hardware.  Two three-qubit blocks joined by a bridge of $w$ edges ($w=0$: no gauging); $m_0=2$ puts two parallel ancillas on a single bridge edge.  Errors are postselected on every detector, in percent, with Wilson 95\% intervals; a zero count shows the upper end.  Control: the same shots postselected on the block checks only, ignoring the cycle checks that the extra bridge edges create.  Model: uniform circuit noise (IQM: CZ error $0.5\%$, readout $2\%/4\%$) or typical published medians (IBM), fixed before the run.  Generated by \texttt{hardware/hardware\_summary.py}.}
\label{tab:hardware-cut}
\begin{ruledtabular}
\begin{tabular}{llrrrlll}
Device, run & Bridge & Shots & Kept & Wrong & Error (\%) & Control (\%) & Model (\%)\\
\hline
IQM Emerald{,} run 1 & $w=1$ & 5{,}000 & 3{,}911 & 97 & 2.5 [2.0{,} 3.0] &  & 4.2\\
 & $w=2$ & 5{,}000 & 3{,}571 & 2 & 0.056 [0.015{,} 0.20] & 2.7 & 0.22\\
 & $w=3$ & 5{,}000 & 3{,}424 & 0 & $0$ ($\le0.11$) & 3.3 & 0.022\\
\hline
IQM Emerald{,} run 2 & $w=1$ & 5{,}000 & 3{,}820 & 91 & 2.4 [1.9{,} 2.9] &  & 4.2\\
 & $w=2$ & 5{,}000 & 3{,}513 & 7 & 0.20 [0.097{,} 0.41] & 2.2 & 0.19\\
\hline
IQM Emerald{,} run 3 & $w=2$ & 12{,}000 & 8{,}700 & 2 & 0.023 [0.0063{,} 0.084] & 2.6 & 0.22\\
 & $w=3$ & 12{,}000 & 8{,}105 & 0 & $0$ ($\le0.047$) & 2.8 & 0.022\\
\hline
IBM \texttt{ibm\_fez} & $w=0$ & 50{,}000 & 47{,}715 & 1 & 0.0021 [0.00037{,} 0.012] &  & 0.0023\\
 & $w=1$ & 50{,}000 & 27{,}931 & 1{,}611 & 5.8 [5.5{,} 6.0] &  & 3.3\\
 & $w=2$ & 50{,}000 & 24{,}220 & 144 & 0.59 [0.51{,} 0.70] & 7.2 & 0.16\\
 & $w=3$ & 50{,}000 & 21{,}181 & 29 & 0.14 [0.095{,} 0.20] & 7.9 & 0.012\\
\hline
IQM Emerald & $w=1${,} $m_0=2$ & 3{,}000 & 2{,}075 & 11 & 0.53 [0.30{,} 0.95] & 2.3 & \\
\end{tabular}
\end{ruledtabular}
\end{table*}

\begin{table*}[t]
\caption{Repeated rounds on hardware.  Phase-flip blocks ($d_Z=3$) joined by one gauging edge; the two vertex stars and the four block checks are measured in $R$ rounds and the reported bit is the round-one star product.  IQM: fresh ancillas in every round, all measured at the end.  IBM (\texttt{ibm\_kingston}): ancillas measured and reset between rounds, once or twice; runs A and B on different days.  Errors postselected on every detector, in percent, pooled over two copies.  Control: the round-to-round star comparisons ignored.  Persistence: per check-ancilla trial (the two check ancillas next to the ports, so two trials per sample), the ancilla reads 1 in rounds 1 and 2 while the ancillas sharing its data qubits show no change; in brackets, the rate that independent errors would give.  Model: uniform noise (IQM, CZ $0.5\%$) or the device calibration (IBM).  Samples: shots times the two copies.  Generated by \texttt{hardware/hardware\_summary.py}.}
\label{tab:hardware-rounds}
\begin{ruledtabular}
\begin{tabular}{llrrrllll}
Device & Rounds & Samples & Kept & Wrong & Error (\%) & Control (\%) & Persistence (\%) & Model (\%)\\
\hline
IQM Emerald & $R=1$ & 10{,}000 & 8{,}979 & 561 & 6.2 [5.8{,} 6.8] &  &  & 6.9\\
 & $R=2$ & 20{,}000 & 15{,}703 & 49 & 0.31 [0.24{,} 0.41] & 7.7 &  & 0.34\\
\hline
IBM{,} run A & $R=1$ & 400{,}000 & 349{,}885 & 16{,}071 & 4.6 [4.5{,} 4.7] &  &  & 3.7\\
 & $R=2${,} one reset & 1{,}100{,}000 & 765{,}042 & 8{,}677 & 1.1 [1.1{,} 1.2] & 4.4 & 0.969 (0.041) & 0.18\\
 & $R=3${,} one reset & 2{,}100{,}000 & 1{,}212{,}715 & 7{,}127 & 0.59 [0.57{,} 0.60] & 4.3 & 0.972 (0.041) & 0.0086\\
\hline
IBM{,} run B & $R=1$ & 200{,}000 & 177{,}413 & 8{,}250 & 4.7 [4.6{,} 4.7] &  &  & 2.3\\
 & $R=2${,} one reset & 600{,}000 & 419{,}450 & 5{,}258 & 1.3 [1.2{,} 1.3] & 4.4 & 1.15 (0.051) & 0.062\\
 & $R=2${,} two resets & 600{,}000 & 405{,}271 & 4{,}978 & 1.2 [1.2{,} 1.3] & 4.4 & 1.11 (0.052) & 0.061\\
 & $R=3${,} one reset & 800{,}000 & 459{,}123 & 3{,}469 & 0.76 [0.73{,} 0.78] & 4.3 & 1.15 (0.051) & 0.00081\\
 & $R=3${,} two resets & 800{,}000 & 431{,}173 & 2{,}938 & 0.68 [0.66{,} 0.71] & 4.3 & 1.11 (0.050) & 0.0022\\
\end{tabular}
\end{ruledtabular}
\end{table*}

\begin{table}[t]
\caption{Significance of the hardware comparisons: one-sided Fisher exact tests that the second group fails less often than the first.  P: test and level $0.05$ fixed in the analysis script before the data were taken.  Generated by \texttt{hardware/hardware\_summary.py}.}
\label{tab:hardware-tests}
\begin{ruledtabular}
\begin{tabular}{p{0.66\columnwidth}lc}
Comparison & $p$ & P\\
\hline
IQM run 1: $w=2$ below $w=1$ & \ensuremath{3.1\times10^{-25}} & \\
IQM run 2: $w=2$ below $w=1$ & \ensuremath{9.5\times10^{-19}} & \\
IQM runs 1+3: $w=3$ below $w=2$ & \ensuremath{0.071} & P\\
IBM fez: $w=2$ below $w=1$ & \ensuremath{1.7\times10^{-278}} & \\
IBM fez: $w=3$ below $w=2$ & \ensuremath{1.1\times10^{-16}} & \\
IQM run 1, decoded: $w=3$ below $w=2$ & \ensuremath{1.4\times10^{-12}} & \\
IQM run 3, decoded: $w=3$ below $w=2$ & \ensuremath{6.4\times10^{-12}} & \\
IQM: two parallel bridge qubits below one bridge qubit (runs 1+2) & \ensuremath{5.1\times10^{-10}} & \\
IQM: two separate bridge edges below two parallel bridge qubits (runs 1+2) & \ensuremath{0.0017} & \\
IQM rounds: $R=2$ below $R=1$ & \ensuremath{2.4\times10^{-188}} & P\\
IBM rounds A: $R=2$ below $R=1$ & \ensuremath{<10^{-300}} & P\\
IBM rounds A: $R=3$ below $R=2$ & \ensuremath{<10^{-300}} & P\\
IBM rounds B (single reset): $R=2$ below $R=1$ & \ensuremath{<10^{-300}} & P\\
IBM rounds B (single reset): $R=3$ below $R=2$ & \ensuremath{9.3\times10^{-123}} & P\\
IBM rounds B (double reset): $R=2$ below $R=1$ & \ensuremath{<10^{-300}} & P\\
IBM rounds B (double reset): $R=3$ below $R=2$ & \ensuremath{2.5\times10^{-148}} & P\\
IBM rounds B: $R=2$ error lower with two resets & \ensuremath{0.15} & P\\
IBM rounds B: $R=3$ error lower with two resets & \ensuremath{1.8\times10^{-5}} & P\\
IBM rounds B: persistence lower with two resets & \ensuremath{8.8\times10^{-6}} & P\\
IQM gate-order rerun: good order below bad order & \ensuremath{0.43} & P\\
\end{tabular}
\end{ruledtabular}
\end{table}

\subsection{Devices, placement, and checks before submission}
\paragraph{Devices.}
We used IQM Emerald (54 qubits on a square lattice, native CZ) through the
Open Quantum platform~\cite{OpenQuantum2026}, on its public plan, with qubit
rewiring disabled.  We used the IBM Heron processors \texttt{ibm\_fez} and
\texttt{ibm\_kingston} (156 qubits on a heavy-hex lattice, native CZ) through
the IBM Quantum Platform, with the Qiskit Runtime sampler.  The runs took
\hwQpuFez~s of QPU time on \texttt{ibm\_fez}, and \hwQpuA~s and \hwQpuB~s on
\texttt{ibm\_kingston}.  We report two attempts on a Rigetti processor under
excluded runs below.

\begin{figure*}[t]
\centering
\includegraphics[width=\textwidth]{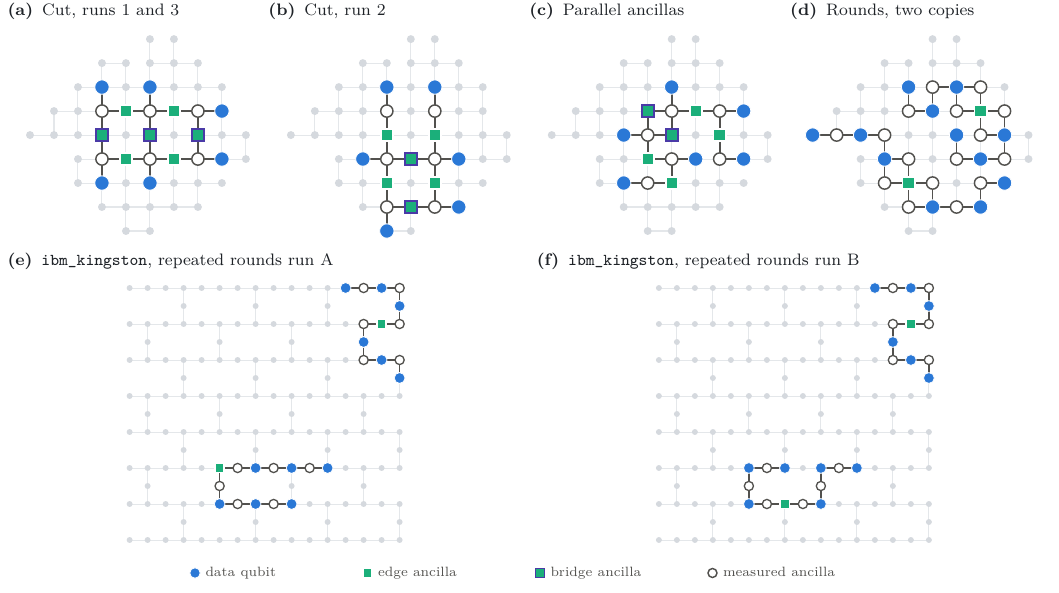}
\caption{Placements on the chips. Grey marks unused qubits and couplers. Dark lines mark the couplers that the submitted circuit uses.
(a)--(d)~IQM Emerald, 54 qubits. The qubit numbers follow the Open Quantum coupling map, read from zero. Every placement is also SWAP-free when the qubit numbers are read from one.
(a)~Cut obstruction, width three, used in runs 1 and 3. Widths one and two use a subset of this placement.
(b)~Run 2, width two. Width one uses a subset of this placement.
(c)~Two parallel ancillas on one bridge edge.
(d)~Repeated rounds, with two copies of the circuit. The placement includes the star and check ancillas of both rounds.
(e),~(f)~\texttt{ibm\_kingston}, heavy-hex lattice of 156 qubits, for the repeated-rounds runs A and B. Each run uses two 13-qubit paths, one for each copy of the circuit. The transpiler routed the \texttt{ibm\_fez} cut-obstruction circuits. These circuits have no fixed placement. The chip coordinates come from the coupling maps.}
\label{fig:hardware-chips}
\end{figure*}

\paragraph{Placement.}
In every circuit except the \texttt{ibm\_fez} cut-obstruction circuits, each
two-qubit gate acts on a coupler, so these circuits contain no SWAP gate.
The cut-obstruction graph does not embed in the heavy-hex lattice. Hence the Qiskit transpiler routed the \texttt{ibm\_fez} circuits, and we repeated
their checks below on the routed circuits. For IQM, we write the circuits in
OpenQASM~3 on physical qubits. The platform's validation does not check
connectivity. Its qubit numbering, counted from zero or from one, is not
documented. We therefore chose every IQM placement to be SWAP-free under both
readings. On IBM, we compile the circuits with a fixed initial layout. For
the repeated-rounds runs, the layout is the best pair of disjoint 13-qubit
paths under the live calibration. The ranking uses the CZ errors of the path couplers, the readout errors of the measured ancillas, and the dephasing of the other qubits during a measure-and-reset window. In these runs, idle windows carry an $XX$ dynamical-decoupling sequence. Figure~\ref{fig:hardware-chips} shows every
fixed placement and the couplers that its circuit uses.

\paragraph{Checks before submission.}
We checked each submitted circuit against four criteria. (i) On IQM, the circuit parses with Qiskit's OpenQASM~3 importer and equals the reference circuit as a Clifford operation. (ii) In a noiseless stabilizer simulation, every detector passes with the correct observable. (iii) The circuit has the stated exact circuit fault distance. We compute this distance with the CP-SAT solver of \texttt{min\_weight\_logical.py}, applied to the Stim detector error model of the circuit. In this model every operation is noisy (and, in the scheduled IBM repeated-rounds circuits, every idle window). (iv) For the IBM repeated-rounds circuits, the circuit uses exactly the planned physical qubits and passes the platform's instruction-set and timing validation. For the run repeated on the same IQM qubits, the platform's recorded input hashes confirm that the circuit files are byte-identical.

\paragraph{Analysis.}
We report every result as the error of the observable after postselection on
all detectors, using Wilson 95\% intervals. We compare results with
one-sided Fisher exact tests (Table~\ref{tab:hardware-tests}). For the later
runs, marked P in that table, we fixed the test and its level $0.05$ in the
analysis script before submitting the jobs. For the first runs, we fixed the
analysis code before the data arrived, but chose the tests afterwards. We
check the bit order of each output against the data wherever possible. On
IQM, the intended order gives detector rates near the noise model. Every
other candidate order gives rates near one half. The IBM repeated-rounds
circuits are symmetric under reversal of the bit string, so we use the
documented order there. The \texttt{ibm\_fez} run confirmed this, since the
reversed reading puts every detector at one half.

\subsection{Cut obstruction}
\paragraph{Circuit.}
Each block is a three-qubit code. Its $Z$ checks are $Z_0Z_1$ and $Z_1Z_2$.
The logical operators are $\overline X=X_0X_1X_2$, a weight-three membrane
that stands in for a slab port, and $\overline Z=Z_0$. The gauging graph has
one vertex per data qubit. Its edges are $(a_0,a_1)$, $(a_1,a_2)$,
$(b_0,b_1)$, $(b_1,b_2)$, and the bridge edges $(a_i,b_i)$ for $i<w$. An
ancilla on every edge starts in $|0\rangle$. Each vertex star is measured
once, by its own ancilla. That ancilla is read only at the end, so the
circuit needs no mid-circuit measurement. At the end, every data and edge
qubit is read in $Z$. The blocks start in $|000\rangle$, so the deformed
$\overline Z_a\overline Z_b=Z_{a_0}Z_{b_0}Z_{(a_0,b_0)}$ must read $+1$. The
detectors are the deformed $Z$ checks $Z_xZ_yZ_{(x,y)}$. For $w\ge2$ they
also include the cycle checks of the bridge squares. By
Proposition~\ref{prop:cut-obstruction}, $X$ on the $w$ bridge edges is
equivalent to $\overline X_a$. Hence the deformed $X$ distance is $w$. The
exact circuit fault distance is also $w$ for $w=1,2,3$, for both the
reference circuits and the compiled IBM circuits. On IQM, the circuits use
$16$, $18$ and $20$ CZ gates. On the heavy-hex lattice of \texttt{ibm\_fez},
the compiled circuits need \hwFezCZ{} CZ gates.

\paragraph{Results.}
Table~\ref{tab:hardware-cut} and Fig.~\ref{fig:hardware-sm}(a) give the data.
IQM runs 1 and 3 use one set of qubits. Run 2 uses a set that shares 8 of
its 19 qubits and none of its bridge qubits. Run 3 repeats run 1 with
byte-identical files. On both devices the error drops sharply from $w=1$ to
$w=2$ ($p\le\hwIQMpOneTwo$ in each IQM run with both widths,
$p=\hwIBMpOneTwo$ on IBM). On IBM the error drops again, from $w=2$ to
$w=3$ ($p=\hwIBMpTwoThree$). On IQM, width three had no failure in
\hwIQMwThreeKept{} kept samples. However, width two was already so rare
there (\hwIQMwTwo\%, pooled) that the test specified before run~3 was not met ($p=\hwIQMpTwoThree$ for runs~1 and~3, as specified; width two pooled over all three runs against width three, a comparison not specified in advance and over different qubit sets, gives $p=0.0024$). The decoded error without postselection is a
secondary measure, chosen after the fact. It still falls from width two to
width three, from \hwDecTwo\% to \hwDecThree\% in run~3 ($p\le\hwDecP$ in
runs 1 and 3). The control column shows that the cycle checks cause the
gain. Postselecting the same samples on the block checks alone returns
widths two and three to the width-one level. The IBM errors exceed the
model. The model assumed typical published median error rates and no idle
or crosstalk errors.

\subsection{Edge multiplicity}
\paragraph{Circuit.}
The width-one bridge edge $(a_0,b_0)$ carries two parallel ancillas, as in
Corollary~\ref{cor:edge-multiplicity} with $m=2$ on that edge. The bundle
cycle $Z_eZ_{e'}$ of the two parallel edges is a new detector. Hence a single $X$ fault on one of them is detected, and the deformed $X$ distance is two.
On the square lattice, the vertex ancillas of $a_0$ and $b_0$ share both
parallel edge qubits as neighbors. This fits the circuit on IQM without SWAP
gates.

\paragraph{Gate order.}
Suppose each of the two vertex ancillas applies its CNOTs to the two parallel
edges one after the other. Then the exact circuit fault distance is one.
An $X$ fault on the vertex ancilla just before these two CNOTs spreads to
both parallel edges. This flips the observable and leaves the bundle cycle
silent. Ordering each star instead as first parallel edge, data qubit, second
parallel edge, block edge makes every such spread detectable. Under this
ordering, the exact circuit fault distance becomes two. This is an instance
of the constant $c_1$ of Sec.~\ref{sec:ft}, the number of phenomenological
mechanisms that one circuit fault can produce. With parallel ancillas, the
extraction order decides whether that constant costs distance.

\paragraph{Results.}
With all checks included, the error rate is \hwMult\% (Table~\ref{tab:hardware-cut}).
This compares with \hwIQMwOne\% for one bridge qubit in runs 1 and 2
($p=\hwMultP$). Ignoring the bundle cycle gives \hwMultCtrl\%. Two parallel
ancillas protect less than two separate bridge edges ($p=\hwMultVsTwoP$).
Both cases need two faults, but the parallel version has more two-fault
paths, as the noise model also predicts.

\begin{figure*}[t]
\centering
\includegraphics[width=\textwidth]{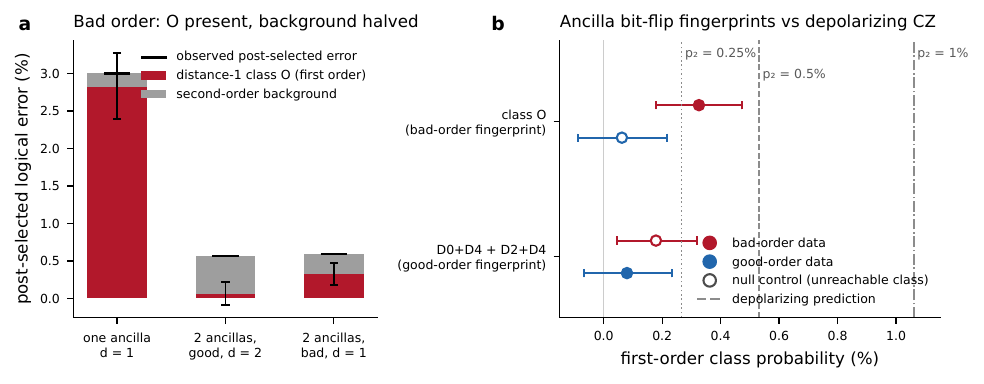}
\caption{IQM gate-order rerun. (a)~We split the postselected error of each circuit into two parts. The first part is the first-order weight of the distance-one class, in which the observable flips and every detector stays silent. The second part is the second-order background of pairs of independent flips. Black ticks mark the observed error. Bars give bootstrap 95\% intervals.
(b)~Ancilla bit-flip fingerprints show patterns that only the bad order (left) or only the good order (right) can produce with one fault. Open markers mark null controls. The dashed line gives the weight predicted by depolarizing CZ noise.}
\label{fig:gate-order}
\end{figure*}

\paragraph{Gate-order rerun.}
A rerun on the same IQM qubits (14 October 2026, \texttt{hardware/iqm\_gate\_order\_2026-10-14}) compared three
circuits in separate jobs, \hwGOshots{} shots in total: one bridge qubit, the
parallel ancillas with the good star order, and the parallel ancillas with
the first, bad order. Exact enumeration confirms that the bad order has
$16$ undetectable observable-flipping single faults. Each is an $X$ or $Y$
component on a vertex ancilla. The good order has none. The comparison
specified before the run, bad order above good order, is not significant
($p=\hwGOTonep$). One bridge qubit fails more often than the good order,
with an error ratio of \hwGOratio{} [\hwGOratioLo, \hwGOratioHi]. The
edge-multiplicity gain replicates on the same qubits. A first-order analysis
of the syndrome histogram, made afterwards, explains the first result. For
noise made of independent flip mechanisms, the Walsh transform of the
$64$-bin (syndrome, observable) histogram factorizes. Inverting it gives the
first-order weight of every class of effects, without a noise model. The
distance-one class (observable flipped, every detector silent) has weight
\hwGOOBad\% [\hwGOOBadLo, \hwGOOBadHi] in the bad order and \hwGOOGood\%
[\hwGOOGoodLo, \hwGOOGoodHi] in the good order. The difference is
\hwGOcontrast\% [\hwGOcontrastLo, \hwGOcontrastHi]. The second-order
background of the bad job was about half that of the good job
(\hwGOBgBad\% against \hwGOBgGood\%). This offsets the difference in the raw
postselected errors. The bad job also carries weight up to $0.43\%$ in
classes that no single fault can reach. Part of its noise was therefore
correlated. The analysis does not amount to a hardware confirmation of the
gate-order mechanism (Fig.~\ref{fig:gate-order}). A decisive test would
interleave both orders in one job, so that they share one noise background.
It would wrap each star in a verbatim block, so that the compiler cannot
reorder the CZ gates. It would fix the first-order contrast in advance as the
primary statistic, with the unreachable classes as stated null controls. At
$16{,}000$ shots per circuit, the contrast has a standard error of about
$0.11\%$. Detecting $0.15\%$ needs about $50{,}000$ shots per circuit.

\subsection{Repeated rounds}
\paragraph{Circuit.}
The reported bit is the product of the vertex-star outcomes. To test its
protection, we use two three-qubit phase-flip blocks. Each block has $X$
checks $X_0X_1$, $X_1X_2$; $\overline X=X_0$; and $\overline
Z=Z_0Z_1Z_2$, so $d_Z=3$. We prepare each block in $|{+}{+}{+}\rangle$, so
that $\overline X_a\overline X_b=+1$. One edge qubit $e$, prepared in
$|0\rangle$, joins the two blocks. The stars $A_{a_0}=X_{a_0}X_e$ and
$A_{b_0}=X_{b_0}X_e$ are each random. Their product $X_{a_0}X_{b_0}$ is the
reported bit, and it must be $+1$. In each of $R$ rounds, we measure the two
stars and the four block checks with ancillas. The detectors are every
block-check outcome and, from the second round on, every star outcome
against the previous round. The observable is the round-one product. A
phase error on a port qubit flips one star in every round but also flips a
block check. Hence the bit is limited by $R$, not by the toy code. The exact
circuit fault distance is $\min\{R,3\}$: $1$, $2$ and $3$ for $R=1,2,3$,
and still $3$ for $R=4$ (computed on the compiled IBM circuits), as in
Eq.~(A15s).

\paragraph{IQM: fresh ancillas.}
The IQM platform rejects any operation on a qubit after it has been measured.
Hence each round uses its own ancillas, all read at the end. The edge
qubit has four couplers. This allows two rounds. The error falls from
\hwRndIQMOne\% to \hwRndIQMTwo\% (Table~\ref{tab:hardware-rounds}; $p=\hwRndIQMp$, in a test specified in advance). This is
close to the model. Ignoring the round-to-round comparison returns the error
to \hwRndIQMctrl\%.

\paragraph{IBM: measure and reset.}
On \texttt{ibm\_kingston} we measure and reset the ancillas between rounds.
Both steps are clear in two runs on different days: from $R=1$ to $2$, and
from $2$ to $3$ (every step $p\le\hwRndIBMmaxP$, in tests specified in advance).
Ignoring the round-to-round comparison returns the error to \hwRndIBMctrl\%.
However, the gain is far below the calibrated model: \hwRndIBMTwo\% and
\hwRndIBMThree\% at $R=2,3$ in run A, against \hwRndIBMModelTwo\% and
\hwRndIBMModelThree\%.

\paragraph{Errors that survive the reset.}
The excess comes from faults that repeat across rounds.  We record a persistence event when a check ancilla next to a port reads 1 in rounds 1 and 2 while the ancillas sharing its data qubits show no round-to-round change.  Independent readout and gate errors within the rounds would make this happen in about \hwPersIndep\% of check-ancilla trials (two per sample), but it happens in \hwPersSingle\% (run B, one reset; Table~\ref{tab:hardware-rounds}).  The filter does not exclude a phase error on the port data qubit before round one, which flips that check and the star in both rounds.  The follow-up runs show that most persistence events are of this kind.  Such events fire a block-check detector and are removed by postselection (Sec.~\ref{sec:hardware-followup}).  An ancilla fault that repeats in this way on a star ancilla gives the same wrong outcome in every round.  No round-to-round comparison can see this.  Run B tests whether failed resets cause the excess by applying two resets between rounds, interleaved in time with the single-reset circuits on the same qubits.  The second reset lowers the persistence only from \hwPersSingle\% to \hwPersDouble\% (a \hwPersRel\% reduction, $p=\hwPersP$).  It lowers the error at $R=3$ from \hwResetThreeS\% to \hwResetThreeD\% ($p=\hwResetThreeP$).  At $R=2$ the change is not significant ($p=\hwResetTwoP$).  A reset therefore does not undo most of the persistence.  The follow-up runs of Sec.~\ref{sec:hardware-followup} show that leakage does not explain it either.  The undetected excess of the reported bit comes from faults that repeat the same wrong outcome in successive rounds.  In copy A, which carries most of it, they are not tied to one qubit or role, to the reset or to leakage.  In copy B a quarter to a third of it is one star qubit.  The IQM runs, whose ancillas are never reused, agree with their model.  A fault that persists across rounds is one physical event that produces faults in every round.  The local-stochastic model of Sec.~\ref{sec:ft}, by contrast, bounds the probability of faults in $R$ rounds by $p^R$.

\paragraph{$R=4$.}
For $R=4$ the exact circuit fault distance stays at $d_Z=3$. The
calibrated model predicts an error far below what the available QPU time could
resolve. Hence the cap $\min\{R,d_Z\}$ is shown only by the exact distance
computation. The follow-up run of Sec.~\ref{sec:hardware-followup} measured
$R=4$ nonetheless, after a start-of-shot herald. It found \hwHerRfour\% on
copy A, far above the model.

\subsection{Follow-up runs on the persistent excess}
\label{sec:hardware-followup}
Four runs on \texttt{ibm\_kingston} on 15 October 2026 examine the excess of
the reported bit over the calibrated model. The runs used \hwFollowShots{} million shots and \hwFollowQpu{} s of QPU time (Table~\ref{tab:hardware-followup}).
All four runs use the circuit of the repeated-rounds test on the archived
placement. Copy A sits on the $13$-qubit path from qubit $107$ to $111$.
Copy B sits on the path from $12$ to $59$. The runs use the archived
compilation (preset level-one pass manager, ALAP scheduling, $XX$ dynamical
decoupling). The pieces are interleaved in one job, with no twirling.
Before each submission, we checked the circuits that had been compiled
against the live target. We checked gate and reset counts, to confirm that
no SWAP had been inserted. We also checked placement, noiseless behavior,
exact CP-SAT fault distance, and timing. We stated the hypotheses, with
their one-sided Fisher exact or binomial tests, before each run. We archived
the scripts and compiled circuits at that point. Analyses made afterwards
are identified as such.

\begin{figure*}[t]
\centering
\includegraphics[width=\textwidth]{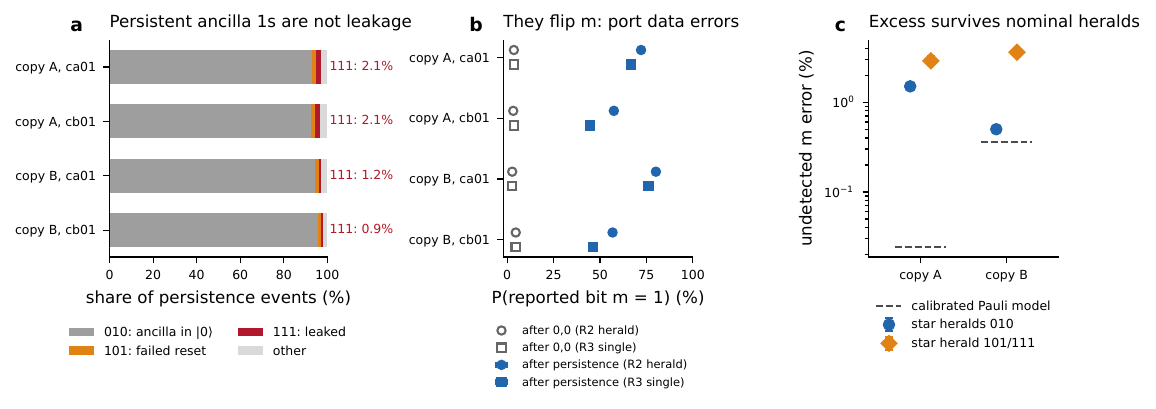}
\caption{Leakage herald on \texttt{ibm\_kingston}.  (a)~Share of persistence
events of the two block-check ancillas next to the ports, broken down by the
herald class of the state that the reset leaves behind: $010$ (back in
$|0\rangle$), $101$ (failed reset), $111$ (leaked).  (b)~Probability that the
reported bit is wrong after a persistence event (filled) and after the same
ancilla read $0$ twice (open), in the herald circuit and in the unchanged
$R=3$ circuit.  Persistence events mostly come with a flipped bit, the mark of a
phase error on a port data qubit.  (c)~Undetected reported-bit error with
nominal star heralds and with a star heralded $101$ or $111$, against the
calibrated Pauli model (dashed).}
\label{fig:ibm-leak}
\end{figure*}

\paragraph{Leakage herald.}
After the round-one measurement and reset, every ancilla is read out as $M$, $X$,
$M$, $X$, $M$. An ancilla back in $|0\rangle$ gives $010$, a failed reset
gives $101$, and a leaked ancilla, on which $X$ acts trivially, gives $111$.
No single readout error produces $111$. A leaked ancilla does persist (in
\hwLkPersistLeak\% of cases, against \hwLkPersistNominal\% for $010$), but
leakage is rare. Only \hwLkEone\% [\hwLkEoneLo, \hwLkEoneHi] of the
\hwLkEvents{} persistence events carry the herald $111$. Failed resets
account for another \hwLkFailedShare\% (against a background
rate of $0.020\%$ for the herald $111$). The other planned tests are positive.
An ancilla on which the herald's $X$ has no effect, meaning its first
two herald readouts agree, persists more often ($1.40\%$ against $0.70\%$). A failed reset
persists in \hwLkPersistFailed\% of cases. The herald $111$ is more
frequent after a round than in a baseline without a round ($0.065\%$ against
$0.051\%$). Hence the rounds do cause some leakage. On synthetic data generated before the run, the analysis finds no effect in Pauli-model data and recovers injected leakage.  The unchanged $R=3$ circuit
reproduces an excess of similar size but not the archived rates. The error rate is \hwLkRepErr\% against
\hwLkRepErrArch\% (two-sided Fisher $p=1\times10^{-5}$), and the persistence rate is \hwLkRepPers\% against \hwLkRepPersArch\% ($p=6\times10^{-107}$).
A further analysis shows that after a persistence event the reported bit is wrong in $45$ to
$80\%$ of shots. A third round repeats the event in $72$ to $88\%$. Hence $55$ to $70\%$ of persistence events are phase errors on a port data qubit before
round one. The archived filter could not separate these from ancilla errors, and
the block checks detect them. In copy B, shots whose star ancilla on qubit
$35$ is heralded $101$ or $111$ fail $7$ times more often ($3.60\%$ against
$0.50\%$). These shots carry a quarter of its failures. That qubit shows $3.3\%$ failed resets but
only $0.5\%$ leakage, with the same pattern in the baseline without a round. Hence it is a property of the qubit and not of the round. With nominal star heralds,
copy B fails at $0.50\%$, close to its Pauli prediction of $0.36\%$. Copy A
fails at $1.5\%$ even with nominal heralds, against a prediction of
$0.024\%$. This failure rate stays steady through the run (homogeneity across the $13$ pieces,
$\chi^2$ $p=0.55$; Fig.~\ref{fig:ibm-leak}).

\begin{figure*}[t]
\centering
\includegraphics[width=\textwidth]{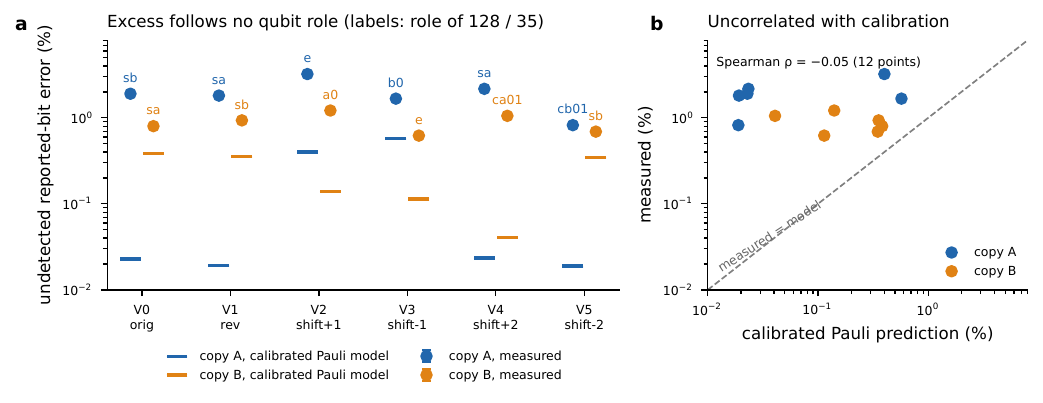}
\caption{Role permutation on \texttt{ibm\_kingston}. (a)~We plot the undetected reported-bit error for six placements of each chain (dots, Wilson 95\% intervals). We compare it against the calibrated Pauli model of each compiled circuit (dashes). Labels give the role of the suspect qubit ($128$ in copy A, $35$ in copy B). (b)~We plot the measured error against the prediction for all $12$ placement--copy pairs.}
\label{fig:ibm-loc}
\end{figure*}

\paragraph{Role permutation.}
The $R=2$ circuit runs on \hwLocNlayouts{} placements of each chain: as placed,
reversed, and shifted along the path by $\pm1$ and $\pm2$ sites. This way, the
suspect qubit of each copy ($128$, the star $s_b$ of copy A, and $35$) takes
the roles of both stars, the edge, a port data qubit and a check.  We planned
to test whether copy A fails more often when qubit $128$ is a star. The test
is negative (\hwLocStar\% against \hwLocOther\% when qubit $128$ is the edge
or a port data qubit, the comparison fixed in advance; with qubit $128$ as a
check, copy A fails at $0.82\%$). The copy-B analog is also negative.  In
failures, the star on qubit $128$ reads $1$ in \hwLocHtwo\% of cases, and the
star on $35$ does so in \hwLocHtwoB\% of cases (both significant). This
readout bias does not identify the wrong star, because the ideal star outcome
is random.  Every placement of both chains fails \hwLocRatioMin{} to
\hwLocRatioMax{} times above its calibrated prediction. The observed errors
are uncorrelated with the predictions (Spearman $\rho=\hwLocRho$ over $12$
placement--copy pairs, $p=\hwLocRhoP$).  The excess is therefore not a
property of one qubit or role (Fig.~\ref{fig:ibm-loc}).

\begin{figure*}[t]
\centering
\includegraphics[width=\textwidth]{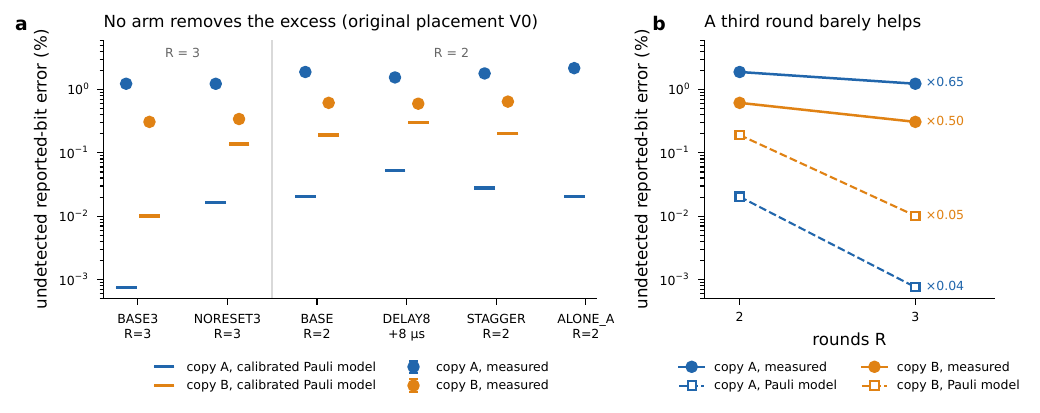}
\caption{Mechanism arms on \texttt{ibm\_kingston}.  (a)~The plot shows the undetected
reported-bit error for each arm on the archived placement, together with the calibrated
Pauli model (dashes).  (b)~The model predicts a drop of about $25$ times from $R=2$ to $R=3$.
The measured error falls only to $0.65$ (copy A) and $0.50$
(copy B) of its $R=2$ value.}
\label{fig:ibm-mech}
\end{figure*}

\paragraph{Mechanism arms.}
On the archived placement each arm changes one element of the round.
(i)~No reset: the ancillas idle for the reset duration. The round values are
differences of successive raw outcomes. At $R=2$ a round-one misassignment of
a star is undetectable (exact fault distance one). This arm therefore uses
$R=3$ and is compared with the archived $R=3$ circuit. (ii)~$8\,\mu$s of idle
time after the reset, with dynamical decoupling on the data. (iii)~The stars
measured alone, with the checks in a separate slot. (iv)~Copy A alone. None
of the four planned tests is positive at level $0.01$. Without reset, copy A
fails at \hwMechNoReset\%, against \hwMechBaseThree\% with reset
($p=\hwMechNoResetP$). With the delay, it fails at \hwMechDelay\% against
\hwMechBase\%, lower rather than higher. With staggered readout, it fails at
\hwMechStagger\% ($p=\hwMechStaggerP$). Alone, it fails at \hwMechAlone\%.
Beyond these tests, a third round lowers copy A's error only to
\hwMechRthreeRatio{} of its $R=2$ value (copy B: \hwMechRthreeRatioB), where
the model predicts \hwMechModelRatio. The delay lowers it by a factor
\hwMechDelayRatio{} ($p=\hwMechDelayP$, two-sided; Fig.~\ref{fig:ibm-mech}).
The same tests on copy B, planned as secondary, are negative as well.
Further, copy A alone is $15\%$ worse than with copy B present
($p=4\times10^{-11}$, two-sided), which these data do not explain. Every arm
except the delay accepts $5.5$ to $17$ percentage points fewer shots than the
model predicts (about $7$ for the unchanged circuits), while the delay arm
matches it, so unexplained rejections accompany the unexplained failures. The
star on qubit $128$ reads $1$ in $57$ to $63\%$ of copy-A failures in every
arm.

\begin{figure*}[t]
\centering
\includegraphics[width=\textwidth]{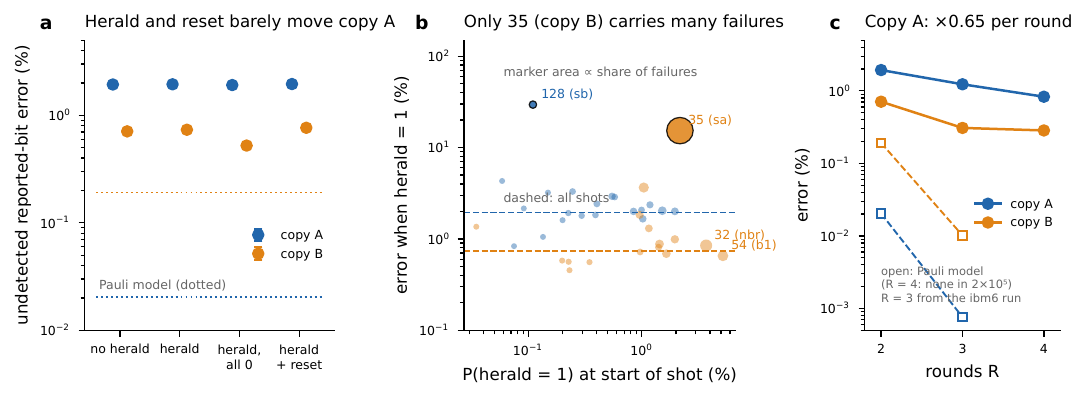}
\caption{Neighbourhood herald on \texttt{ibm\_kingston}.  (a)~We plot the error
rate without herald, with herald, with herald restricted to shots whose
heralds all read $0$, and with herald followed by a reset of all heralded
qubits.  (b)~For every heralded qubit, we show the rate at which it reads $1$
at the start of the shot, together with the error in those shots (marker
area: share of the copy's failures; dashed: error over all shots).
(c)~We plot the error against the number of rounds ($R=3$ from the mechanism run), together with the Pauli model.}
\label{fig:ibm-herald}
\end{figure*}

\paragraph{Neighbourhood herald.}
A single measurement at the start of the shot reads all $26$ chain qubits and the $12$ qubits next to the chains. Dynamical decoupling acts on the chains only, so that the neighbours stay as idle as without the herald. The arms are: no herald; the herald, then $R=2$; the herald, a reset of all $38$ qubits, then $R=2$; and the herald, then $R=4$. In copy B, qubit $35$ starts outside its ground state in \hwHerQthirtyfiveRate\% of shots. Those shots fail at \hwHerQthirtyfiveErr\% and carry \hwHerQthirtyfiveShare\% of copy B's failures. An extra reset only halves the effect, which points to leakage on that qubit. Discarding the shots in which any herald reads $1$ removes \hwHerRemovedB\% of copy B's excess. In copy A, no start-of-shot state of its $21$ heralded qubits accounts for the failures. Qubit $128$ starts outside its ground state in \hwHerQonetwentyeightRate\% of shots (\hwHerQonetwentyeightShare\% of failures). Shots whose heralds all read $0$ fail at \hwHerZero\%, against \hwHerBase\% without herald, so the herald removes \hwHerRemovedA\% of the excess. The extra reset does not help. Among the planned tests, localization is positive in both copies. It holds for qubit $128$ in copy A, and for qubits $35$, $33$ and $39$ in copy B, with Bonferroni correction over the herald set. The removal test (at least half the excess removed by the all-zero postselection) and the reset test are negative in both copies. Shots in which any of copy A's heralds reads $1$ make up $10.5\%$ of shots, spread over many qubits, none above $2\%$. These shots carry $9.3\%$ of its failures, no more than their share. Copy A's error is \hwHerRtwo\%, \hwHerRthree\% and \hwHerRfour\% at $R=2$, $3$ and $4$ ($R=3$ from the mechanism run). This corresponds to a factor of about \hwHerPerRound{} per added round, where the model predicts a drop by a factor of more than $25$ per round (Fig.~\ref{fig:ibm-herald}).

\paragraph{Reading.}
The excess of the reported bit on \texttt{ibm\_kingston} comes from faults that
repeat the same wrong star outcome in successive rounds.  In copy B a quarter to
a third of it is one star qubit that starts or ends up in a state that a reset
does not clear.  In copy A, which carries most of the excess, the fault is not
tied to one qubit or role, although its size varies about fourfold between placements ($0.82\%$ to $3.2\%$). It is uncorrelated with the calibrated error
rates. It is not explained by leakage or failed resets of the ancillas. Removing the reset or staggering the readout does not lower it at the planned level. Adding $8\,\mu$s of extra idle time lowers it by a factor \hwMechDelayRatio{}, while removing the other copy raises it by $15\%$. These data explain neither result. It is not visible to a start-of-shot measurement of any qubit in
or next to the chain.  In a failing shot the wrong outcome recurs in the next
round with probability about two thirds.  The remaining candidates are errors
inside the round that a per-round Pauli model cannot represent. Examples include
a coherent phase error that recurs identically in every round, or a slowly
fluctuating defect. Pauli twirling, which none of these runs used, would
separate the two.  None of this contradicts the theorem of Sec.~\ref{sec:ft}.
Its noise model charges every round separately.  The finding identifies faults
that are correlated in time as the hardware assumption that an implementation
must establish.

\begin{table*}[t]
\caption{The four follow-up runs on \texttt{ibm\_kingston} (15 October 2026).  Every run interleaves its
circuits in one job on the archived placement; the hypotheses and their tests were stated before each run
(Sec.~\ref{sec:hardware-followup}).  Errors are undetected reported-bit errors of copy A.}
\label{tab:hardware-followup}
\centering\scriptsize
\setlength{\tabcolsep}{3pt}
\begin{tabular}{@{}p{2.3cm}lrrp{5.3cm}p{4.6cm}@{}}
\toprule
Run & Job & Shots & QPU s & Design & Primary result \\
\midrule
ibm4 leakage herald & \texttt{db8eqfuil99s73fprjt0} & 1.8\,M & 494 & after the round-1 reset, each ancilla is read as $M,X,M,X,M$ (herald $010$/$101$/$111$) & share of persistence events with herald $111$: 1.6\% [1.5, 1.7] \\
ibm5 role permutation & \texttt{db8f3per6oqs7389ab0g} & 1.8\,M & 481 & R=2 circuit on 6 placements of each chain (reversed, shifted) & error with the suspect qubit as star 1.97\%, as edge or port data qubit 2.48\% \\
ibm6 mechanism arms & \texttt{db8fioqraffc73fca800} & 1.8\,M & 488 & no reset ($R=3$), $+8\,\mu$s between rounds, stars measured alone, one copy alone & removing the reset, measuring the stars alone or removing the other copy does not lower the error at level 0.01; $+8\,\mu$s lowers it by a factor 0.82 \\
ibm7 neighbourhood herald & \texttt{db8fr8qraffc73fcais0} & 1.8\,M & 490 & start-of-shot measurement of all 38 qubits in and next to the chains; $R=2,4$ & all-herald-zero shots 1.91\% vs 1.93\% (copy A) \\
\bottomrule
\end{tabular}
\end{table*}

\subsection{Compressed gauging on \texttt{ibm\_fez}}
\label{sec:hardware-compressed}
\paragraph{Blocks, graphs, and circuits.} Each block is a six-qubit Bacon--Shor-type code on a $3\times2$ array $(r,c)$. The $Z$ checks are $Z_{(r,0)}Z_{(r,1)}$, the $X$ checks act on pairs of rows, $\overline X$ acts on one row ($d_X=2$), and $\overline Z$ acts on one column. The measured representative of $\overline X_a\overline X_b$ is $X$ on all twelve data qubits, so every data qubit is a port. Relative expansion $\beta\ge1$ requires a cut of six edges between the blocks. By Corollary~\ref{cor:cg-beta}, $\widetilde d_X\ge2$ requires only $\mathrm{cut}_G(U_a)\ge2$. The graphs were designed for the heavy-hex lattice. Port stars have at most two graph edges, so that the third coupler of a heavy-hex vertex can reach the data qubit. Other stars have at most three edges. Every edge has multiplicity one. The graph has no four-cycles. The design uses the oracle of Proposition~\ref{prop:cg-exact}. The compressed graph B has $13$ edges, $14$ stars and a cut of two edges ($39$ qubits). R adds edges to reach a cut of three edges on the same physical qubits, giving $15$ edges, $15$ stars and $42$ qubits. C has a cut of one edge ($17$ edges, $18$ stars, $47$ qubits) and $\widetilde d_X=1$. Data and edge qubits start in $|0\rangle$, and the stars are prepared in $|+\rangle$. The stars apply their CNOTs (written as CZ between Hadamards) in an order chosen so that no single circuit fault is undetectable in R and B. The stars are read in the $X$ basis, and all other qubits are read in the $Z$ basis. The detectors are the deformed block $Z$ checks and the cycle checks. The observable is the deformed $\overline Z_a\overline Z_b$, which must remain $+1$. The exact circuit fault distances are $2$, $2$ and $1$ for R, B and C. We checked the compiled circuits against the design: the CZ pairs equaled the planned couplers, and no SWAP gates appeared. Noiseless stabilizer simulation of the circuits gave silent detectors and the correct observable. We specified the comparisons and their tests before each run.

\paragraph{Runs.}  Run 1 (job \texttt{dba9kjgc77vs7382gdjg}) took
$3\times10^5$ samples per graph without twirling or dynamical decoupling, on a
placement chosen by subgraph embedding.  Run 2 (jobs
\texttt{dbaa2g1gv2cc73e6ictg} and \texttt{dbaa2ggc77vs7382gsp0}) took
$1.2\times10^5$ samples per graph, once without and once with Pauli twirling of
gates and measurements ($64$ randomizations).  This run used new placements.
We ranked all embeddings of each graph into couplers with reported error
below $0.05$ using a calibrated circuit model.  In this model, CZ and readout
errors were scaled by \hwCZScale{} and \hwROScale, the factors that match the
run-1 aggregate.  R and B share one placement in both runs.  C cannot occupy
B's qubits on heavy-hex. Hence run 3 (job \texttt{dbaaac1gv2cc73e6ils0},
$1.05\times10^5$ samples per circuit) places B and C on nearly the same
qubits, in two regions.  In region Y, C covers $38$ of the $39$ qubits of B's
run-2 placement.  In region X, B lies within two lattice steps of C's run-2
placement and shares $30$ of its qubits.  The four jobs used \hwCGQPUs~s of
QPU time and \hwCGShots~million samples.  Table~\ref{tab:cg-hw} lists every
count.

\begin{table}[t]
\caption{Compressed gauging on \texttt{ibm\_fez}: error after postselection on every detector, with the samples kept, their fraction of all samples of that circuit, and the logical failures among them.  R: wall of three edges (42 qubits); B: compressed grid, wall of two edges (39 qubits); C: wall of one edge (47 qubits).  Run~3 places B and C on nearly the same qubits in two regions X and Y.}
\label{tab:cg-hw}
\begin{ruledtabular}
\begin{tabular}{llrrrr}
Run & Circuit & Kept & Fraction & Failures & Error (\%)\\
\hline
1 & R & \hwRKeptOne & \hwRKeepOne & \hwRFailOne & \hwRErrOne\\
1 & B & \hwBKeptOne & \hwBKeepOne & \hwBFailOne & \hwBErrOne\\
1 & C & \hwCKeptOne & \hwCKeepOne & \hwCFailOne & \hwCErrOne\\
2 & R & \hwRKeptTwo & \hwRKeepTwo & \hwRFailTwo & \hwRErrTwo\\
2 & B & \hwBKeptTwo & \hwBKeepTwo & \hwBFailTwo & \hwBErrTwo\\
2 & C & \hwCKeptTwo & \hwCKeepTwo & \hwCFailTwo & \hwCErrTwo\\
2, twirled & R & \hwRKeptTwoTw & \hwRKeepTwoTw & \hwRFailTwoTw & \hwRErrTwoTw\\
2, twirled & B & \hwBKeptTwoTw & \hwBKeepTwoTw & \hwBFailTwoTw & \hwBErrTwoTw\\
2, twirled & C & \hwCKeptTwoTw & \hwCKeepTwoTw & \hwCFailTwoTw & \hwCErrTwoTw\\
3 & B in Y & \hwYBKeptThree & \hwYBKeepThree & \hwYBFailThree & \hwYBErrThree\\
3 & C in Y & \hwYCKeptThree & \hwYCKeepThree & \hwYCFailThree & \hwYCErrThree\\
3 & B in X & \hwXBKeptThree & \hwXBKeepThree & \hwXBFailThree & \hwXBErrThree\\
3 & C in X & \hwXCKeptThree & \hwXCKeepThree & \hwXCFailThree & \hwXCErrThree\\
\end{tabular}
\end{ruledtabular}
\end{table}

\paragraph{Results.}  In run 1, C/B $=\hwCBOne$ [\hwCBOneLo, \hwCBOneHi] and
B/R $=\hwBROne$ [\hwBROneLo, \hwBROneHi]. R is below B at $p=\hwRBpOne$. The
calibrated model predicts B/R $=\hwBRPredOne$ and C/B $=\hwCBPredOne$.
In run 2, without twirling, B/R $=\hwBRTwo$ [\hwBRTwoLo,
\hwBRTwoHi], with $p=\hwRBpTwo$ for R below B. B improves on run 1 by a factor
\hwPlaceB{} [\hwPlaceBLo, \hwPlaceBHi]. C/B $=\hwCBTwo$ [\hwCBTwoLo, \hwCBTwoHi]
on separate qubits.
In run 3, C/B $=\hwCBY$ [\hwCBYLo, \hwCBYHi] in region Y (prediction
\hwCBYPred) and $\hwCBX$ [\hwCBXLo, \hwCBXHi] in region X (prediction
\hwCBXPred). The geometric mean is $\hwCBGeo$ [\hwCBGeoLo, \hwCBGeoHi].
In region X, the error of C is about twice the prediction, while the error
of B stays close to its prediction. This locates a poor site under one of
C's unprotected fault locations. Circuits repeated from run 2 agree with
this (B in region Y: $p=\hwDriftYBp$; C in region X: $p=\hwDriftXCp$,
two-sided).

\paragraph{Twirling and the excess over the model.} Absolute errors are three to four times the calibrated prediction for R and B. For R and B, $46$ to $57\%$ of the samples pass every detector, against about $70\%$ predicted. Twirling raised the error of B by \hwTwB{} [\hwTwBLo, \hwTwBHi] ($p=\hwTwBp$). It also lowered every acceptance fraction. Hence the excess is not a coherent error that twirling would remove. Every circuit has one round, so the histogram of detectors and observable is a sufficient statistic. Inverting its Walsh transform gives the first-order weight of every effect class, with no noise model, assuming only independent classes (\texttt{effect\_classes.py}). Almost all weight lies in classes produced by a single flip of one measured bit. Classes that need more than one bit carry $\hwECMultiOff$ in B. Under twirling, the data-bit classes of B are unchanged ($\hwECDataOff$ and $\hwECDataTw$). The edge-bit classes grow from $\hwECEdgeOff$ to $\hwECEdgeTw$. Edge qubits read $0$ and $1$ equally often, so a symmetrization of asymmetric readout cannot explain this growth. Errors of the twirled gates on the edge qubits can explain it.

\paragraph{IQM Emerald.}  We prepared the same experiment for IQM Emerald. We drew graphs for
its square lattice: R used a cut of three edges, with $43$ qubits; B used a cut of two, with $40$ qubits; C used a cut of one, with $39$ qubits. All three
were nested on one placement without SWAP gates. We submitted them as three
jobs of $8000$ samples on 18 October 2026. The platform rejected all three
without running them. Each compiled circuit contains a two-qubit gate between
qubits $39$ and $40$. The device reported this pair as not connected (job
records in \texttt{iqm\_emerald}). We use no Emerald data from this
experiment.

\paragraph{Files.}  {\sloppy The folder \texttt{hardware/\allowbreak compressed\_\allowbreak gauging\_\allowbreak 2026-10-18} contains
the heavy-hex design (\texttt{ibm\_design}: \texttt{hh\_design.py},
\texttt{hh\_circuits.py} and the calibration snapshots). It also contains one
directory per run, each with the design, logical and compiled circuits
(\texttt{*.qpy}), the submission script, the stated hypotheses and
predictions, the job identifiers, the raw counts and the report. The folder
also contains the Emerald circuits, design and job identifiers
(\texttt{iqm\_emerald}), \texttt{effect\_\allowbreak classes.py}, and
\texttt{compressed\_\allowbreak summary.py}. This script writes
\texttt{hardware\_\allowbreak macros\_\allowbreak compressed.tex} and
Tables~\ref{tab:cg-designs}, \ref{tab:cg-mc} and~\ref{tab:cg-hw}.\par}

\subsection{Excluded runs}
Two earlier attempts used a 108-qubit Rigetti processor through Open Quantum. In the first, the compiler chose the qubit placement. In the second, we placed the cut-obstruction circuits without SWAP gates and disabled qubit rewiring. Both attempts gave detector violation rates between about $0.2$ and $0.5$, most of them near one half. In the second attempt, one physical qubit read 1 in \hwStuck{} of 30{,}000 shots, although the platform listed it as operational. The platform provides no calibration data, so we could not avoid faulty qubits. We exclude both attempts from the analysis. We archive their outputs and diagnosis. A probe of mid-circuit measurement on IQM failed at execution, because an operation followed a measurement. The probe returned no data.

\subsection{Files}
All hardware material is in the folder \texttt{hardware}.
\texttt{cut\_obstruction\_hw.py} defines the cut-obstruction circuits,
detectors, observable and lookup decoder, and submits and analyzes the
\texttt{ibm\_fez} run. \texttt{circuit\_distance\_check.py} computes their
exact circuit fault distances. \texttt{embed\_iqm.py},
\texttt{export\_iqm.py} and \texttt{final\_check\_iqm.py} place, write and
check the IQM circuits. \texttt{analyze\_iqm.py},
\texttt{cycle\_check\_control.py} and \texttt{analyze\_pooled\_w23.py} analyze
them. \texttt{multiplicity\_hw.py}, \texttt{export\_multiplicity.py} and
\texttt{analyze\_multiplicity.py} do the same for the parallel-ancilla
circuit. \texttt{rounds\_hw.py}, \texttt{export\_rounds.py} and
\texttt{analyze\_rounds.py} do the same for the IQM rounds.
\texttt{ibm\_rounds\_hw.py}, \texttt{ibm\_rounds\_plan.py},
\texttt{ibm\_rounds\_submit.py}, \texttt{ibm\_rounds\_analyze.py},
\texttt{ibm\_rounds\_persistence.py} and the three \texttt{ibm3\_reset}
scripts do the same for the IBM rounds. The folder includes the submitted
circuits (\texttt{qasm3\_*.qasm}, \texttt{*.qpy}), the platform outputs
(\texttt{oq\_*output*.json}, \texttt{hw\_counts.json},
\texttt{ibm2\_rounds\_bits.npz}, \texttt{ibm3\_reset\_bits.npz}), the job
identifiers, the IBM calibration snapshots and the Open Quantum backend
descriptions. The submission helpers in \texttt{hardware/submission} read
access keys from files that are not part of the package.
\texttt{hardware\_summary.py} recomputes every hardware number of the main
text and of this section and writes Tables~\ref{tab:hardware-cut},
\ref{tab:hardware-rounds} and~\ref{tab:hardware-tests} and
\texttt{hardware\_macros.tex}. \texttt{make\_hardware\_figure.py} draws the
main-text hardware figure and Figs.~\ref{fig:hardware-sm}
and~\ref{fig:hardware-chips}. The IQM gate-order rerun is in
\texttt{hardware/iqm\_gate\_order\_2026-10-14}.
\texttt{gate\_order\_class\_analysis.py} does the first-order analysis. The
follow-up runs are in \texttt{hardware/followup\_2026-10-15}, one directory
per run. Each directory has its script (plan, checks, archived hypotheses,
submission and analysis), the compiled circuits, the statement of
hypotheses, plan, calibration snapshot, job identifier, raw bits, results
and a report. \texttt{followup\_summary.py} recomputes every number of
Sec.~\ref{sec:hardware-followup} and writes Table~\ref{tab:hardware-followup}
and \texttt{hardware\_macros\_followup.tex}. Access keys are not part of the
package.

\section{Space--time tradeoff and a concrete resource estimate}
\label{sec:resource-estimate}

\paragraph{The depth bound.}
Theorem~\ref{thm:A24} gives a space bound together with a depth bound.
The space bound is $O(Wf+(B_f(A)+1)f^{3/2})$, which is
$O(Wf+f^{3/2})$ for a bounded-aspect box
(Corollary~\ref{cor:bounded-aspect-packing}).  The depth bound is
$O(Tf^{3/2}\Psi)$, with $\Psi=O(f^{\log_215})$, i.e.\ $O(Tf^{5.41})$ rounds.
This depth is the price of the minimal-space schedule. Each data cell has
one depth-first factory. A distilled resource costs $O(\Psi)$ serialized
gadget slots of $O(f)$ rounds. A logical layer waits for the $O(K)$
resources of its cell.  By contrast, a logical layer of lattice surgery
takes $O(f)$ rounds.  The two schedules are the ends of one tradeoff.  With
$P$ factories per data cell ($1\le P\le K$), the space is
$O(P(Wf+f^{3/2}))$ and the depth is $O(TKf\Psi/P)$. Hence the qubit-time is
$O(T(W+\sqrt f)f^{5/2}\Psi)$, which is $O(WTf^{5/2}\Psi)$ for $W\ge\sqrt f$.
It does not depend on $P$.  The serial schedule minimizes space, not
qubit-time.  The exponent $\log_215$ comes from the quadratic recursion
$q_{r+1}\le C q_r^2$, proved for always-output distillation under
local-stochastic noise.  The standard cubic suppression of $15$-to-$1$
distillation would give $\Psi=O(f^{\log_315})=O(f^{2.47})$. However, this suppression is not proved here for jointly local-stochastic inputs.

\paragraph{A concrete estimate.}
The theorem fixes exponents, not constants.  The script
\texttt{resource\_estimate.py} evaluates the accounting of
Theorem~\ref{thm:A24}.  It states every constant as a named, adjustable
assumption, listed with its value in \nolinkurl{resource_estimate.md}.  Every
schedule allocates an explicit integer number of blocks, or surface-code
tiles, to each role: data, working slots, factories, and couriers.  Each
schedule's distance is chosen from its complete runtime, including the time
spent waiting for resources. The distance $f$ is the least odd distance with
$L_{\rm live}R_{\rm total}\,p_L(f)\le\varepsilon/2$, where $L_{\rm live}$ counts
every live logical qubit, $R_{\rm total}$ is the runtime in rounds, and
$p_L(f)=0.1\,(p/p_{\rm th})^{(f+1)/2}$ with $p_{\rm th}=10^{-2}$ for both architectures.  This common value is an assumption.  Circuit-level memory thresholds reported for layer codes, about $5\times10^{-3}$ for the $[[4,2,2]]$-input family, lie below the $7.7\times10^{-3}$ of the rotated surface code under the same noise \cite{SunCaiLayerMemory2026}, so the assumption favours the layer code.  So does the use of the code distance $f$ in $p_L(f)$ instead of the smaller circuit fault distance.  The final resources are budgeted separately,
$WT\,q_{\rm final}\le\varepsilon/2$.  The target is $W=100$ logical sites and
$T=10^6$ logical layers with one distilled $|A\rangle$ per site and layer, at
total failure $\varepsilon=10^{-2}$.

Three distillation models are kept separate.
(i) \emph{Proved}: the always-output bound (A8), $q_{r+1}=C_{\rm dist}q_r^2$, holds with $C_{\rm dist}=\binom{30}{2}=435$ on layer-code blocks (fifteen principal slots and fifteen $S$-correction slots per run). As an assumed analog, we take $\binom{15}{2}=105$ for a surface-code unit, whose rotations need no $|Y\rangle$ correction. Lemmas~\ref{lem:A5} and~\ref{lem:A7} are proved for the factory (A4a), not for that unit.
(ii) \emph{Exact}: the exact error map of the ideal always-output factories for independent $Z$-type candidate errors comes from an enumeration of all $2^{15}$ patterns. Every pair of errors is malignant: the syndrome of a pair is that of a third coordinate, and the three form a weight-three logical. Hence $q_{\rm out}=105q_c^2-1330q_c^3+O(q_c^4)$. On layer-code blocks, the per-coordinate error $q_c=q_A+q_Y/2-q_Aq_Y$ includes the $S$ correction, used with probability one half.
(iii) \emph{Postselected}: standard $15$-to-$1$ and $7$-to-$1$ distillation discards nontrivial syndromes ($q_{\rm out}=35q^3+O(q^4)$, with retries). The theorem does not cover this model. A $15$-to-$1$ run on layer-code blocks takes $30$ gadget slots of $3f$ rounds and consumes fifteen $S$-correction resources, assigned in the fixed schedule and produced just in time. These are themselves distilled by $7$-to-$1$ runs of $14$ slots. A raw resource costs two slots of injection and courier transfer and one factory slot for the protected $X$ preparation of its destination slot (Sec.~\ref{sec:gates}).

The layer-code block is the explicit realization, at $s=2$, of a balanced
input with rate $0.1$, relative distance $0.1$, check weight $8$, and
supports spanning the input.  Its size $n$ follows from the Euler count of
Proposition~\ref{prop:explicit-k} with $m_X=m_Z=\lfloor0.45N+\tfrac12\rfloor$
input checks.  We take $K=\lfloor0.1N\rfloor$ and input distance $d_{\rm in}=\lceil0.1N\rceil$.  This choice is conservative:
with independent checks the realization encodes $N-m_X-m_Z\ge K$ logical
qubits, one more than $K$ for some odd $N$.  In
Table~\ref{tab:resource-assumptions} only the shared row at $p=10^{-4}$,
$N=21$, is affected.  Theorem~\ref{thm:explicit-distance} bounds the block's distance
between $L_z\lceil d^{\rm in}/4\rceil$ and $L_zd^{\rm in}+s\,m_Xn_{\rm in}$.
The estimate uses the ratio $d=L_zd^{\rm in}/2$, observed for the exact small
instances.  It also reports two further scenarios in
\nolinkurl{resource_estimate.md}: the proved lower bound, and the
data-string part $L_zd^{\rm in}$ of a slab, which is not a proved upper
bound.  A data block holds $K-1$ data sites and one working slot (one site
and a separate working block when $K=1$).  The theorem's serial schedule
gives each data block a depth-first factory with $15\ell+7(\ell-1)+2$ logical
slots and two live courier blocks.  A shared serial schedule uses one such
factory for all data blocks, as a surface-code layout with one factory unit
does.  A throughput-limited schedule runs factories in parallel, so each
logical layer takes two gadget slots.  Every block carries one extraction
ancilla per qubit and a gauging grid of multiplicity two.  An extraction
round has $28$ CNOT layers.  For the surface code we use $2d^2$ qubits per
tile, two tiles per logical site, a logical layer of $2d$ rounds,
$15$-to-$1$ units of $11$ tiles for $11d$ rounds, and $8$ layers per round.
We take one layer to last $50$\,ns.

\begin{table*}[t]
\caption{Resource estimate for $W=100$, $T=10^6$, $\varepsilon=10^{-2}$. We list explicit integer allocations and distances, chosen from each schedule's
complete runtime (\texttt{resource\_estimate.py}). In the upper block, $p=10^{-3}$ and the injected error is $q_0=10^{-2}$. Only the postselected factory converges on layer-code blocks. The theorem does not cover this factory. In the lower block, $p=10^{-4}$ and $q_0=10^{-3}$. We use the always-output bound (A8); for the surface-code unit it is an assumed analog. ``Serial''
gives each data block its own factory, as in Theorem~\ref{thm:A24}. ``Shared''
uses one factory for all data blocks. ``Throughput'' adds factories until a
logical layer takes two gadget slots (layer code) or $2d$ rounds (surface
code). All constants are stated assumptions. The table is not a hardware
prediction.}
\label{tab:resource-assumptions}
\centering
\small
\setlength{\tabcolsep}{6pt}
\begin{tabular}{@{}llrrrrrrr@{}}
\toprule
Architecture & Schedule & levels & $f$ & block $n$ & $K$ & peak qubits & wall time & qubit-seconds \\
\midrule
\multicolumn{9}{@{}l}{$p=10^{-3}$, $q_0=10^{-2}$, postselected distillation}\\
Layer code & serial & 3 & 35 & $7.6\times10^{4}$ & 2 & $1.0\times10^{9}$ & 80 d & $7.2\times10^{15}$ \\
Layer code & shared & 3 & 37 & $9.8\times10^{4}$ & 2 & $5.2\times10^{7}$ & 23 yr & $3.8\times10^{16}$ \\
Layer code & throughput & 3 & 33 & $5.8\times10^{4}$ & 2 & $1.9\times10^{12}$ & 284 s & $5.3\times10^{14}$ \\
Surface code & serial & 2 & 31 & $1922$ & 1 & $4.1\times10^{5}$ & 2.9 d & $1.0\times10^{11}$ \\
Surface code & throughput & 2 & 29 & $1682$ & 1 & $1.9\times10^{8}$ & 23 s & $4.4\times10^{9}$ \\
\midrule
\multicolumn{9}{@{}l}{$p=10^{-4}$, $q_0=10^{-3}$, always-output bound (A8)}\\
Layer code & serial & 5 & 21 & $4.6\times10^{4}$ & 2 & $1.0\times10^{9}$ & 26 yr & $8.5\times10^{17}$ \\
Layer code & shared & 5 & 21 & $4.6\times10^{4}$ & 2 & $2.8\times10^{7}$ & $3\times10^3$ yr & $2.4\times10^{18}$ \\
Layer code & throughput & 5 & 19 & $4.1\times10^{4}$ & 1 & $4.2\times10^{14}$ & 912 s & $3.8\times10^{17}$ \\
Surface code & serial & 4 & 17 & $578$ & 1 & $1.2\times10^{5}$ & 313 d & $3.3\times10^{12}$ \\
Surface code & throughput & 4 & 17 & $578$ & 1 & $1.3\times10^{10}$ & 14 s & $1.7\times10^{11}$ \\
\bottomrule
\end{tabular}
\end{table*}

\paragraph{What the estimate shows.}
Three conclusions hold for all three distance scenarios in
\nolinkurl{resource_estimate.md}.  First, distillation.  At $p=10^{-3}$ with
injected error $q_0=10^{-2}$, neither always-output model converges on
layer-code blocks.  The proved recursion needs $q_0<1/435\approx2.3\times10^{-3}$.
The exact map of the ideal factory, with same-level $S$ corrections,
needs $q_0<4.7\times10^{-3}$ ($1.1\times10^{-2}$ without corrections).  The
postselected factory converges up to $q_0\approx8\times10^{-2}$, so the comparison at this noise point uses it for both architectures.  These thresholds take the error of each $S$ correction equal to that of the $|A\rangle$ candidates of the same level.  The cost model does the same when it distills $|Y\rangle$ by the Steane $7$-to-$1$ protocol; a separately distilled $|Y\rangle$ supply would give higher thresholds.  At $p=10^{-4}$
and $q_0=10^{-3}$, all three models converge, in five, four and two levels on
layer-code blocks.  Second, the block.  At the distances needed here
($f\approx15$--$37$), a block of this family holds one to three logical
qubits ($8\times10^3$ to $3\times10^5$ qubits per block across the scenarios).
Hence it stores one or two data sites.  With the same accounting as the
tables (extraction ancillas and gauging grid for the layer code, a routing
tile for the surface code), a layer-code block stores a logical more cheaply
than two surface-code tiles from $d=1103$. It does so for every larger tabulated distance from $d=1169$.  The corresponding values are $609$ for the
data-string scenario and $2000$ (stably from $2309$) for the proved lower
bound, where a block holds $15$ ($8$, $28$) logical qubits.  Comparing a bare
block with extraction ancillas against a single tile gives the same
distances.  Third, space and time.  At these distances the layer code loses
to the surface-code baseline in peak space, in wall time, and in qubit-time.
The qubit-time gap is $4.8$ to $6.3$ orders of magnitude for the rows of
Table~\ref{tab:resource-assumptions} (three to six across all models and
scenarios).  This is because each factory run occupies whole blocks for $30$
gadget slots, and each $15$-to-$1$ run also consumes fifteen distilled
$|Y\rangle$ corrections.

Four changes would have the greatest effect on these numbers: inputs
whose blocks already carry many logical qubits at moderate distance;
factories that do not use a whole block for each gadget, or distillation
delegated to a different code with a protected local transfer; a
protocol that always returns an output, with cubic suppression under
local-stochastic noise; and a lower raw injection error. The
architecture's asymptotic advantage is real. The present constants,
however, keep it far from the practical regime.

\section{Symplectic-overlap extensions and benchmarks}
\label{sec:supp-overlap}
The following consequences of the overlap-corrected cleaning theorem do not depend on the fault-tolerance proof. Besides pairwise overlap benchmarks, they show a two-polarization mobility tradeoff linking rate, distance, disjointness, and shallow logical gates.

\subsection{Hierarchy and arbitrary stabilizer codes}
Using the CSS notation from Sec.~\ref{sec:symplectic-overlap}, we can refine the invariant to
\begin{equation}
 \chi_r^{XZ}(Q)=\min_{A,B:\,r(A,B)\ge r}|A\cap B|,
 \qquad 1\le r\le K. \tag{S12}
\end{equation}
The rank-factorization argument in Theorem~\ref{thm:overlap-cleaning} implies immediately
\begin{equation}
 \chi_r^{XZ}(Q)\ge r. \tag{S13}
\end{equation}
This hierarchy records how much physical intersection is needed to carry $r$ independent dual logical commutators, rather than how much support an $r$-dimensional subcode requires.
The detailed port-packing theorem is the corresponding many-port statement. Summing the overlap inequality over regions of bounded physical multiplicity gives $\sum_i g_X(A_i)\le c|B|$ whenever $B$ supports all pure-$Z$ logical classes. The preceding analysis also gives a direct injectivity proof of the complete-$B$ case.

There is also a general stabilizer version with a sharp factor of two.
Let $\mathcal L=S^\perp/S$ be the $2K$-dimensional logical symplectic space of an
$[[n,K]]$ stabilizer code. Choose complementary logical Lagrangians
$\mathcal L=U\oplus W$, $\dim U=\dim W=K$. Suppose region $A$ supports all
classes in $U$ and region $B$ supports all classes in $W$. If
$C=A\cap B$ has $m$ qubits, choose linear supported representative maps
$\sigma_U:U\to S^\perp\cap V_A$ and
$\sigma_W:W\to S^\perp\cap V_B$. All cross commutation occurs in $C$, so
\begin{equation}
 \omega_{\mathcal L}(u,w)
 =\omega_C\!\left(\sigma_U(u)|_C,\sigma_W(w)|_C\right). \tag{S14}
\end{equation}
The perfect rank-$K$ logical pairing therefore factors through
$V_C\cong\mathbb F_2^{2m}$. This gives
\begin{equation}
 K\le2m,\qquad |A\cap B|\ge\lceil K/2\rceil. \tag{S15}
\end{equation}
The factor two is sharp. For the $[[3,2,1]]$ code
$S=\langle X_1X_2X_3\rangle$, take $A=\{1,2\}$ and $B=\{2,3\}$ and the two
complementary logical Lagrangians (each isotropic)
\begin{align*}
 U&=\operatorname{span}\{X_1X_2,\,Z_1Z_2\},\\
 W&=\operatorname{span}\{Z_2Z_3,\,X_2X_3\}.
\end{align*}
Their cross-pairing matrix is $I_2$, while $|A\cap B|=1$ and $K=2$.
The stronger CSS bound arises because a pure-$X$ restriction on $m$ qubits
lives in an $m$-dimensional binary space rather than the full $2m$-dimensional
local Pauli symplectic space.

\subsection{Symplectic rederivation of the BPT tradeoff}
The geometric part of the Bravyi--Poulin--Terhal (BPT) argument partitions a
$D$-dimensional local code into
\begin{equation}
 \Lambda=R_1\sqcup R_2\sqcup C, \tag{S16}
\end{equation}
where $R_1$ and $R_2$ are correctable. For a block scale $R$ chosen with
$R^{D-1}=\Omega(d)$, the separator obeys
\begin{equation}
 |C|=O(n/R^2)=O\!\left(n/d^{2/(D-1)}\right)
 \tag{S17}
\end{equation}
\cite{BPT}. For a CSS stabilizer code, correctability of $R_1$ lets every
pure-$X$ logical be cleaned into $A=R_1^c$. Correctability of $R_2$ lets
every pure-$Z$ logical be cleaned into $B=R_2^c$. This is the standard cleaning
mechanism \cite{HaahPreskillTradeoff}. Since
\begin{equation}
 A\cap B=(R_1\cup R_2)^c=C, \tag{S18}
\end{equation}
the bound $\chi_{XZ}\ge K$ of Eq.~\eqref{eq:chi-lower} gives the sandwich
\begin{equation}
 K\le\chi_{XZ}(Q)\le O\!\left(n/d^{2/(D-1)}\right), \tag{S19}
\end{equation}
and hence
\begin{equation}
 Kd^{2/(D-1)}=O(n). \tag{S20}
\end{equation}
For a non-CSS stabilizer code the same partition works with Eq.~(S15). Correctability lets every class of a logical Lagrangian $U$ be cleaned into $R_1^c$, and every class of a complementary Lagrangian $W$ into $R_2^c$. Hence $K\le2|C|$, and again $Kd^{2/(D-1)}=O(n)$.
Thus the standard BPT geometry can be combined with the overlap rank theorem
to give a purely symplectic rederivation of the stabilizer/CSS scaling law.
The geometric construction is BPT's. The new point here is the interpretation
of its separator as a carrier of the logical $X/Z$ commutation rank. This
argument is inherently Pauli/stabilizer and does not extend the original BPT
result for more general local commuting-projector codes.

For the present three-dimensional layer codes, $n=\Theta(N^3)$, $d=\Theta(N^2)$, and $K=\Theta(N)$. Hence both ends of (S19) scale as $\Theta(N)$. Their native transverse slabs therefore reach the algebraic lower scale and the three-dimensional BPT upper scale at the same time:
\begin{equation}
 \chi_{XZ}=\Theta(K)=\Theta(n/d). \tag{S21}
\end{equation}

\subsection{Price as the union analog}
Pastawski and Preskill define the price $p(Q)$ as the minimum number of
physical qubits in a region that supports the complete logical algebra. They
prove the strong quantum Singleton bound
\begin{equation}
 p(Q)-K\ge d-1 \tag{S22}
\end{equation}
for subspace codes \cite{PastawskiPreskillPrice}.  For the same feasible CSS
pairs used in the definition of $\chi_{XZ}$,
\begin{equation}
 p(Q)=\min_{\substack{A,B:\\g_X(A)=K,\;g_Z(B)=K}}|A\cup B|. \tag{S23}
\end{equation}
This holds because $A\cup B$ supports the product of any pure-$X$ and
pure-$Z$ logical representatives, hence the full logical Pauli algebra. An
optimal price region $R$ gives the feasible choice $A=B=R$.

Consequently, for every feasible pair, \begin{align*}
 |A\cup B|&\ge d+K-1,\\
 |A\cap B|&\ge K,
\end{align*}
and therefore
\begin{equation}
 |A|+|B|\ge d+2K-1. \tag{S24}
\end{equation}
For the native layer-code slabs, bounded density gives
$|A\cup B|=O(N^2)=O(d)$. The detailed layer-code overlap corollary gives $|A\cap B|=\Theta(K)$. Equation~(S22)
then gives the matching union lower bound. Hence the same transverse pair is
simultaneously efficient in the two complementary senses
\begin{equation}
 (|A\cup B|,|A\cap B|)=(\Theta(d),\Theta(K)). \tag{S25}
\end{equation}
This yields the dimensional hierarchy
\begin{equation}
\begin{aligned}
 \Theta(n)&:\ \text{bulk volume},\\
 \Theta(d)&:\ \text{complete-logical interface},\\
 \Theta(K)&:\ \text{symplectic intersection}.
\end{aligned}\tag{S26}
\end{equation}

\subsection{Bipolar mobility, price, and the crossbar corner}
Let $A_1,\ldots,A_r$ be pairwise-disjoint complete pure-$X$ ports and
$B_1,\ldots,B_s$ pairwise-disjoint complete pure-$Z$ ports of an $[[n,K]]$
CSS code.  The detailed symplectic-crossbar theorem gives
\begin{equation}
 rsK\le n. \tag{S27}
\end{equation}
The price relation also constrains the same two families.  Applying (S24) to
every pair $(A_i,B_j)$ and summing gives
\begin{align*}
 rs(d+2K-1)
 &\le \sum_{i,j}(|A_i|+|B_j|)\\
 &=s\sum_i|A_i|+r\sum_j|B_j|\\
 &\le (r+s)n,
\end{align*}
so
\begin{equation}
 rs(d+2K-1)\le(r+s)n. \tag{S28}
\end{equation}
For balanced bipolar mobility $r=s=m$, Eqs.~(S27)--(S28) become
\begin{equation}
 n\ge\max\!\left\{m^2K,\;\frac m2(d+2K-1)\right\}. \tag{S29}
\end{equation}
In particular, if $R=K/n$ then $Rm^2\le1$.  If $m=\Omega(K)$, any such CSS
family requires $n=\Omega(K^3)$.  The layer-code family built from balanced good inputs has $m=\Theta(K)$ and $n=\Theta(K^3)$, so it saturates this physical-qubit lower
bound up to constants.

The scaling can be summarized by exponents.  Suppose
$K=n^{\alpha+o(1)}$, $d=n^{\beta+o(1)}$, and
$m=n^{\mu+o(1)}$.  The crossbar bound, the balanced price bound, and the
three-dimensional BPT bound respectively imply
\begin{equation}
 2\mu+\alpha\le1,\qquad
 \mu+\max\{\alpha,\beta\}\le1,\qquad
 \alpha+\beta\le1. \tag{S30}
\end{equation}
If all three inequalities are saturated and $\mu>0$, the only possible
triple is
\begin{equation}
 (\alpha,\beta,\mu)=\left(\frac13,\frac23,\frac13\right). \tag{S31}
\end{equation}
The first and third equalities give $\mu=\beta/2$.  If
$\beta\ge\alpha$, saturation of the middle inequality gives
$3\beta/2=1$ and hence (S31).  If $\alpha\ge\beta$, the same equations force
$\beta=\mu=0$, excluded by $\mu>0$.  Thus the layer-code exponents form the
unique nontrivial simultaneous-saturation corner of these three constraints.

There is a parallel gate-theoretic consequence. Put $m=\min\{r,s\}$.  For
any nontrivial logical Pauli coset $G=[X(u)Z(v)]$, choose the $i$th pure-$X$
and pure-$Z$ representatives and multiply them.  The representatives are
pairwise disjoint within each polarization.  This makes the $m$
representatives $2$-disjoint, exactly as in the proof of Theorem~\ref{thm:layer-disjointness}.  Hence
\begin{equation}
 \Delta(Q)\ge m/2. \tag{S32}
\end{equation}
If $d_\uparrow/d_\downarrow$ remains bounded while $m\to\infty$, the
Jochym-O'Connor--Kubica--Yoder hierarchy criterion excludes bounded-arity
fixed-depth non-Clifford code-preserving unitary gates for all sufficiently
large codes.  Bipolar mobility is thus both a resource for local logical
access and a source of static shallow-unitary rigidity.

\subsection{Related boundary localization in tile codes}
A recent, independent result for two-dimensional tile codes proves, under its stated topological-order assumptions, that these codes have a canonical symplectic basis. In this basis the $X$- and $Z$-logical operators are supported in transverse boundary strips, and logical pairs are labeled by physical qubits in their $D\times D$ corner
overlap \cite{BreuckmannTileLogical2026}. For a fixed tile rule, this is the
two-dimensional analog of a bulk $\to$ boundary-interface $\to$
transverse-overlap picture. We do not infer the layer-code theorem from the
tile-code construction, or vice versa. The comparison only indicates that
localized transverse logical polarizations occur in more than one
geometrically local CSS family.

\section{Uniform-gap mobility and disjointness checks}
\label{sec:supp-disjointness}
Two facts remove any dependence of the shallow-unitary corollary on a privileged slab.

\subsection{Why the prefix construction is gap-uniform}
In the explicit realization of Sec.~\ref{sec:explicit-realization}, the slab
operators of Theorem~\ref{thm:slab-resolved} exist at every height $z_0$ and
every column $x_0$. The gluing forms of item~(1) of that theorem do not
depend on the coordinate. This holds because every junction and wall rule
adds qubits that the slab operators do not use. No admissibility condition
is needed, and the prefix equations
\begin{equation}
 p_i=\sum_{h\le i}x_h,\qquad p_{i-1}+p_i+x_i=0 \tag{S33}
\end{equation}
are the same at every height. The certificate of Sec.~\ref{sec:certificate}
checks this at every height and column of every tested code. Hence
\begin{equation}
 r_X=L_z=\Theta(N),\qquad r_Z=L_x+1=\Theta(N) \tag{S34}
\end{equation}
disjoint complete ports exist for balanced inputs (Corollary~\ref{cor:uniform-gap-slabs}).

\subsection{Mixed logical Paulis and two-disjointness}
Let $G=[X(u)Z(v)]$ be any nontrivial logical Pauli coset. Set
$r=\min(r_X,r_Z)$. Choose $X_i(u)$ and $Z_i(v)$ in the $i$th slabs. Set
$P_i=X_i(u)Z_i(v)$. Since the $X$ slabs are mutually disjoint, a physical
qubit occurs in at most one $X_i$. The same is true of the $Z_i$. Therefore
\begin{equation}
 \#\{i:q\in\operatorname{supp}P_i\}\le2 \tag{S35}
\end{equation}
for every physical qubit $q$. These representatives are distinct. If both
polarizations are nontrivial and $P_i=P_j$ up to phase, uniqueness of the
binary Pauli decomposition makes the pure-$X$ operator $X_iX_j$ equal a
pure-$Z$ operator $Z_iZ_j$. This forces both operators to be the identity.
Pairwise disjoint nonempty same-polarization supports exclude this for
$i\ne j$. The pure cases are immediate. Thus every $G$ has a $2$-disjoint set
of size $r$. The single-qubit-partition disjointness obeys
\begin{equation}
 \Delta\ge r/2=\Omega(N). \tag{S36}
\end{equation}
Lemma~2 of Jochym-O'Connor, Kubica, and Yoder gives
$\Delta\le n_{\rm phys}/d_\uparrow$ \cite{JochymDisjointness}. The fixed
transverse slab pair represents every mixed logical Pauli in $O(N^2)$ qubits,
whereas the ordinary layer-code distance is $\Theta(N^2)$. Hence
\begin{equation}
 d_\downarrow=\Theta(N^2),\qquad d_\uparrow=\Theta(N^2),\qquad
 \Delta=\Theta(N). \tag{S37}
\end{equation}

\subsection{Exact scope of the shallow-unitary corollary}
Theorem~9 of Ref.~\cite{JochymDisjointness} shows that for a $q$-local depth-$h$ physical unitary circuit, the induced logical unitary belongs to level $M$ of the Clifford hierarchy if
\begin{equation}
 d_\uparrow q^{(2^M-1)h}<d_\downarrow\Delta^{M-1}. \tag{S38}
\end{equation}
At $M=2$ and fixed $q,h$, Eq.~(S37) makes the left-to-right ratio $O(N^{-1})$. Thus sufficiently large blocks are Clifford-only under such static bounded-arity constant-depth unitary circuits, including transversal circuits. This is stronger for this family than the generic three-dimensional Bravyi--K\"onig geometric-locality restriction. That restriction allows the third level of the Clifford hierarchy \cite{BravyiKoenig}.

The scope distinction is essential.  The theorem does not prohibit the architecture of the main text, because that construction uses protected
logical Pauli measurements, encoded resource states, classical feed-forward,
ancilla systems, and time-dependent code deformation.  These operations do not
form a single bounded-depth unitary circuit that preserves one fixed layer-code
codespace.

\section{Related architectures and implementation directions}\label{sec:related-extended}
The construction complements gauging \cite{WilliamsonYoderGauging}, parallel and parsimonious surgery \cite{CowtanParallelSurgery,YuanParsimonious2026}, homological measurement \cite{IdeHomological}, adapters and extractors \cite{SwaroopAdapters,HeExtractors}, lifted surgery \cite{BerentLiftedSurgery}, and recent universal good-qLDPC architectures \cite{ZhangGoodQLDPC,MalcolmEfficientQLDPC}.  Recent layer-code work also studies partial self-correction, random layer codes, weight reduction, non-CSS embeddings, and syndrome extraction with circuit-level thresholds \cite{WilliamsonPartialSelfCorrection2025,GuRandomLayerCodes2026,YuanBaspinWeightReduction2026,YuanBaspinNonCSS2026,SunCaiLayerMemory2026}.  Constant-overhead fault tolerance with LDPC codes \cite{GottesmanFTThreshold,KovalevPryadko,FawziGrospellierLeverrier} and magic-state injection into LDPC codes \cite{ZhangInjectionIndependence,LiuInSituInjection} use nonlocal connectivity.  Geometrically local approaches include surface-code lattice surgery \cite{HorsmanLatticeSurgery,LitinskiSurgery}, three-dimensional surface codes with transversal gates \cite{VasmerBrowne}, local simulation of LDPC codes \cite{PattisonHierarchical}, local fault-tolerance constructions \cite{ChoeKoenigLocal}, wire codes \cite{BaspinWire}, and planar logical measurements \cite{YangPlanar}.  The distinction relevant here is that we carry out universal fault-tolerant processing on a native three-dimensional Euclidean nearest-neighbor layer-code lattice, with no nonlocal auxiliary connectivity.  This lattice is the explicit realization of the Williamson--Baspin defect network.  Table~\ref{tab:comparison} gives a compact comparison.

\begin{table*}[t]
\caption{A brief comparison with selected related constructions.  The table describes each cited construction on its own, not every capability that could be obtained by combining separate schemes.}
\label{tab:comparison}
\scriptsize
\setlength{\tabcolsep}{4.2pt}
\renewcommand{\arraystretch}{1.14}
\begin{tabular}{@{}p{2.35cm}p{3.0cm}p{3.65cm}p{2.75cm}p{4.3cm}@{}}
\toprule
Work & Geometry & Logical-operation mechanism & End-to-end circuit FT? & Principal resource scaling / emphasis \\
\midrule
Williamson--Yoder \cite{WilliamsonYoderGauging} & General code plus auxiliary gauging graph & Gauging an arbitrary logical Pauli & Spacetime fault-distance theorem for the gauging primitive & Ancilla overhead near-linear in logical weight up to polylogarithmic factors \\
Parallel / parsimonious surgery \cite{CowtanParallelSurgery,YuanParsimonious2026} & General sparse stabilizer connectivity & Parallel logical Pauli measurements via surgery & Fault-distance-preserving measurement framework & Parallel measurements; parsimonious ancilla systems of $O(w\log w)$ qubits for weight-$w$ logical Paulis \\
Homological measurement \cite{IdeHomological} & General CSS-code geometry & Edge-expanded / homological measurement & Distance-preserving logical-measurement framework & Ancilla count linear in logical weight for the edge-expanded protocol \\
Extractors \cite{HeExtractors} & Fixed sparse qLDPC connectivity & Extractor systems / Pauli-based computation & Universal PBC architecture, with high-fidelity non-Clifford supply as an interface & $\widetilde O(n)$ extractor size; logical cycles scale with syndrome rounds \\
Good-qLDPC architectures \cite{ZhangGoodQLDPC,MalcolmEfficientQLDPC} & General good-qLDPC or SHYPS connectivity & Parallel surgery/state preparation or transversal/fold-transversal Clifford processing & Universal or universal-completable FT architectures & Constant/low qubit overhead and reduced logical time in their respective settings \\
Lattice surgery \cite{HorsmanLatticeSurgery,LitinskiSurgery} & 2D nearest-neighbor surface-code patches & Merging and splitting patch boundaries & Standard surface-code fault tolerance & $\Theta(d^2)$ physical qubits per logical qubit \\
This work & 3D Euclidean nearest-neighbor layer-code lattice & Constant-width slabs + thick local 3D grid gauging + encoded courier & Scheduled-circuit distance and resource theorem; static distance $d$ kept in every measurement, circuit fault distance $\Omega(d)$ & $\Theta(f)$ qubits per logical, $O(Wf+(B_f(A)+1)f^{3/2})$ space; $O(Tf^{3/2}\Psi)$ depth with $\Psi=O(f^{\log_215})$ (see Sec.~\ref{sec:resource-estimate} for constants) \\
\bottomrule
\end{tabular}
\end{table*}

\subsection{Algorithmic and noise-model outlook}
\label{sec:decoder-noise}
\paragraph{Practical two-pass decoder.}
For algorithmic and numerical exploration, one may decode a layer-code block in three steps. First, run a local decoder independently on each surface-code sheet. Second, resolve the residual syndrome along the $O(1)$-width junction corridors by matching or belief propagation. Third, apply OSD only on the $O(1)$-width slab regions needed to settle the logical frame. A positive-threshold proof for this decoder would require a separate cluster-expansion analysis of the residual failures. A near-linear runtime claim would require an implementation and complexity analysis. Neither is claimed here. The theorem of Sec.~\ref{sec:ft} uses committed minimum-cardinality decoding. Sec.~\ref{sec:poly-decoding} proves a polynomial-time version with a weaker tail. The two-pass decoder is covered by neither.

\paragraph{Next numerical and algorithmic steps.}
Four directions follow from the present results. (i) \emph{A growing family
of the explicit realization.} The layer-code tests here vary the spacing of
small inputs up to $s=5$ (Sec.~\ref{sec:two-block-scaling}). With the routed
schedule, they also vary the input up to seven qubits
(Sec.~\ref{sec:two-block-routed}). Neither test probes $K=\Theta(N)$ and
$d=\Theta(N^2)$. The next campaign should grow the input into that regime.
It should also carry the multiplicity of
Corollary~\ref{cor:edge-multiplicity}, where the grid's crossing number
falls below the block distance. It should extend the short routed schedule
of Sec.~\ref{sec:two-block-routed-short}, which resolves the interfaces for
the $[[4,2,2]]$ input, to the larger inputs, with a decoder closer to
minimum weight. (ii) \emph{A decoder for deformation histories.} The
layer-code decoders of Ref.~\cite{GuRandomLayerCodes2026} are a natural
starting point. However, changing checks, inherited frames and records at cuts,
and joint measurements require new work. (iii) \emph{Parallel access.} How many logical measurements can share the slab interfaces while keeping bounded congestion and full distance, compared with parallel code surgery~\cite{CowtanParallelSurgery} under the additional restriction of three-dimensional Euclidean locality?
(iv) \emph{Resource supply.} Specialized factories that deliver resources
to layer-code data blocks through a protected local transfer would remove
the dominant cost identified in Sec.~\ref{sec:resource-estimate}.

\paragraph{Constructivity of the component codes.}
Leverrier--Z\'emor's random-method result suffices for the existential input family used in Lemma~\ref{lem:tanner-dense}. A deterministic version would need component codes that satisfy the needed distance and robustness conditions. Alternatively, it would need a derandomization that controls the global robustness predicate. Limited-independence or conditional-expectation methods apply only once the relevant bad events and independence requirements are identified. Random layer codes built from random CSS inputs \cite{GuRandomLayerCodes2026} are a different route. The slab construction applies to the explicit realization of any CSS input. However, the resource accounting would have to be redone with their parameter scaling.

\paragraph{Noise beyond local-stochastic Paulis.}
Randomized compiling and Pauli/Clifford twirling can tailor suitable Markovian noise toward stochastic Pauli descriptions under additional assumptions \cite{WallmanEmerson,BealeTwirl}. Leakage-reduction gadgets can return population to the computational subspace at additional local circuit cost \cite{SucharaLeakage}. Section~\ref{sec:general-noise} extends the theorem to local-stochastic quantum noise. It also reduces Markovian coherent noise, leakage with leakage-reduction units, and faults of bounded duration to this case. Untwirled coherent temporal correlations, correlations of unbounded duration, and the distance constants of a schedule with leakage-reduction units still need a separate analysis. The exploratory probes of Sec.~\ref{sec:supp-negative} are diagnostics only.